\documentclass[a4paper,11pt]{article}
\usepackage{jheppub} 

\title{\boldmath Systematic Study of Particle Production and Collective Observables from Light-Ion to Intermediate-Size Nuclear Collisions Using AMPT}

\author[a]{Sunil Dogra\note{Corresponding author: S. Dogra}}
\author[a]{Mobina Tayyerani Charmchi}
\author[b]{Allan E. F. G. Ferreira}
\author[b]{Thierre Francisco da Concei\c{c}\~{a}o}
\author[c]{Cesar A. Bernardes\note{Corresponding author: C. A. Bernardes}}
\author[a]{and Chang-Seong Moon\note{Corresponding author: C-S. Moon}}
\affiliation[a]{The Centre for High Energy Physics, Kyungpook National University, Daegu, South Korea}
\affiliation[b]{Instituto de Física Teórica (IFT), Universidade Estadual Paulista Júlio de Mesquita Filho (UNESP), S\~{a}o Paulo, Brasil}
\affiliation[c]{Núcleo de Computação Científica (NCC), Universidade Estadual Paulista Júlio de Mesquita Filho (UNESP), S\~{a}o Paulo, Brasil}

\emailAdd{sdogra@cern.ch}
\emailAdd{cesar.bernardes@cern.ch}
\emailAdd{csmoon@cern.ch}

\abstract{The recent pilot runs of oxygen-oxygen (OO) and neon-neon (NeNe) collisions at $\sqrt{s_{NN}} = 5.36$\,TeV, delivered in July 2025 alongside proton oxygen interactions at the Large Hadron Collider, mark an important milestone in the exploration of light ion systems. These collisions occupy the intermediate regime between small systems (pp, pA) and canonical heavy ion collisions (PbPb), providing a uniquely controlled environment to probe the onset of collectivity, quark gluon plasma (QGP) formation, and the system size dependence of thermodynamic behavior. In this work, we present a comprehensive Monte Carlo study of particle production, collective flow, and fluctuation observables in light ion collisions using the A Multi Phase Transport (AMPT) model in string melting mode. We analyze collision systems (HeHe, LiLi, BeBe, CC, OO, NeNe, MgMg, ArAr, CaCa, KrKr, InIn and XeXe) at $\sqrt{s_{NN}} = 5.36$\,TeV, spanning a wide range of nuclear mass numbers. Observables studied include pseudorapidity and transverse momentum distributions, mean transverse momentum $\langle p_{\rm T}\rangle$ and its event by event fluctuations, particle yield ratios, multiplicity distributions and their statistical parameterizations, elliptic flow $v_2$ via the scalar product method, differential radial flow fluctuations $v_0(p_{\rm T})$, transverse sphericity, the speed of sound in an effective system extracted from ultra central $\langle p_{\rm T}\rangle$--$N_{\rm ch}$ correlations, and net charge and net proton cumulants. The results reveal a smooth evolution from fluctuation dominated small systems to geometry driven collectivity characteristic of heavy ion collisions, providing essential baseline predictions for the ongoing and future LHC light ion program and stringent constraints on transport models and equations of state.}

\begin{document}
\maketitle
\section{Introduction}
\label{sec:intro}
Ultra relativistic heavy ion collisions at the Relativistic Heavy Ion Collider (RHIC) ~\cite{BRAHMS:2004adc,PHOBOS:2004zne,STAR:2005gfr,PHENIX:2004vcz} and the Large Hadron Collider (LHC) ~\cite{ALICE:2022wpn,CMS:2024krd} have established the formation of a strongly interacting quark--gluon plasma (QGP), a deconfined state of strongly interacting matter that exhibits collective behavior characteristic of a nearly perfect fluid, with a remarkably small shear viscosity to entropy density ratio, $\eta/s$, close to the conjectured AdS/CFT lower bound~\cite{Heinz:2013th,Kovtun:2004de}.

Characterization of this medium relies on a broad set of observables that span bulk particle production, collective expansion, thermodynamic properties, and event by event fluctuations~\cite{ALICE:2010jyt,STAR:2008med,Heinz:2013th}. Key observables include transverse momentum ($p_{\rm T}$) and pseudorapidity ($\eta$) distributions, mean transverse momentum $\langle p_{\rm T}\rangle$ and its event by event fluctuations, which provide information on collective dynamics and particle emission correlations~\cite{ALICE:2014oxc}, charged particle multiplicity distributions and pseudorapidity densities $dN_{\rm ch}/d\eta$, which characterize the bulk particle production and entropy content of the system~\cite{ALICE:2010jyt}, transverse momentum spectra and Blast Wave parameterizations, which provide estimates of the radial flow velocity and kinetic freeze out temperature ~\cite{STAR:2008med,ALICE:2020dpt}, identified particle yield ratios, including strange and multi strange hadron production, which provide information on strangeness production and chemical equilibration~\cite{ALICE:2017jyt}, azimuthal flow harmonics $v_n$, which encode the collective response of the produced medium to the initial state geometry ~\cite{ALICE:2016jtd,ALICE:2018rtf,ALICE:2018v2id}, and higher order cumulants of conserved charge distributions, which probe fluctuations of conserved quantum numbers and provide sensitivity to the QCD phase structure~\cite{STAR:2014egu}. 

While these observables are well established in large system collisions such as PbPb, their behavior in intermediate size light ion systems remains an active area of investigation. The dedicated OO and NeNe collisions recorded at the LHC in July 2025 at $\sqrt{s_{\rm NN}}=5.36$\,TeV provided a new opportunity to investigate the emergence of collective phenomena in systems substantially smaller than PbPb~\cite{CERN:2025LightIonRun}. The first measurements from these data have revealed sizable elliptic and triangular flow in both OO and NeNe collisions, with the observed flow coefficients showing sensitivity to the collision geometry and nuclear structure~\cite{ALICE:2025LightIonFlow,CMS:2025OO_NeNe}. In particular, the comparison between OO and NeNe collisions provides sensitivity to differences in the quadrupole deformation and spatial geometry of the two nuclei, with hydrodynamic calculations incorporating realistic nuclear structure describing the observed trends~\cite{ALICE:2025LightIonFlow,ATLAS:2025OO_NeNe}. Together with evidence for final state parton energy loss in OO collisions, these results extend the phenomenology of strongly interacting matter to intermediate size nuclear systems and provide new experimental constraints on the transition from small collision systems to large heavy ion systems~\cite{ALICE:2026OOEnergyLoss}.

Recent studies of LHC luminosity capabilities with various nuclear species point toward a promising future heavy ion program with light and intermediate ions, allowing ALICE, ATLAS, CMS, and LHCb to systematically explore QCD over a much broader range of collision system sizes and conditions~\cite{Waagaard:2025dsi}. In this context, the A Multi-Phase Transport (AMPT) model~\cite{Lin:2004en} provides a valuable microscopic framework that captures the essential stages of heavy ion collisions (from initial state geometry and partonic scattering to hadronization and hadronic rescattering) and has been successfully applied to reproduce a wide range of experimental observables across collision systems. In the present work, we employ AMPT in string melting mode to conduct a comprehensive and systematic Monte Carlo study of particle production, collective dynamics, thermodynamic properties, and fluctuation phenomena in twelve light ion collision systems at $\sqrt{s_{NN}} = 5.36$\,TeV (HeHe, LiLi, BeBe, CC, OO, NeNe, MgMg, ArAr, CaCa, KrKr, InIn, and XeXe). The string melting configuration is employed because it converts excited strings into constituent quarks that scatter and recombine via coalescence. This mechanism generates collective flow even in small systems and has been shown to provide a better description of anisotropic flow, mean transverse momentum, and identified particle spectra than the default AMPT mode in comparisons with RHIC and LHC data~\cite{Lin:2004en}. The results provide quantitative baseline predictions for the ongoing and future LHC light ion program and provide inputs for the investigations on the onset of collective behavior as a function of system size.

The paper is organized as follows. Section~\ref{sec:eventgen} describes the event generation framework. Section~\ref{sec:centrality} presents the centrality determination procedure. Sections~\ref{sec:pseudorapidtyandmult}--\ref{sec:sphericity} discuss the multiplicity and pseudorapidity distributions, particle ratios, transverse momentum spectra, azimuthal anisotropic flow (including radial, directed, and elliptical flow), net charge and net proton fluctuations, mean transverse momentum and multiplicity correlations, and transverse sphericity. Section~\ref{sec:summary} summarizes our findings.

\section{Event Generation}
\label{sec:eventgen}

The AMPT model~\cite{Lin:2004en} in its string melting configuration, which provides a multi stage description of the space time evolution of relativistic nuclear collisions is used in this work. In this mode, the initial conditions are generated by the HIJING model~\cite{Wang:1991hta}, which accounts for soft string excitations and minijet production based on perturbative QCD and Glauber nuclear geometry. Excited strings are decomposed into constituent quarks and antiquarks that subsequently undergo partonic scatterings described by Zhang's Parton Cascade (ZPC)~\cite{Zhang:1997ej}. Hadronization is performed via a quark coalescence mechanism, followed by hadronic rescattering modeled by a relativistic transport (ART) algorithm~\cite{PhysRevC.52.2037,Li:2001xh}. This multi stage framework enables a realistic and self consistent description of particle production, collective flow, and fluctuation observables across a broad range of collision systems and energies. 

The key AMPT parameters are the default settings of the string melting configuration in version v1.26t9b/v2.26t9b. The same configuration is used for all systems, with only the nuclear mass and charge numbers varied. The string melting mode is selected by \texttt{ISOFT}=4. The Lund parameters are $a=0.55$ and $b=0.15$~GeV$^{-2}$. The parton screening mass is $\mu=2.265$~fm$^{-1}$ (partonic cross section $\approx 3$~mb) and was not tuned to the present systems. The cascade is evolved for 150 time steps of $0.2$~fm/$c$. Nuclear shadowing is enabled, jet quenching is disabled, and the popcorn mechanism is turned on. Weak decays of $K_S^0$ and $\pi^0$ are switched off, while $\phi$ decays are enabled. Nucleon coordinates are sampled from a spherical Woods--Saxon density. Nuclear deformation and short range correlations are not included. All observables use a common final state definition of charged pions, kaons, and protons (and their antiparticles). For the lightest nuclei, the spherical Woods--Saxon density is only approximate, and few body correlations are absent. The results are therefore specific to the selected AMPT configuration and should not be interpreted as model independent predictions.

All the collision systems are simulated at the highest ion collision energy delivered so far at the LHC, $\sqrt{s_{NN}} = 5.36$\,TeV. Table~\ref{tab:systems} lists, for each system, the corresponding isotope, mass number $A$, proton number $Z$, and the number of minimum bias events generated. The number of minimum bias events generated for each system is listed in Table~\ref{tab:systems}. Samples size of $20\times10^6$ events are produced for HeHe, LiLi, BeBe and CC, and $5\times10^6$ events for the remaining systems except XeXe, for which $2\times10^6$ events are available. All observables are constructed from the same minimum bias event sample. The wide range of nuclear mass numbers ($A = 4\text{--}115$) enables a controlled and systematic exploration of system size dependence, the onset of collectivity, and medium properties under identical initial energy conditions.
\begin{table}[htbp]
\centering
\scriptsize
\caption{Summary of the AMPT simulated collision systems at $\sqrt{s_{NN}} = 5.36$\,TeV, including the isotope, mass number $A$, atomic number $Z$, and the corresponding number of minimum bias events generated for the analysis.}
\begin{tabular}{lcccccccccccc}
\hline
 & \multicolumn{12}{c}{Systems} \\
\cline{2-13}
 & HeHe & LiLi & BeBe & CC & OO & NeNe & MgMg & ArAr & CaCa & KrKr & InIn & XeXe \\
\hline
Isotope & $^{4}$He & $^{7}$Li & $^{9}$Be & $^{12}$C & $^{16}$O & $^{20}$Ne & $^{24}$Mg & $^{40}$Ar & $^{40}$Ca & $^{84}$Kr & $^{115}$In & $^{131}$Xe \\
$A$ & 4 & 7 & 9 & 12 & 16 & 20 & 24 & 40 & 40 & 84 & 115 & 131 \\
$Z$ & 2 & 3 & 4 & 6 & 8 & 10 & 12 & 18 & 20 & 36 & 49 & 54 \\
Events ($\times10^6$) & 20 & 20 & 20 & 20 & 5 & 5 & 5 & 5 & 5 & 5 & 5 & 2 \\
\hline
\end{tabular}
\label{tab:systems}
\end{table}

All observables presented in this work are constructed from charged pions, kaons, and protons (and their antiparticles) within the common kinematic acceptance $p_{\mathrm{T}} > 0.02~\mathrm{GeV}/c$, $|\eta| < 3$. This selection is applied uniformly to every distribution, mean value, particle ratio, flow coefficient, and fluctuation observable reported below, unless an alternative acceptance is explicitly stated.

\section{Centrality}
\label{sec:centrality}
In ultra relativistic heavy ion collisions, centrality~\cite{ALICE:2013hur} characterizes the collision geometry and quantifies the degree of overlap between the two incoming nuclei. It is directly related to the impact parameter, defined as the transverse distance between the centers of the nuclei at the time of interaction. Because the impact parameter cannot be measured experimentally, centrality is determined indirectly from global event observables that are monotonically correlated with the collision geometry, such as the charged particle multiplicity or the total transverse energy produced in the event. Centrality classes are typically expressed in percentiles of the total inelastic hadronic cross section (e.g., 0--5\% denoting the most central collisions with the largest overlap). The determination of centrality is essential because many key observables, such as particle yields, collective flow coefficients, and nuclear modification factors, exhibit a strong dependence on the colliding system size and initial geometry, making centrality a fundamental variable for interpreting medium properties and comparing experimental results with theoretical models. In the present analysis, centrality is determined from the charged particle multiplicity $N_{\mathrm{ch}}$ measured within the pseudorapidity interval $3.0 < |\eta| < 5.0$ and transverse momentum $p_{\mathrm{T}} > 0.02$\,GeV/$c$. Here and throughout the paper, unless stated otherwise, charged particles are defined as pions, kaons, and protons, including their corresponding antiparticles. The forward region multiplicity estimator is chosen in analogy with experimentally used forward detector based estimators to minimize autocorrelation biases with observables measured at midrapidity. Nine centrality classes are defined ($0$--$5\%$, $5$--$10\%$, $10$--$20\%$, $20$--$30\%$, $30$--$40\%$, $40$--$50\%$, $50$--$60\%$, $60$--$80\%$, $80$--$100\%$), with the corresponding $N_{\mathrm{ch}}$ boundaries for each collision system determined separately and summarized in Table~\ref{tab:centrality_bounds}. When results are shown as a function of centrality, the representative labels 2.5, 7.5, 15, 25, 35, 45, 55, 70, and 90 denote the midpoints of the nine centrality intervals, not their upper edges. 

\begin{table}[htbp]
\centering
\scriptsize
\setlength{\tabcolsep}{3pt}
\caption{Charged particle multiplicity ($N_{\rm ch}$) ranges used to define centrality classes for different collision systems.}
\label{tab:centrality_bounds}
\resizebox{\textwidth}{!}{
\begin{tabular}{lccccccccc}
\hline
Systems & 0--5\% & 5--10\% & 10--20\% & 20--30\% & 30--40\% & 40--50\% & 50--60\% & 60--80\% & 80--100\% \\
\hline
HeHe & $(>105)$ & $(>85,\le105)$ & $(>62,\le85)$ & $(>47,\le62)$ & $(>37,\le47)$ & $(>28,\le37)$ & $(>22,\le28)$ & $(>13,\le22)$ & $(\le13)$ \\
LiLi & $(>167)$ & $(>136,\le167)$ & $(>99,\le136)$ & $(>75,\le99)$ & $(>56,\le75)$ & $(>42,\le56)$ & $(>31,\le42)$ & $(>16,\le31)$ & $(\le16)$ \\
BeBe   & $(>219)$ & $(>180,\le219)$ & $(>130,\le180)$ & $(>96,\le130)$ & $(>70,\le96)$ & $(>51,\le70)$ & $(>36,\le51)$ & $(>17,\le36)$ & $(\le17)$ \\
CC   & $(>306)$ & $(>253,\le306)$ & $(>183,\le253)$ & $(>132,\le183)$ & $(>94,\le132)$ & $(>66,\le94)$ & $(>45,\le65)$& $(>20,\le45)$ & $(\le20)$ \\
OO   & $(>411)$ & $(>341,\le411)$ & $(>243,\le341)$ & $(>172,\le243)$ & $(>120,\le172)$ & $(>82,\le120)$ & $(>54,\le82)$ & $(>22,\le54)$ & $(\le22)$ \\
NeNe & $(>528)$ & $(>438,\le528)$ & $(>307,\le438)$ & $(>212,\le307)$ & $(>144,\le212)$ & $(>96,\le144)$ & $(>63,\le96)$ & $(>24,\le63)$ & $(\le24)$ \\
MgMg & $(>648)$ & $(>539,\le648)$ & $(>374,\le539)$ & $(>256,\le374)$ & $(>172,\le256)$ & $(>113,\le172)$ & $(>72,\le113)$ & $(>26,\le72)$ & $(\le26)$ \\
ArAr & $(>1111)$ & $(>921,\le1111)$ & $(>629,\le921)$ & $(>421,\le629)$ & $(>274,\le421)$ & $(>173,\le274)$ & $(>105,\le173)$ & $(>33,\le105)$ & $(\le33)$ \\
CaCa & $(>1110)$ & $(>919,\le1110)$ & $(>628,\le919)$ & $(>420,\le628)$ & $(>274,\le420)$ & $(>173,\le274)$ & $(>105,\le173)$ & $(>33,\le105)$ & $(\le33)$ \\
KrKr & $(>2458)$ & $(>2019,\le2458)$ & $(>1357,\le2019)$ & $(>892,\le1357)$ & $(>564,\le892)$ & $(>339,\le564)$ & $(>191,\le339)$ & $(>48,\le191)$ & $(\le48)$ \\
InIn & $(>3252)$ & $(>2657,\le3252)$ & $(>1786,\le2657)$ & $(>1175,\le1786)$ & $(>741,\le1175)$ & $(>441,\le741)$ & $(>244,\le441)$ & $(>57,\le244)$ & $(\le57)$ \\
XeXe & $(>3681)$ & $(>3015,\le3681)$ & $(>2029,\le3015)$ & $(>1337,\le2029)$ & $(>841,\le1337)$ & $(>499,\le841)$ & $(>274,\le499)$ & $(>62,\le274)$ & $(\le62)$ \\
\hline
\end{tabular}
}
\end{table}

\section{Multiplicity and Pseudorapidity Distributions}
\label{sec:pseudorapidtyandmult}
Charged particle multiplicity distributions, $P(N_{\rm ch})$, and pseudorapidity density distributions, $dN_{\rm ch}/d\eta$, are fundamental global observables that provide important constraints on particle production and the initial conditions of nuclear collisions~\cite{PHOBOS:2011wy,ALICE:2010jyt,ALICE:2016bip}. The shape and width of $P(N_{\rm ch})$ reflect fluctuations in particle production and collision geometry and are sensitive to the number of participating nucleons, the relative contributions of soft and hard particle production mechanisms, and fluctuations of the underlying sources~\cite{PHENIX:2008zxe,ALICE:2010kxc}. The charged particle pseudorapidity density at midrapidity, $dN_{\rm ch}/d\eta$, provides a measure of the overall particle production and is closely related to the entropy generated in the collision~\cite{ALICE:2016bip,ALICE:2023systemsize}.  

\begin{figure}[htbp]
\centering
\includegraphics[width=0.24\linewidth]{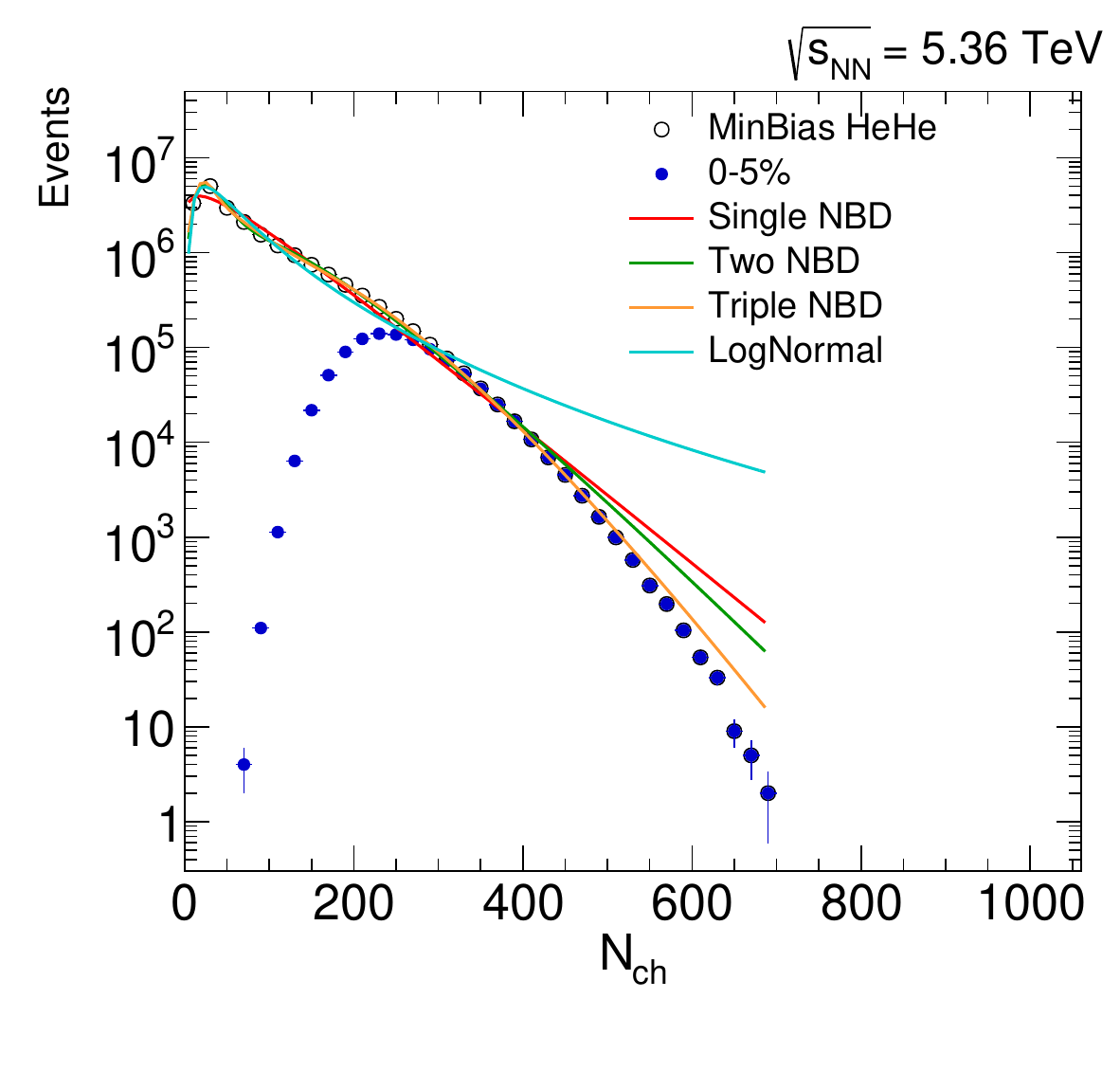}
\includegraphics[width=0.24\linewidth]{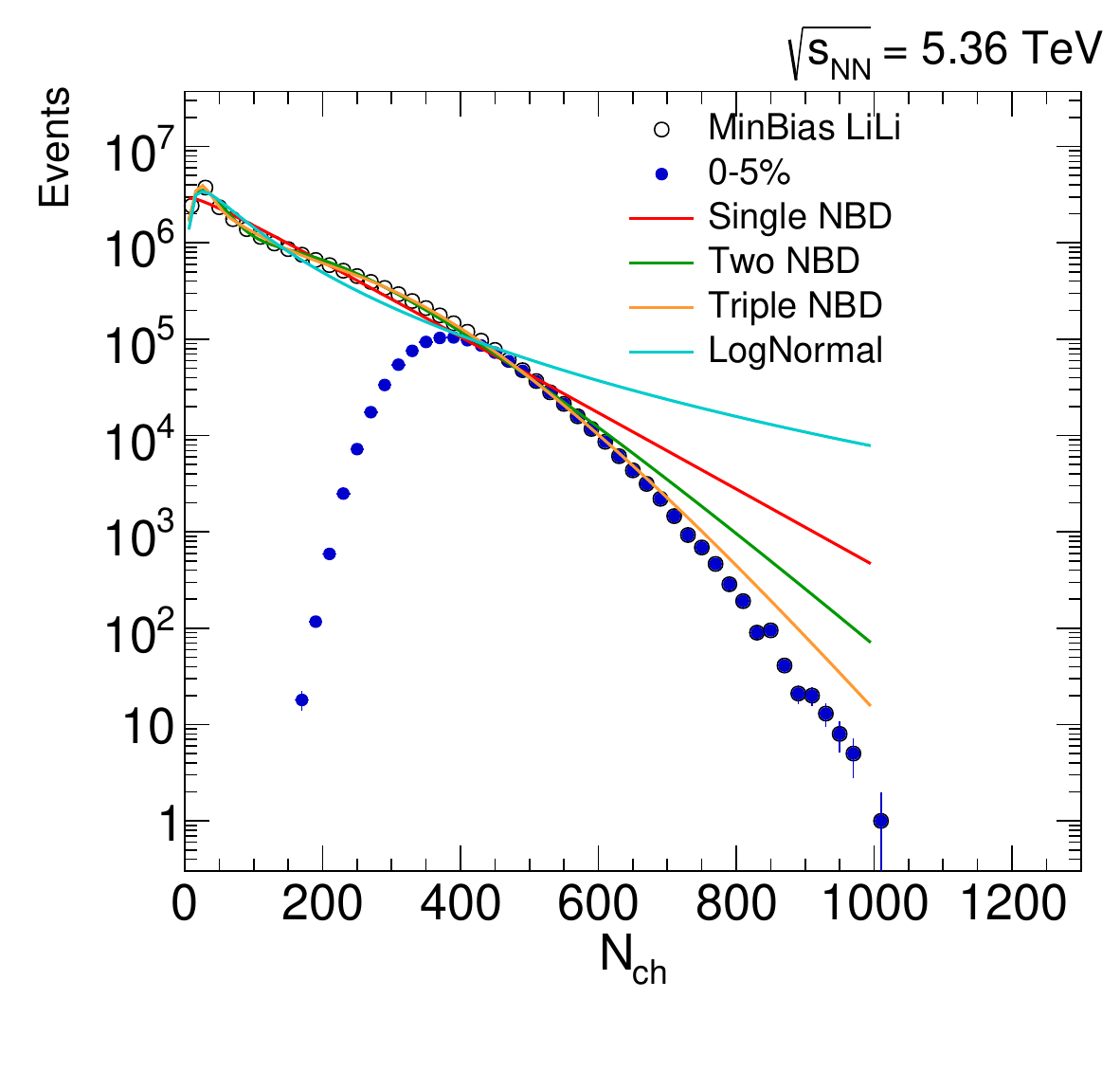}
\includegraphics[width=0.24\linewidth]{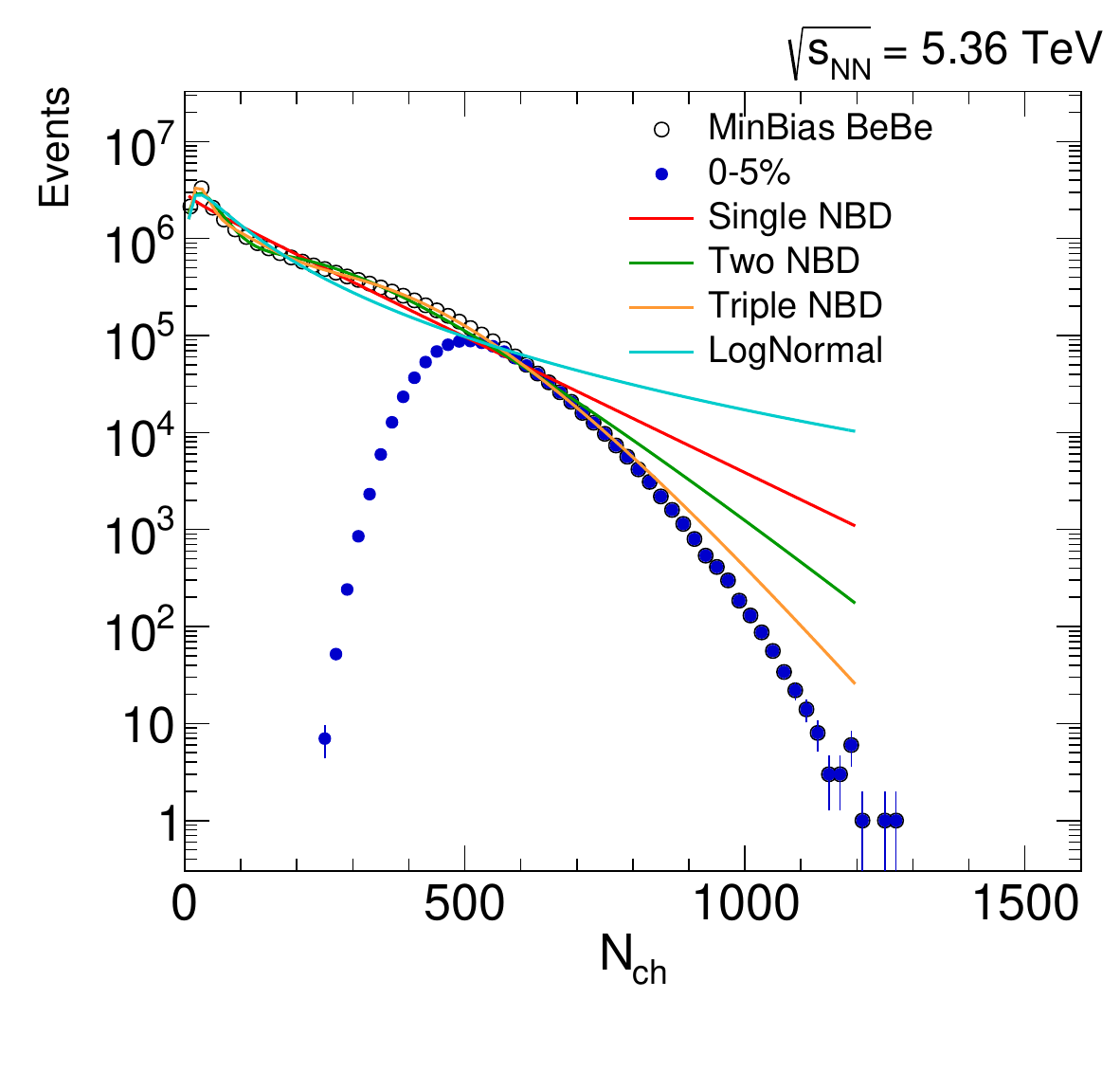}
\includegraphics[width=0.24\linewidth]{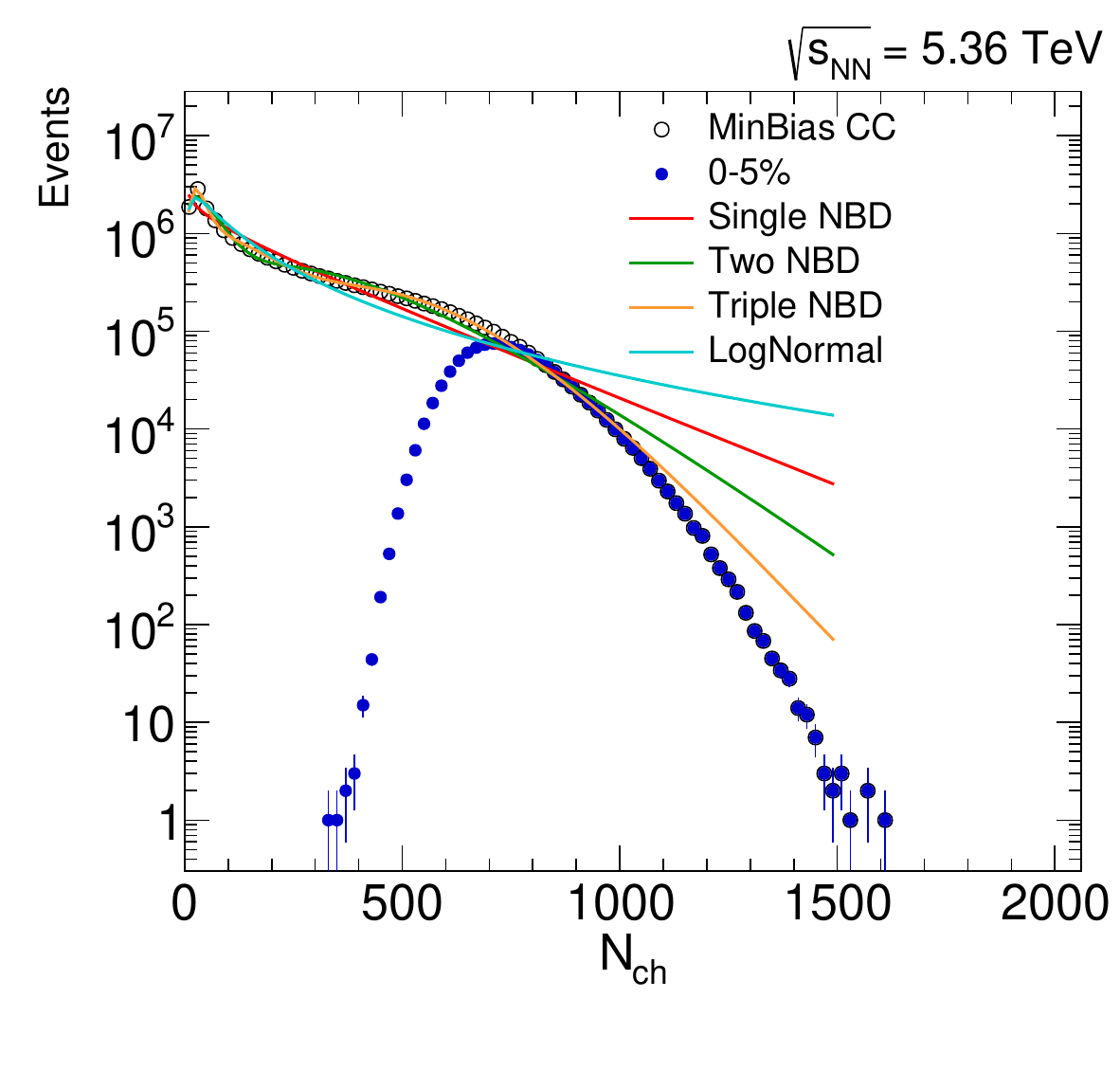}
\includegraphics[width=0.24\linewidth]{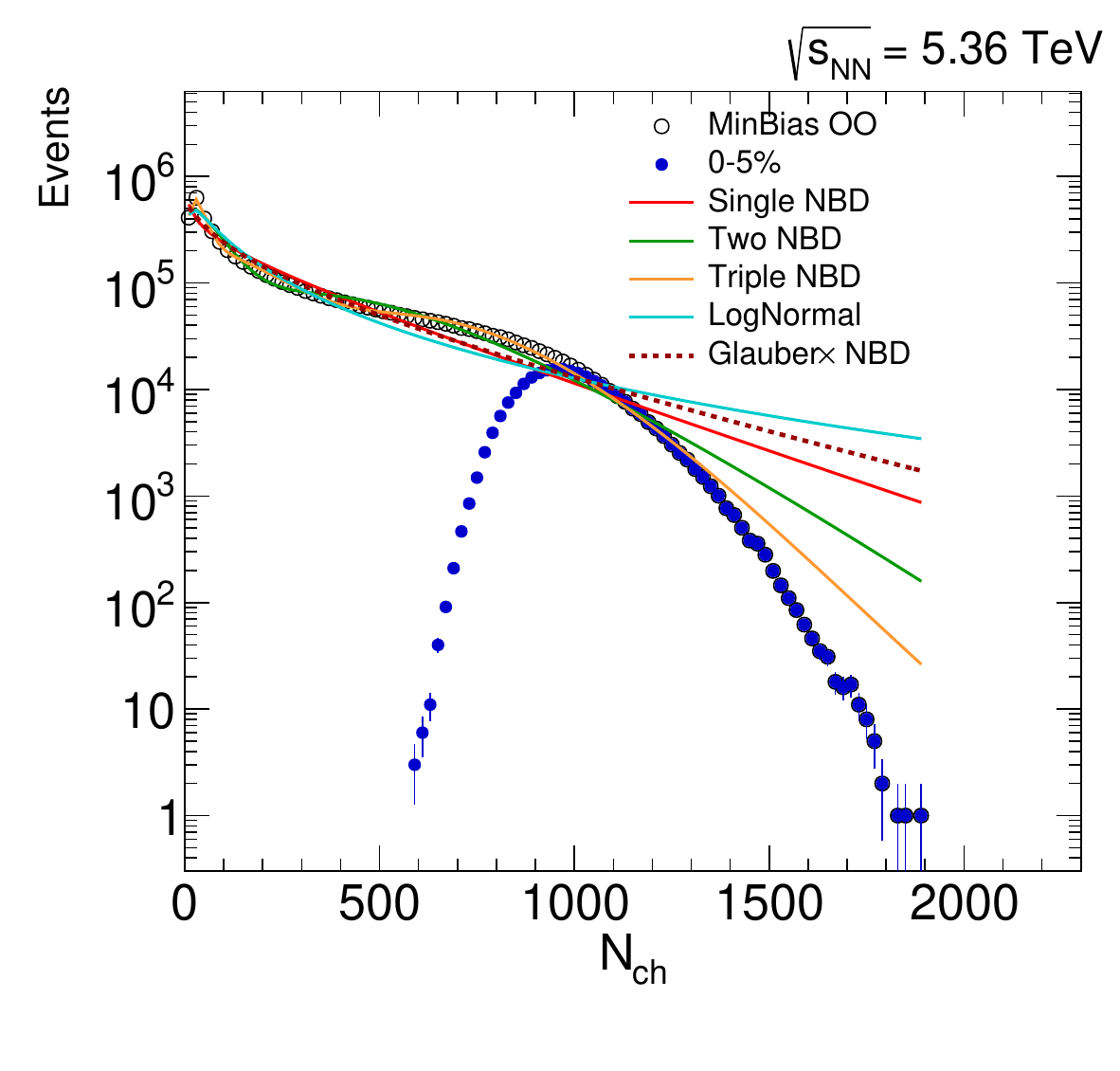}
\includegraphics[width=0.24\linewidth]{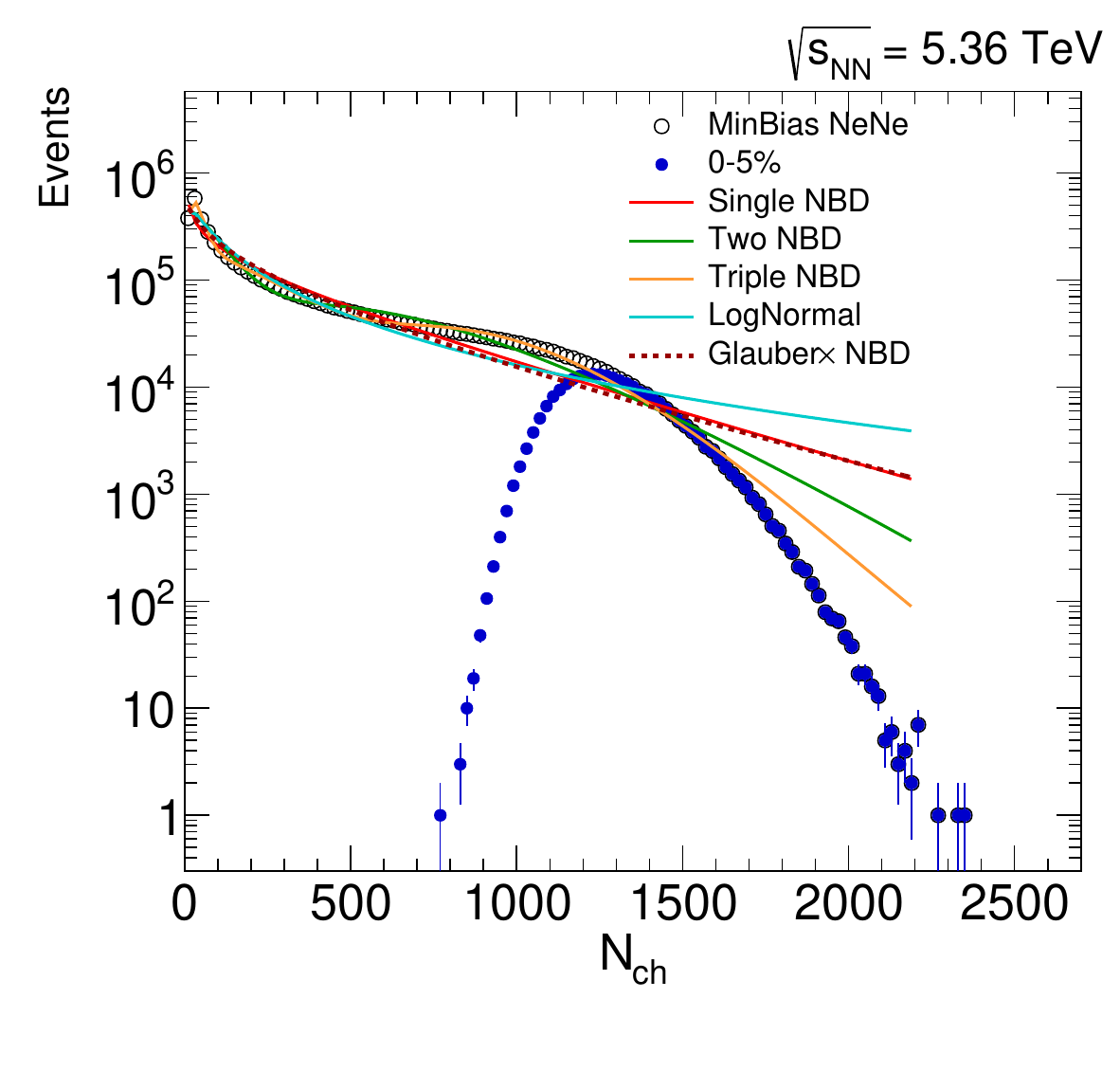}
\includegraphics[width=0.24\linewidth]{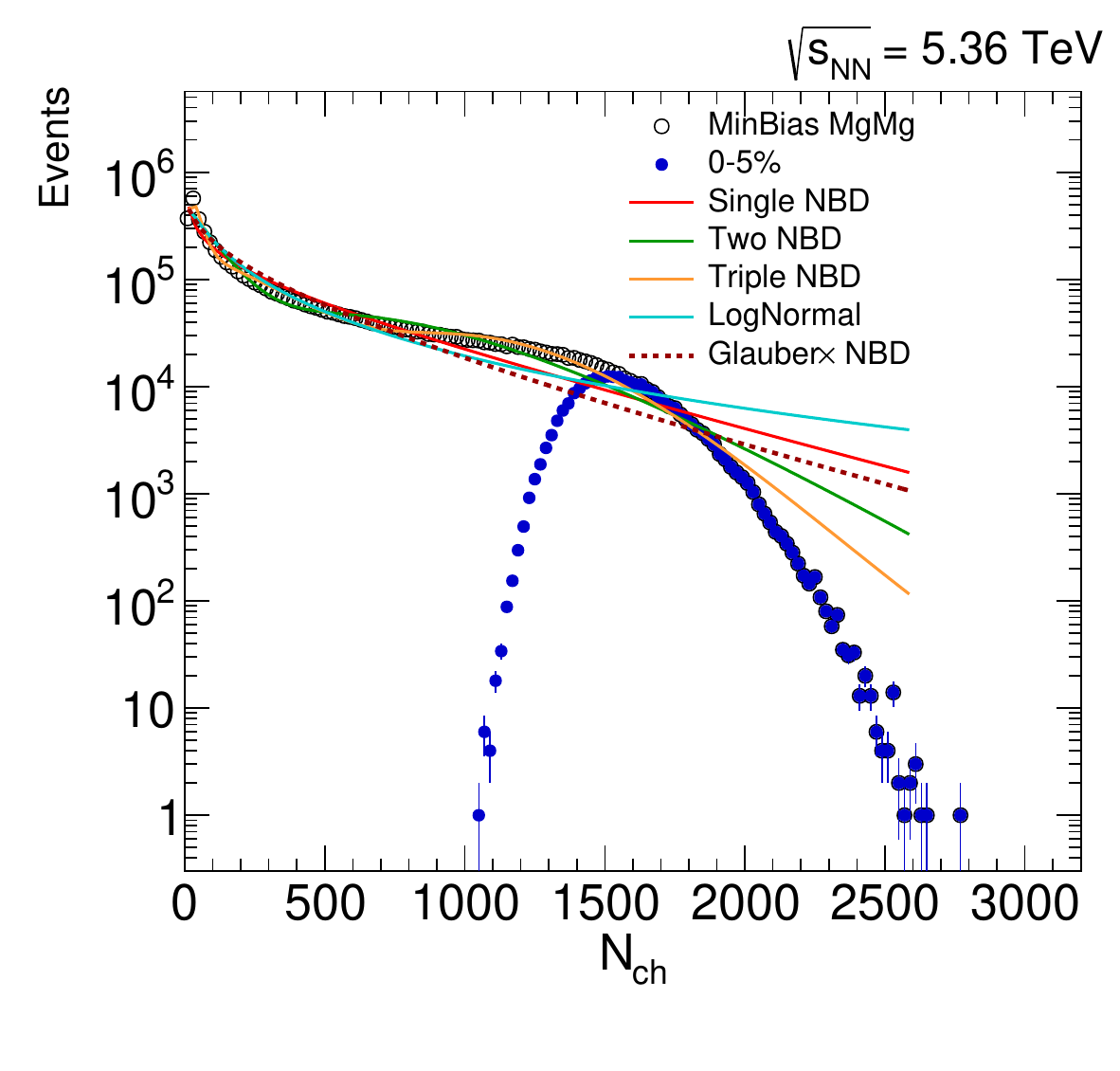}
\includegraphics[width=0.24\linewidth]{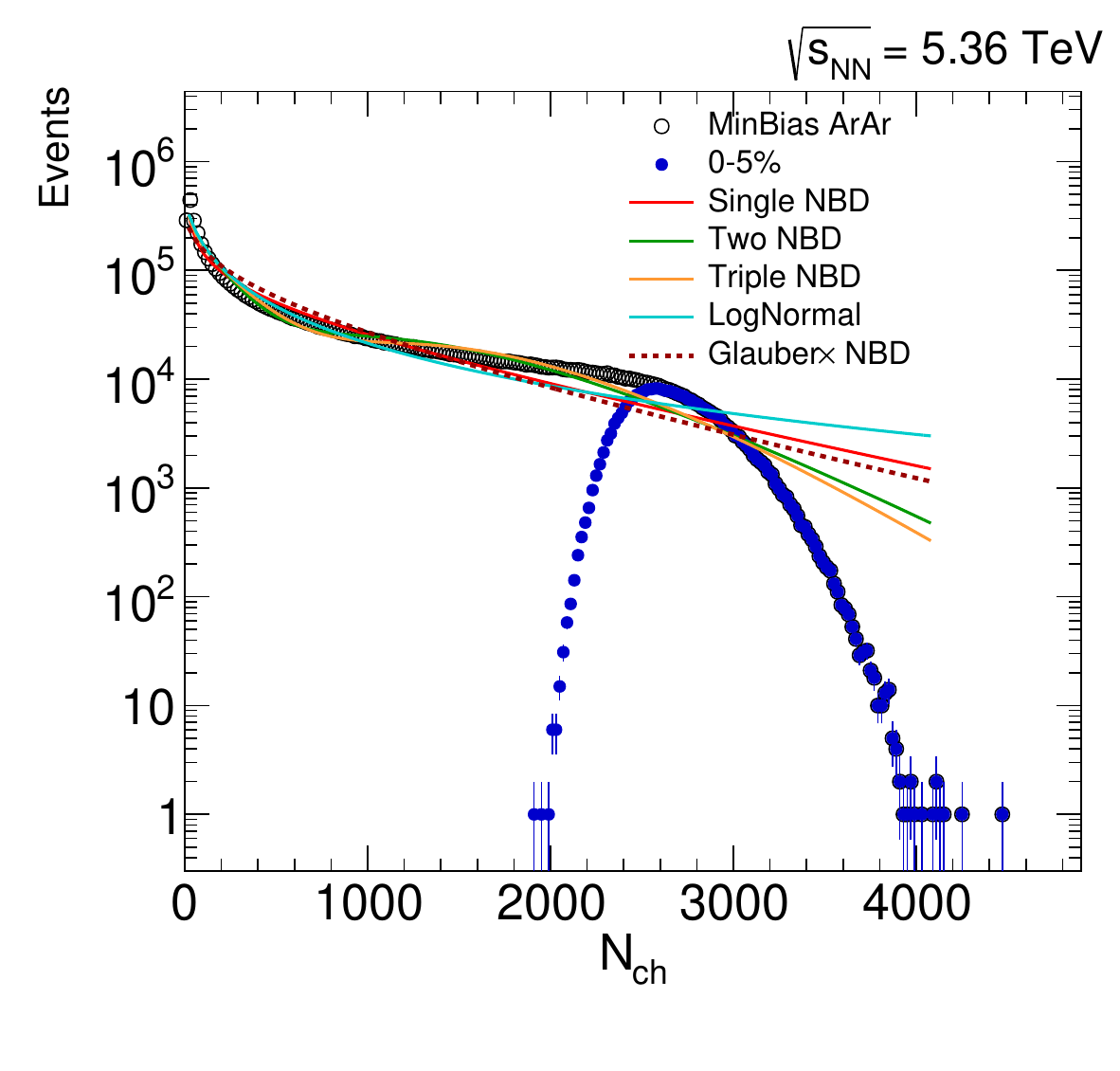}
\includegraphics[width=0.24\linewidth]{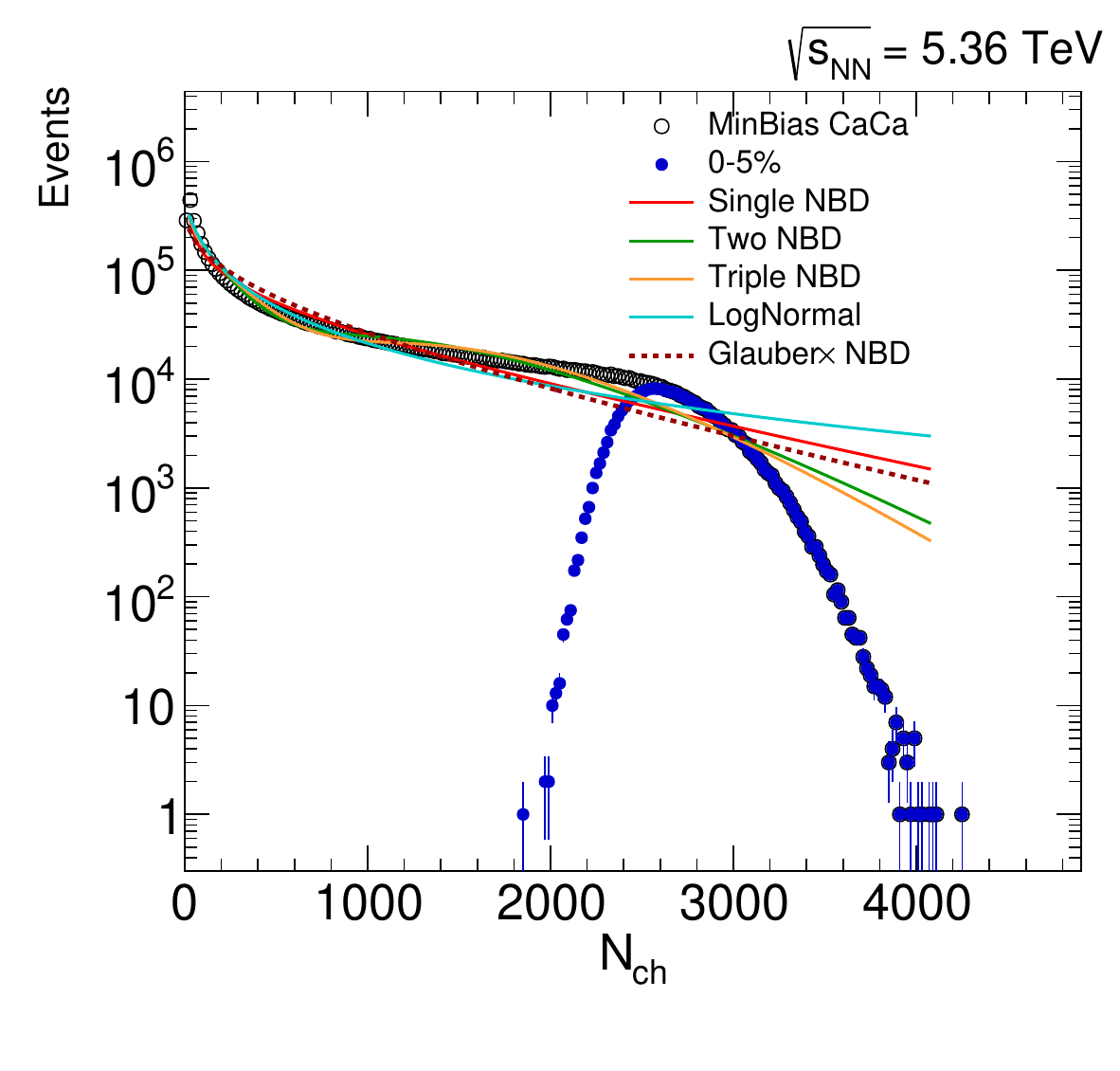}
\includegraphics[width=0.24\linewidth]{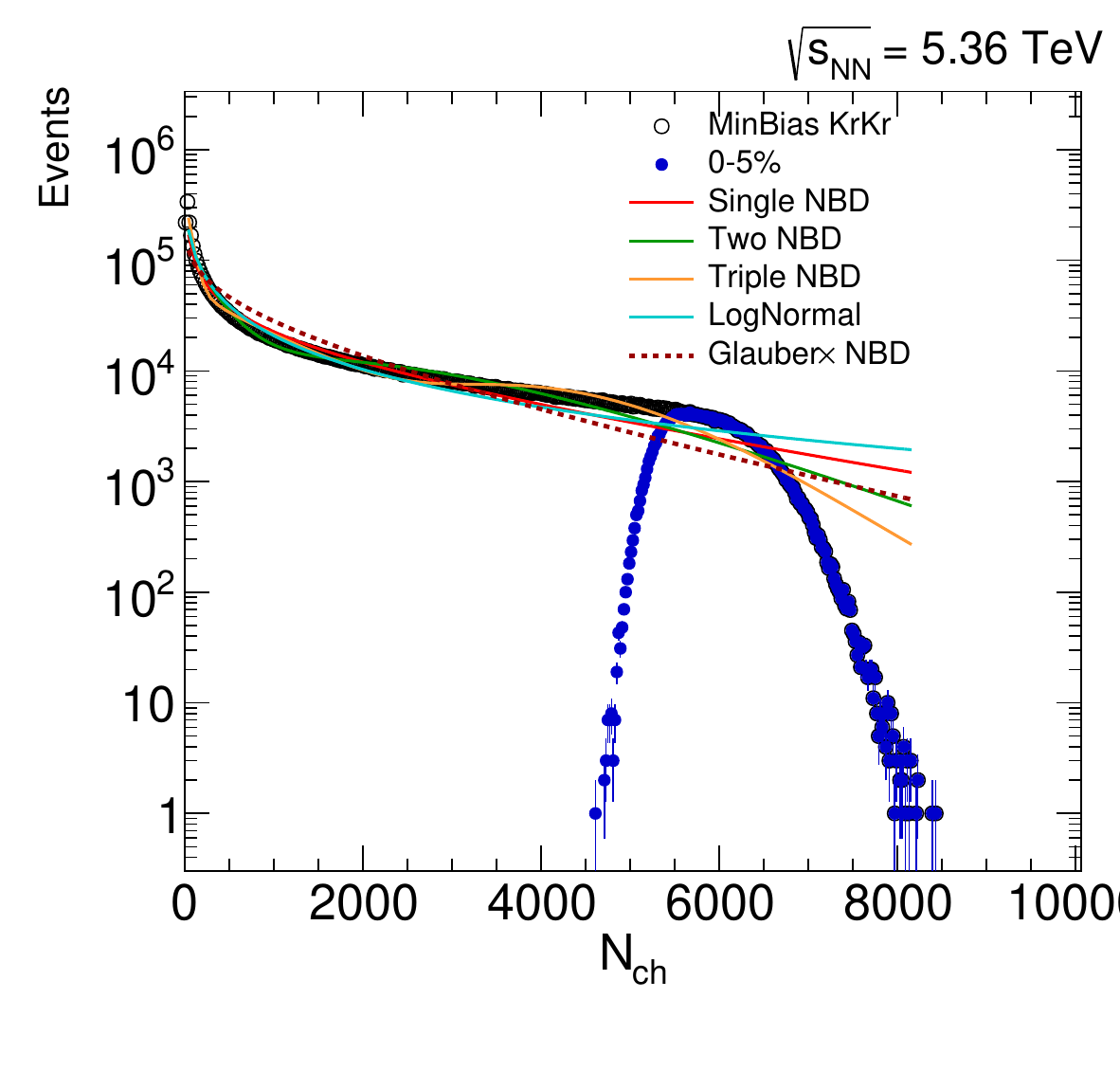}
\includegraphics[width=0.24\linewidth]{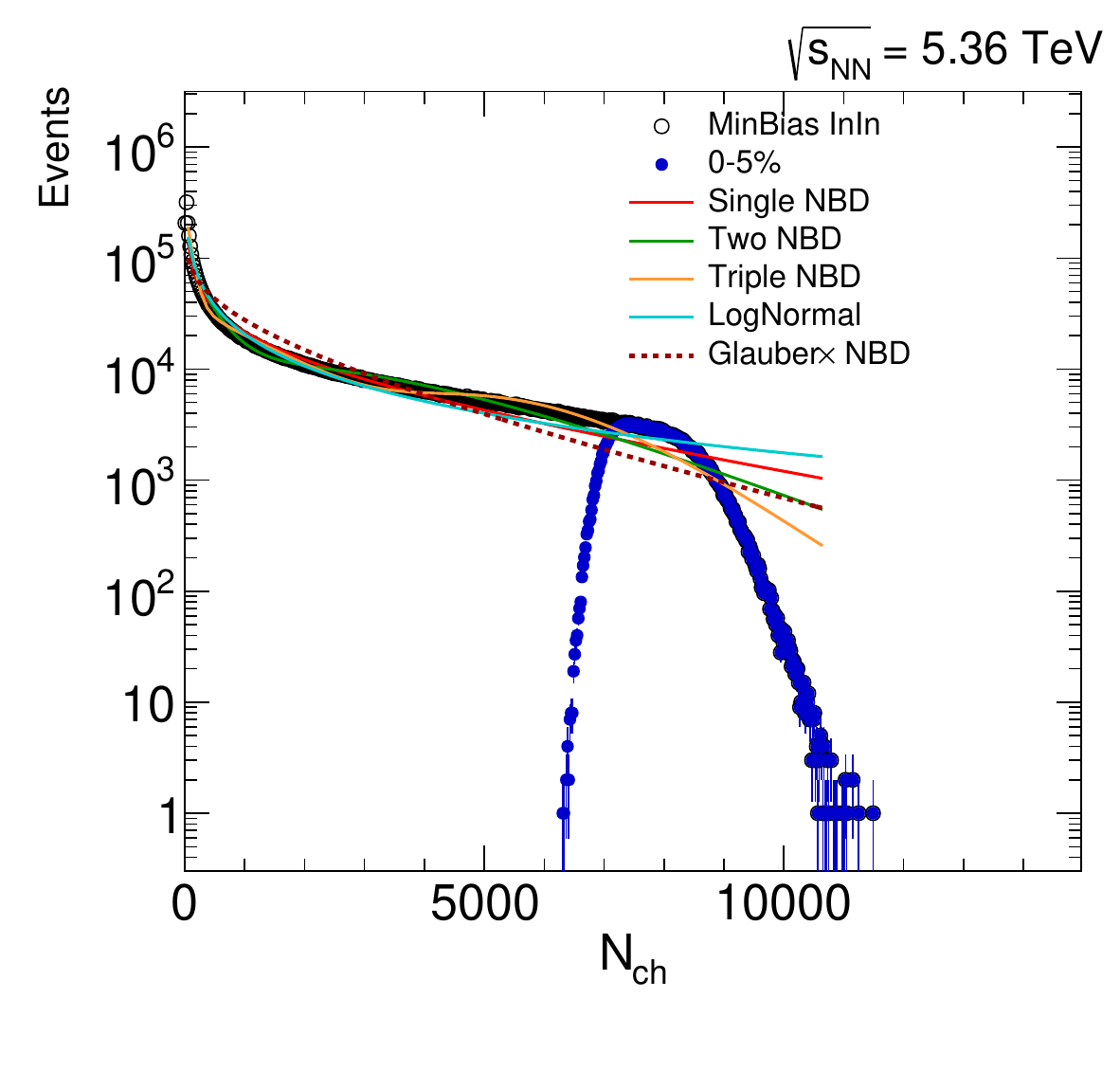}
\includegraphics[width=0.24\linewidth]{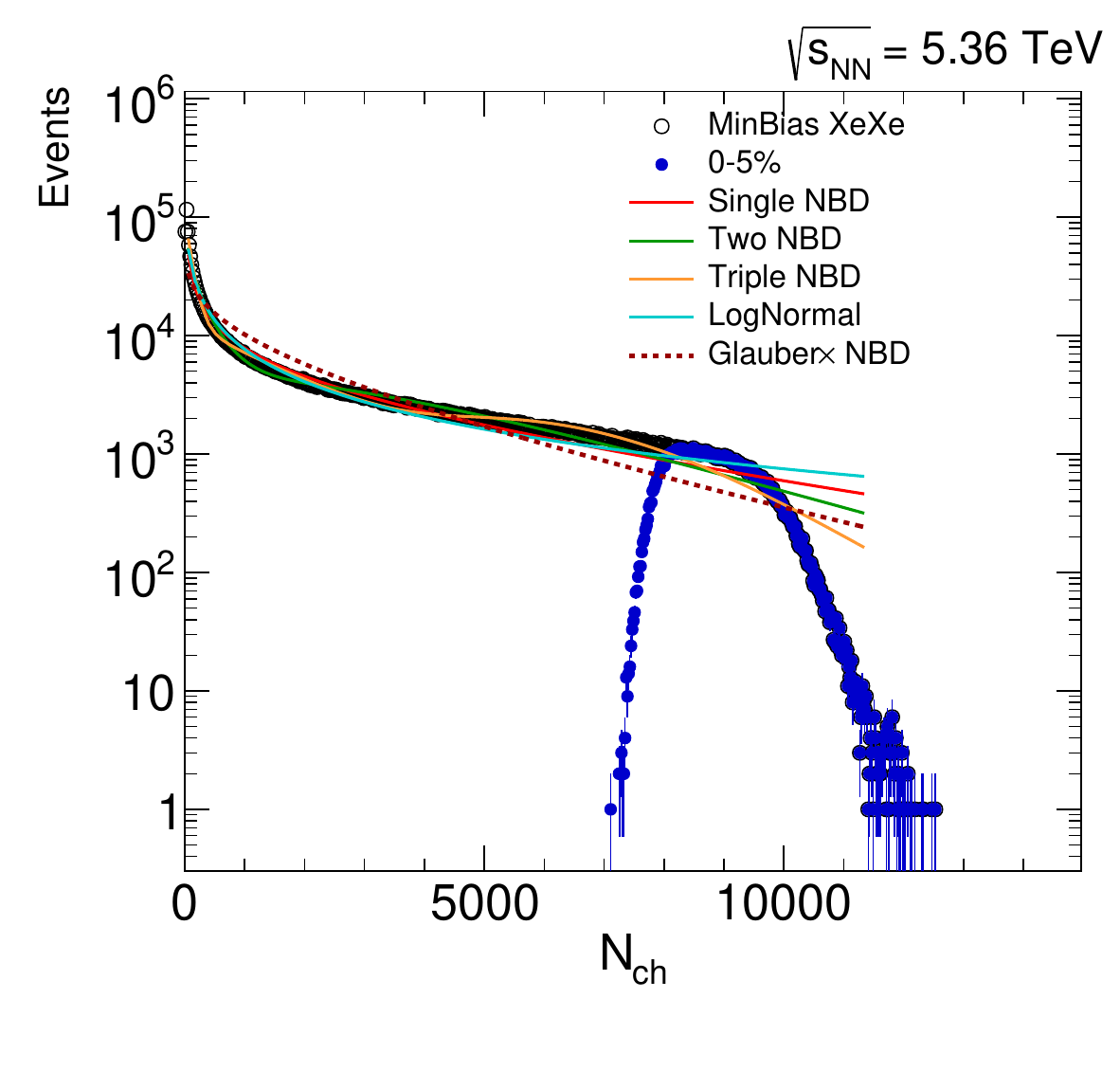}
\caption{Charged particle multiplicity distributions for the collision systems HeHe, LiLi, BeBe, CC, OO, NeNe, MgMg, ArAr, CaCa, KrKr, InIn and XeXe. The curves represent fits using the single-, double-, and triple-NBD (Eqs.~\ref{1nbd}--\ref{3nbd}), log-normal (Eq.~\ref{lnormal}) and distributions.}
\label{fig:multiplicity_all_systems}
\end{figure}

Figure~\ref{fig:multiplicity_all_systems} shows the charged particle multiplicity distributions for all collision systems studied. In the lightest systems (HeHe, LiLi, BeBe), the distributions closely resemble those observed in $pp$ collisions, where multiplicity distributions are well described by negative binomial parameterizations~\cite{ALICE:2010kxc}. This behavior is consistent with the smaller number of particle producing sources and the comparatively larger relative contribution of event by event multiplicity fluctuations. As the nuclear mass number increases, the distributions broaden, develop a more pronounced shoulder structure, and shift toward higher mean multiplicities. These features are consistent with an increasing contribution from collision geometry fluctuations and a growing number of particle producing sources~\cite{PHOBOS:2011wy,PHENIX:2008zxe}. The present analysis cannot separate geometry fluctuations from an increase in the number of particle producing sources. The result is therefore reported as a system size trend rather than as a direct measurement of geometry fluctuations. In the heaviest systems studied here (KrKr, InIn, and XeXe), the multiplicity distributions develop shapes characteristic of larger nuclear collisions. The relative width of the distributions decreases, but the absolute contribution of the collision geometry becomes dominant over the intrinsic particle production fluctuations.

The ArAr and CaCa multiplicity distributions are found to be consistent within the present statistical precision. This similarity is expected because $^{40}$Ar and $^{40}$Ca are isobars with the same mass number, $A=40$, and consequently have similar overall system sizes and comparable average numbers of participating nucleons. The present AMPT calculation employs a spherical Woods Saxon nuclear density and isospin independent cross sections, so differences arising from the distinct proton numbers, neutron to proton ratios, or small quadrupole deformations of these nuclei are not generated. Coulomb effects in the initial geometry, electromagnetic dissociation in peripheral collisions, and charge dependent final state interactions therefore lie outside the model. Within the framework adopted here, the similarity of the ArAr and CaCa results is a direct consequence of their identical mass number and the absence of isospin or Coulomb physics in the generator.

Multiplicity distributions in high energy hadronic and nuclear collisions have traditionally been described using negative binomial distributions (NBDs), while Gamma distributions provide a closely related continuous description of multiplicity fluctuations~\cite{ALICE:2010kxc,Sharma:2018utk}. In addition, log normal parameterizations have been used in studies of multiplicity distributions in high energy collisions. The functional forms are given in Eqs.~(\ref{1nbd})--(\ref{lnormal}). In the present analysis, single-, double-, triple- component negative binomial distributions, together with log normal parameterizations, are used to characterize the measured multiplicity distributions for small systems. As shown in Fig.~\ref{fig:multiplicity_all_systems}, these parameterizations describe the lightest collision systems (HeHe, LiLi, and BeBe) reasonably well up to small multiplicities, consistent with their $pp$-like multiplicity behavior. None of the considered parameterizations provides a satisfactory description of the heavier systems over the full multiplicity range. A Monte Carlo Glauber calculation convoluted with a negative binomial distribution is therefore employed for KrKr, InIn, and XeXe. This form accounts for the distribution of the number of participating nucleons and therefore reproduces the high multiplicity tails of the heavier systems. For the intermediate systems the two approaches yield comparable results, and the simpler parameterization is retained for clarity. The single-NBD is given by
\begin{equation}
P(n;\langle n\rangle,k)=
\frac{\Gamma(n+k)}
{\Gamma(k)\Gamma(n+1)}
\left(\frac{\langle n\rangle}{k}\right)^n
\left(1+\frac{\langle n\rangle}{k}\right)^{-(n+k)}.
\label{1nbd}
\end{equation}
The double-NBD function is defined as
\begin{equation}
P_{\rm 2NBD}(n)=
\alpha P_1(n)
+(1-\alpha)P_2(n),
\label{2nbd}
\end{equation}
while the triple-NBD function is given by
\begin{equation}
P_{\rm 3NBD}(n)=
\alpha_1 P_1(n)
+\alpha_2 P_2(n)
+\left(1-\alpha_1-\alpha_2\right)P_3(n).
\label{3nbd}
\end{equation}
where each $P_i(n)$ is a single negative binomial distribution of the form given in Eq.~(4.1), with its own mean and shape parameters. 
The Gamma distribution is expressed as
\begin{equation}
f(n;\alpha,\beta)=
\frac{n^{\alpha-1}e^{-n/\beta}}
{\Gamma(\alpha)\beta^{\alpha}},
\label{eqGamma}
\end{equation}
where $\alpha$ and $\beta$ are the shape and scale parameters, respectively. The log-normal distribution is given by
\begin{equation}
f(n;\mu,\sigma)=
\frac{1}{n\sigma\sqrt{2\pi}}
\exp\left[
-\frac{(\ln n-\mu)^2}
{2\sigma^2}
\right].
\label{lnormal}
\end{equation}

To incorporate the geometric fluctuations explicitly, the multiplicity distributions are also compared to a Monte Carlo implementation of the optical Glauber model~\cite{Miller:2007ri,PHOBOS:2007vdf,Loizides:2014vua}. Each nucleus is represented by $A$ nucleons whose positions are sampled from a Woods--Saxon density
\begin{equation}
  \rho(r)=\frac{\rho_0}{1+\exp[(r-R)/a]},
\end{equation}
with the radius $R$ and diffuseness $a$ taken from standard parametrizations (specific values for He, Li, Be, C, O, Ne, Mg, Ar, Ca, Kr, In, and Xe are used). The overall normalization $\rho_0$ is fixed so that $\int\rho\,dV=A$. The two nuclei are separated by an impact parameter $b$ drawn from the geometric distribution $dN/db\propto b$ up to $b_{\rm max}=R_A+R_B+8$~fm. A nucleon nucleon collision is declared when the transverse distance between a pair of nucleons satisfies $d^2<\sigma_{NN}/\pi$, where $\sigma_{NN}=68.5$~mb at $\sqrt{s_{NN}}=5.36$~TeV~\cite{Loizides:2017ack}. A minimum distance cut $d_{\rm min}=0.4$~fm (0.2~fm for $A\le12$) is imposed, and only inelastic events ($N_{\rm coll}\ge1$) are retained.

\begin{figure}[htbp]
\centering
\includegraphics[width=0.4\linewidth]{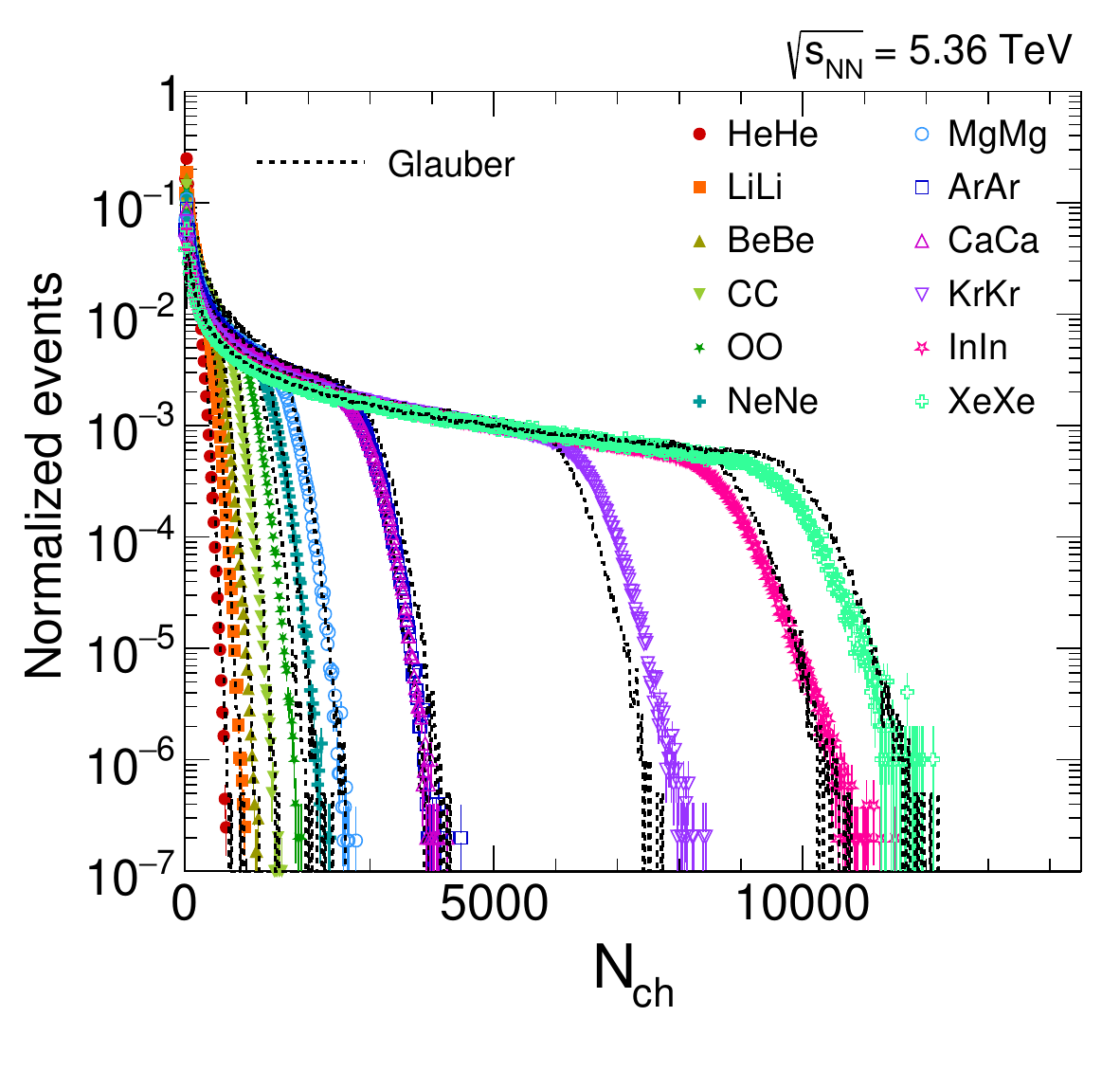}
\includegraphics[width=0.4\linewidth]{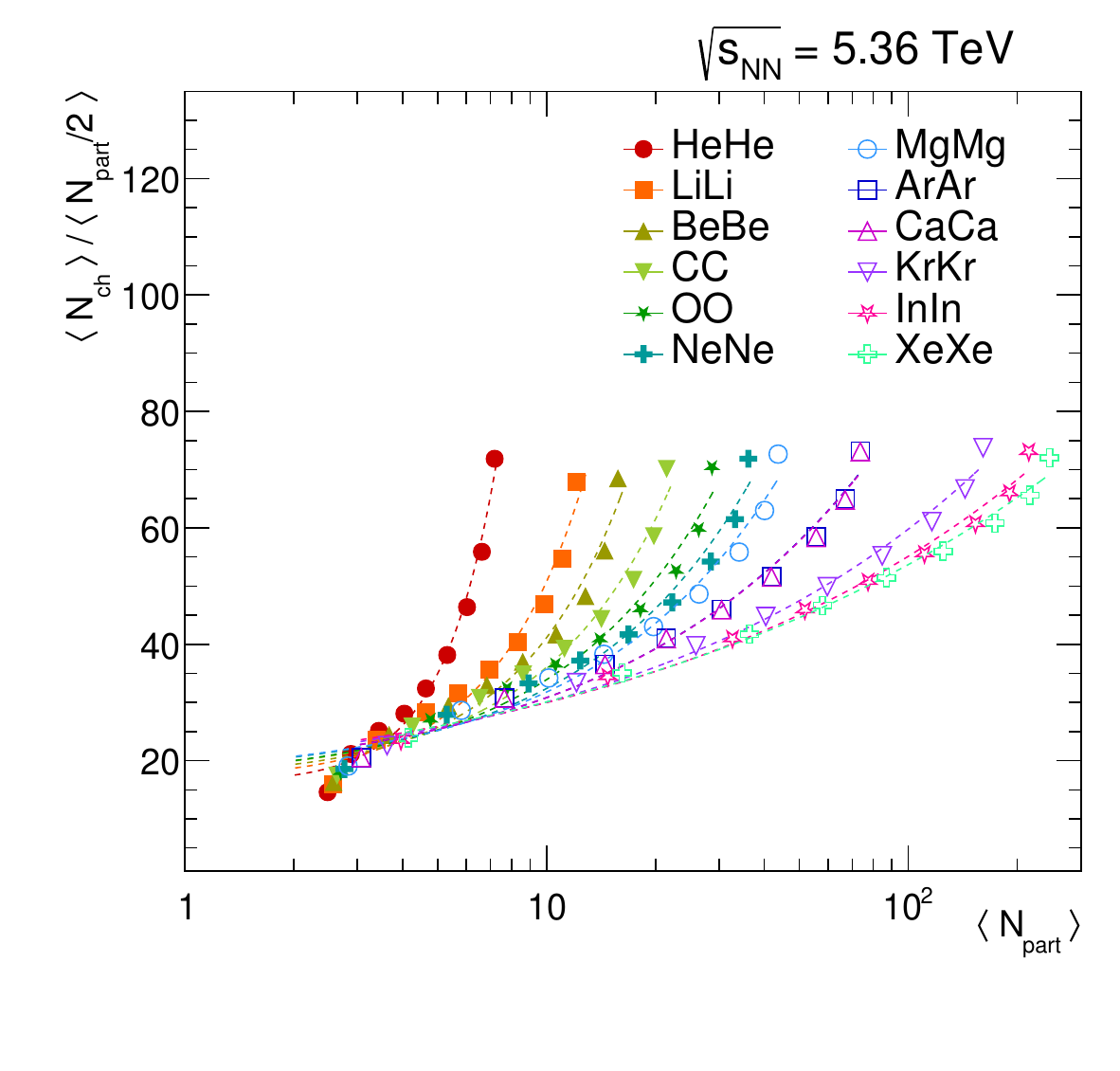}
\caption{Charged particle multiplicity distributions for the collision systems HeHe, LiLi, BeBe, CC, OO, NeNe, MgMg, ArAr, CaCa, KrKr, InIn and XeXe at $\sqrt{s_{NN}}=5.36$~TeV. The symbols show the AMPT string melting distributions (unit normalized, $|\eta|<3$). The black dashed lines show the Monte Carlo Glauber+NBD calculation with the per system $\mu$ values described in the text. The right panel shows the ratio $\langle N_{\mathrm{ch}}\rangle/\langle N_{\mathrm{part}}/2\rangle$ as a function of $\langle N_{\mathrm{part}}\rangle$ for the same systems. The dashed curves are fits of the form $A+B\langle N_{\mathrm{part}}\rangle^{\alpha}$.}
\label{fig:multiplicity_all_systems_GNBD}
\end{figure}

The number of participants $N_{\rm part}$ and binary collisions $N_{\rm coll}$ are converted into an effective number of independent sources via the two-component ansatz~\cite{Kharzeev:2000ph,PHENIX:2004vdg}
\begin{equation}
  N_{\rm anc}=f\,N_{\rm part}+(1-f)\,N_{\rm coll},
\end{equation}
with the soft fraction $f=0.80$. Charged multiplicity in the acceptance $|\eta|<3$ (no $p_T$ cut) is then sampled from a negative binomial distribution whose mean and shape parameter scale linearly with the number of sources:
\begin{equation}
  \langle N_{\rm ch}\rangle=\mu\,N_{\rm anc},\qquad
  k_{\rm NBD}=k\,N_{\rm anc}.
\end{equation}
The per system values of $\mu$ (He: 34, Li: 33, Be: 35, C: 35, O: 35, Ne: 32, Mg: 32, Ar: 29, Ca: 32, Kr: 27, In: 26, Xe: 25, Pb: 24) and the common shape parameter $k=1.6$ are chosen so that the high multiplicity tail approximately matches the AMPT string melting distributions in the same acceptance. The NBD is realized by the standard Gamma--Poisson compound~\cite{PHOBOS:2007vdf}. The resulting minimum bias $N_{\rm ch}$ distributions are shown as the black dashed lines in Fig.~\ref{fig:multiplicity_all_systems_GNBD}.

\begin{table}[htbp]
\centering
\caption{Power-law fit parameters of $\langle N_{\mathrm{ch}}\rangle/\langle N_{\mathrm{part}}/2\rangle = A + B\,\langle N_{\mathrm{part}}\rangle^{\alpha}$ for the AMPT string melting systems at $\sqrt{s_{NN}}=5.36$~TeV.  Uncertainties are from the fit covariance matrix. The input points have no assigned errors, so the quoted uncertainties are only indicative of the fit precision and should not be interpreted as statistical uncertainties on the data.}
\label{tab:powerlaw_params}
\begin{tabular}{lccc}
\hline
System & $A$ & $B$ & $\alpha$ \\
\hline
HeHe   & $16.15 \pm 3.53$ & $0.19 \pm 0.22$ & $2.87 \pm 0.59$ \\
LiLi   & $16.61 \pm 5.53$ & $0.63 \pm 0.92$ & $1.73 \pm 0.55$ \\
BeBe   & $17.16 \pm 6.23$ & $0.79 \pm 1.23$ & $1.48 \pm 0.54$ \\
CC     & $17.42 \pm 6.25$ & $1.07 \pm 1.48$ & $1.24 \pm 0.42$ \\
OO     & $16.44 \pm 6.97$ & $1.80 \pm 2.21$ & $0.99 \pm 0.33$ \\
NeNe   & $17.20 \pm 6.62$ & $1.79 \pm 2.08$ & $0.93 \pm 0.30$ \\
MgMg   & $16.89 \pm 6.44$ & $2.15 \pm 2.20$ & $0.84 \pm 0.25$ \\
ArAr   & $15.53 \pm 6.42$ & $3.58 \pm 2.80$ & $0.63 \pm 0.16$ \\
CaCa   & $15.55 \pm 6.44$ & $3.57 \pm 2.81$ & $0.63 \pm 0.16$ \\
KrKr   & $13.50 \pm 6.38$ & $5.94 \pm 3.46$ & $0.45 \pm 0.10$ \\
InIn   & $12.74 \pm 7.37$ & $7.01 \pm 4.30$ & $0.39 \pm 0.09$ \\
XeXe   & $10.02 \pm 7.96$ & $9.22 \pm 5.13$ & $0.34 \pm 0.08$ \\
\hline
\end{tabular}
\end{table}

The charged particle pseudorapidity density, $dN_{\mathrm{ch}}/d\eta$, is a fundamental observable characterizing the longitudinal profile of particle production in high energy nuclear collisions. Its magnitude at midrapidity is closely related to the amount of entropy produced in the collision, while its centrality and system size dependence provide information on the number of particle producing sources and the collision geometry~\cite{PHOBOS:2011wy,ALICE:2015gqm,ALICE:2016bip}. Measurements at RHIC and the LHC have established that the midrapidity density increases with the number of participating nucleons, while the full pseudorapidity distribution contains information on particle production over a broad longitudinal phase space and exhibits characteristic fragmentation region behavior~\cite{PHOBOS:2011wy,ALICE:2016bip}. Consequently, comparing $dN_{\mathrm{ch}}/d\eta$ from HeHe to XeXe provides a systematic way to investigate the evolution of particle production from small collision systems, where multiplicity fluctuations are relatively prominent, toward larger nuclear systems in which the collision geometry and the increasing number of particle producing sources play a more significant role.

\begin{figure}[htbp]
\centering
\includegraphics[width=0.24\linewidth]{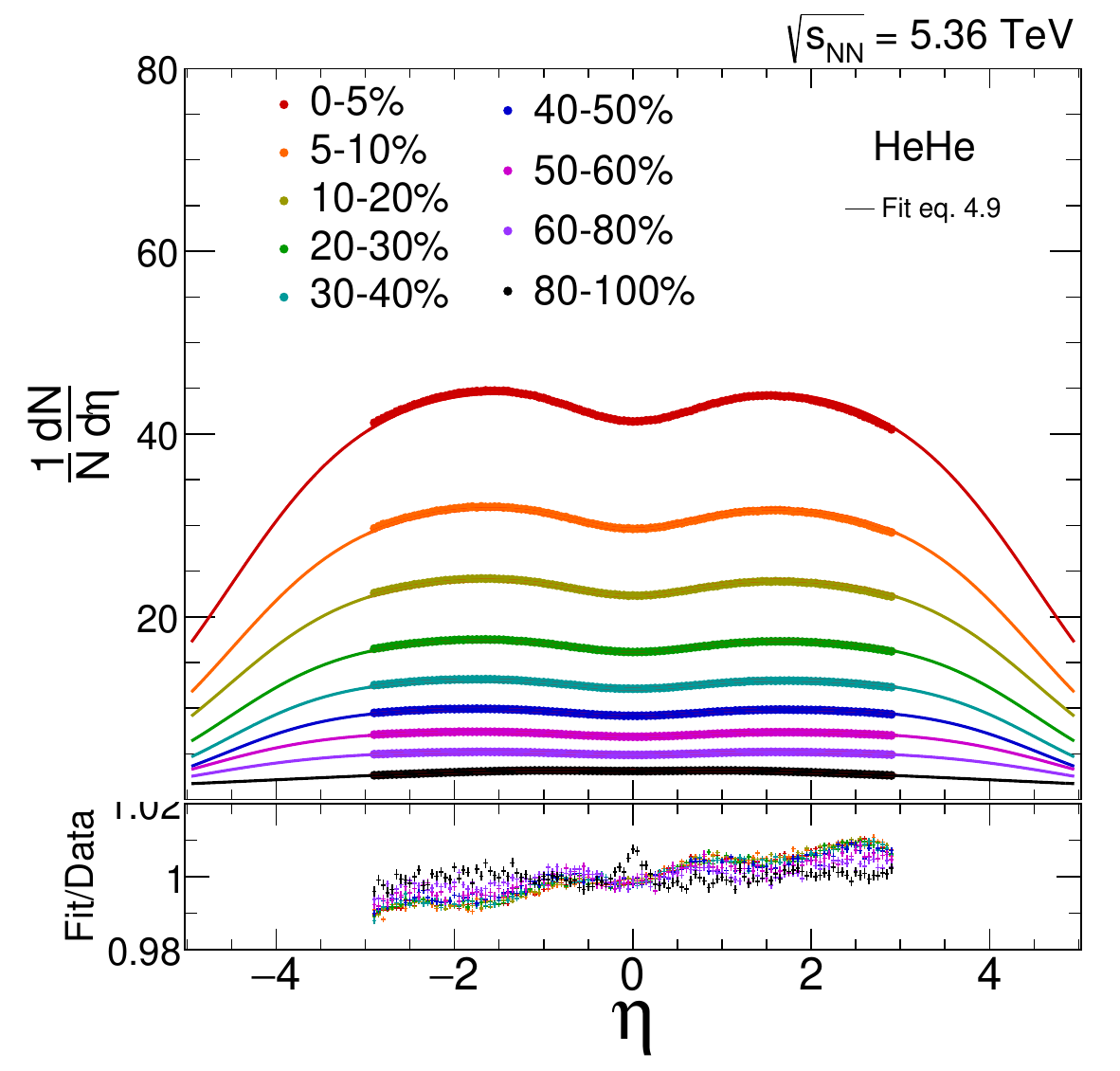}
\includegraphics[width=0.24\linewidth]{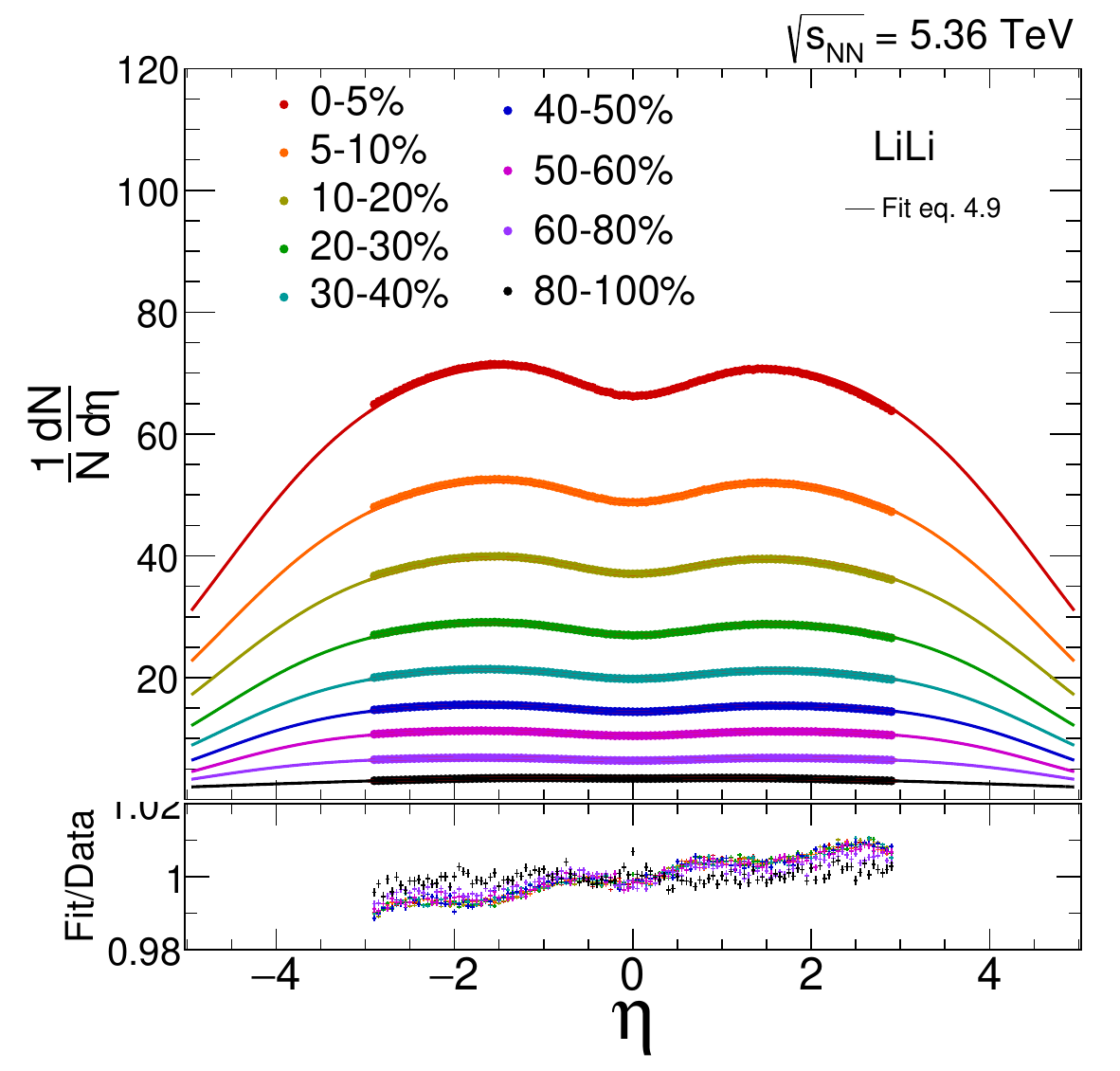}
\includegraphics[width=0.24\linewidth]{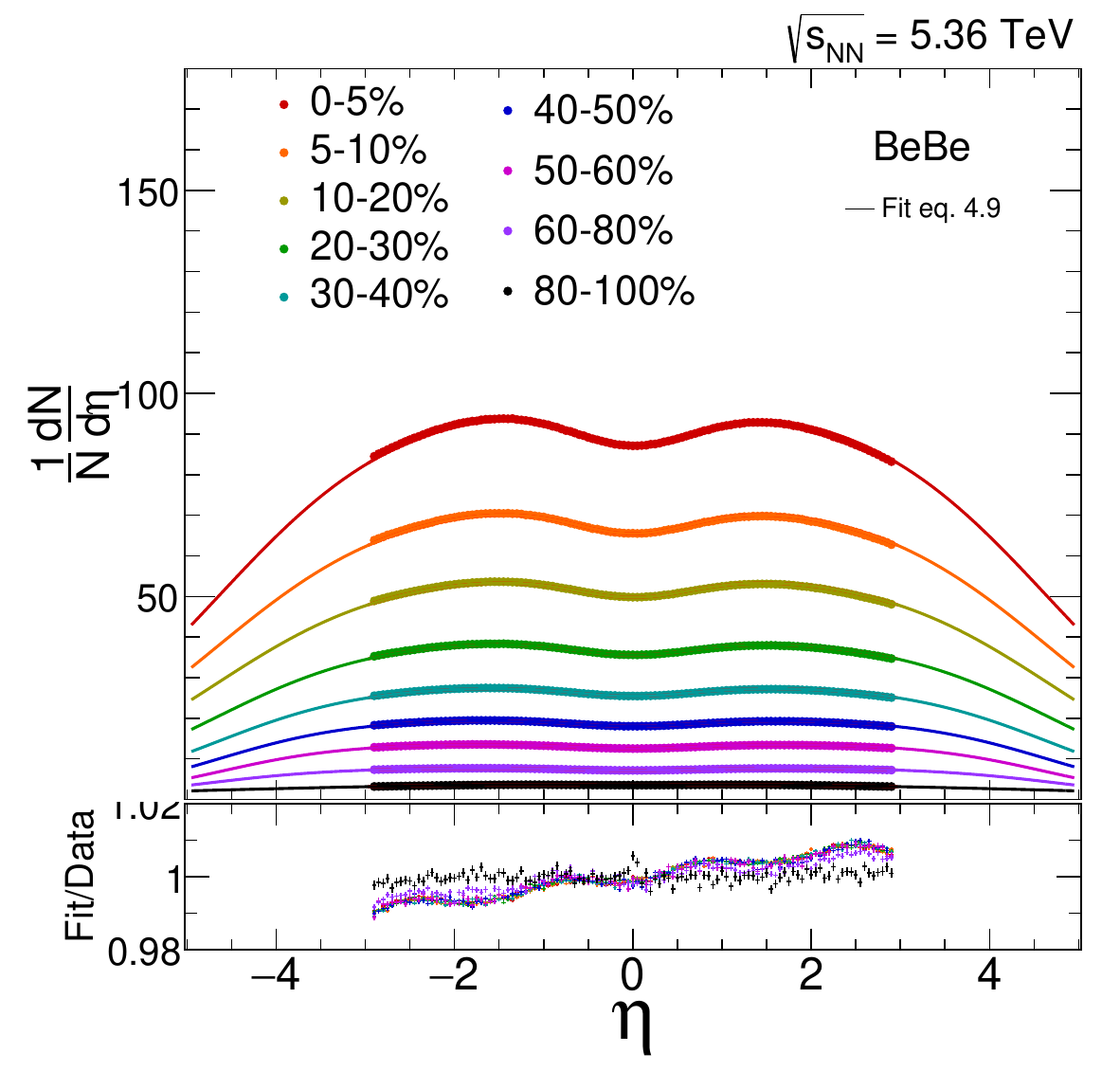}
\includegraphics[width=0.24\linewidth]{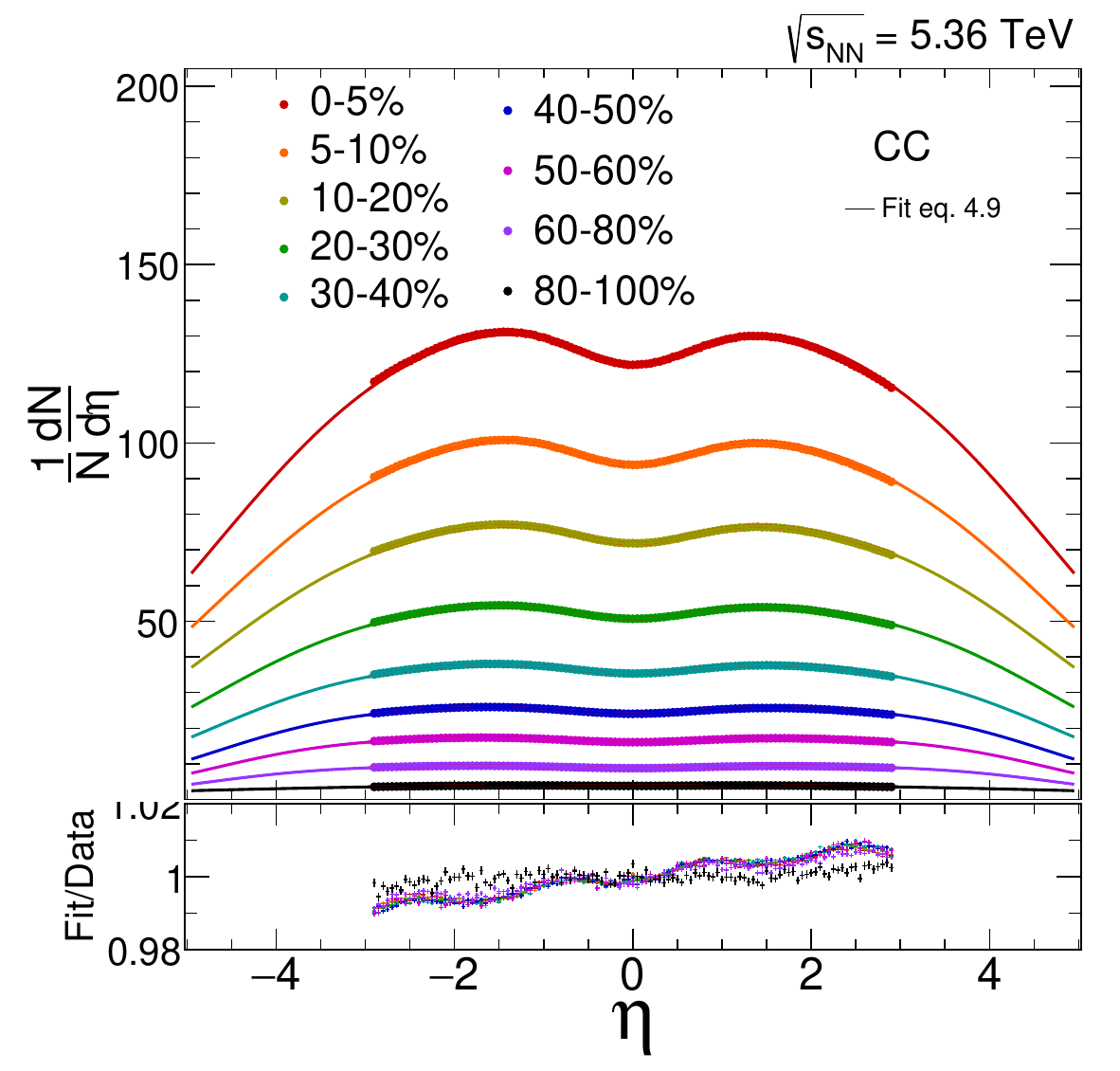}
\includegraphics[width=0.24\linewidth]{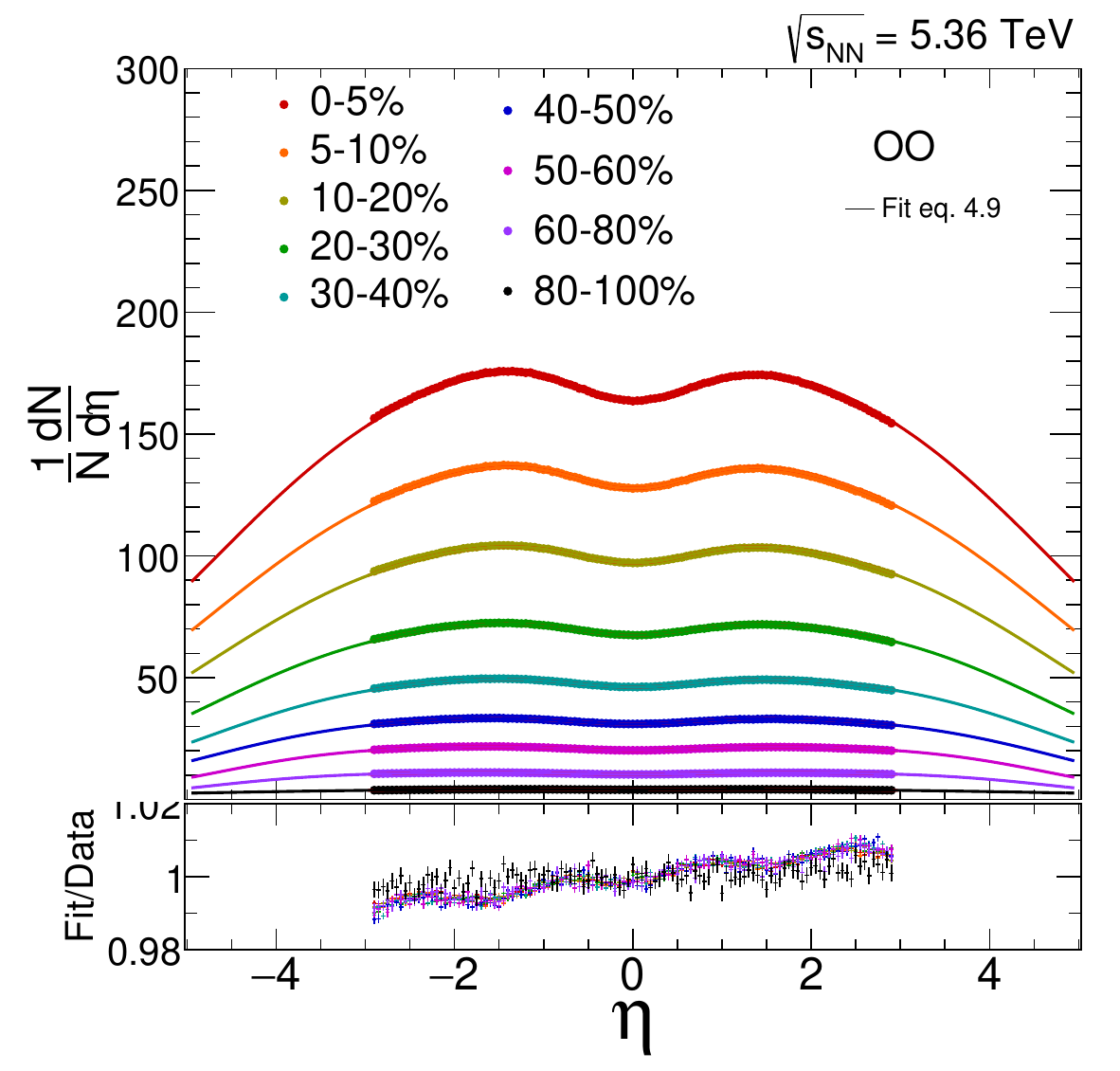}
\includegraphics[width=0.24\linewidth]{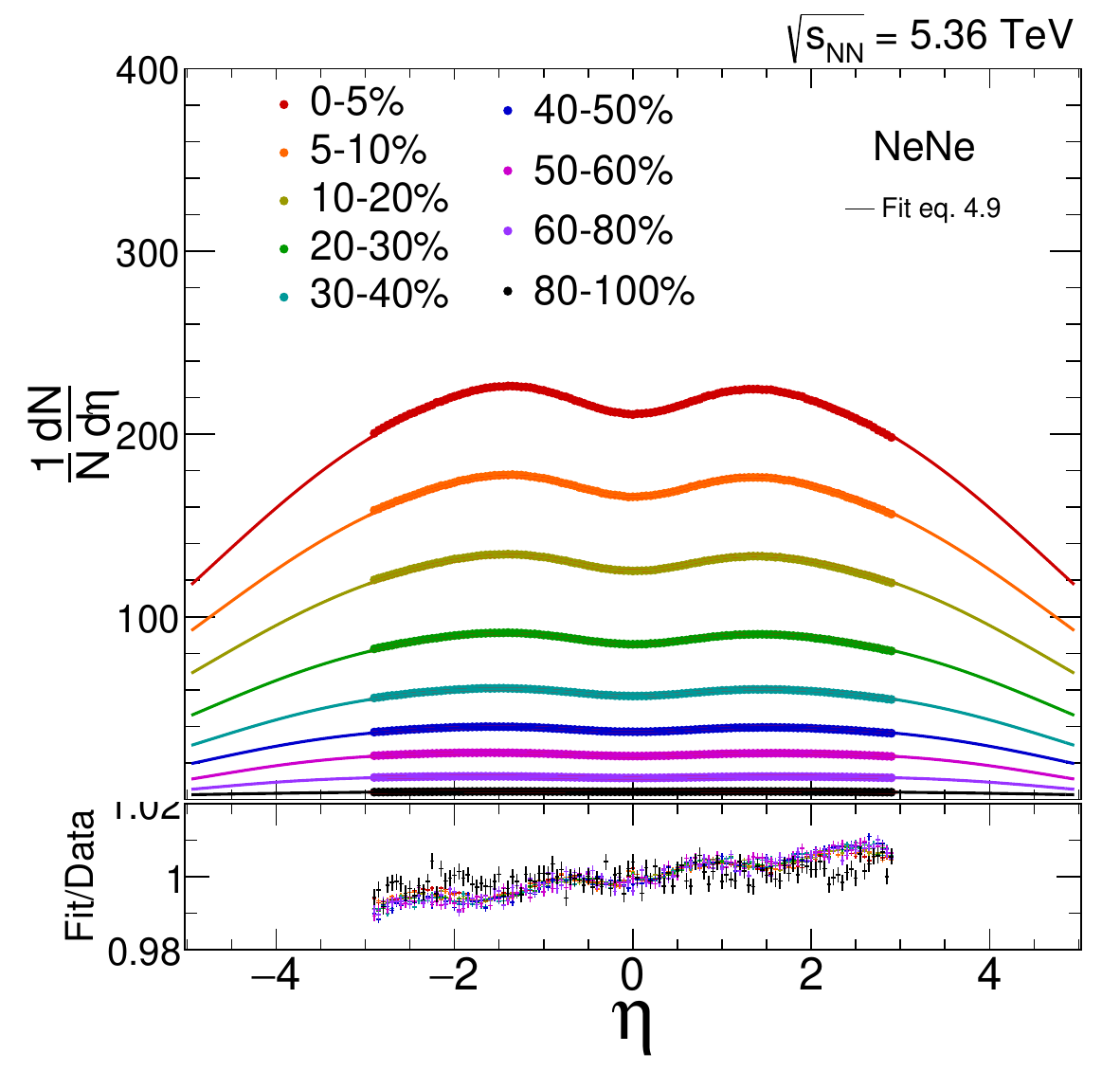}
\includegraphics[width=0.24\linewidth]{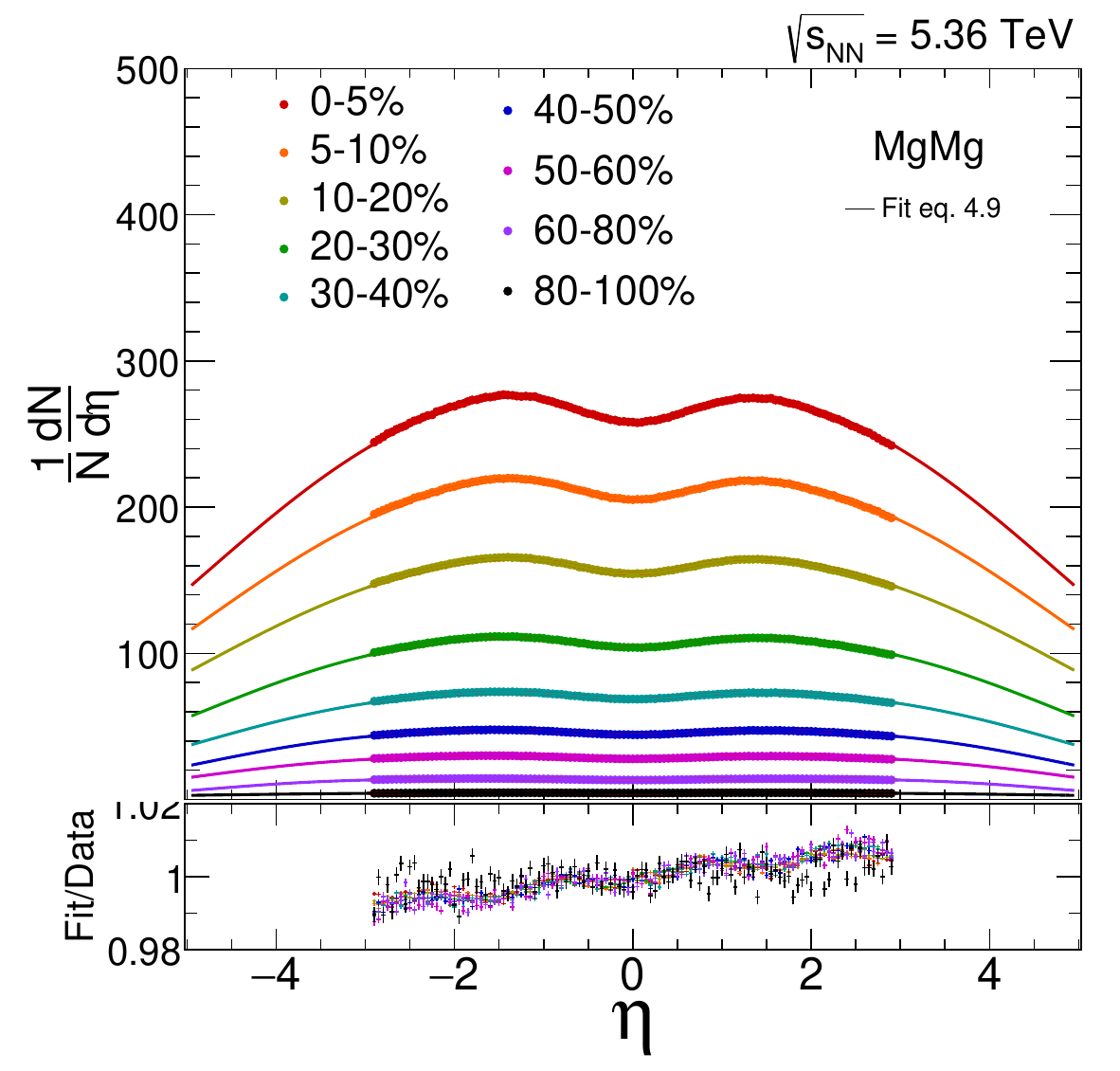}
\includegraphics[width=0.24\linewidth]{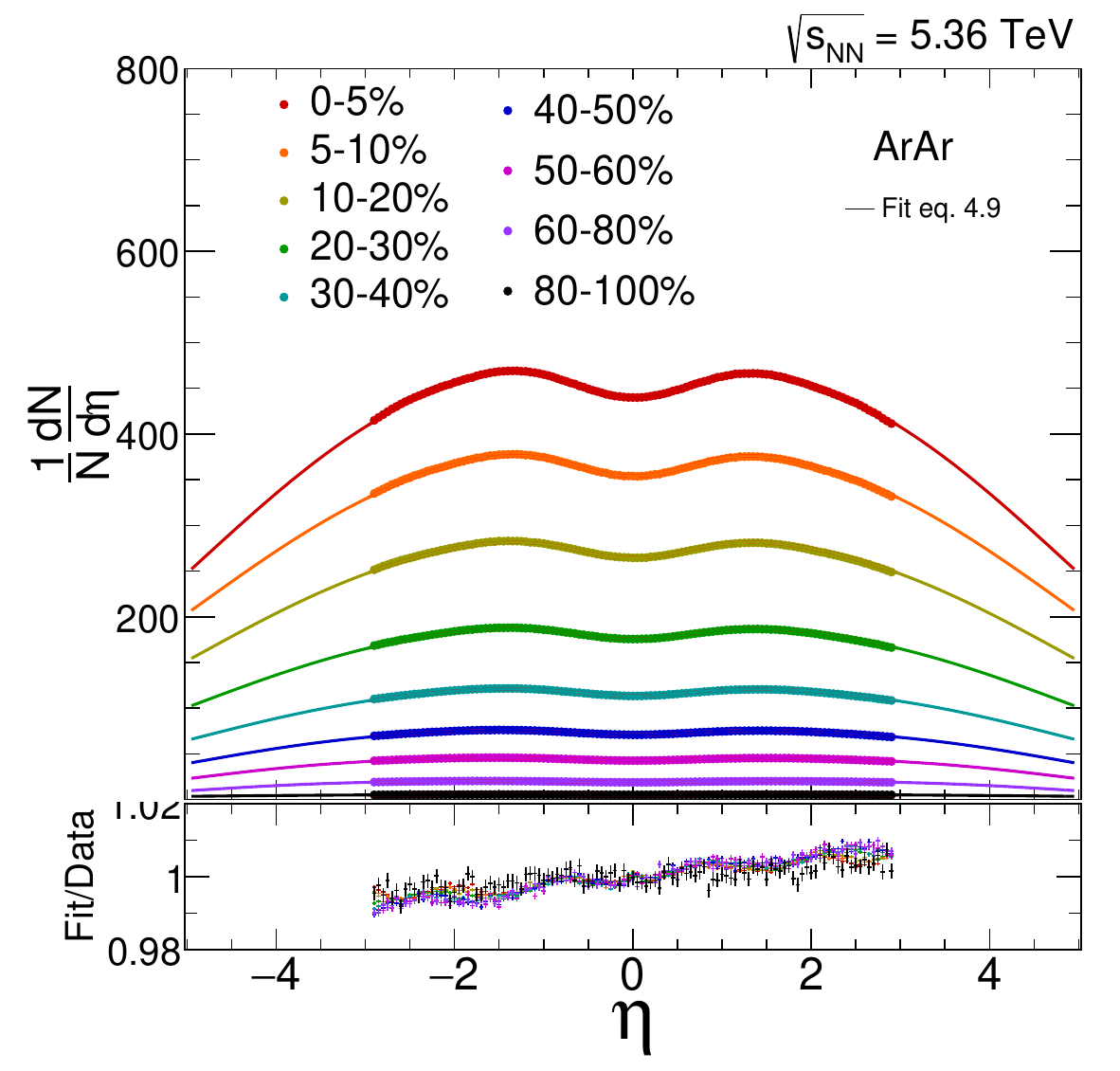}
\includegraphics[width=0.24\linewidth]{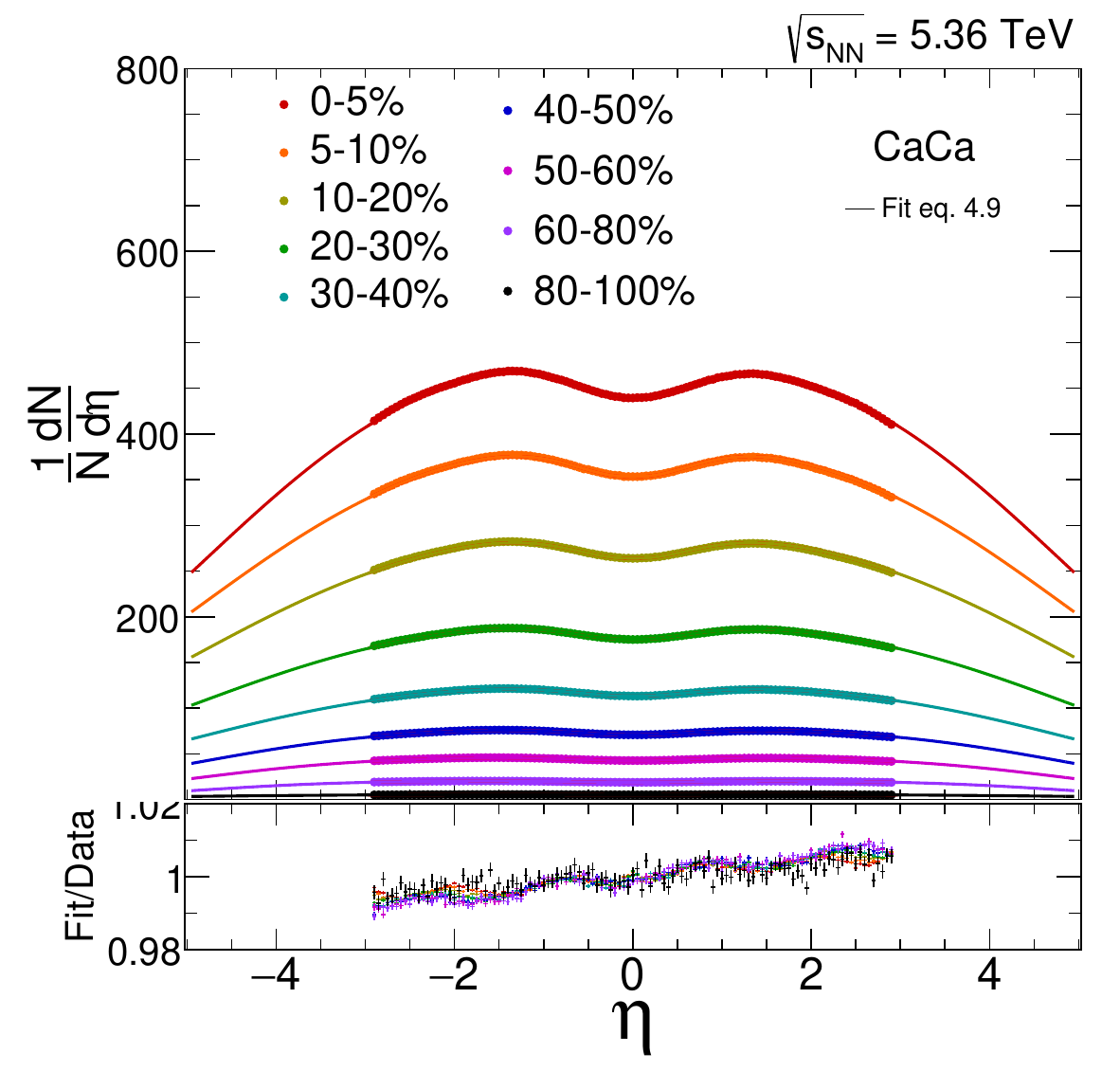}
\includegraphics[width=0.24\linewidth]{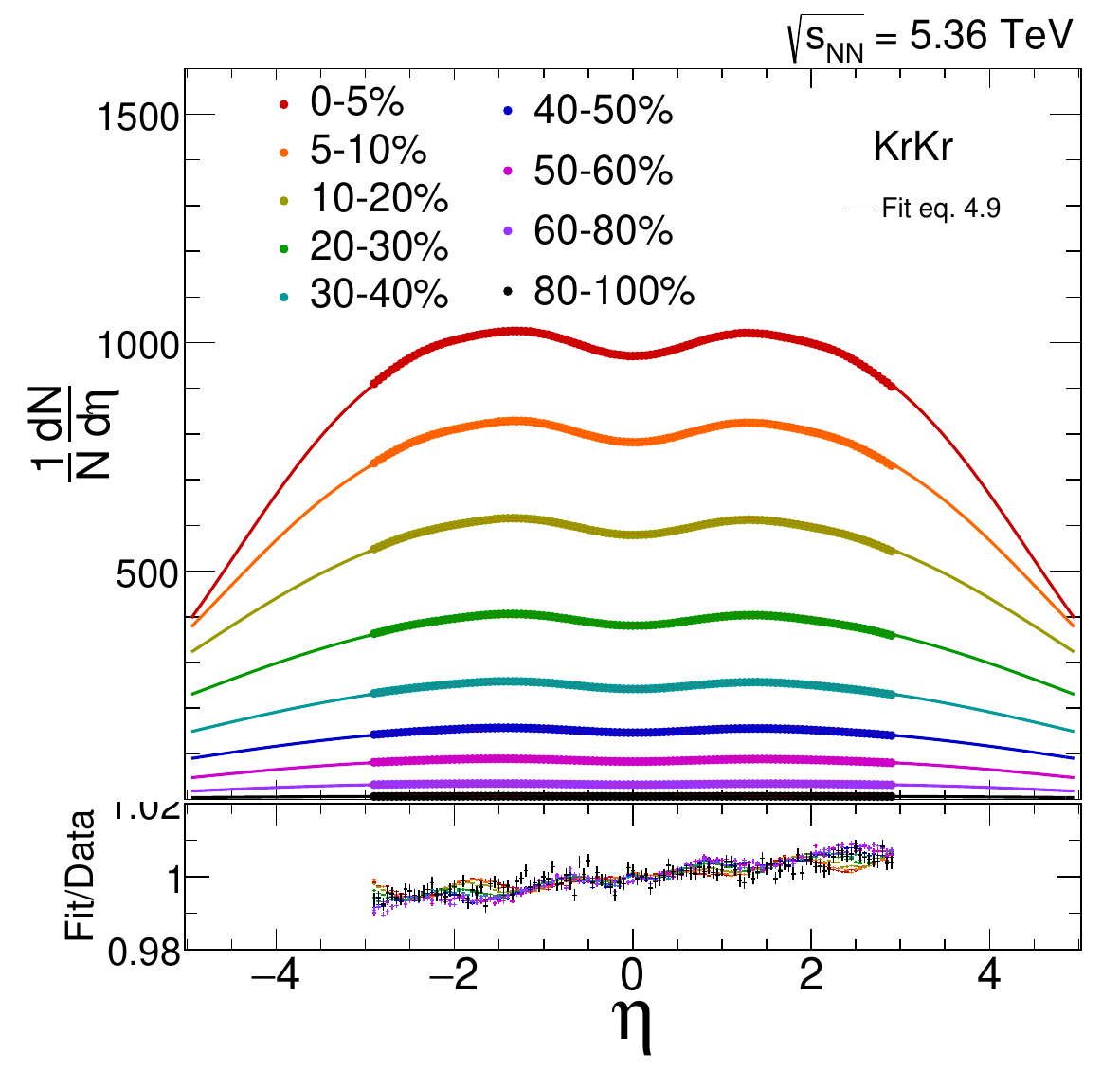}
\includegraphics[width=0.24\linewidth]{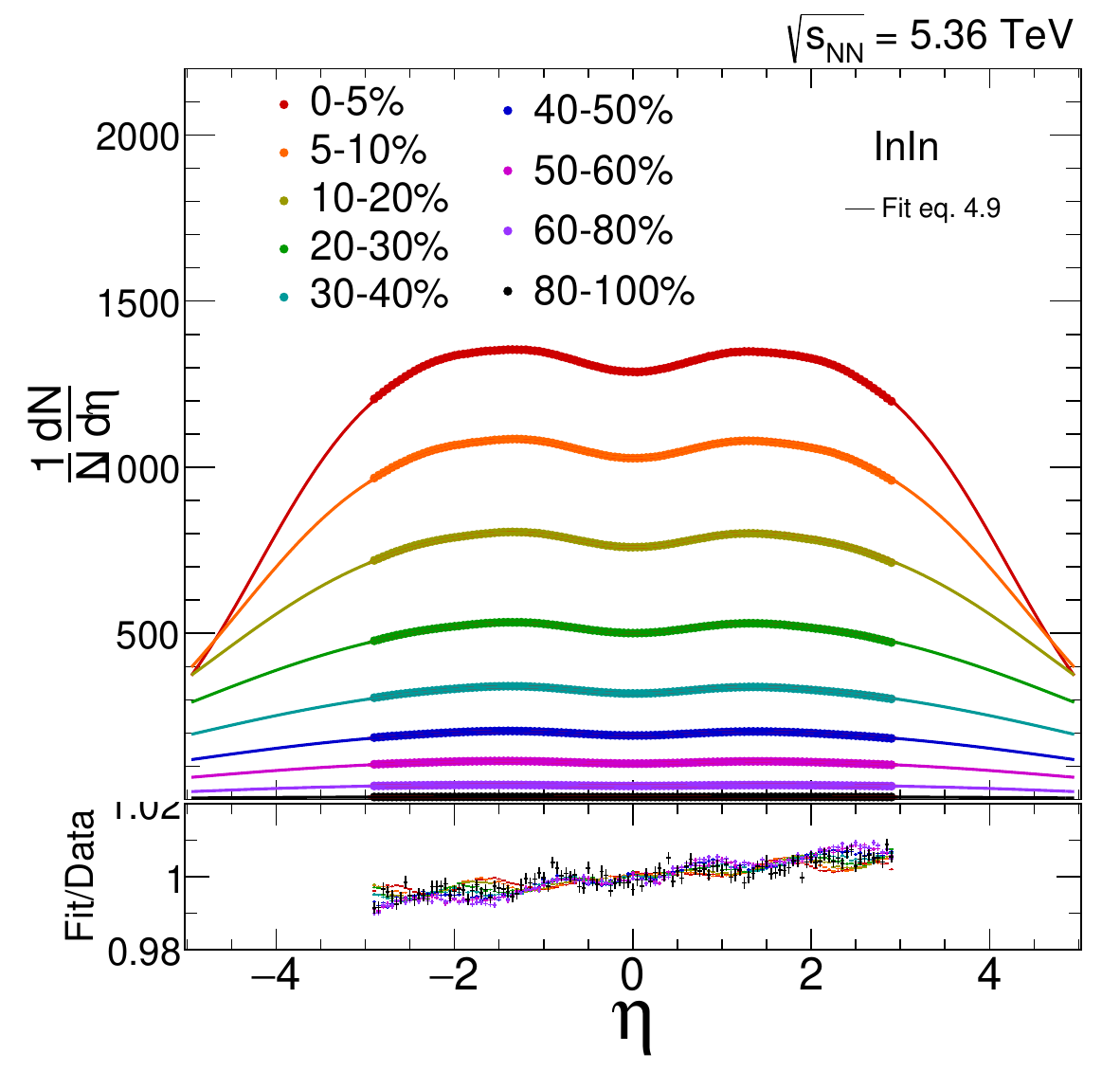}
\includegraphics[width=0.24\linewidth]{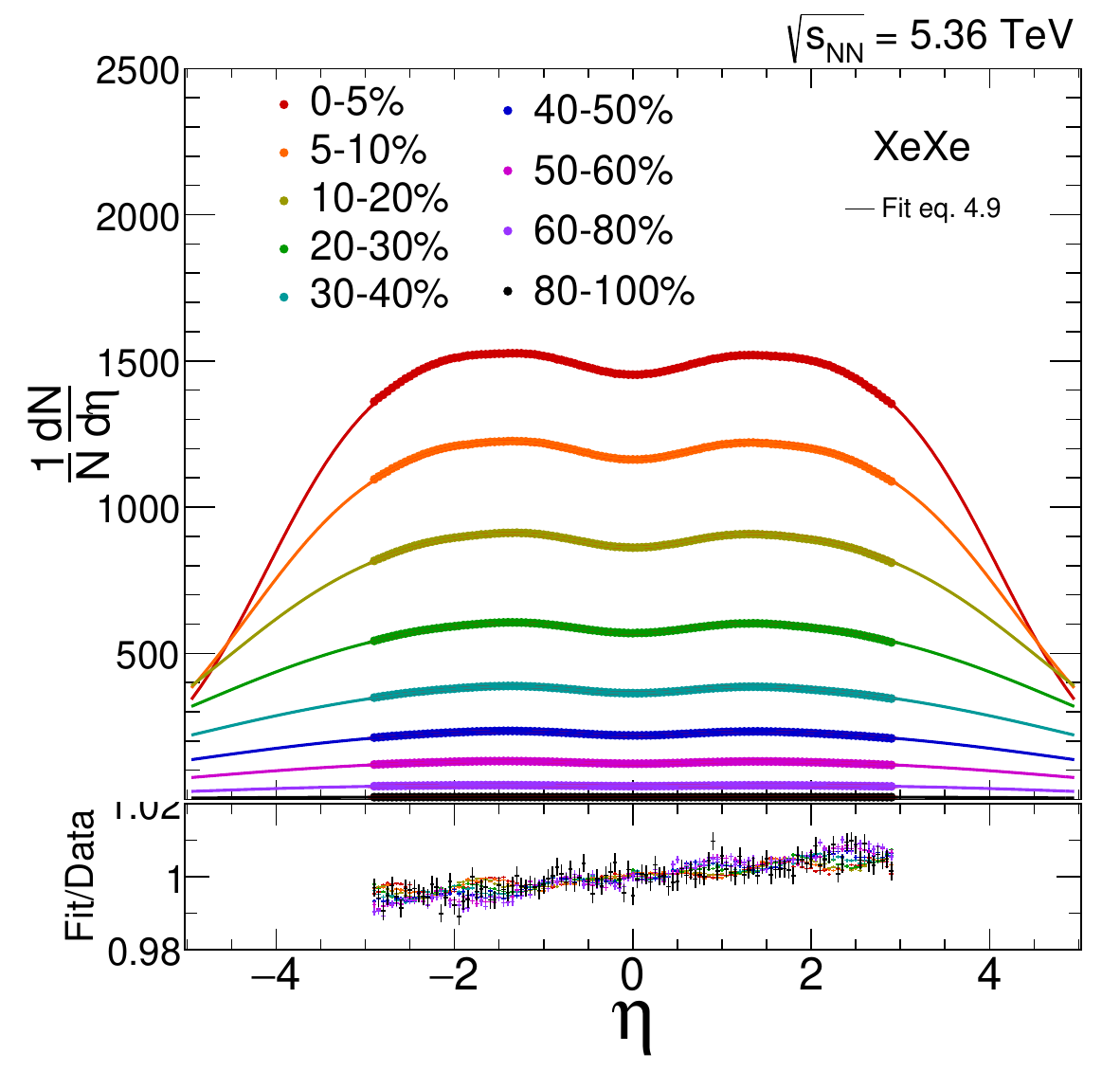}
\caption{Pseudorapidity distributions $dN_{\mathrm{ch}}/d\eta$ for different collision systems (HeHe, LiLi, BeBe, CC, OO, NeNe, MgMg, ArAr, CaCa, KrKr, InIn and XeXe). The curves represent fits using Eq.~(\ref{equation_pse}).}
\label{fig:dndeta_all_systems}
\end{figure}

The pseudorapidity distributions $dN_{\rm ch}/d\eta$, shown in Fig.~\ref{fig:dndeta_all_systems}, exhibit a mild dip at midrapidity ($\eta \approx 0$) that is most pronounced in the more central collisions, followed by a smooth decrease toward the fragmentation regions. This dip arises primarily from the Jacobian of the transformation from rapidity to pseudorapidity, which is stronger for massive particles, together with a small excess of protons near midrapidity. Similar broad midrapidity structures and systematic centrality and system size dependences have been observed experimentally in both RHIC and LHC heavy ion collisions~\cite{PHOBOS:2011wy,ALICE:2016bip,ALICE:2023systemsize}. The distributions are well described by the empirical parametrization introduced in Ref.~\cite{Basu:2020jbk},
\begin{equation}
{f}_{\mathrm{T}}\left(\eta \right)=
\frac{c\sqrt{1-1/{\left(\alpha \enspace \mathrm{cosh}\enspace \eta \right)}^{2}}}
{1+{\mathrm{e}}^{\left(\vert \eta \vert -\beta \right)/a}},
\label{equation_pse}
\end{equation}
where $\alpha$ controls the overall shape of the distribution, $\beta$ characterizes the extent of the midrapidity region, $a$ determines the sharpness of the transition toward the fragmentation region, and $c$ is a normalization parameter~\cite{Basu:2020jbk}. The fit residuals remain within $\pm 2\%$ across all collision systems and centrality classes considered in the present analysis, as shown in the lower panels of Fig.~\ref{fig:dndeta_all_systems}, demonstrating that this parametrization provides a robust description of the pseudorapidity distributions over the full system size range studied.

The scaling of the midrapidity charged particle density, $\left.dN_{\rm ch}/d\eta\right|{\eta=0}$, normalized by the number of participant pairs, $N{\rm part}/2$, with $N_{\rm part}$ provides a useful test of participant scaling and the system size dependence of particle production. In the wounded nucleon picture, the charged particle yield per participant pair is expected to be approximately independent of $N_{\rm part}$. Measurements at RHIC, however, have shown a systematic centrality dependence of the particle yield per participant pair, while LHC measurements provide evidence for a similar deviation from simple participant scaling in PbPb collisions~\cite{PHOBOS:2006yfh,PHOBOS:2011wy,ALICE:2016bip}. The observed increase can reflect the increasing importance of additional particle production mechanisms, including contributions associated with the number of binary nucleon--nucleon collisions and energy dependent particle production dynamics~\cite{ALICE:2016bip,PHOBOS:2011wy}.

\begin{figure}[htbp]
\centering
\includegraphics[width=0.4\linewidth]{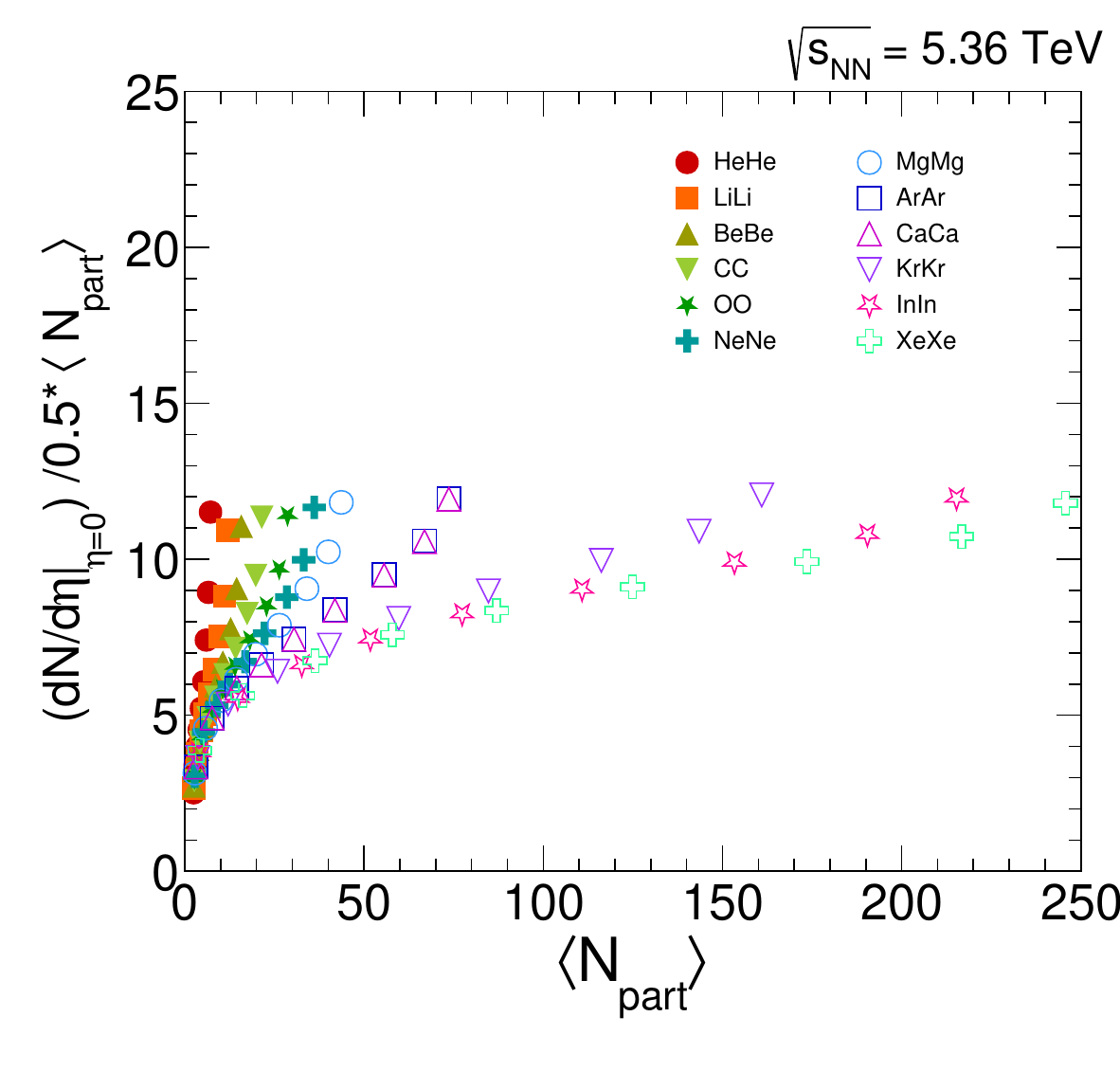}
\caption{Midrapidity charged particle density normalized by the number of participant pairs, $\left.(dN_{\mathrm{ch}}/d\eta\right|_{\eta=0}/(N_{\mathrm{part}}/2)$, as a function of $N_{\rm part}$ for the different collision systems. The results show a mild but systematic increase with increasing participant number, indicating a deviation from simple participant scaling.}
\label{fig:dndeta_scaling}
\end{figure}

The scaling of $\left.dN_{\rm ch}/d\eta\right|{\eta=0}/(N{\rm part}/2)$
with $N_{\rm part}$ is shown in Fig.~\ref{fig:dndeta_scaling}. A mild but systematic increase with participant number is observed across the collision systems studied, indicating a deviation from simple participant scaling. This trend suggests that the particle production yield per participant pair increases with system size, consistent with the increasingly important role of multiple particle producing sources and collision geometry effects in larger nuclear systems. The observed behavior provides a quantitative measure of the departure from wounded nucleon scaling across the broad system size range from light ion to heavy ion collisions.

\section{Particle Ratios}
\label{sec:particleratios}
Particle yield ratios provide important information on the chemical composition and hadrochemical evolution of the system produced in high energy nuclear collisions. Ratios involving strange and multi strange hadrons are particularly useful for investigating strangeness production, hadronization, and the chemical evolution of the produced matter~\cite{ALICE:2017jyt,ALICE:2024rnr}. In a thermal statistical description, particle yields are governed primarily by the chemical freeze out temperature, $T_{\mathrm{ch}}$, together with the chemical potentials associated with conserved quantum numbers, including the baryochemical potential $\mu_B$~\cite{Andronic:2017pug}. At LHC energies, $\mu_B$ at midrapidity is very small, resulting in nearly symmetric particle and antiparticle production. This has been measured with high precision by ALICE in PbPb collisions at $\sqrt{s_{\rm NN}}=5.02$~TeV, where the extracted baryochemical potential is consistent with a nearly baryon free system at midrapidity~\cite{ALICE:2023chemPot}. The dependence of particle ratios on collision centrality, system size, and transverse momentum therefore provides complementary information on the mechanisms governing particle production and the evolution of the produced matter~\cite{ALICE:2019identified}.

\begin{figure}[htbp] 
\centering 
\includegraphics[width=0.32\linewidth]{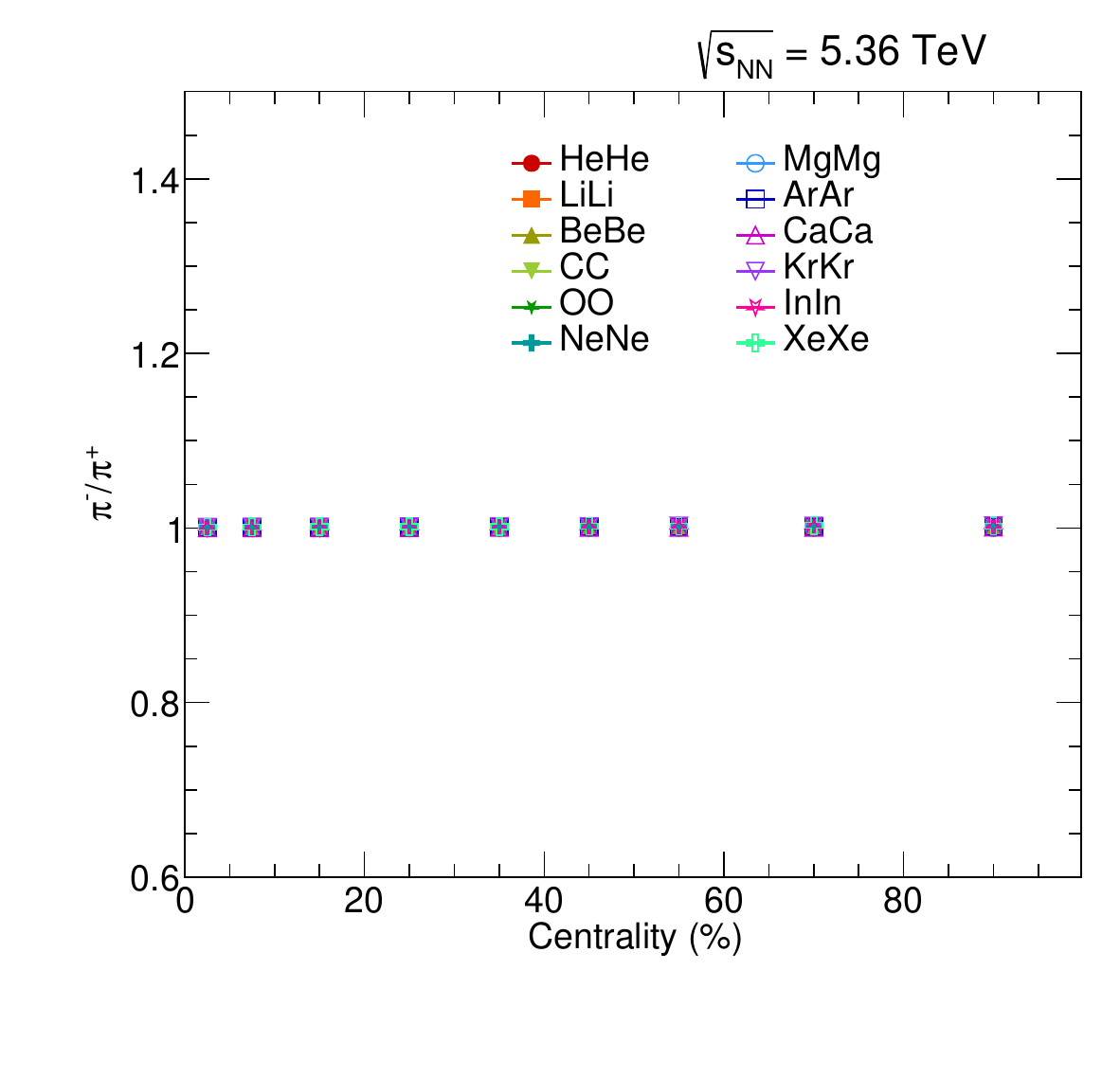} 
\includegraphics[width=0.32\linewidth]{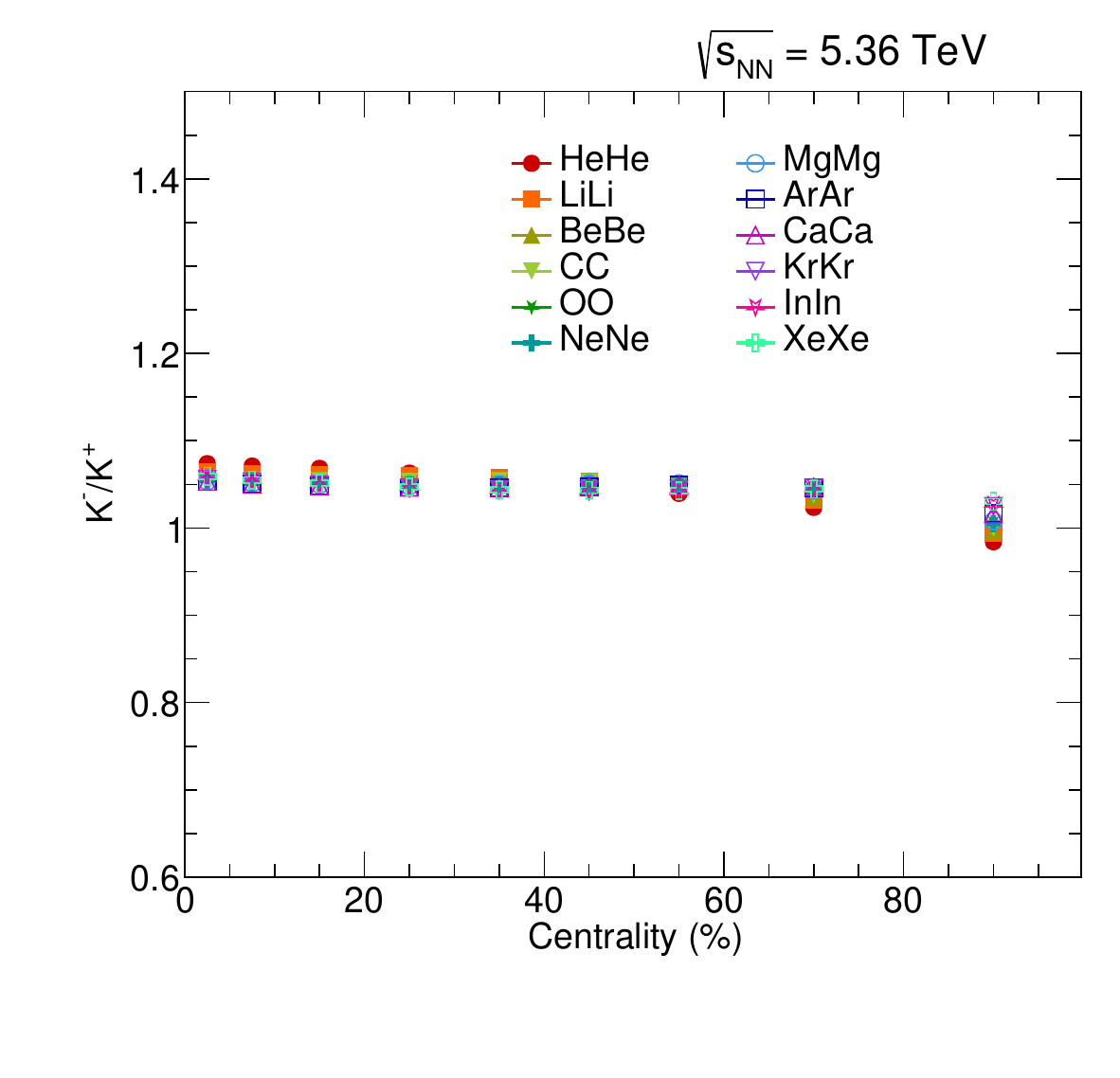} 
\includegraphics[width=0.32\linewidth]{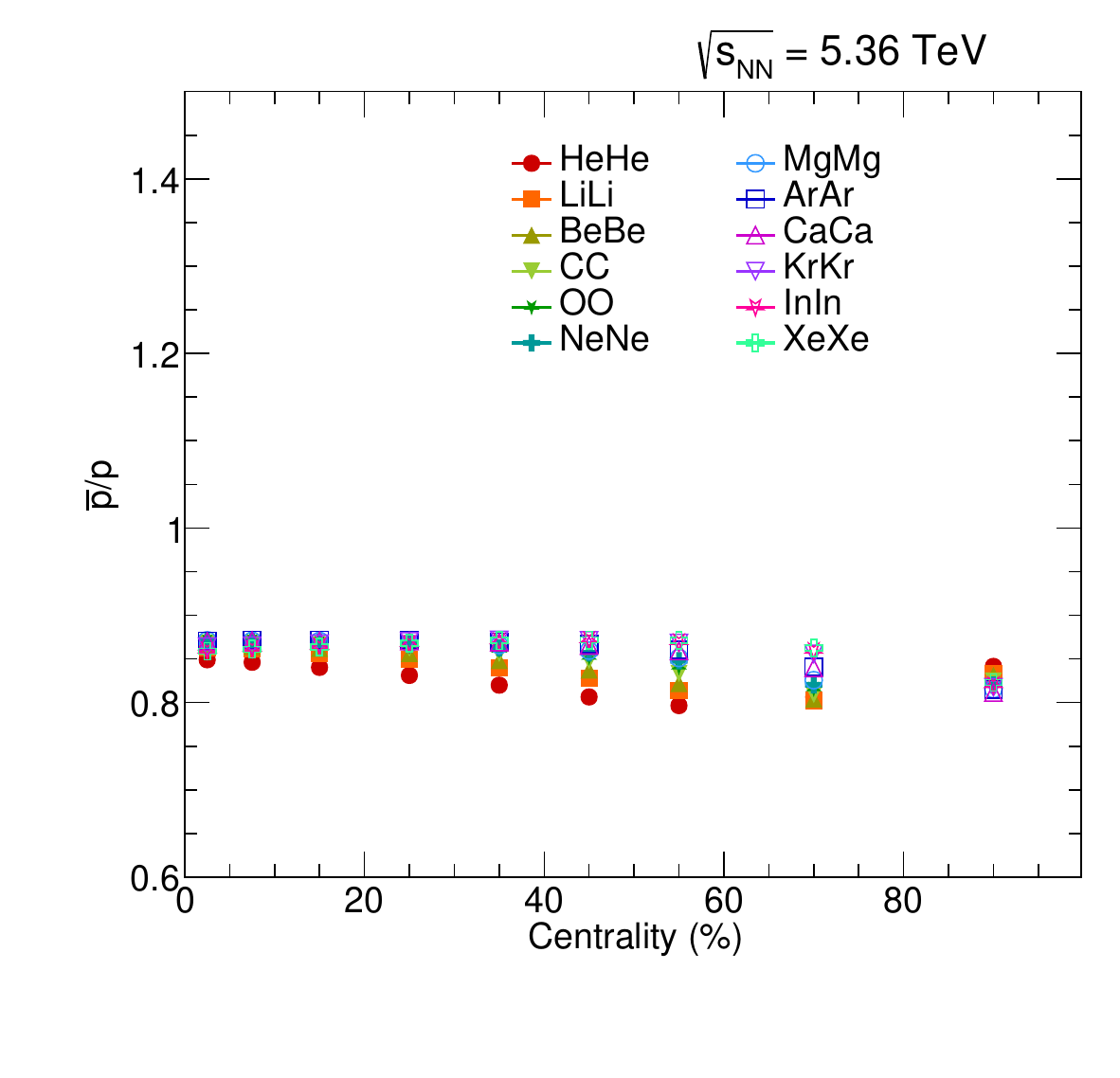} 
\includegraphics[width=0.32\linewidth]{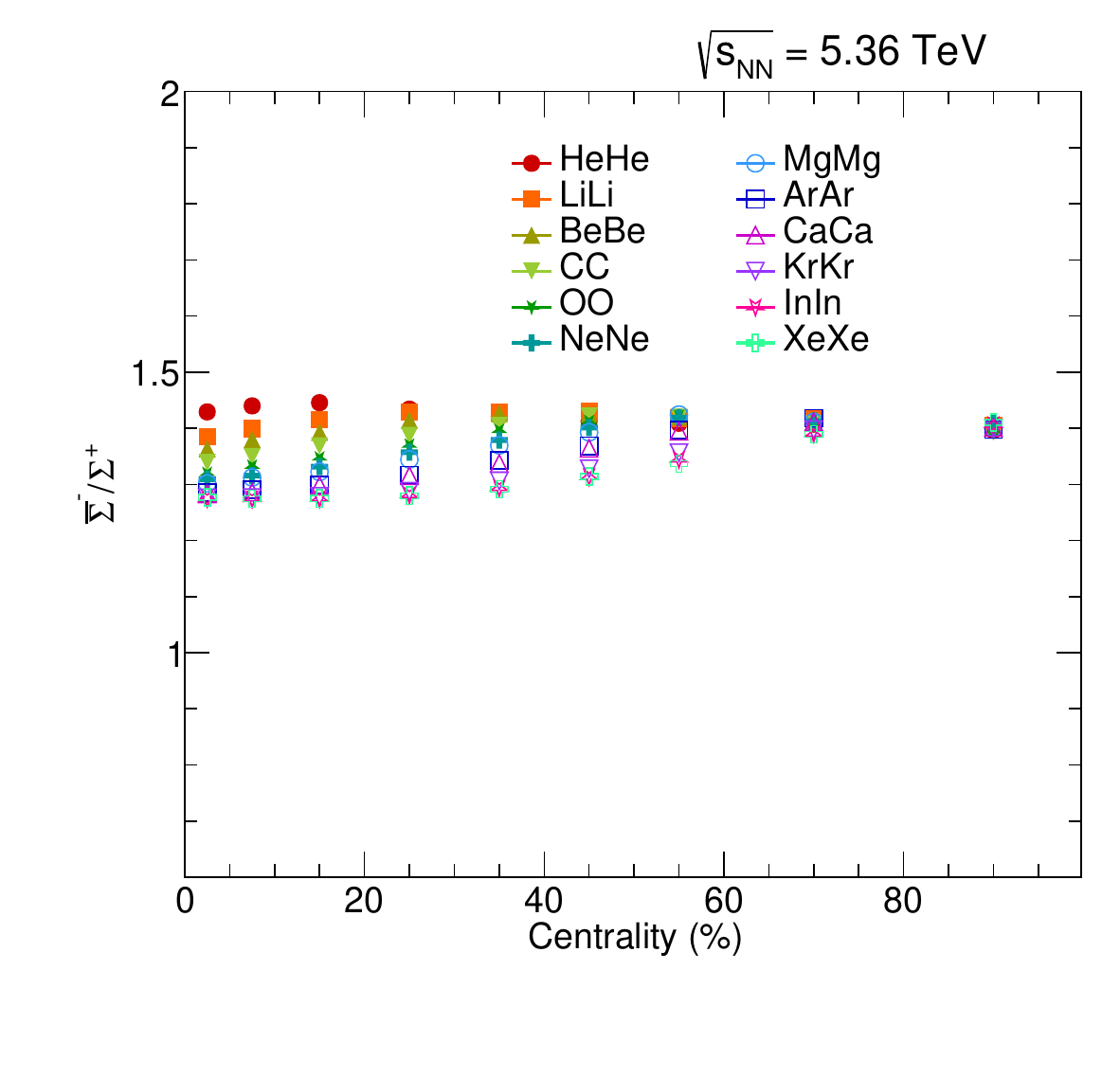} 
\includegraphics[width=0.32\linewidth]{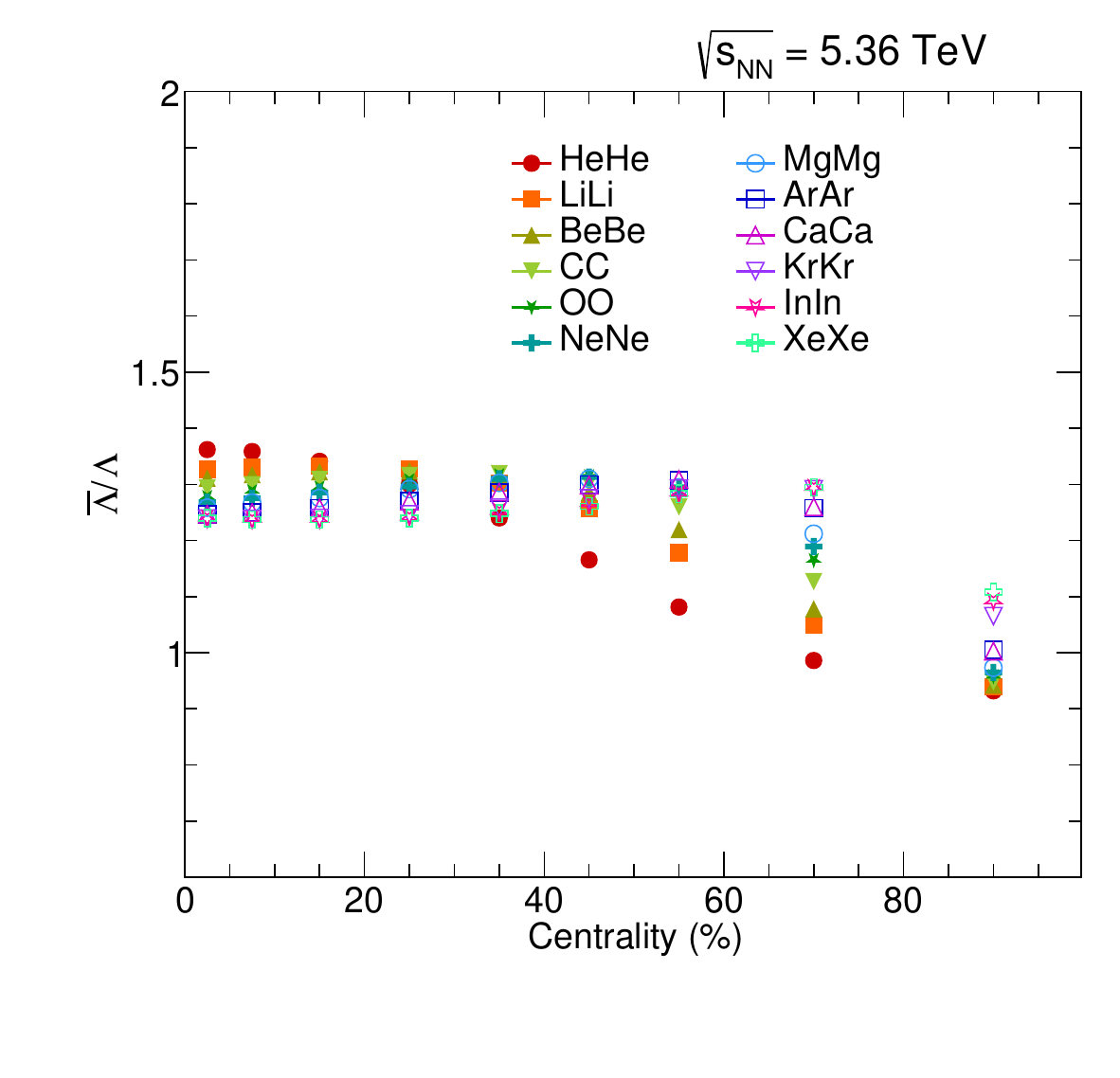} 
\includegraphics[width=0.32\linewidth]{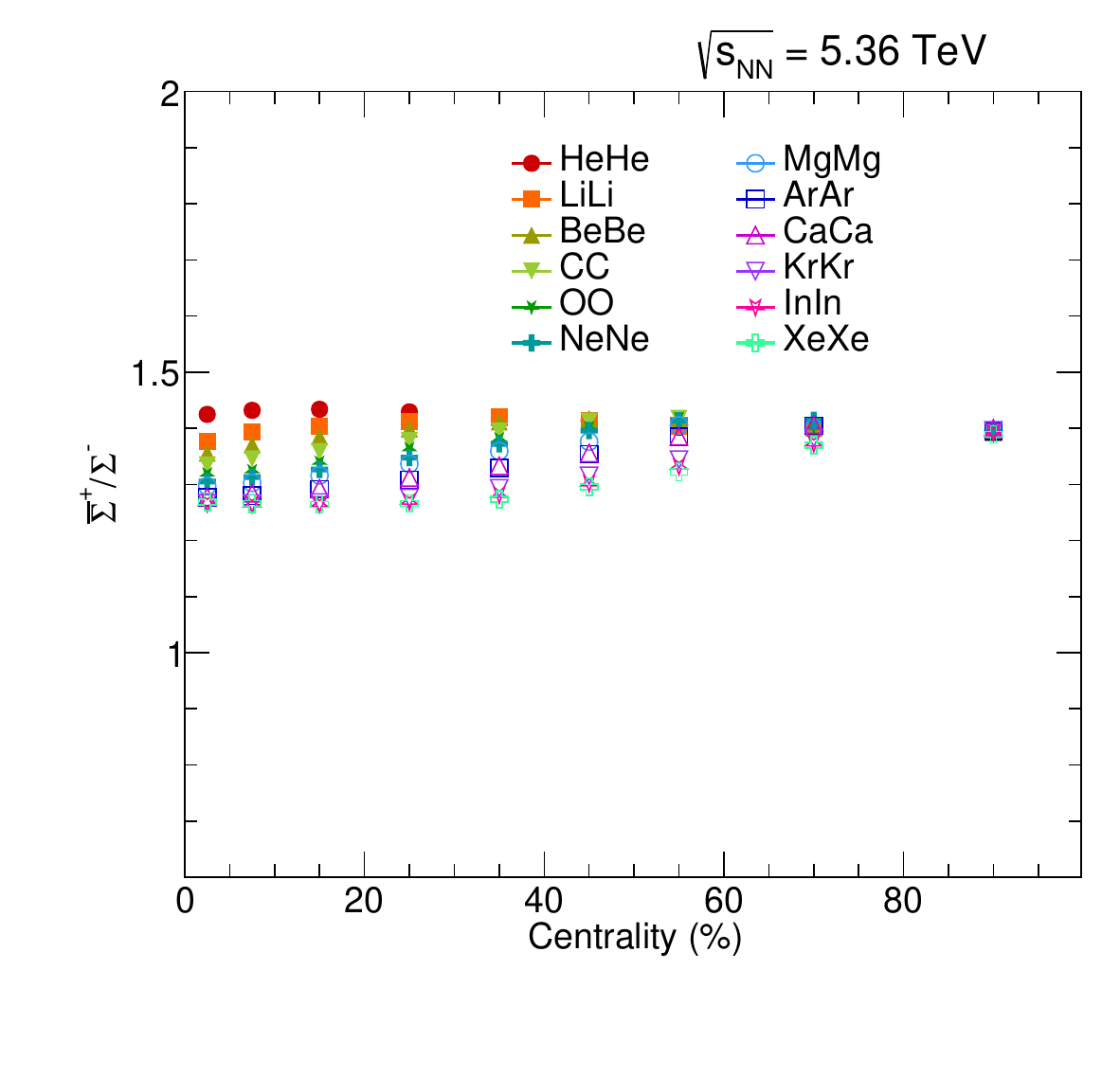} 
\includegraphics[width=0.32\linewidth]{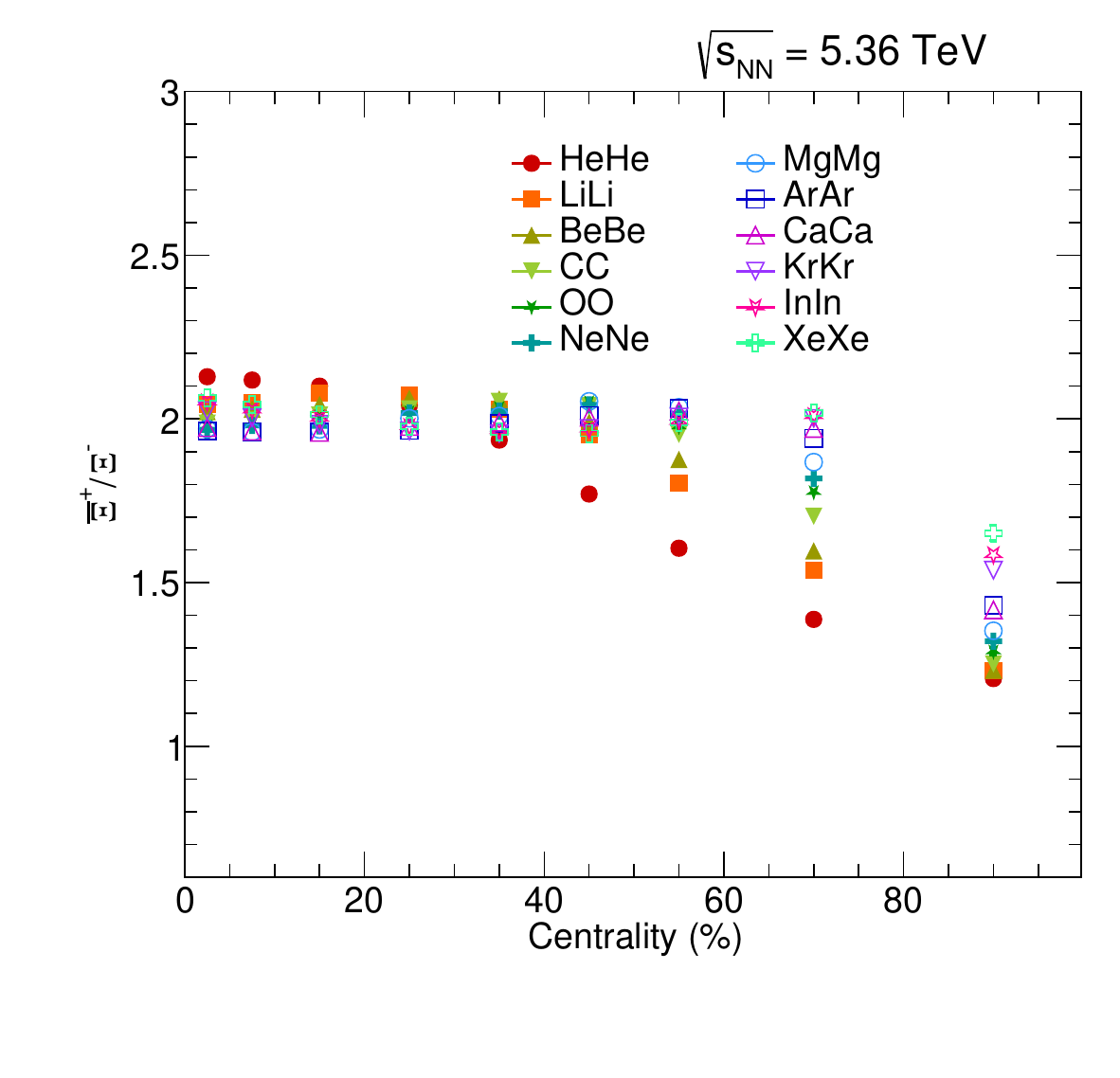} 
\includegraphics[width=0.32\linewidth]{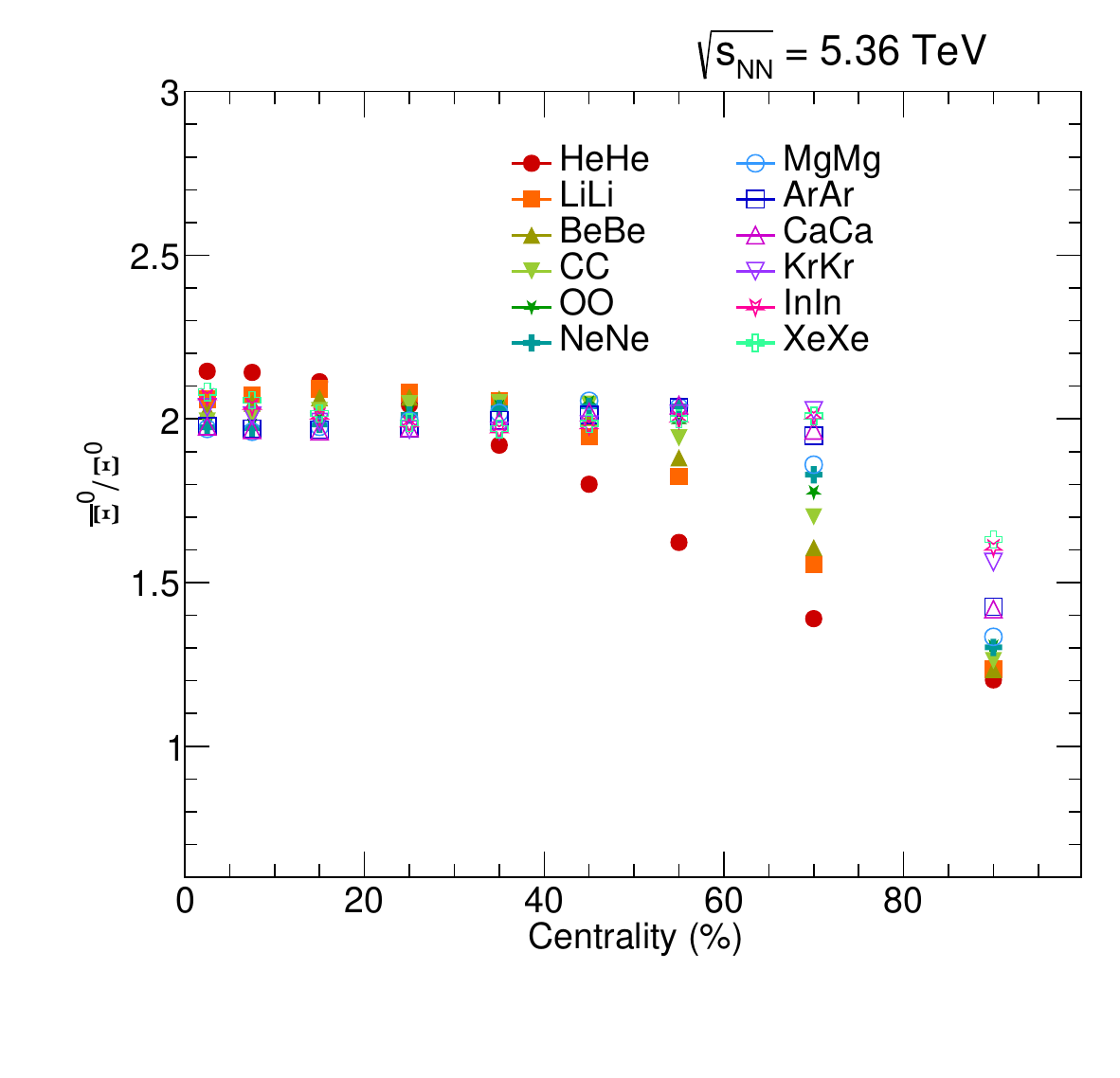} 
\includegraphics[width=0.32\linewidth]{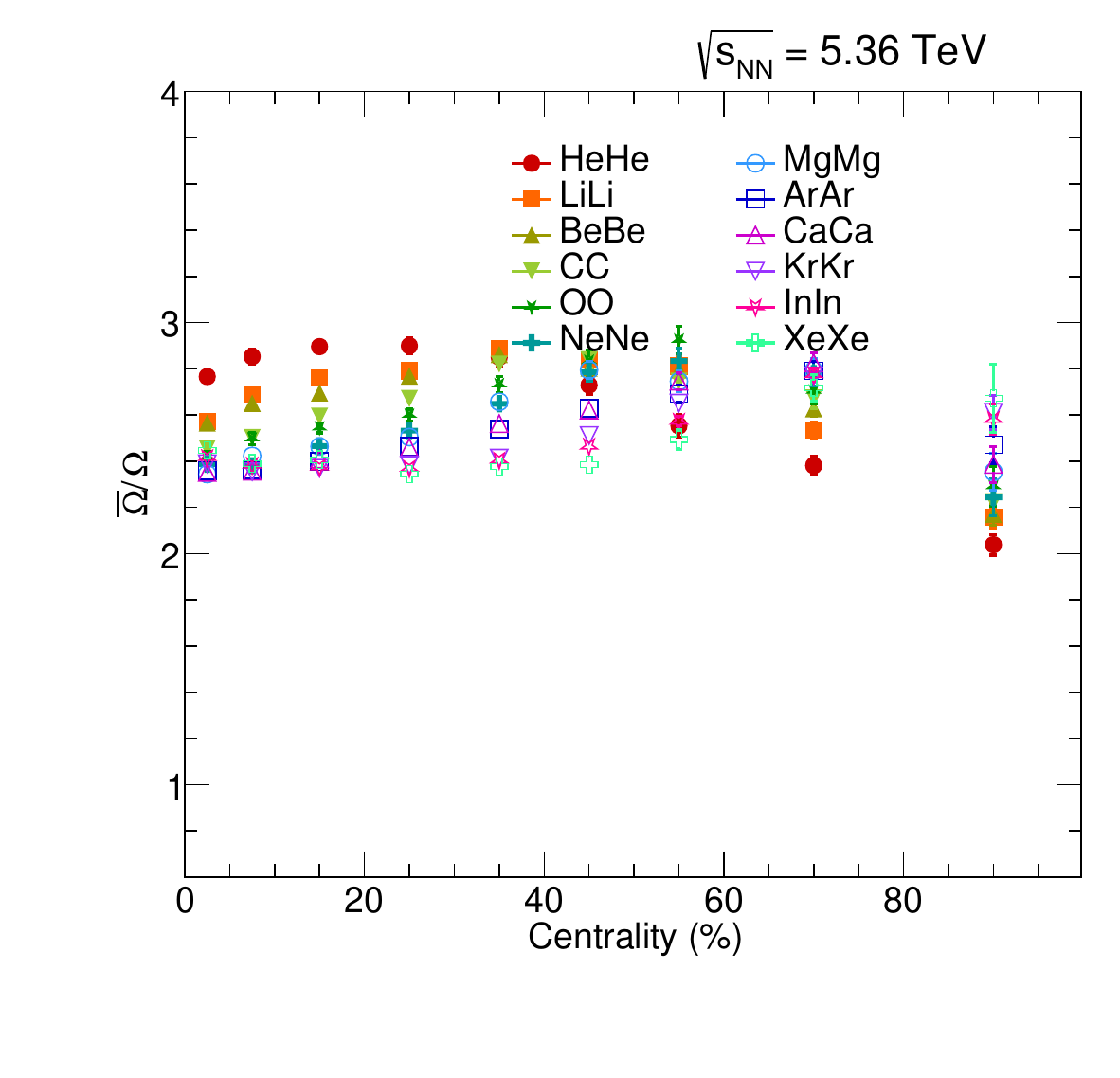} 
\caption{Particle to antiparticle ratios as a function of collision centrality for identified hadrons, including $\pi$, $K$, $p$, $\Sigma^{+}$, $\Lambda$, $\Sigma^{-}$, $\Xi^{-}$, $\Xi^{0}$, and $\Omega^{-}$, for HeHe, LiLi, BeBe, OO, CC, NeNe, MgMg, ArAr, CaCa, KrKr, InIn and XeXe collisions at $\sqrt{s_{\rm NN}}=5.36$~TeV.} 
\label{fig:particleRatios_all_systemsvsCentrality} 
\end{figure}

Figure~\ref{fig:particleRatios_all_systemsvsCentrality} shows the antiparticle to particle ratios as a function of collision centrality for the different collision systems. The ratios for pions, kaons, protons, and strange baryons remain generally close to unity, indicating approximate matter antimatter symmetry at midrapidity at $\sqrt{s_{\rm NN}}=5.36$~TeV. This behavior is consistent with the very small baryochemical potential measured at LHC energies~\cite{ALICE:2023chemPot}. The relatively weak variation of these ratios with centrality suggests that particle and antiparticle production evolve in a similar manner with collision geometry and system size. Small deviations from unity, particularly for baryons, can arise from the residual net baryon content at midrapidity and from differences in the production and interaction mechanisms of the individual hadron species~\cite{ALICE:2023chemPot}.

\begin{figure}[htbp] 
\centering 
\includegraphics[width=0.19\linewidth]{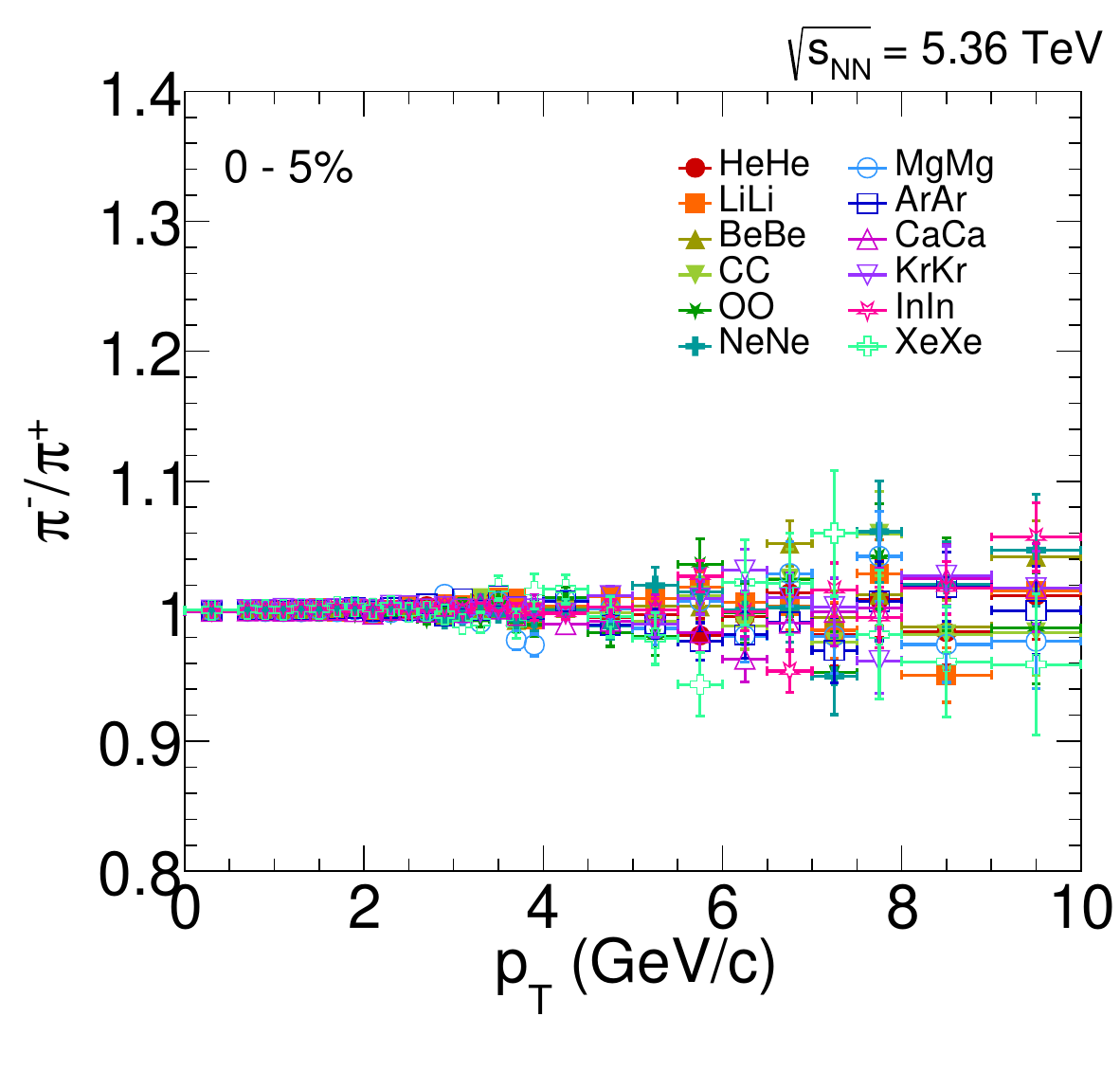}
\includegraphics[width=0.19\linewidth]{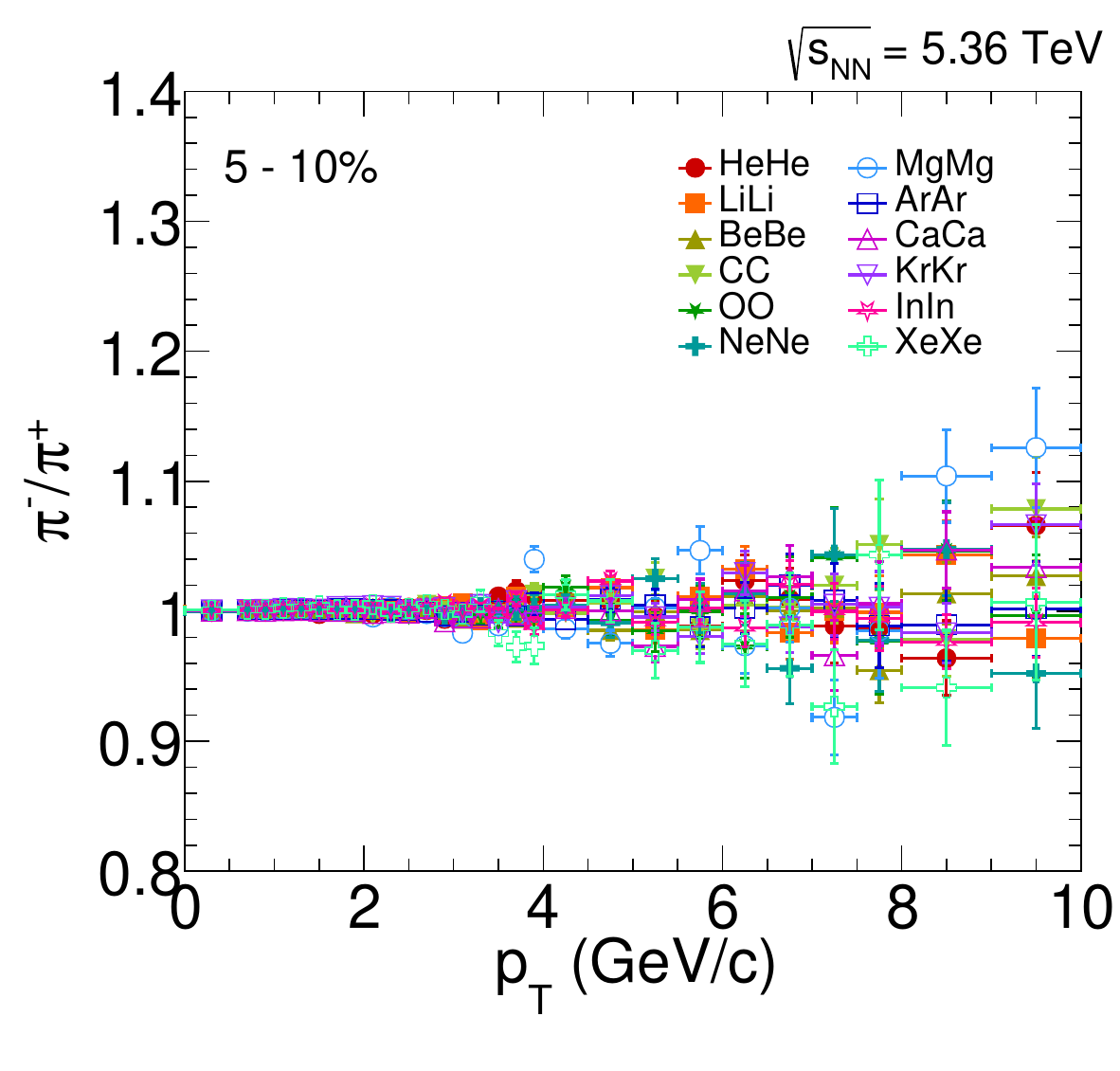} 
\includegraphics[width=0.19\linewidth]{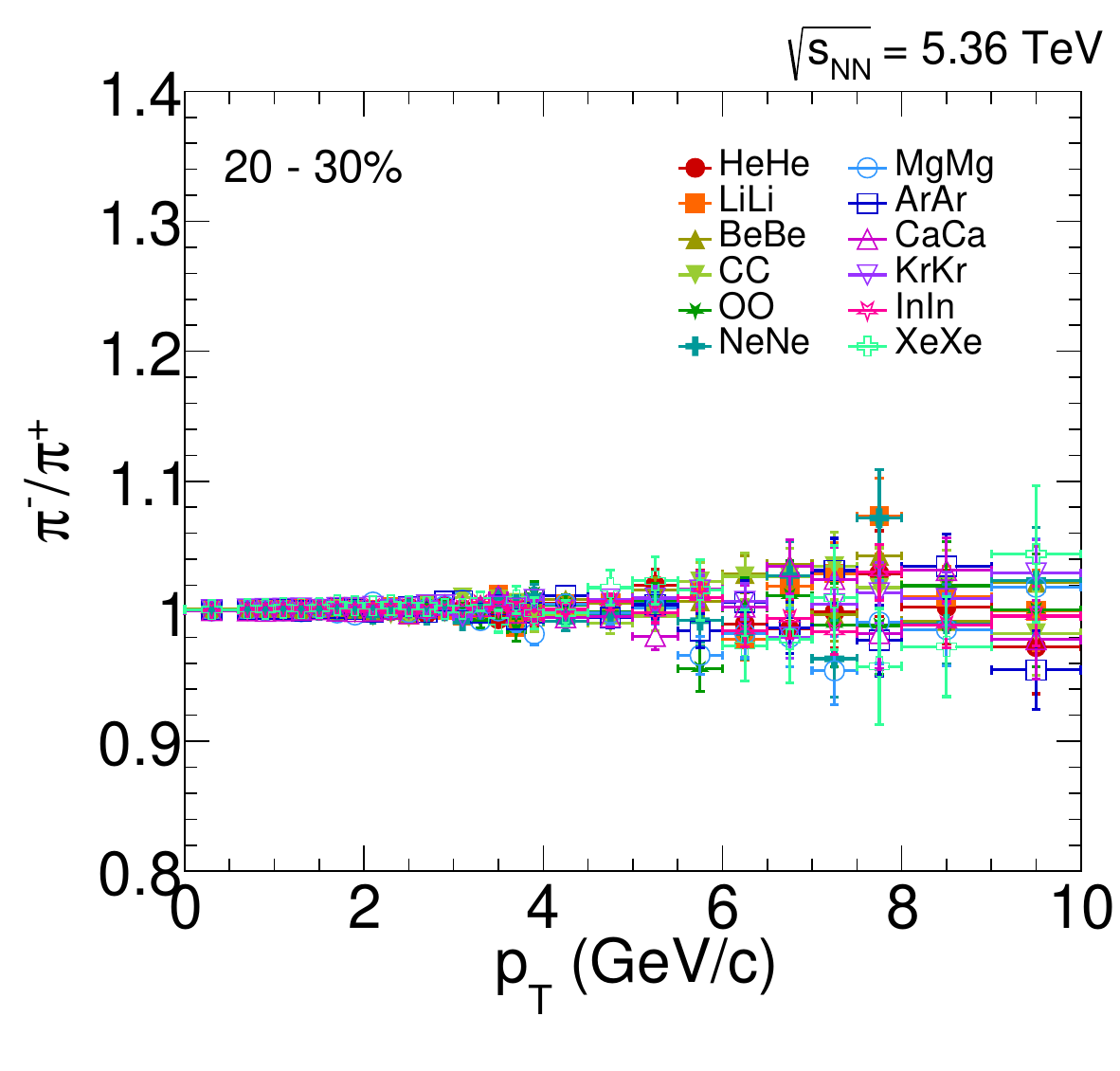} 
\includegraphics[width=0.19\linewidth]{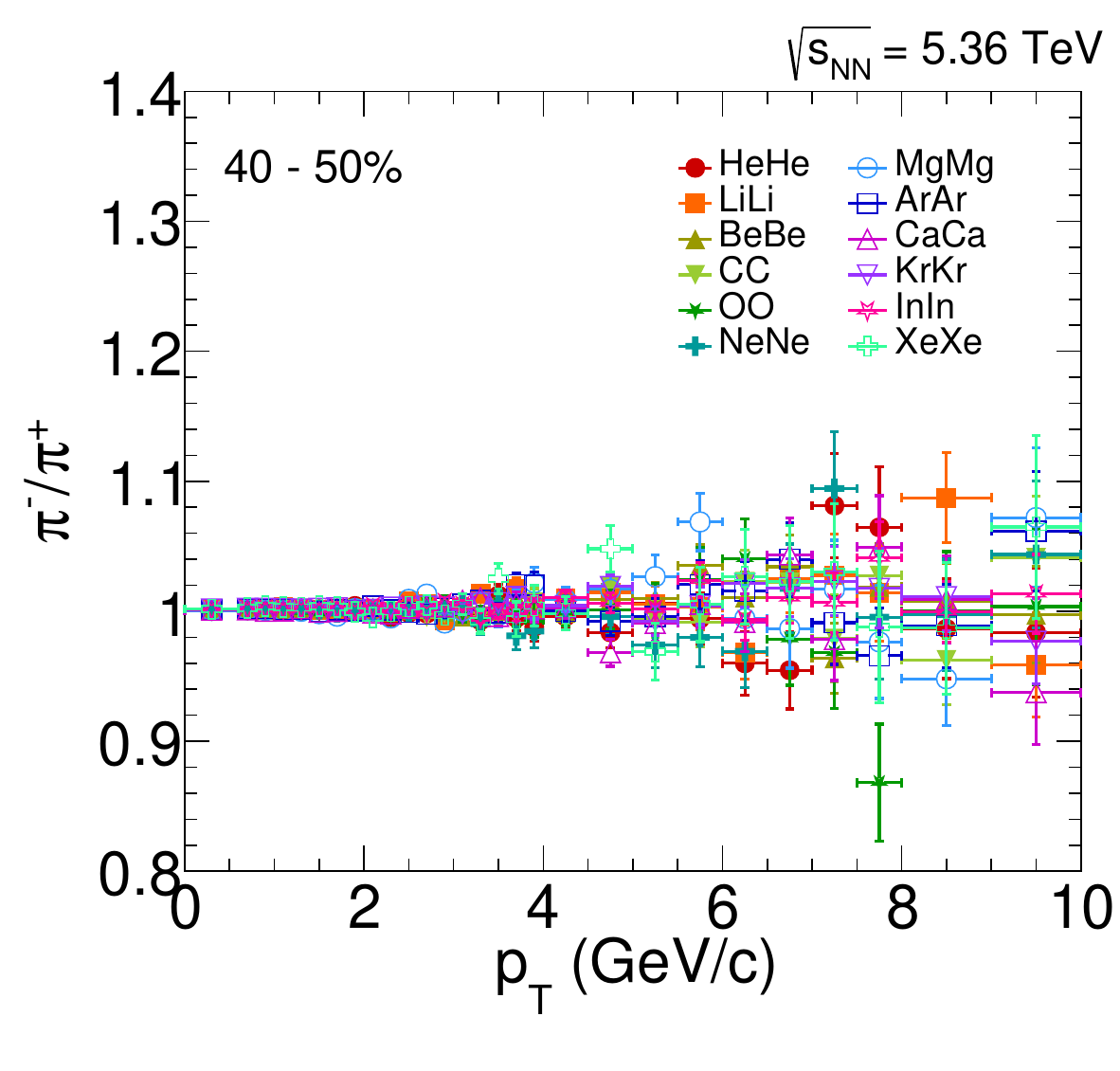} 
\includegraphics[width=0.19\linewidth]{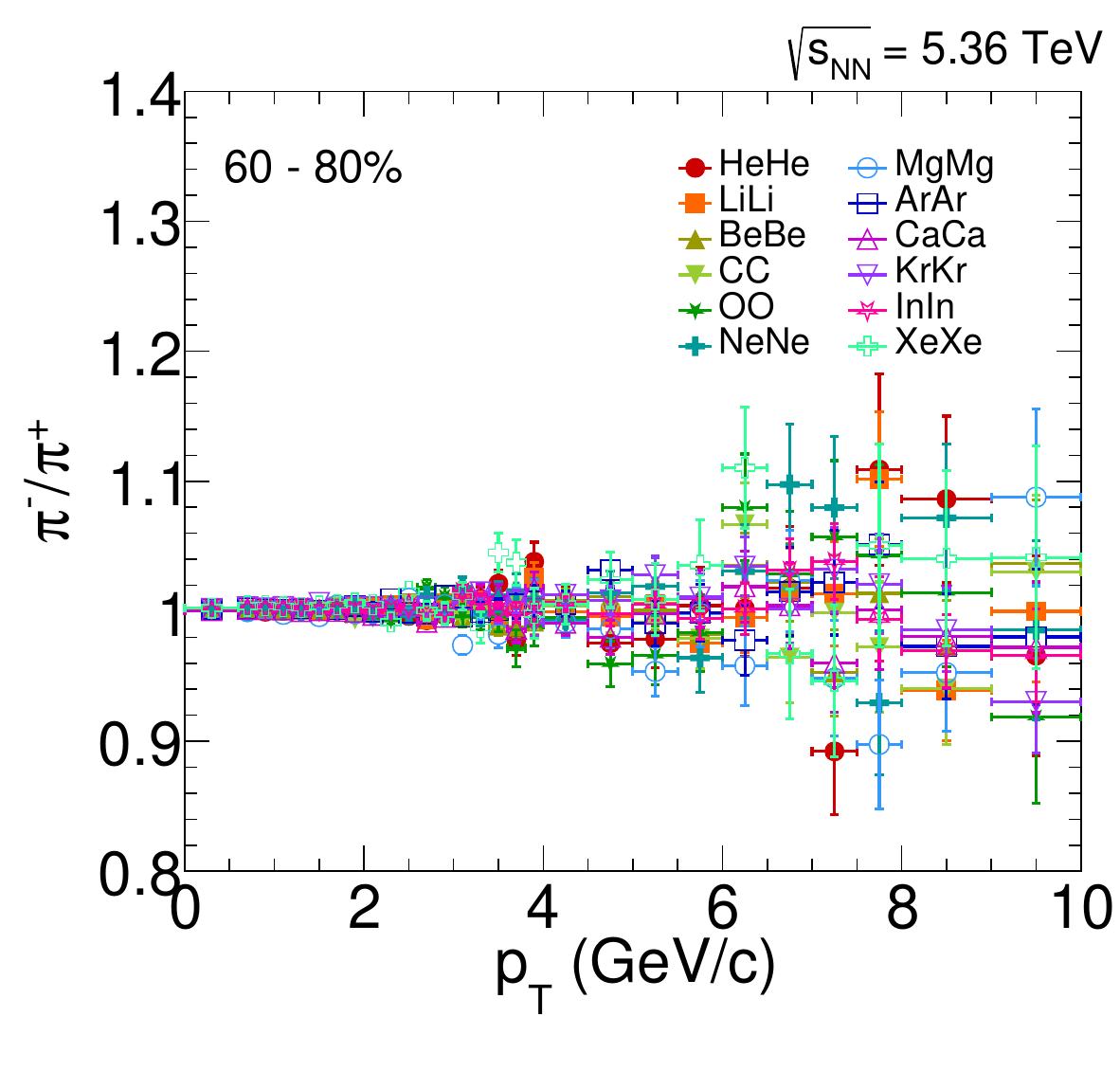} 
\includegraphics[width=0.19\linewidth]{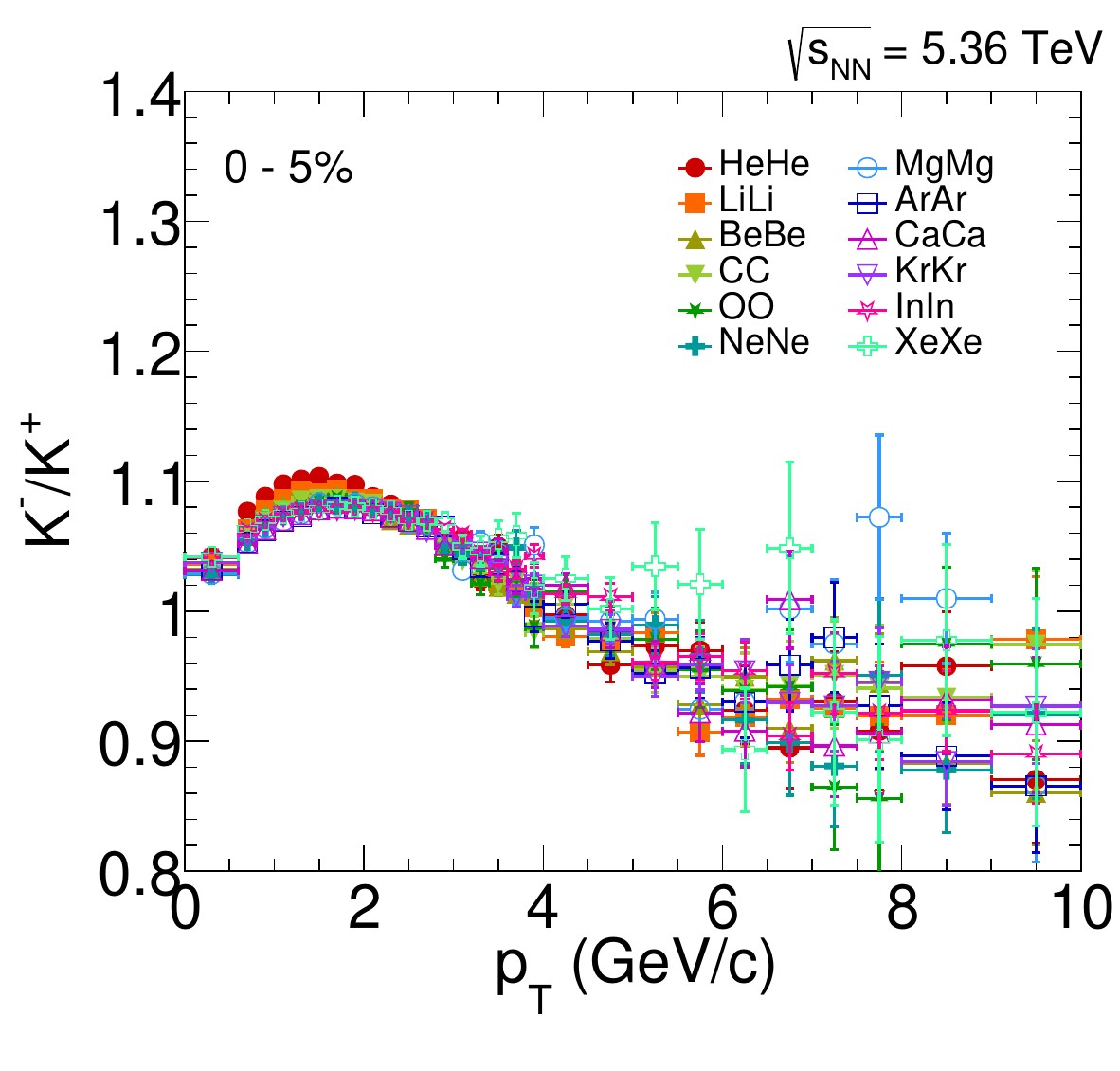}
\includegraphics[width=0.19\linewidth]{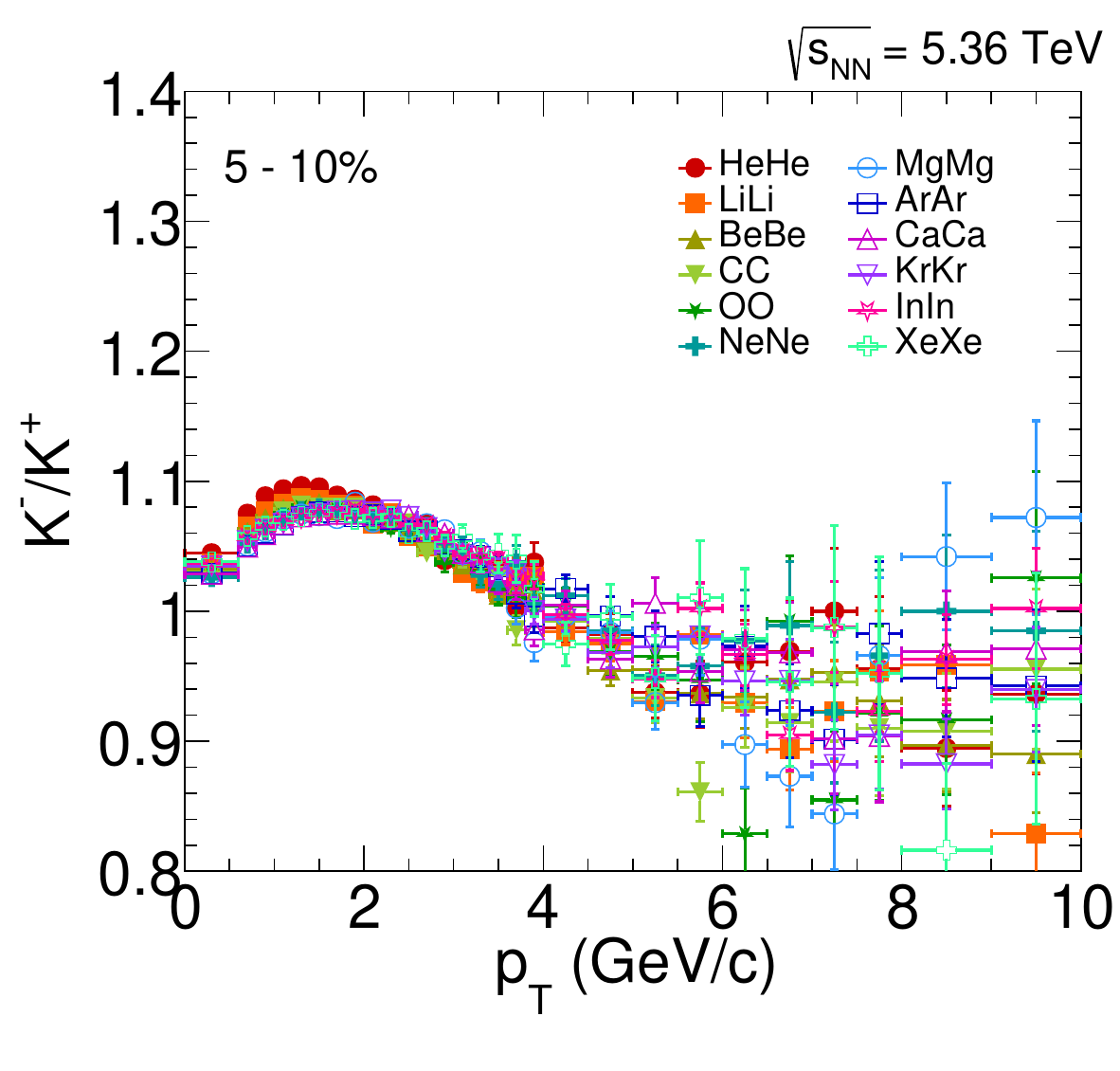} 
\includegraphics[width=0.19\linewidth]{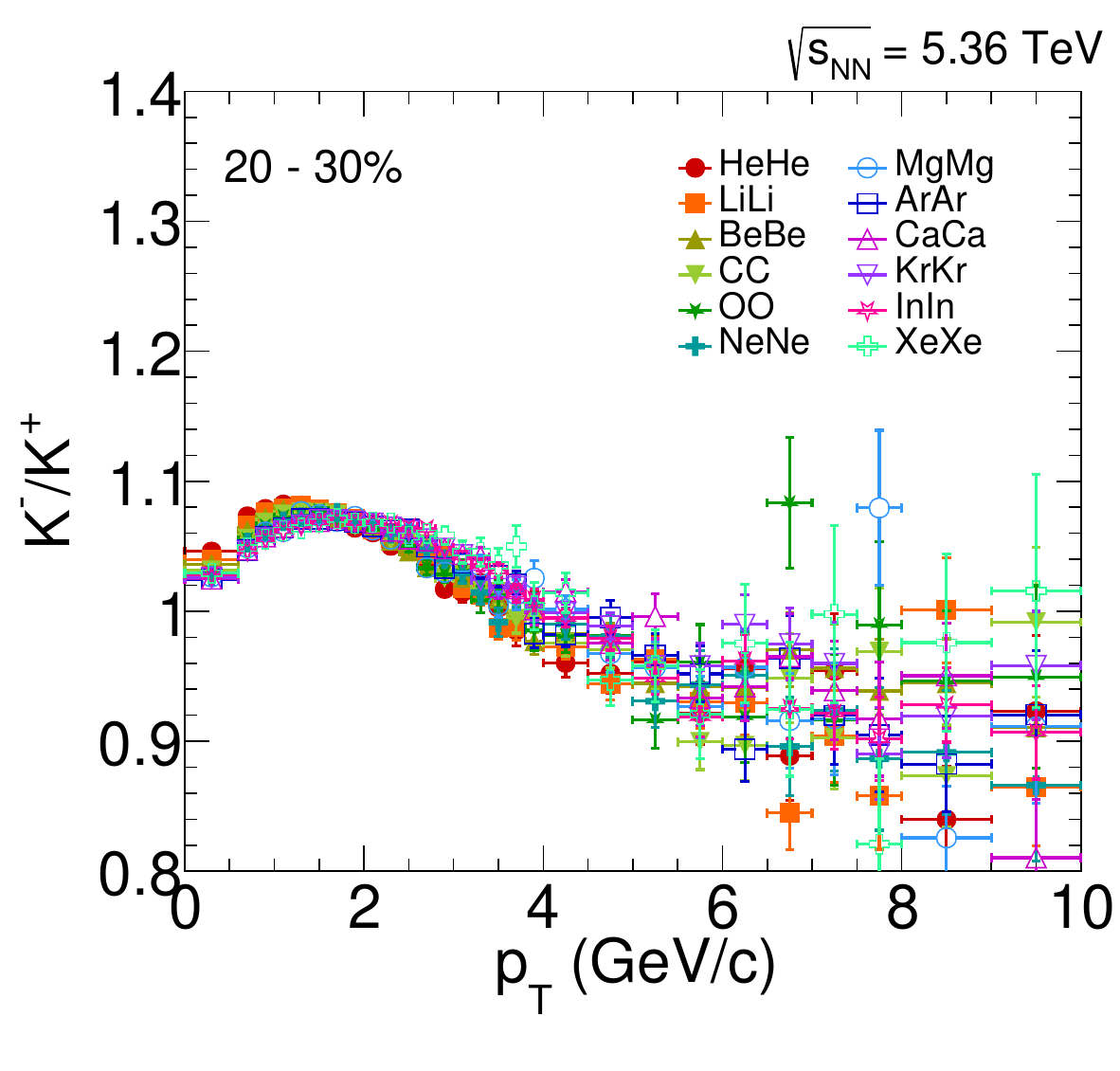} 
\includegraphics[width=0.19\linewidth]{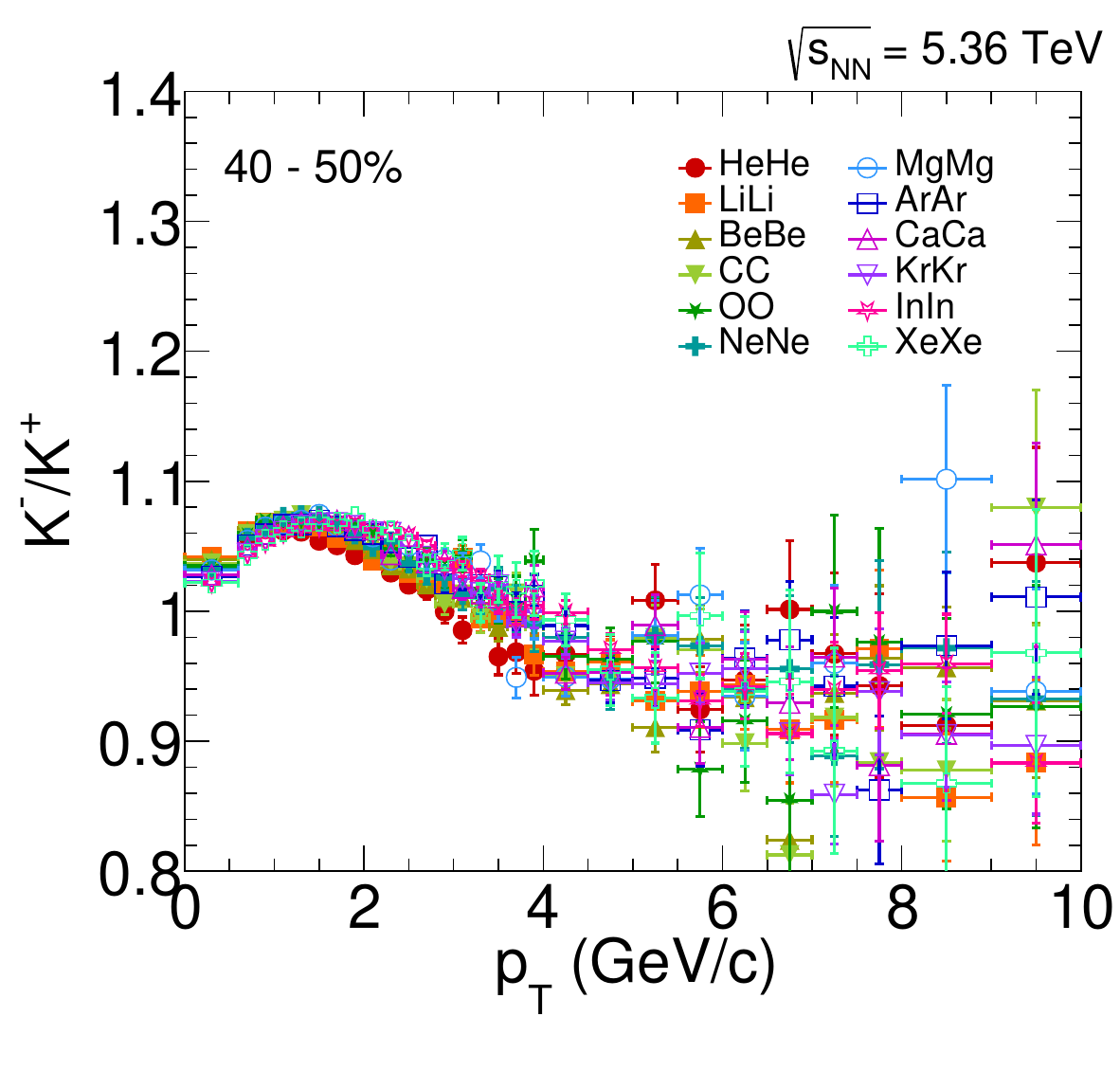} 
\includegraphics[width=0.19\linewidth]{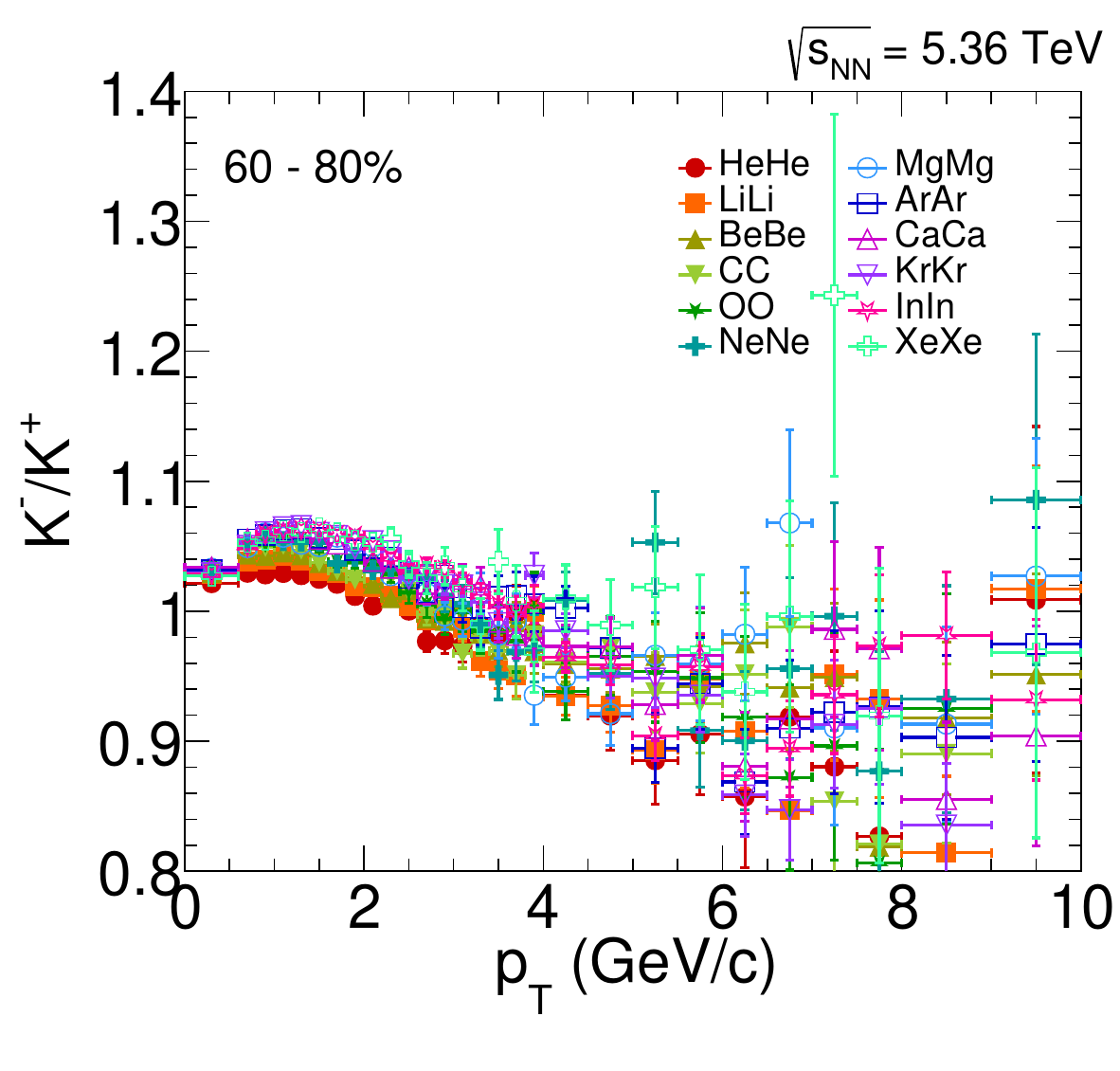} 
\includegraphics[width=0.19\linewidth]{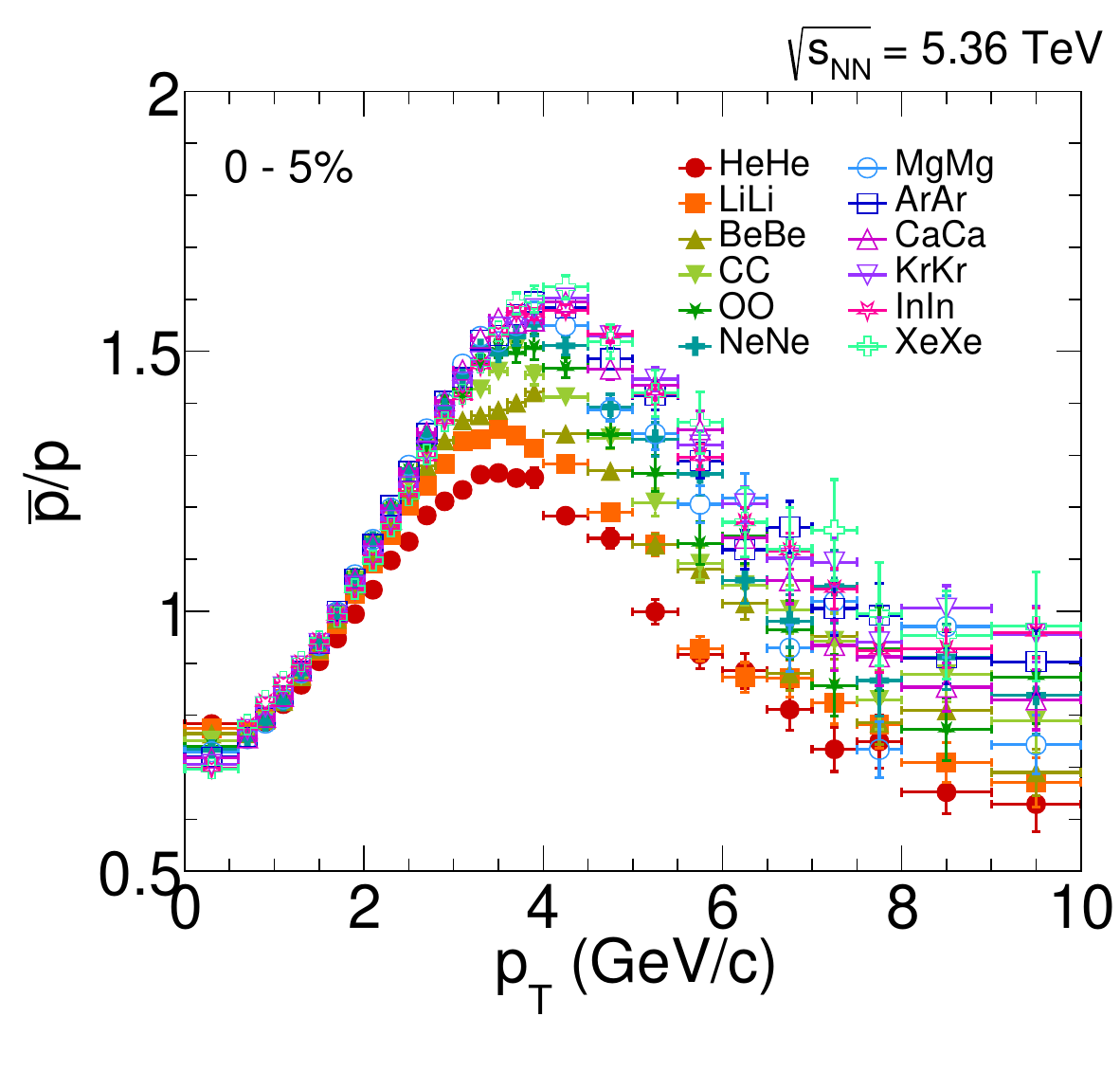}
\includegraphics[width=0.19\linewidth]{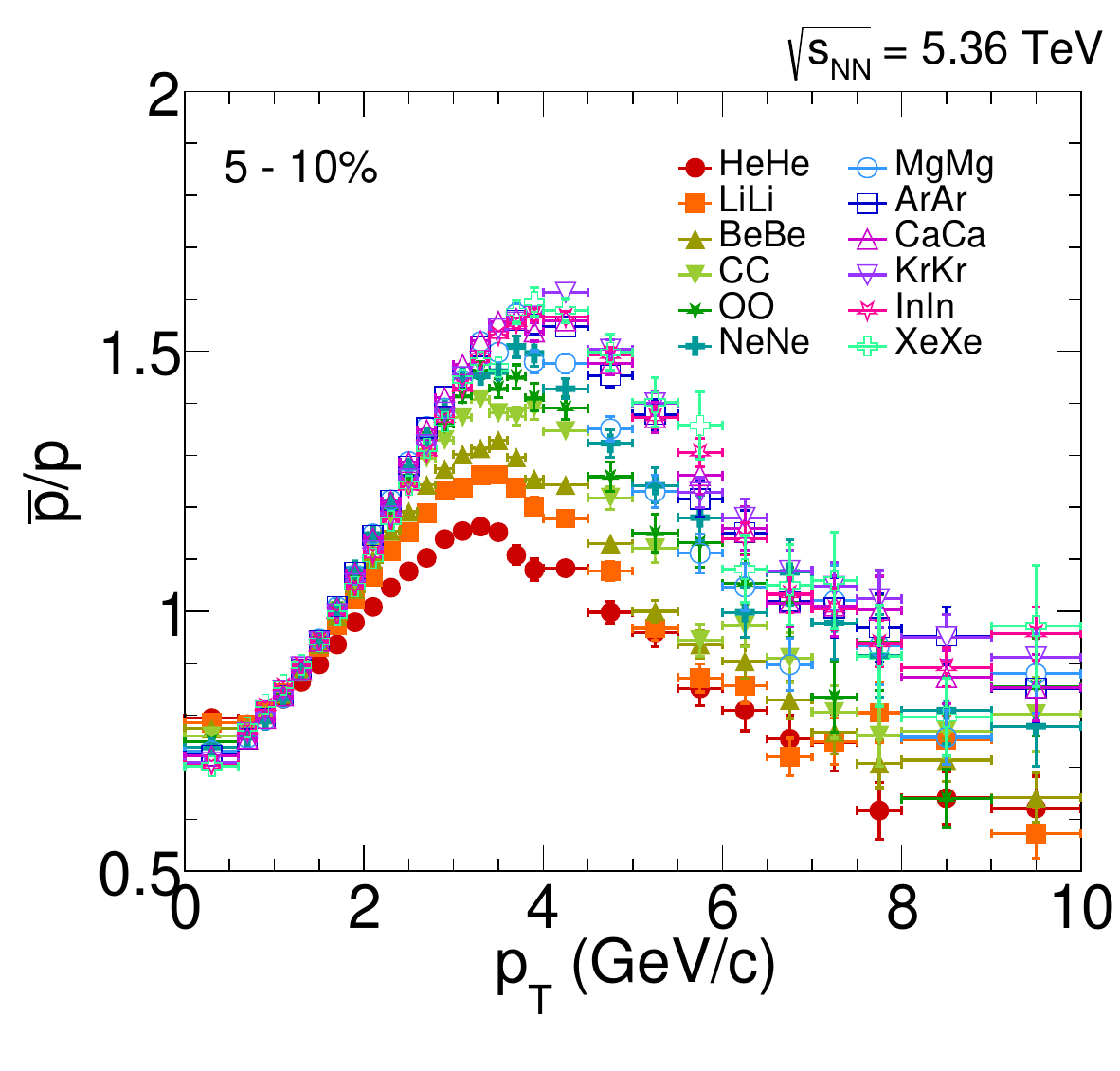} 
\includegraphics[width=0.19\linewidth]{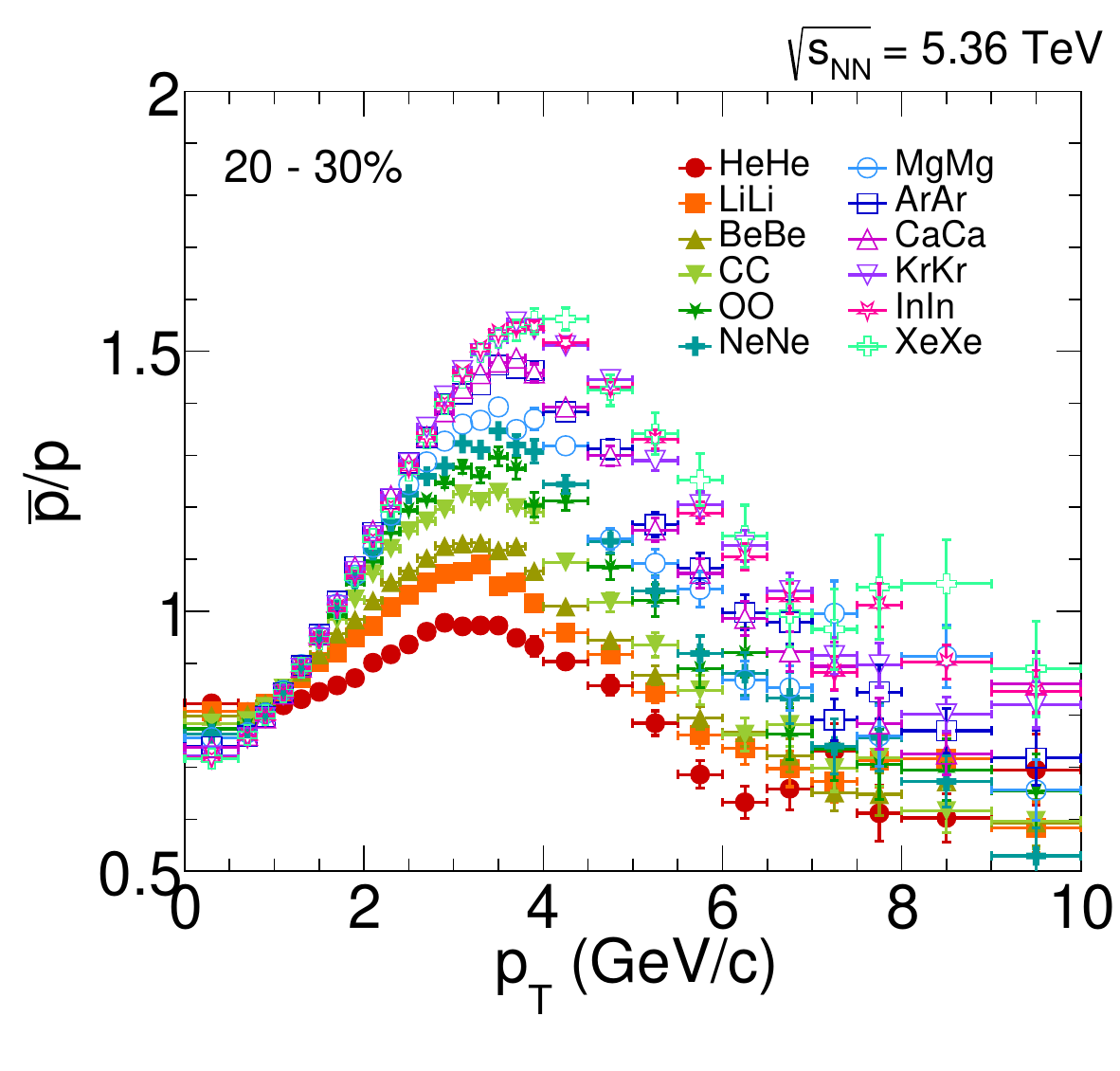} 
\includegraphics[width=0.19\linewidth]{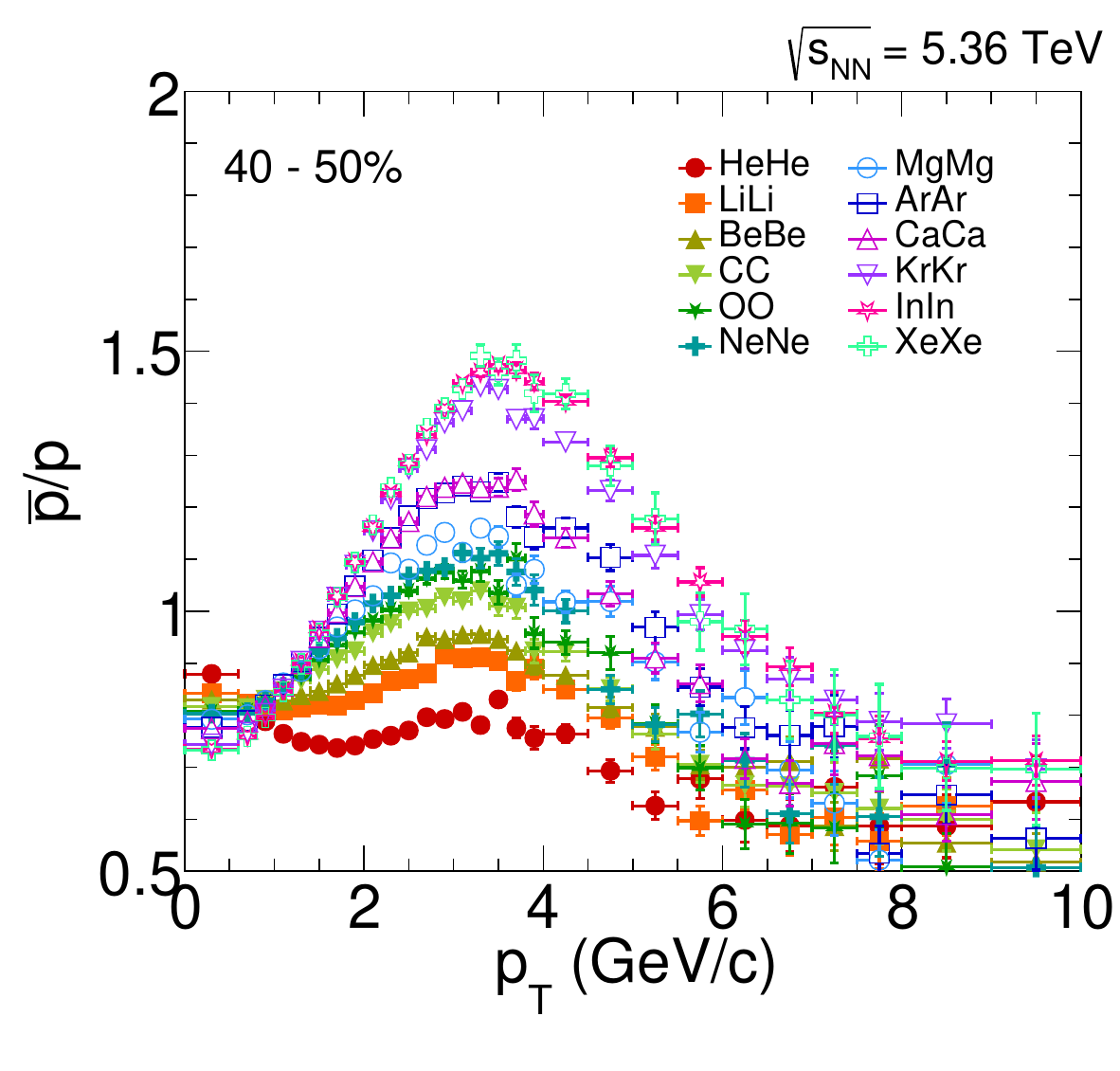} 
\includegraphics[width=0.19\linewidth]{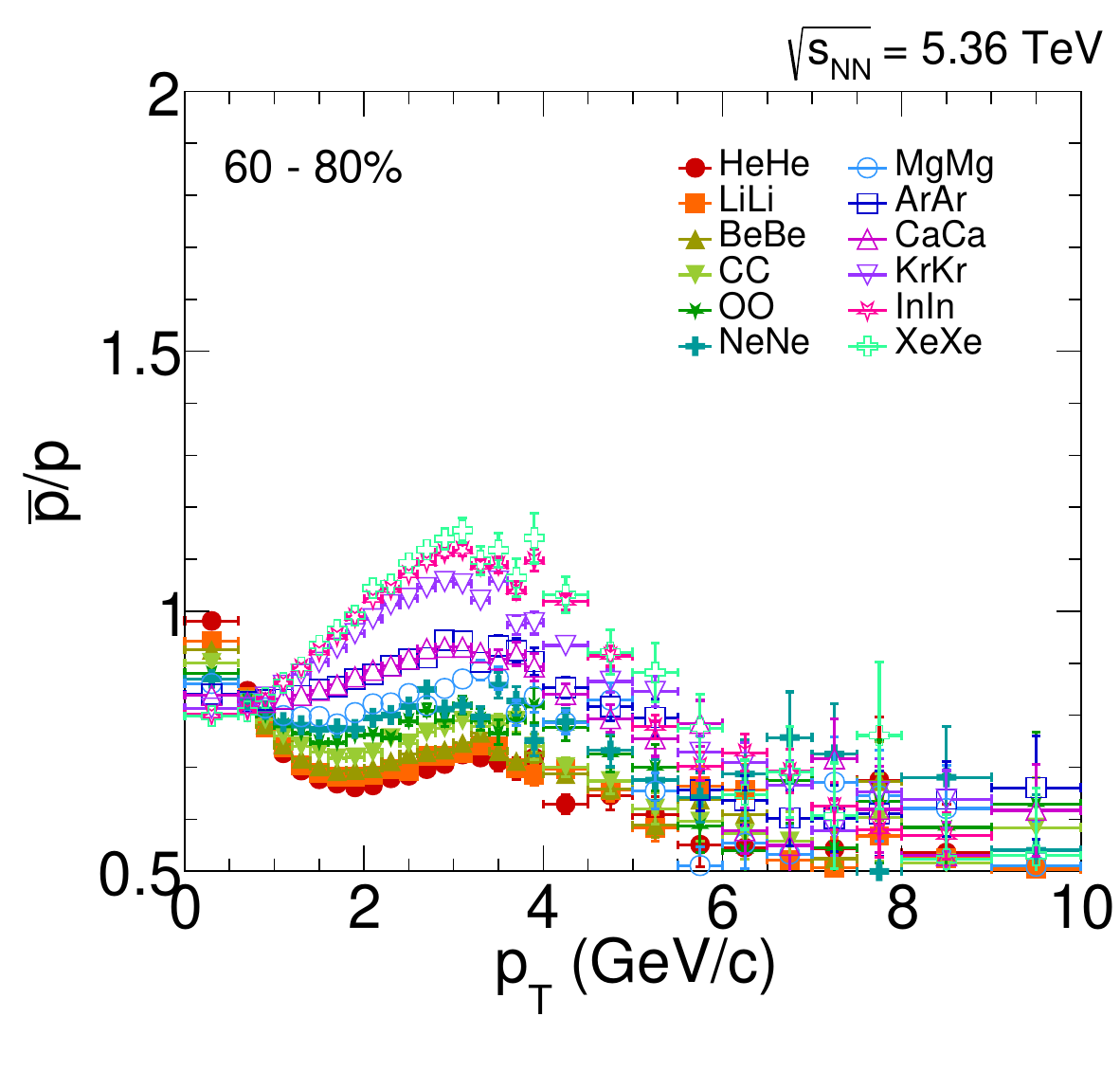} 
\includegraphics[width=0.19\linewidth]{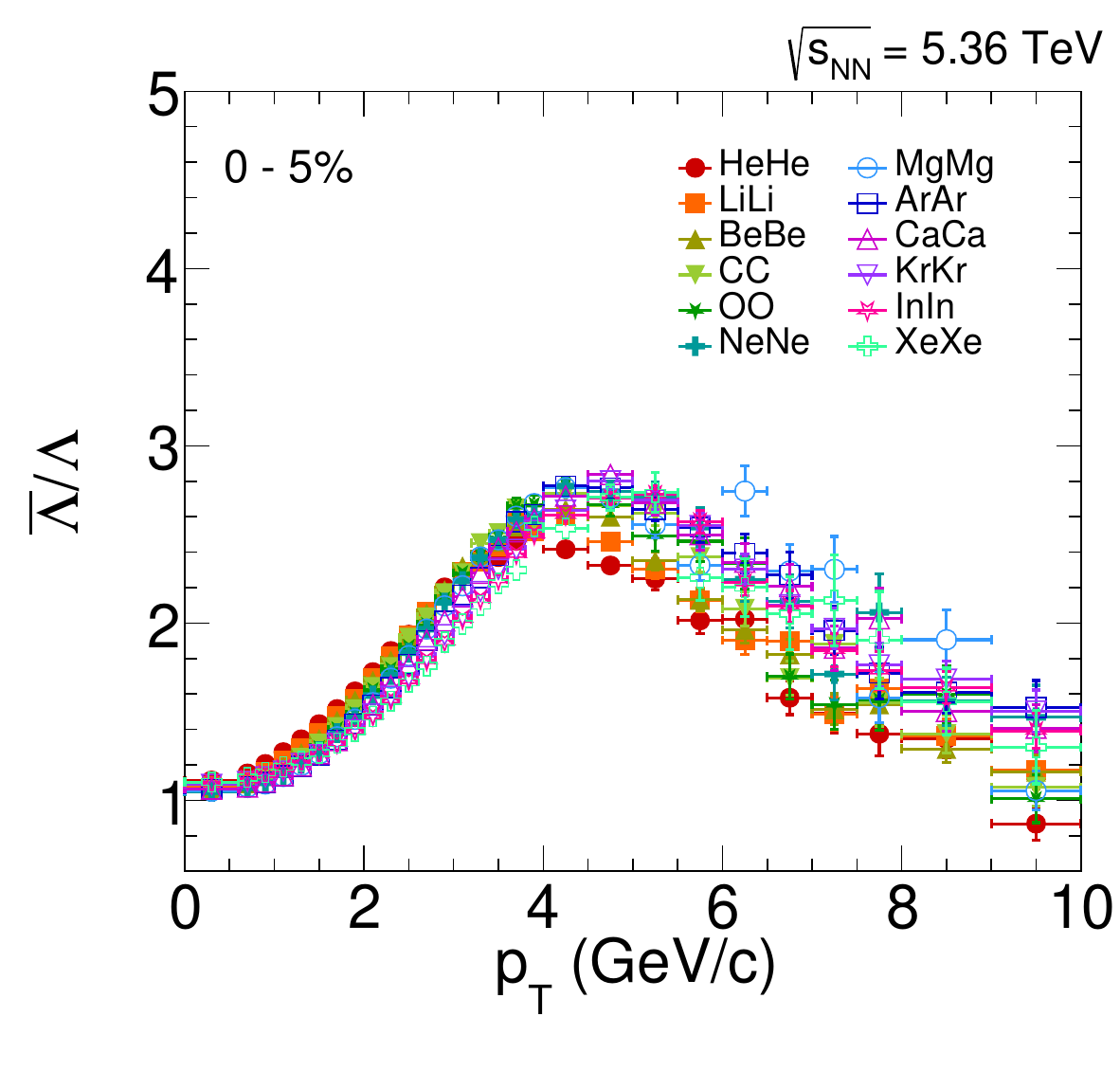}
\includegraphics[width=0.19\linewidth]{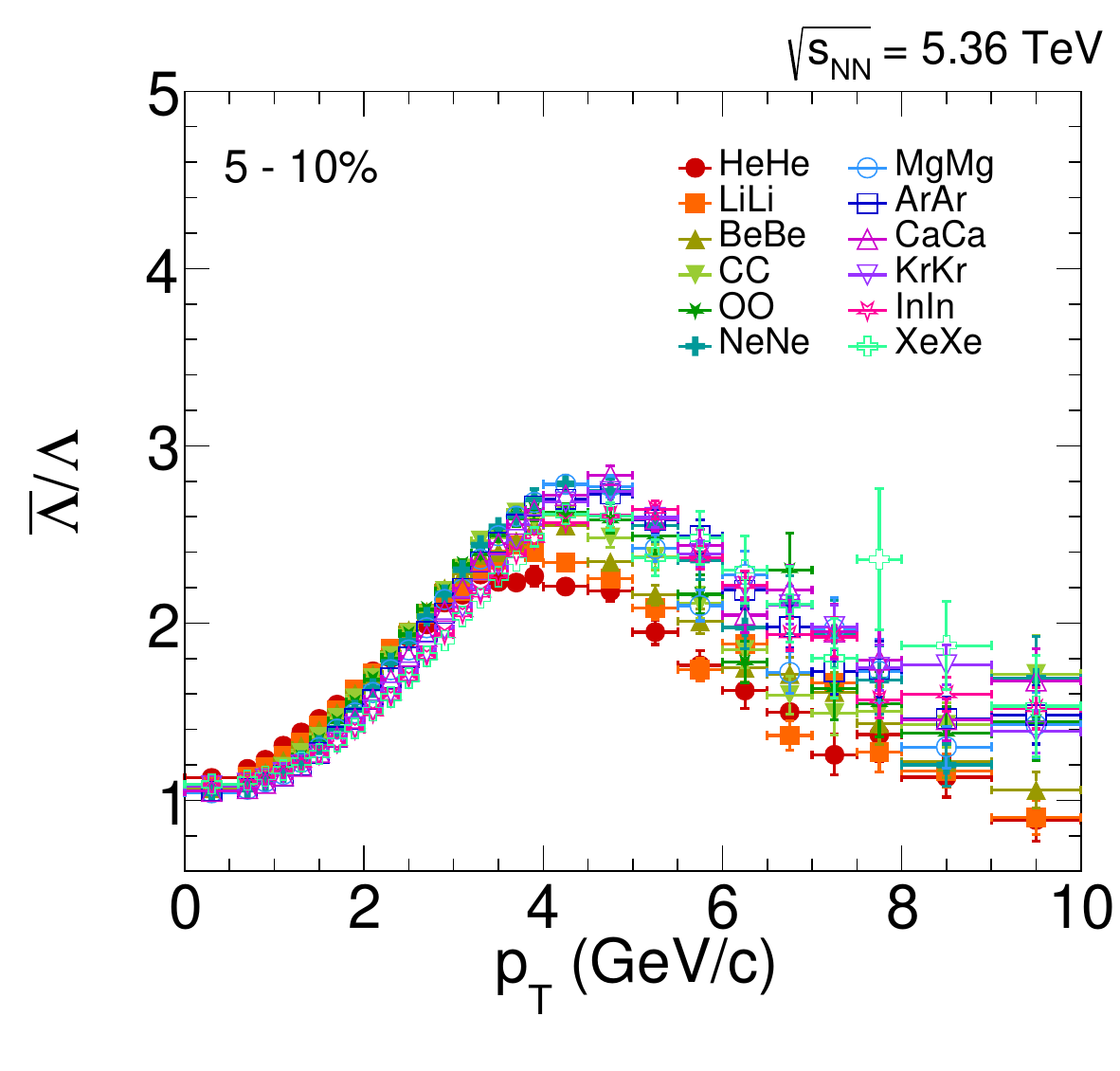} 
\includegraphics[width=0.19\linewidth]{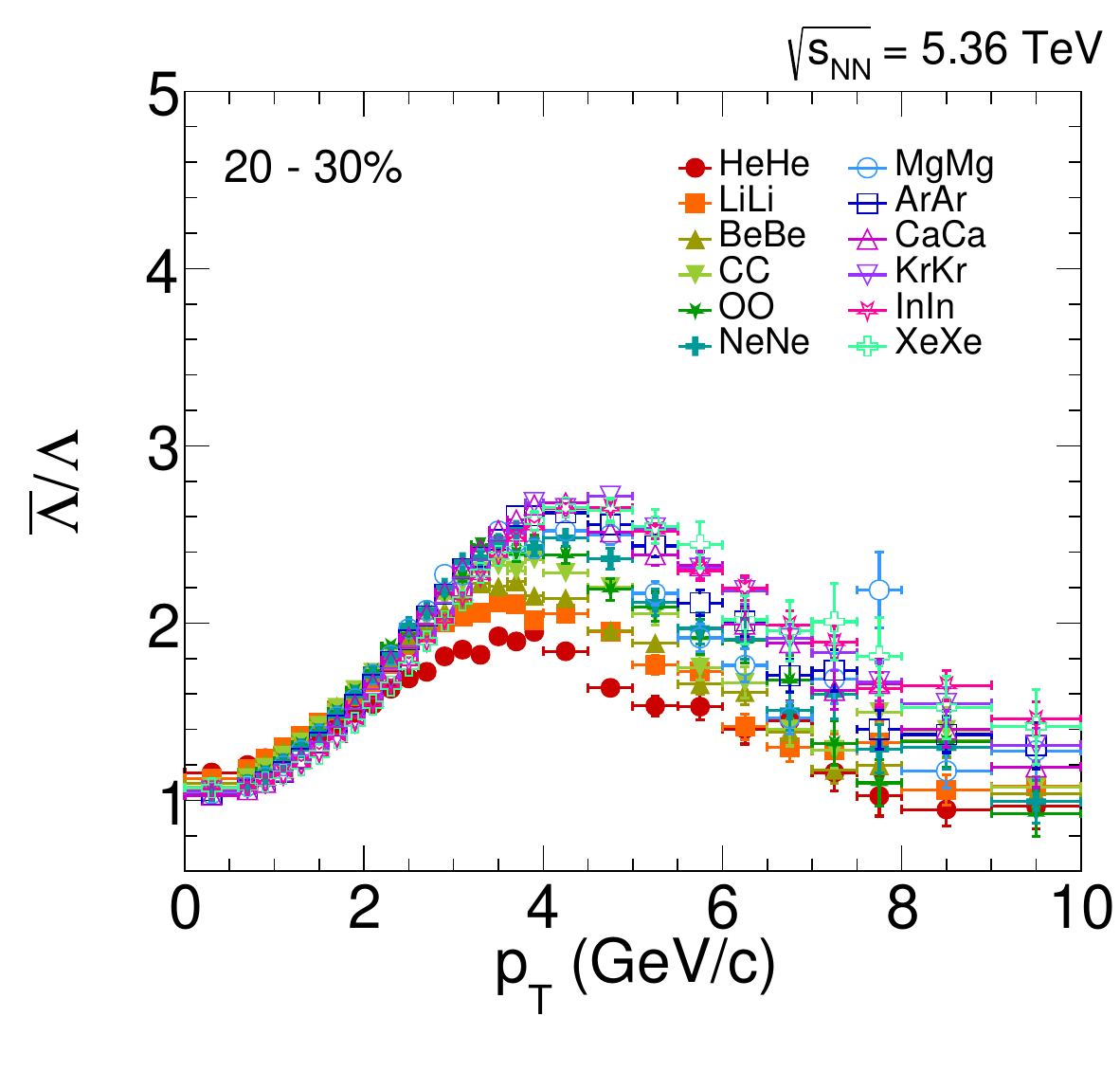} 
\includegraphics[width=0.19\linewidth]{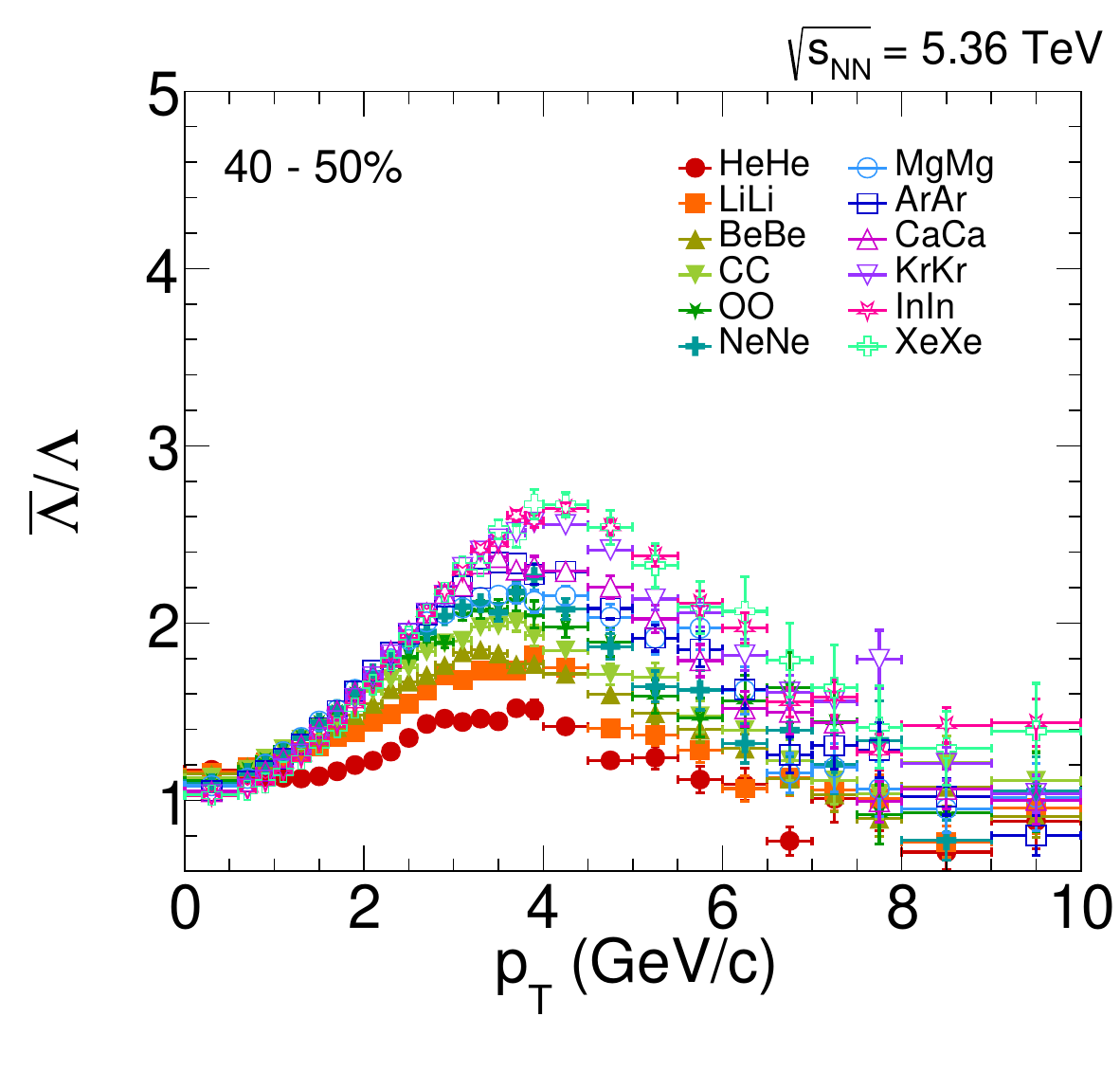} 
\includegraphics[width=0.19\linewidth]{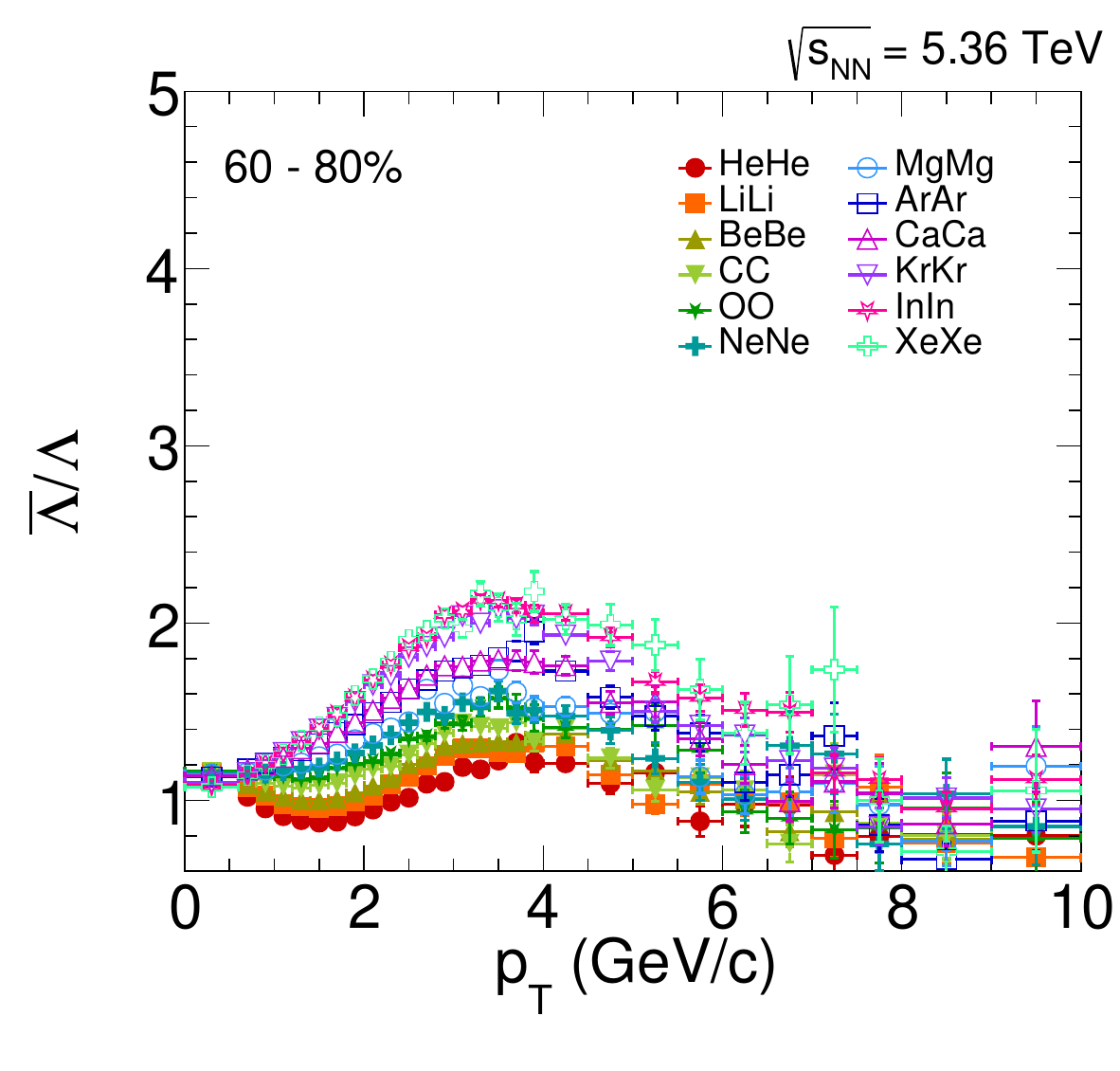} 
\includegraphics[width=0.19\linewidth]{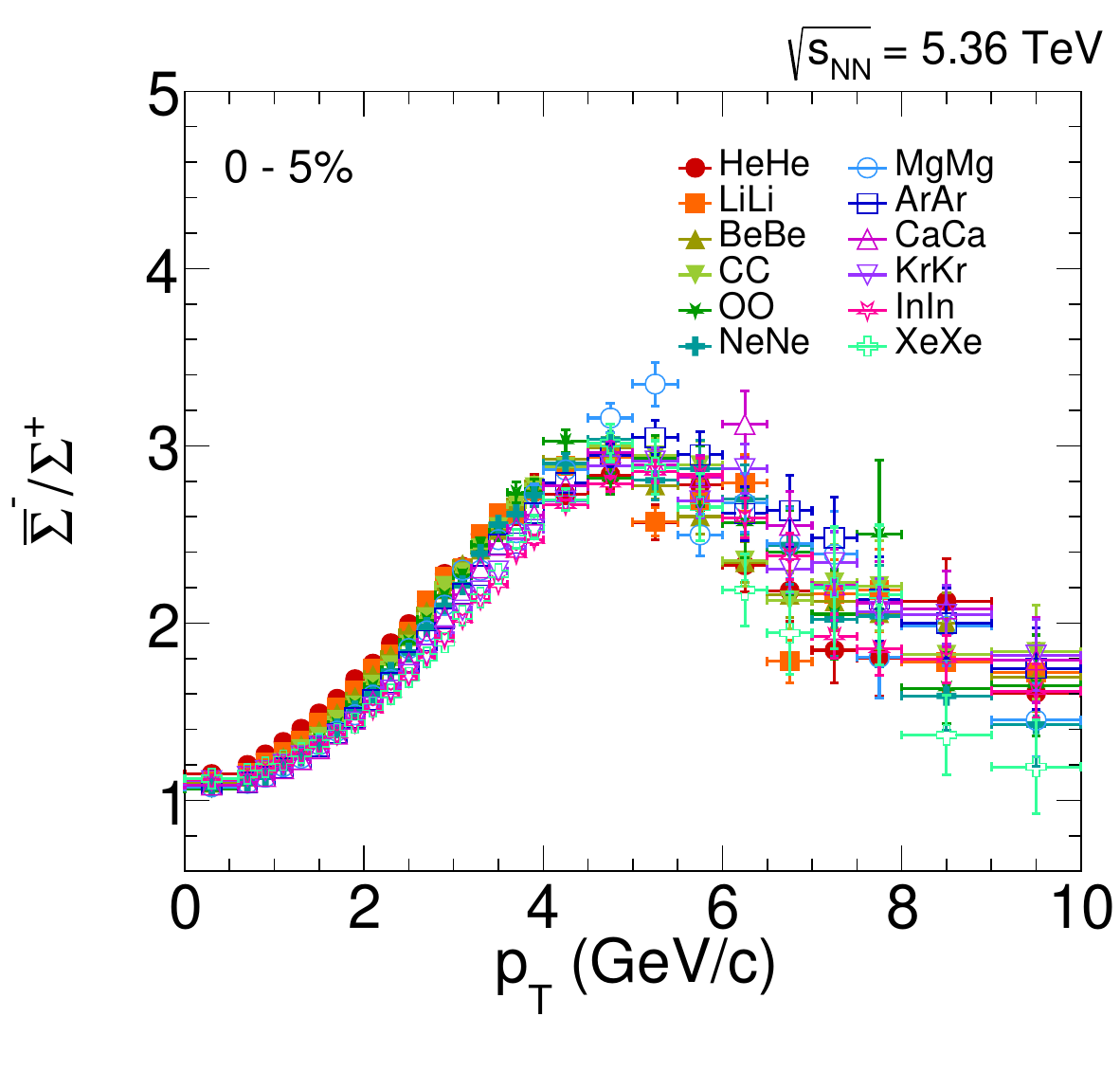}
\includegraphics[width=0.19\linewidth]{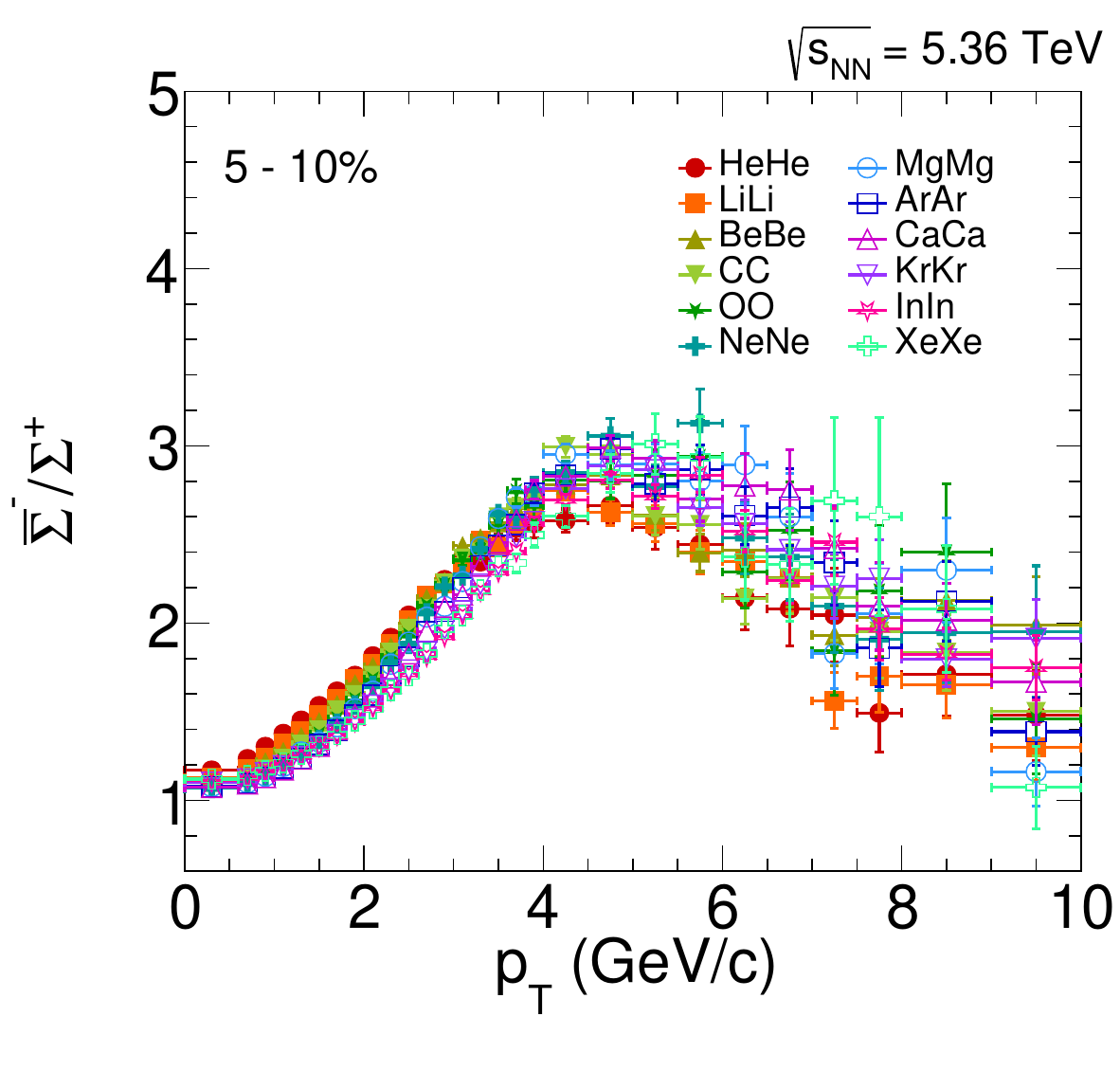} 
\includegraphics[width=0.19\linewidth]{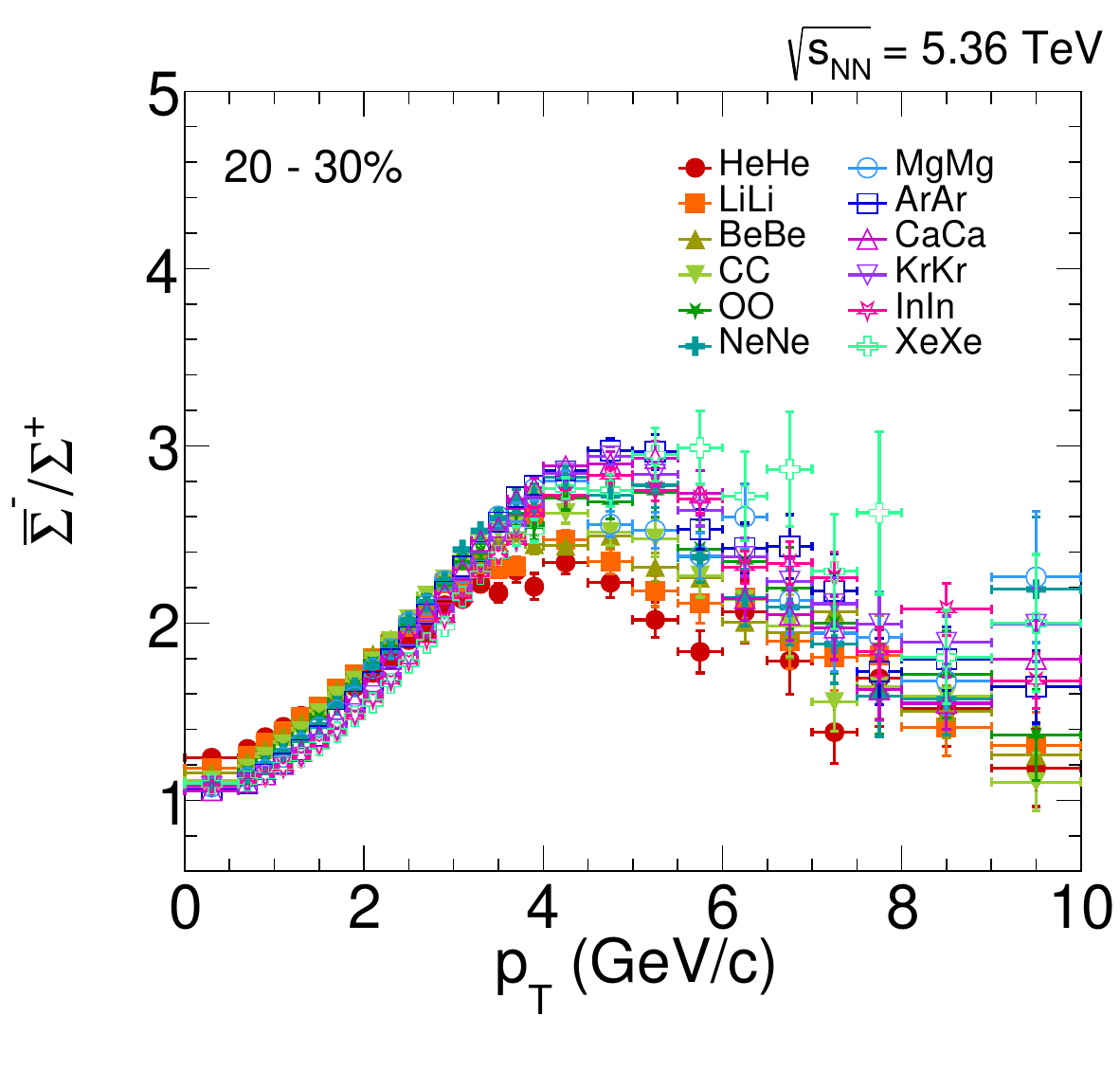} 
\includegraphics[width=0.19\linewidth]{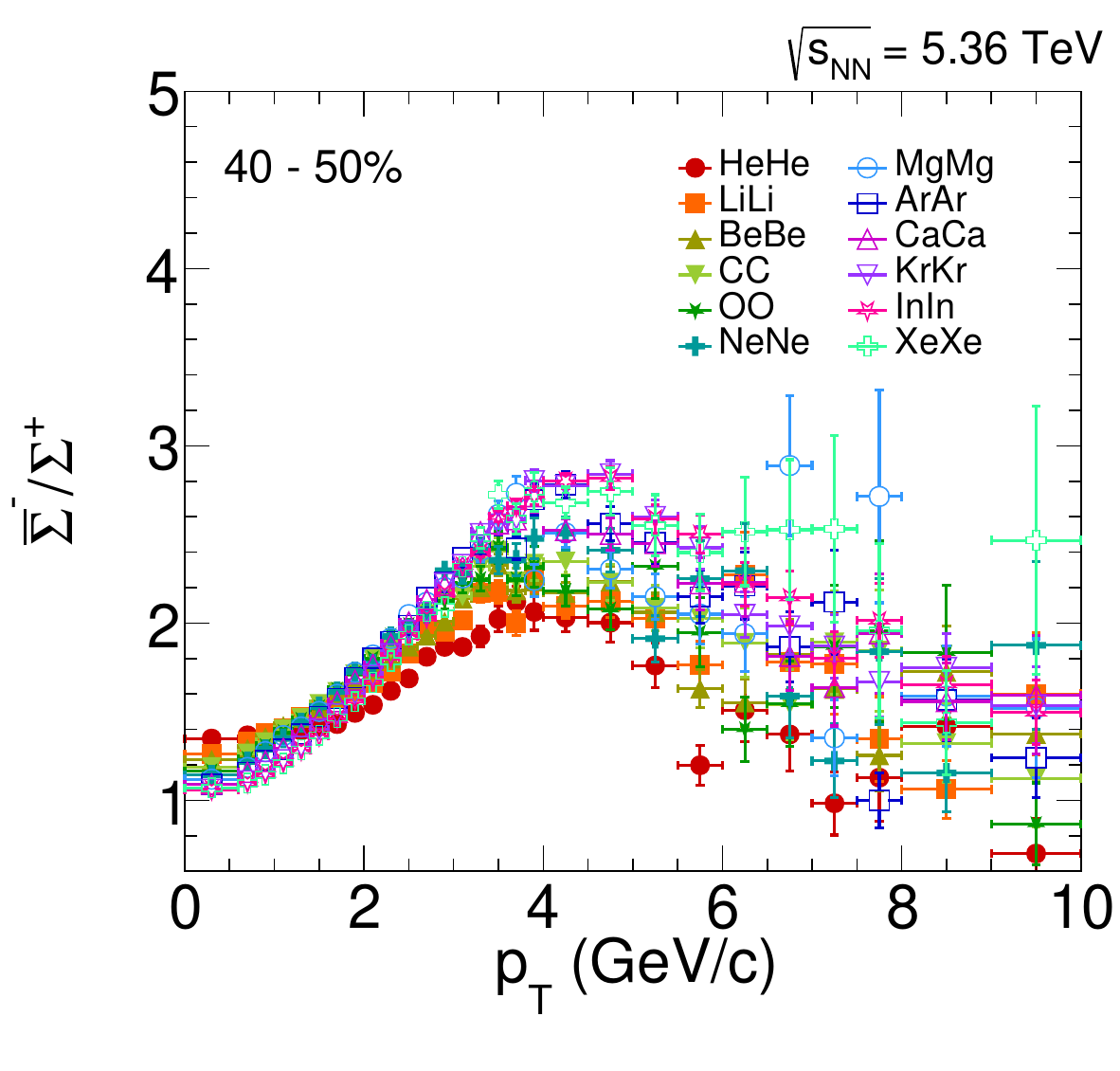} 
\includegraphics[width=0.19\linewidth]{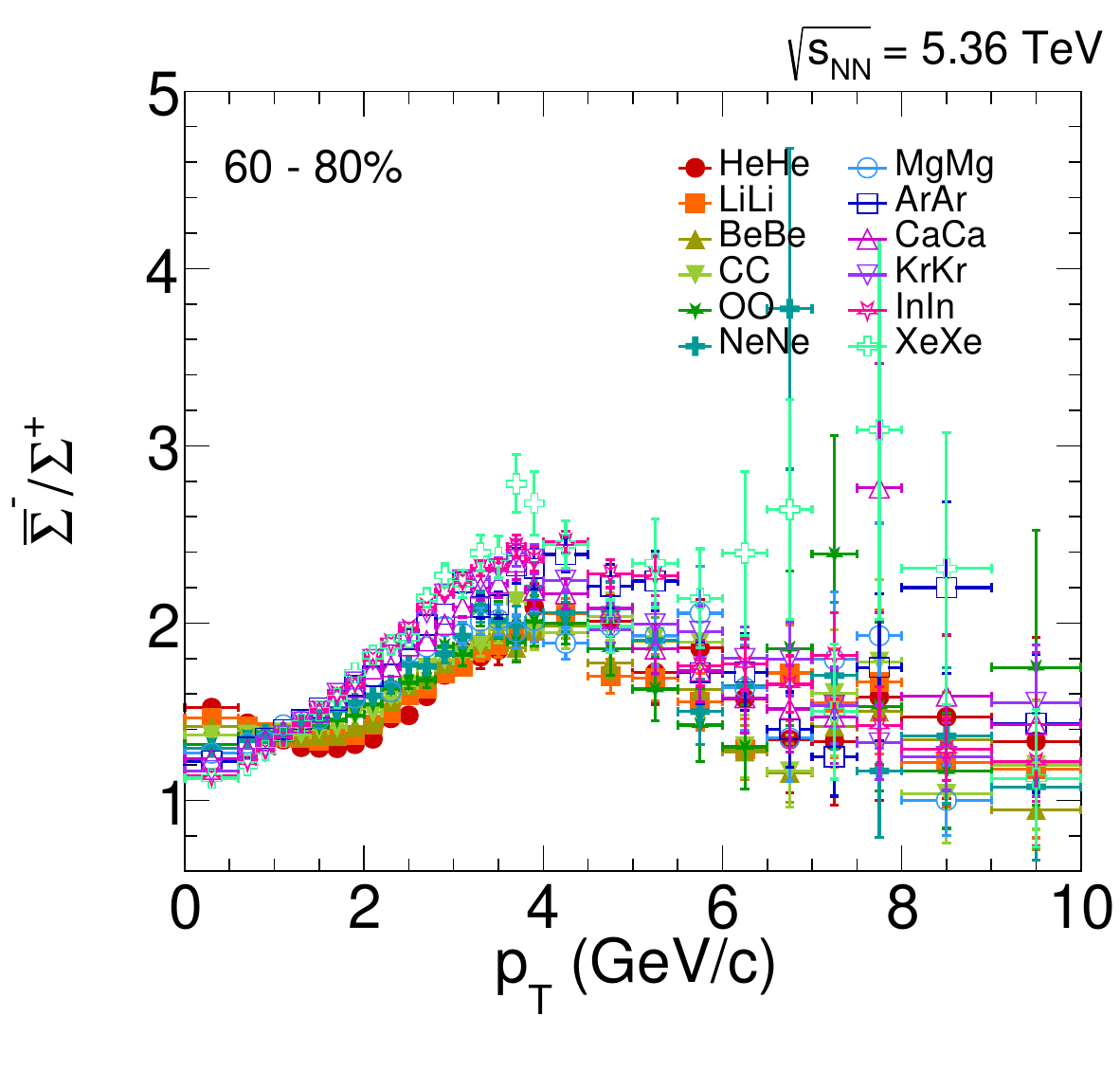} 
\includegraphics[width=0.19\linewidth]{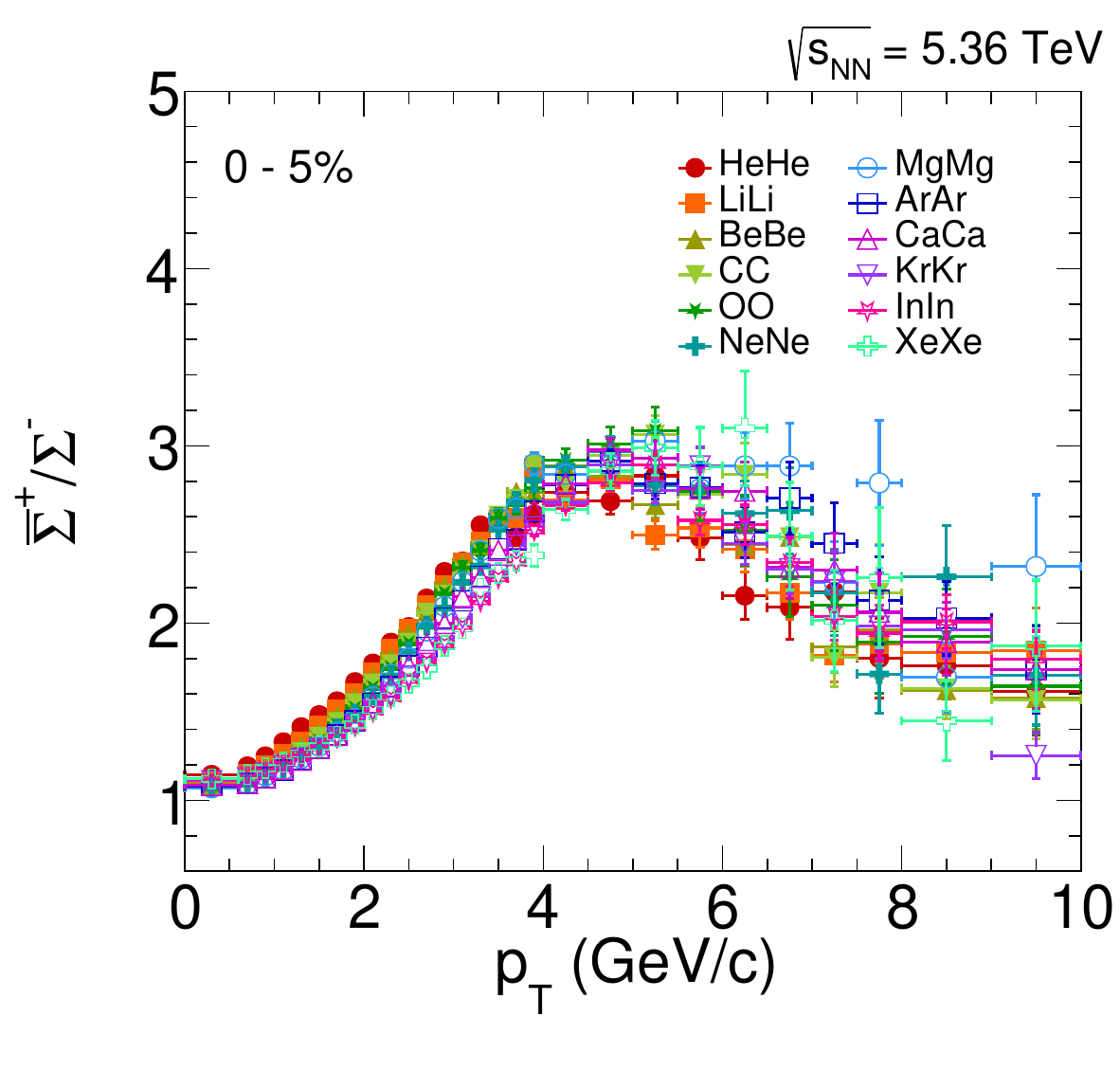}
\includegraphics[width=0.19\linewidth]{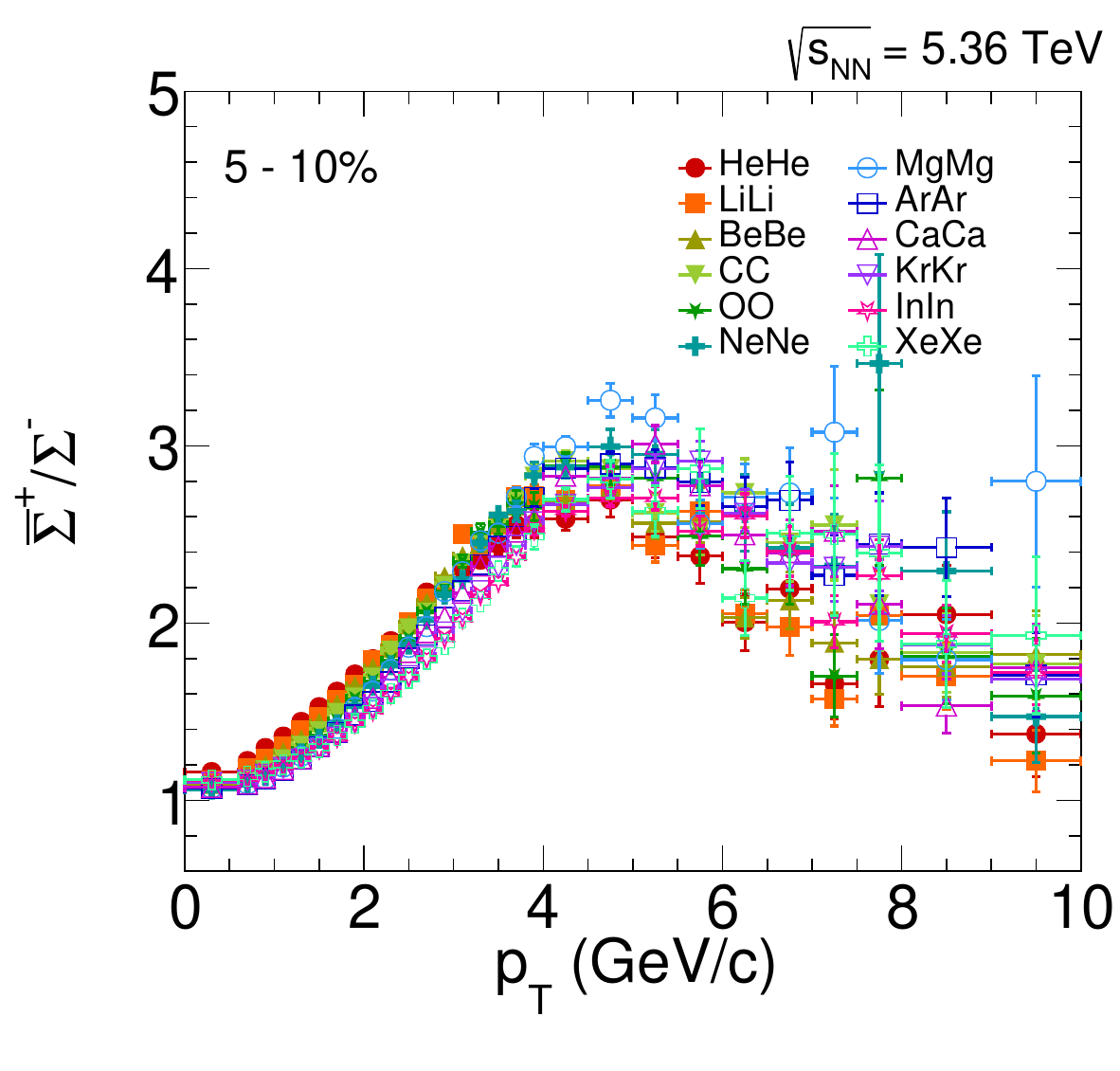} 
\includegraphics[width=0.19\linewidth]{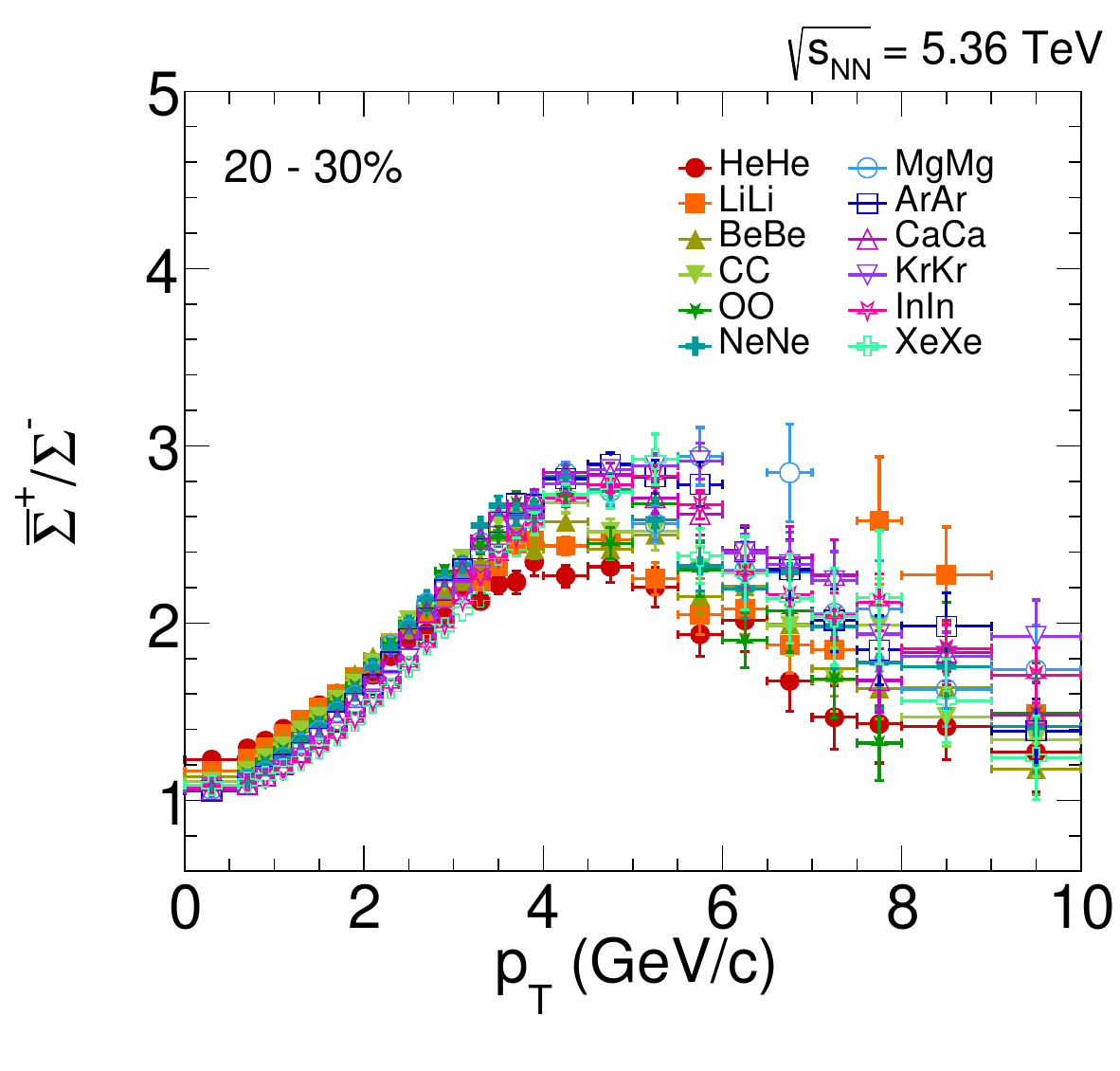} 
\includegraphics[width=0.19\linewidth]{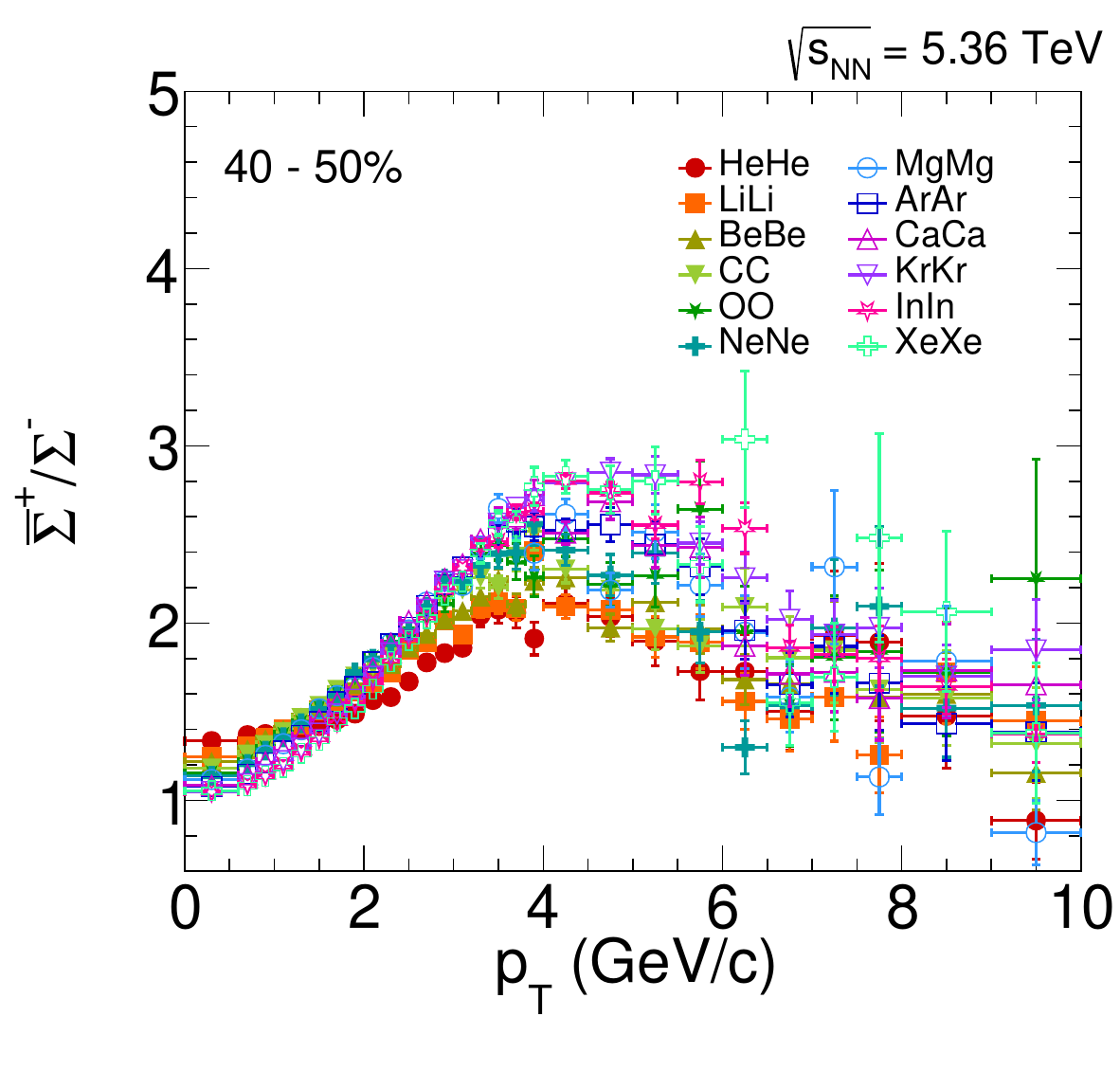} 
\includegraphics[width=0.19\linewidth]{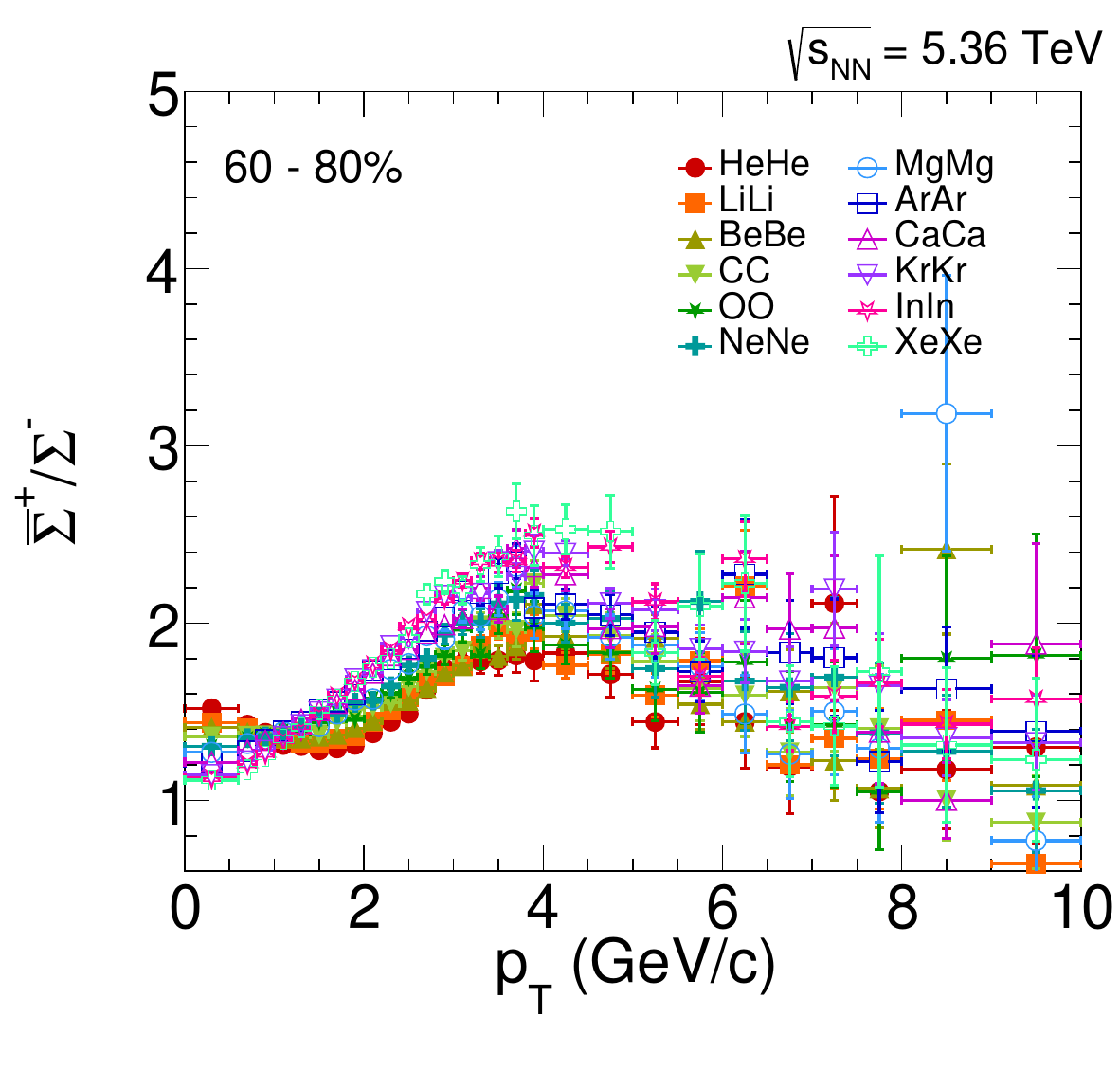} 
\includegraphics[width=0.19\linewidth]{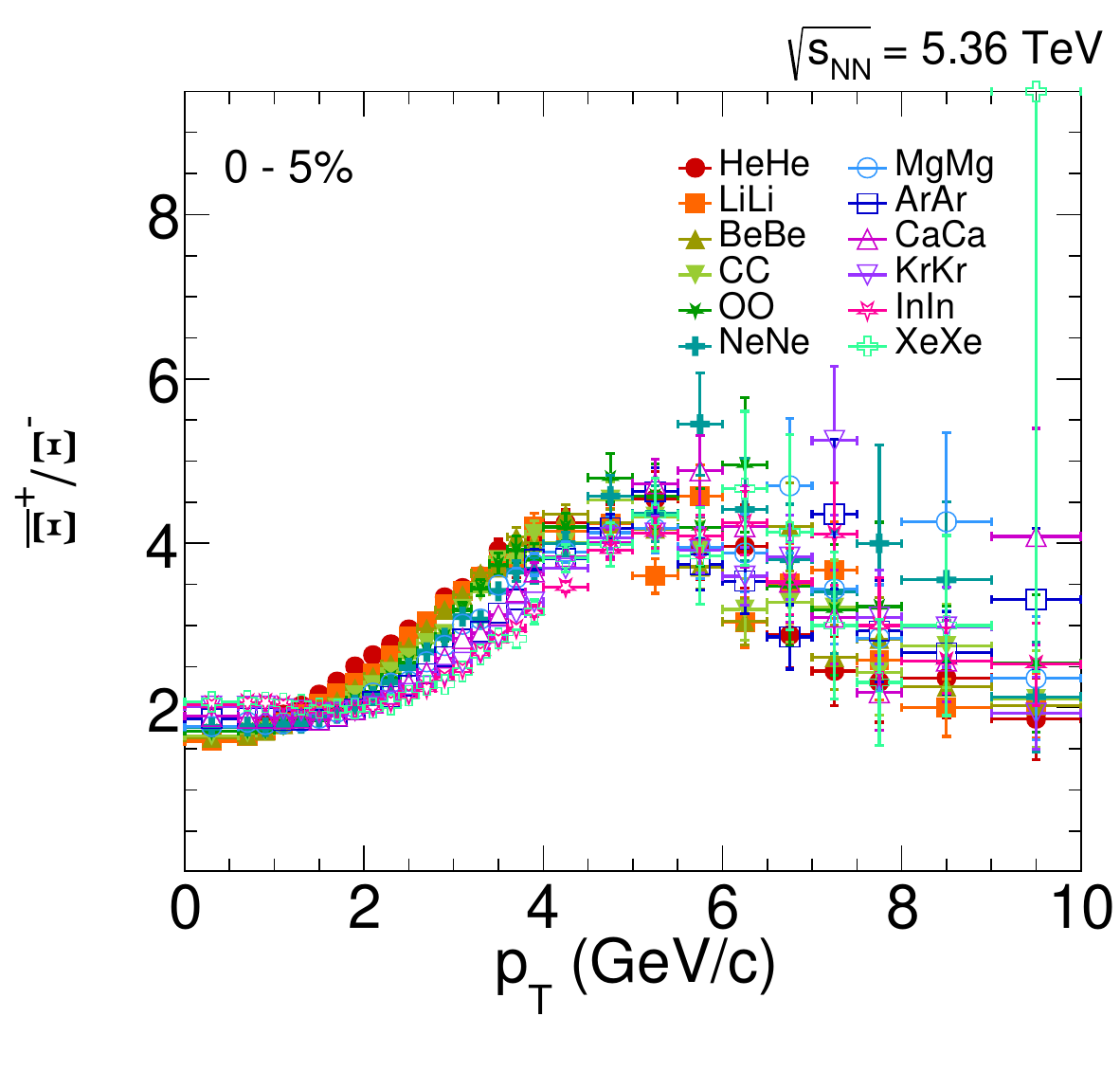}
\includegraphics[width=0.19\linewidth]{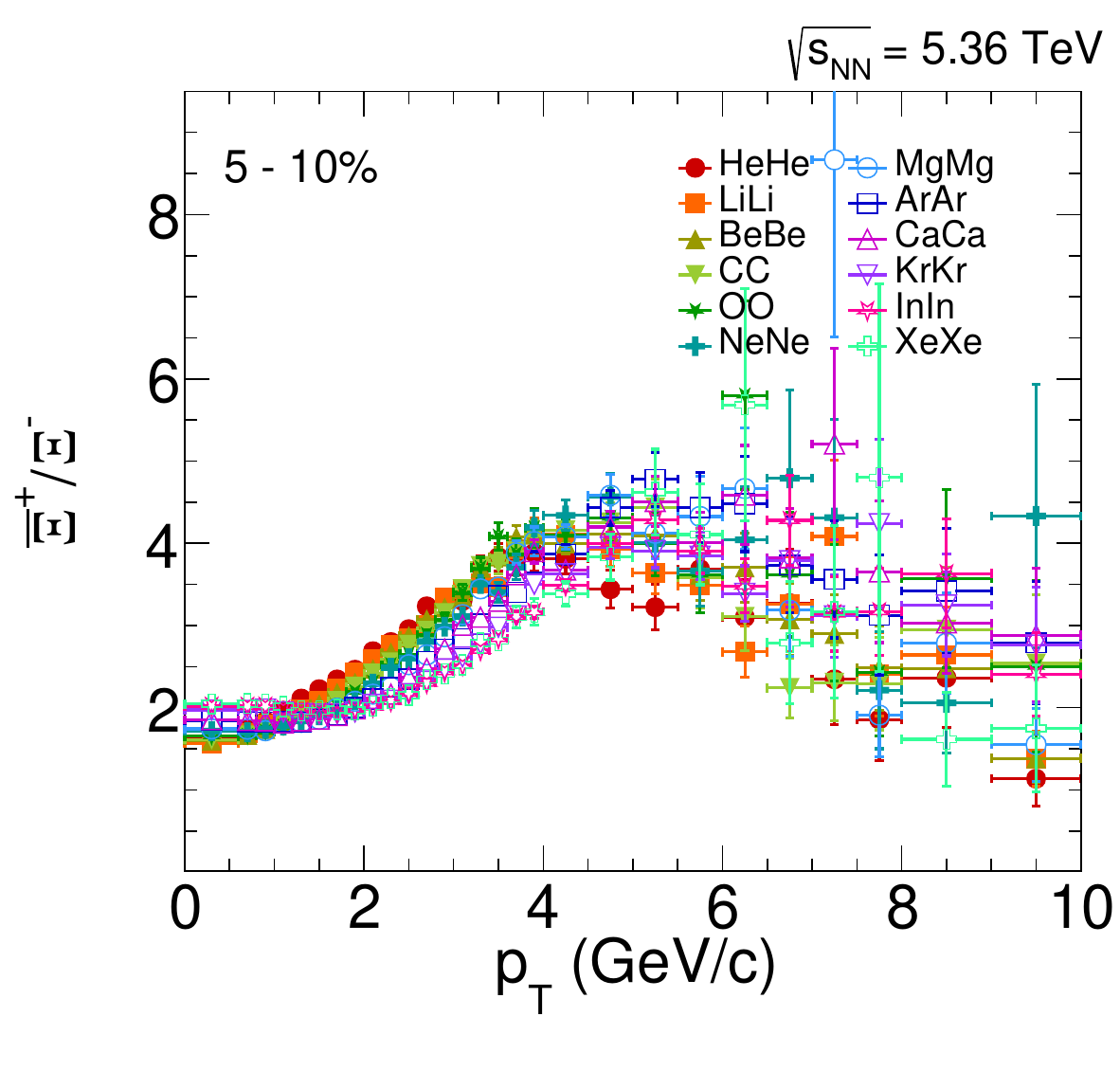} 
\includegraphics[width=0.19\linewidth]{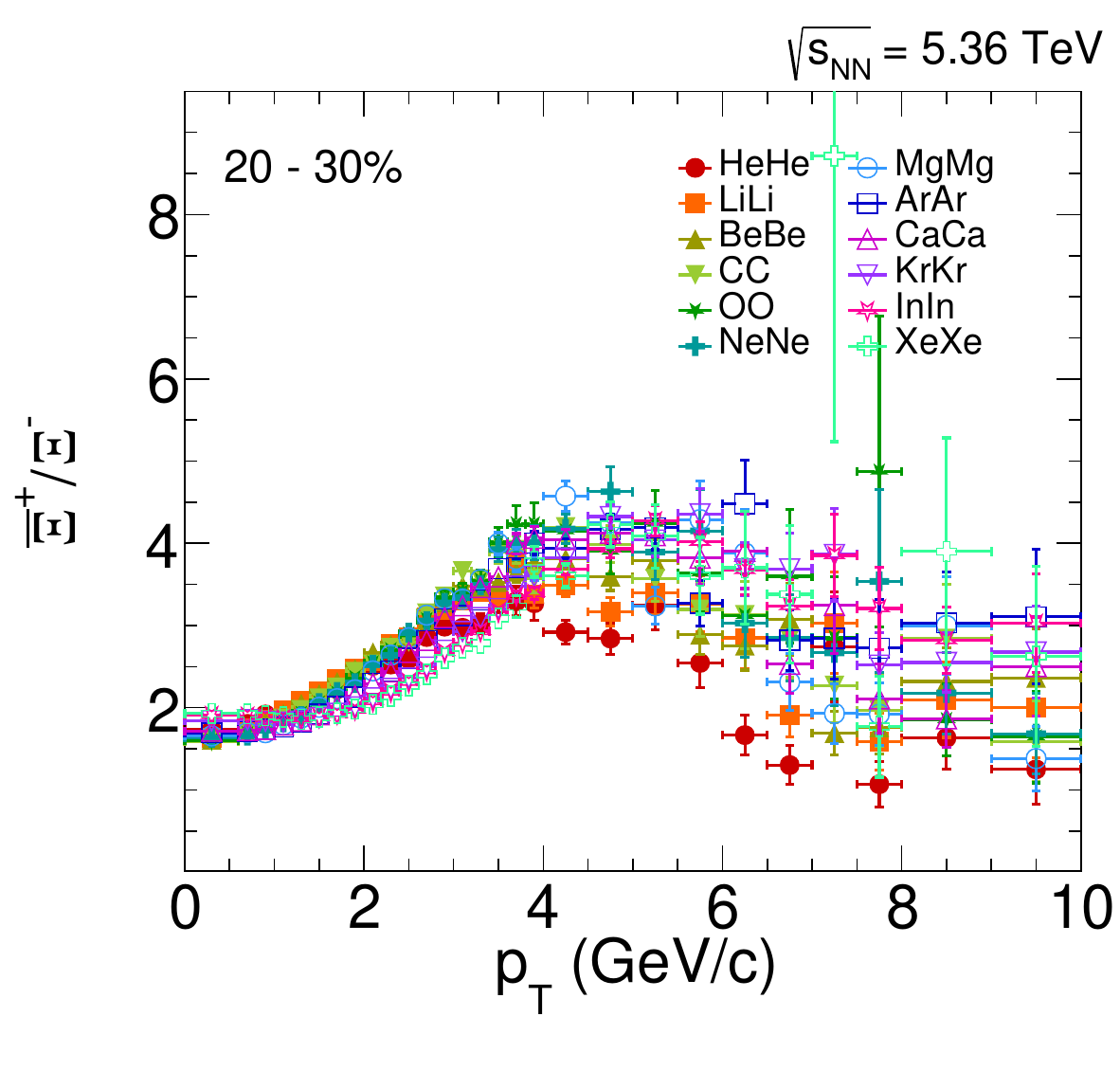} 
\includegraphics[width=0.19\linewidth]{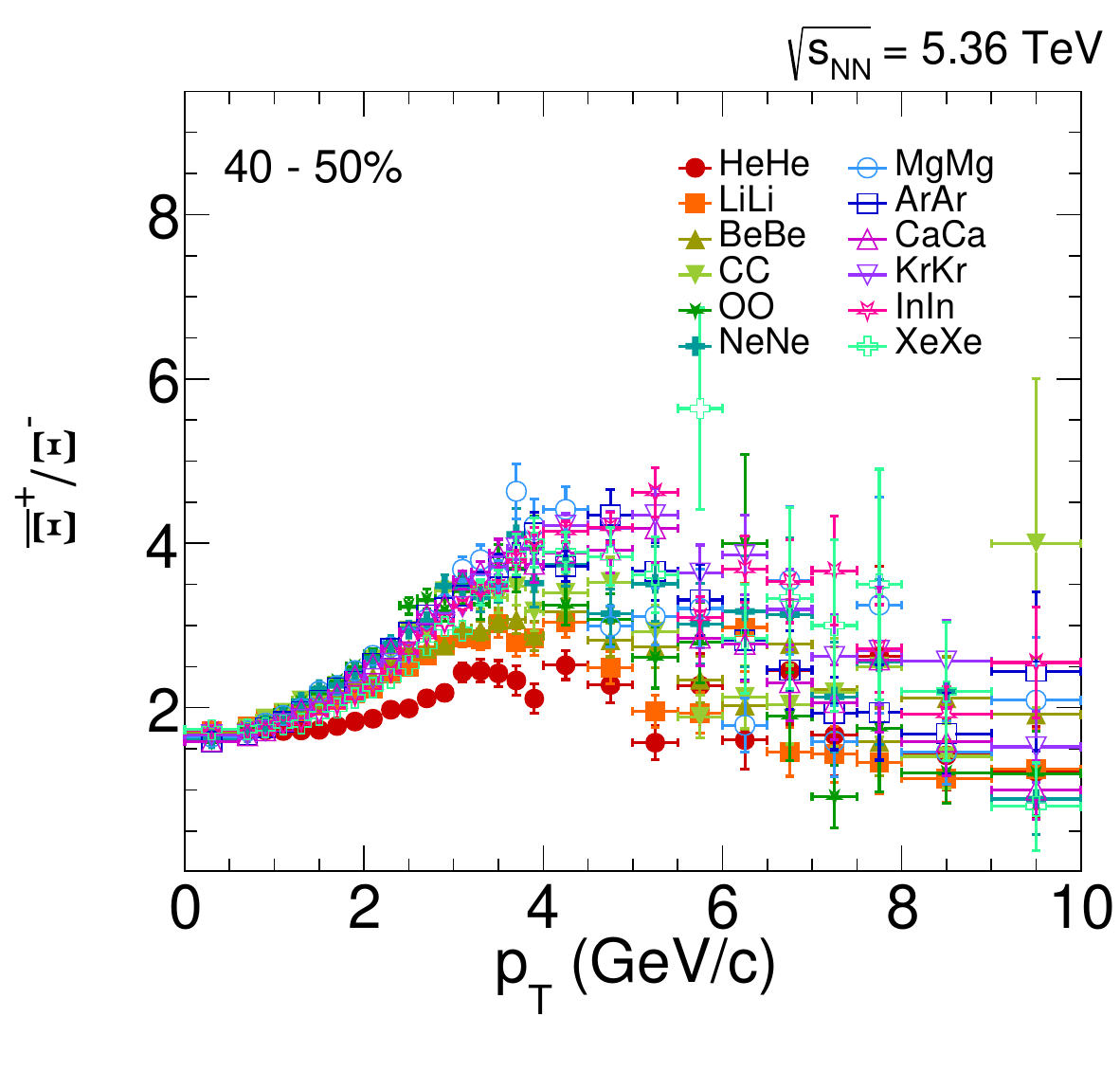} 
\includegraphics[width=0.19\linewidth]{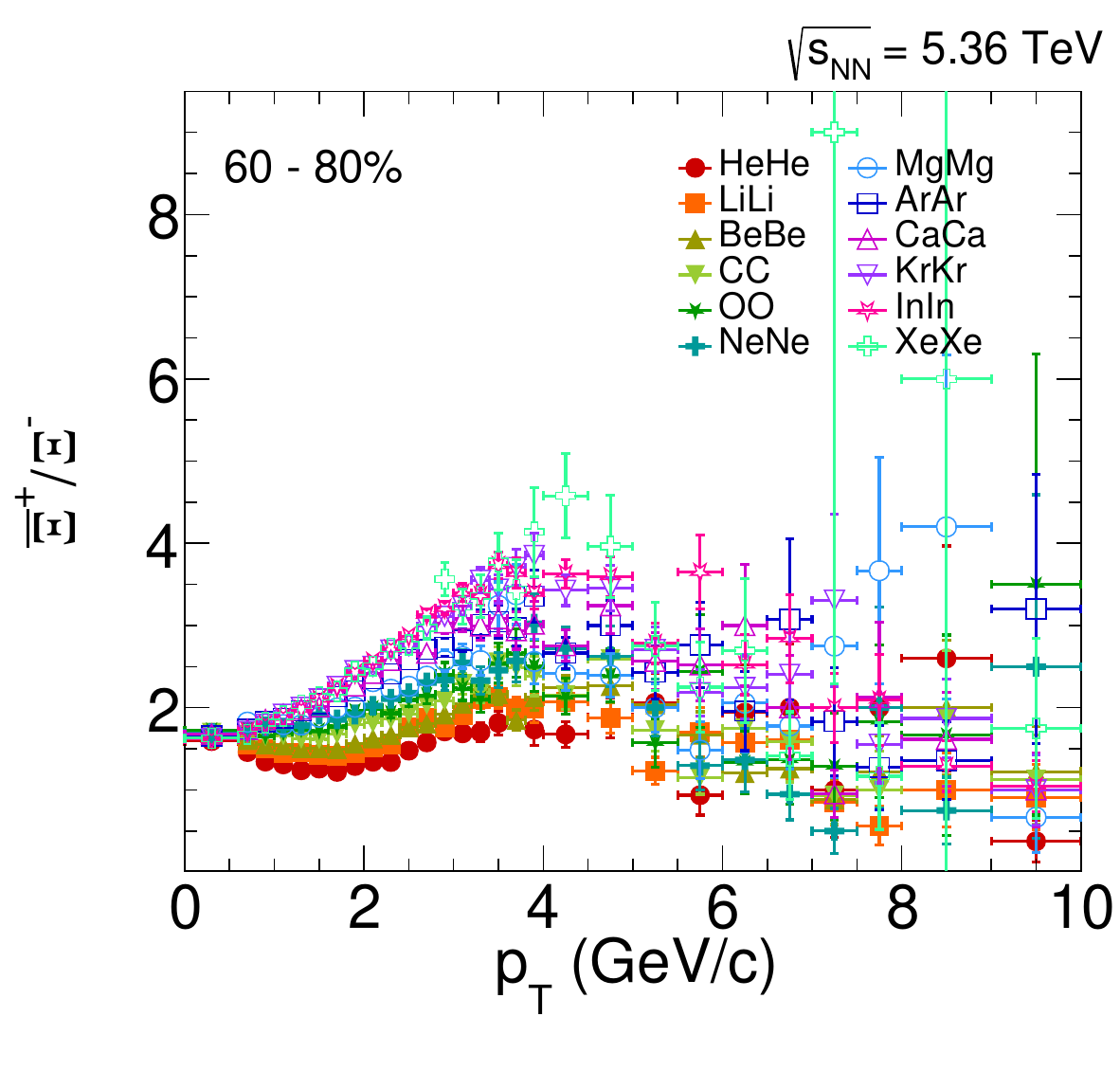} 
\includegraphics[width=0.19\linewidth]{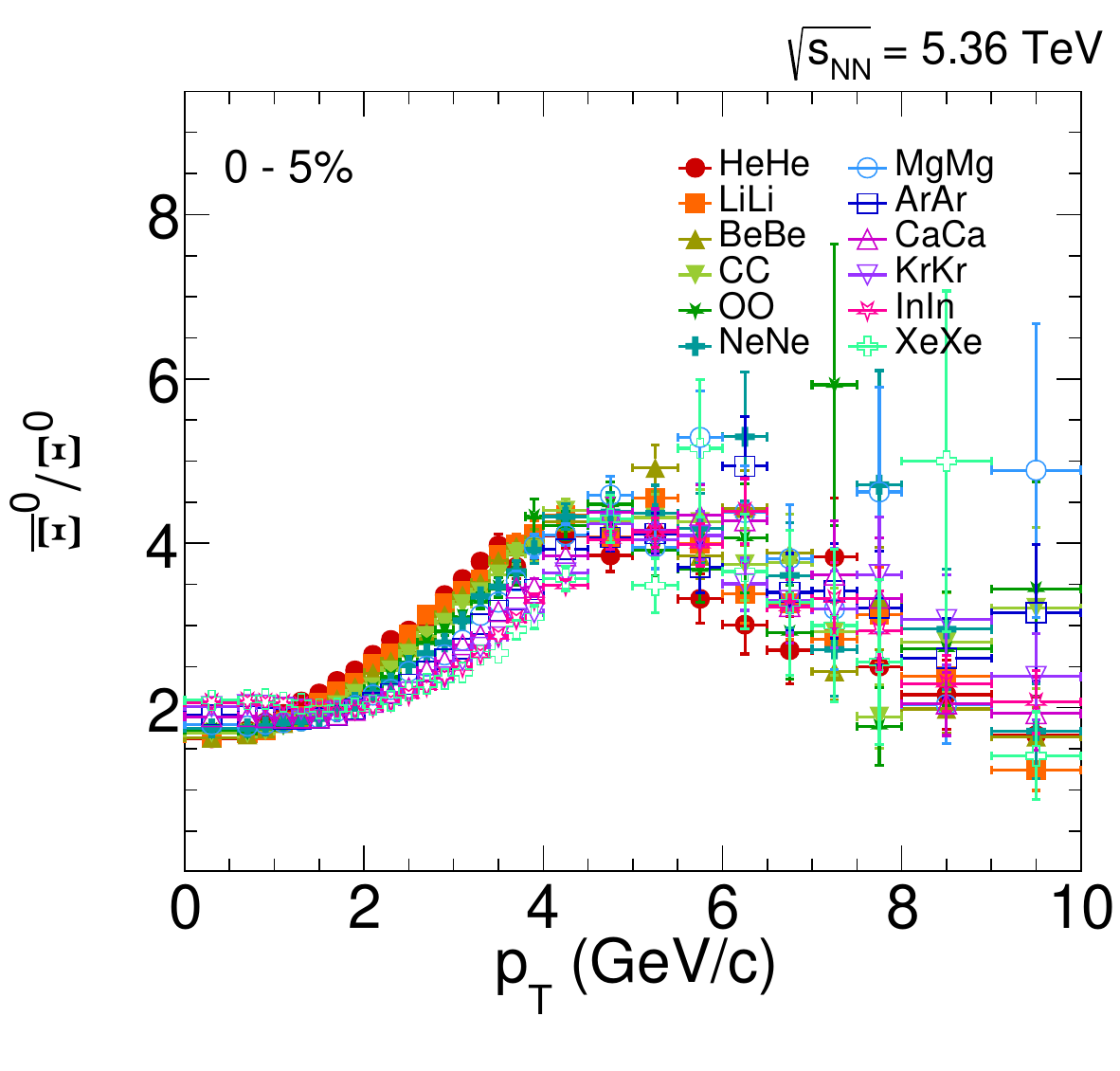}
\includegraphics[width=0.19\linewidth]{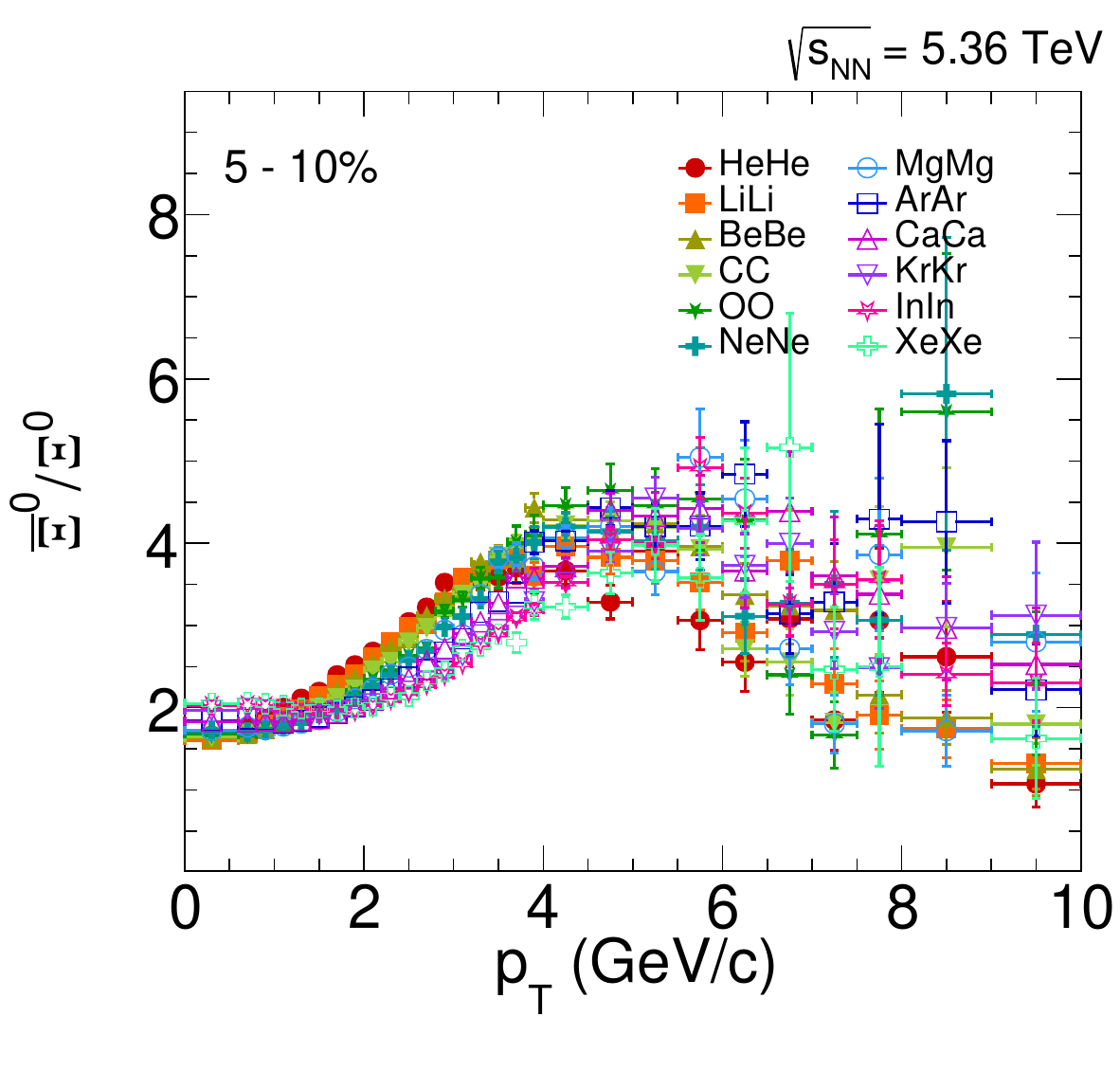} 
\includegraphics[width=0.19\linewidth]{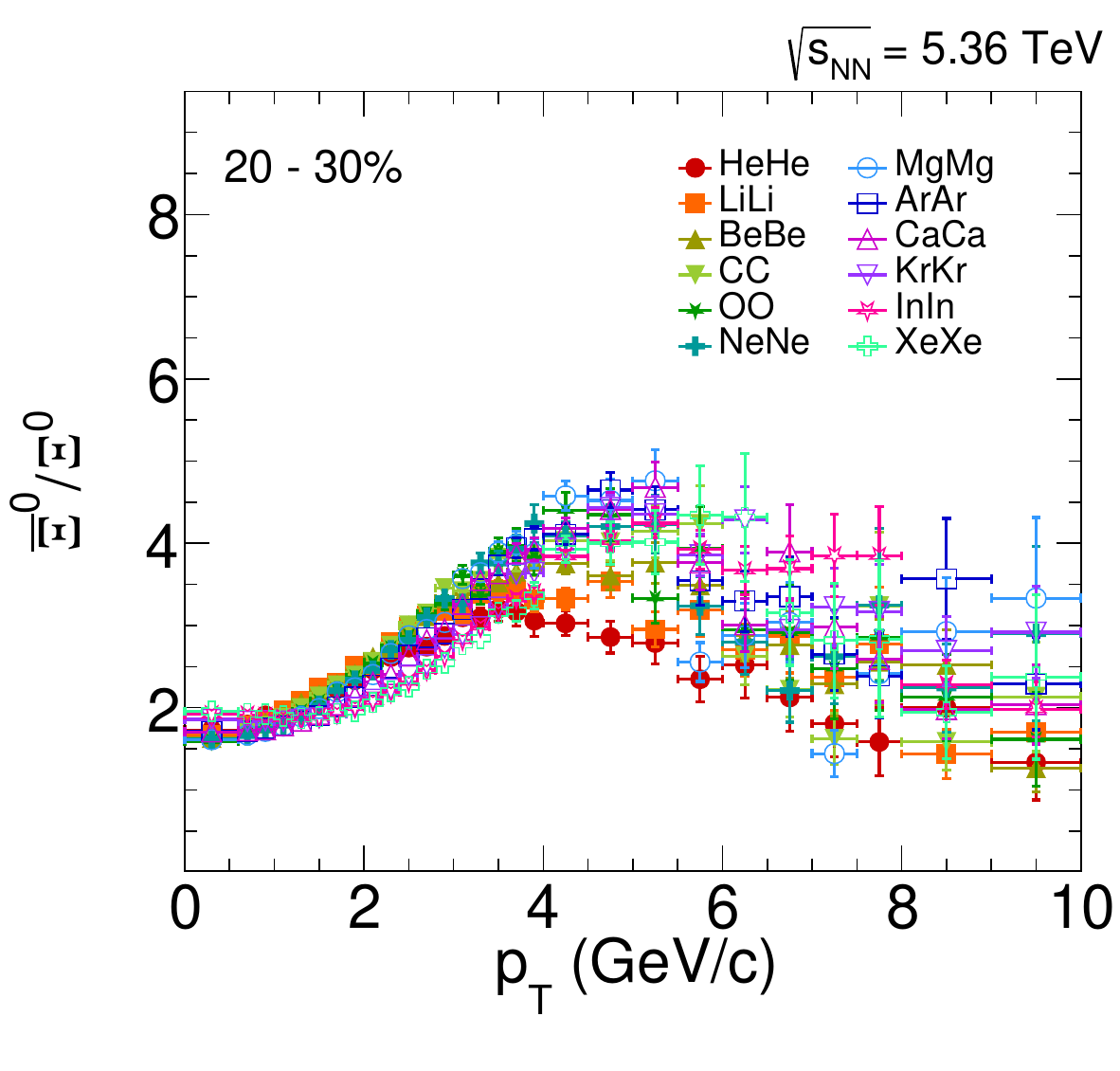} 
\includegraphics[width=0.19\linewidth]{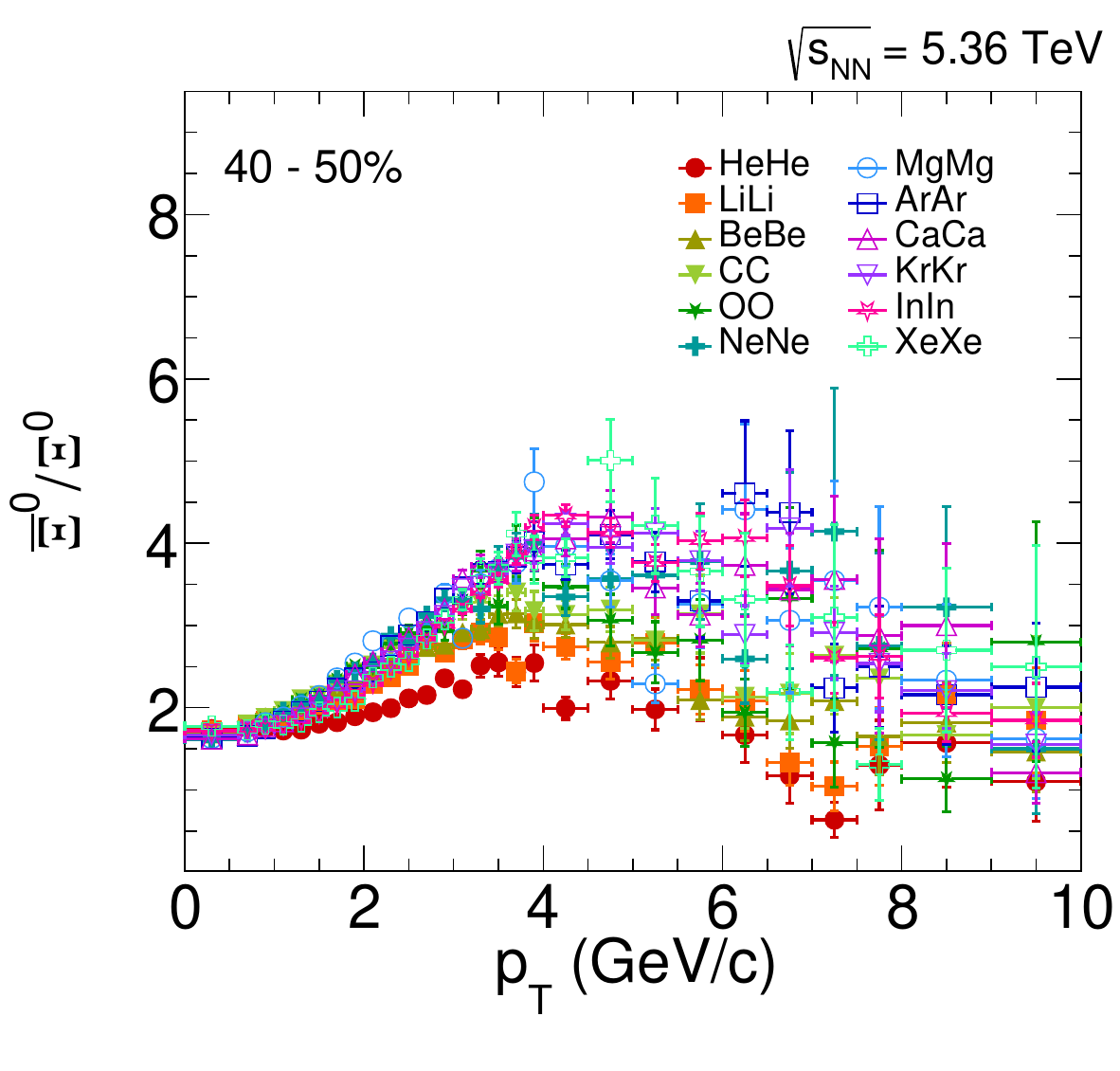} 
\includegraphics[width=0.19\linewidth]{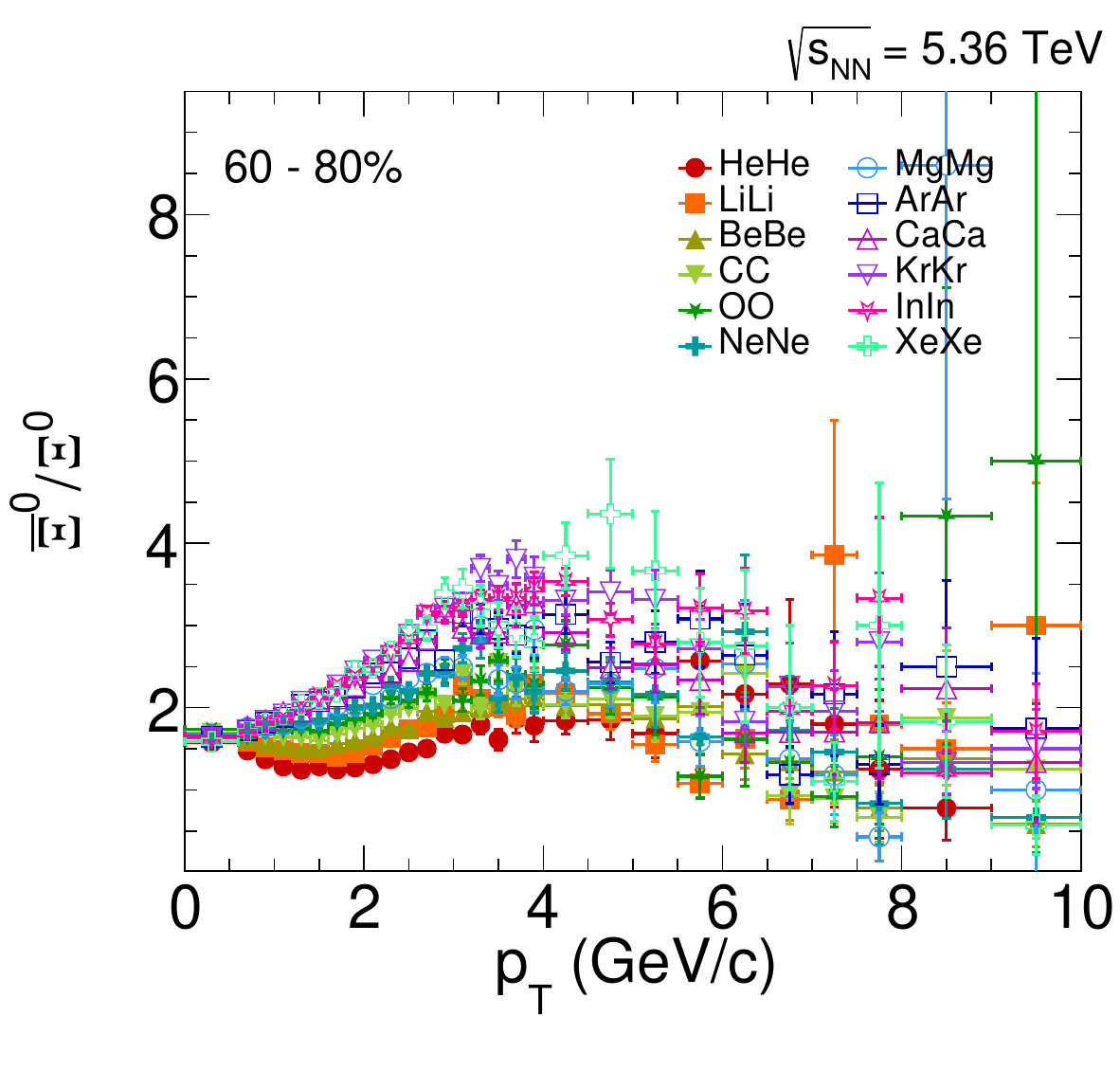} 
\caption{Antiparticle to particle ratios as a function of transverse momentum for the selected centrality classes in the collision systems HeHe, LiLi, BeBe, CC, OO, NeNe, MgMg, ArAr, CaCa, KrKr, InIn and XeXe at $\sqrt{s_{NN}}=5.36$~TeV. The ratios shown are $\pi^-/\pi^+$, $K^-/K^+$, $\bar{p}/p$, $\Lambda/\bar{\Lambda}$, $\Sigma/\bar{\Sigma}$ and $\Xi/\bar{\Xi}$.}
\label{fig:particleRatios_pT} 
\end{figure}

The transverse momentum dependence of the particle ratios for the centrality classes 0--5\%, 5--10\%, 20--30\%, 40--50\% and 60--80\% is shown in Fig.~\ref{fig:particleRatios_pT}. The figure presents the antiparticle to particle ratios for pions, kaons, protons, $\Lambda$, $\Sigma$ and $\Xi$.

The pion ratio $\pi^-/\pi^+$ remains consistent with unity over the full measured $p_{\mathrm{T}}$ range. The other antiparticle to particle ratios deviate from unity and develop characteristic structures as a function of $p_{\mathrm{T}}$. The $K^-/K^+$ ratio exhibits a peak at intermediate $p_{\mathrm{T}}$ (approximately 1--2\,GeV/$c$). The proton ratio $p/\bar{p}$ shows a broader peak at higher $p_{\mathrm{T}}$ (approximately 2--5\,GeV/$c$). The $\Lambda/\bar{\Lambda}$, $\Sigma/\bar{\Sigma}$ and $\Xi/\bar{\Xi}$ ratios also display peaks whose positions shift systematically with the mass of the baryon.

These peaks arise from the different production mechanisms and spectral shapes of particles and antiparticles, amplified by collective radial expansion. At LHC energies the baryo-chemical potential is very small~\cite{ALICE:2023chemPot}, so the integrated antiparticle to particle ratios remain close to unity. At the differential level, however, the residual net baryon content, mass dependent radial flow and differences in hadronic absorption modify the spectral shapes of particles and antiparticles differently, producing a maximum in the ratio at the $p_{\mathrm{T}}$ where the collective boost is strongest. The location of the maximum increases with particle mass, following the mass ordering expected from a common radial velocity field~\cite{Schnedermann:1993}.

In addition, baryon production at intermediate $p_{\mathrm{T}}$ receives a contribution from quark coalescence, which enhances baryon yields relative to mesons and further accentuates the peak~\cite{Fries:2003,Greco:2003}. At high $p_{\mathrm{T}}$, fragmentation dominates and the ratios approach the values expected from vacuum like production, causing them to fall. These mechanisms have been established in measurements of identified particle spectra and ratios at RHIC and the LHC~\cite{PHENIX:2003,STAR:2004,ALICE:2019identified}. The system size evolution of the intermediate $p_{\mathrm{T}}$ enhancement, from small systems to heavy ions, is reported by ALICE in $pp$, $p$--Pb and Pb--Pb collisions~\cite{ALICE:2013xmt,ALICE:2019identified}.

These features are present in all centrality classes shown in Fig.~\ref{fig:particleRatios_pT}. The magnitude of the peaks increases from the lightest systems (HeHe, LiLi, BeBe) to the heavier systems (KrKr, InIn, XeXe) and is stronger in more central collisions than in peripheral ones, consistent with the growth of the radial flow velocity with system size and density.

\begin{figure}[htbp] 
\centering 
\includegraphics[width=0.19\linewidth]{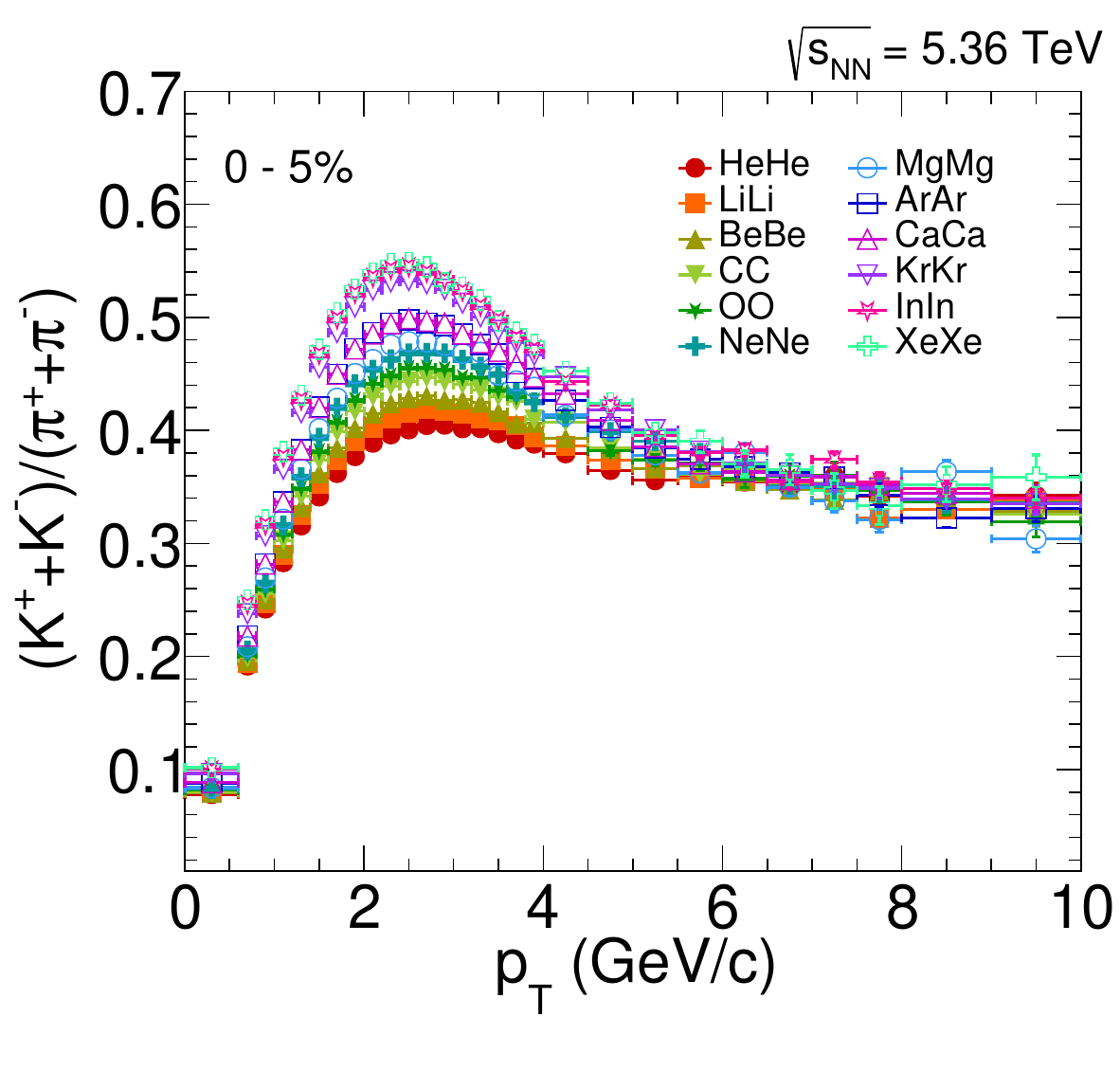} 
\includegraphics[width=0.19\linewidth]{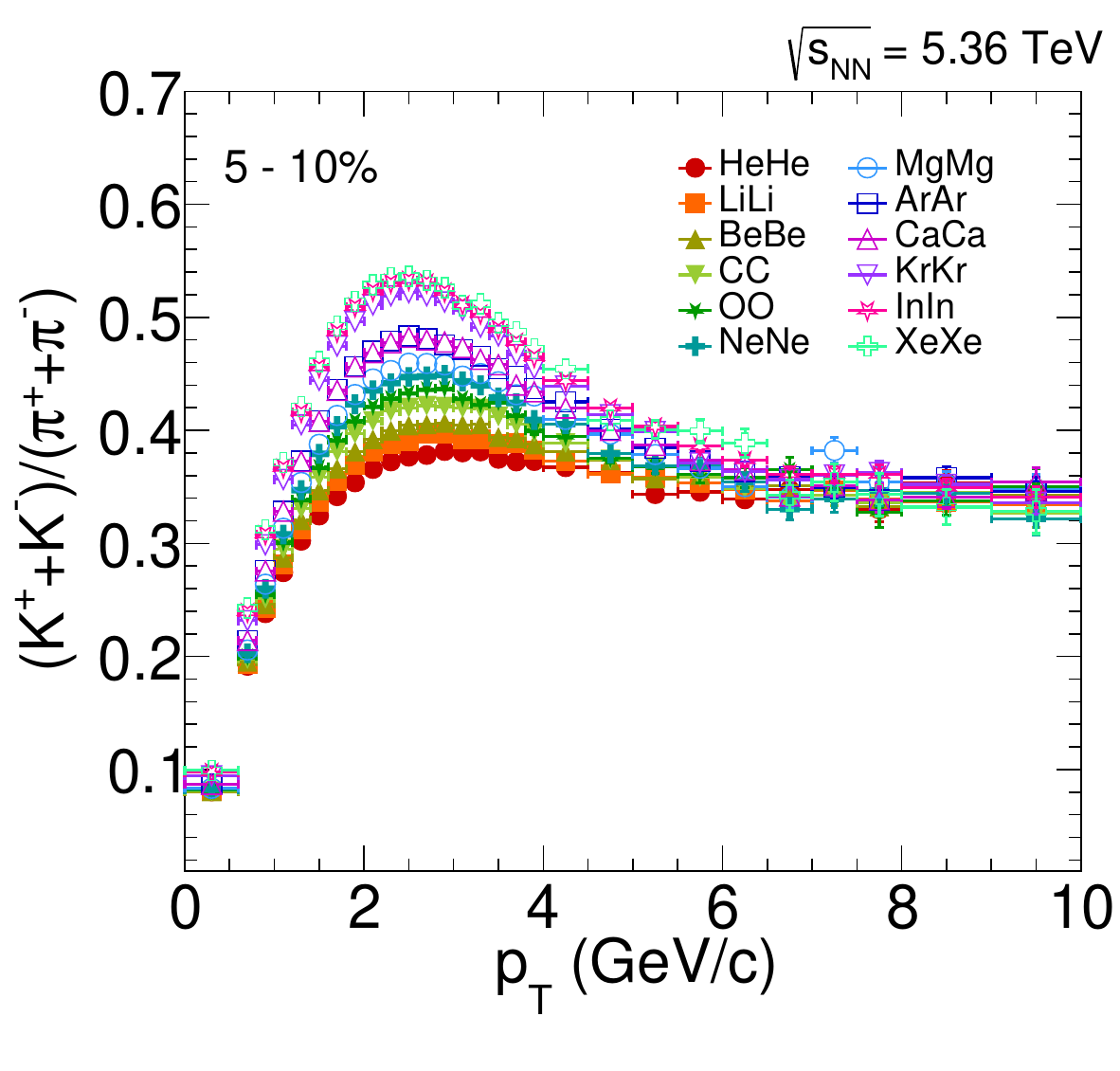} 
\includegraphics[width=0.19\linewidth]{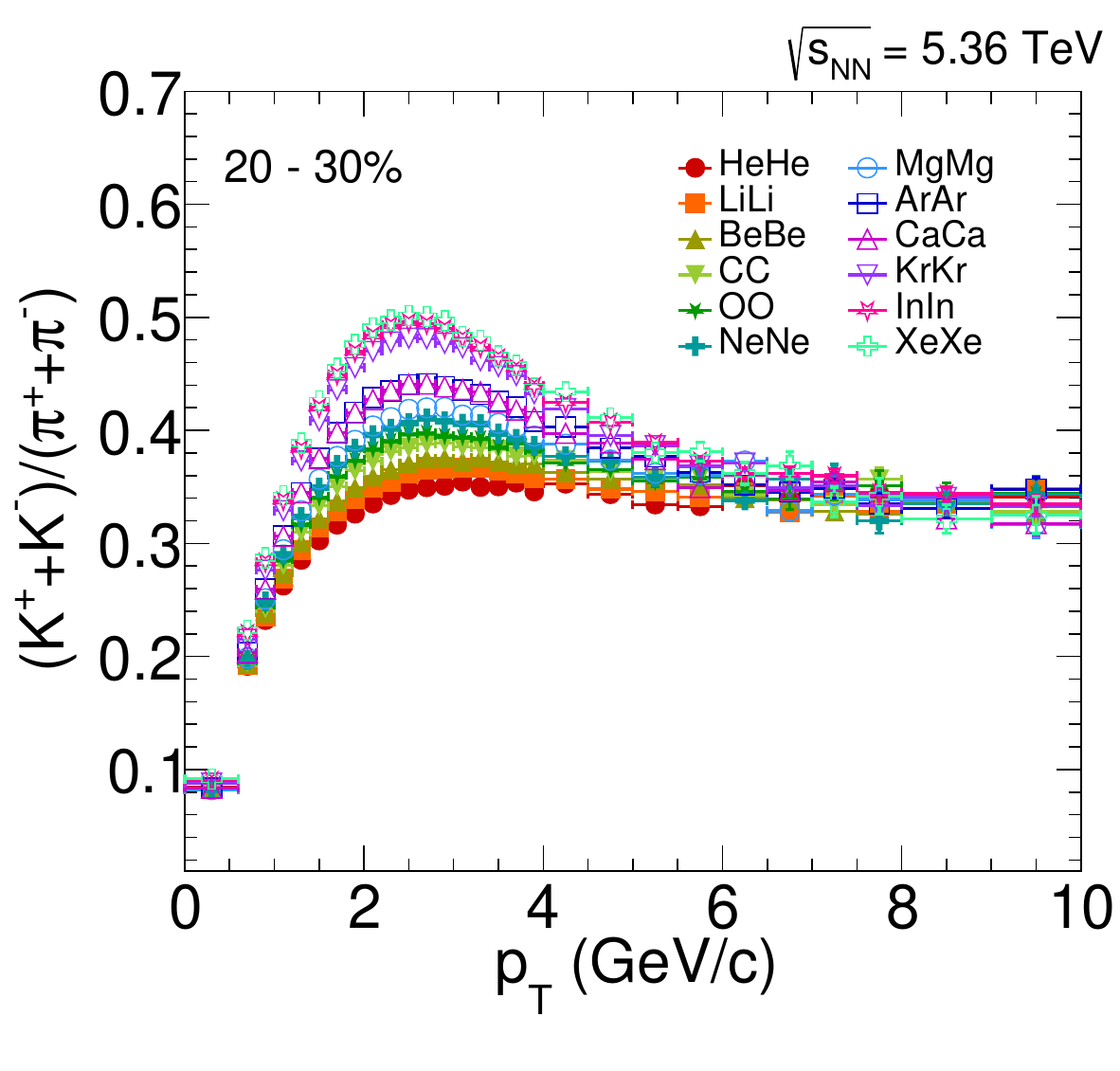} 
\includegraphics[width=0.19\linewidth]{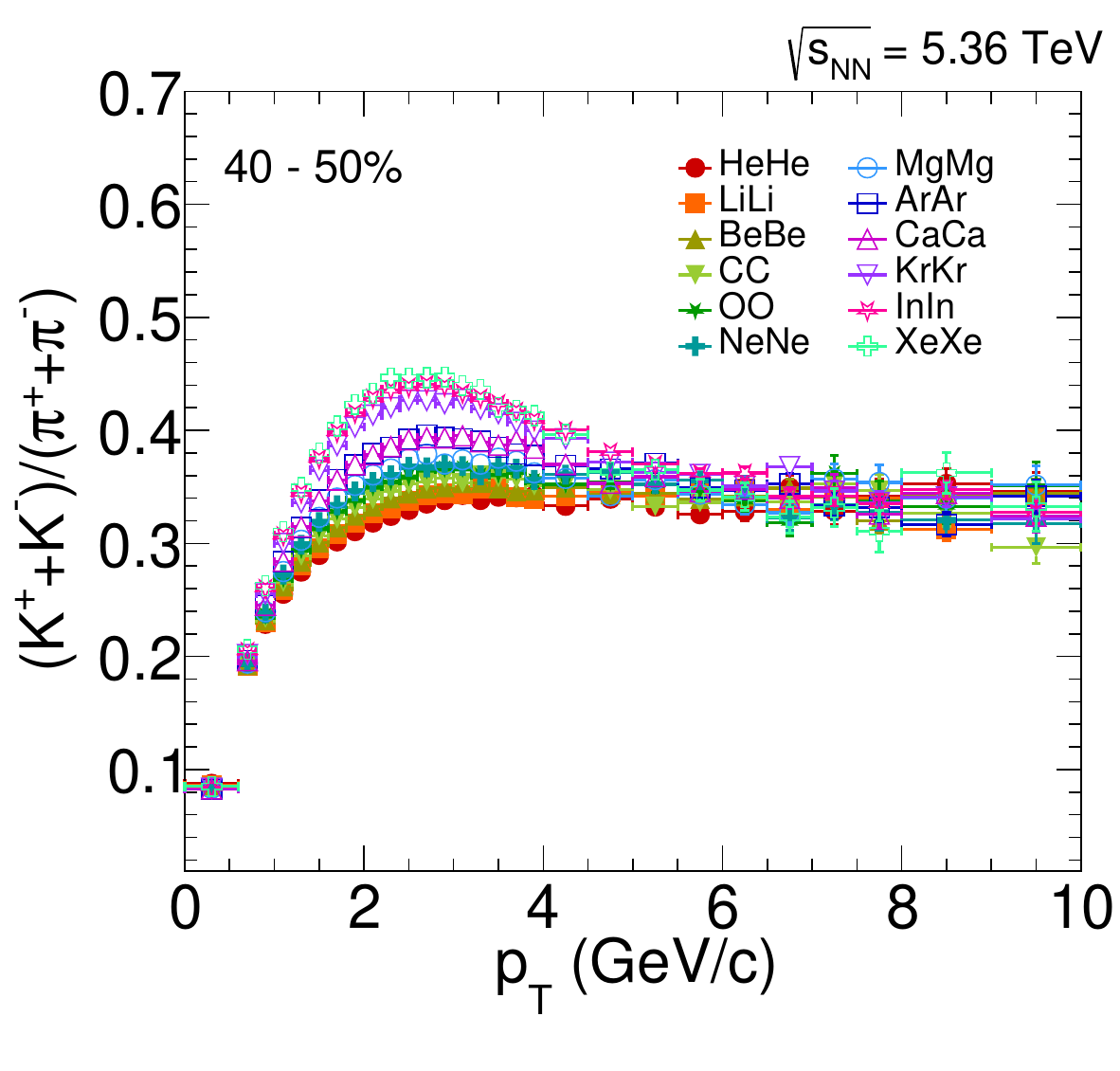} 
\includegraphics[width=0.19\linewidth]{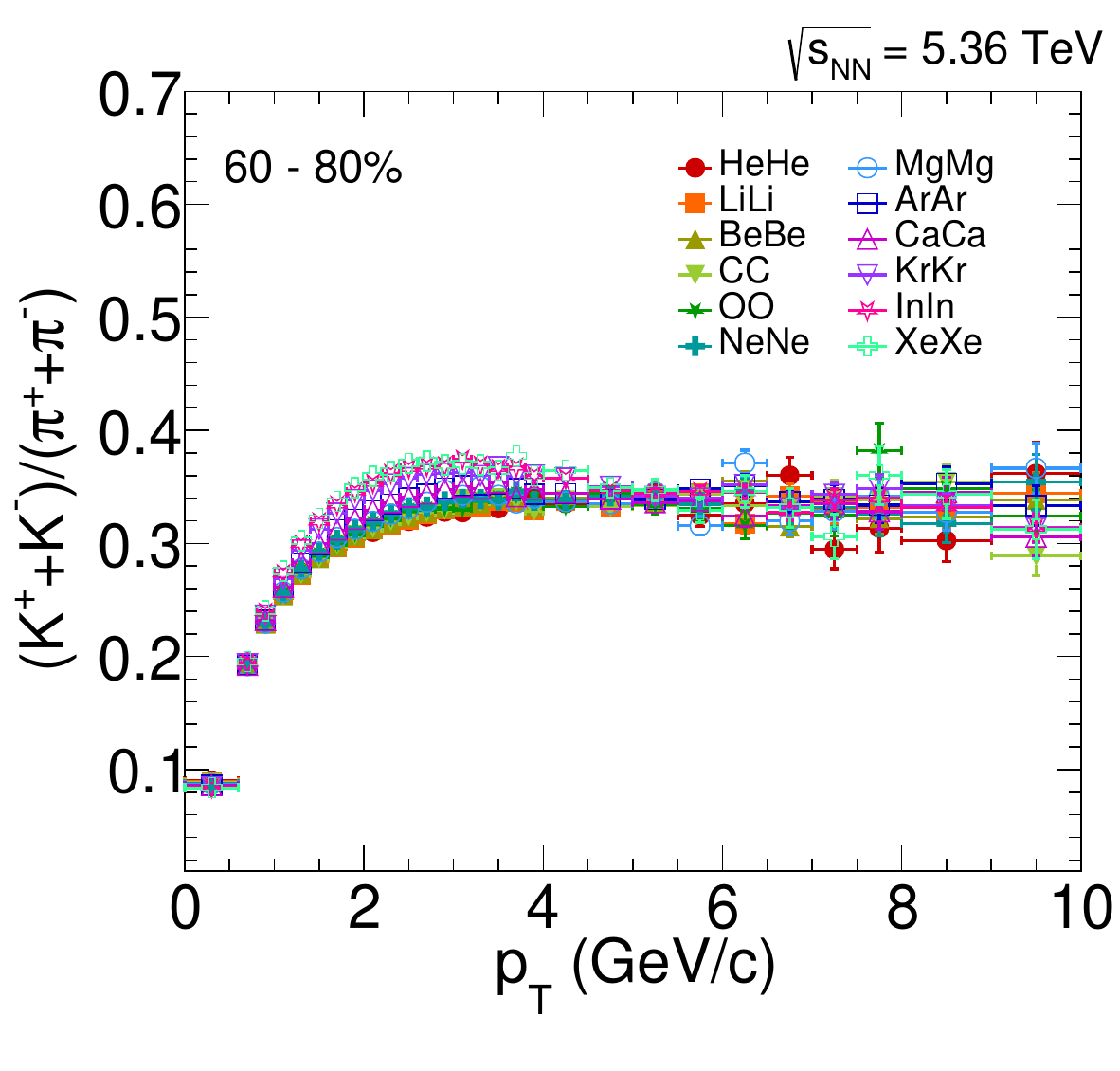} 

\includegraphics[width=0.19\linewidth]{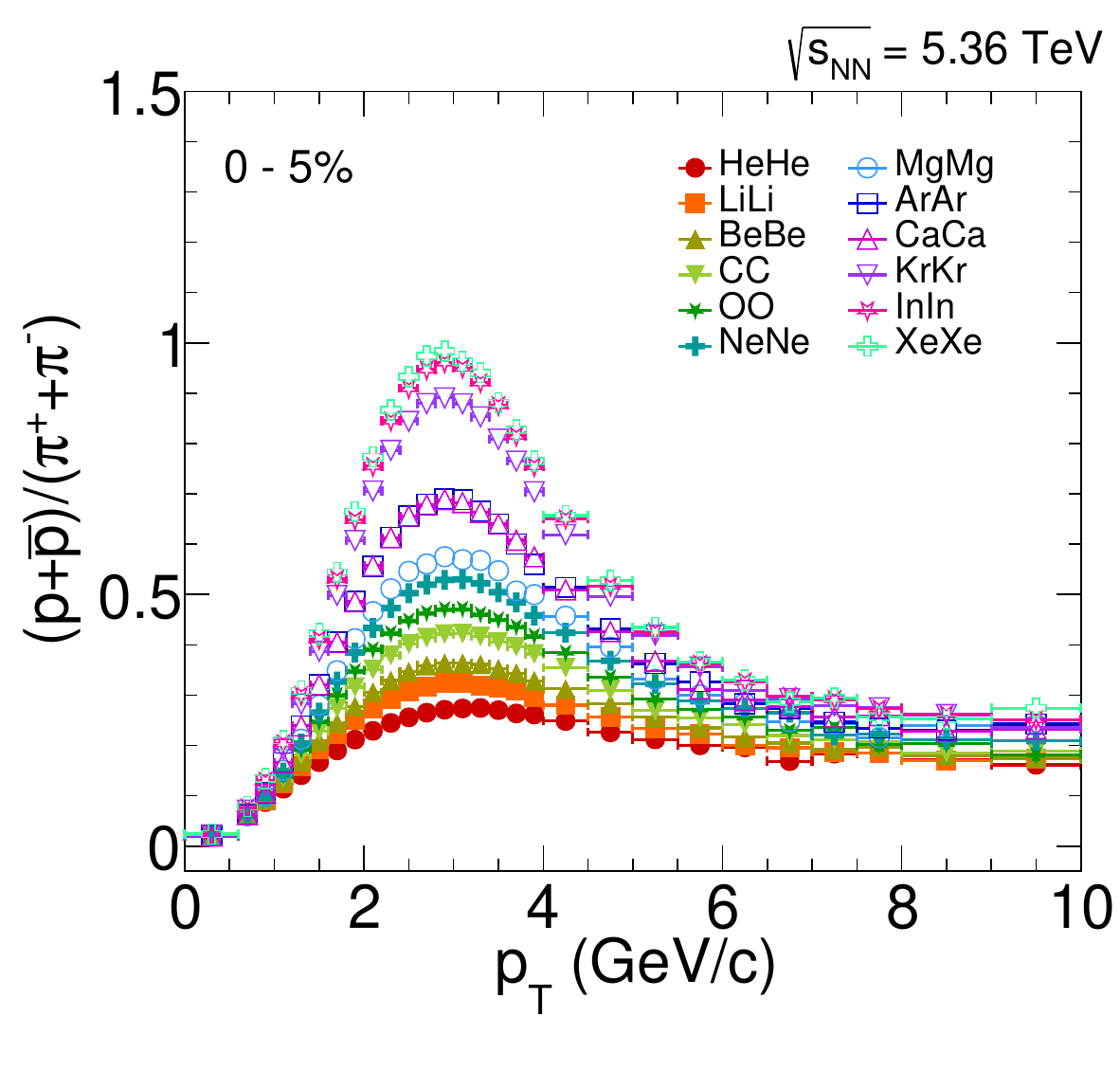} 
\includegraphics[width=0.19\linewidth]{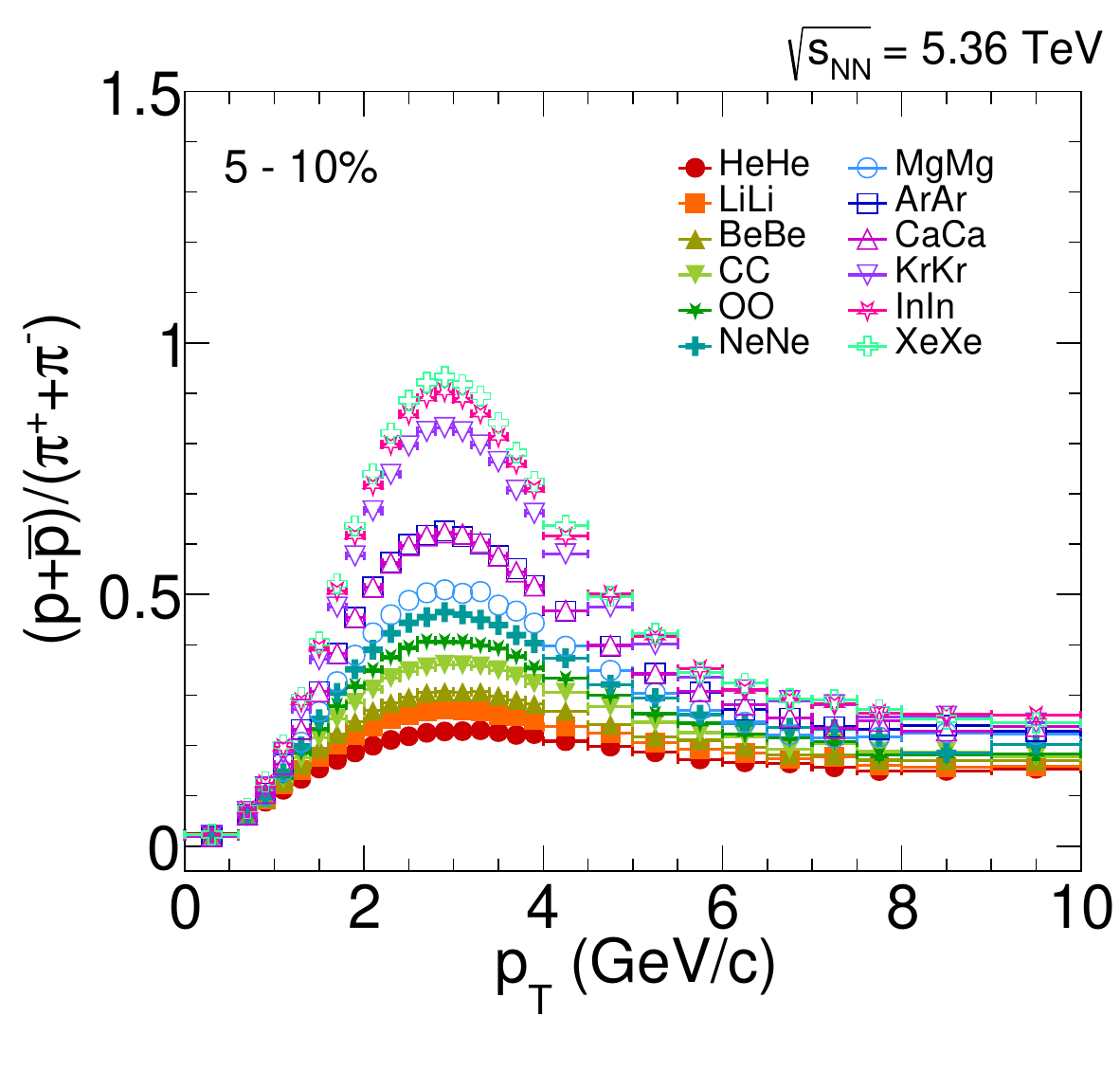} 
\includegraphics[width=0.19\linewidth]{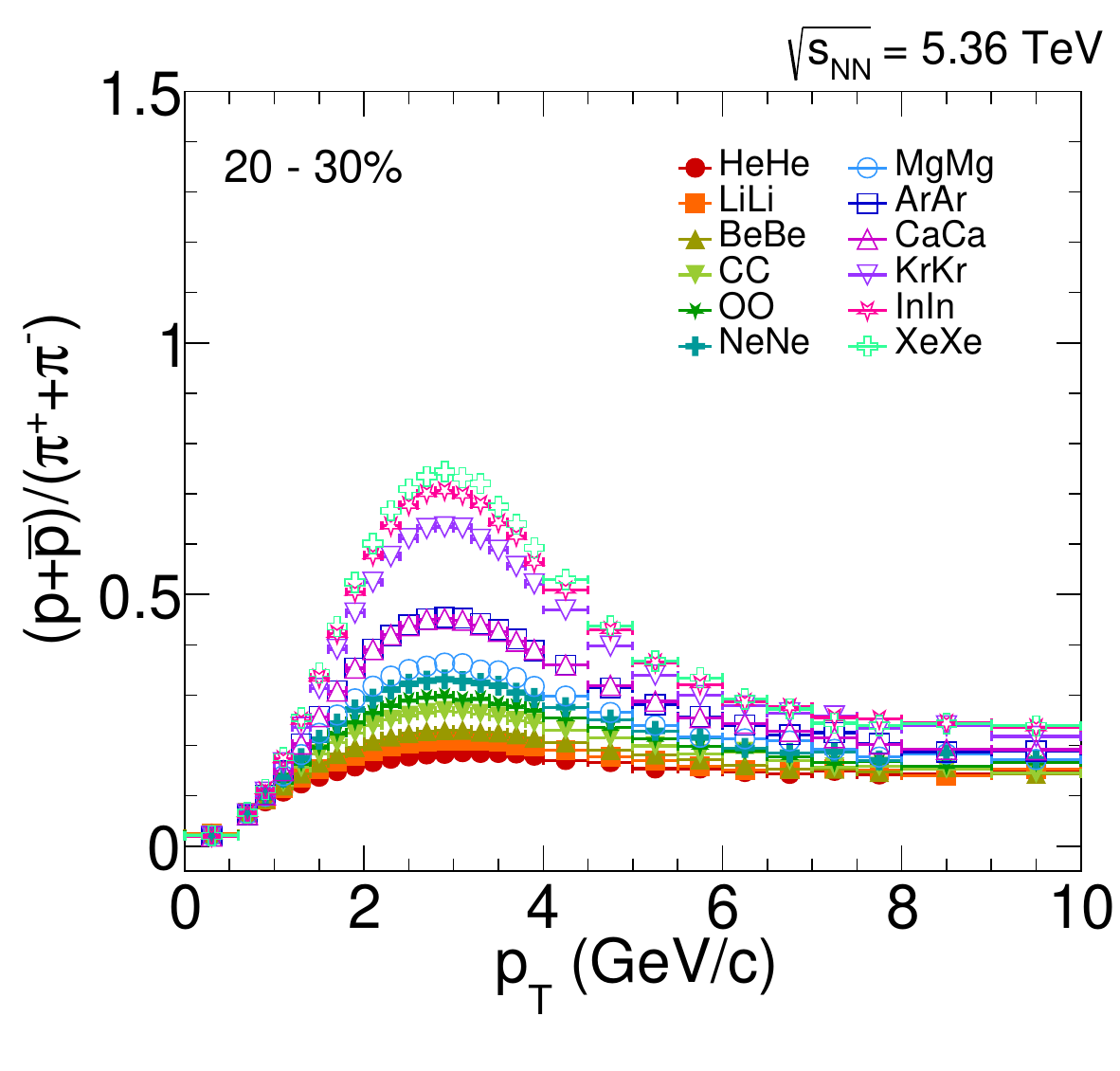} 
\includegraphics[width=0.19\linewidth]{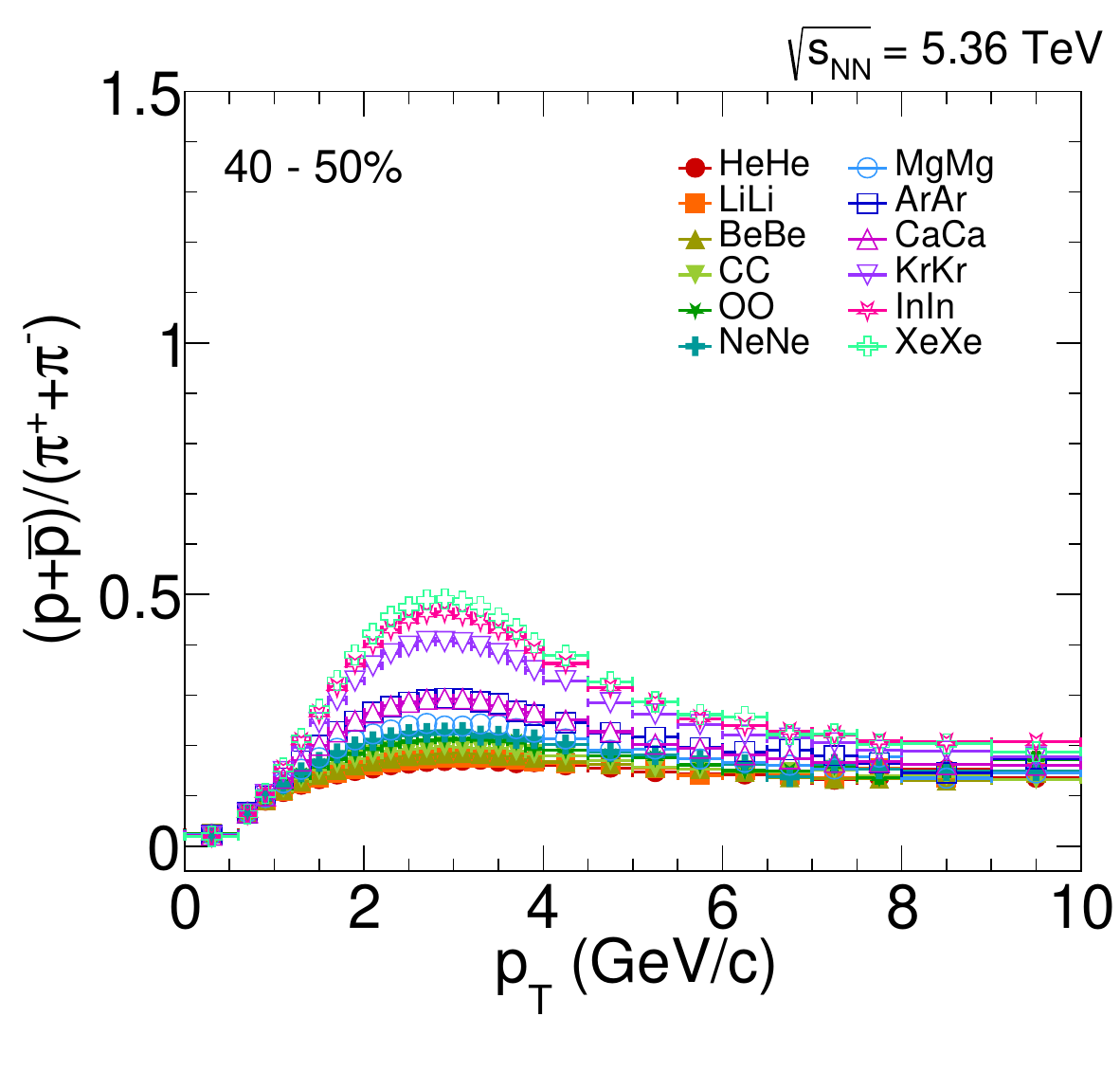} 
\includegraphics[width=0.19\linewidth]{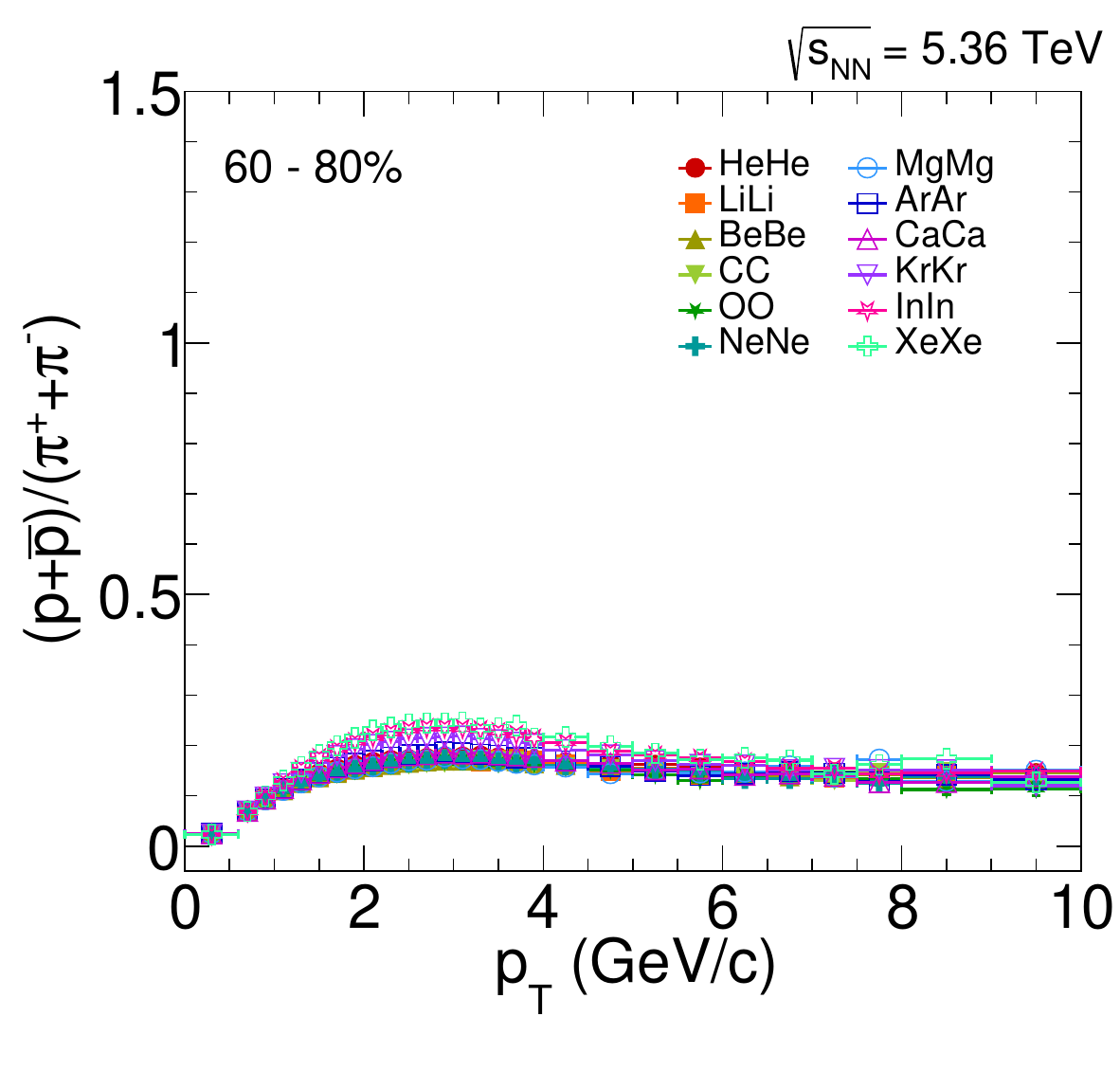} 

\includegraphics[width=0.19\linewidth]{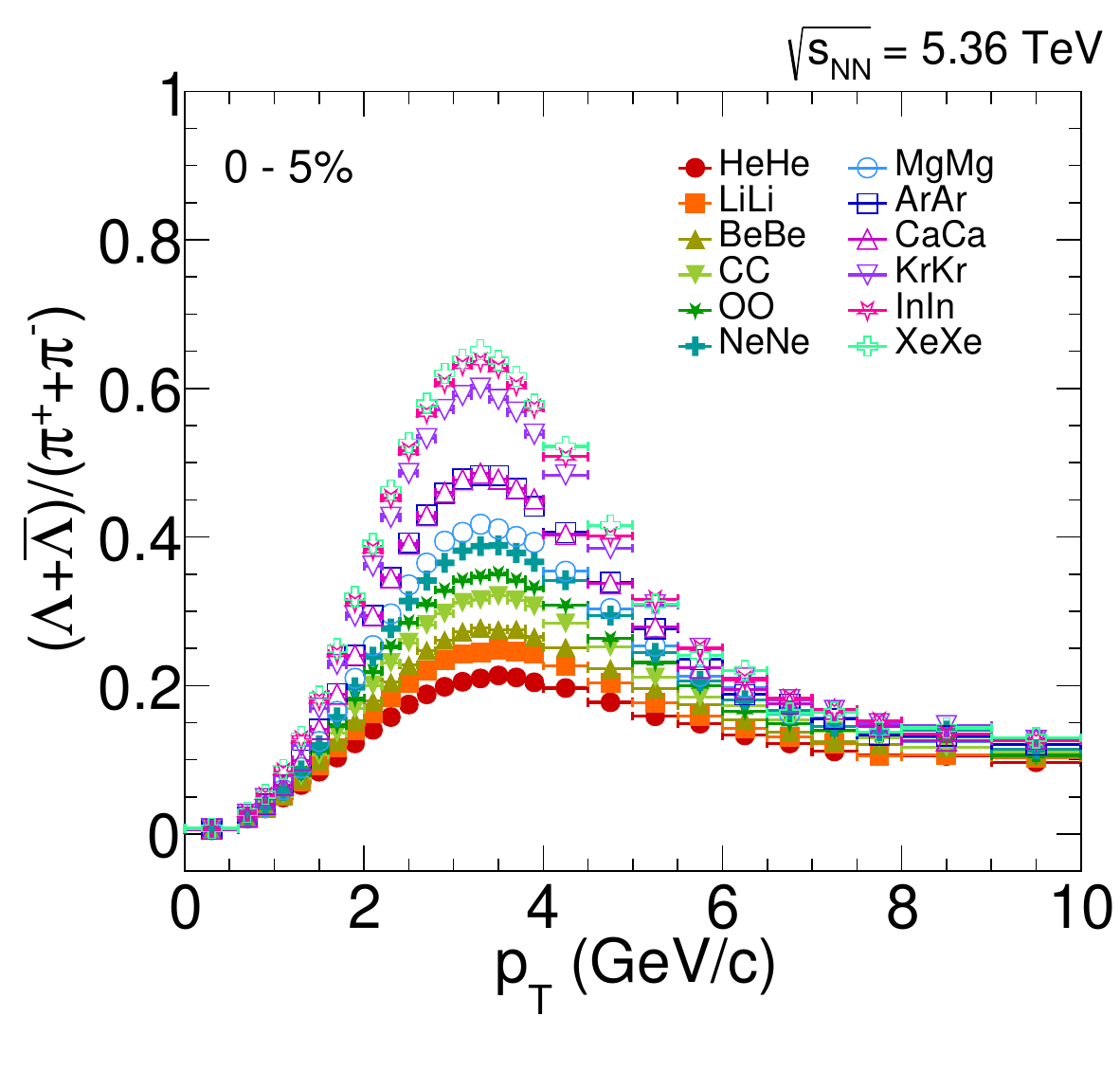} 
\includegraphics[width=0.19\linewidth]{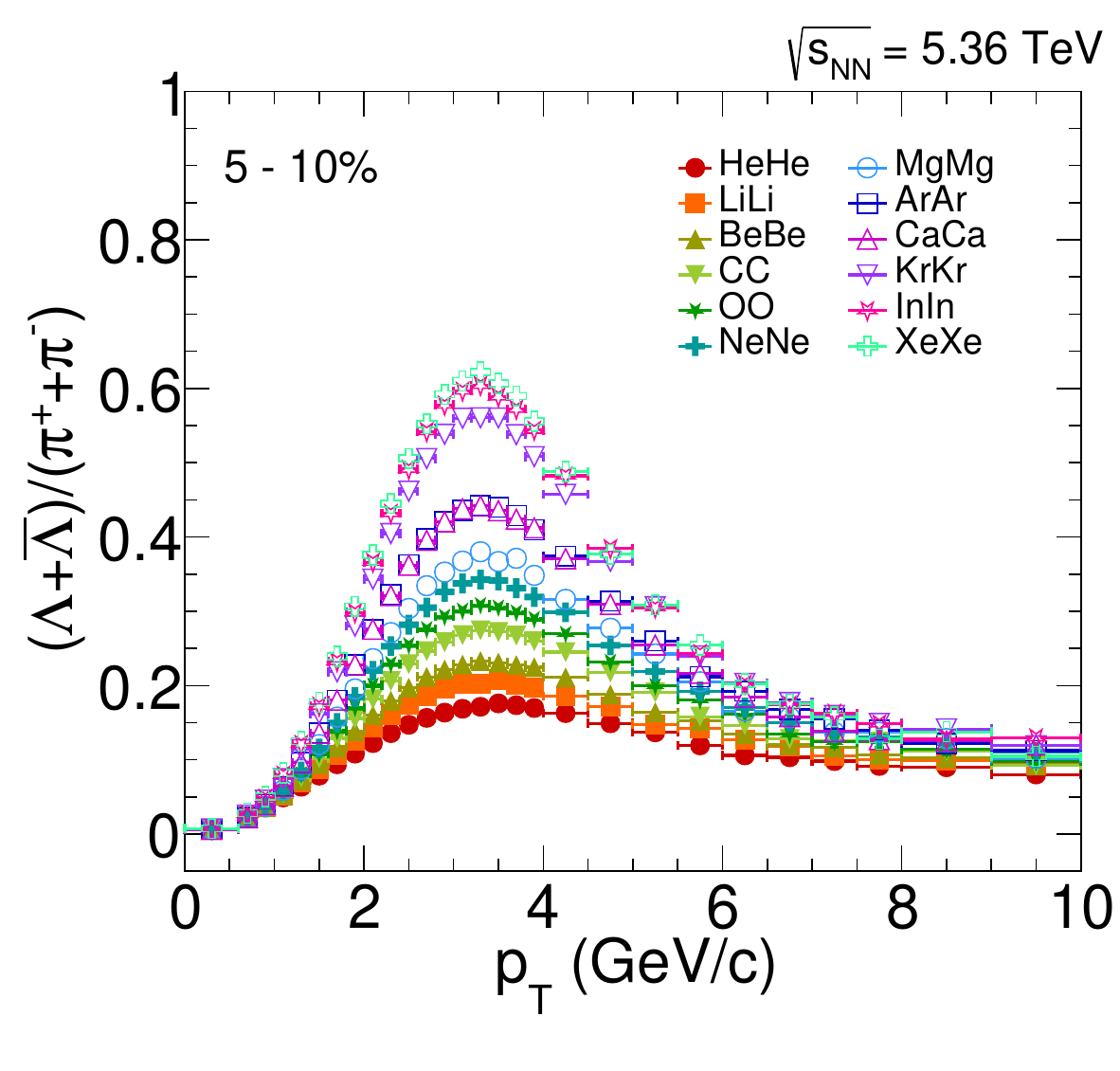} 
\includegraphics[width=0.19\linewidth]{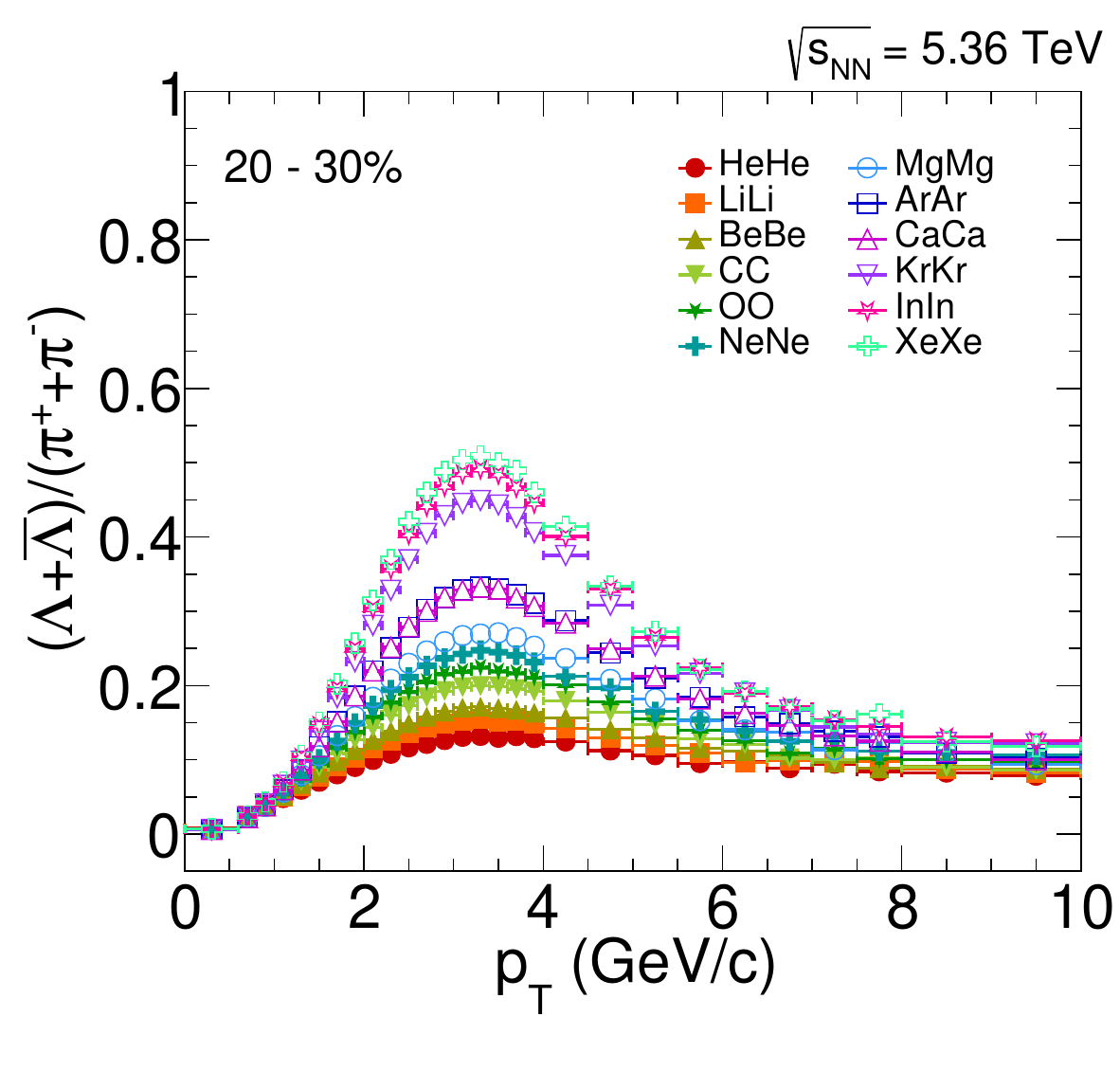} 
\includegraphics[width=0.19\linewidth]{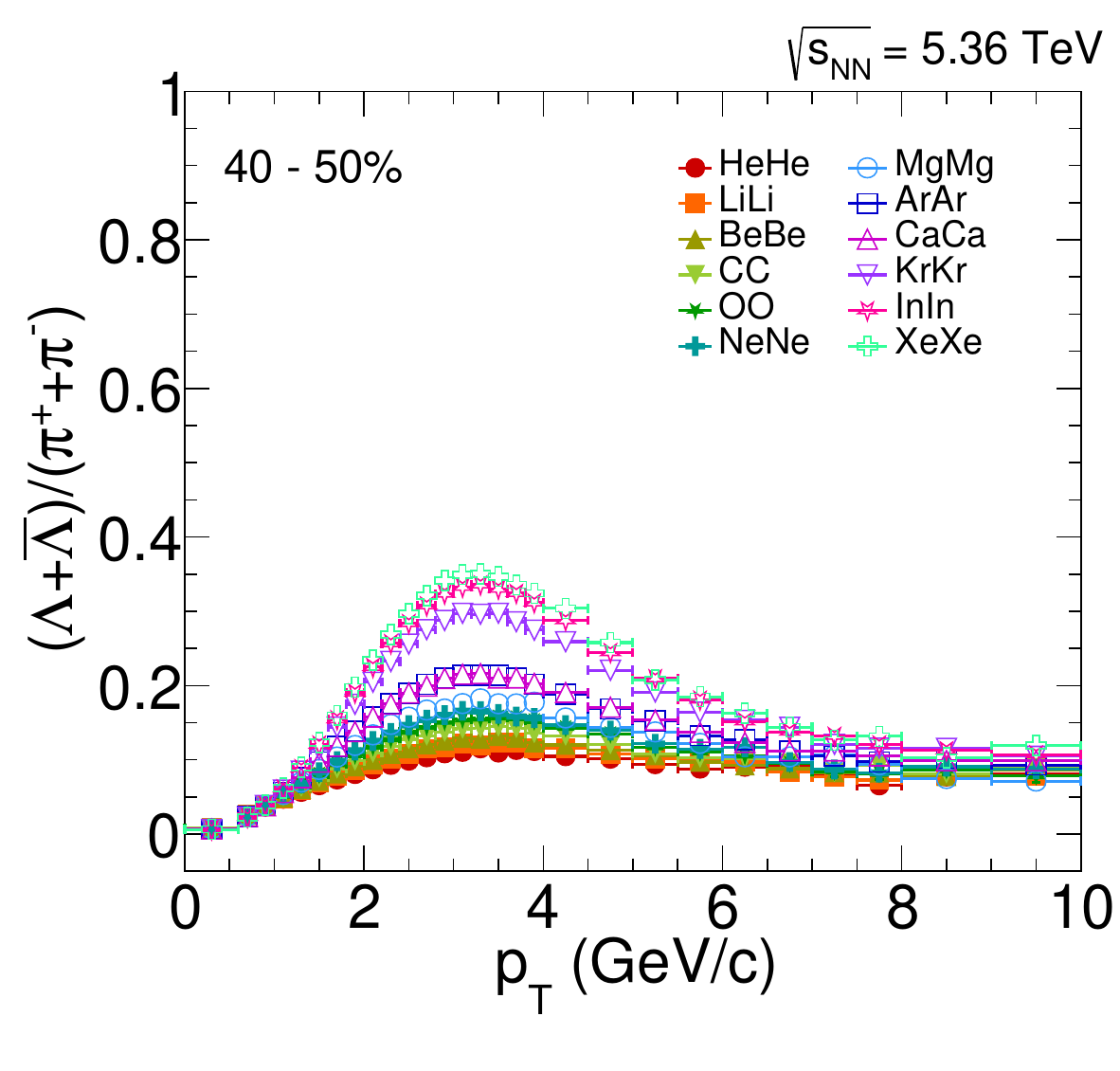} 
\includegraphics[width=0.19\linewidth]{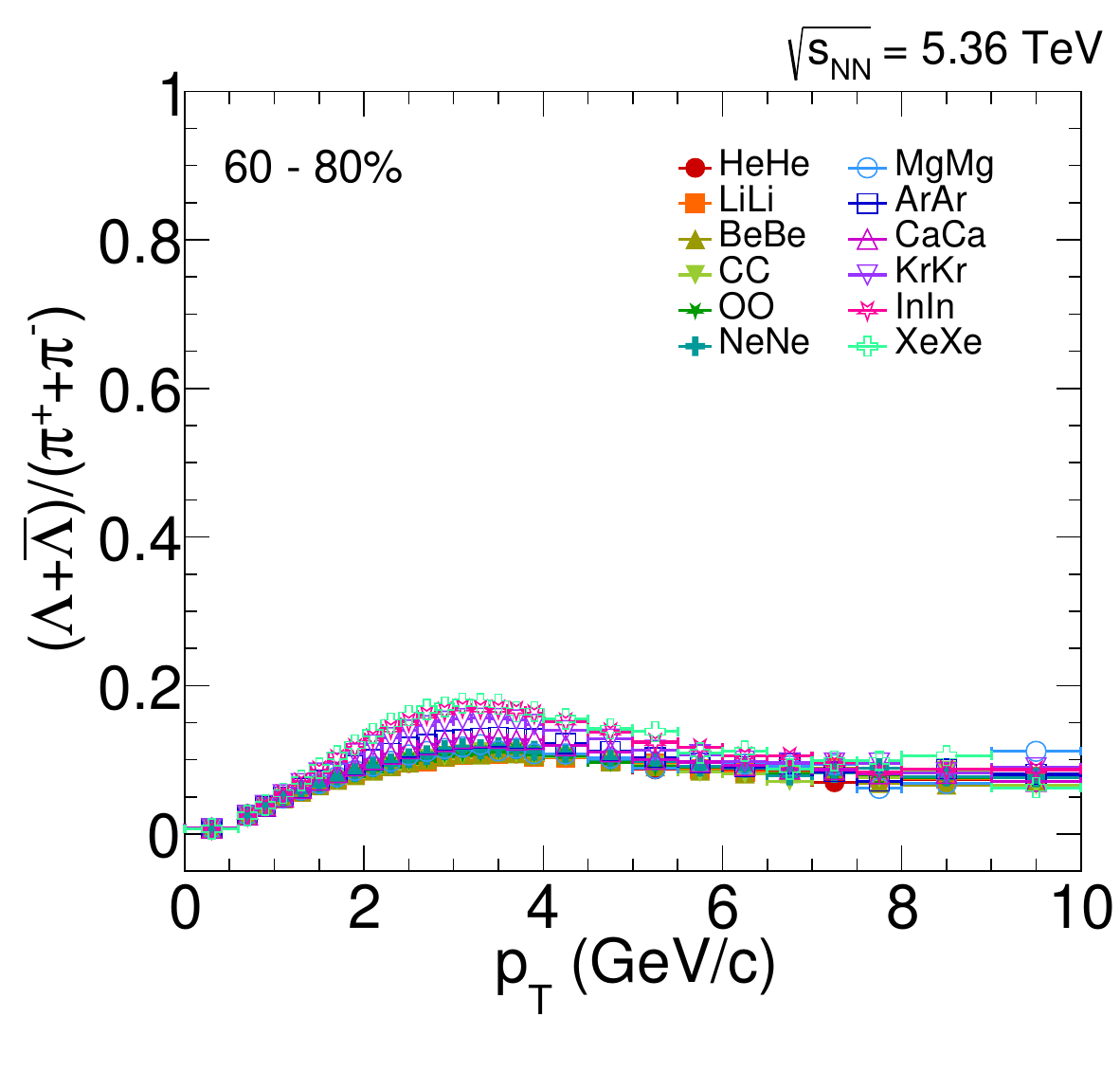} 

\includegraphics[width=0.19\linewidth]{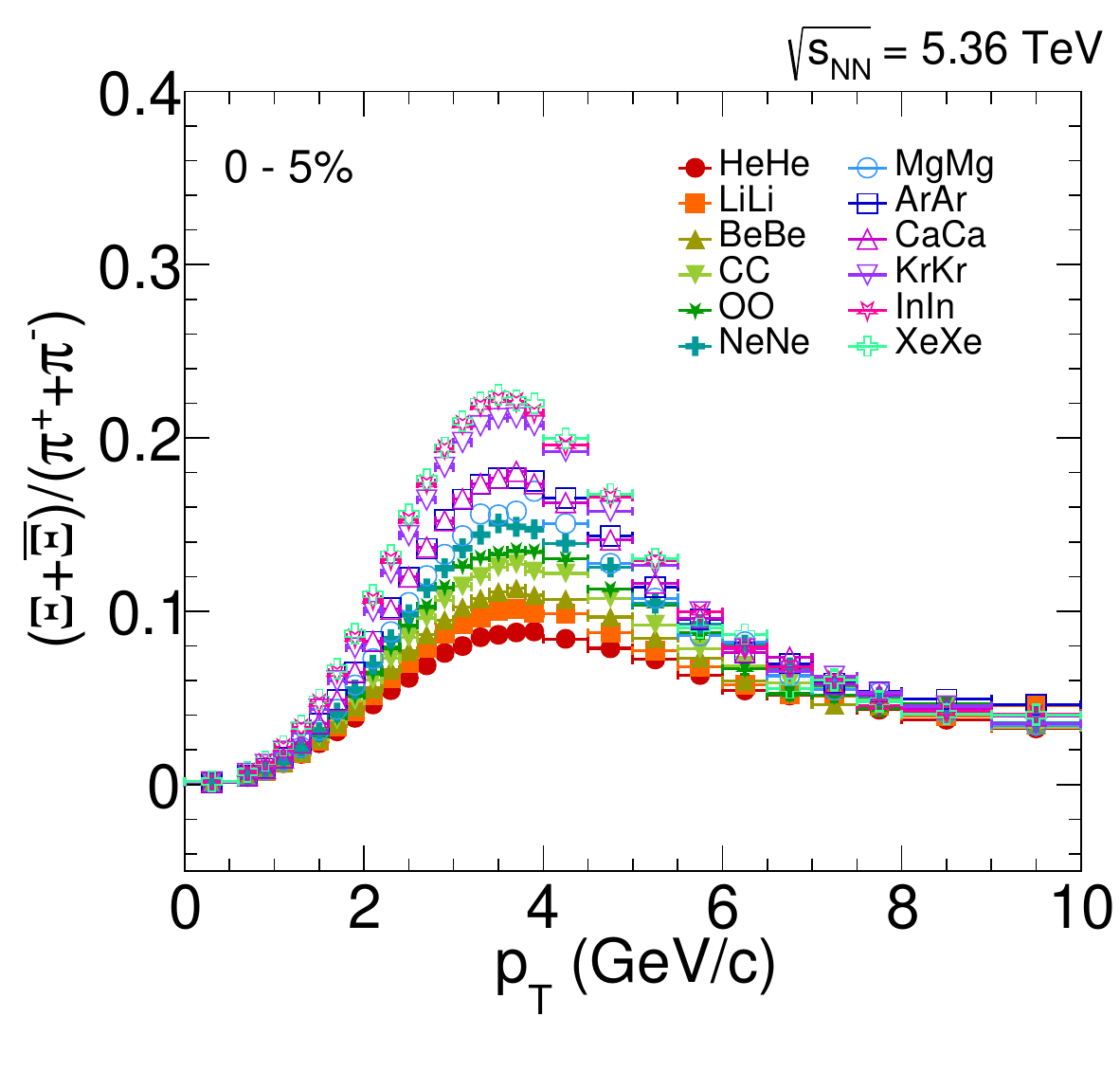} 
\includegraphics[width=0.19\linewidth]{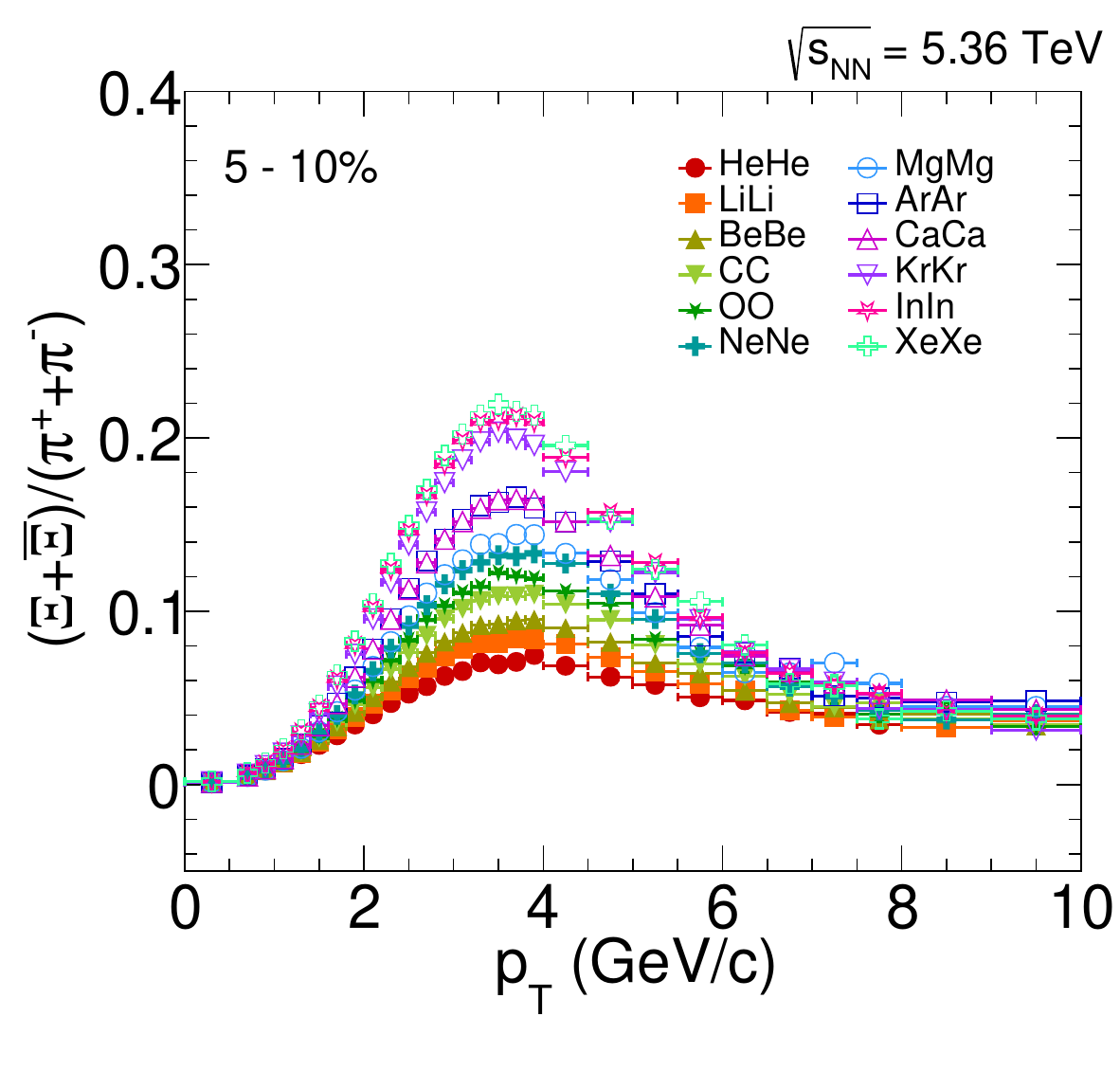} 
\includegraphics[width=0.19\linewidth]{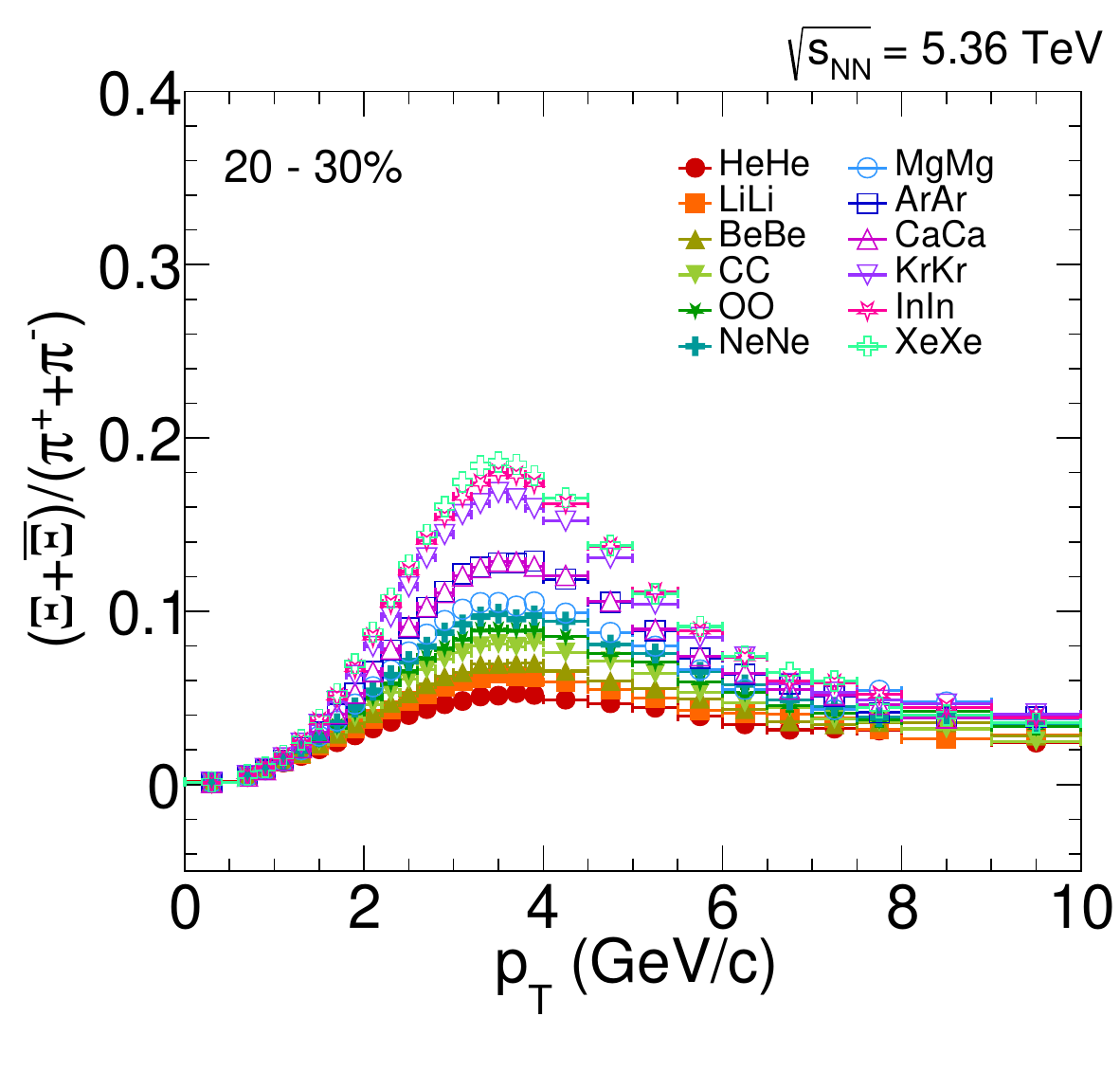} 
\includegraphics[width=0.19\linewidth]{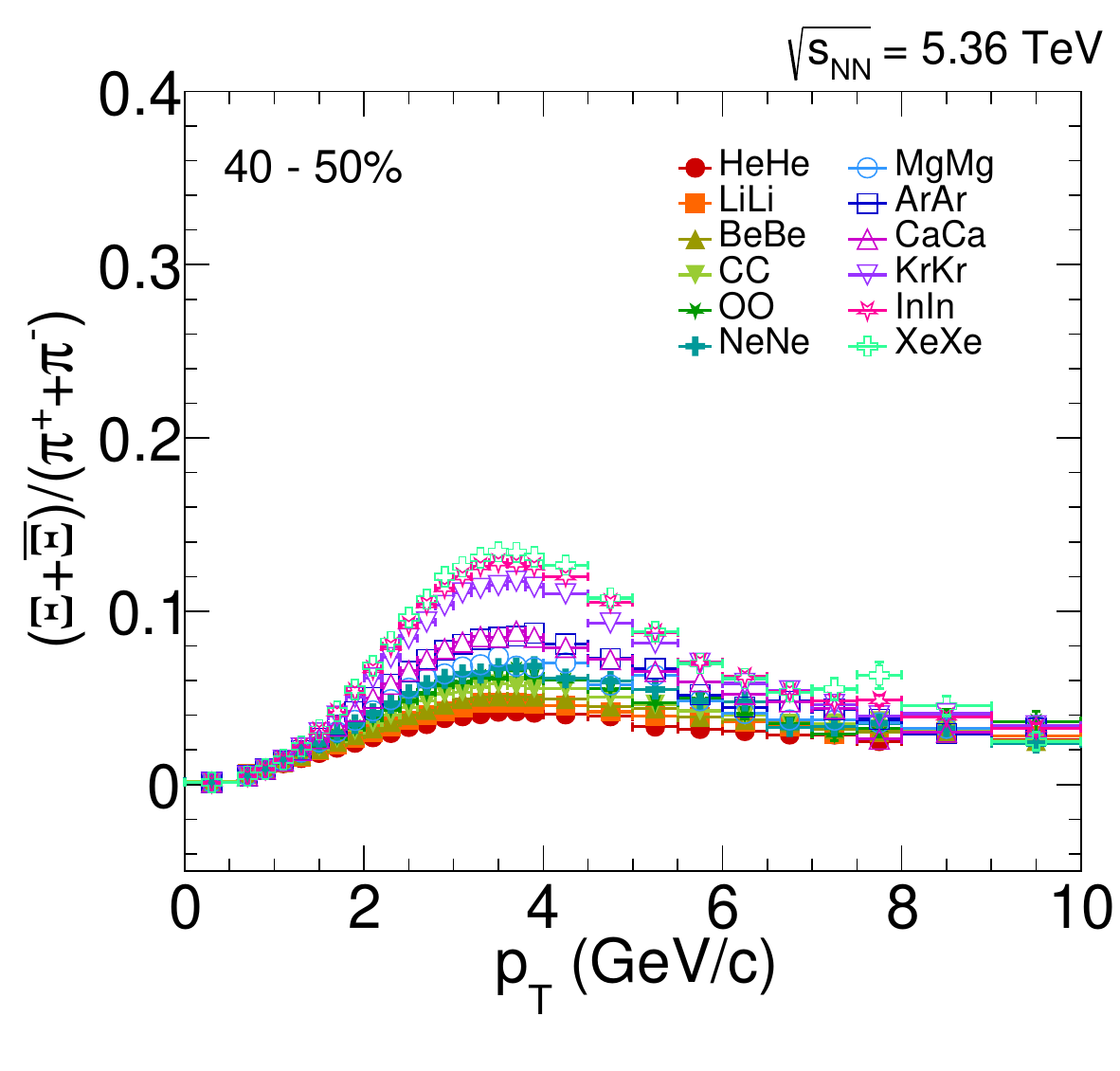} 
\includegraphics[width=0.19\linewidth]{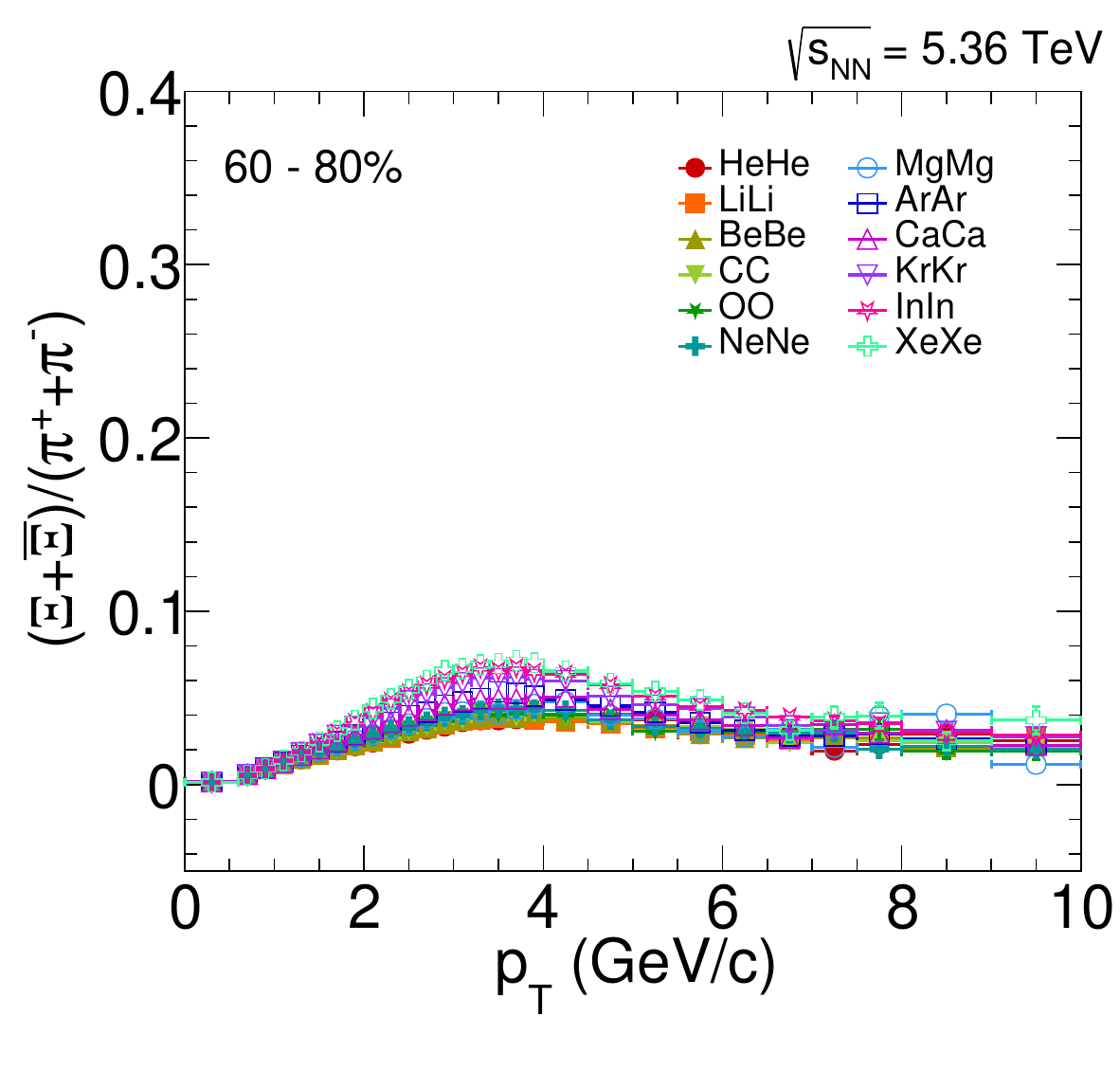} 

\includegraphics[width=0.19\linewidth]{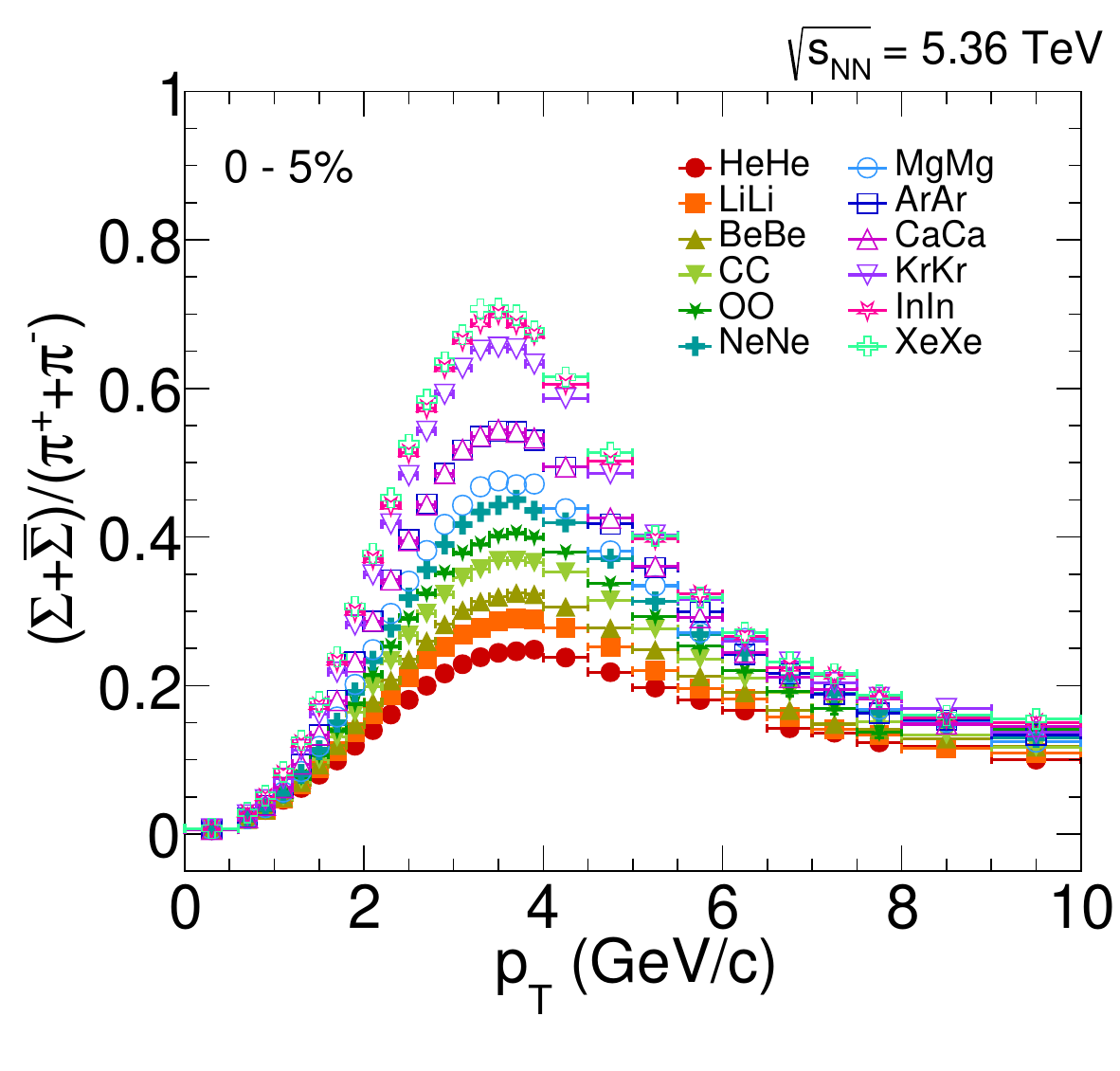} 
\includegraphics[width=0.19\linewidth]{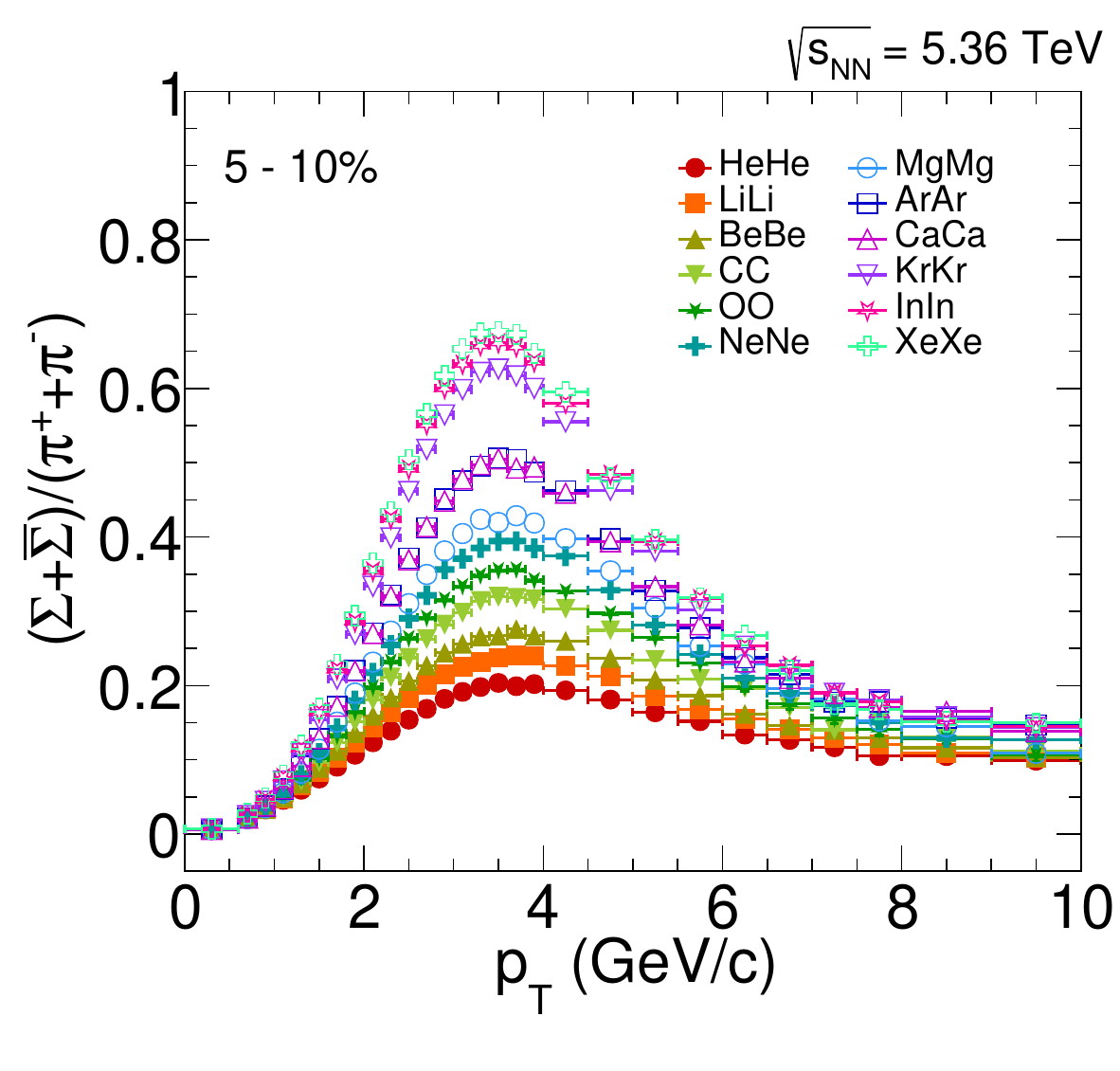} 
\includegraphics[width=0.19\linewidth]{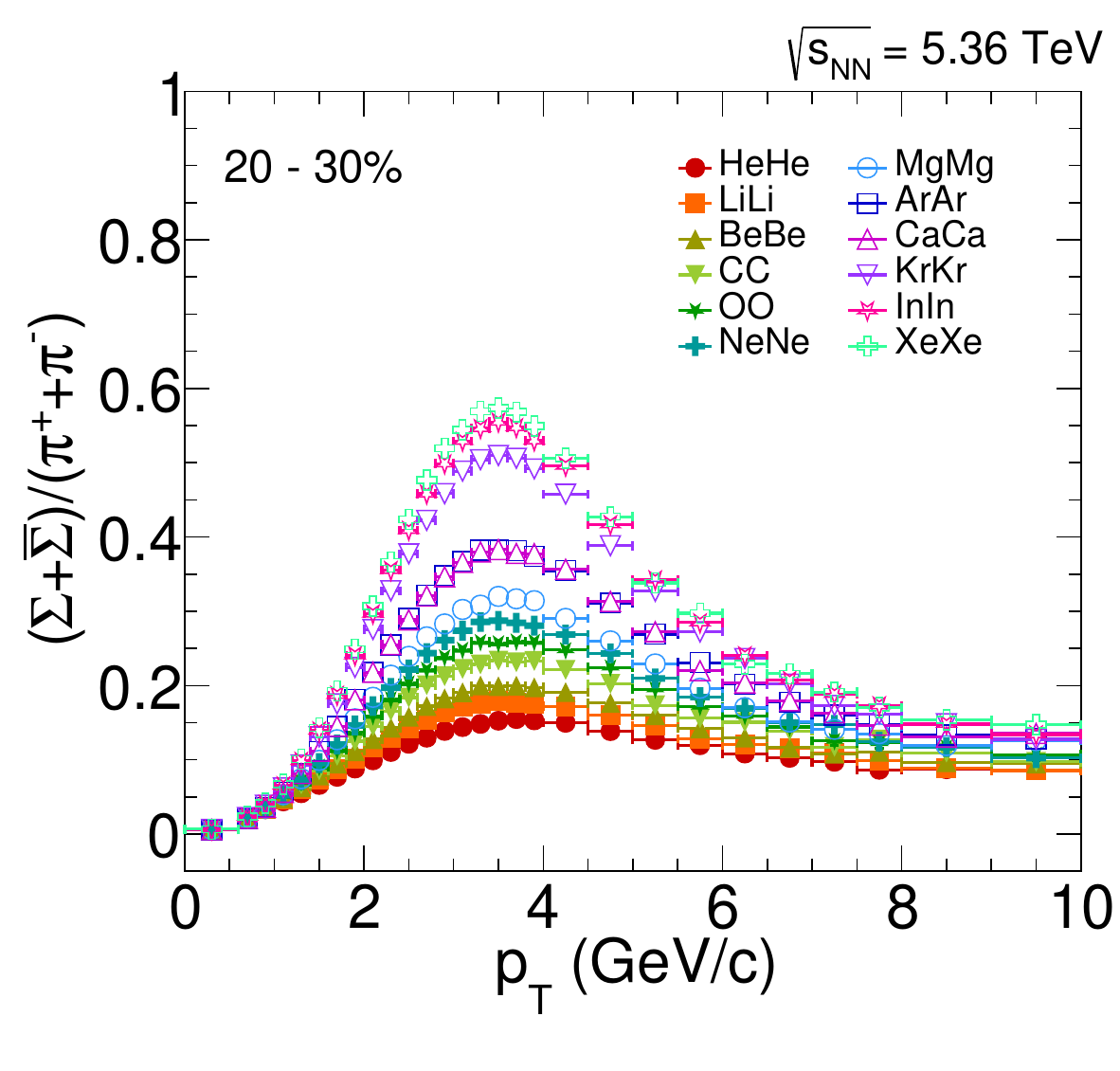} 
\includegraphics[width=0.19\linewidth]{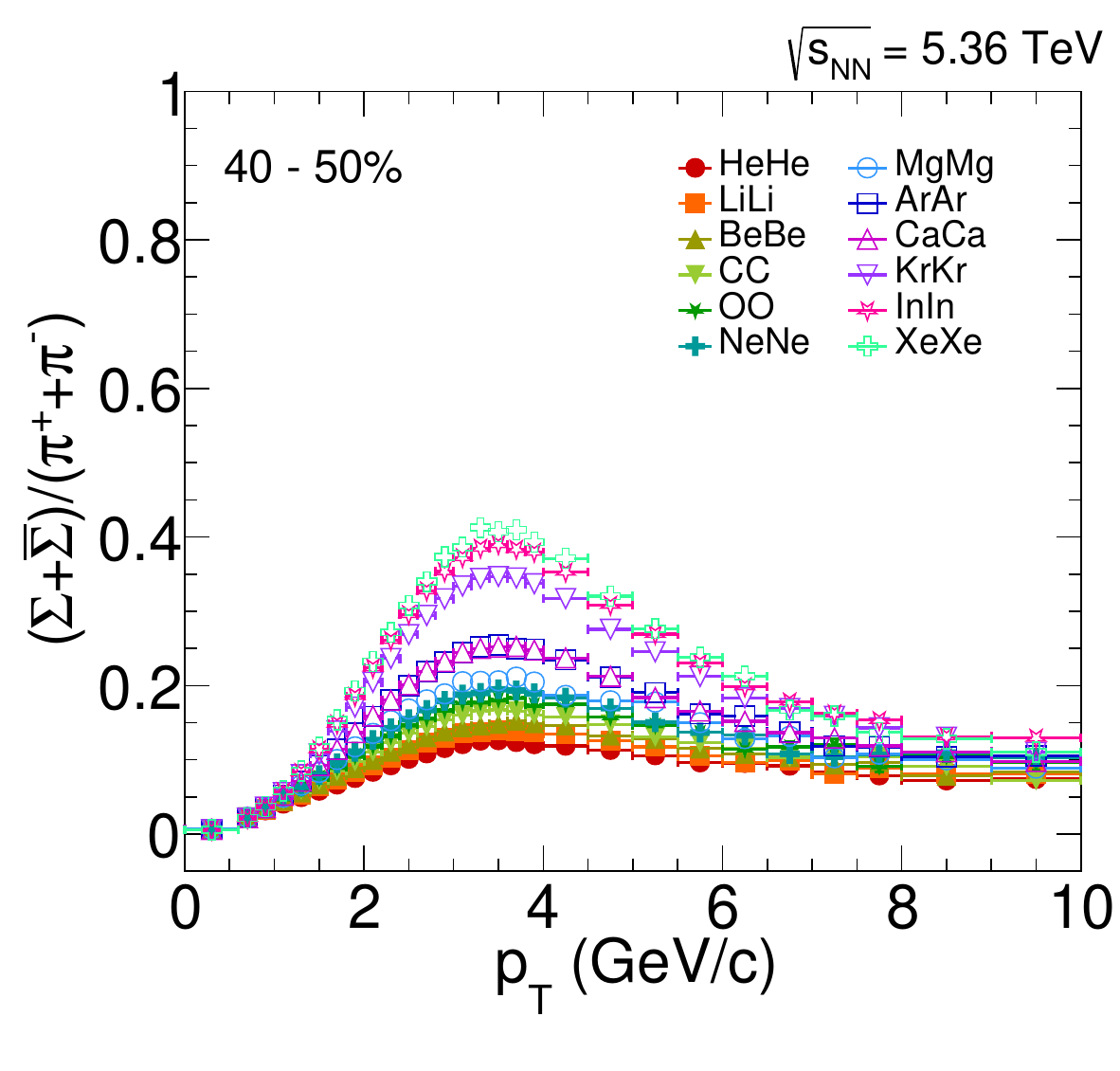} 
\includegraphics[width=0.19\linewidth]{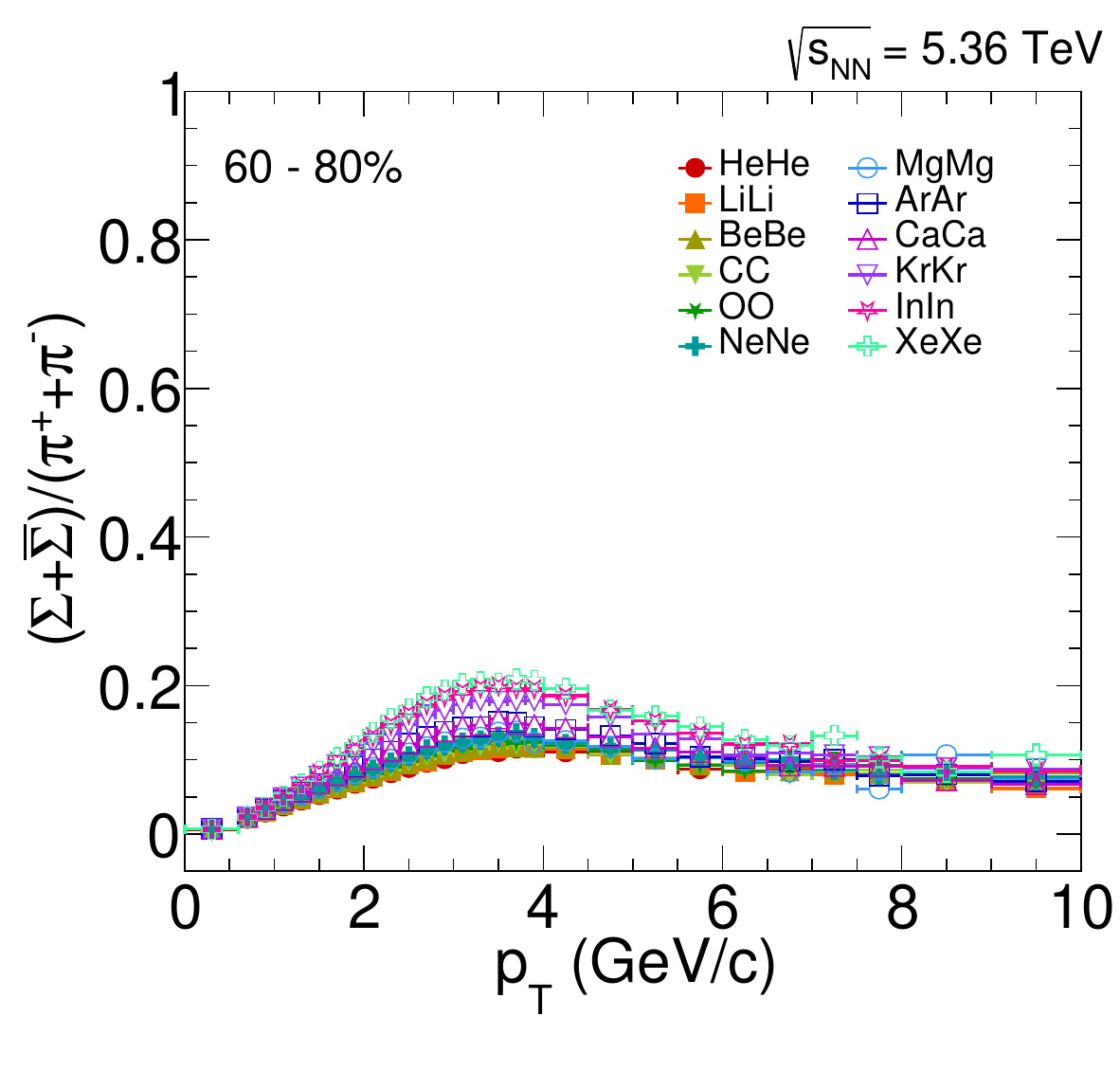}

\caption{Transverse momentum dependence of the kaon to pion ratio (top row) and the proton to pion ratio (bottom row) in selected centrality classes at $\sqrt{s_{NN}}=5.36$~TeV for the systems studied.}
\label{fig:particleToPion_pT} 
\end{figure}

The transverse momentum dependence of the particle to pion ratios for the selected centrality classes 0--5\%, 5--10\%, 20--30\%, 40--50\% and 60--80\% is shown in Fig.~\ref{fig:particleToPion_pT}. The figure presents the ratios $K/\pi$, $p/\pi$, $\Sigma/\pi$ and $\Xi/\pi$ for the different collision systems.

All ratios exhibit a clear $p_{\mathrm{T}}$ dependence. The $K/\pi$ ratio rises from low $p_{\mathrm{T}}$, reaches a maximum near 1--2\,GeV/$c$, and decreases toward higher $p_{\mathrm{T}}$. The baryon to pion ratios develop a broader maximum at intermediate $p_{\mathrm{T}}$. The position of this maximum shifts to higher $p_{\mathrm{T}}$ with increasing baryon mass, from approximately 2--3\,GeV/$c$ for protons to higher values for $\Sigma$ and $\Xi$.

This intermediate $p_{\mathrm{T}}$ structure becomes more pronounced with increasing system size and centrality. The enhancement is stronger in the heavier systems (KrKr, InIn, XeXe) than in the lightest systems (HeHe, LiLi, BeBe), and within each system it is largest in the most central collisions. The trend is consistent with a growing contribution from collective radial expansion, which hardens the baryon spectra relative to the pion spectra, together with an enhanced contribution from quark coalescence at intermediate $p_{\mathrm{T}}$~\cite{Fries:2003,Greco:2003,Schnedermann:1993}. The same qualitative features are observed in identified particle measurements at the LHC, where the magnitude and shape of baryon to meson ratios depend on the collision system and centrality~\cite{ALICE:2019identified}. The enhanced production of strange and multi strange hadrons with increasing event activity further indicates a systematic change in strangeness production across collision systems~\cite{ALICE:2017jyt}.

At high $p_{\mathrm{T}}$ the ratios decrease as particle production becomes dominated by fragmentation. The system size dependence of the strange and multi strange hadron to pion ratios therefore reflects the changing balance between strangeness production, hadronization, collective dynamics, and subsequent hadronic interactions.

Taken together, the centrality and transverse momentum dependence of the particle ratios show that identified particle production is sensitive to both collision system size and the dynamical evolution of the produced matter. The approximate unity of the particle to antiparticle ratios is consistent with the very small net baryon density at midrapidity at LHC energies, while the stronger $p_{\mathrm{T}}$ and system size dependence of the strange and multi strange hadron to pion ratios provides sensitivity to the evolution of strangeness production and the mechanisms governing identified particle spectra. These observables therefore provide complementary constraints on particle production across the range of collision systems studied.

\section{Transverse Momentum Distributions}
\label{sec:mTandpT}

Transverse momentum ($p_{\mathrm{T}}$) distributions provide important information on the dynamical evolution and particle production mechanisms in high energy nuclear collisions. The spectral shapes of identified particles reflect the combined effects of thermal motion, collective transverse expansion, and non thermal particle production processes. At low $p_{\mathrm{T}}$, the spectra are predominantly influenced by soft particle production and collective dynamics, while contributions from hard parton scattering become increasingly important at higher $p_{\mathrm{T}}$. Although AMPT does not employ a hydrodynamic evolution, the multiple partonic scatterings in the string melting configuration generate a collective like response that emulates the radial and anisotropic flow produced in a hydrodynamic medium. In an expanding medium, radial flow modifies the spectral slopes in a particle mass dependent manner, resulting in harder spectra for heavier particles. Therefore, systematic measurements of $p_{\mathrm{T}}$ spectra for different particle species, collision systems, and centrality classes provide useful information on the evolution of the produced medium and the mechanisms governing particle production~\cite{Tang:2008ud,ALICE:2013mez}.

\begin{figure}[htbp]
\centering
\includegraphics[width=0.2\linewidth]{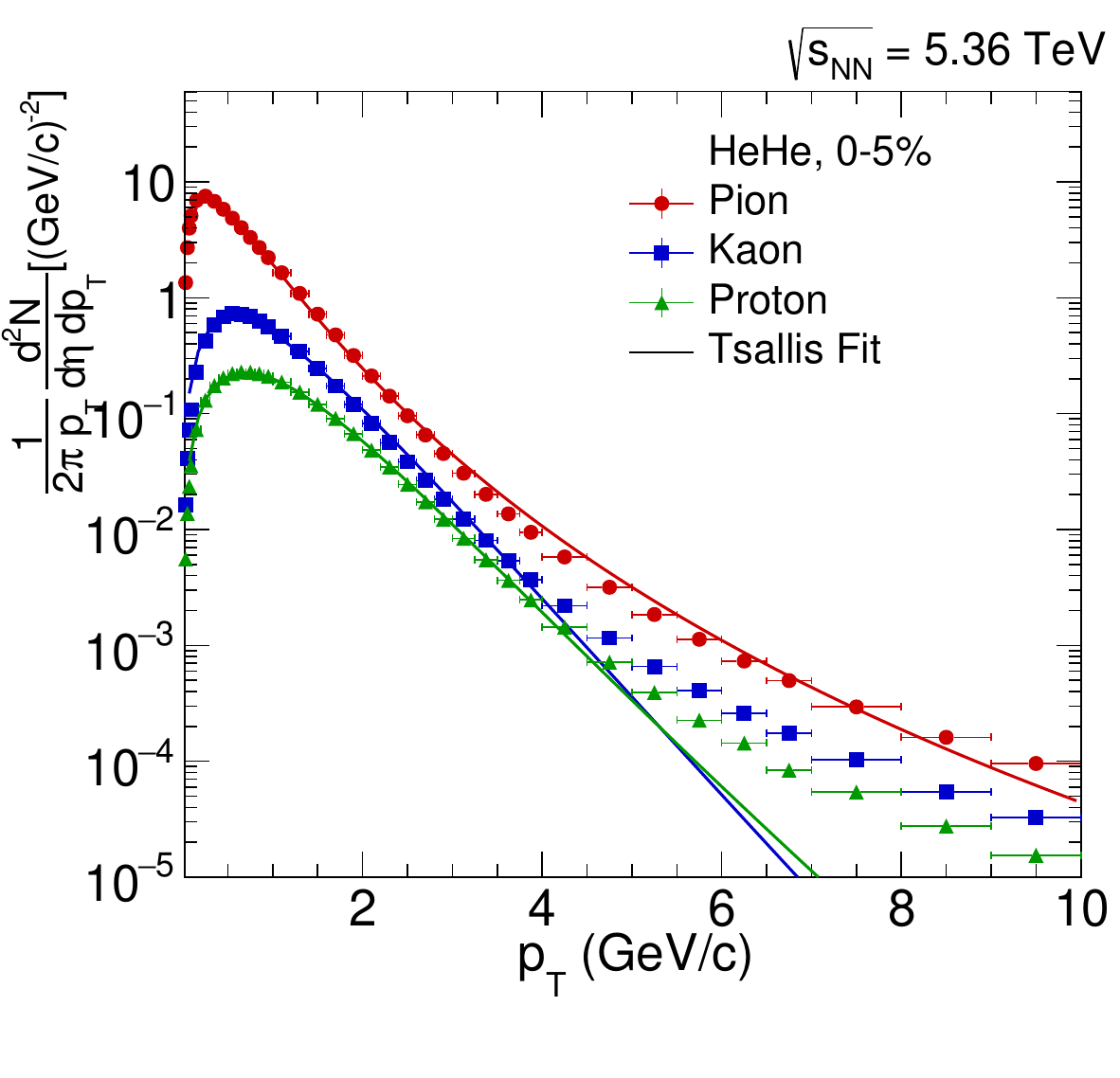}
\includegraphics[width=0.2\linewidth]{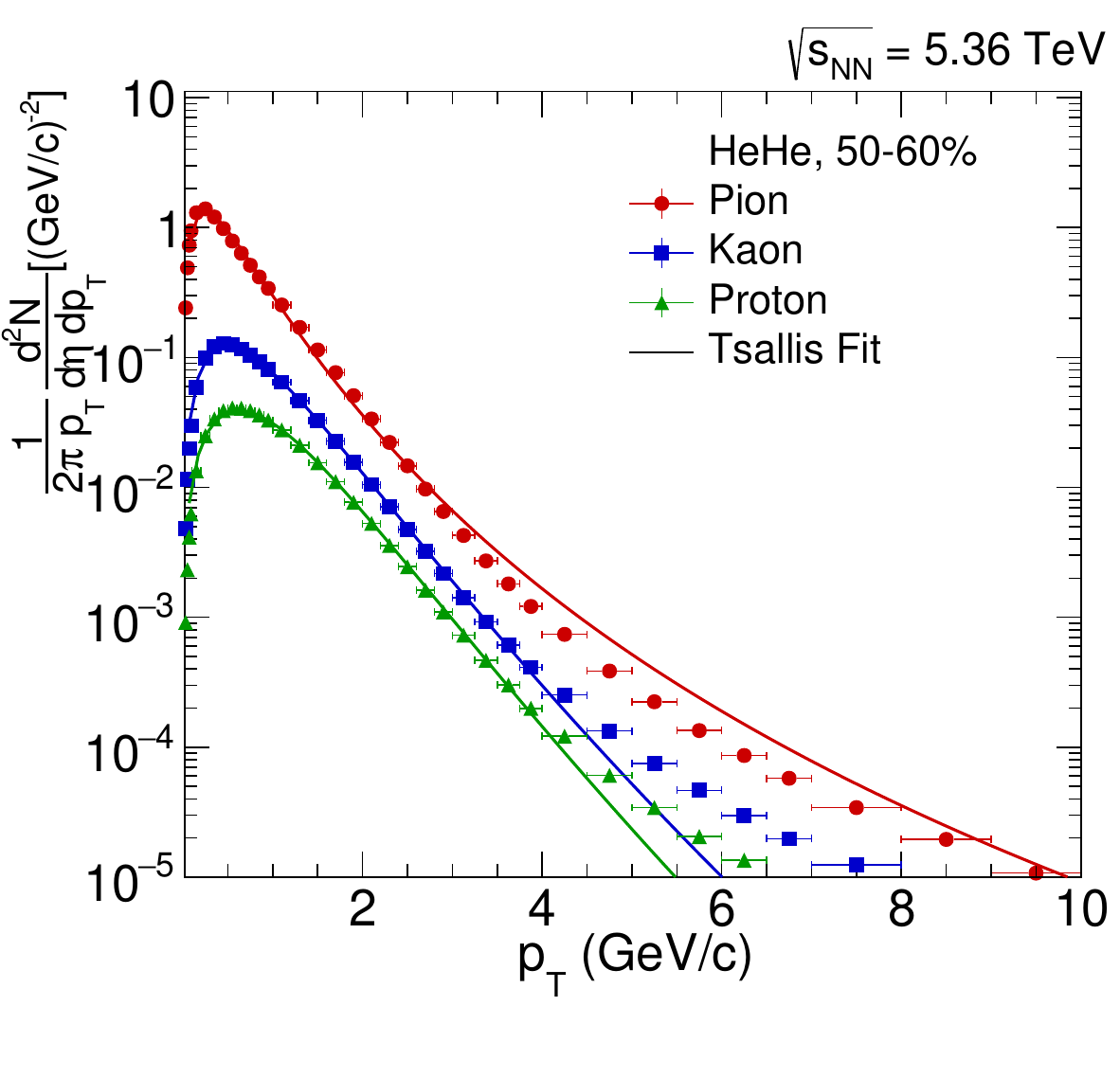}
\includegraphics[width=0.2\linewidth]{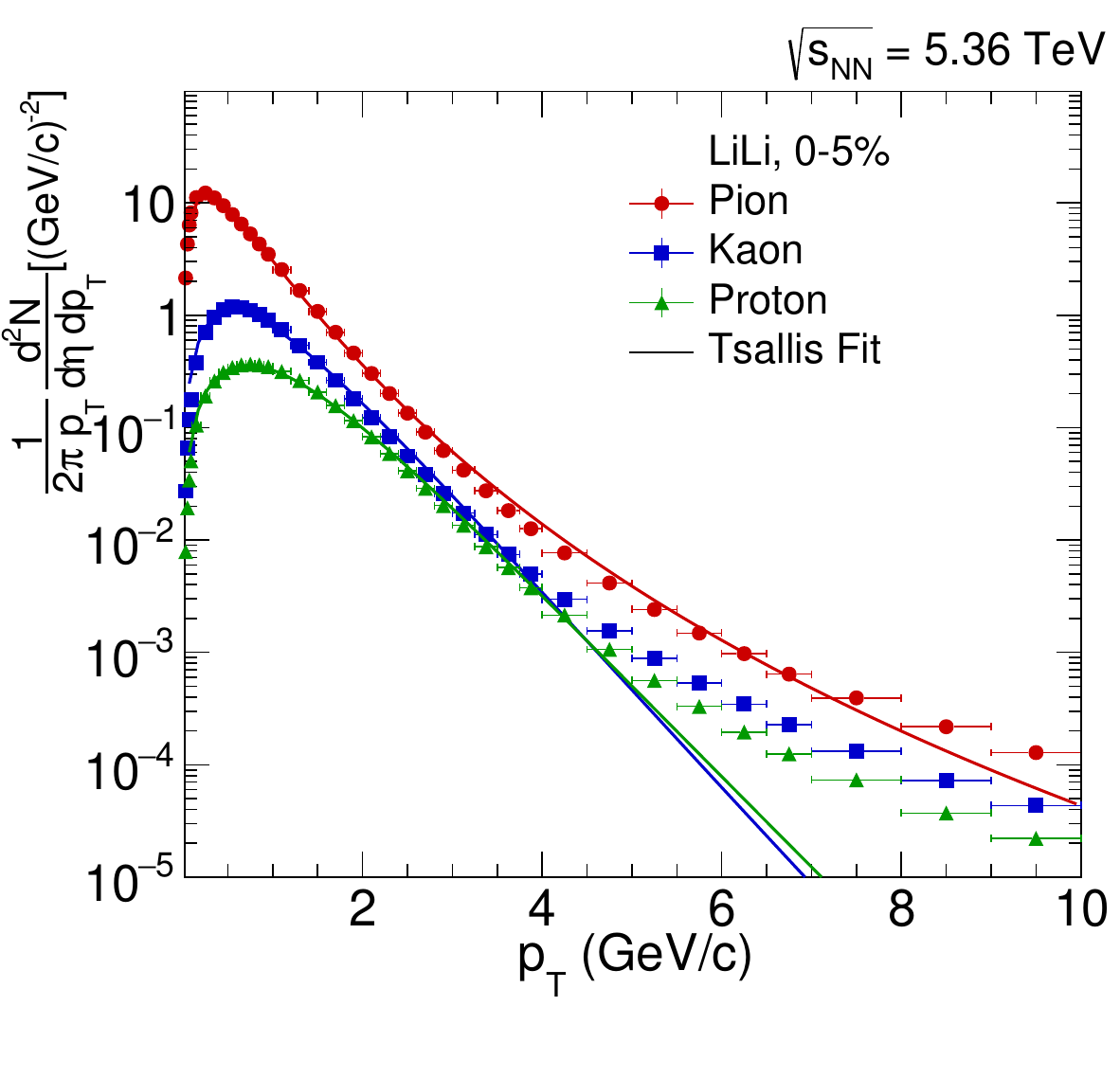}
\includegraphics[width=0.2\linewidth]{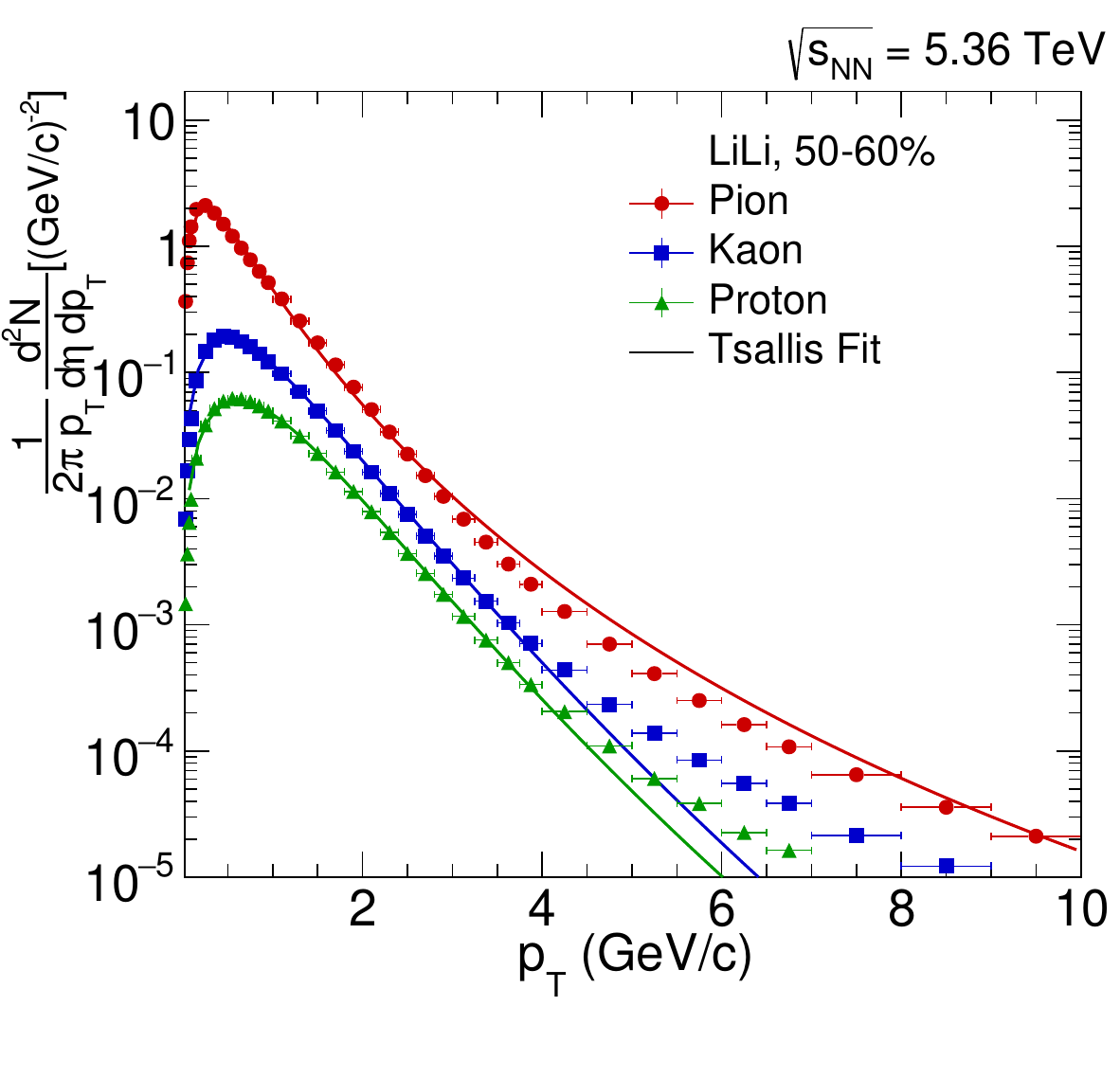}
\includegraphics[width=0.2\linewidth]{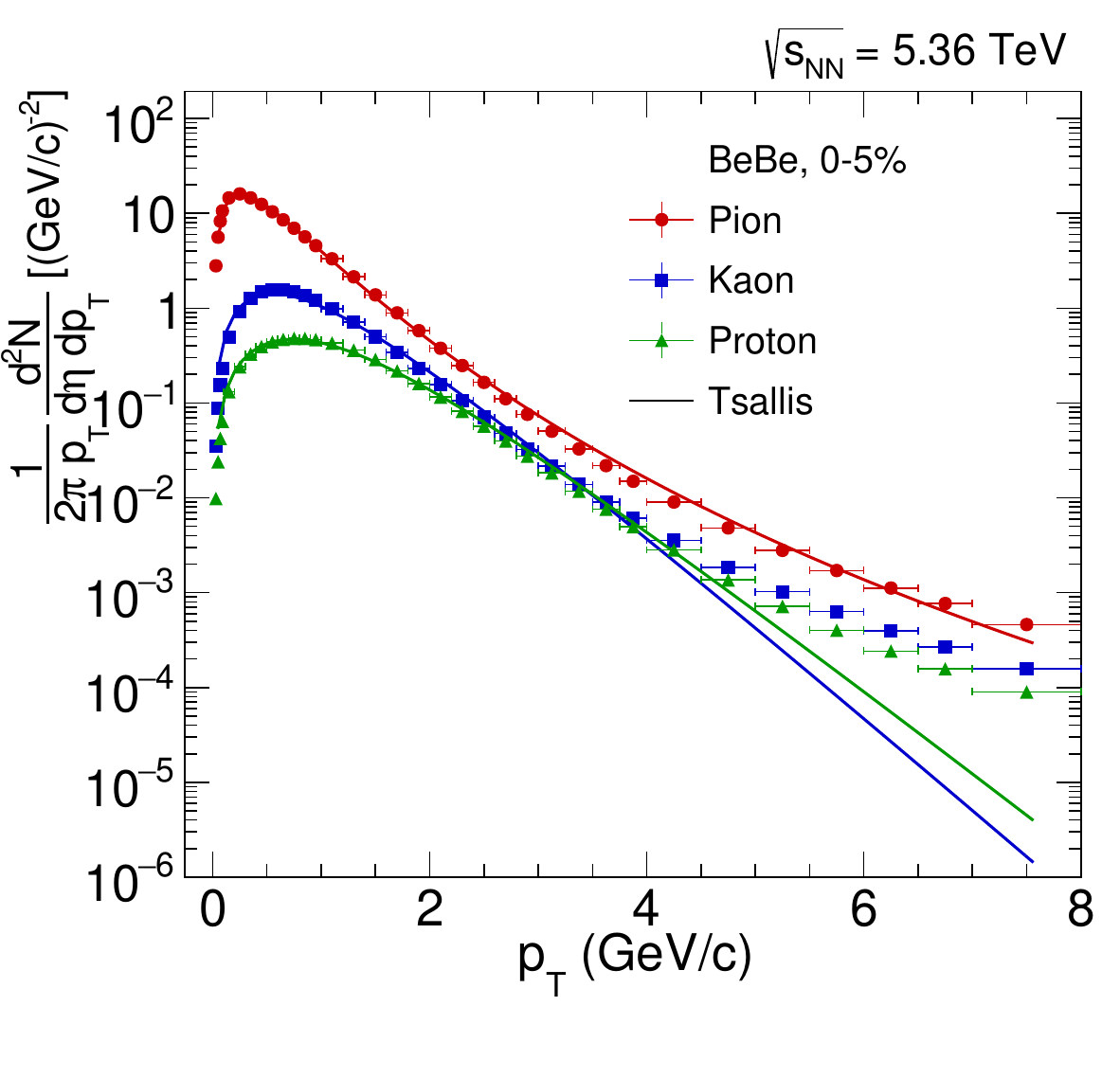}
\includegraphics[width=0.2\linewidth]{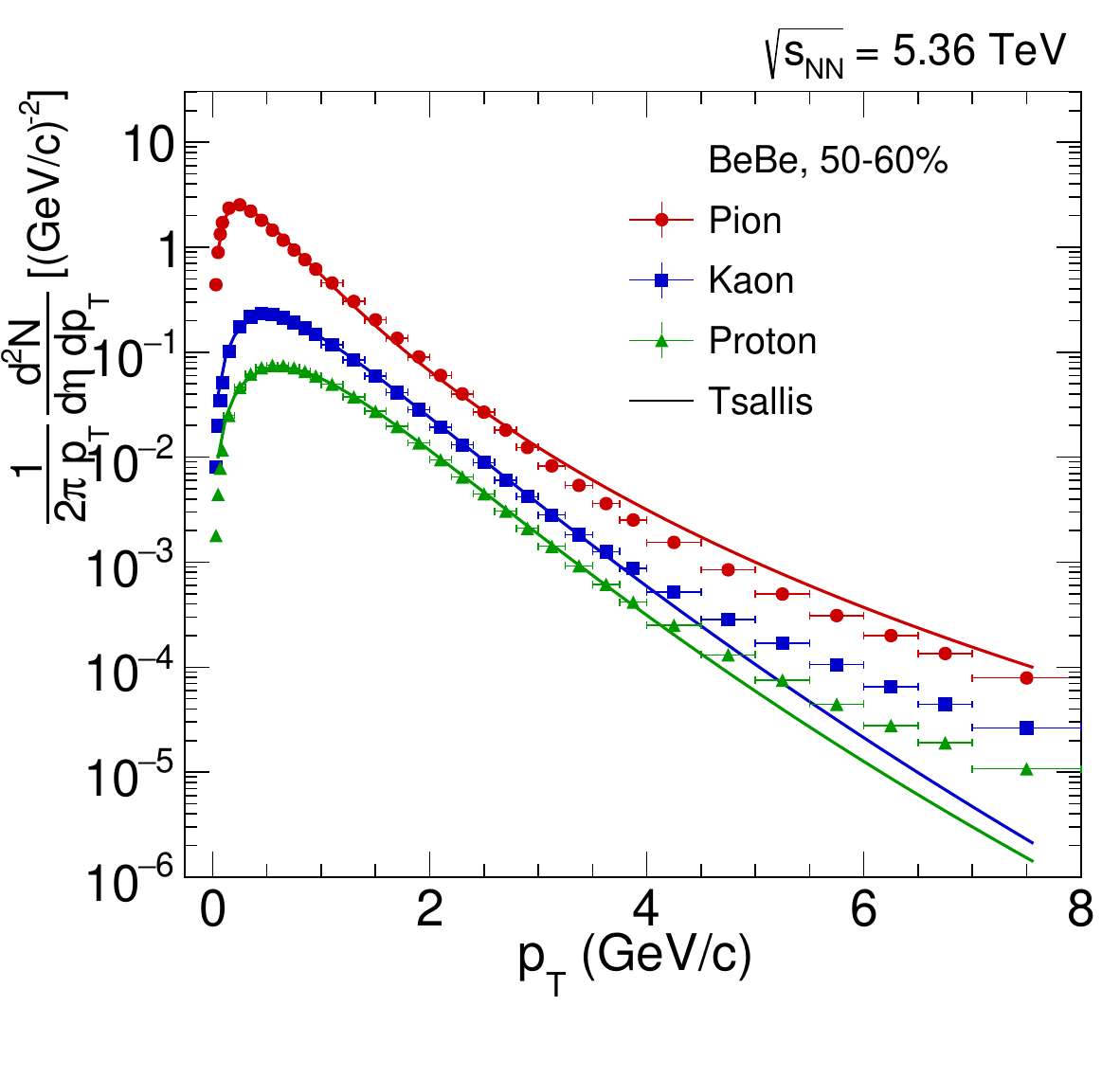}
\includegraphics[width=0.2\linewidth]{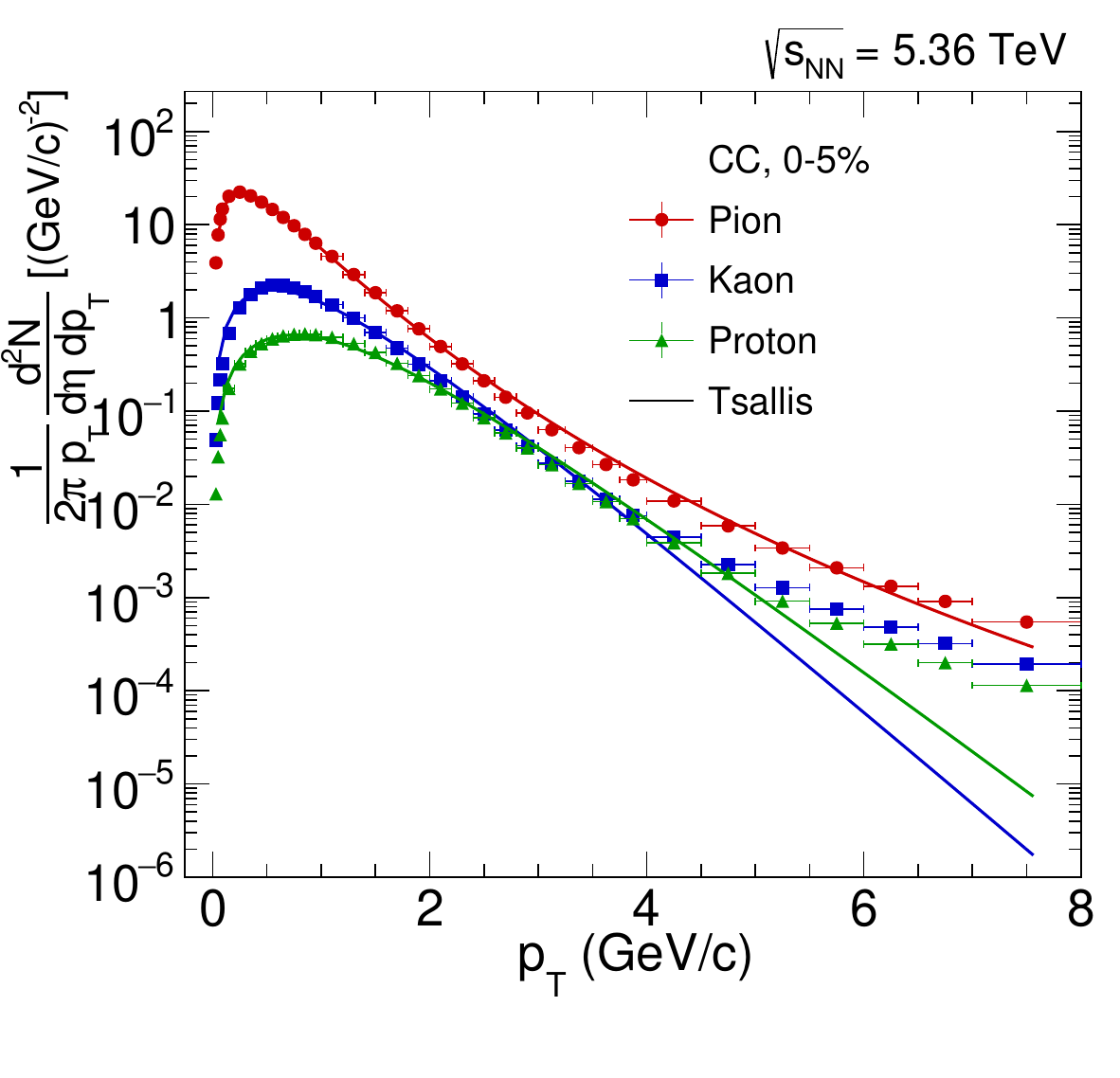}
\includegraphics[width=0.2\linewidth]{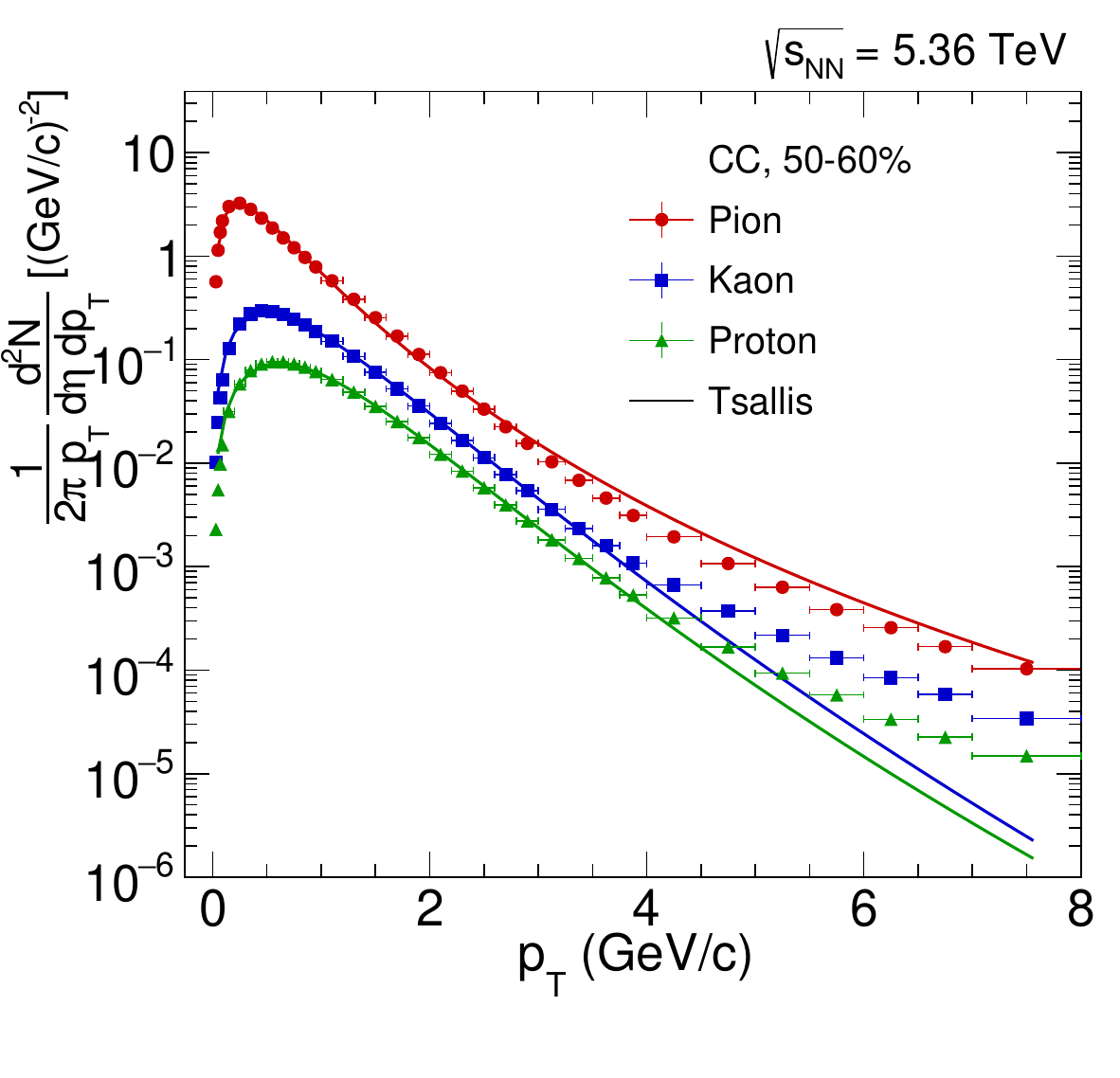}
\includegraphics[width=0.2\linewidth]{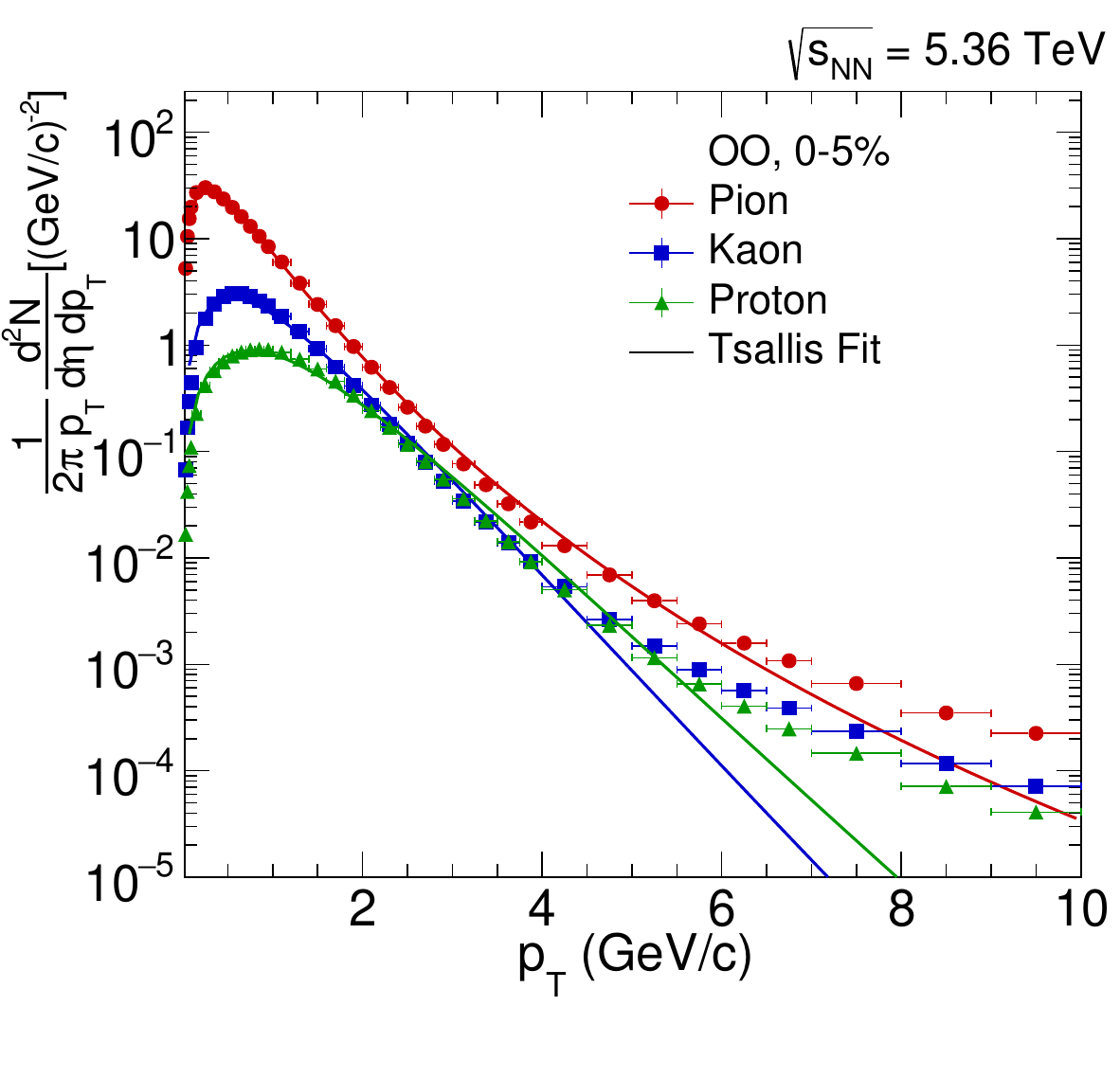}
\includegraphics[width=0.2\linewidth]{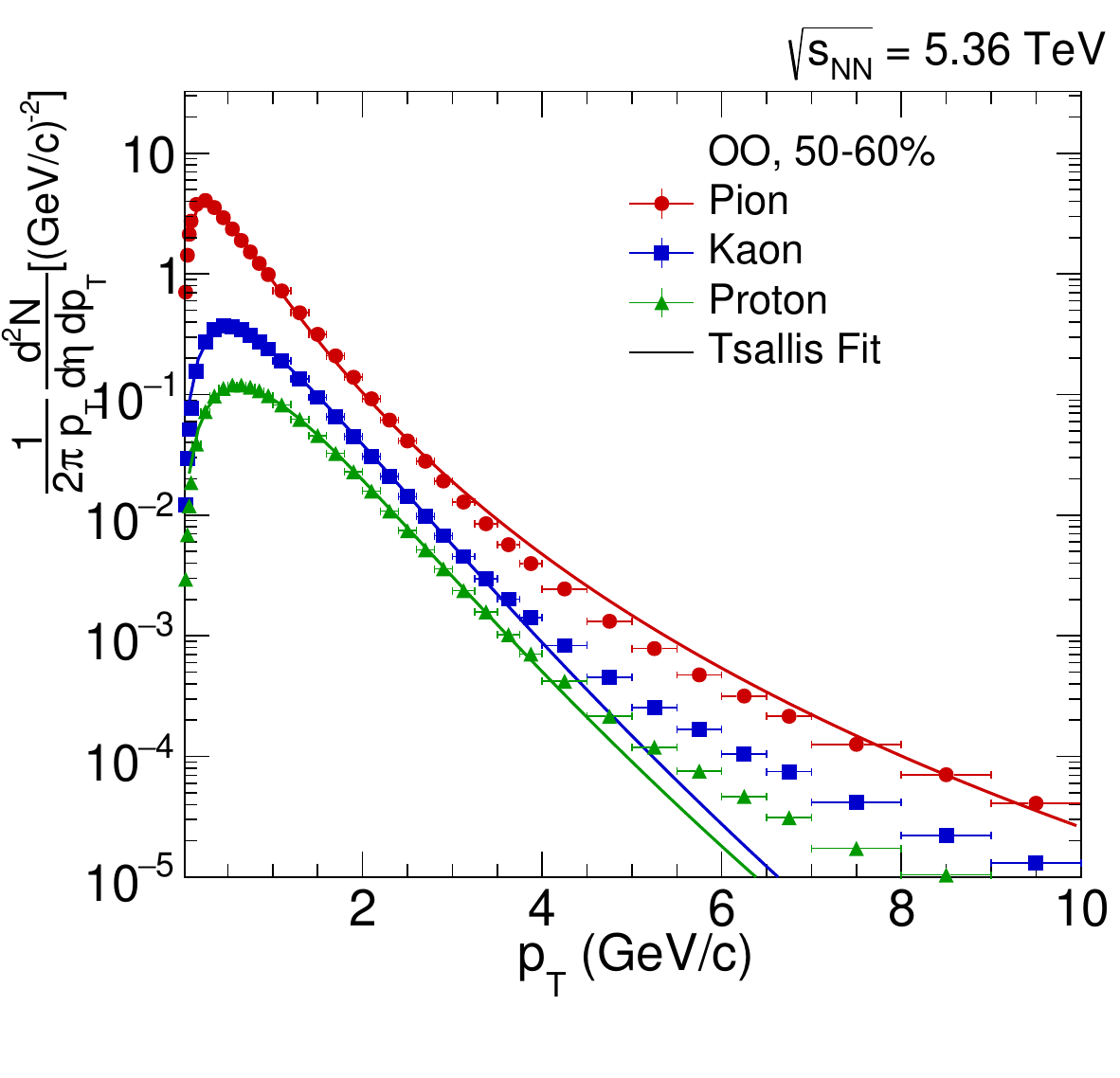}
\includegraphics[width=0.2\linewidth]{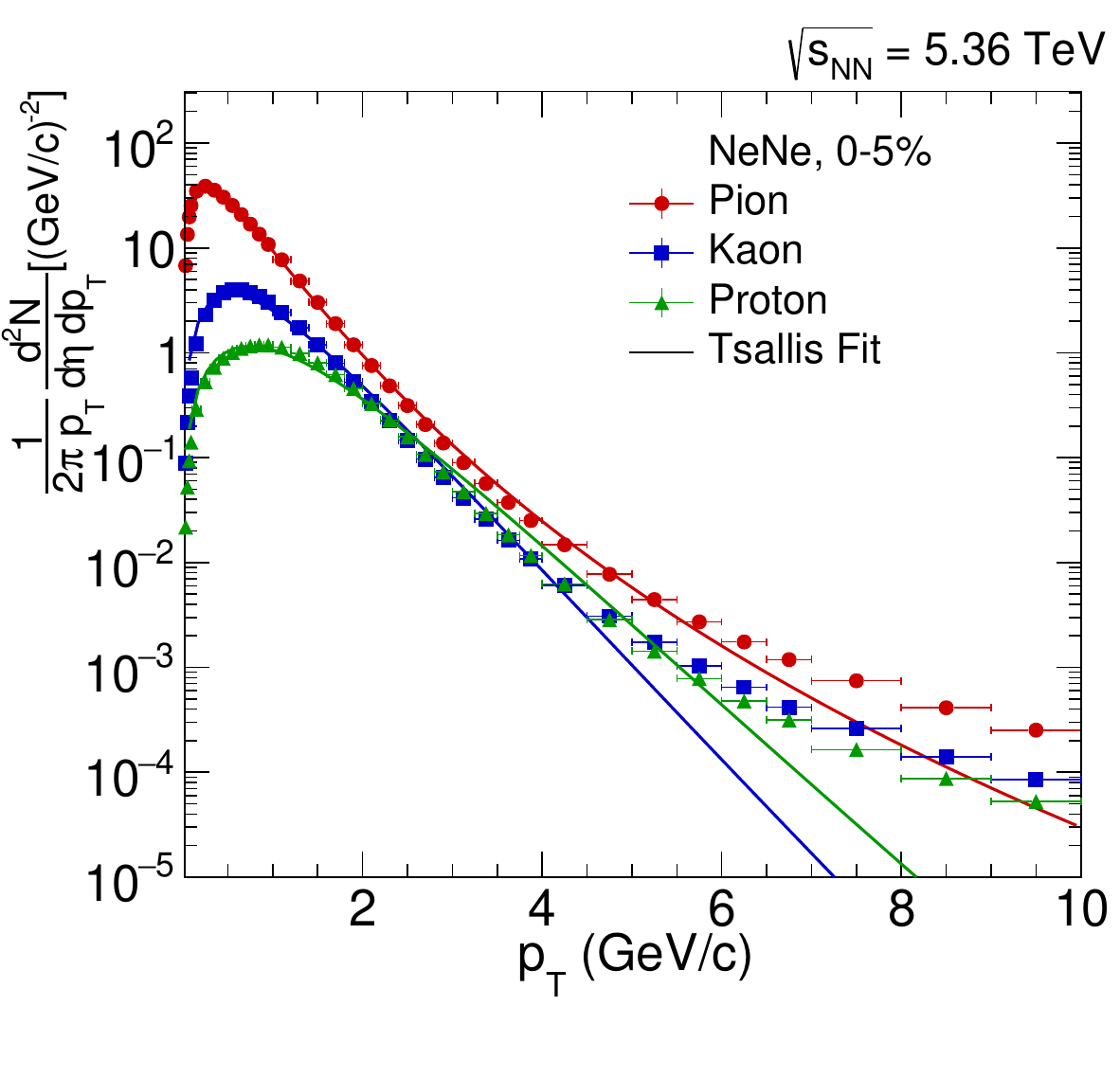}
\includegraphics[width=0.2\linewidth]{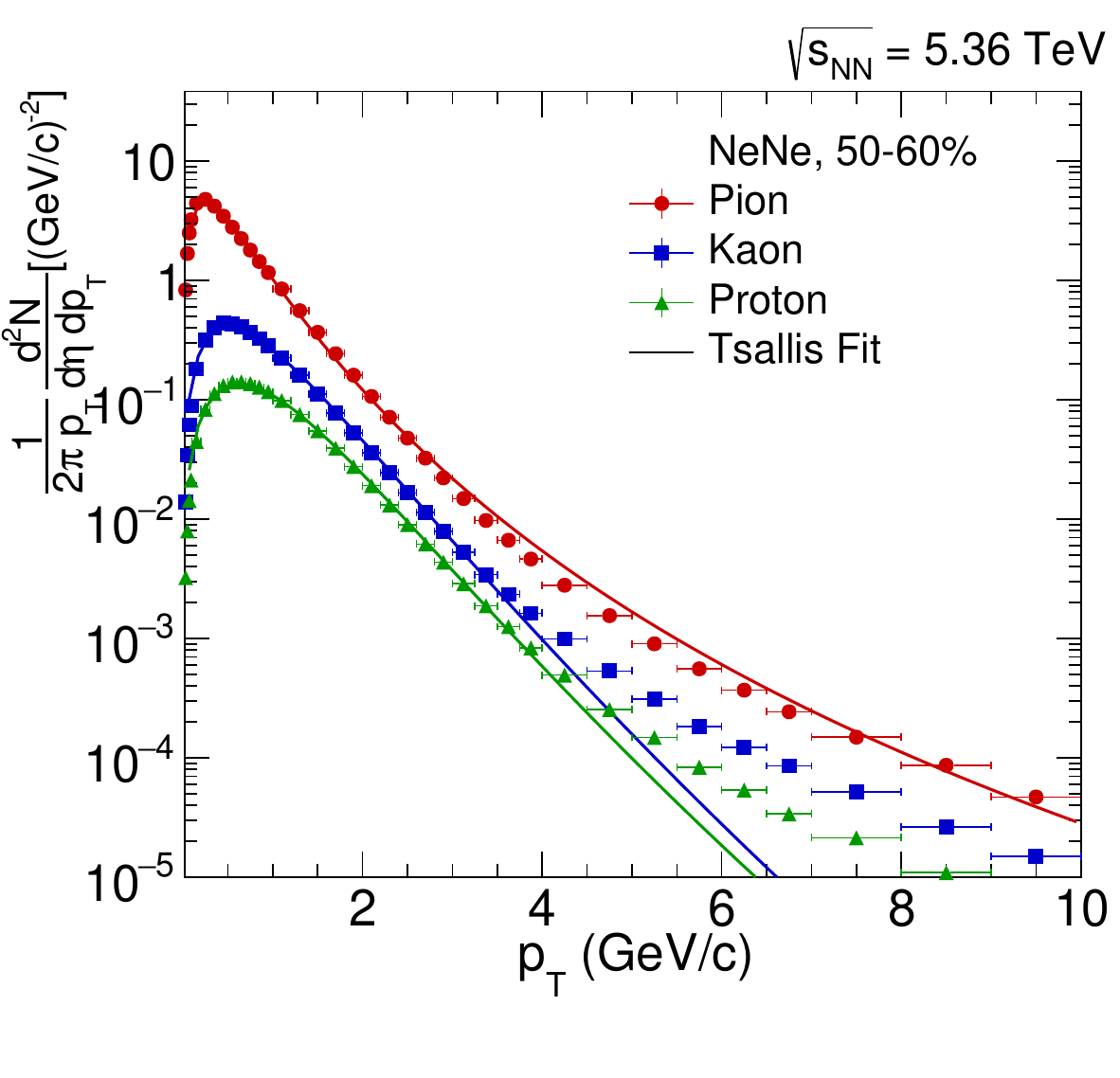}
\includegraphics[width=0.2\linewidth]{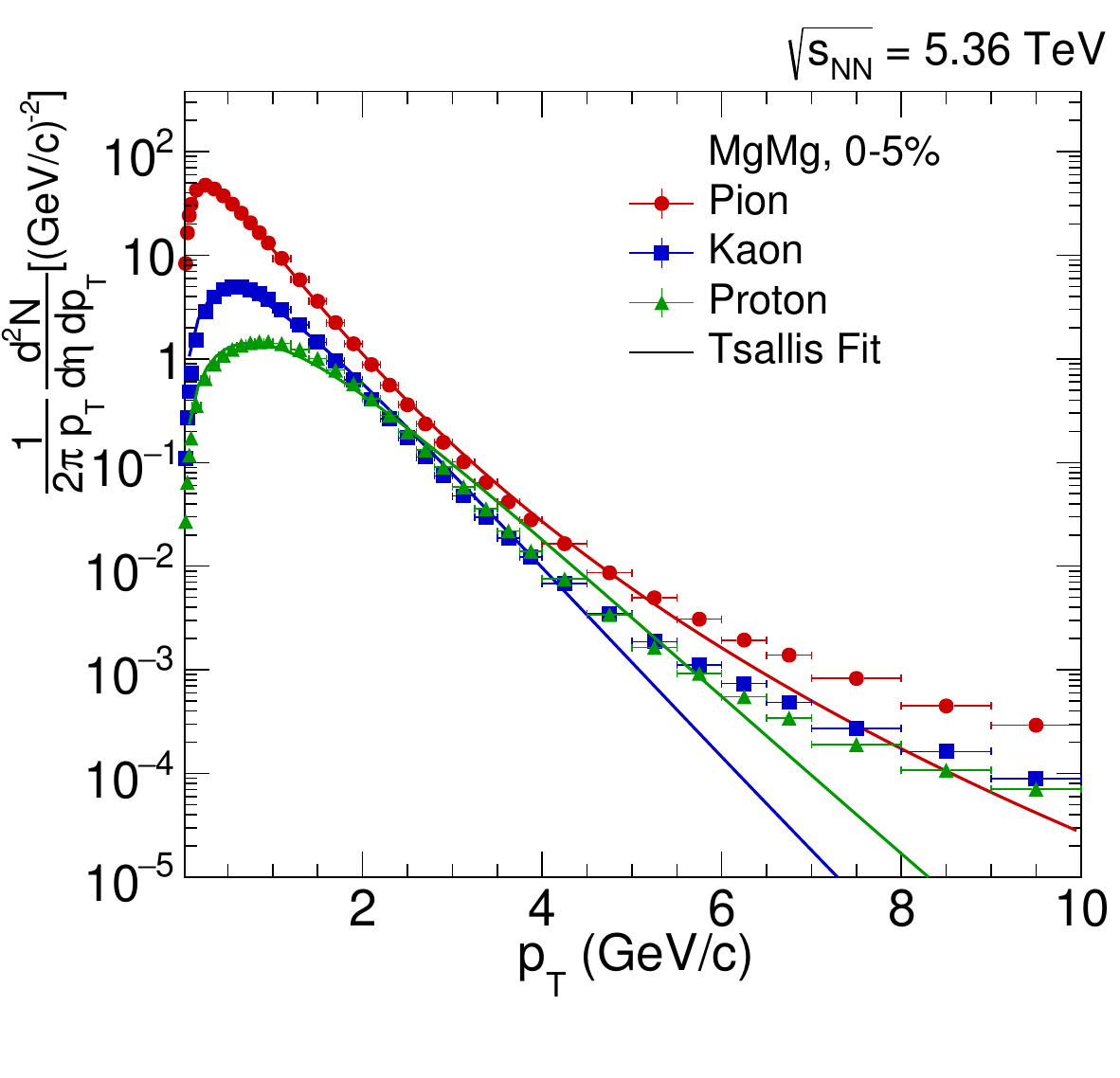}
\includegraphics[width=0.2\linewidth]{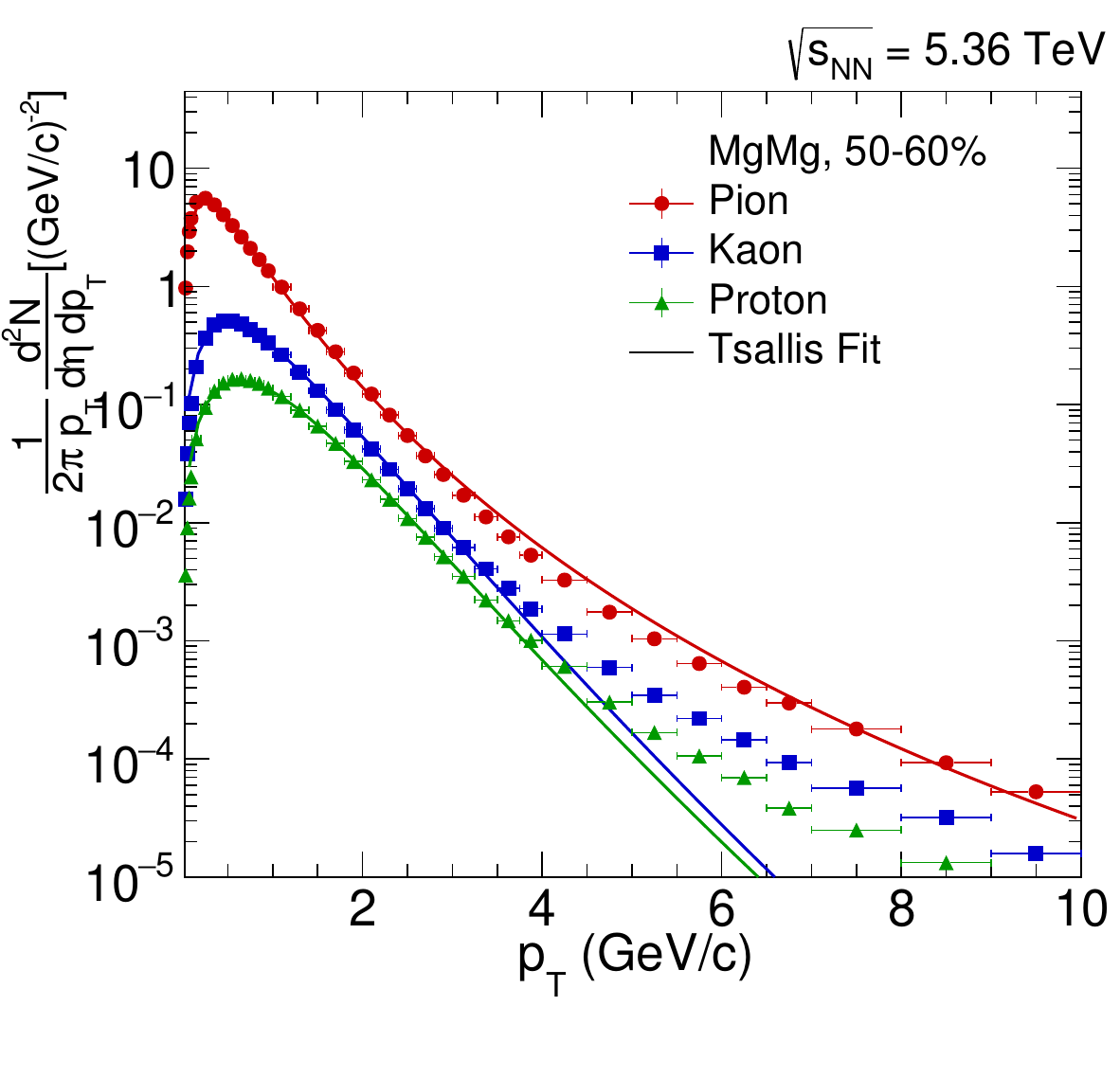}
\includegraphics[width=0.2\linewidth]{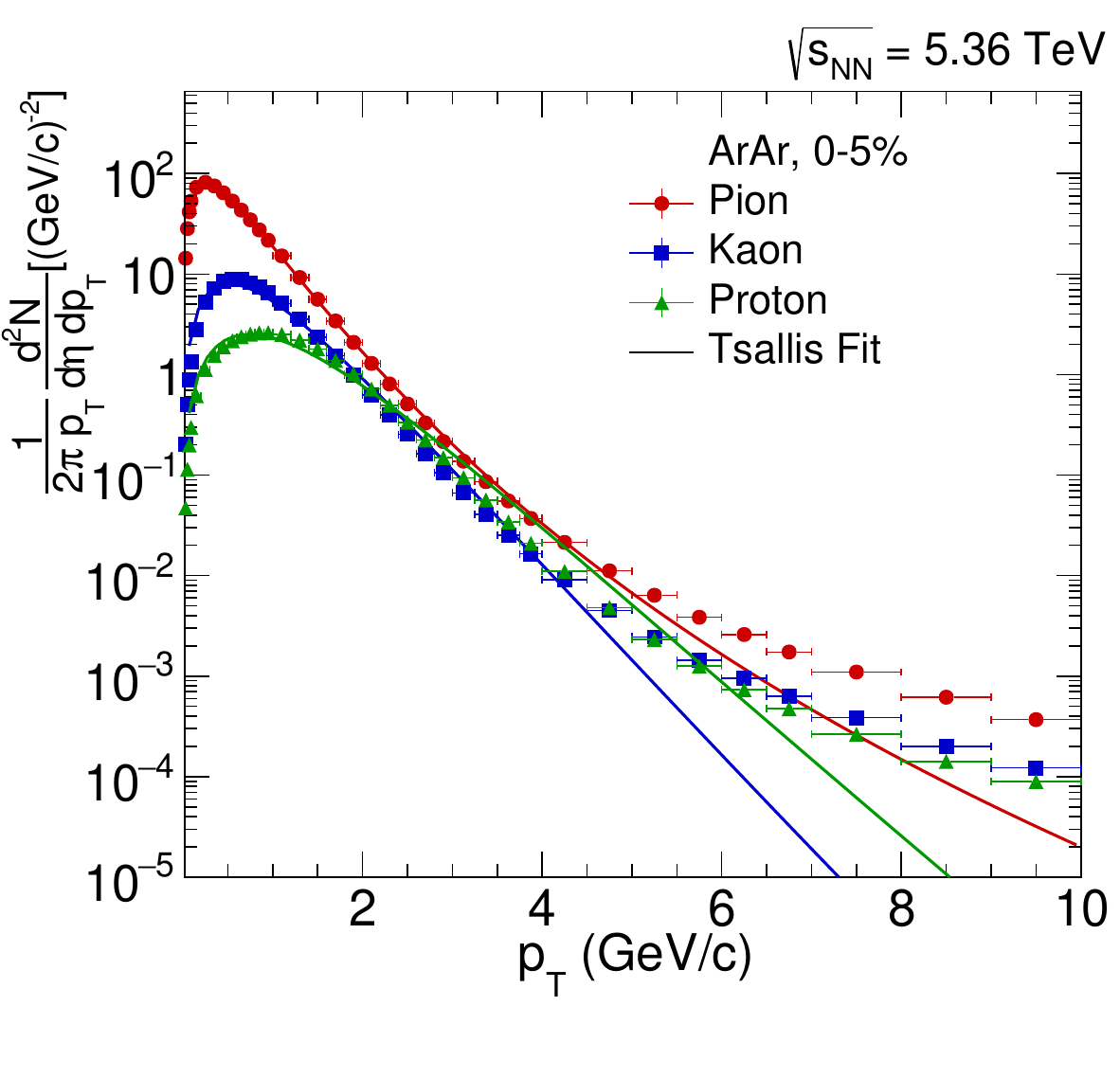}
\includegraphics[width=0.2\linewidth]{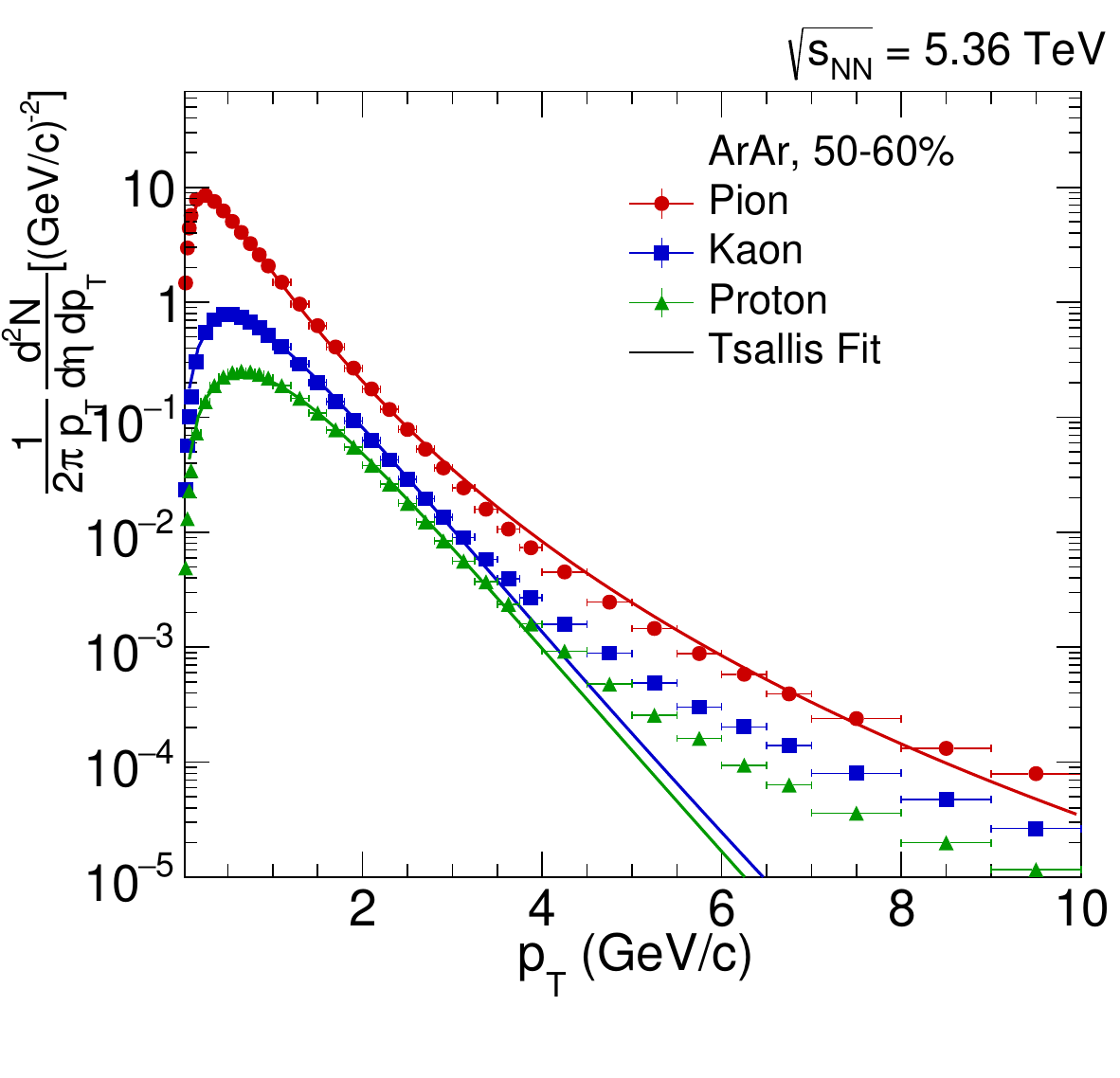}
\includegraphics[width=0.2\linewidth]{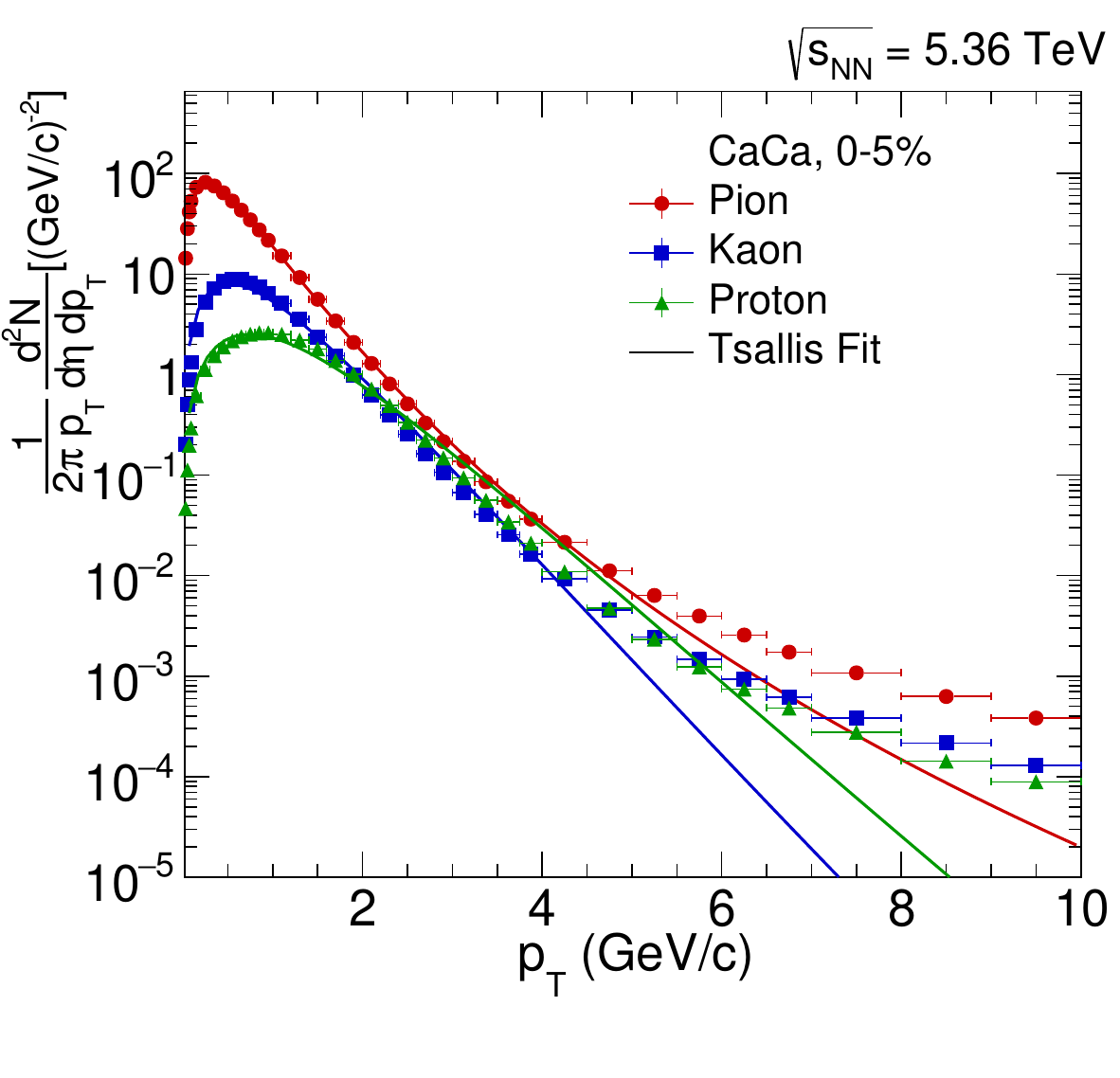}
\includegraphics[width=0.2\linewidth]{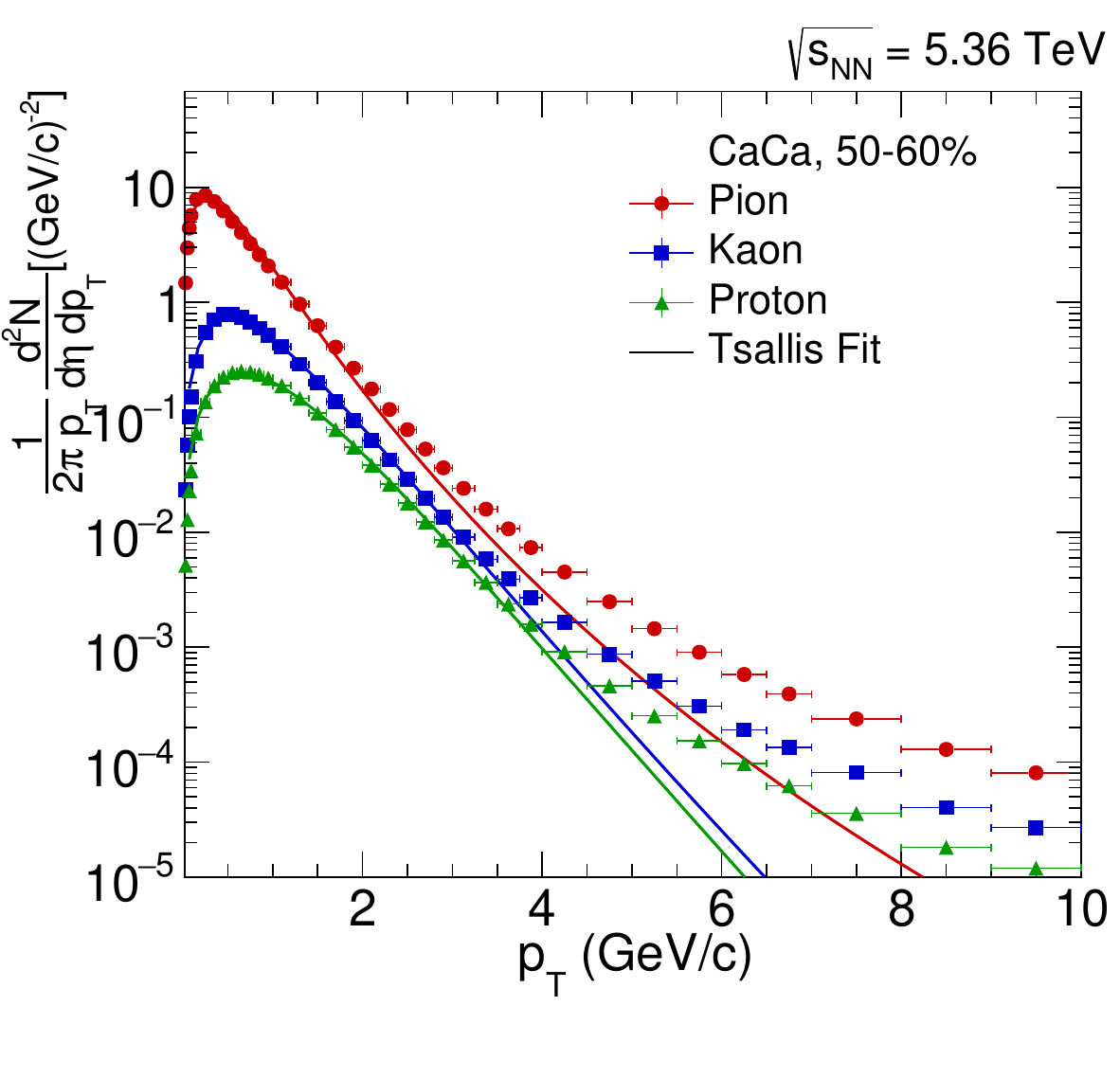}
\includegraphics[width=0.2\linewidth]{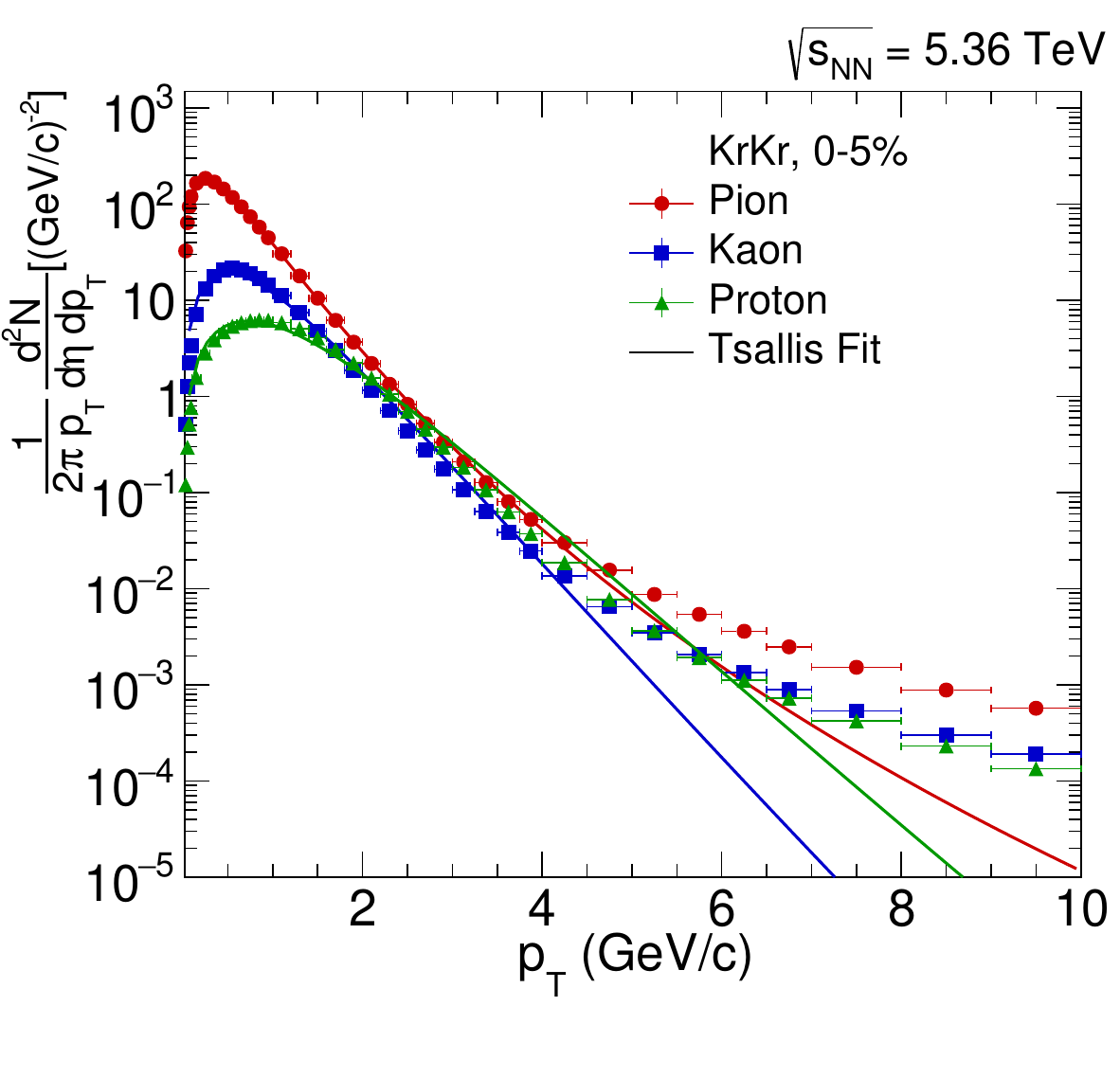}
\includegraphics[width=0.2\linewidth]{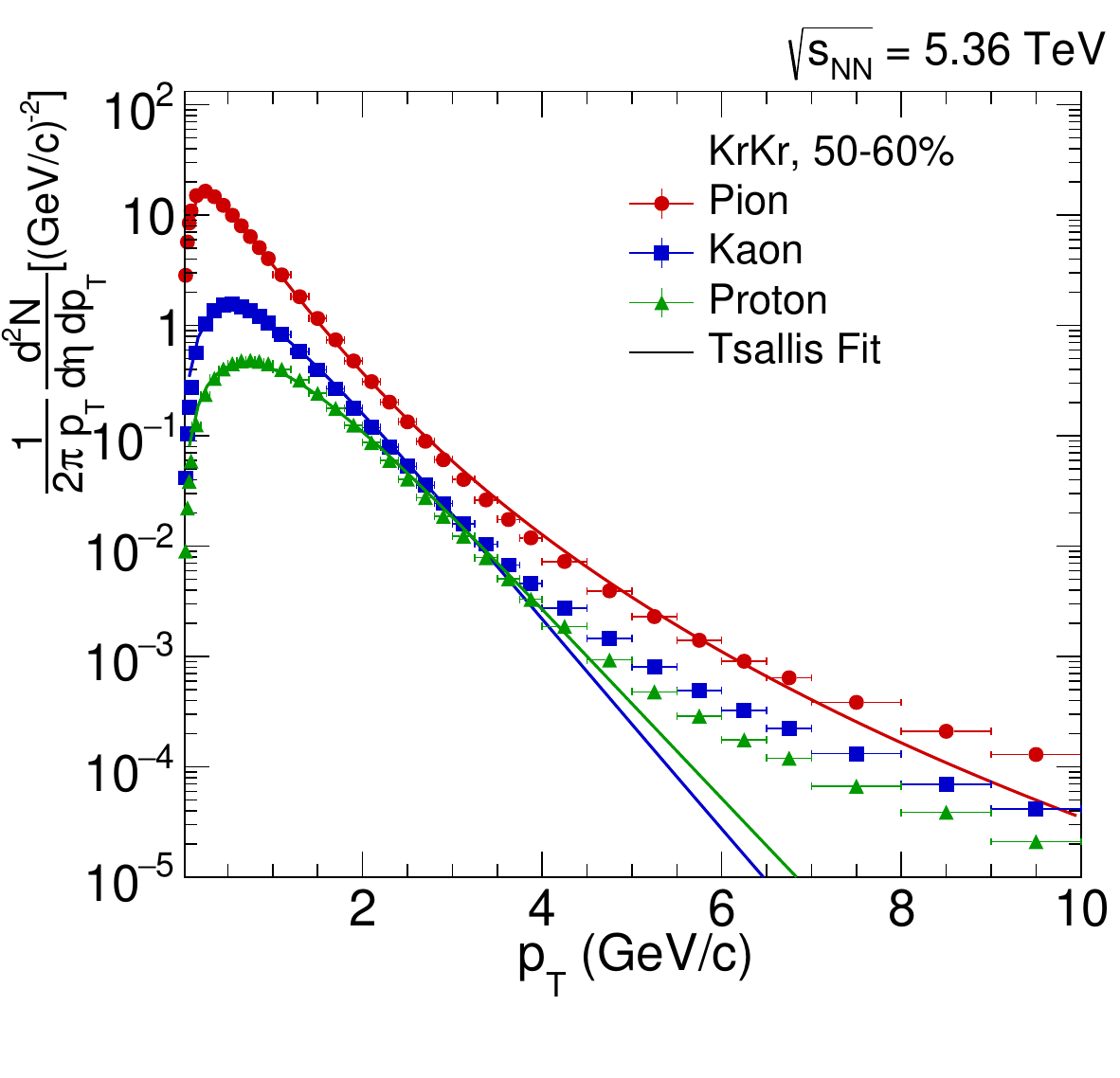}
\includegraphics[width=0.2\linewidth]{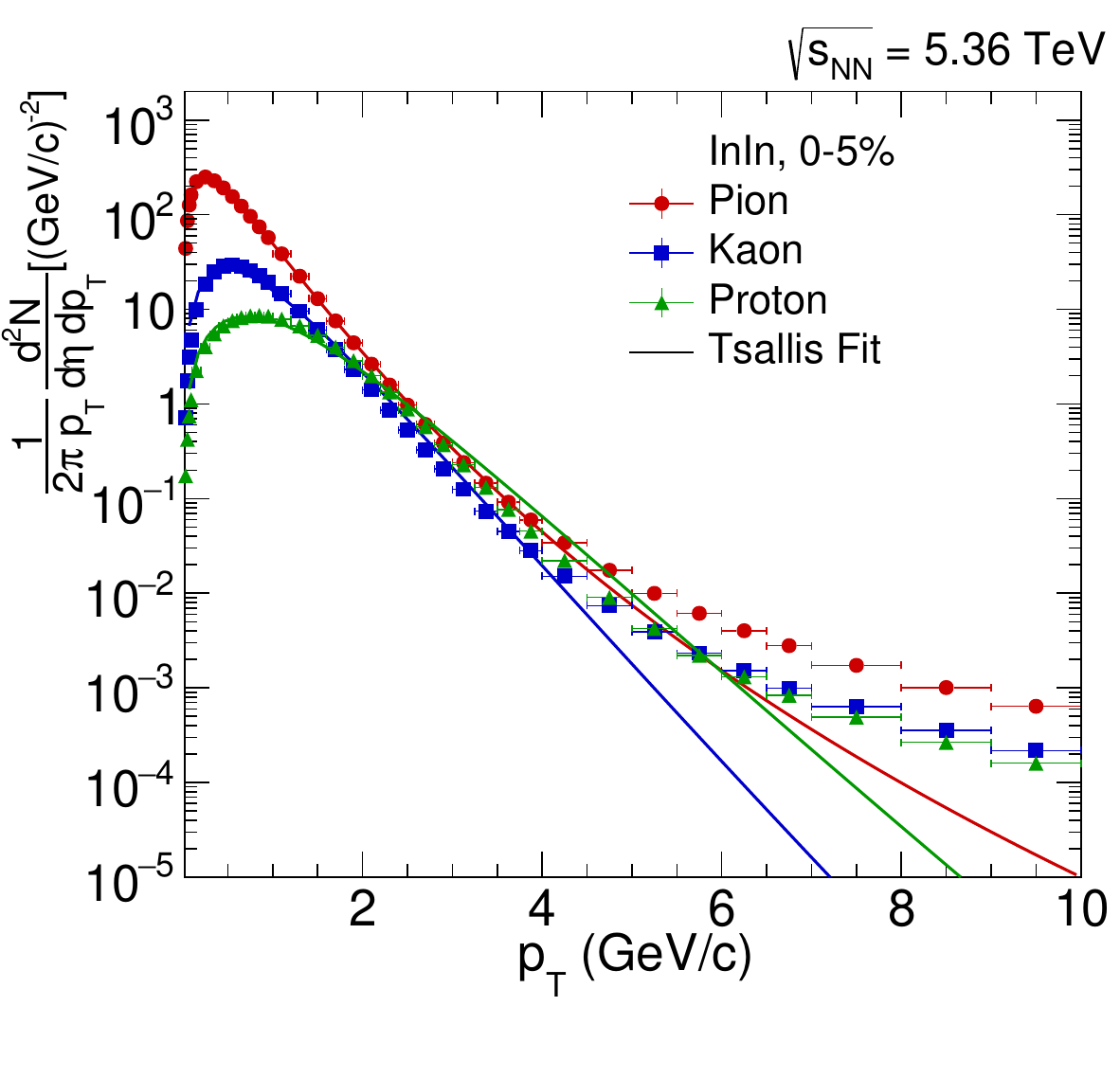}
\includegraphics[width=0.2\linewidth]{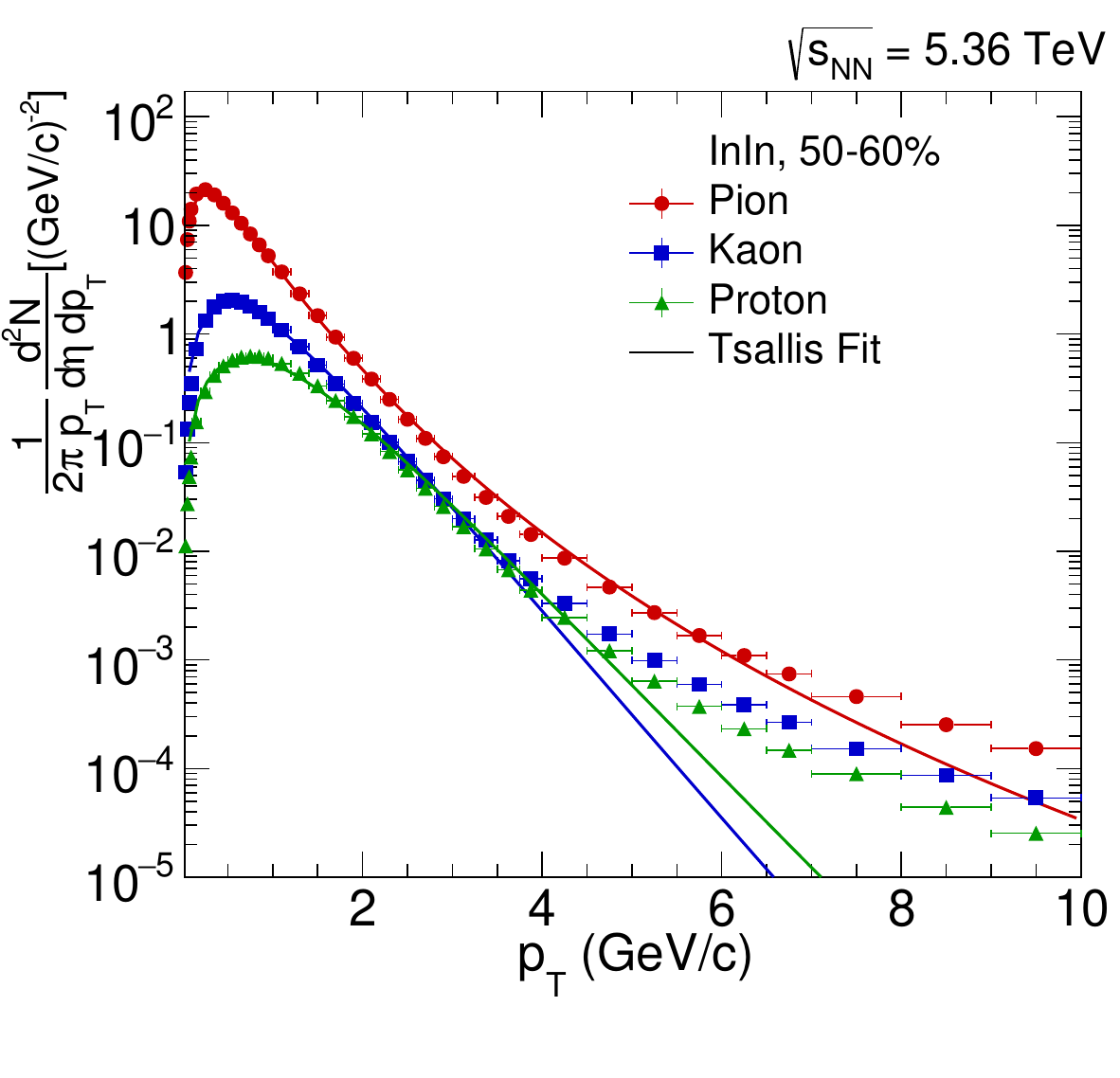}
\includegraphics[width=0.2\linewidth]{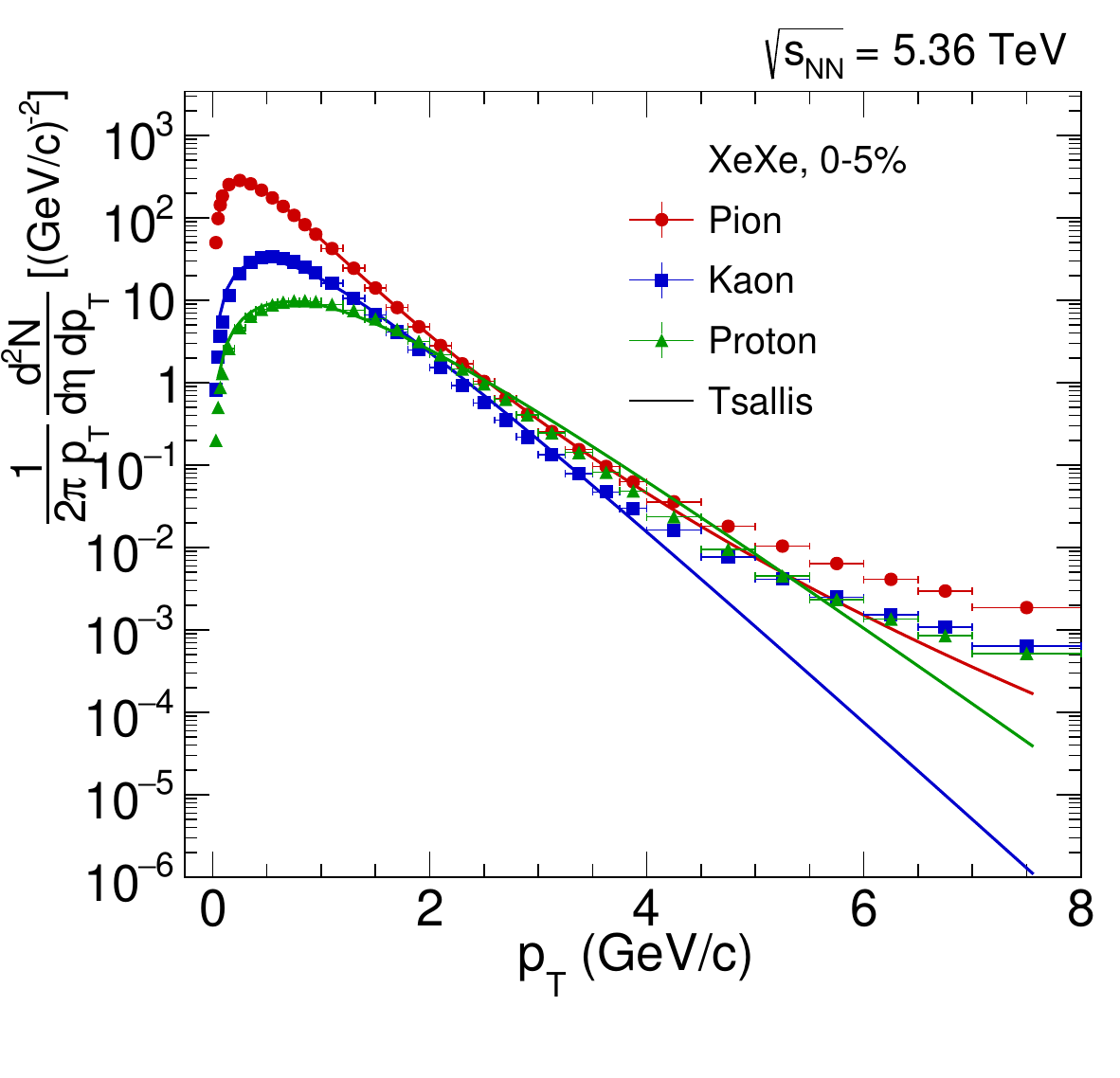}
\includegraphics[width=0.2\linewidth]{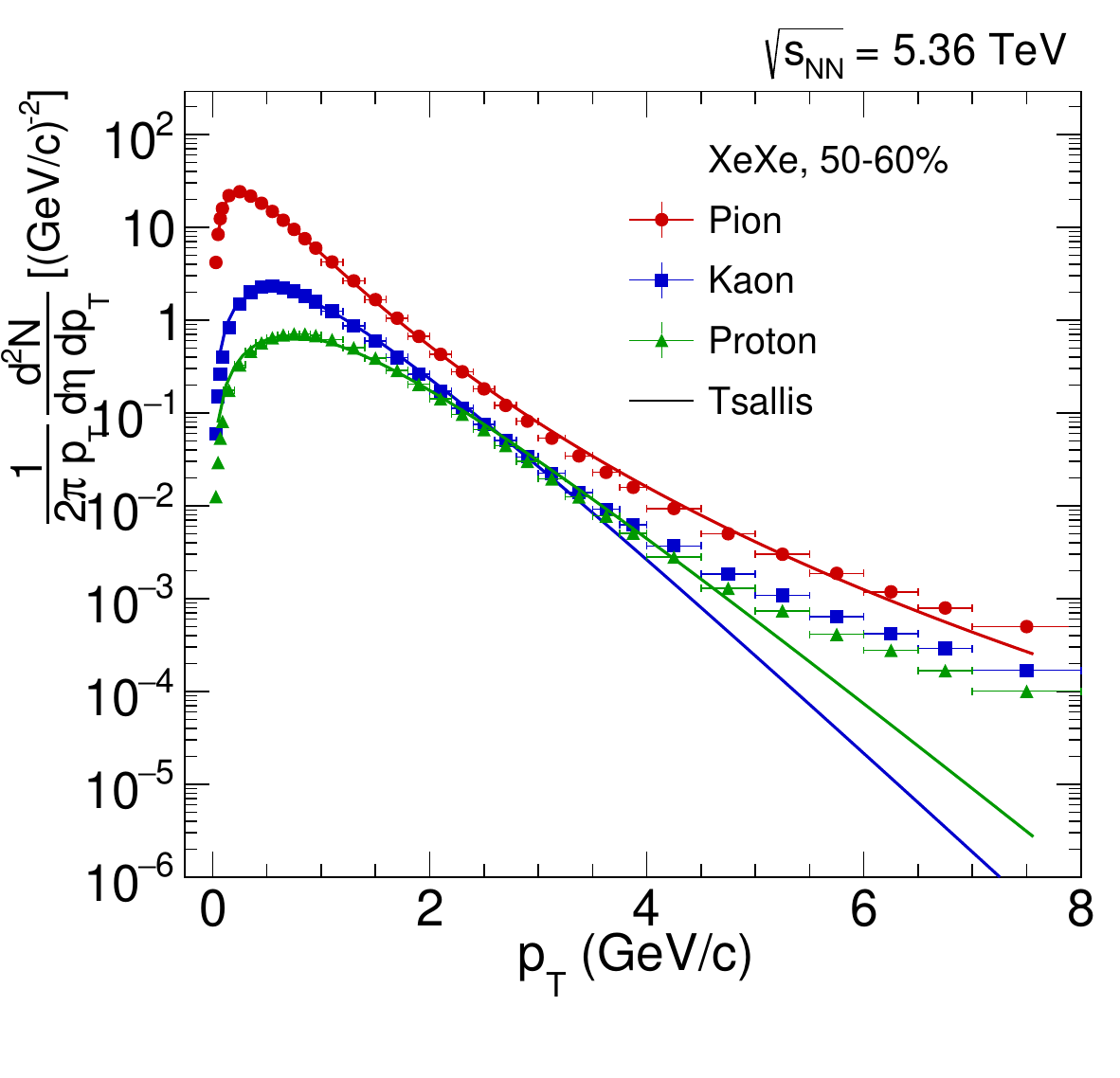}
\caption{Transverse momentum distributions for different collision systems (HeHe, LiLi, BeBe, CC, OO, NeNe, MgMg, ArAr, CaCa, KrKr, InIn and XeXe). The curves represent fits using Eq.~(3).}
\label{fig:ptSpectra_all_systems}
\end{figure}

\begin{figure}[htbp]
\centering
\includegraphics[width=0.24\linewidth]{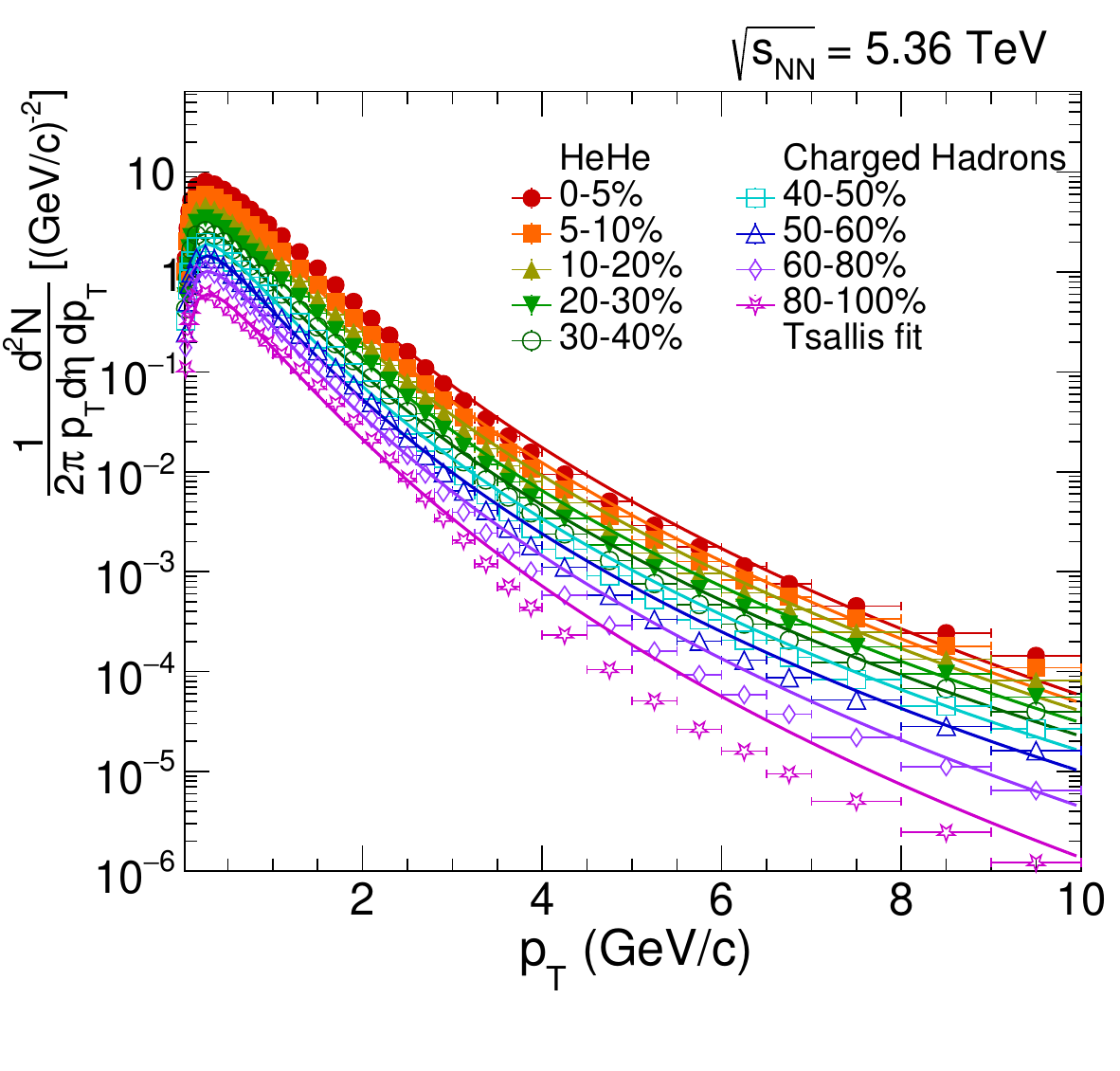}
\includegraphics[width=0.24\linewidth]{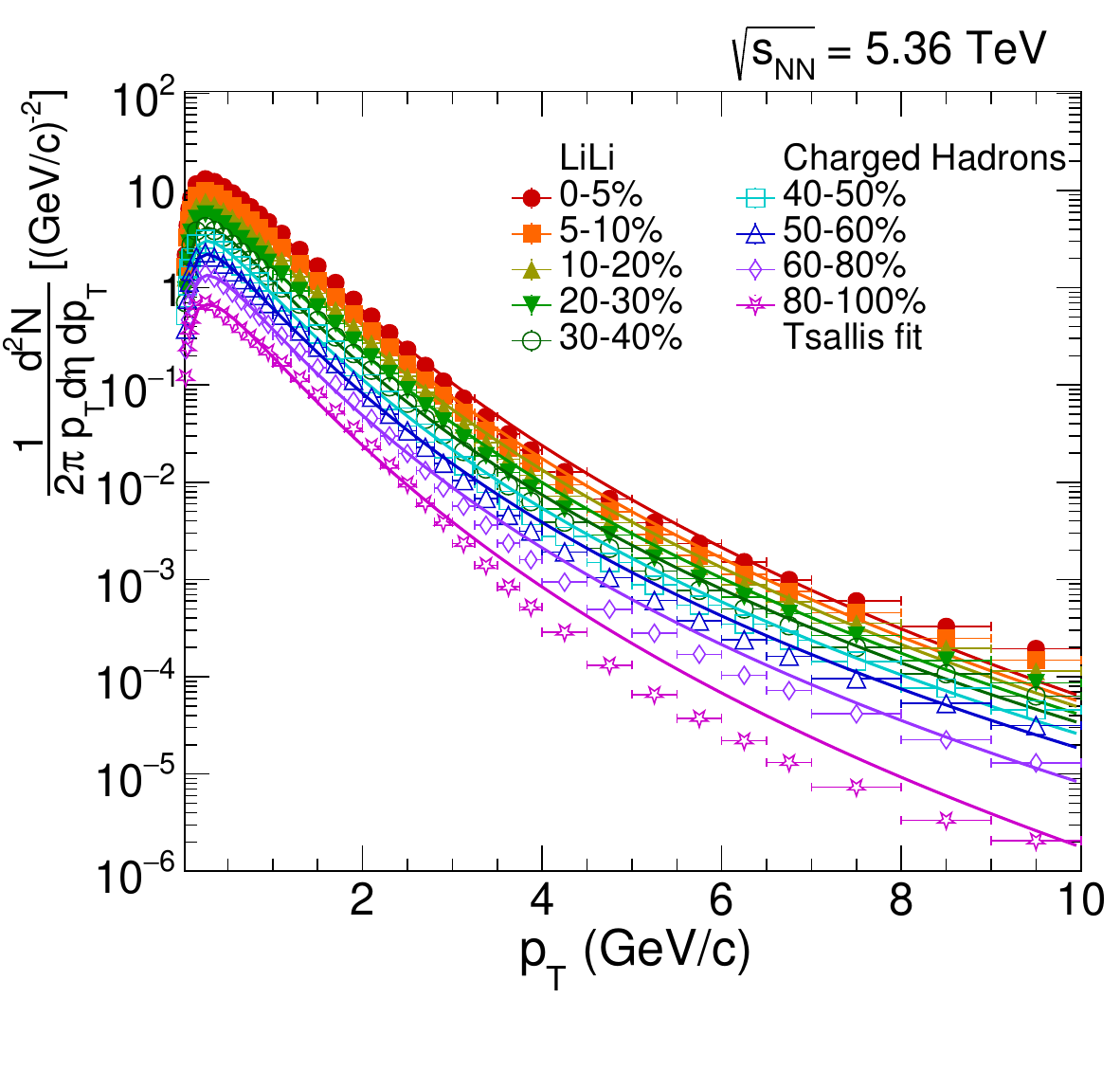}
\includegraphics[width=0.24\linewidth]{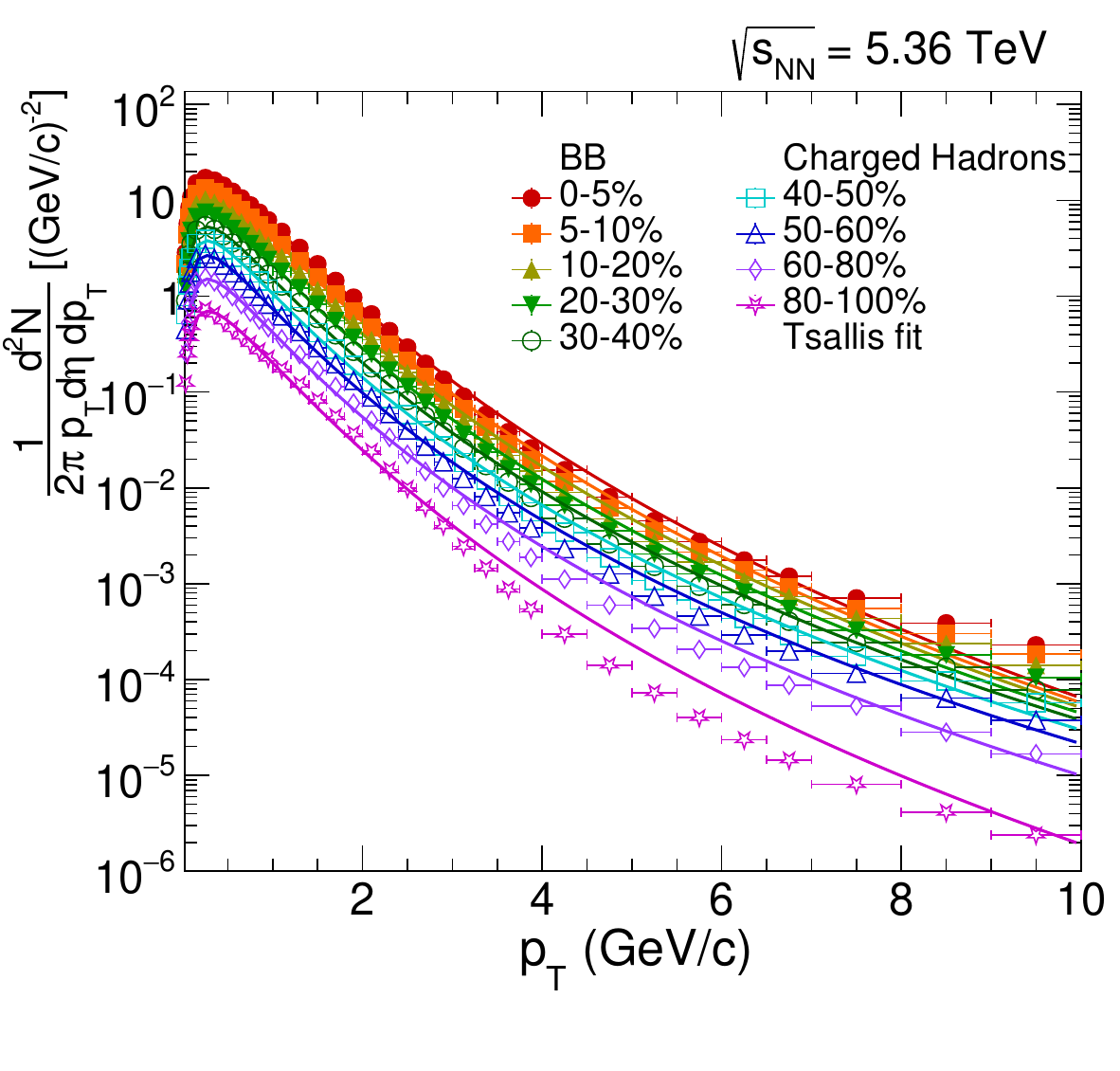}
\includegraphics[width=0.24\linewidth]{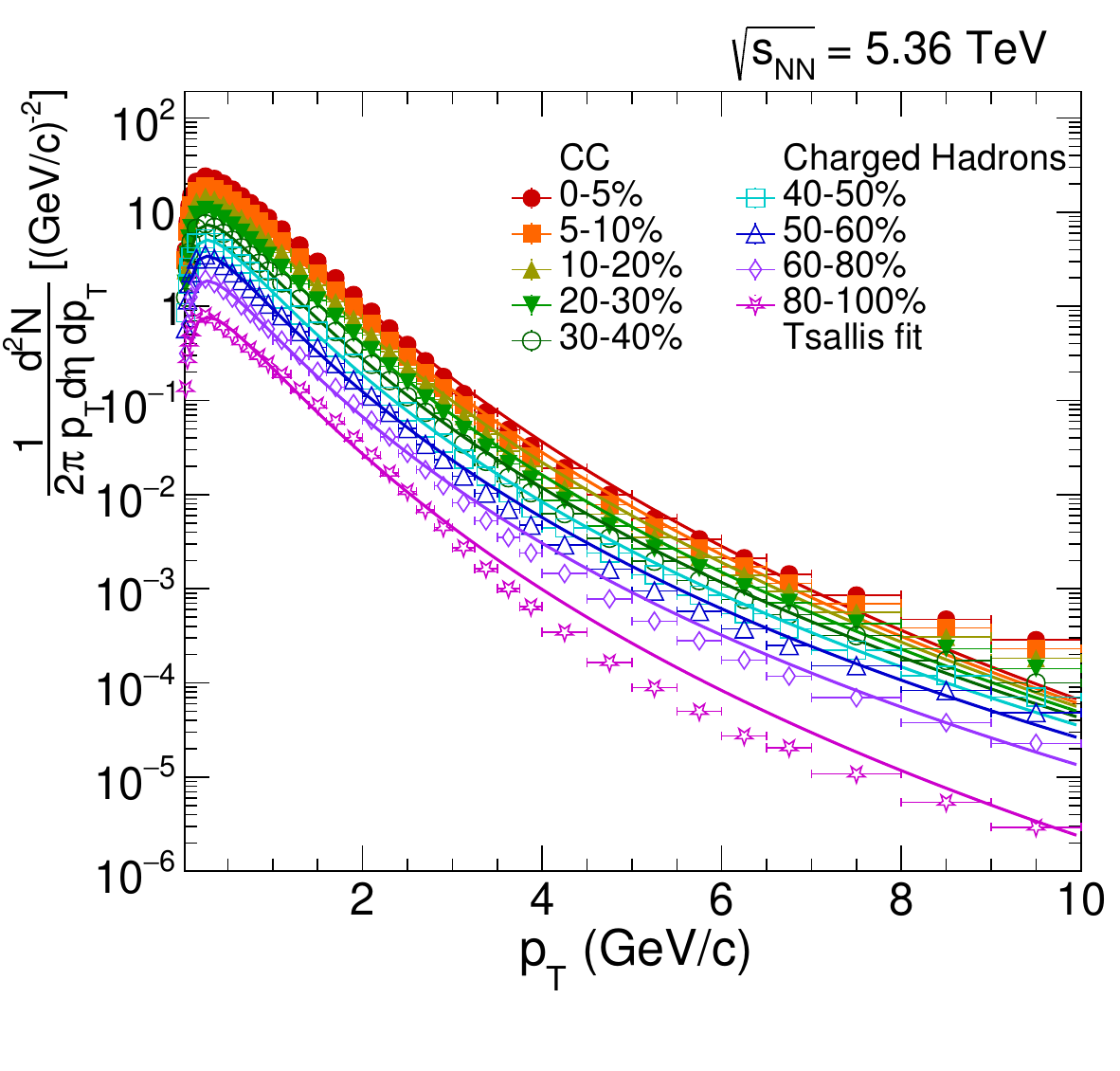}
\includegraphics[width=0.24\linewidth]{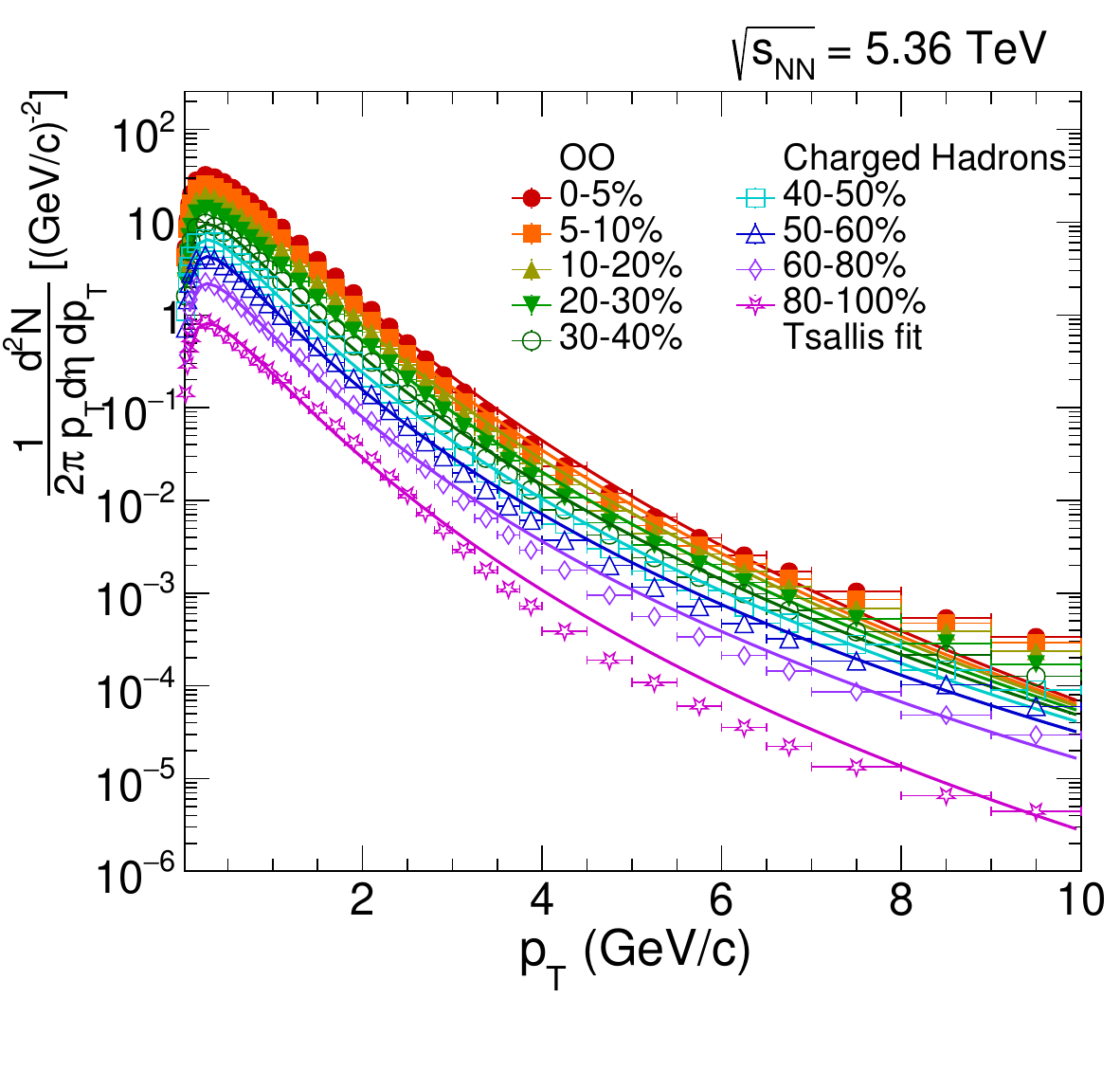}
\includegraphics[width=0.24\linewidth]{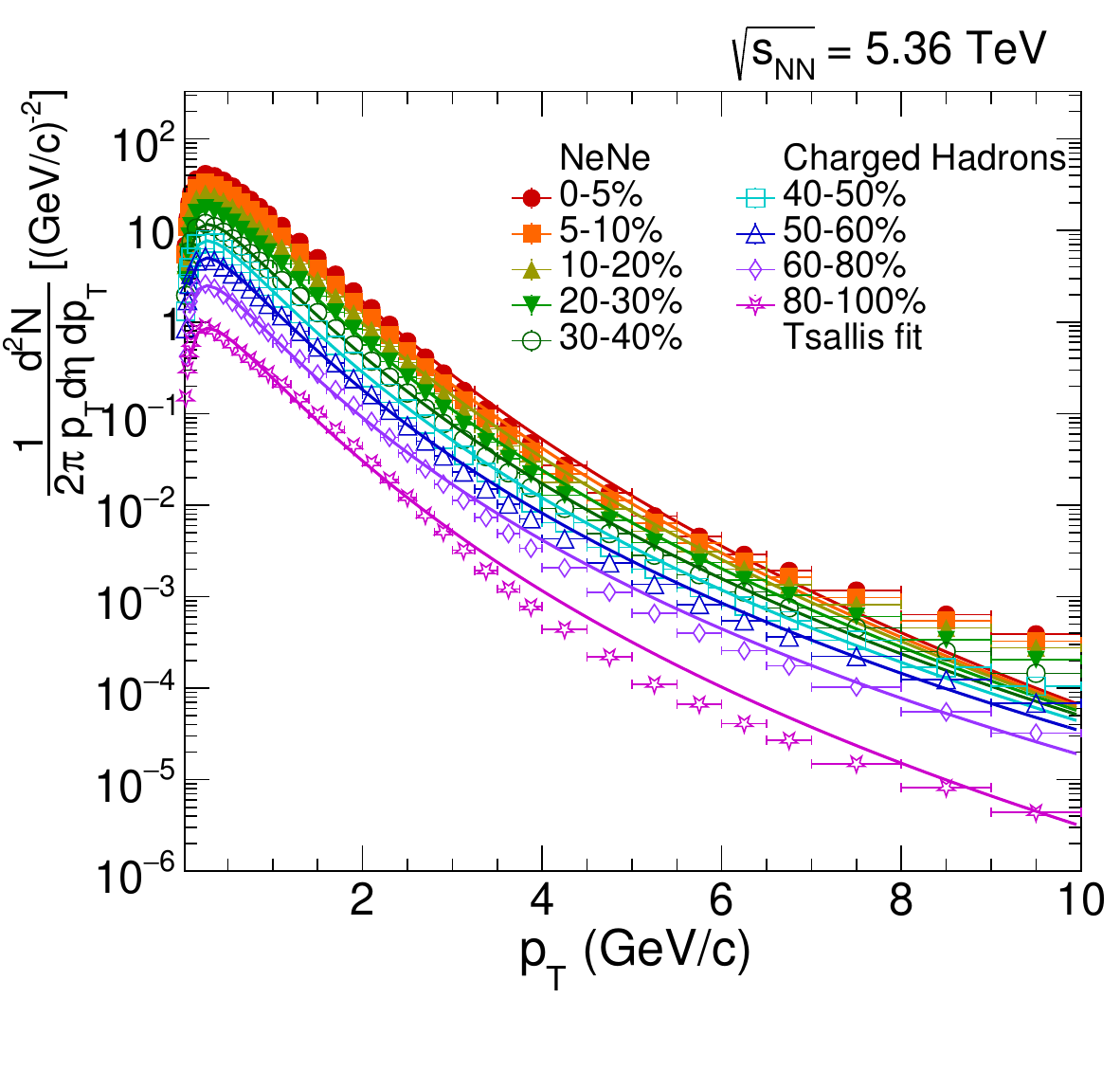}
\includegraphics[width=0.24\linewidth]{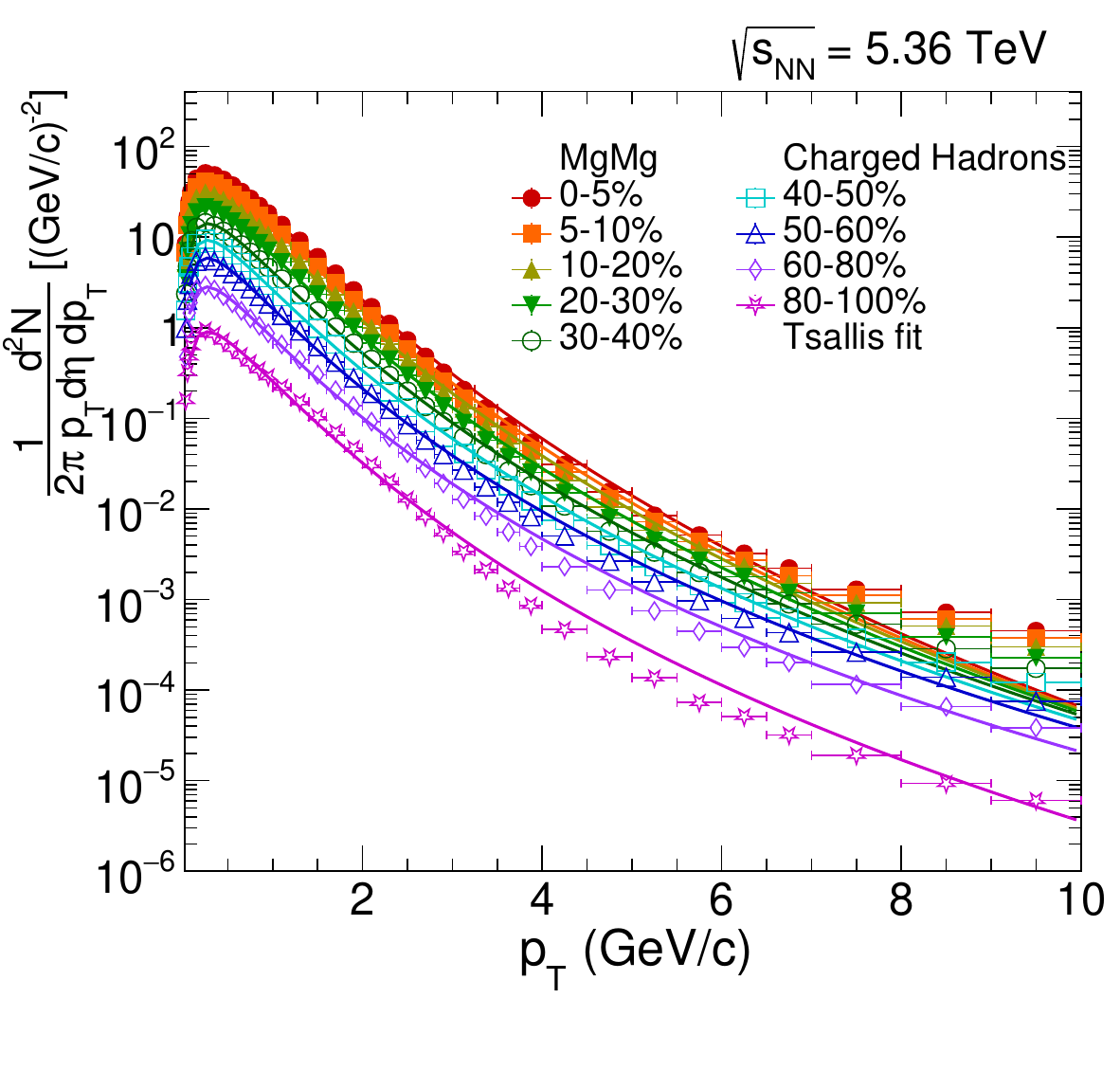}
\includegraphics[width=0.24\linewidth]{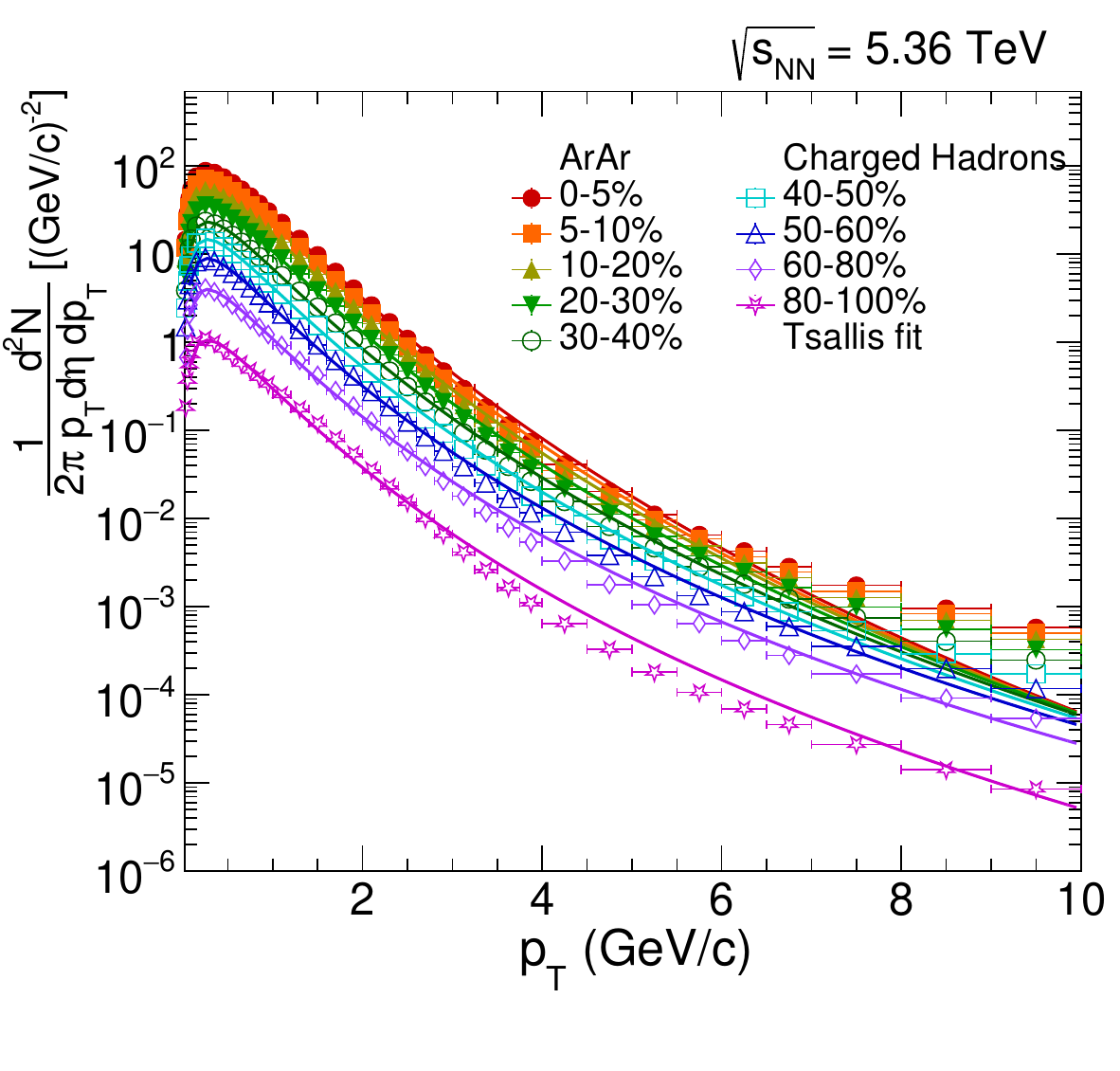}
\includegraphics[width=0.24\linewidth]{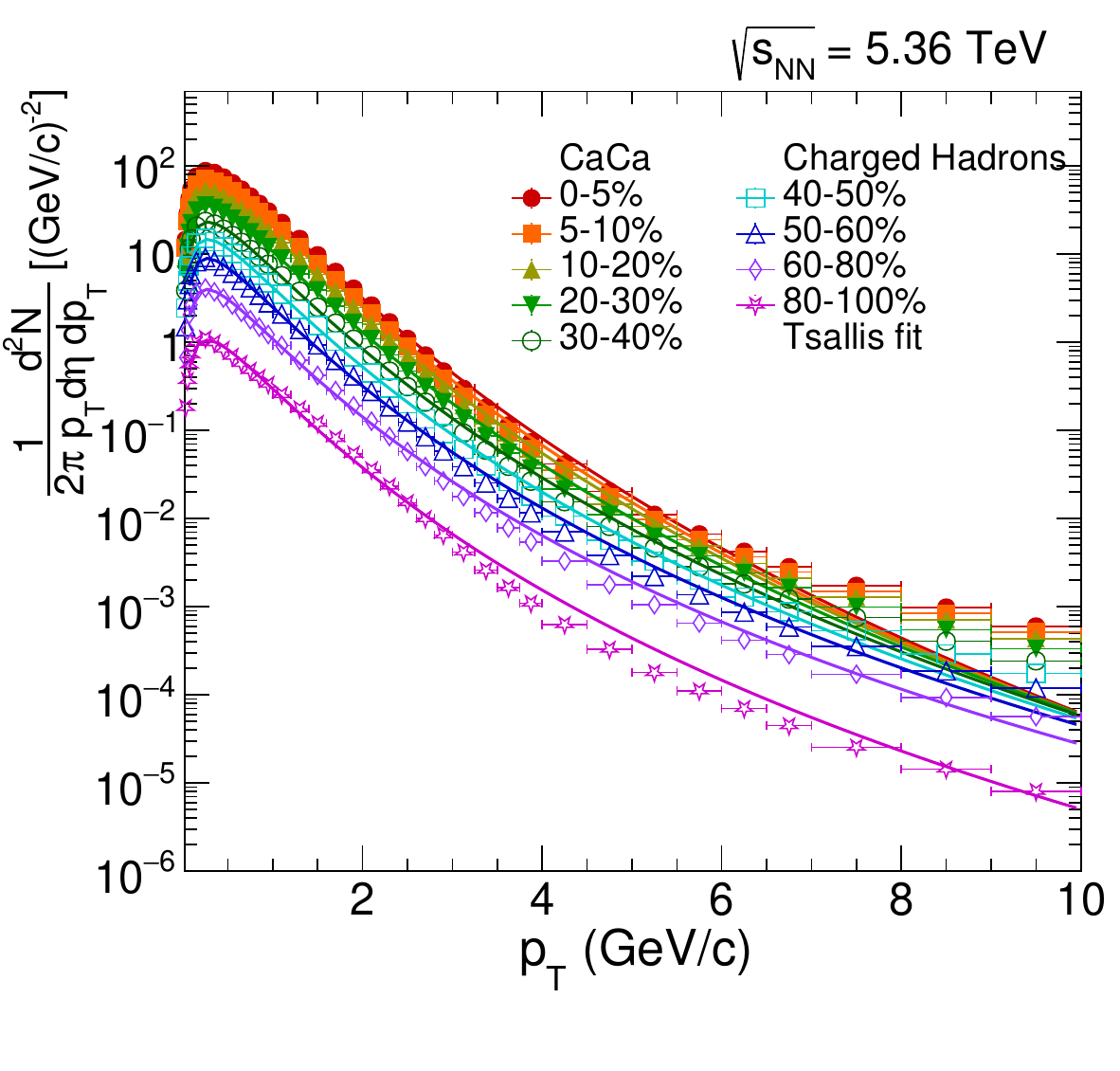}
\includegraphics[width=0.24\linewidth]{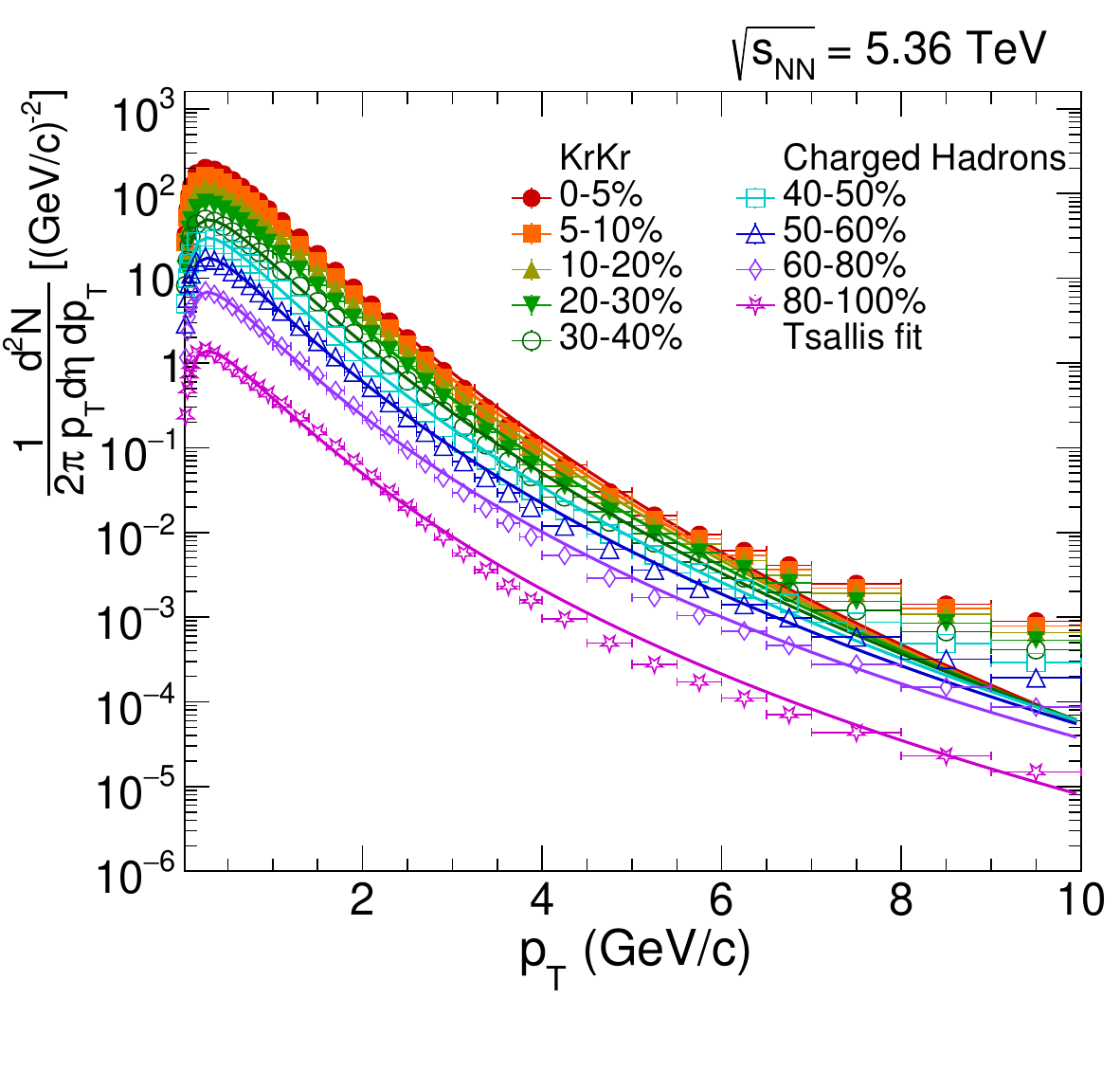}
\includegraphics[width=0.24\linewidth]{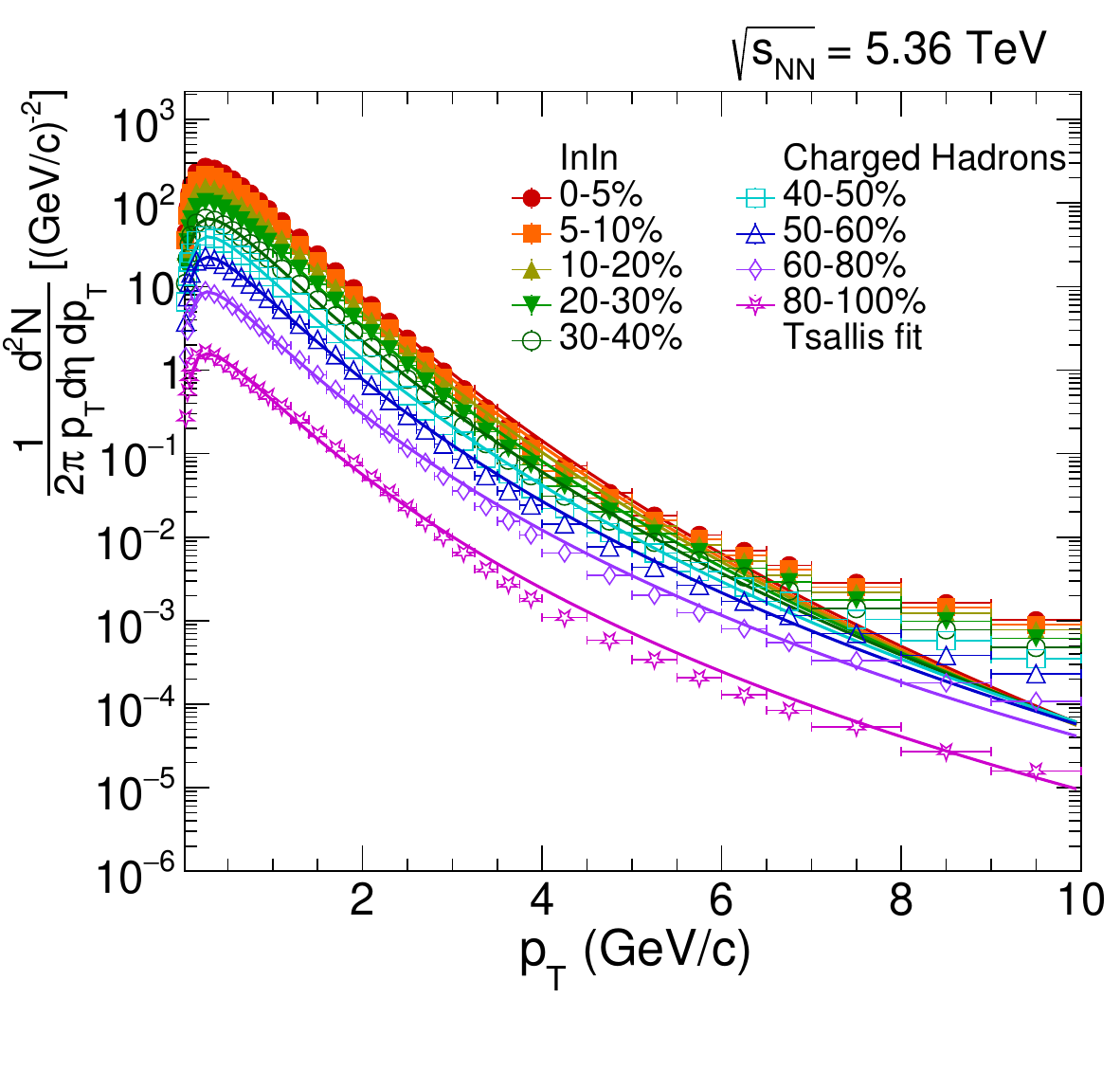}
\includegraphics[width=0.24\linewidth]{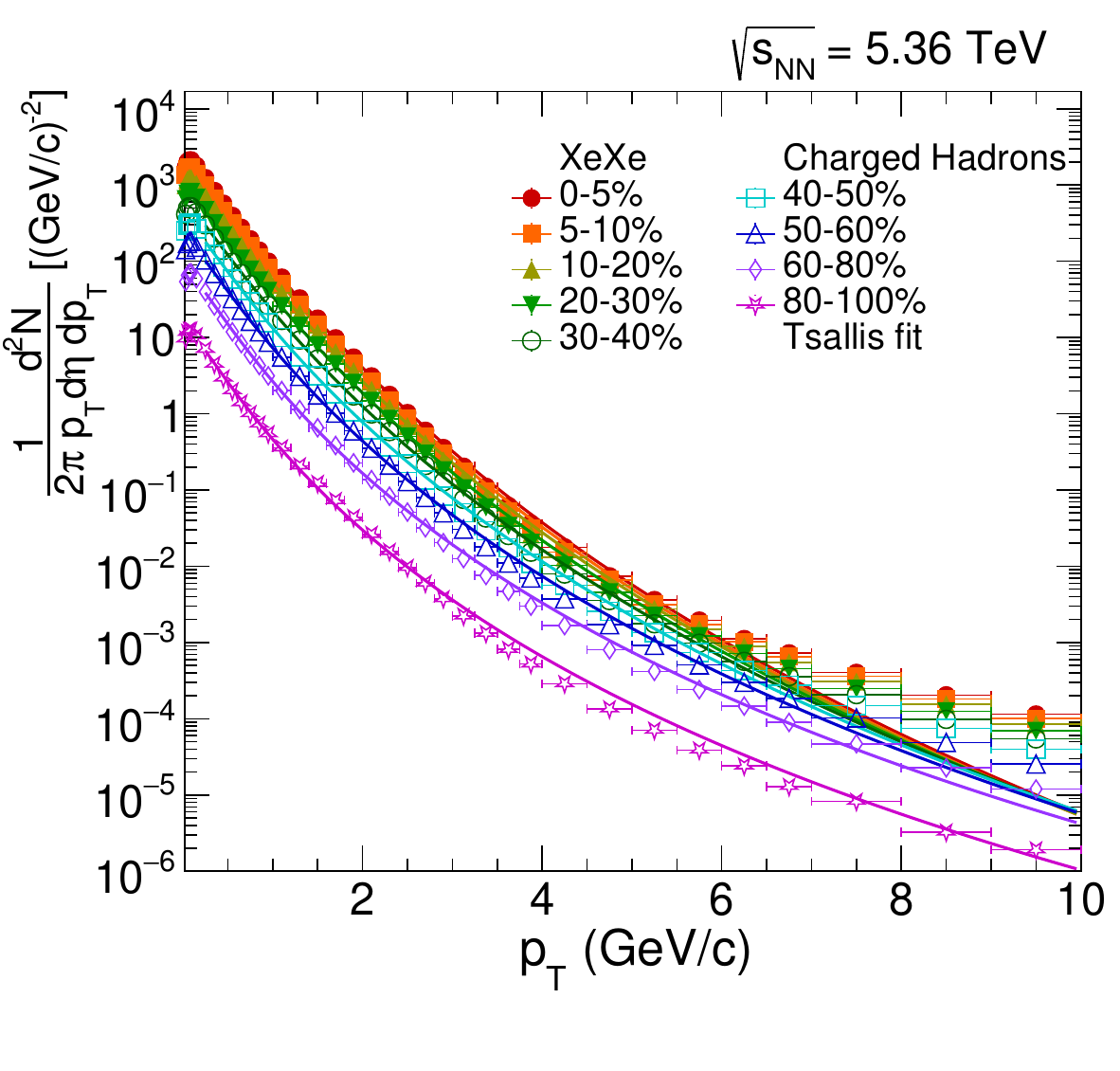}
\caption{Transverse momentum distributions for charged particles at different collision systems (HeHe, LiLi, BeBe, CC, OO, NeNe, MgMg, ArAr, CaCa, KrKr, InIn and XeXe). The curves represent fits using Eq.~(3).}
\label{fig:charged_ptSpectra_all_systems}
\end{figure}

Figures~\ref{fig:ptSpectra_all_systems} and~\ref{fig:charged_ptSpectra_all_systems} show the transverse momentum distributions for the collision systems considered in this study. The spectra are presented for selected centrality classes and for different centrality intervals, pion, kaon, protons and  charged particles. The curves represent fits obtained using the improved Tsallis parameterization. Tsallis based parameterizations have been widely used to describe identified particle transverse momentum spectra over a broad $p_{\mathrm{T}}$ range, providing a description that interpolates between an approximately exponential behavior at low $p_{\mathrm{T}}$ and a power law like behavior at higher $p_{\mathrm{T}}$~\cite{Tsallis:1988,Tsallis:1999,Tang:2008ud,Che:2020}.

The fit function used in the analysis is given by
\begin{equation}
f(p_{\mathrm{T}})
=
N p_{\mathrm{T}}
\left[
1+(q-1)\frac{m_{\mathrm{T}}}{T}
\right]^{-\frac{1}{q-1}},
\label{eq:tsallis_improved}
\end{equation}
where
\begin{equation}
m_{\mathrm{T}}
=
\sqrt{p_{\mathrm{T}}^{2}+m_{0}^{2}}.
\label{eq:transverse_mass}
\end{equation}
Here, $N$ is the normalization parameter, $T$ is a temperature like parameter, $q$ is the non extensivity parameter, and $m_{0}$ is the rest mass of the corresponding particle species. In the present implementation, $p_{\mathrm{T}}$ is the independent variable, while $N$, $T$, and $q$ are the free parameters of the fit. For charged hadrons, $m_0$ is fixed to the charged pion mass.

The normalization parameter $N$ determines the overall magnitude of the transverse momentum distribution and is related to the particle yield within the measured kinematic and acceptance range. Its numerical value depends on the normalization convention and the phasr space interval used in the analysis. The parameter $T$ controls the characteristic slope of the distribution and determines the effective energy scale associated with the spectral shape. Although $T$ is commonly referred to as a temperature parameter in Tsallis based descriptions, it should be interpreted as an effective temperature like parameter in the present phenomenological fit. It should not be directly identified with the kinetic freeze out temperature, since the observed spectral slope can also be affected by collective radial flow and other dynamical effects~\cite{Tang:2008ud,Che:2020}.

The parameter $q$ characterizes the deviation of the spectral distribution from a conventional Boltzmann exponential form and controls the strength of the high $p_{\mathrm{T}}$ tail. In the limit $q \rightarrow 1$, the Tsallis factor approaches the exponential form,
\begin{equation}
\lim_{q\rightarrow 1}
\left[
1+(q-1)\frac{m_{\mathrm{T}}}{T}
\right]^{-\frac{1}{q-1}}
=
\exp\left(-\frac{m_{\mathrm{T}}}{T}\right).
\end{equation}
For $q>1$, the distribution develops a power law like behavior at large $m_{\mathrm{T}}$. Thus, the fitted value of $q$ provides a measure of the deviation from a purely exponential spectral shape. Larger values of $q$ correspond to a stronger non exponential component and a harder high $p_{\mathrm{T}}$ tail~\cite{Tsallis:1988,Tsallis:1999,Tang:2008ud}.

At sufficiently high $p_{\mathrm{T}}$, where $m_{\mathrm{T}} \simeq p_{\mathrm{T}}$, the fit function exhibits an approximate power law behavior,
\begin{equation}
f(p_{\mathrm{T}})
\propto
p_{\mathrm{T}}^{1-\frac{1}{q-1}}.
\end{equation}
This demonstrates explicitly that the parameter $q$ controls the asymptotic behavior of the spectrum. The parameters $T$ and $q$ therefore determine the shape of the transverse momentum distribution, while $N$ controls its overall normalization. Their dependence on collision system and centrality can consequently be used to quantify changes in the spectral shape and particle production characteristics.

The presence of the transverse mass, $m_{\mathrm{T}}$, in the fit function naturally incorporates the dependence of the spectral shape on particle mass. Comparisons of the fitted parameters among different particle species can therefore be used to investigate systematic changes in the spectra associated with particle mass and collective dynamics. In particular, collective radial expansion can produce stronger spectral hardening for heavier particles. Tsallis blast wave studies have demonstrated that the simultaneous description of identified particle spectra can be used to investigate the interplay between the temperature like parameter, the non extensivity parameter, and radial flow~\cite{Tang:2008ud,Che:2020}. However, since the present Tsallis parameterization does not explicitly include a collective flow velocity, the fitted $T$ parameter should not be interpreted as a direct measurement of the kinetic freeze out temperature or radial flow velocity.

Figures~\ref{fig:ptSpectra_all_systems} and~\ref{fig:charged_ptSpectra_all_systems} demonstrate that the same functional form provides a consistent description of the measured $p_{\mathrm{T}}$ distributions for the different collision systems and centrality classes considered in this study. The resulting fit parameters can therefore be used to quantify the evolution of the spectral shape with collision system size and centrality, providing a systematic characterization of particle production across the range of collision systems investigated.

\begin{figure}[htbp]
\centering
\includegraphics[width=0.3\linewidth]{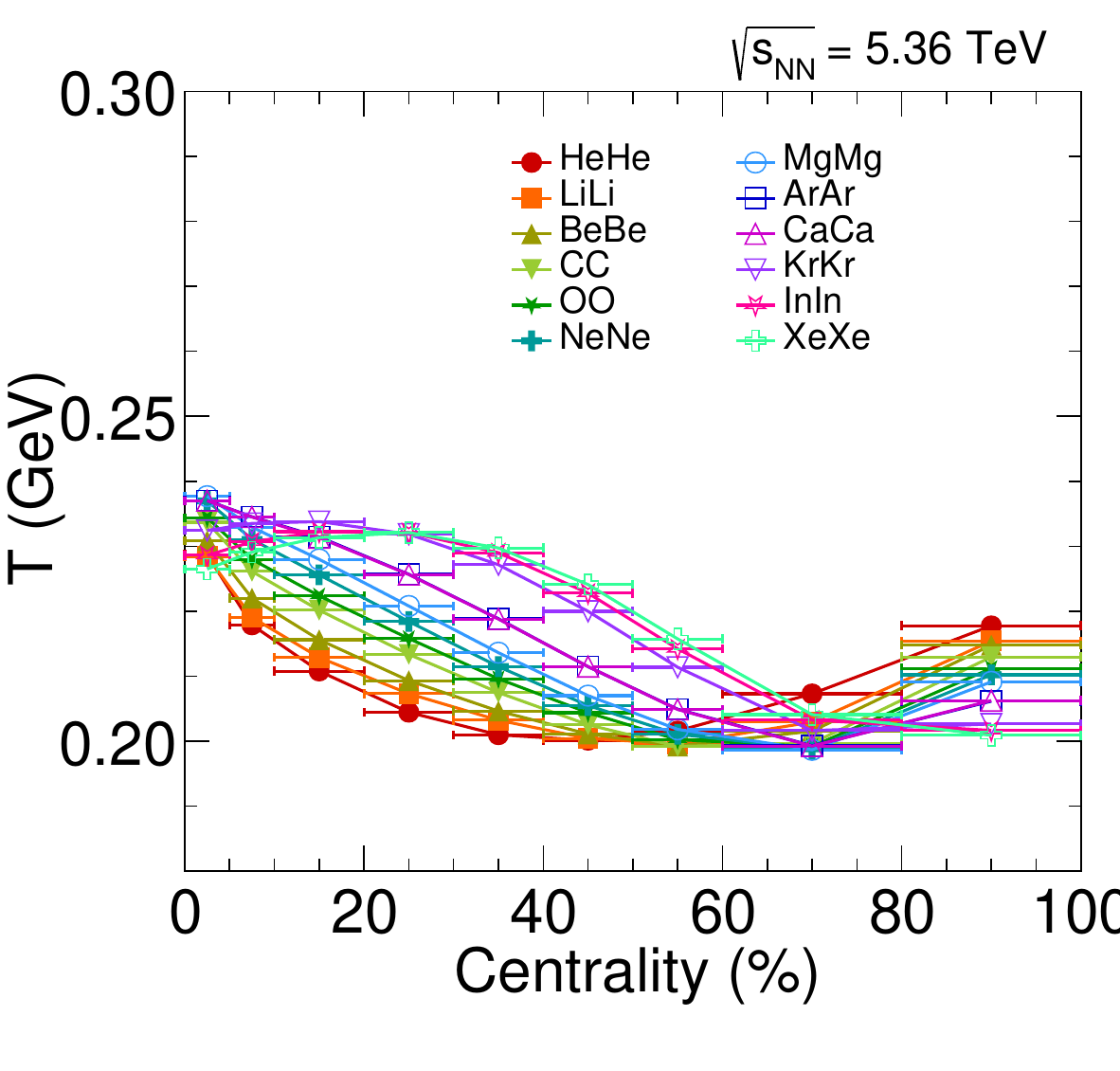}
\includegraphics[width=0.3\linewidth]{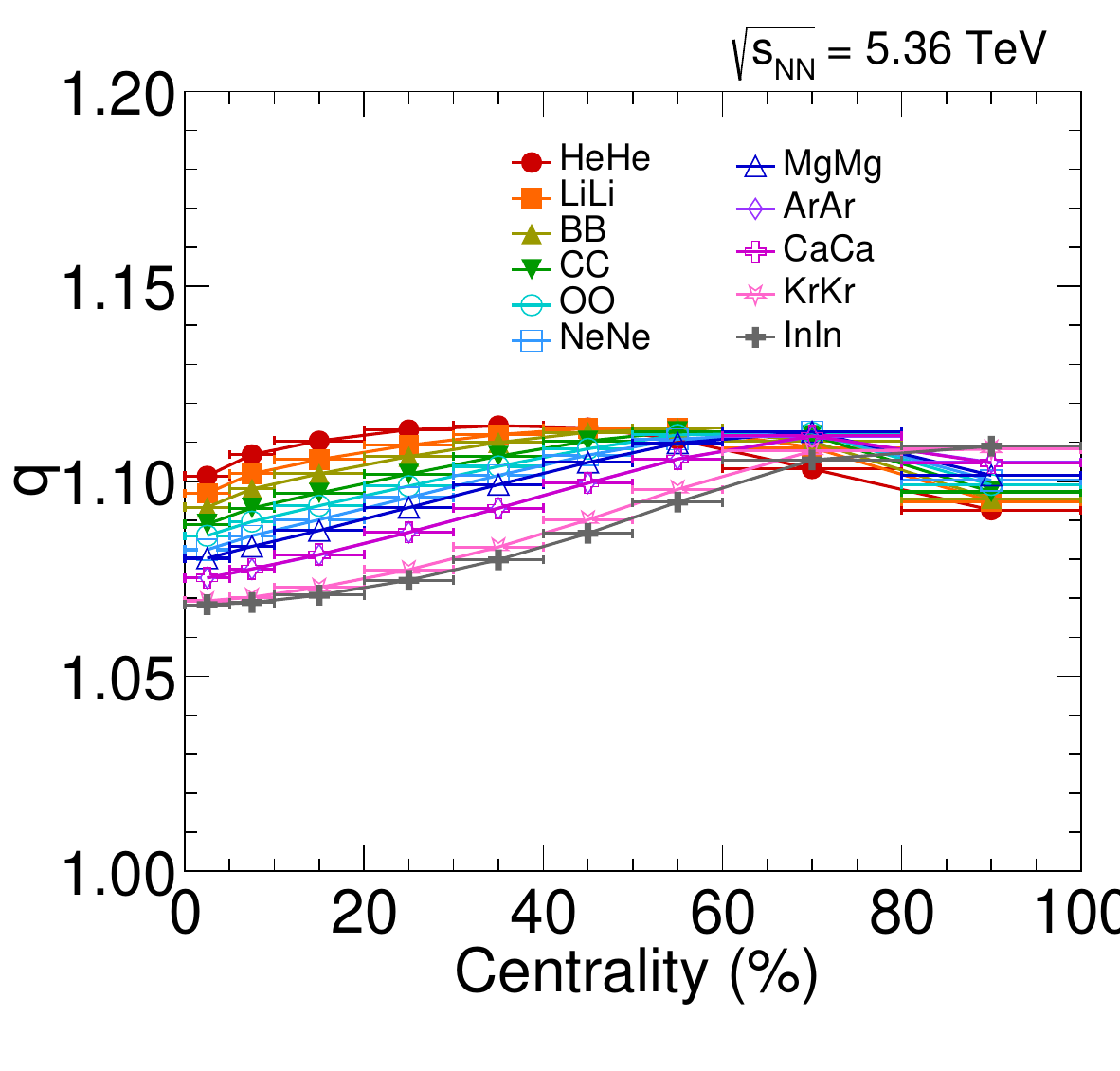}
\includegraphics[width=0.3\linewidth]{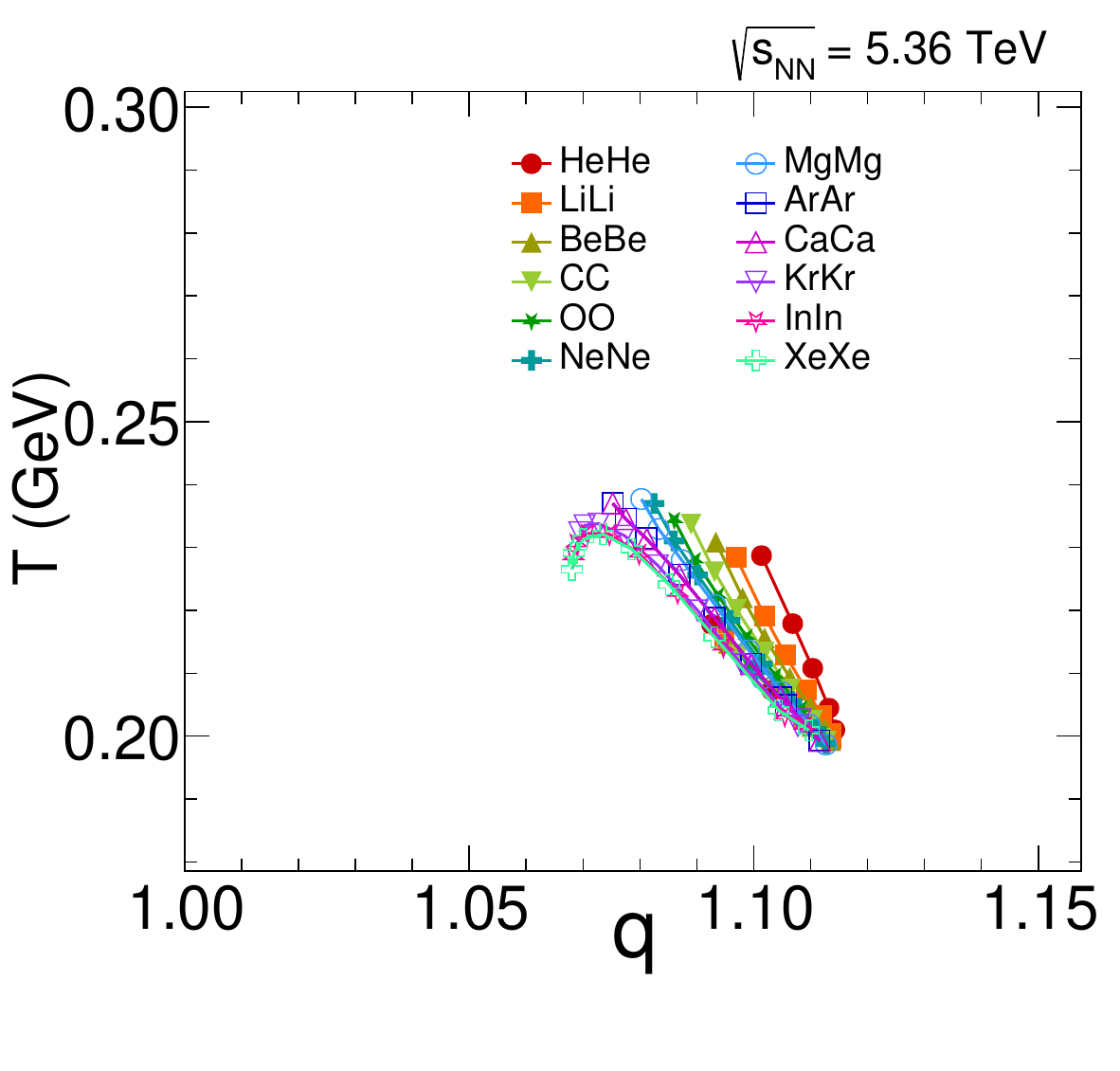}

\caption{Centrality dependence of the Tsallis temperature parameter $T$ (left) and non extensivity parameter $q$ (right), extracted from fits to the transverse momentum spectra of charged particles for the different collision systems at $\sqrt{s_{\rm NN}}=5.36$~TeV.}
\label{fig:Tsallis_parameters}
\end{figure}

Figure~\ref{fig:Tsallis_parameters} shows the centrality dependence of the Tsallis parameters $T$ and $q$ extracted from the charged particle transverse momentum spectra. The parameter $T$ generally increases toward more central collisions and heavier systems, reflecting the hardening of the spectra with increasing event activity and system size. Similar trends have been observed in Tsallis based analyses of RHIC and LHC data~\cite{Tang:2008ud,Patra:2020gzw}. The parameter $q$ is larger in lighter and more peripheral systems and approaches unity toward central collisions of heavier systems, indicating a reduction of the non exponential component of the spectra~\cite{Tang:2008ud,Chen:2021}. Since the present parameterization does not explicitly include radial flow, $T$ is interpreted as an effective temperature like spectral parameter rather than a direct kinetic freeze out temperature. Together, the centrality and system size dependence of $T$ and $q$ provides a compact phenomenological description of the evolution of the transverse momentum spectra across the collision systems studied.

\section{Collective Flow}
\label{sec:azimuthalflow}

Collective flow provides a sensitive probe of the space time evolution of the
matter produced in relativistic nuclear collisions. The initial energy density
distribution fluctuates from event to event and, in non central collisions,
possesses a characteristic spatial anisotropy. Interactions among the produced
constituents convert these initial state geometric and density fluctuations into
correlations and anisotropies in the final state momentum distribution. In a
hydrodynamic description, the magnitude of this response depends on the initial
geometry, the equation of state, and the transport properties of the expanding
medium, including the shear viscosity \cite{Teaney:2003kp,Heinz:2013th}.
Consequently, collective flow observables provide an important connection
between the initial nuclear configuration and the properties of the produced
medium. The azimuthal distribution of produced particles is conventionally expressed
as a Fourier series,
\begin{equation}
\frac{\mathrm{d}N}{\mathrm{d}\phi}
\propto
1+2\sum_{n=1}^{\infty}
v_n\cos\left[n(\phi-\Psi_n)\right],
\label{eq:fourier_expansion}
\end{equation}
where $v_n$ denotes the magnitude of the $n^{\mathrm{th}}$ order flow harmonic
and $\Psi_n$ is the corresponding symmetry plane angle
\cite{Voloshin:1994mz,Poskanzer:1998yz}. The first two harmonics are commonly
referred to as directed flow, $v_1$, and elliptic flow, $v_2$, respectively.
Higher order harmonics, such as $v_3$ and $v_4$, receive important contributions
from event by event fluctuations of the initial density profile and its
subsequent collective response \cite{Alver:2010gr,Bhalerao:2006tp}.

Directed flow, $v_1$, characterizes the dipole component of the azimuthal
momentum distribution. At high collision energies, its rapidity dependence
contains information about the longitudinal dynamics of the collision,
including the asymmetric deposition of energy and momentum and the tilt of the
initial matter distribution. It can therefore provide complementary
information on the initial state geometry and stopping dynamics
\cite{Voloshin:2008dg}. In contrast, elliptic flow, $v_2$, is strongly connected
to the elliptic component of the initial spatial geometry in non central
collisions. The conversion of this spatial eccentricity into momentum
anisotropy is governed by the collective response of the medium and is
therefore sensitive to its transport properties \cite{Teaney:2003kp,Heinz:2013th}.
Higher order harmonics are increasingly sensitive to fluctuations in the
initial density distribution, making them valuable probes of the fluctuating
initial state \cite{Alver:2010gr,Bhalerao:2006tp}.

In addition to the anisotropic harmonics with $n>0$, fluctuations of the
$p_T$ provide a complementary probe of collective expansion.
The observable $v_0(p_T)$ characterizes the correlation between event by event
fluctuations of the transverse momentum spectrum and fluctuations of the
event wise mean transverse momentum. It can therefore be regarded as a
differential observable of fluctuations in the approximately azimuthally
symmetric radial expansion, complementary to the anisotropic flow coefficients
\cite{Bhatta:2022xxx,Parida:2026xxx}.

The simultaneous study of $v_1$, $v_2$, higher order harmonics, and $v_0(p_T)$
provides a multidimensional characterization of the collective response.
Measurements and model calculations of these observables as functions of
transverse momentum, particle species, centrality, multiplicity, and collision
system size can constrain the initial state geometry and fluctuations, as well
as the response of the produced medium \cite{Voloshin:2008dg,Heinz:2013th}.
In the present work, these observables are investigated within the AMPT model
for a broad range of light and intermediate collision systems at
$\sqrt{s_{NN}}=5.36$~TeV. The analysis focuses on directed, radial, and
elliptic flow, allowing the evolution of collective signatures to be studied
as a function of collision system size and centrality. The AMPT model used in
this study is described in Ref.~\cite{Lin:2005yp}.

\subsection{Radial Flow}
Radial expansion describes the approximately azimuthally symmetric component
of the collective expansion. In a hydrodynamic picture, pressure gradients
generated by the initially dense system accelerate the medium in the transverse
direction, resulting in a characteristic modification of the final state
transverse momentum spectra. Event by event fluctuations in the initial density
and transverse geometry can lead to corresponding fluctuations in the radial
expansion and, consequently, in the event wise mean transverse momentum
\cite{Heinz:2013th,Parida:2026xxx}. The observable $v_0(p_T)$ provides a differential measure of these
event by event transverse momentum fluctuations \cite{Shen:2020, Ollitrault:2024}. It is defined through the normalized covariance
\begin{equation}
\frac{ \left\langle\delta n(p_T)\,\delta[p_T] \right\rangle}
{\langle n(p_T)\rangle\langle p_T\rangle} = v_0(p_T)\,v_0,
\label{eq:corr_v0ptv0}
\end{equation}
where $[p_T]$ denotes the event wise mean transverse momentum and
\begin{equation}
\delta[p_T]=[p_T]-\langle p_T\rangle
\end{equation}
is its deviation from the inclusive mean. Here, $n(p_T)$ represents the
event wise particle yield fraction in a given $p_T$ interval, and
$\delta n(p_T)$ denotes its deviation from the corresponding event averaged
value.

The quantity $v_0$ characterizes the overall magnitude of the relative
event by event fluctuations of the mean transverse momentum and is defined as
\begin{equation}
v_0 =
\frac{
\sqrt{\left\langle
\left(\delta[p_T]\right)^2
\right\rangle}
}{
\langle p_T\rangle
}.
\label{eq:v0_definition}
\end{equation}
The differential quantity $v_0(p_T)$ therefore describes how fluctuations of
the event wise mean transverse momentum are reflected in different regions of
the transverse momentum spectrum. Because the event wise mean $p_T$ is
preserved by construction, the resulting differential correlation naturally
changes sign around the characteristic mean $p_T$ region. It is also useful to consider the normalized observable
\begin{equation}
\frac{v_0(p_T)}{v_0}.
\label{eq:normalized_v0pt}
\end{equation}
Dividing by $v_0$ removes the overall magnitude of the event by event
mean $p_T$ fluctuations and emphasizes the shape of the $p_T$ dependent
response. The normalized observable is consequently useful for comparing
different collision systems and centrality intervals, where the absolute
magnitude of transverse momentum fluctuations can differ
\cite{Bhatta:2022xxx,Parida:2026xxx}.

For the present analysis, the observable is evaluated using a two subevent
procedure with a pseudorapidity separation between the particles entering the
$p_T$ differential interval and those used to determine the event wise mean
transverse momentum. The pseudorapidity separation, denoted by
$\eta_{\rm gap}$, reduces contributions from short range correlations such as
resonance decays and other non collective correlations. Subevent techniques
with pseudorapidity gaps are widely used in flow and transverse momentum
correlation analyses to suppress such contributions
\cite{Poskanzer:1998yz,Bilandzic:2011zq,Bhatta:2022xxx}.

The reference transverse momentum interval, denoted by $p_T^{\rm ref}$, is
used to calculate $[p_T]$, $\langle p_T\rangle$, and consequently
$\delta[p_T]$. In the results presented below, $\eta_{\rm gap}=1$ and
$p_T^{\rm ref}=0.5-2.0~\mathrm{GeV}$ are used as the default analysis
parameters. Variations of these quantities provide a test of the robustness
of the observable and of the factorization assumption implicit in
Eq.~(\ref{eq:corr_v0ptv0}). A stable shape of
$v_0(p_T)/v_0$ under reasonable changes of the subevent definition and
reference interval supports the interpretation that the measured correlation
is dominated by a common long range component rather than by short range
correlations \cite{Bhatta:2022xxx,Parida:2026xxx}.

\begin{figure}[htbp]
    \centering
    \includegraphics[width=0.4\linewidth]{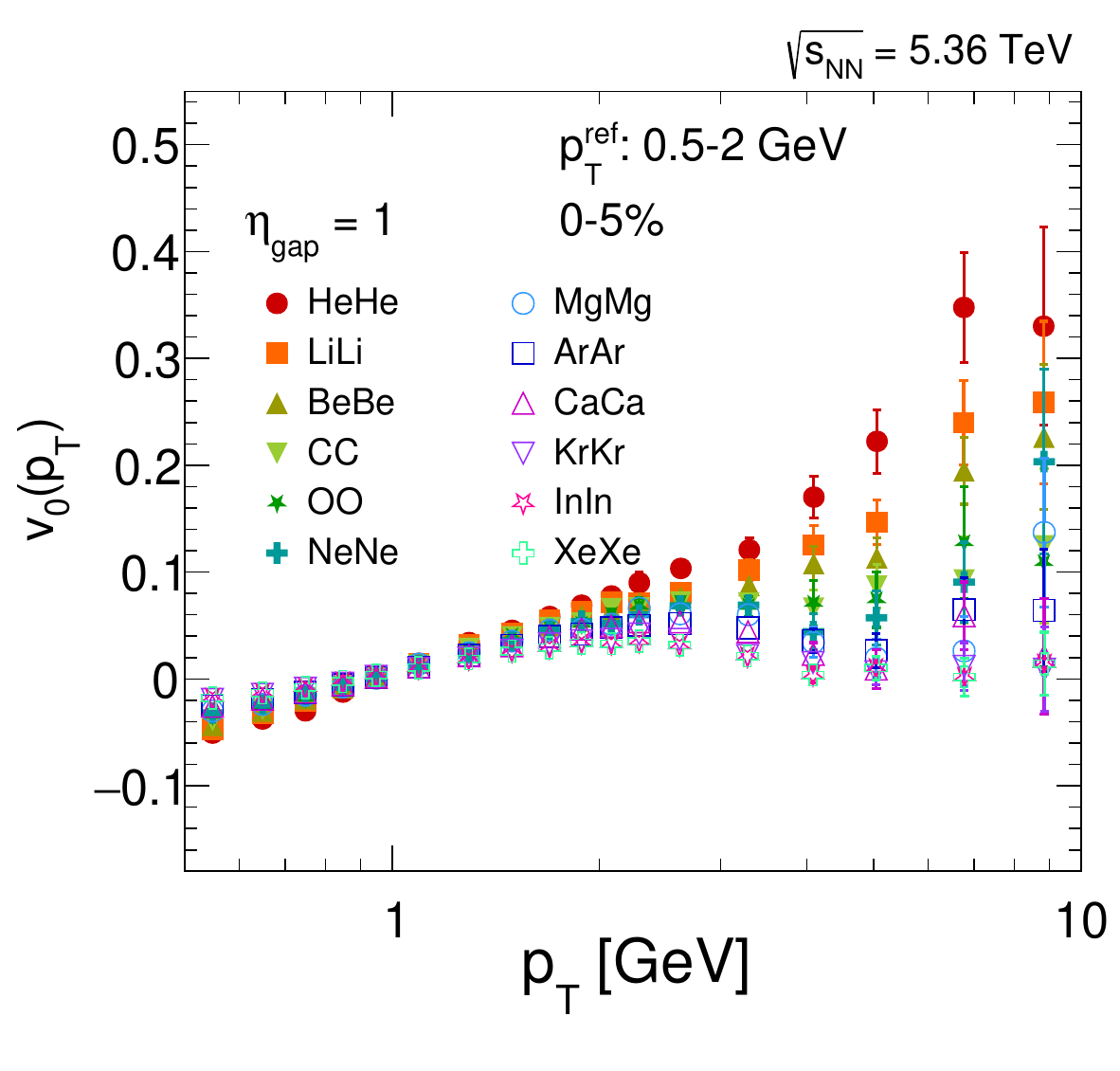}
    \includegraphics[width=0.4\linewidth]{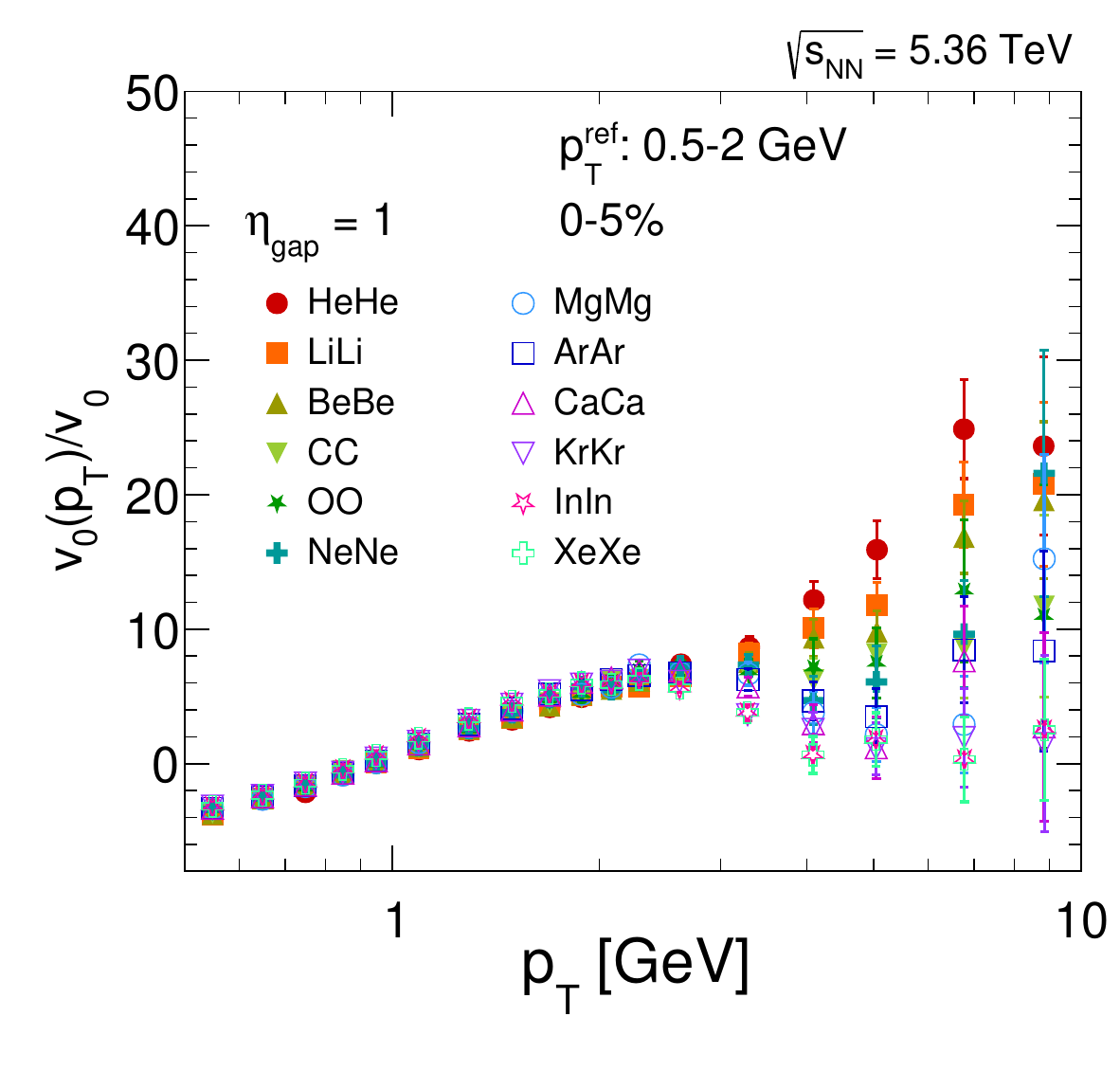}
    \caption{
    The $v_0(p_T)$ and $v_0(p_T)/v_0$ observables for the different collision
    systems in the 0--5\% centrality interval, evaluated using the default
    analysis parameters.
    }
    \label{fig:v0pt_wide_range}
\end{figure}

Figure~\ref{fig:v0pt_wide_range} presents $v_0(p_T)$ and
$v_0(p_T)/v_0$ for the different collision systems in the $0--5\%$ centrality
interval. The $v_0(p_T)$ distributions exhibit a common zero crossing at a
transverse momentum close to the corresponding inclusive mean $p_T$. This
behavior follows naturally from the definition of the event wise mean
transverse momentum and provides an internal consistency check of the
observable. In the low $p_T$ region, the normalized observable
$v_0(p_T)/v_0$ exhibits a broadly similar shape among the different collision
systems. This suggests that, after removing the overall fluctuation amplitude,
the $p_T$ dependent response of the radial flow fluctuations has a relatively
weak dependence on the collision system size in the most central events.

\begin{figure}[htbp]
\centering
\includegraphics[width=0.24\linewidth]{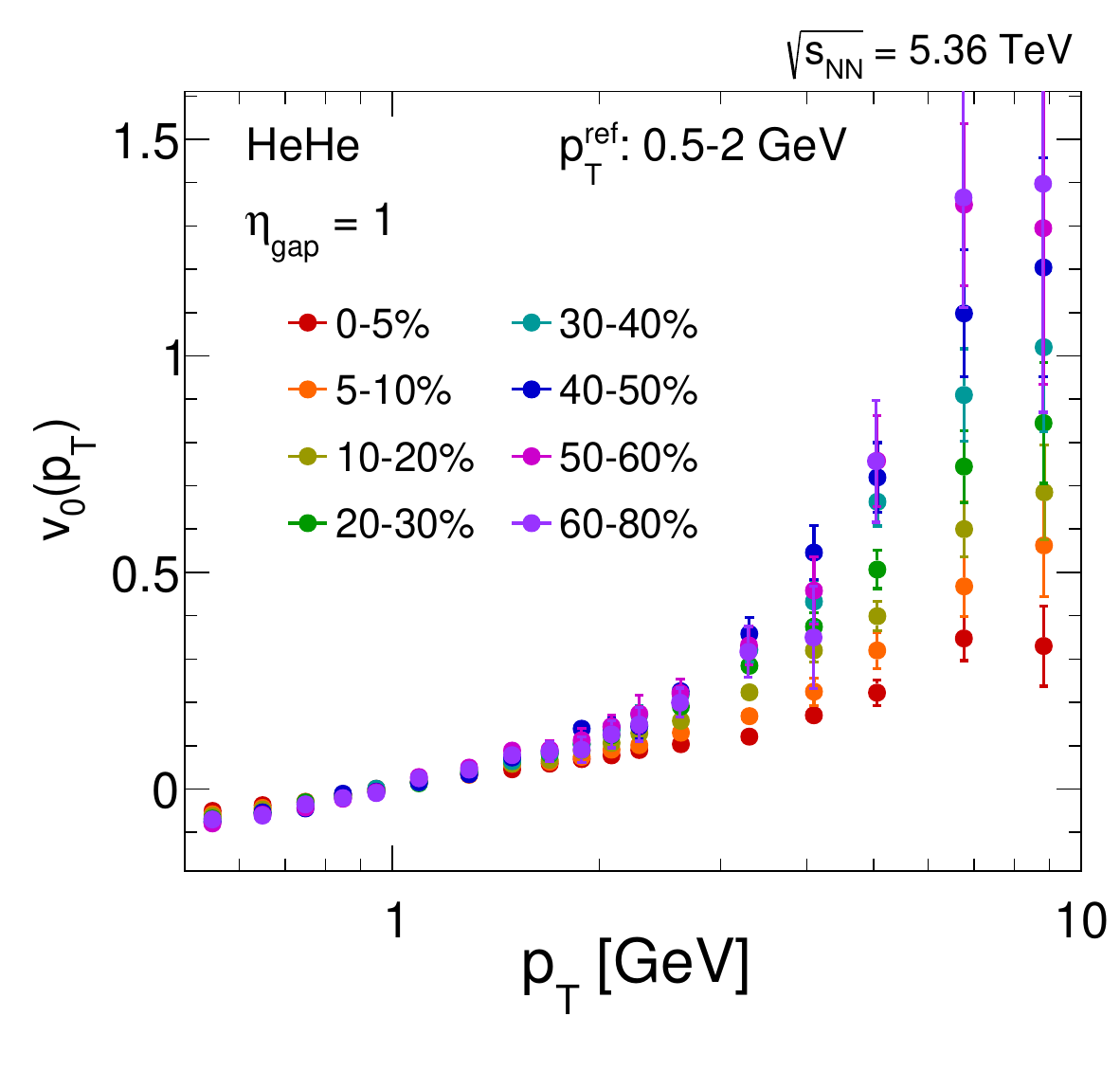}
\includegraphics[width=0.24\linewidth]{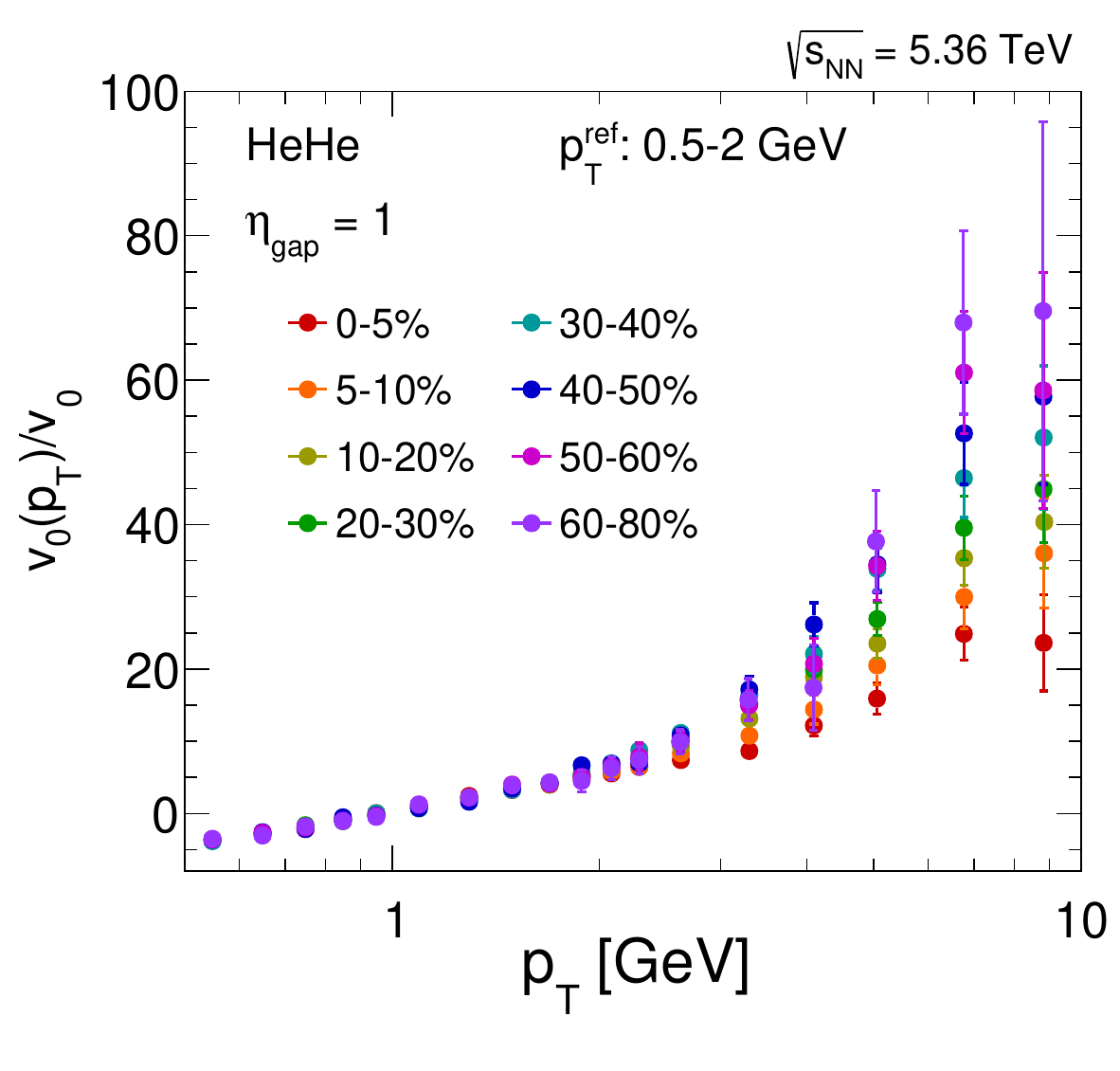}
\includegraphics[width=0.24\linewidth]{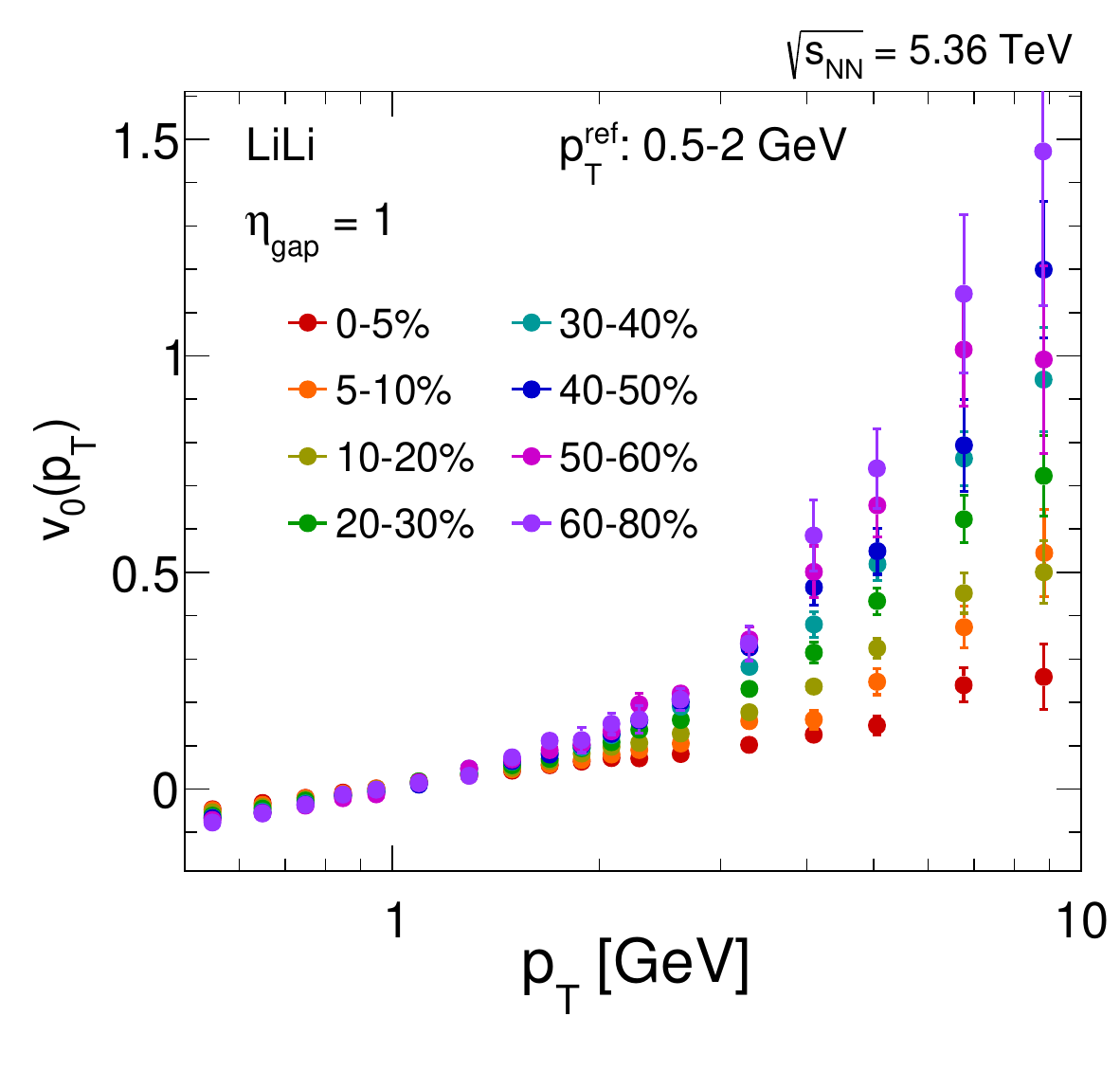}
\includegraphics[width=0.24\linewidth]{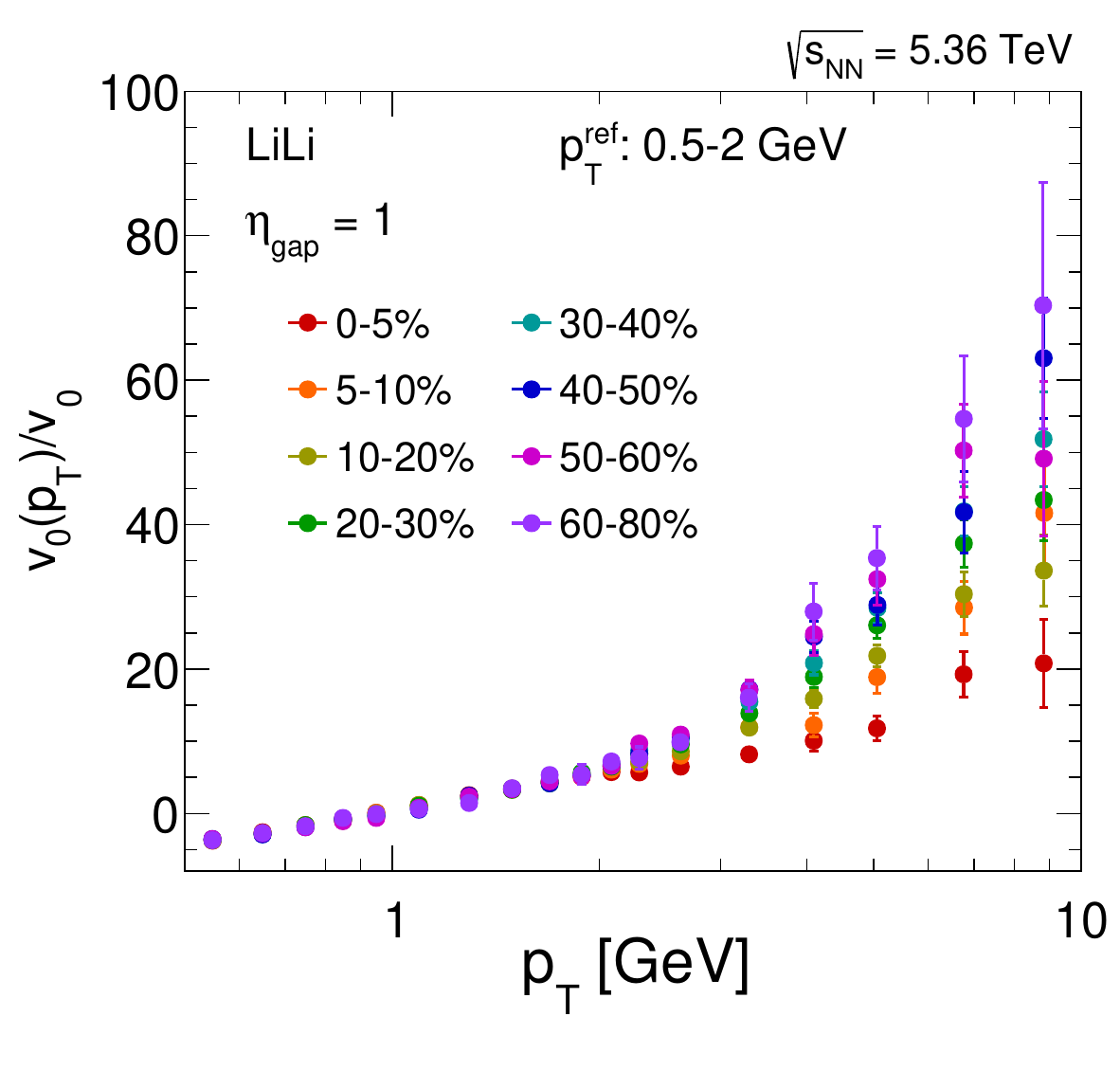}
\includegraphics[width=0.24\linewidth]{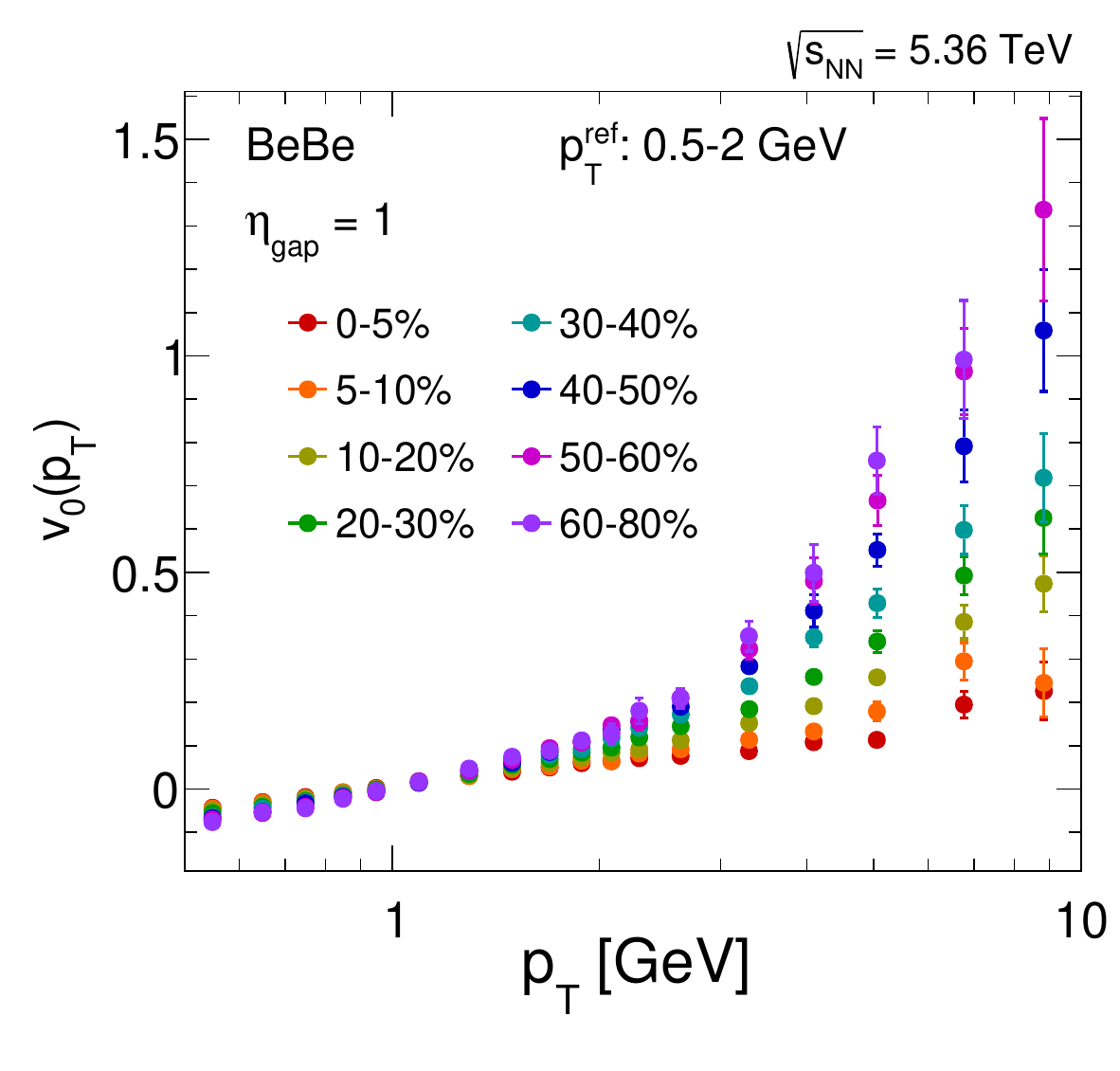}
\includegraphics[width=0.24\linewidth]{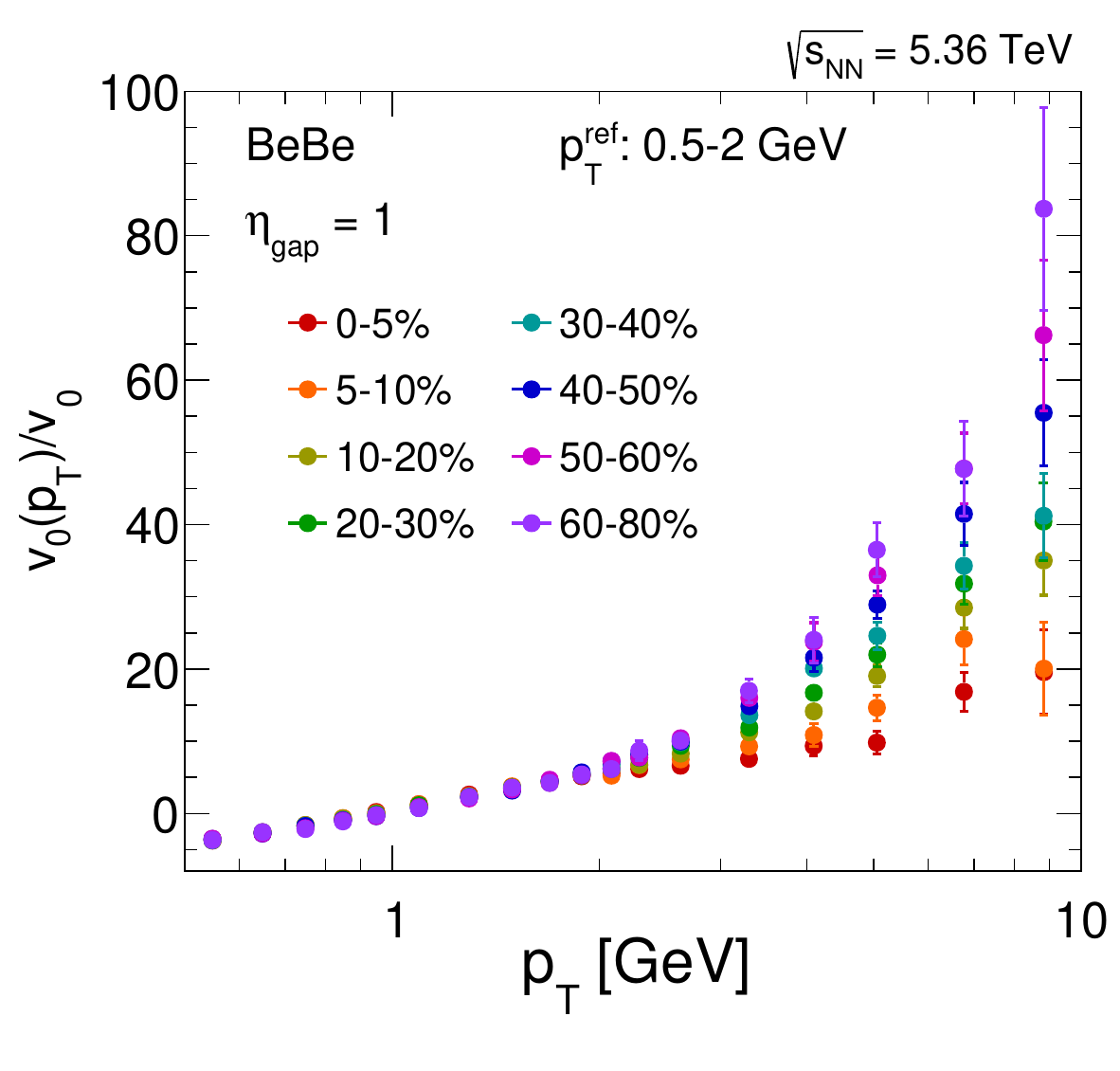}
\includegraphics[width=0.24\linewidth]{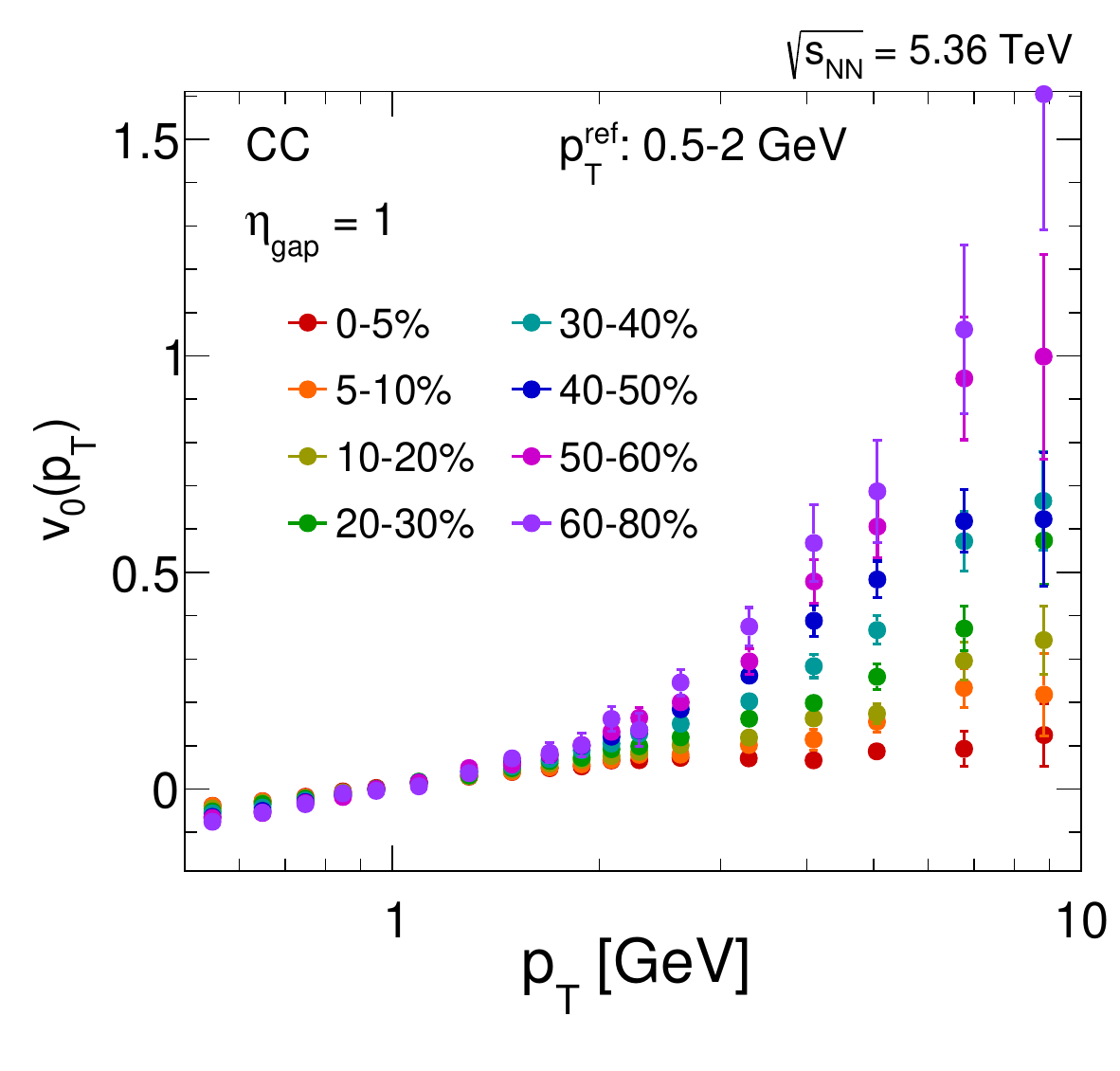}
\includegraphics[width=0.24\linewidth]{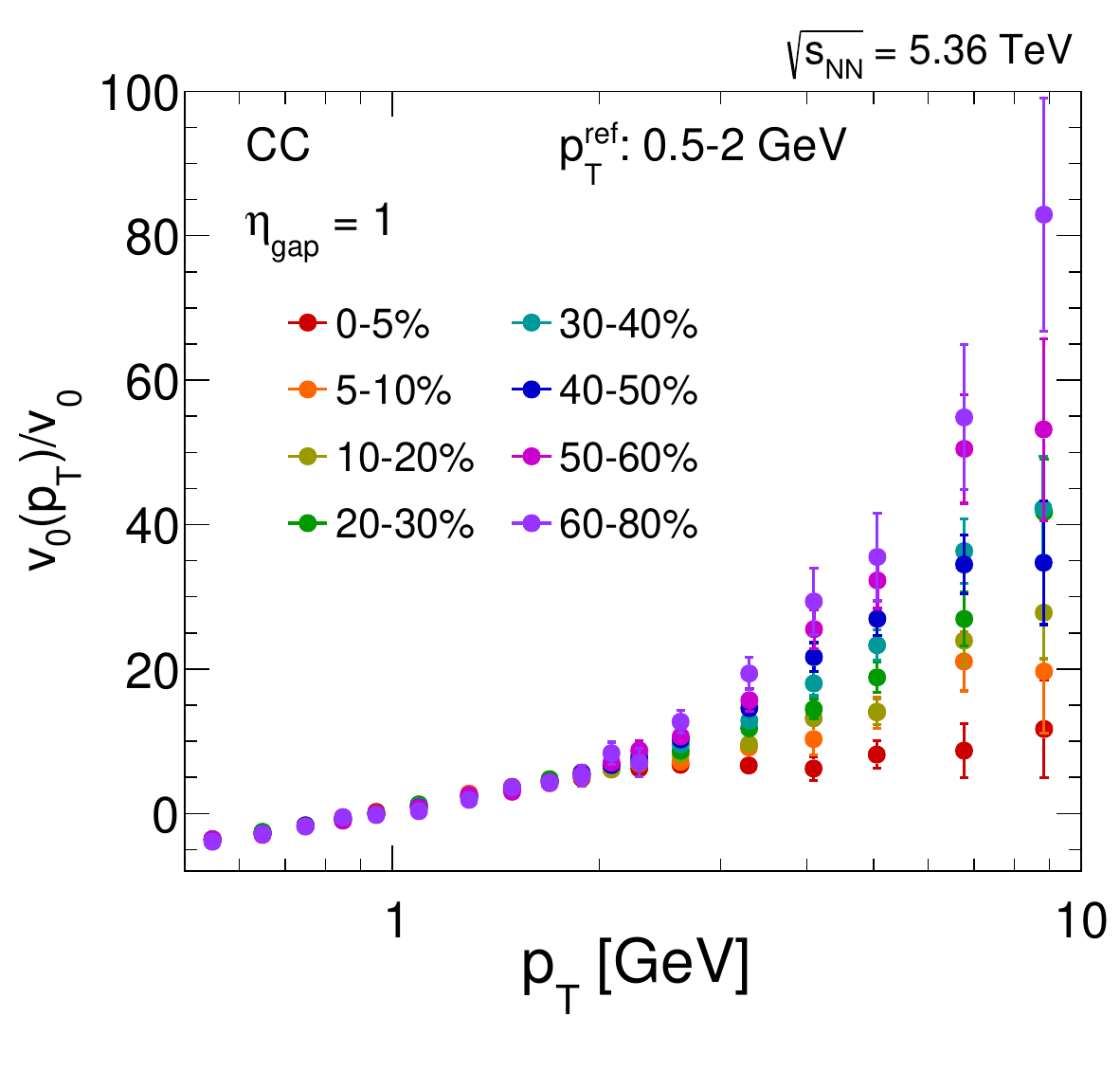}
\includegraphics[width=0.24\linewidth]{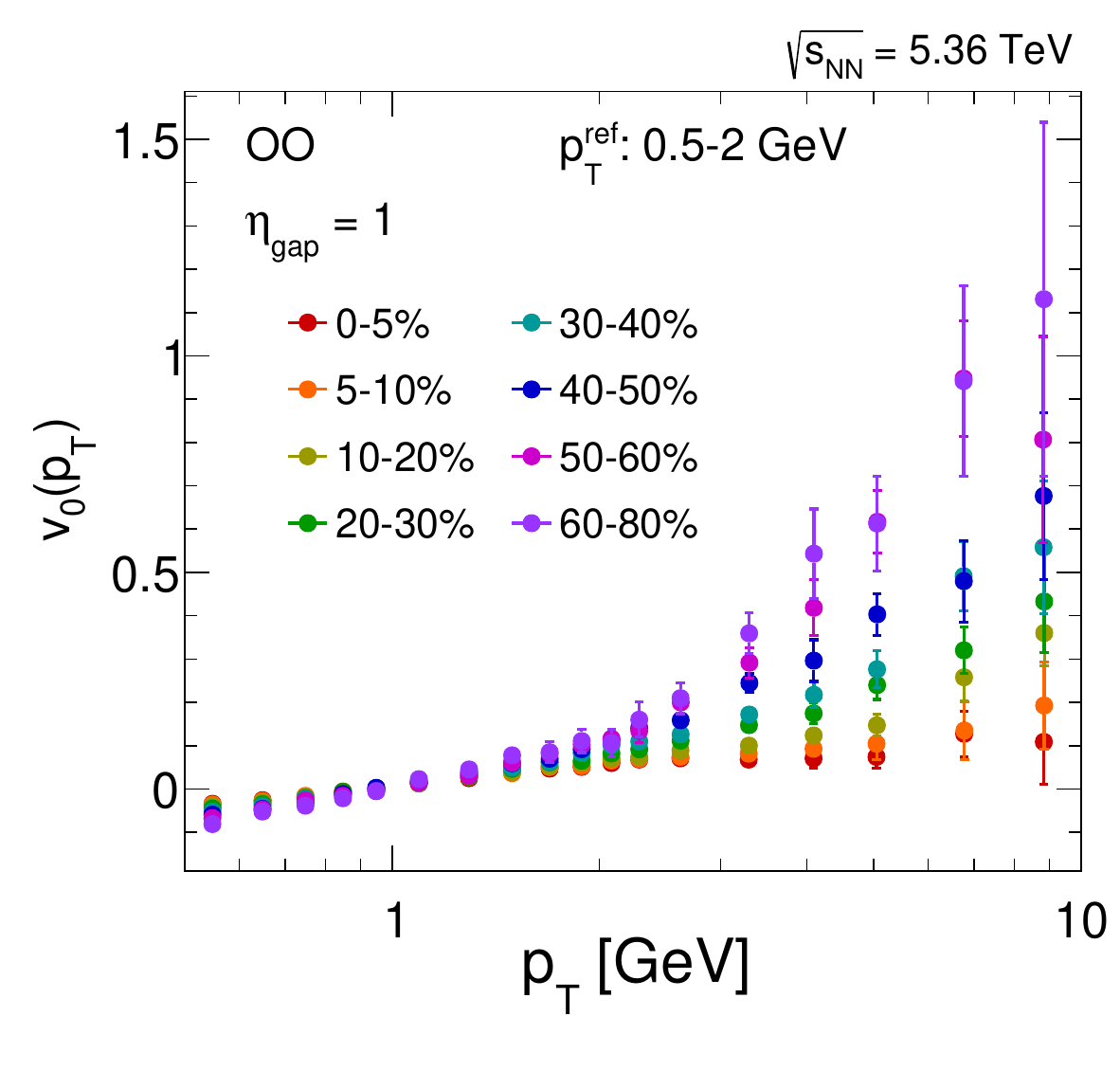}
\includegraphics[width=0.24\linewidth]{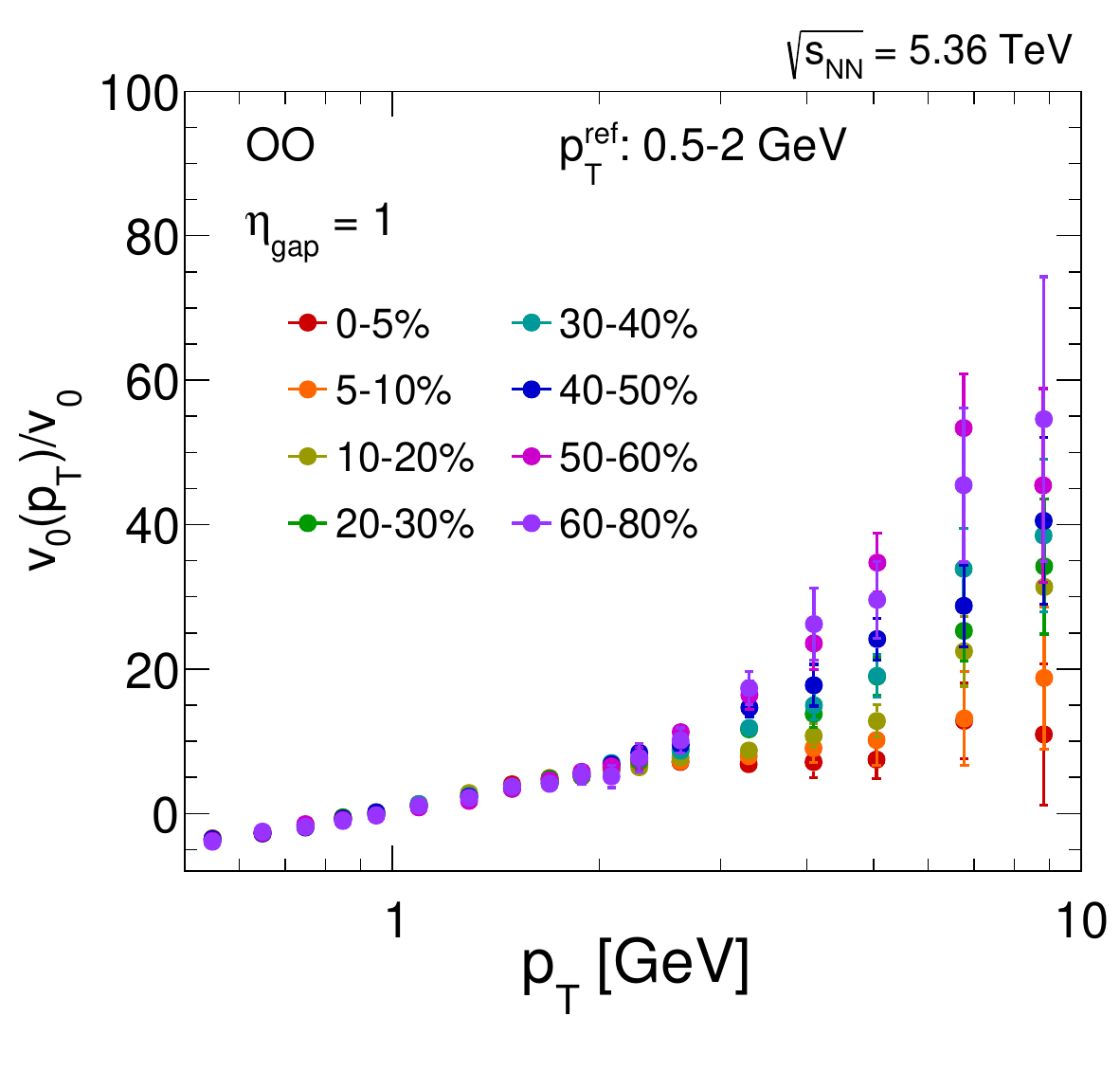}
\includegraphics[width=0.24\linewidth]{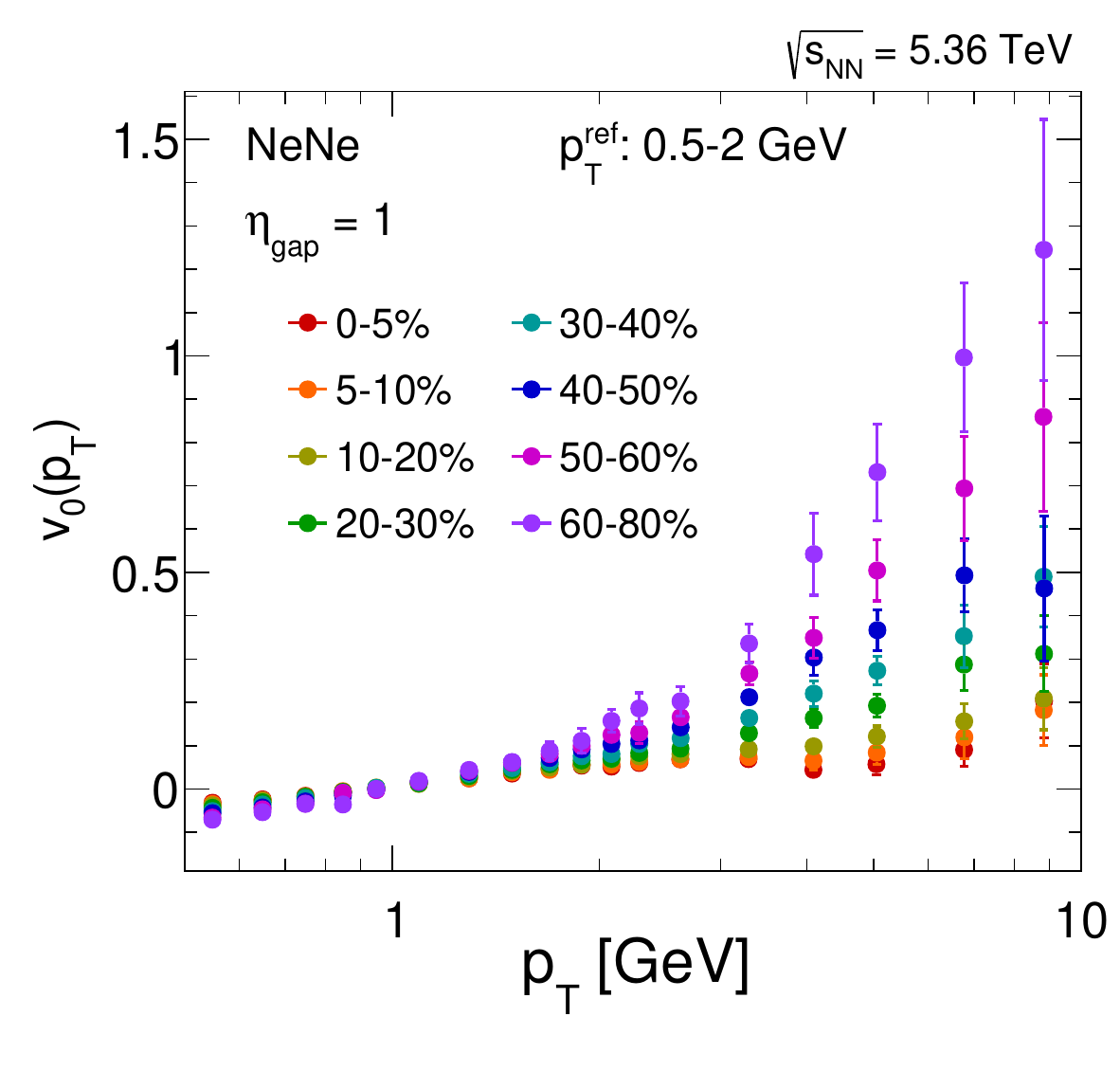}
\includegraphics[width=0.24\linewidth]{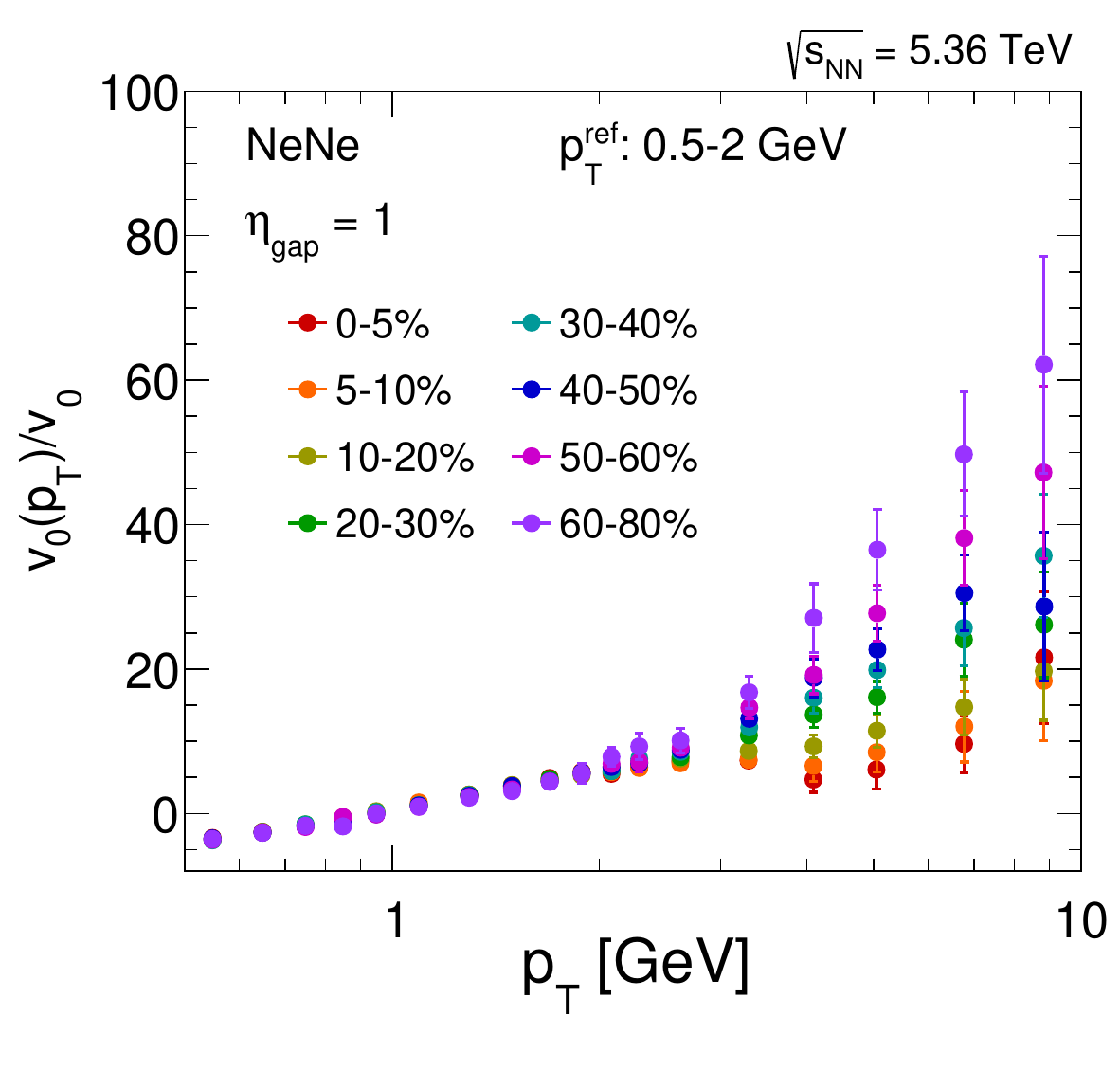}
\includegraphics[width=0.24\linewidth]{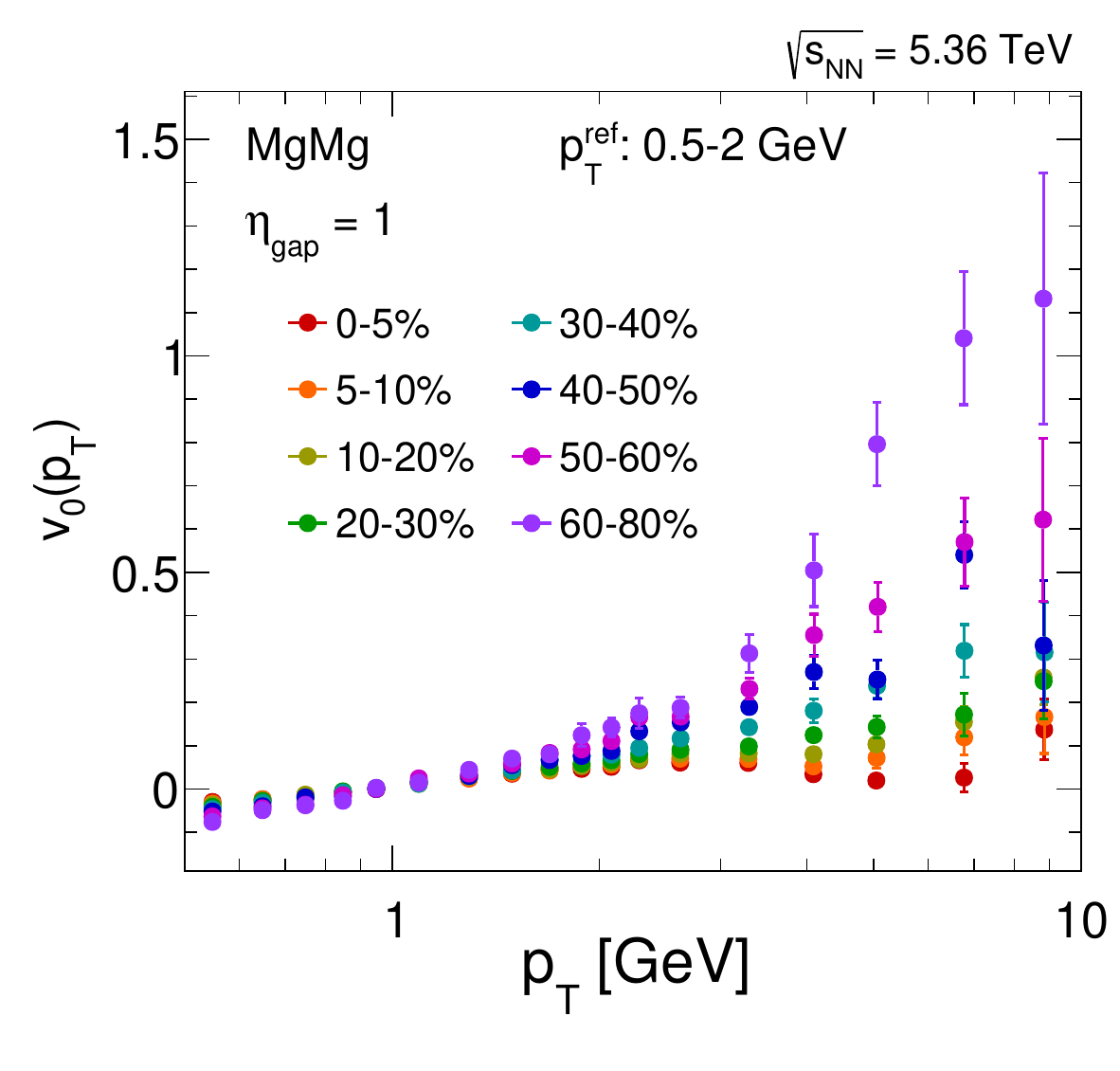}
\includegraphics[width=0.24\linewidth]{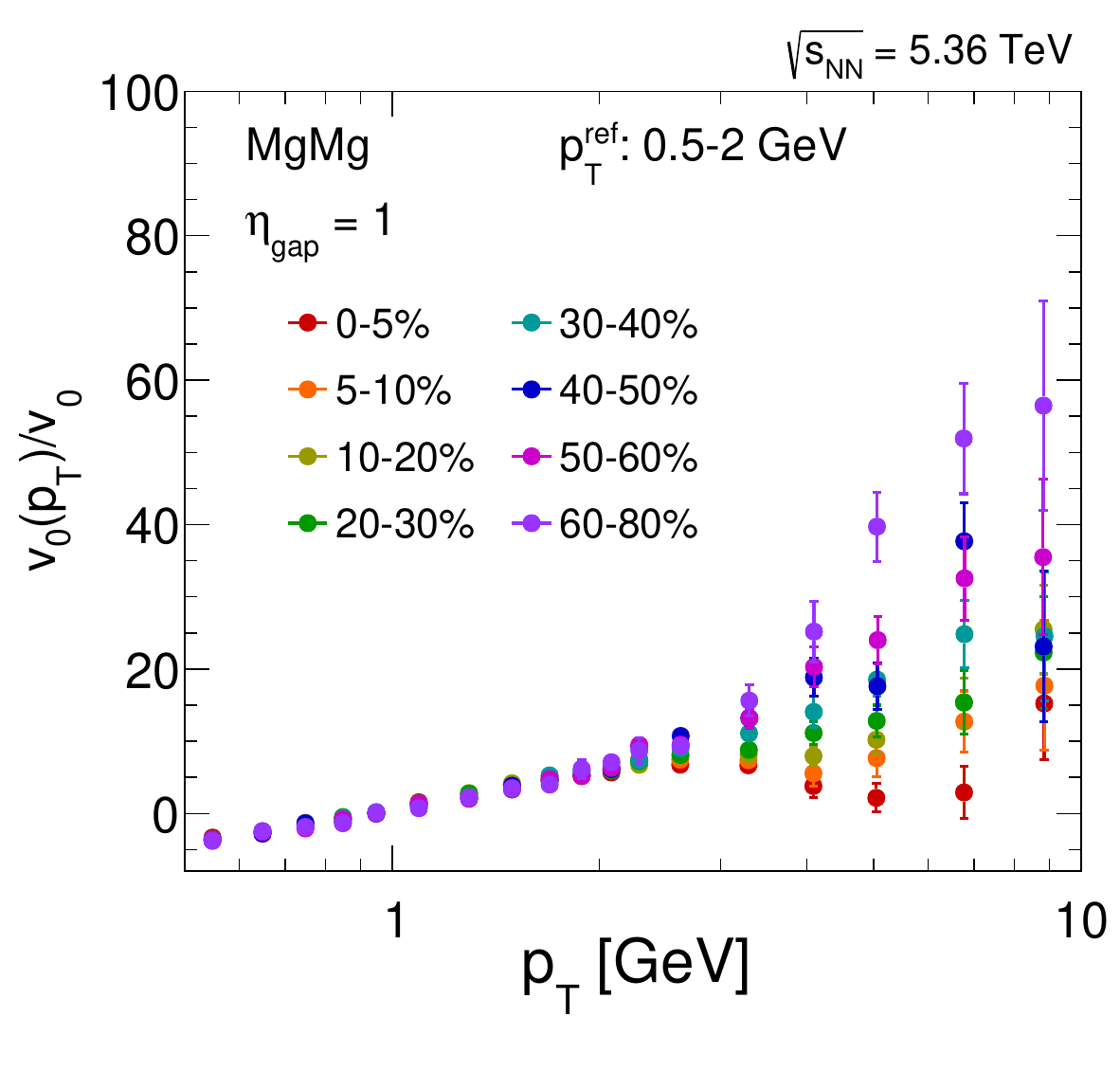}
\includegraphics[width=0.24\linewidth]{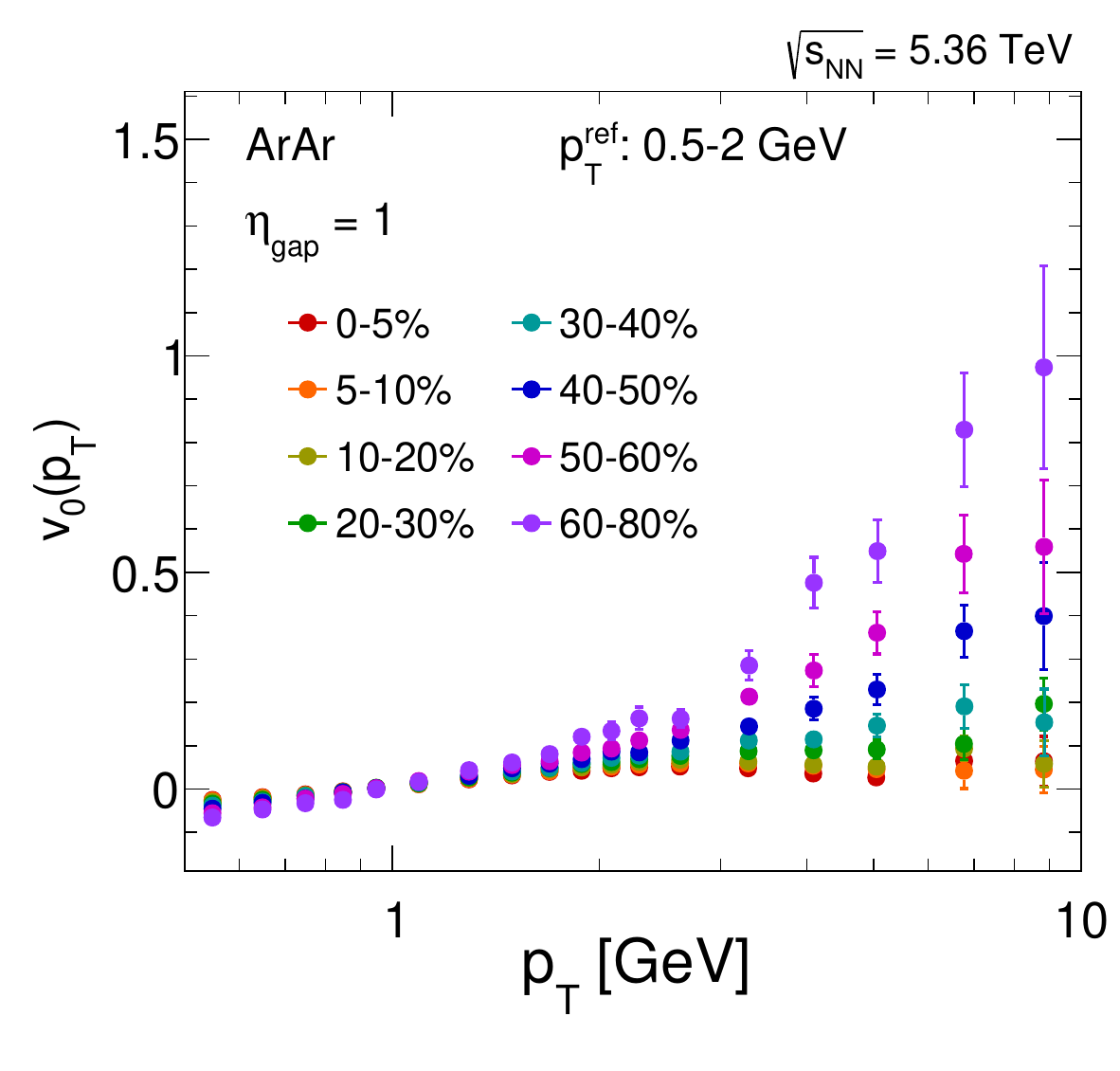}
\includegraphics[width=0.24\linewidth]{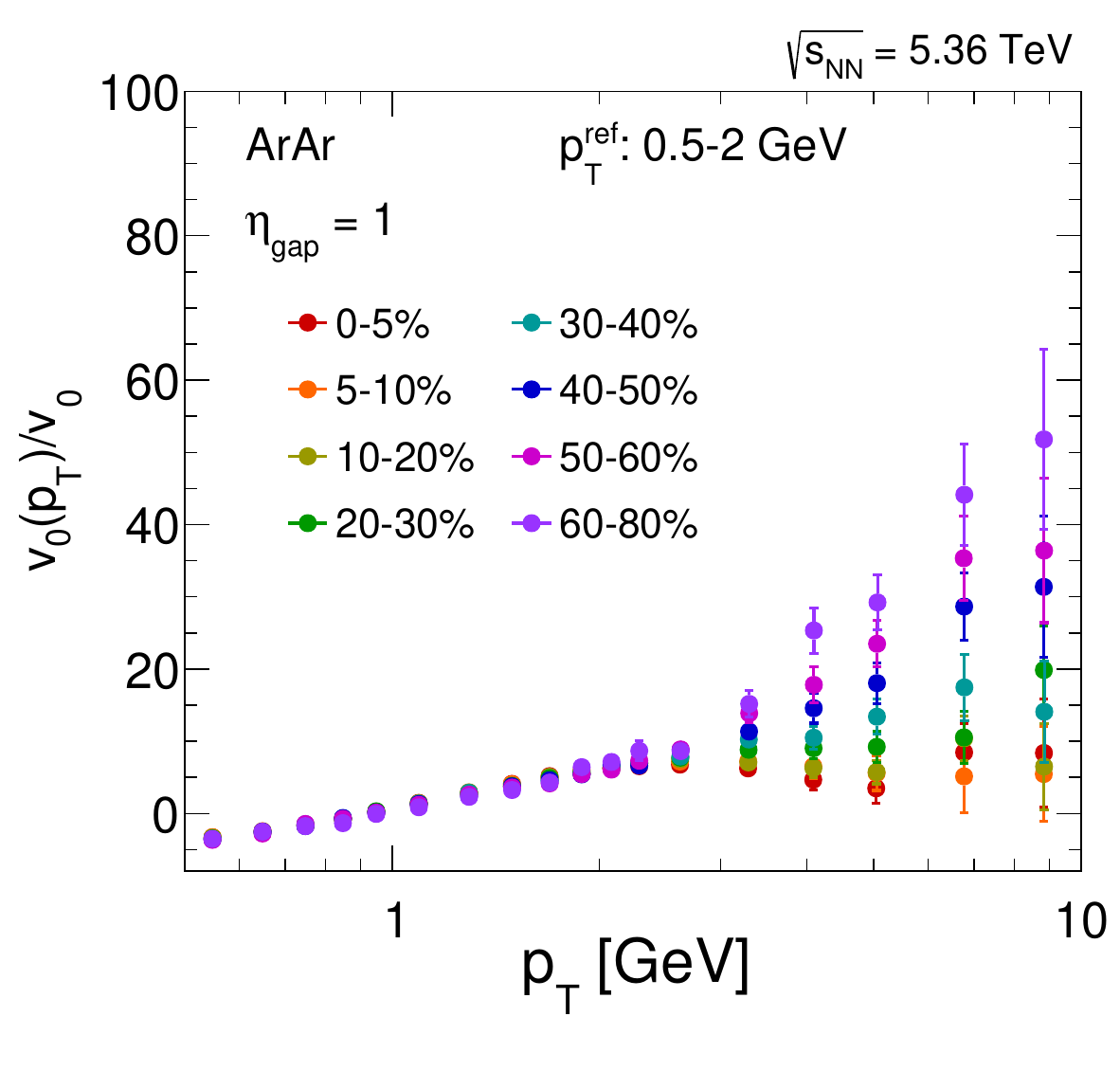}
\includegraphics[width=0.24\linewidth]{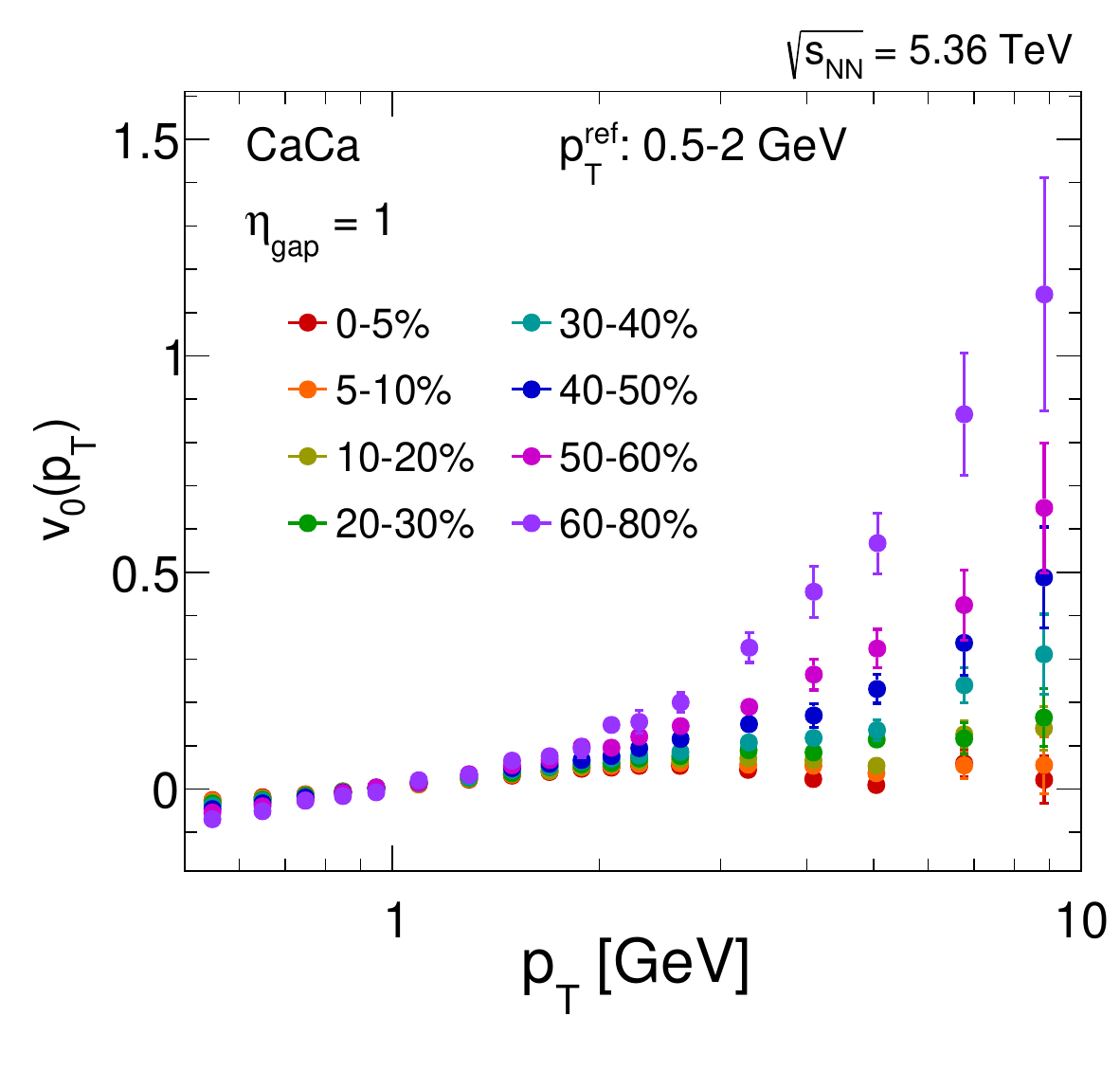}
\includegraphics[width=0.24\linewidth]{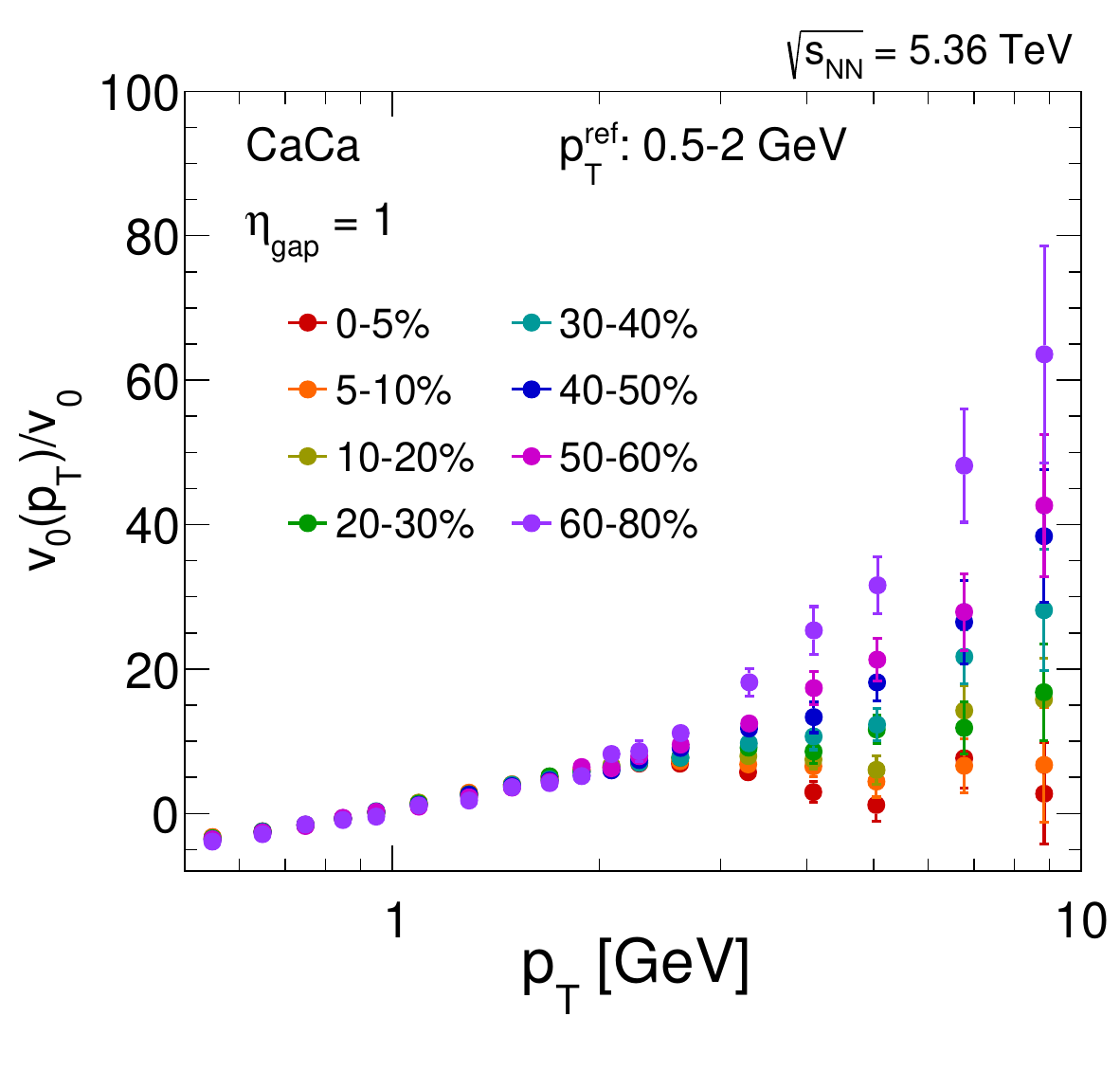}
\includegraphics[width=0.24\linewidth]{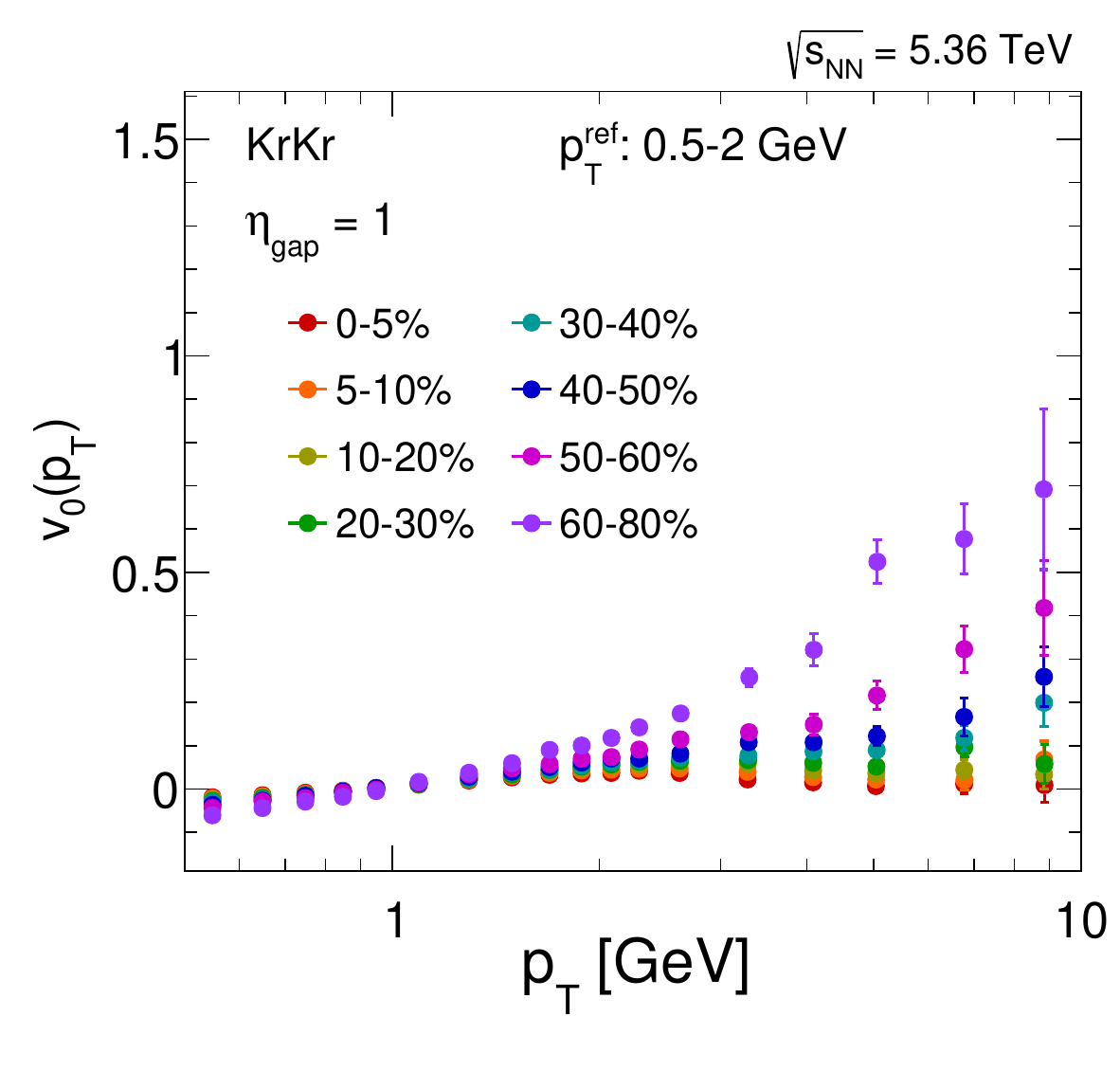}
\includegraphics[width=0.24\linewidth]{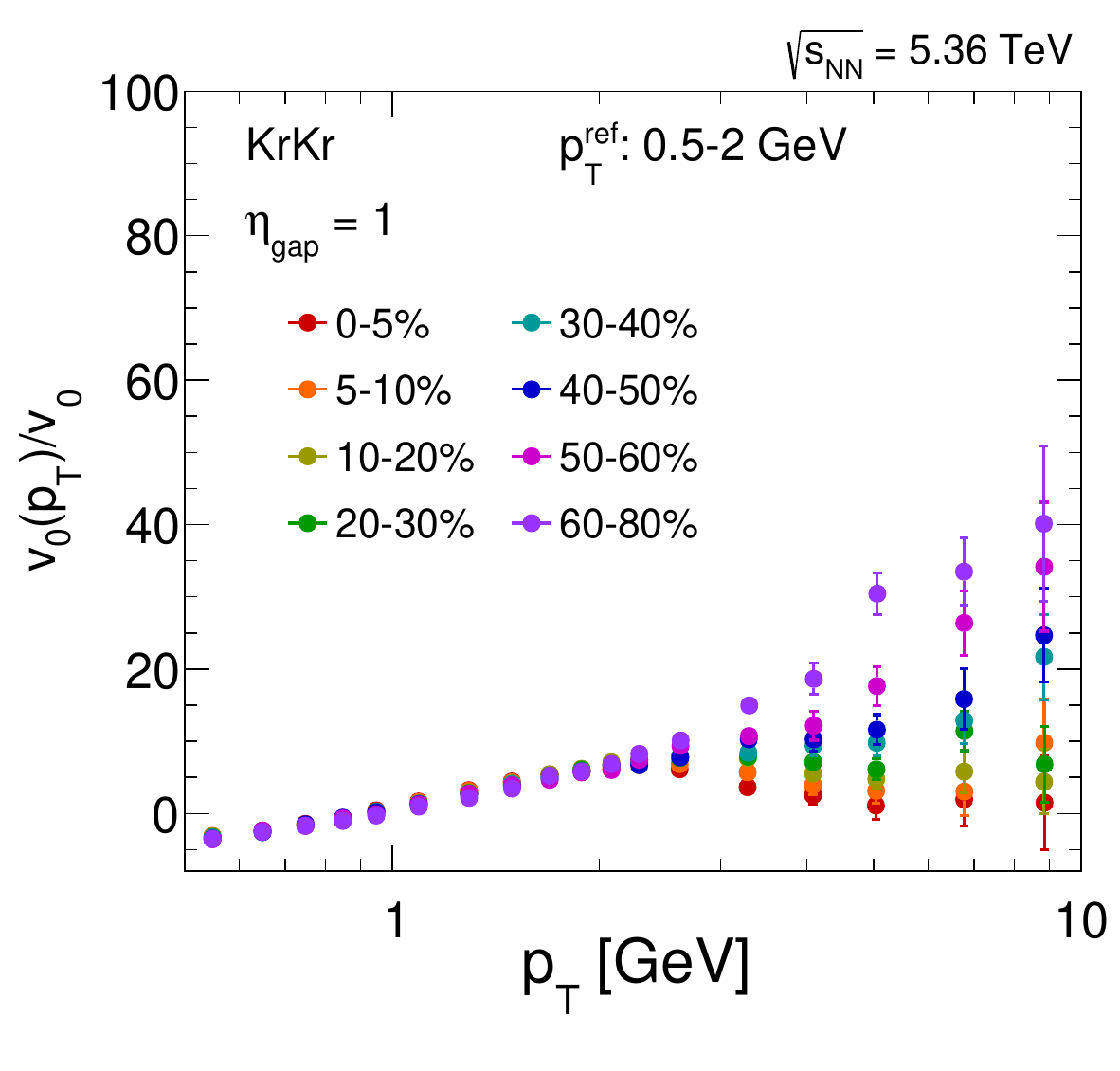}
\includegraphics[width=0.24\linewidth]{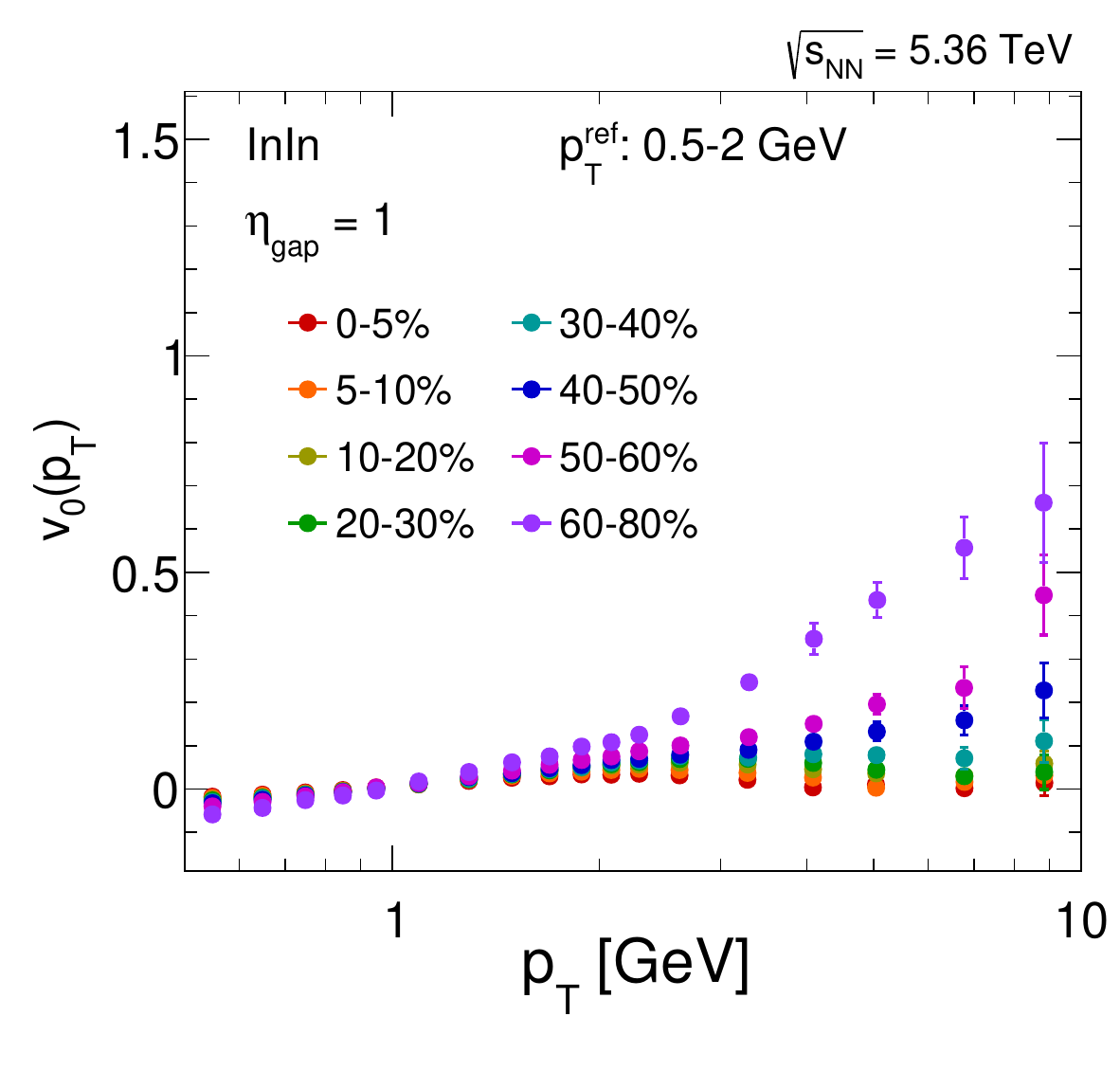}
\includegraphics[width=0.24\linewidth]{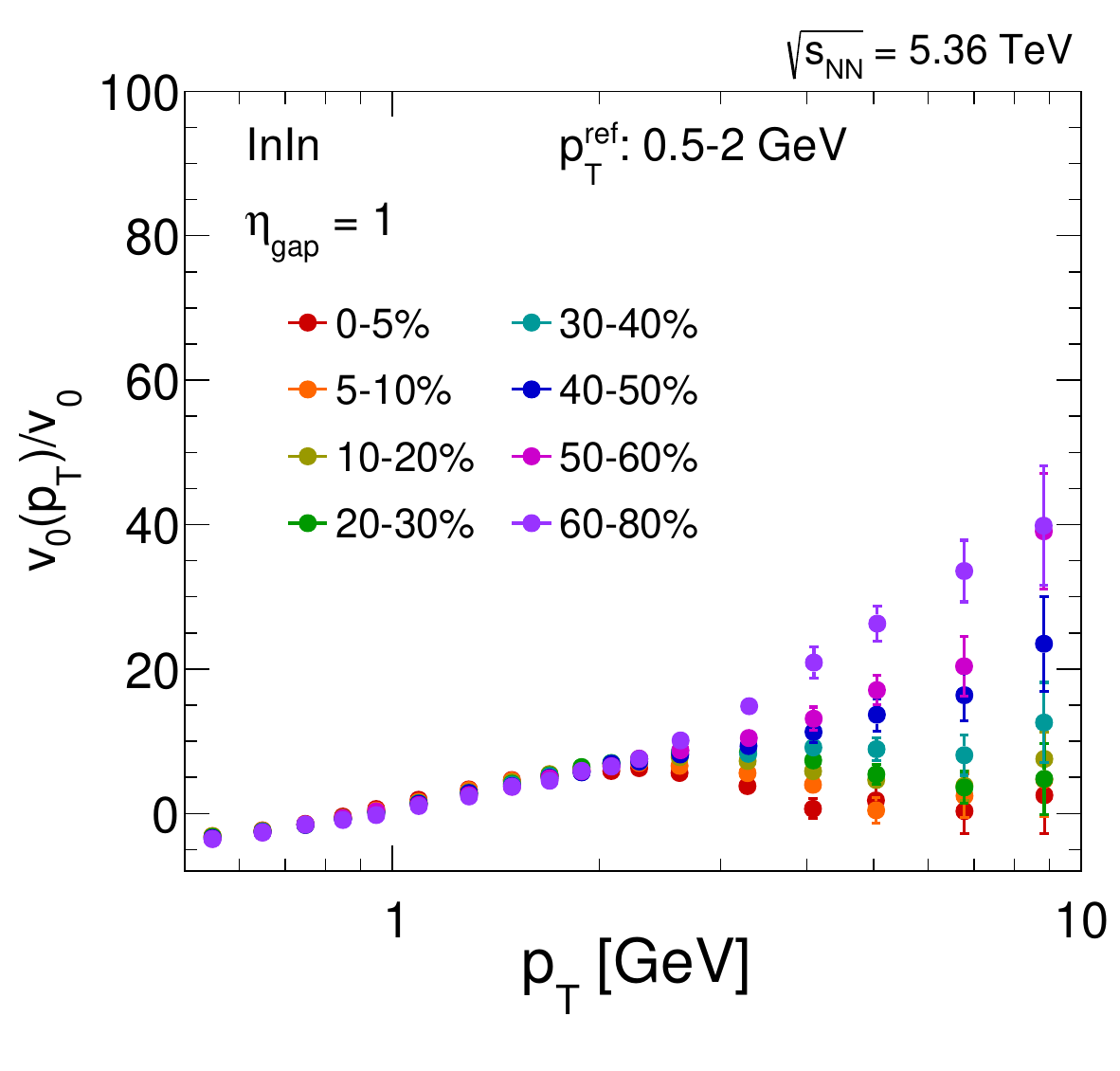}
\includegraphics[width=0.24\linewidth]{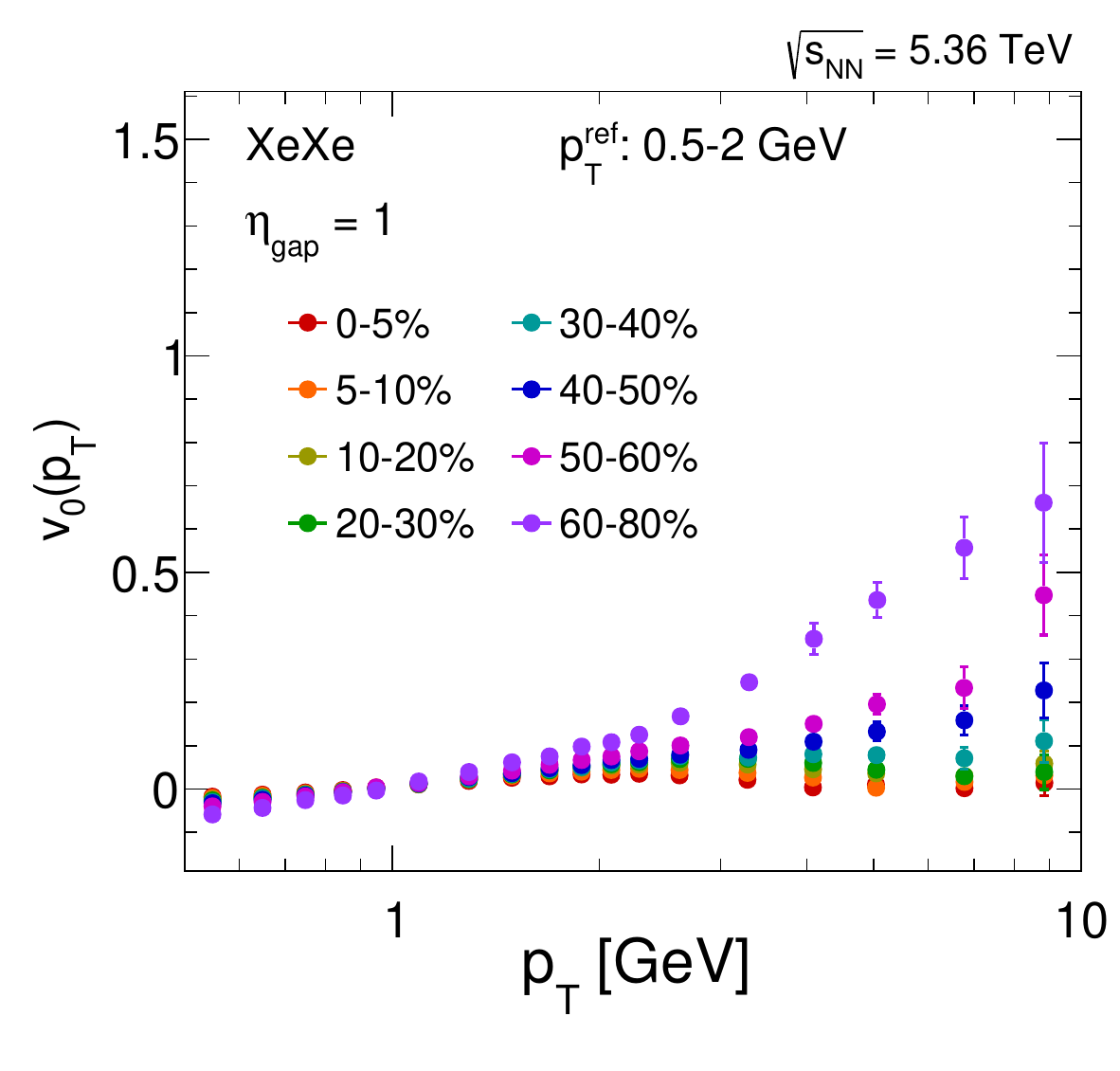}
\includegraphics[width=0.22\linewidth]{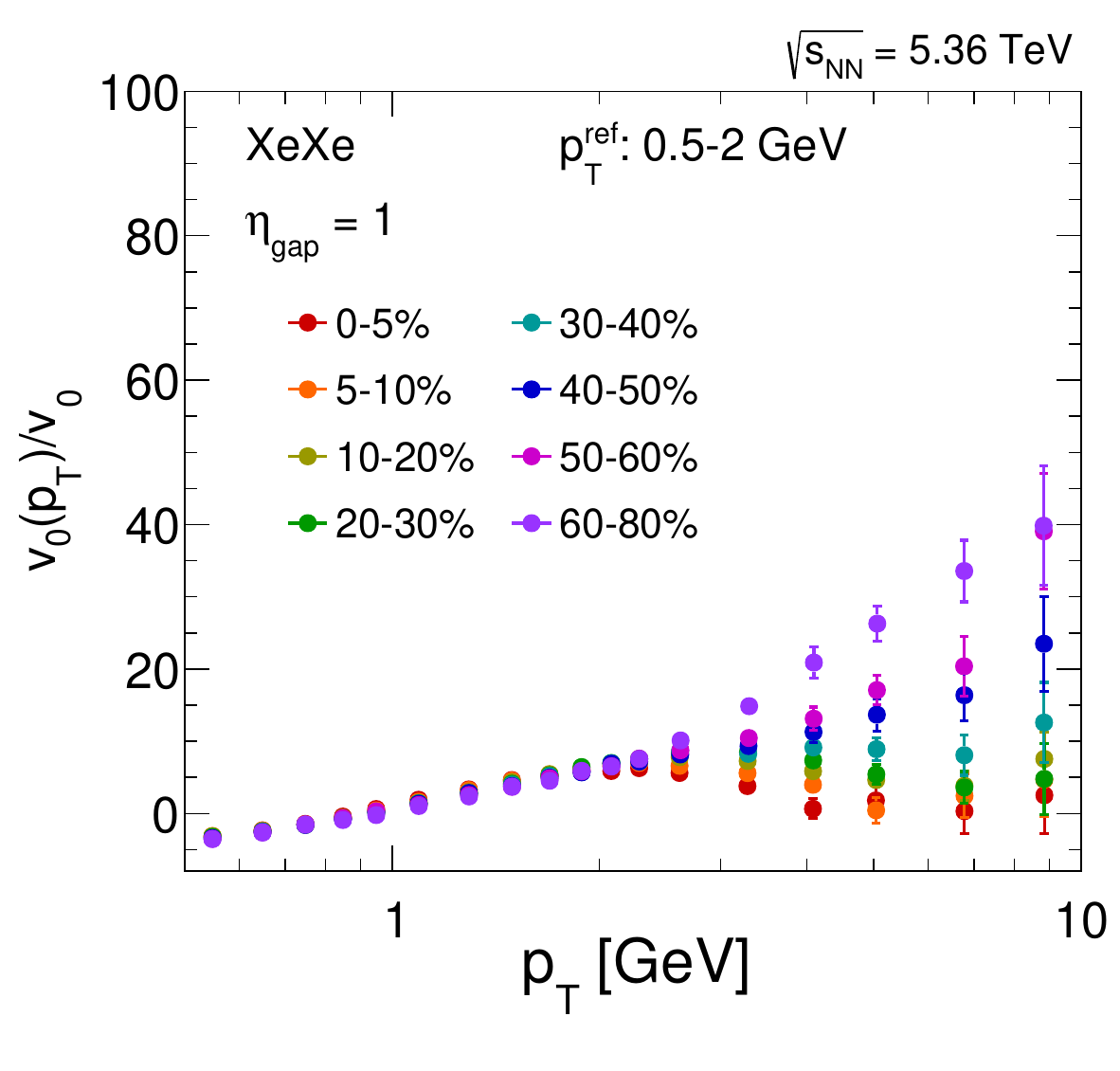}
\caption{The $v_0(p_T)$ and $v_0(p_T)/v_0$ observables for HeHe, LiLi, BeBe, CC, OO, NeNe, MgMg, ArAr, CaCa, KrKr, InIn and XeXe collisions in centrality intervals spanning 0--80\%, evaluated using the default analysis parameters.}
\label{fig:v0pt_all_systems}
\end{figure}

Figure~\ref{fig:v0pt_all_systems} extends this comparison to centrality
intervals spanning 0--80\% for all collision systems considered in this work.
The normalized $v_0(p_T)/v_0$ distributions exhibit a broadly similar
$p_T$ dependence across centrality classes, although variations in the
magnitude and detailed shape can be observed with collision system and
centrality. The approximate stability of the normalized observable provides
a useful basis for comparing the radial flow response across systems with
substantially different multiplicities and initial geometries.

\subsection{Elliptic Flow}
\label{sec:ellipticflow}

Elliptic flow is the second order component of the azimuthal momentum
anisotropy and is particularly sensitive to the geometry and collective
response of the system produced in non central nuclear collisions. At finite
impact parameter, the overlap region of the two colliding nuclei is, on
average, characterized by an almond like spatial geometry. The resulting
anisotropy in the pressure gradients generates different expansion rates along
the short and long axes of the overlap region. Interactions among the produced
particles subsequently convert part of this initial spatial anisotropy into
momentum space anisotropy, resulting in a finite elliptic flow coefficient
$v_2$ \cite{Ollitrault:1992bk,Voloshin:2008dg,Heinz:2013th}.

The invariant particle distribution can be expressed in terms of the
transverse momentum $p_T$, rapidity $y$, and azimuthal angle $\phi$ as
\begin{equation}
E\frac{d^{3}N}{dp^{3}}
=
\frac{1}{2\pi}
\frac{d^{2}N}{p_T\,dp_T\,dy}
\left[
1+2\sum_{n=1}^{\infty}
v_n\cos\left[n(\phi-\Psi_n)\right]
\right].
\label{eq:invariant_flow_distribution}
\end{equation}

The elliptic flow coefficient is given by the second Fourier harmonic,
\begin{equation}
v_2 =
\left\langle
\cos\left[2(\phi-\Psi_2)\right]
\right\rangle,
\label{eq:v2_definition}
\end{equation}
where $\Psi_2$ denotes the second order symmetry plane angle. The brackets
denote an average over particles and events. In a hydrodynamic description,
the magnitude of $v_2$ is related to the initial elliptic eccentricity and to
the efficiency with which the medium converts spatial anisotropy into
momentum anisotropy. Viscous effects modify this conversion efficiency, making
elliptic flow sensitive to the transport properties of the produced medium
\cite{Teaney:2003kp,Heinz:2013th}.

The initial geometry fluctuates from event to event, and therefore the
elliptic response is not determined solely by the average reaction plane
geometry. Fluctuations in the positions and density of the participating
nucleons generate fluctuations in the initial eccentricity and in the
corresponding symmetry plane angle \cite{Bhalerao:2006tp,Alver:2010gr}.
This effect is particularly relevant for small collision systems, where
fluctuations can constitute a substantial fraction of the total initial
eccentricity. The measured $v_2$ should therefore be understood as the
collective response to the fluctuating initial geometry rather than solely to
the average almond shaped overlap.

In the present analysis, $v_2$ is determined using the scalar product (SP)
method. The SP method evaluates anisotropic flow from correlations between
particles of interest and independently constructed reference flow vectors.
When sufficiently large pseudorapidity separations are employed, contributions
from short range non flow correlations can be reduced. The SP method and related multiparticle correlation techniques are described in
Refs.~\cite{Poskanzer:1998yz,Bilandzic:2011zq,Bilandzic:2014knd}.

The flow vector for harmonic $n$ is defined as
\begin{equation}
Q_n =
\sum_{i=1}^{M} w_i e^{in\phi_i},
\label{eq:qvector}
\end{equation}
where $M$ is the multiplicity of particles entering the reference subevent,
$\phi_i$ is the azimuthal angle of particle $i$, and $w_i$ is an
analysis dependent weight. For a particle of interest, the corresponding unit
flow vector is
\begin{equation}
u_n=e^{in\phi}.
\label{eq:unit_flow_vector}
\end{equation}

For the second harmonic, the two subevent scalar product estimator used in this analysis is
\begin{equation}
v_{2}\{\mathrm{SP}\} = \frac{
\left\langle u_{2}\,Q_{2}^{B*}\right\rangle
}{
\sqrt{
\left\langle Q_{2}^{A}\,Q_{2}^{B*}\right\rangle
}
}
\label{eq:v2_sp}
\end{equation}
where the particle of interest is taken from the midrapidity region
$|\eta|<3$ and the reference flow vectors $Q_2^A$ and $Q_2^B$ are constructed
from the forward and backward subevents $3<|\eta|<5$. The particle of interest
is correlated with the subevent of opposite rapidity sign. This procedure
removes the need to determine the symmetry plane angle on an event by event
basis and accounts for the finite resolution of the reference flow vectors
\cite{Poskanzer:1998yz,Bilandzic:2014knd}

Large pseudorapidity separations between the particle of interest and the
reference subevents are employed to suppress short range non flow
correlations, including contributions from resonance decays, jets, and other
few particle correlations. Such effects can be particularly important in
small collision systems and at low multiplicity. Comparisons between different
pseudorapidity gap selections and flow analysis methods therefore provide an
important consistency check of the collective component of the measured
$v_2$ \cite{Ollitrault:2009xg,Bilandzic:2011zq}.

\begin{figure}[htbp]
\centering
\includegraphics[width=0.24\linewidth]{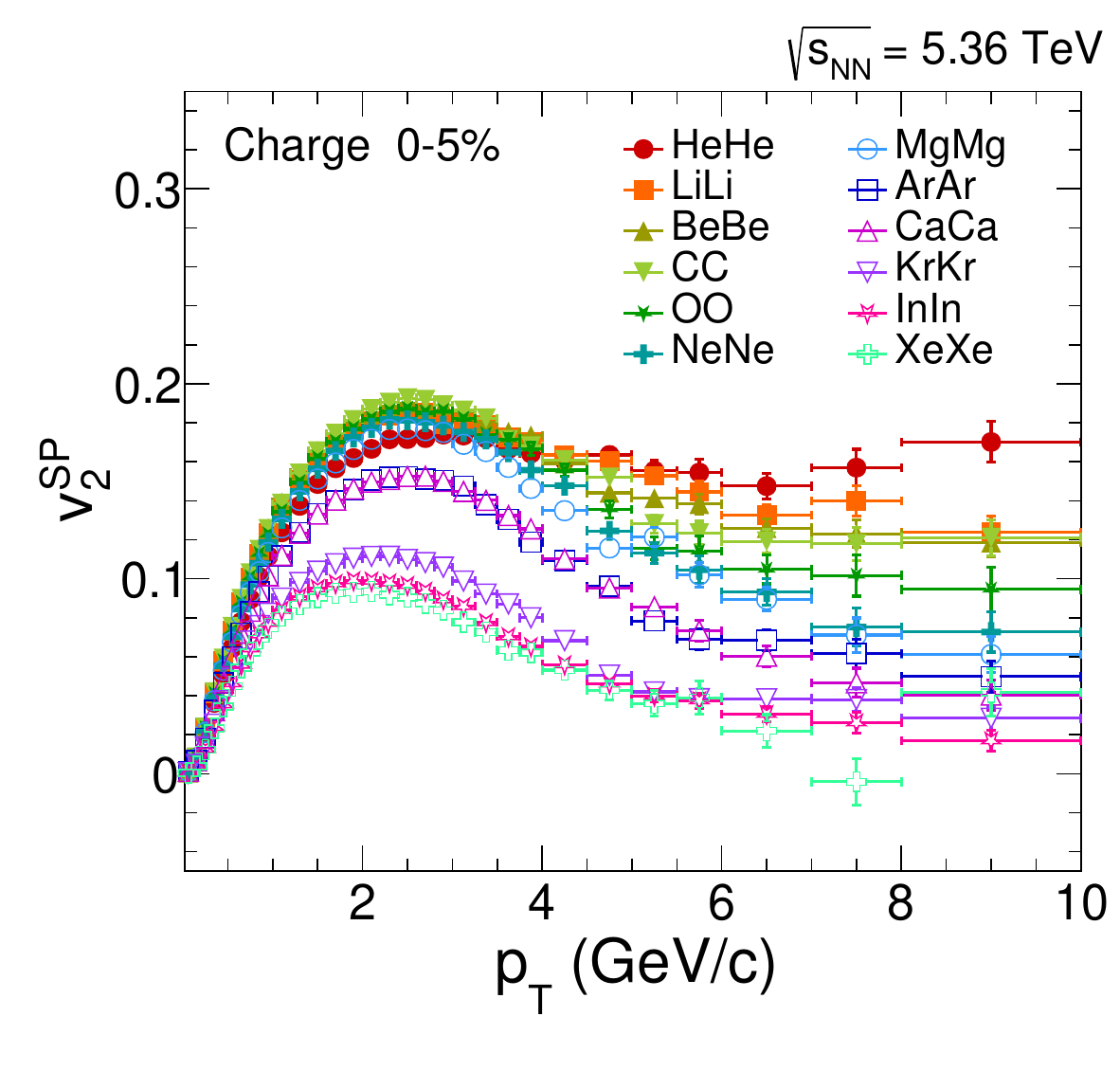}
\includegraphics[width=0.24\linewidth]{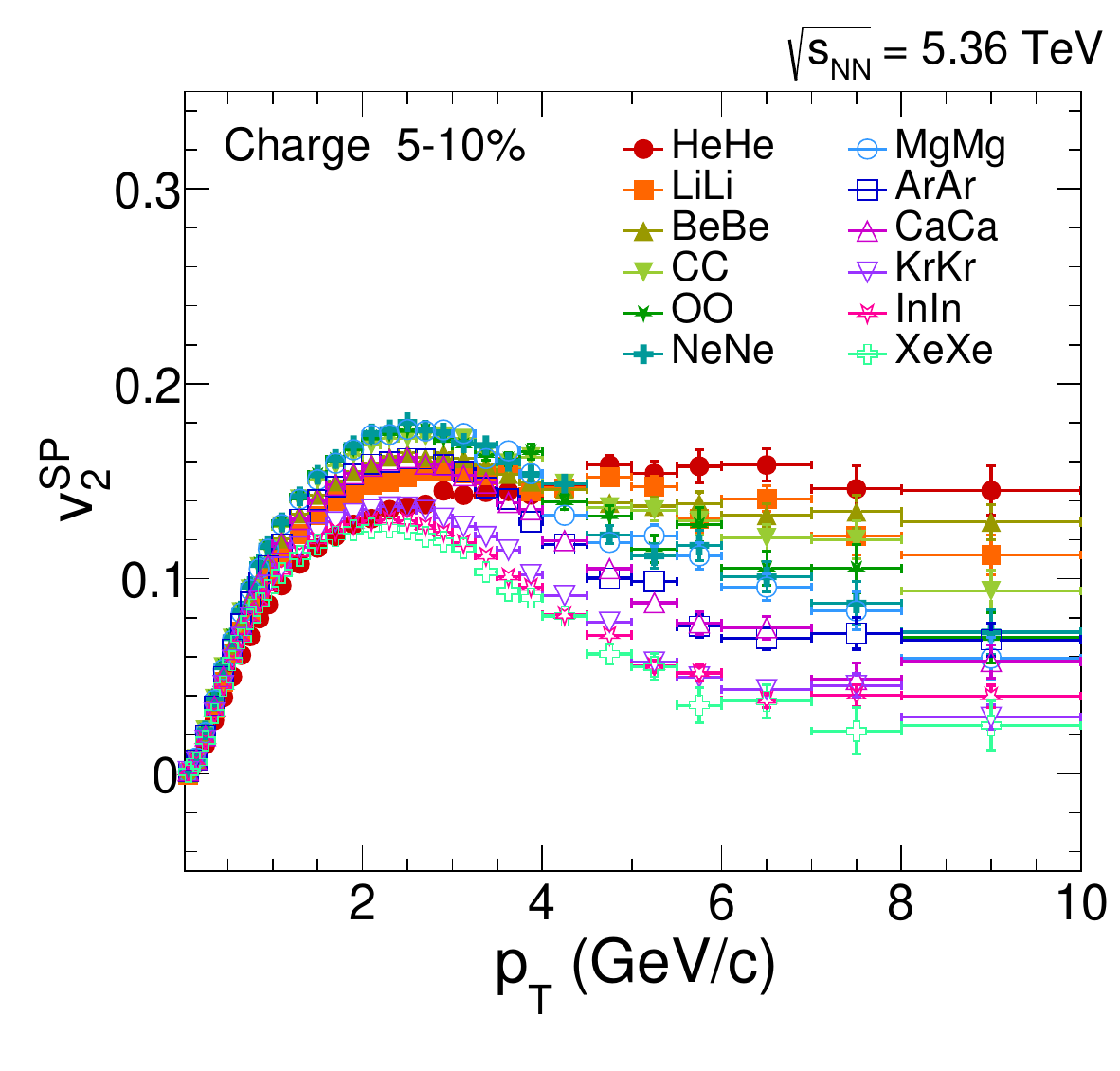}
\includegraphics[width=0.24\linewidth]{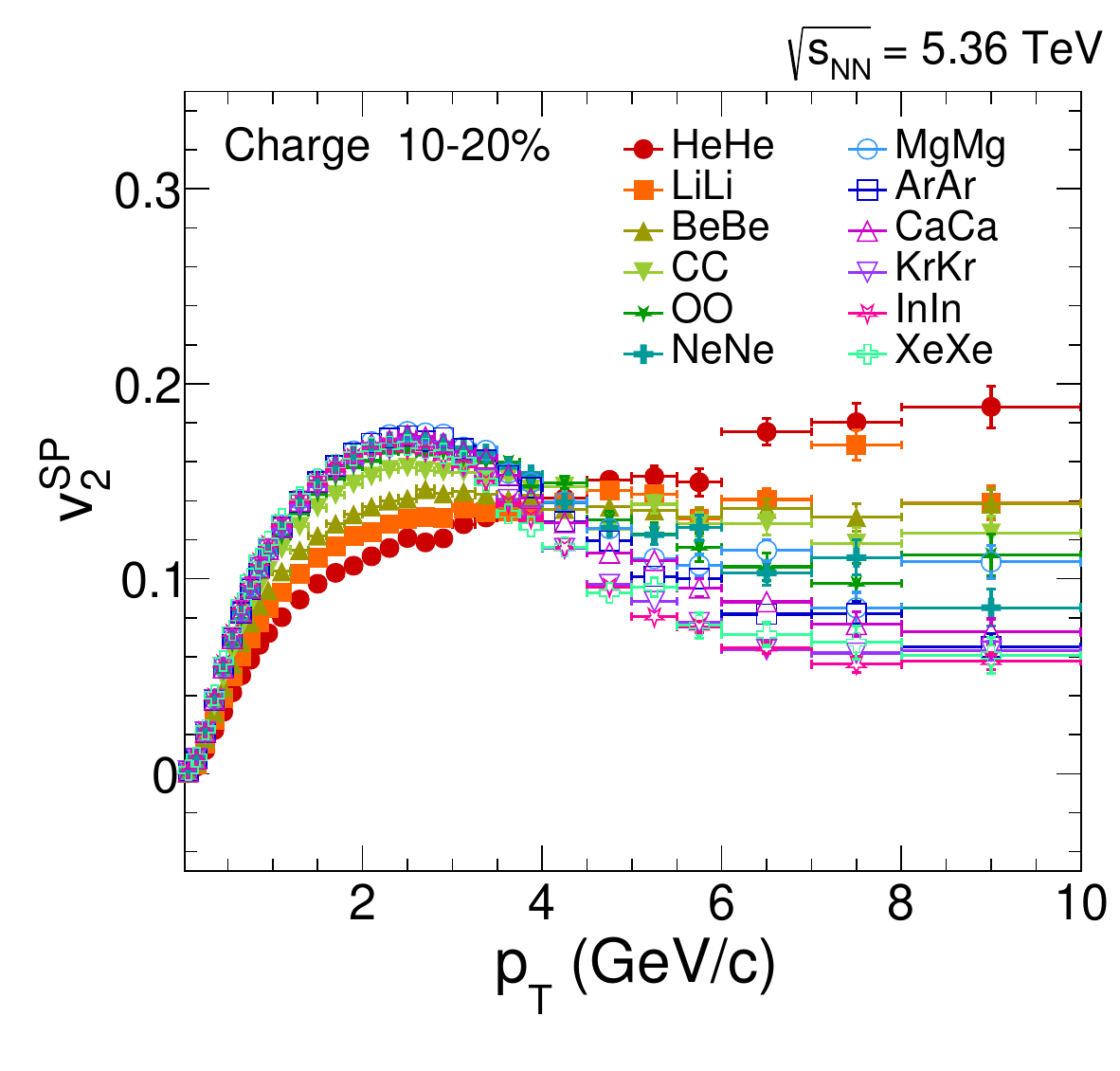}
\includegraphics[width=0.24\linewidth]{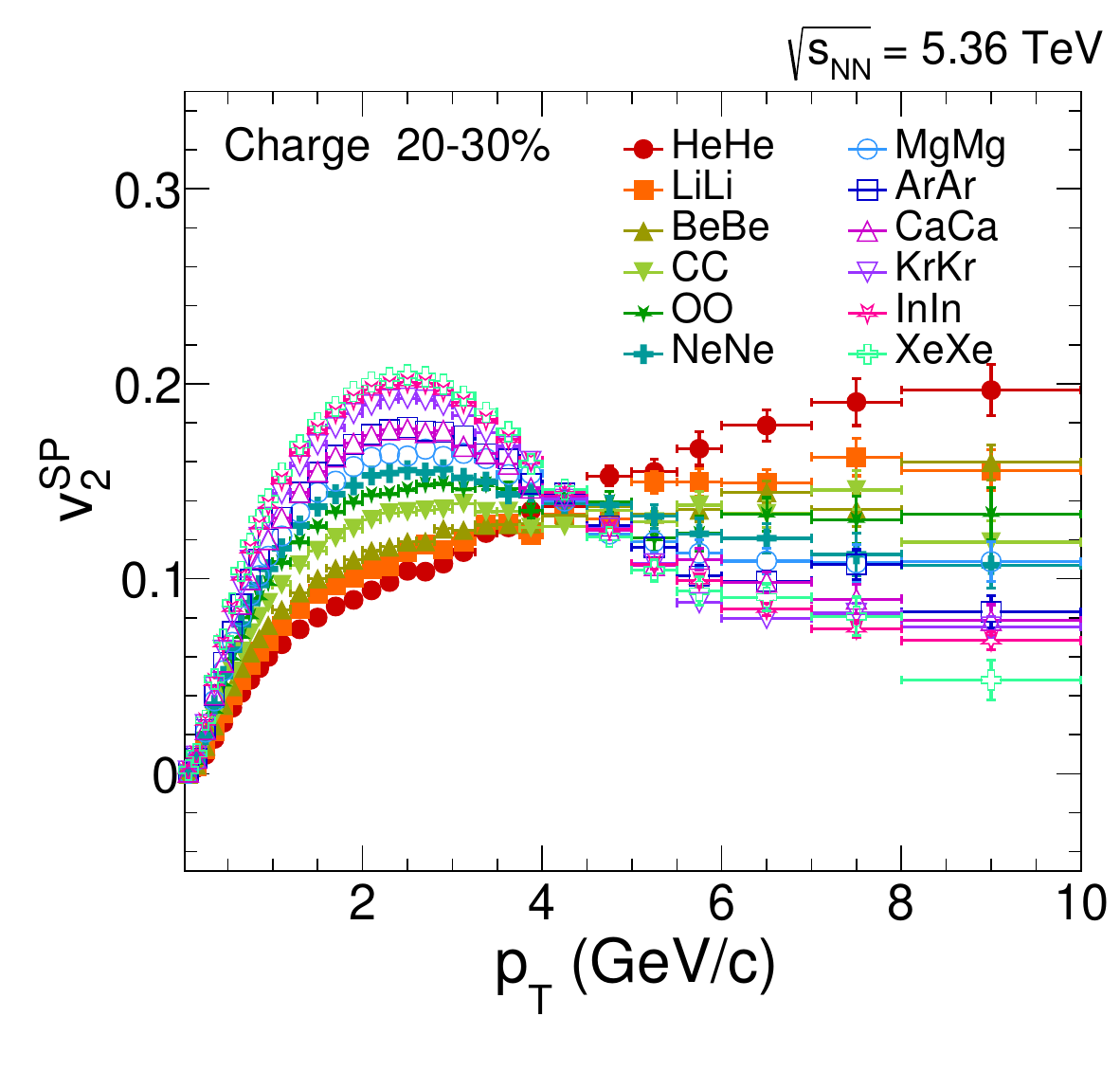}
\includegraphics[width=0.24\linewidth]{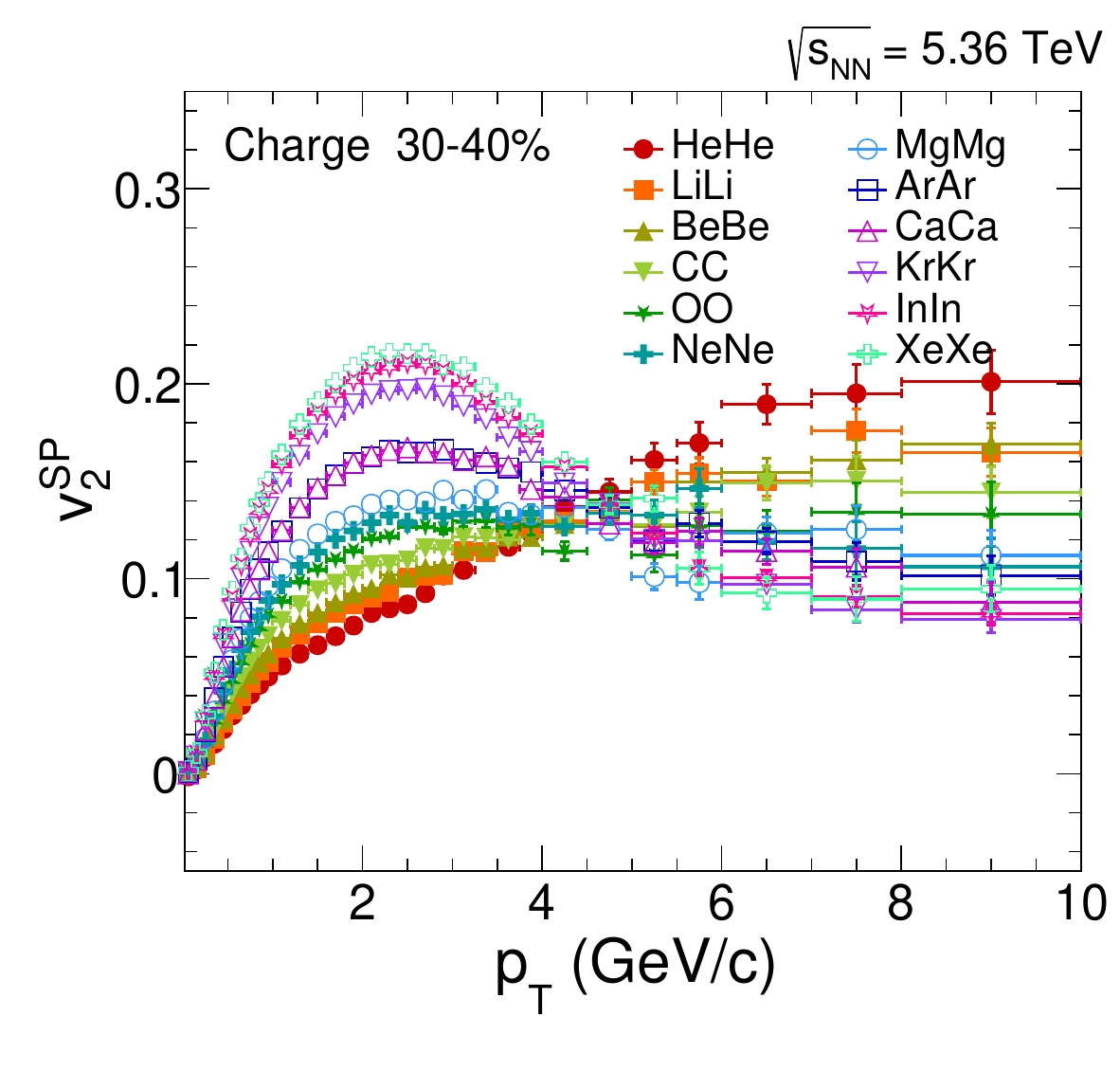}
\includegraphics[width=0.24\linewidth]{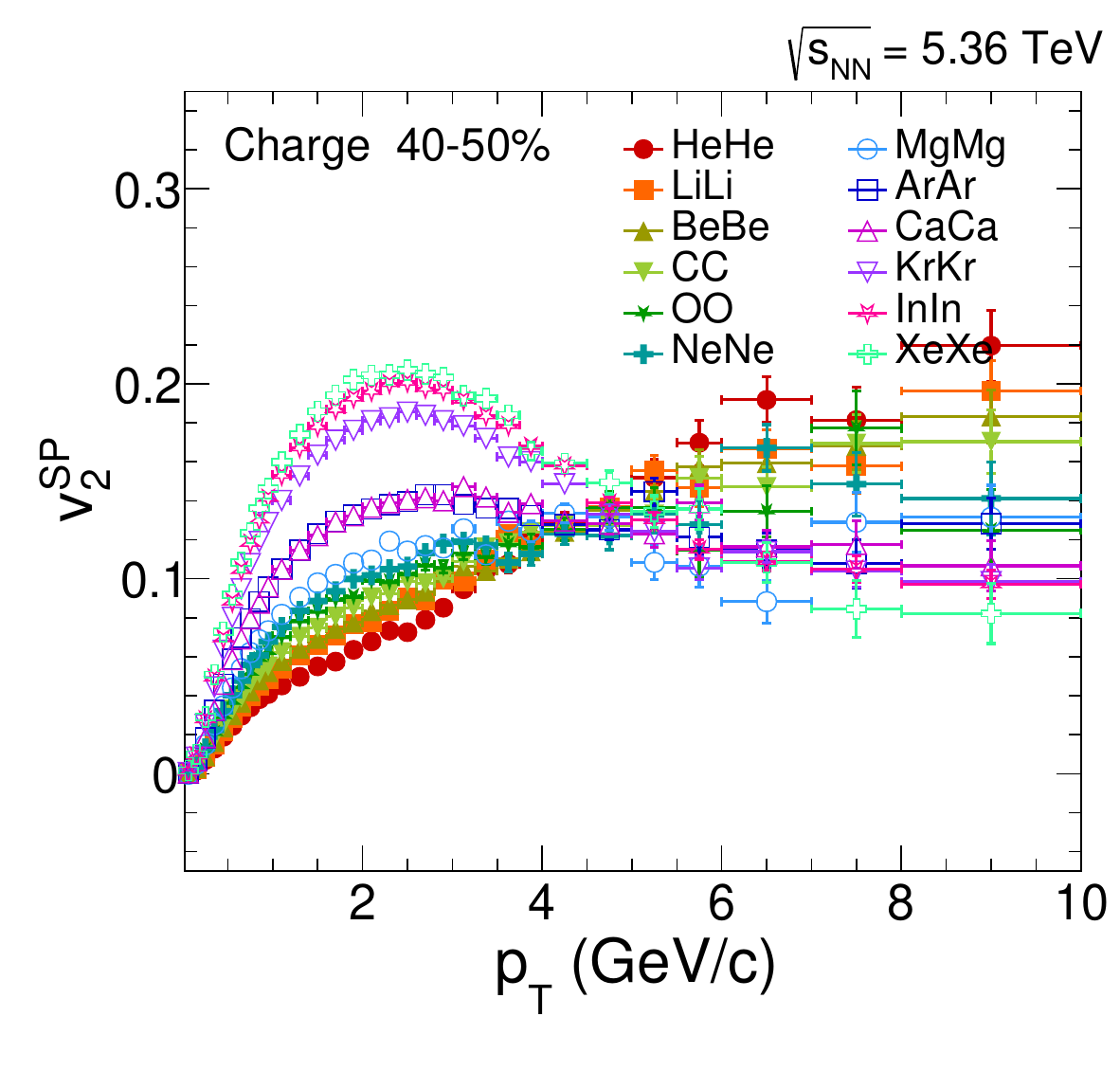}
\includegraphics[width=0.24\linewidth]{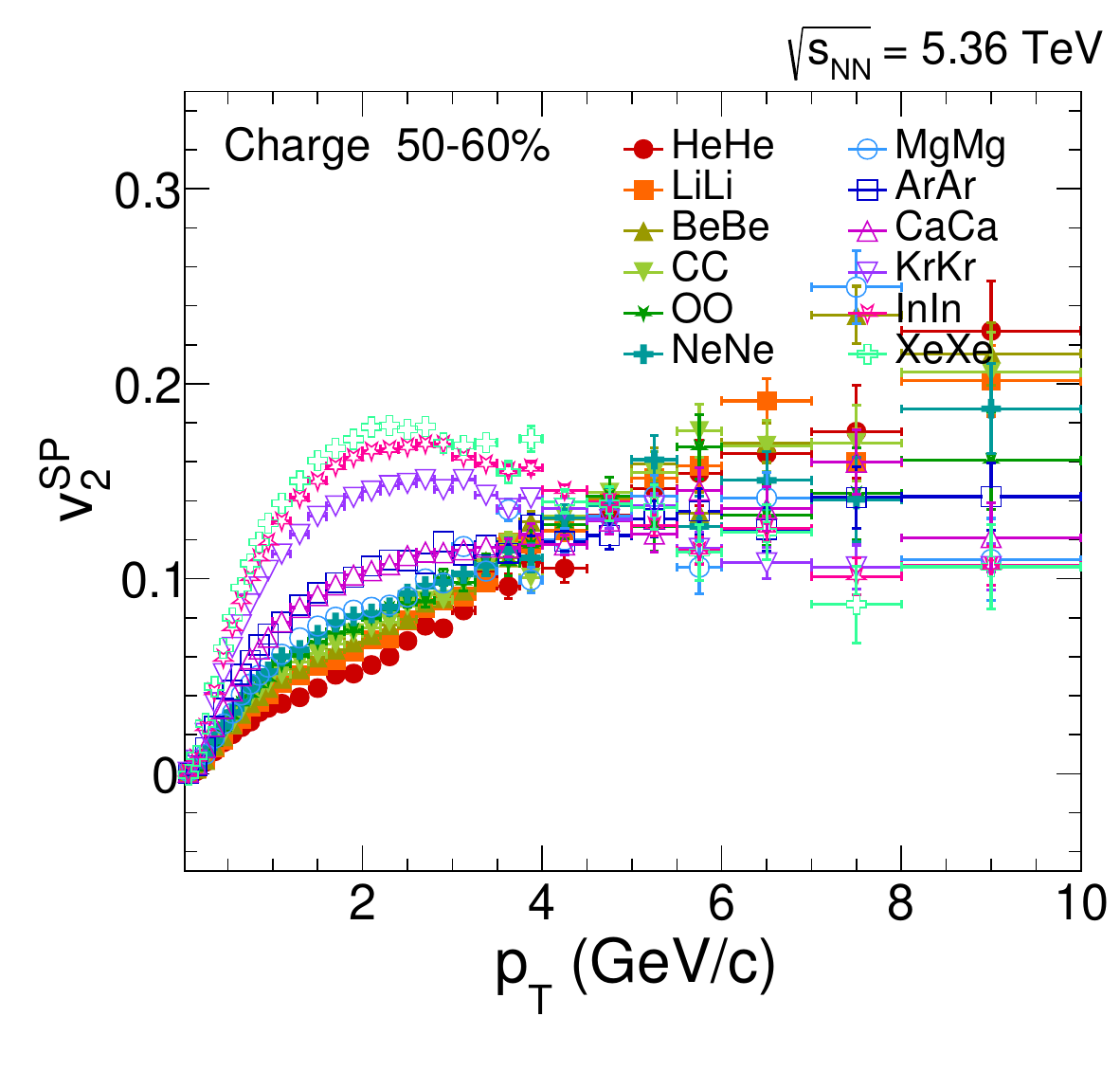}
\includegraphics[width=0.24\linewidth]{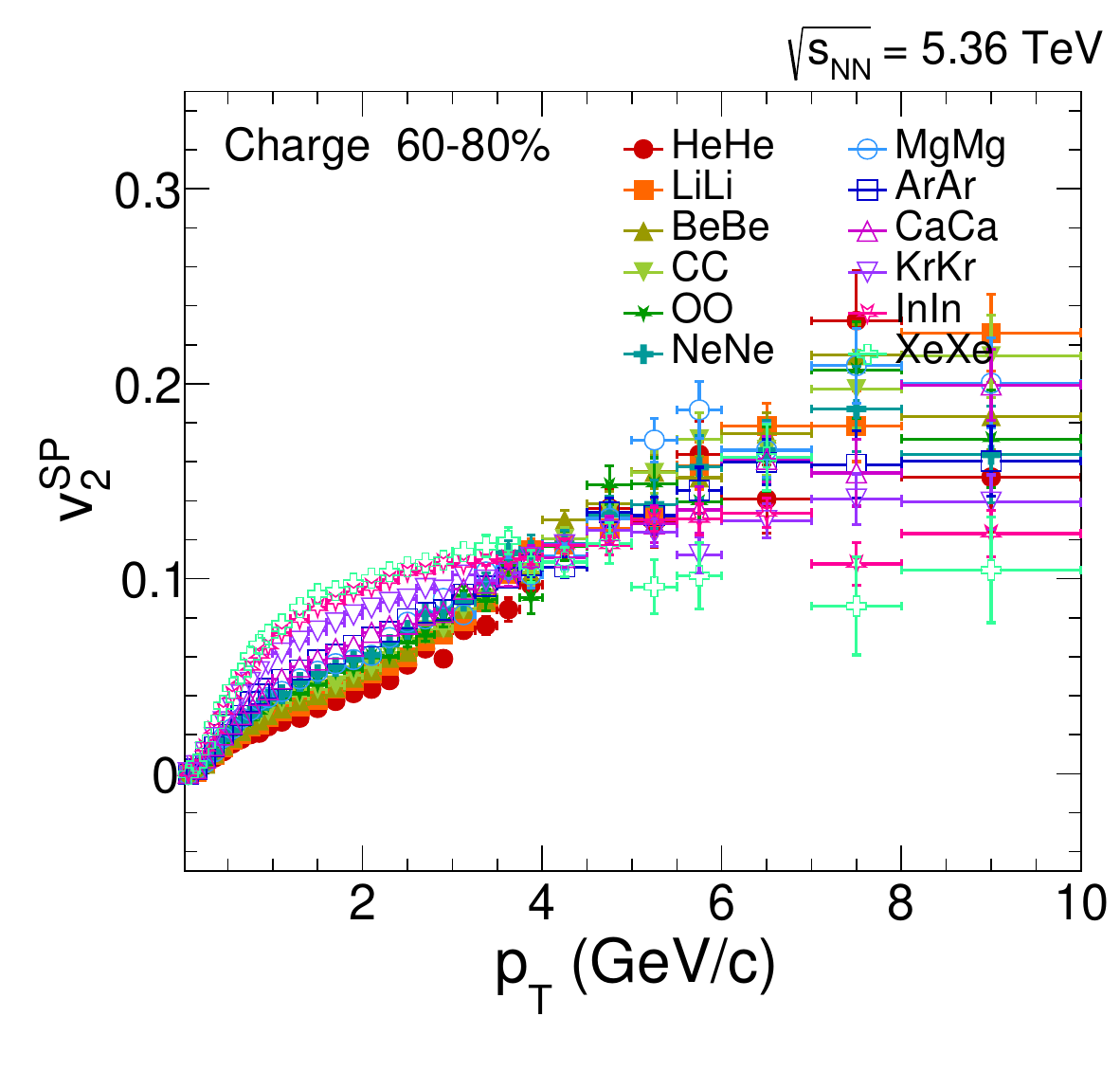}
\caption{Centrality dependence of $v_{2}\{\mathrm{SP}\}$ for charged particles from HeHe, LiLi, BeBe, CC, OO, NeNe, MgMg, ArAr, CaCa, KrKr, InIn and XeXe collisions at $\sqrt{s_{NN}}=5.36$~TeV.}
\label{fig:v2_all_systems}
\end{figure}

Figure~\ref{fig:v2_all_systems} shows the centrality dependence of
$v_2\{\mathrm{SP}\}$ for charged particles in HeHe, LiLi, BeBe, CC, OO, NeNe,
MgMg, ArAr, CaCa, KrKr, InIn and XeXe collisions at
$\sqrt{s_{NN}}=5.36$~TeV. The comparison across collision systems provides a
systematic study of how the magnitude and centrality dependence of elliptic
flow evolve with the size of the colliding nuclei. The observed trends reflect
the interplay between the initial collision geometry, event by event
fluctuations, and the efficiency with which the initial spatial anisotropy is
converted into final state momentum anisotropy.

The radial and elliptic flow observables provide complementary information on
the collective response of the produced system. While $v_0(p_T)$ characterizes
the response of the transverse momentum spectrum to event by event
fluctuations in the approximately azimuthally symmetric radial expansion,
$v_2$ quantifies the anisotropic response to the initial spatial geometry.
Their simultaneous study over a broad range of collision systems and
centralities therefore provides a comprehensive characterization of the
collective dynamics predicted by the AMPT model.

\section{Net charge and Net proton fluctuations}
\label{sec:NetCharge}
The event by event fluctuations of identified particle multiplicities are
studied using net proton, net kaon, net pion, and net charge distributions.
These observables provide complementary information on baryon, strangeness,
and charge related fluctuations and correlations. Net proton and
net kaon observables are commonly used as experimentally accessible proxies
for net baryon and net strangeness fluctuations, respectively, while
net charge fluctuations are constructed from the stable charged hadron
species within the selected acceptance
\cite{Kitazawa:2012at,Kitazawa:2012wa,Bazavov:2012jq,Acharya:2025netcorrelations}.

For each event, the net particle numbers are defined as
\begin{align}
    \Delta N_{p} &= N_{p}-N_{\bar p},
    \label{eq:fluct_net_proton}
    \\
    \Delta N_{K} &= N_{K^{+}}-N_{K^{-}},
    \label{eq:fluct_net_kaon}
    \\
    \Delta N_{\pi} &= N_{\pi^{+}}-N_{\pi^{-}},
    \label{eq:fluct_net_pion}.
\end{align}

\begin{equation}
    \Delta Q=N_{+}-N_{-}.
    \label{eq:fluct_net_charge}
\end{equation}
In the present implementation, $N_{+}$ and $N_{-}$ include charged pions,
kaons, and protons and their corresponding antiparticles. Thus, the net charge
observable used here is constructed consistently from the same identified
particle species used for the net particle analysis.

The fluctuation observables are evaluated within
\begin{equation}
    0.2 < p_{\mathrm{T}} < 5.0~\mathrm{GeV}/c,
    \qquad
    |\eta|<3.0.
    \label{eq:fluct_analysis_acceptance}
\end{equation}

The observables are shown as a function of centrality, defined as described in Sec.~3 and Table~2.
For an event by event variable $X$, representing any of the four net particle observables, the first four cumulants are calculated from the central moments of its distribution,
\begin{equation}
    \mu_n =
    \left\langle
    \left(X-\langle X\rangle\right)^n
    \right\rangle .
    \label{eq:fluct_central_moment}
\end{equation}
The implementation evaluates
\begin{align}
    C_1 &= \langle X\rangle,
    \nonumber\\
    C_2 &= \mu_2,
    \nonumber\\
    C_3 &= \mu_3,
    \nonumber\\
    C_4 &= \mu_4-3\mu_2^2.
    \label{eq:fluct_cumulants}
\end{align}

The corresponding ratios are also calculated internally as
\begin{equation}
    \frac{C_2}{C_1}=\frac{\sigma^2}{M},
    \qquad
    \frac{C_3}{C_2}=S\sigma,
    \qquad
    \frac{C_4}{C_2}=\kappa\sigma^2.
    \label{eq:fluct_cumulant_ratios}
\end{equation}
These definitions follow the standard notation used in measurements of
event by event conserved charge fluctuations
\cite{Koch:2005vg,Luo:2015ewa,Adam:2021qxx}.

Although the first four cumulants are calculated for each of the four
distributions, the diagonal observables retained for the centrality dependent
results are the second cumulants,
\begin{equation}
    C_2^{p},\qquad
    C_2^{K},\qquad
    C_2^{\pi},\qquad
    C_2^{Q}.
    \label{eq:fluct_diagonal_cumulants}
\end{equation}

Thus, the primary diagonal fluctuation measurement in this analysis is the
centrality dependence of the variance of the net proton, net kaon, net pion,
and net charge distributions. The corresponding event by event distributions
are also stored as histograms for each centrality interval.

The second order mixed cumulants are obtained from the covariance between two
event by event net particle variables,
\begin{equation}
\kappa_{11}^{X,Y}
=
\left\langle
\left(X-\langle X\rangle\right)
\left(Y-\langle Y\rangle\right)
\right\rangle .
\label{eq:fluct_mixed_cumulant}
\end{equation}
The analysis evaluates the three mixed cumulants
\begin{equation}
\kappa_{11}^{Q,p},
\qquad
\kappa_{11}^{Q,K},
\qquad
\kappa_{11}^{p,K}.
\label{eq:fluct_mixed_species}
\end{equation}
The corresponding normalized quantities used in the centrality dependent
plots are

\begin{align}
    C_{Q,p}
    &=
    \frac{\kappa_{11}^{Q,p}}{C_2^{p}},
    \label{eq:fluct_CQp}
    \\
    C_{Q,K}
    &=
    \frac{\kappa_{11}^{Q,K}}{C_2^{K}},
    \label{eq:fluct_CQK}
    \\
    C_{p,K}
    &=
    \frac{\kappa_{11}^{p,K}}{C_2^{K}}.
    \label{eq:fluct_CpK}
\end{align}

\begin{figure}[htbp]
\centering
\includegraphics[width=0.2\linewidth]{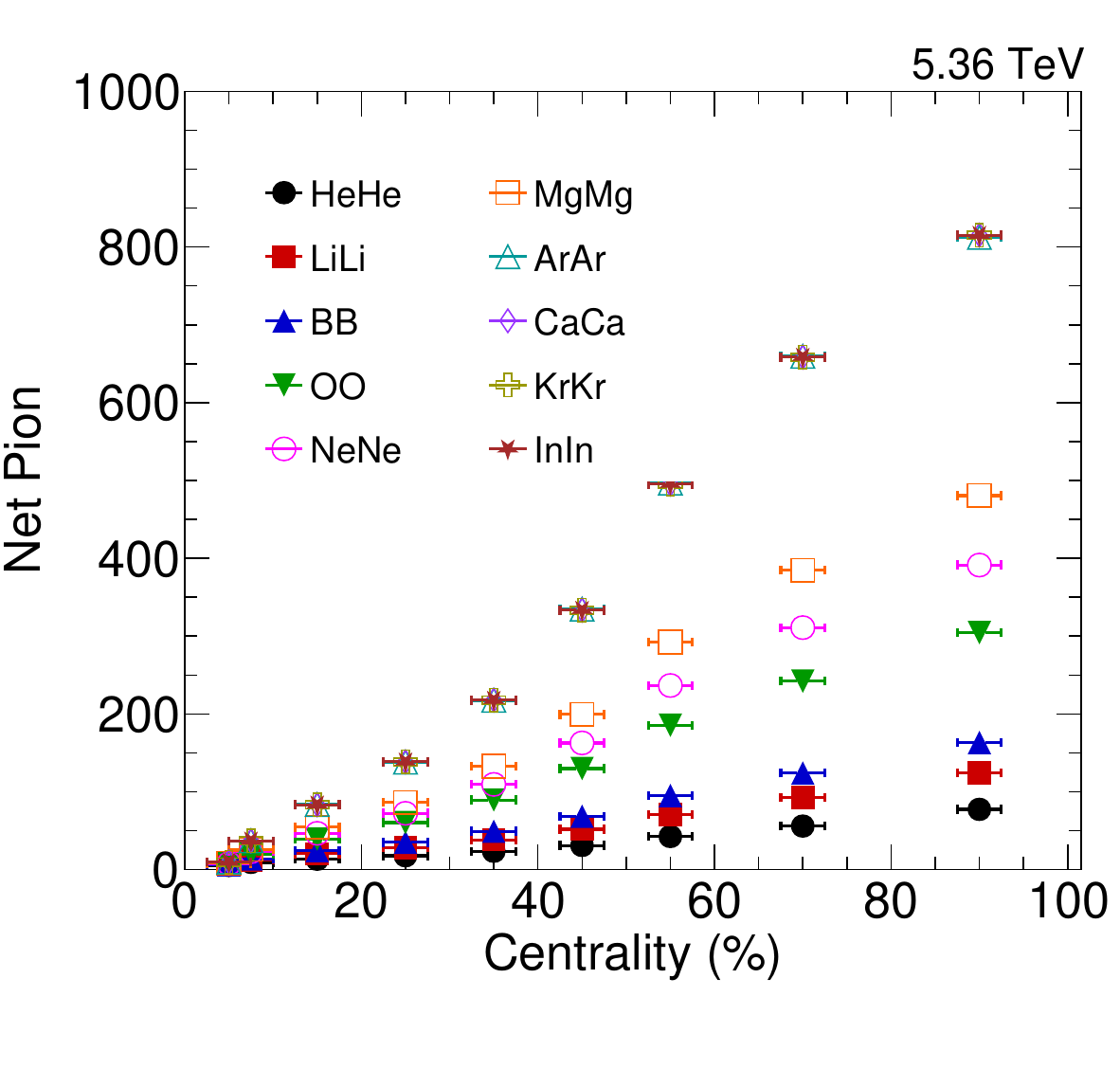}
\includegraphics[width=0.2\linewidth]{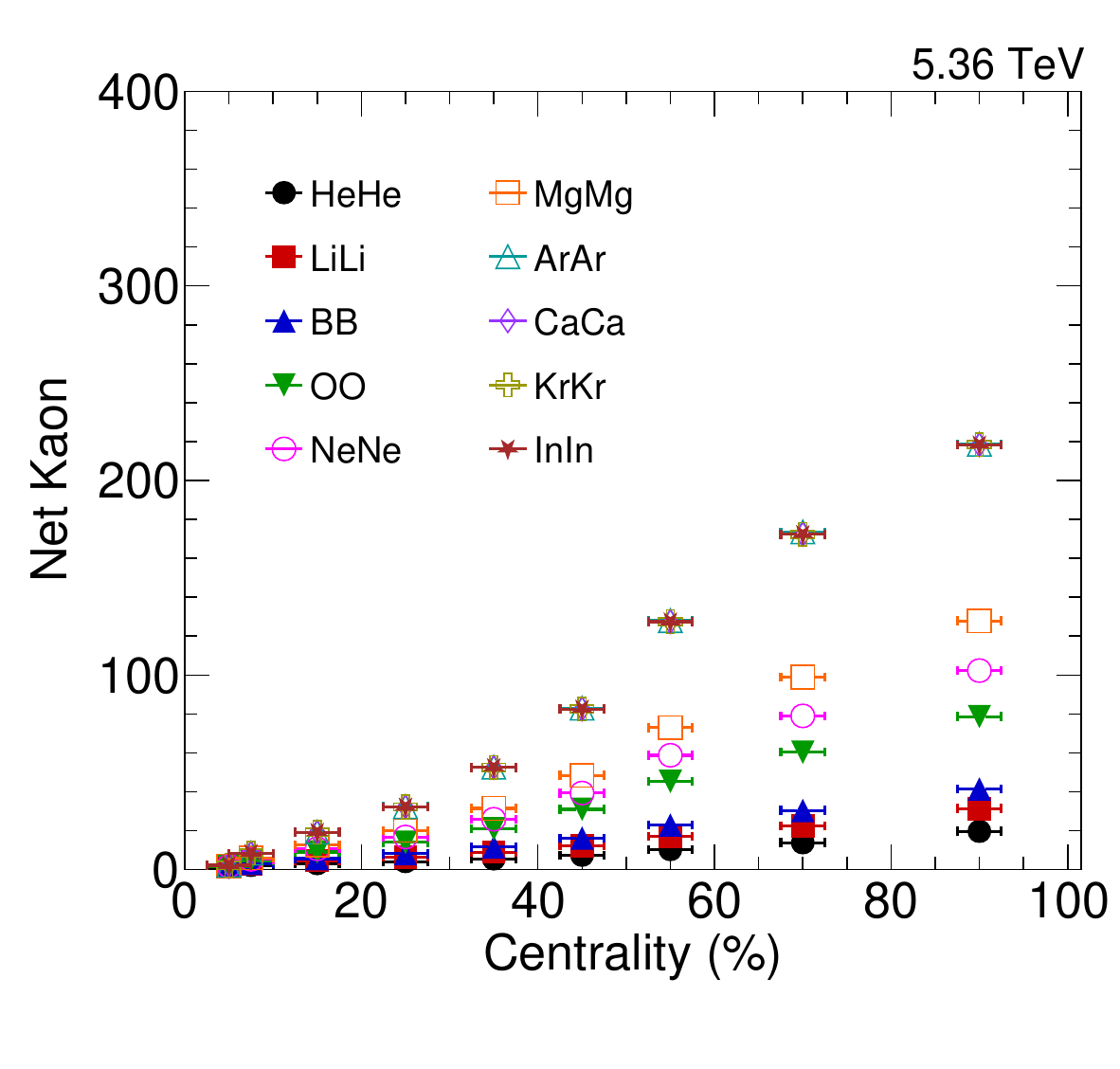}
\includegraphics[width=0.2\linewidth]{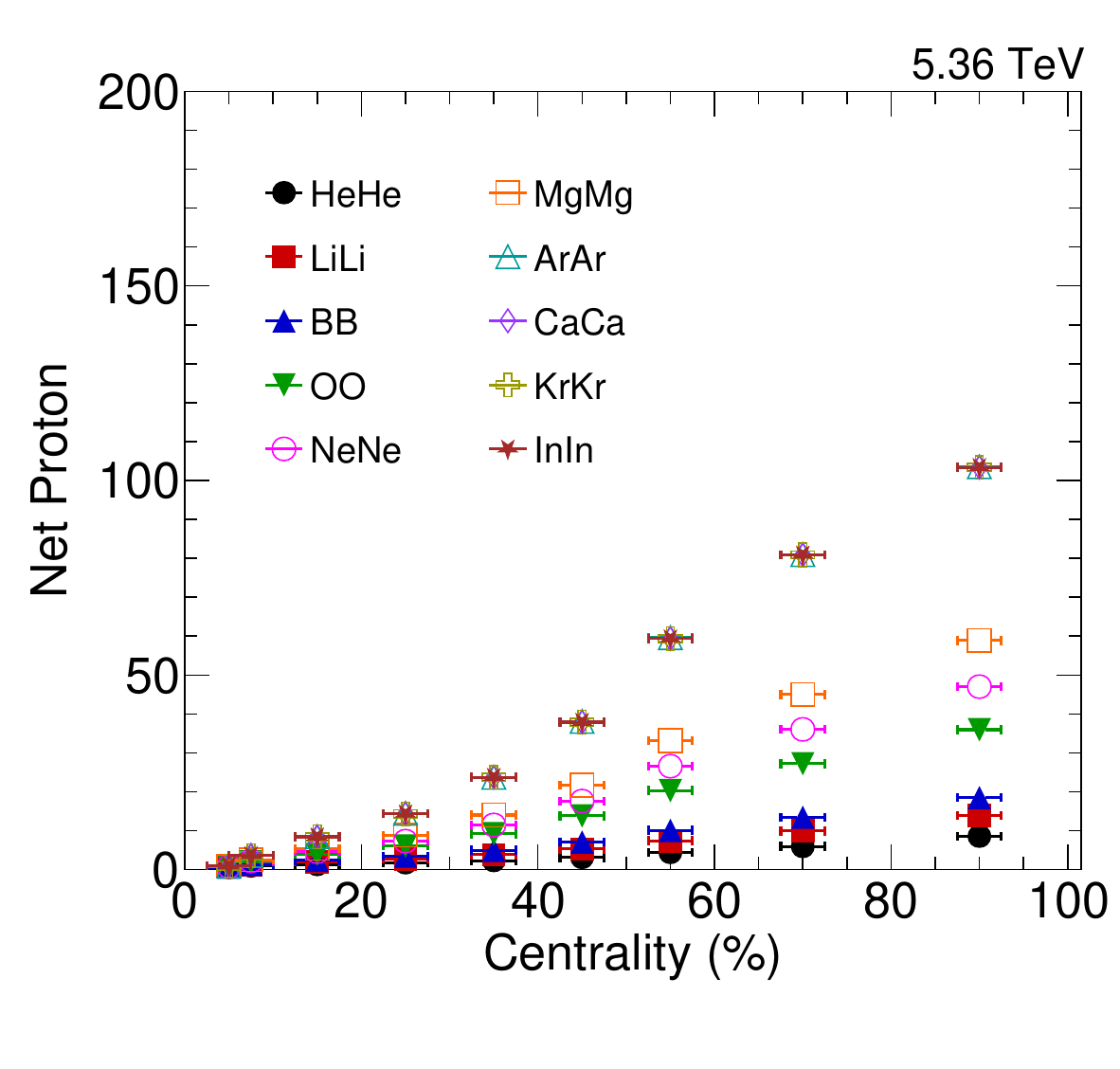}
\includegraphics[width=0.2\linewidth]{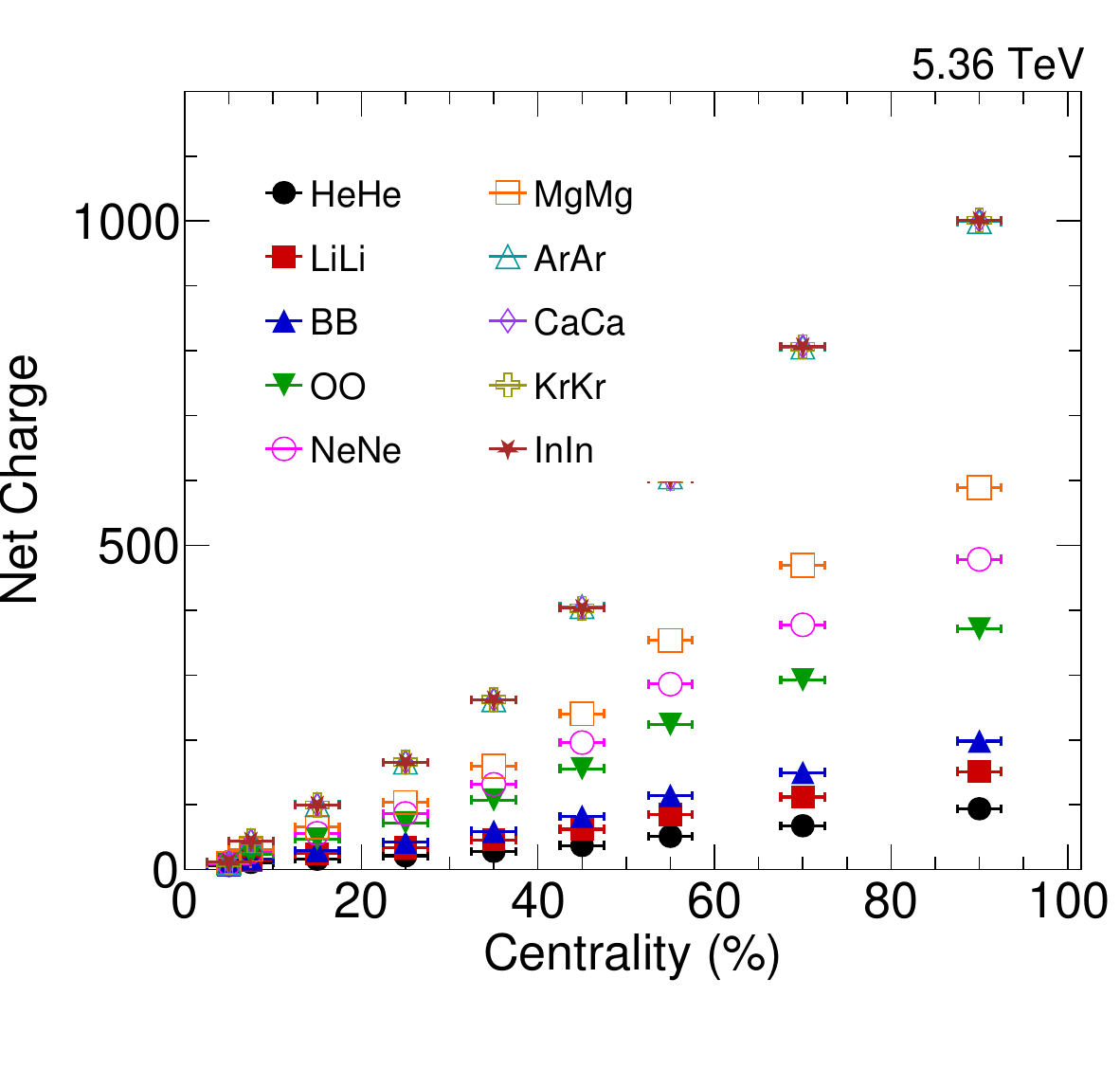}
\includegraphics[width=0.2\linewidth]{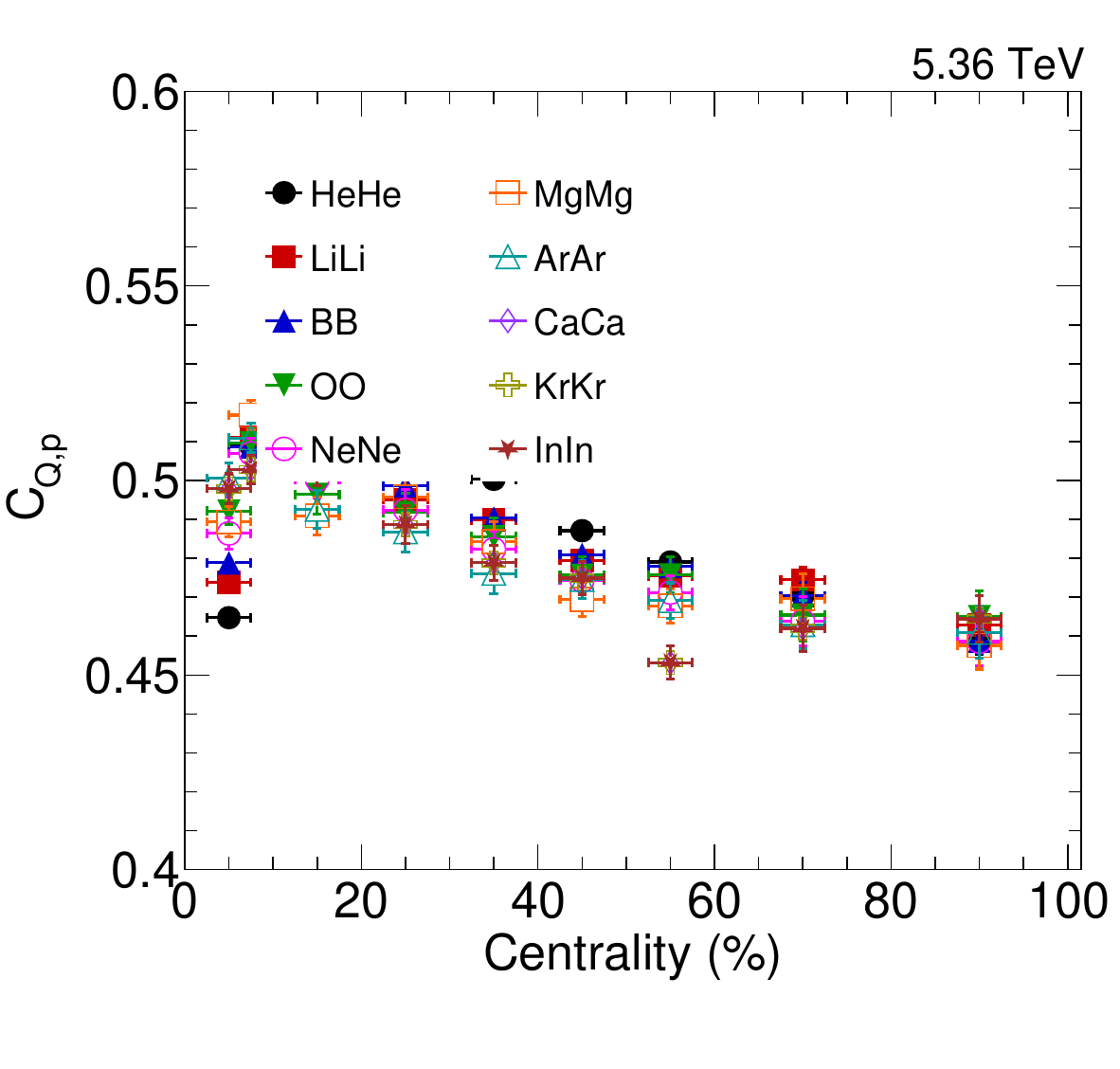}
\includegraphics[width=0.2\linewidth]{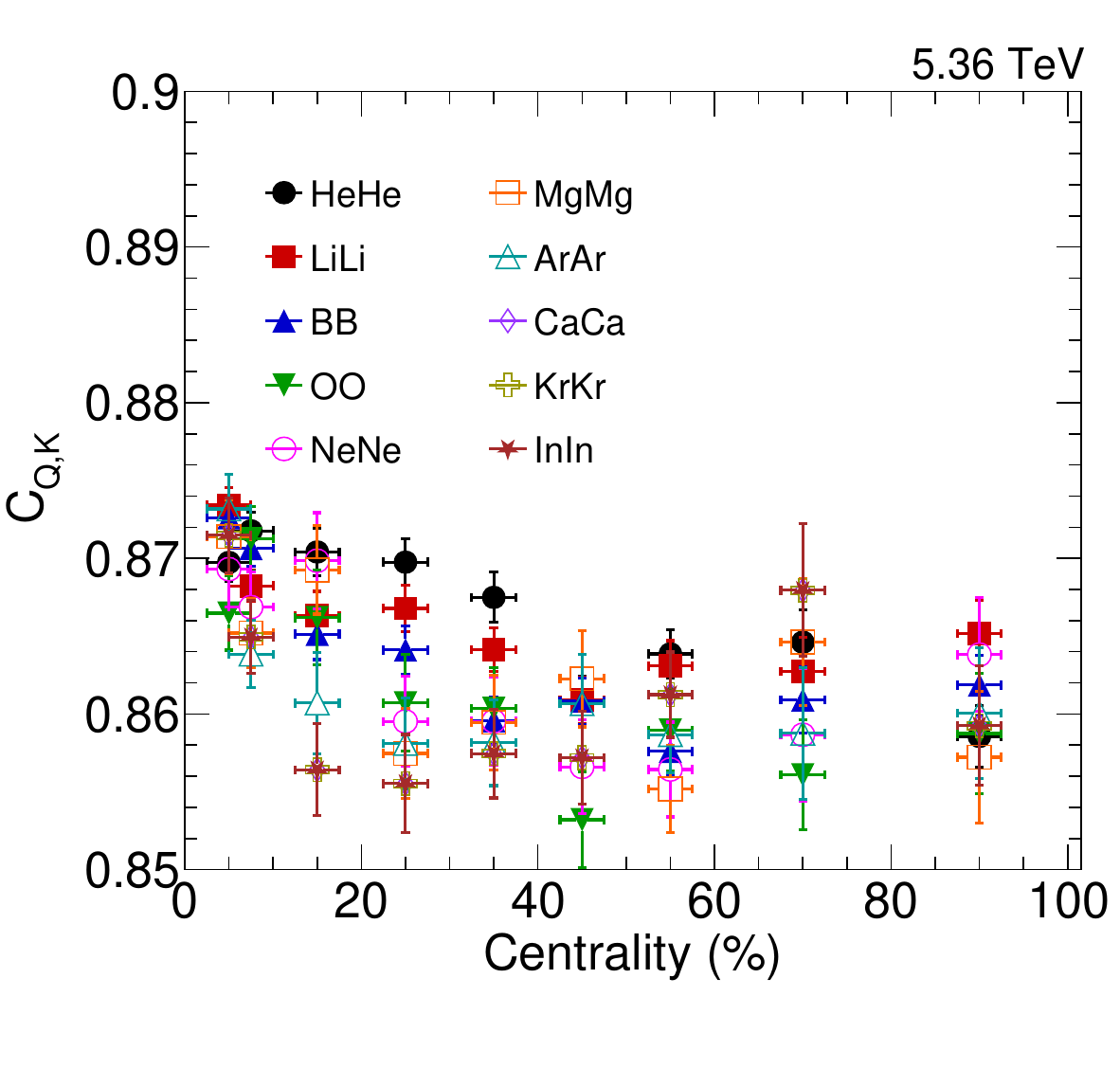}
\includegraphics[width=0.2\linewidth]{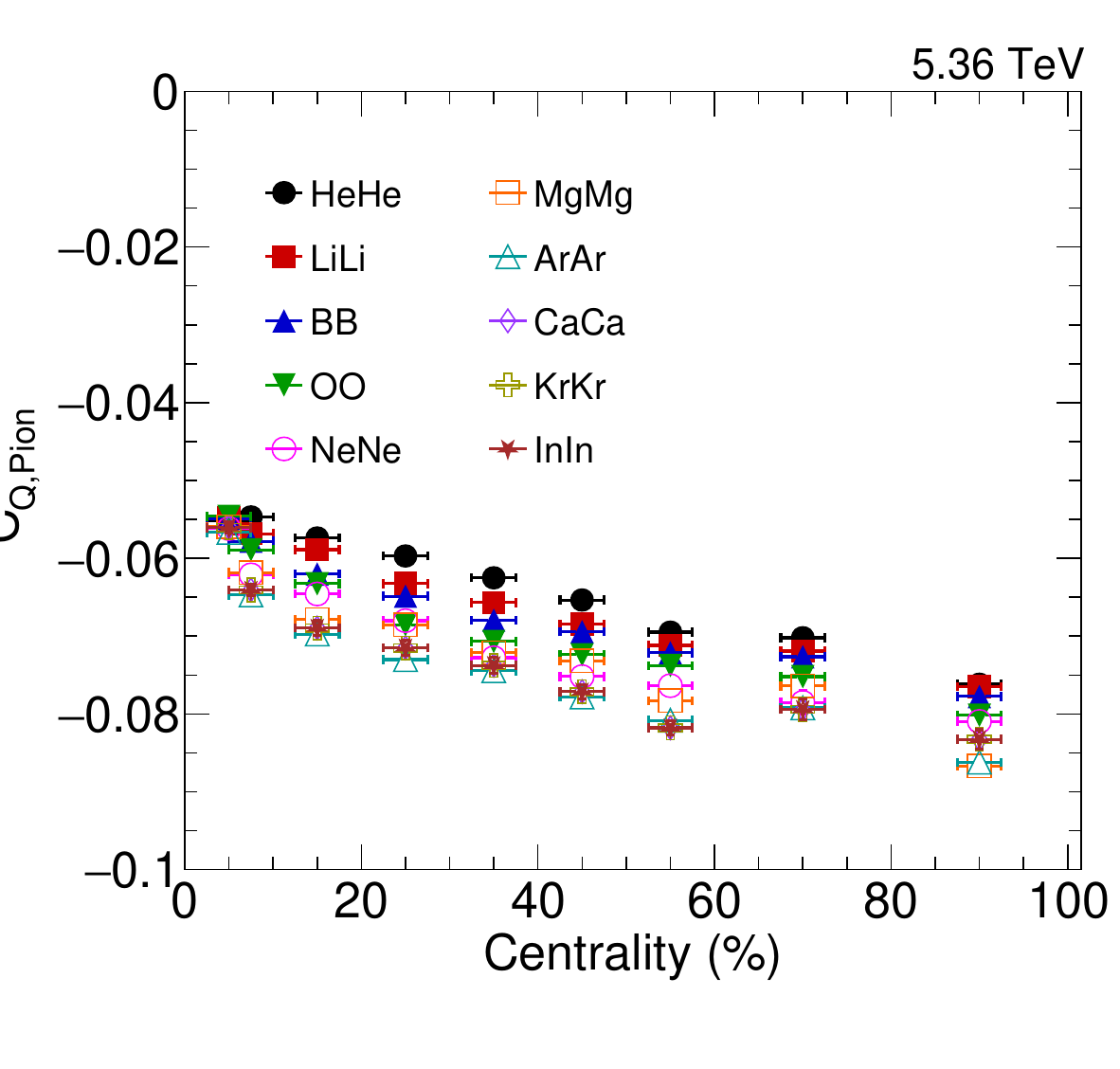}
\includegraphics[width=0.2\linewidth]{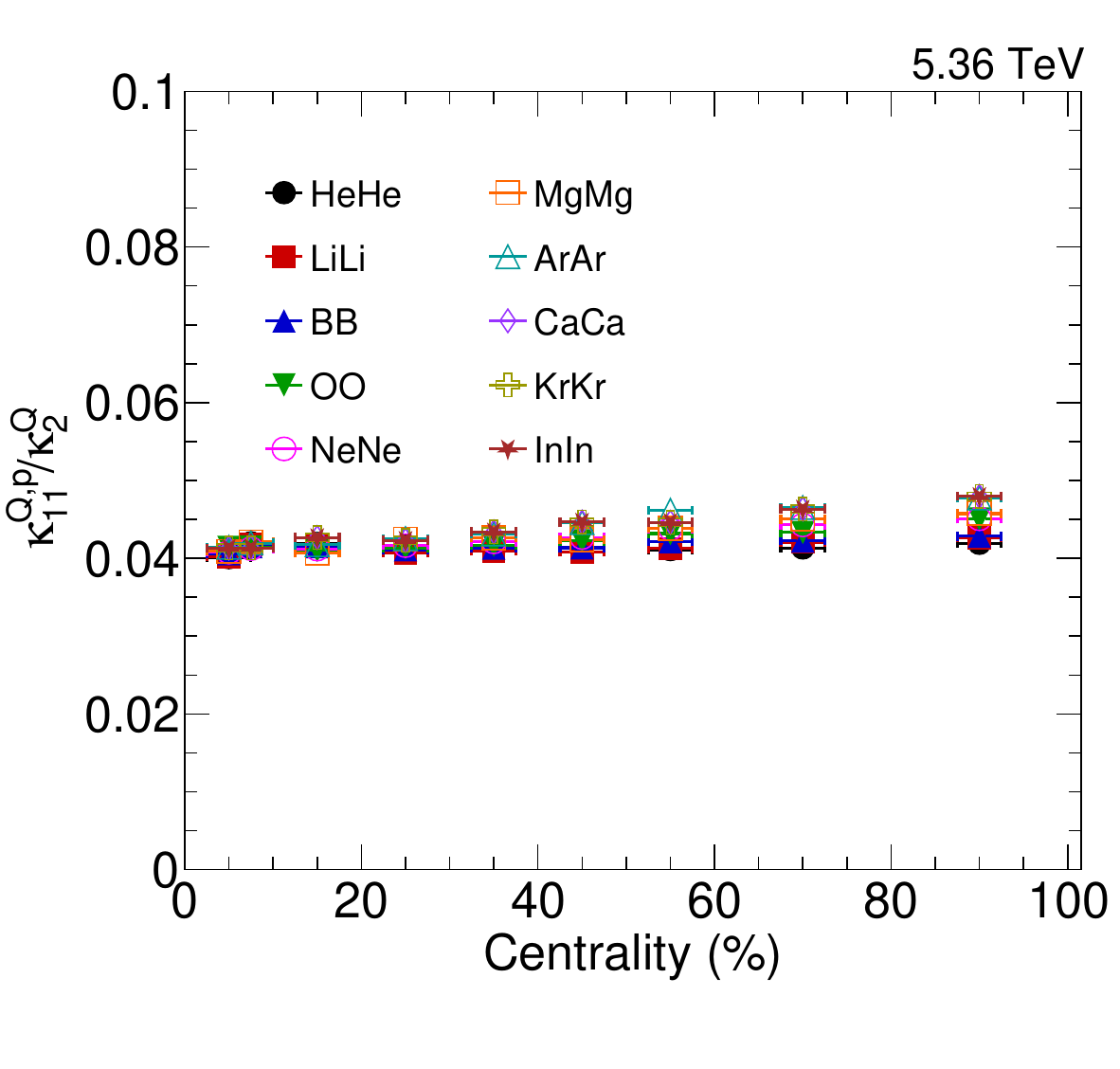}
\includegraphics[width=0.2\linewidth]{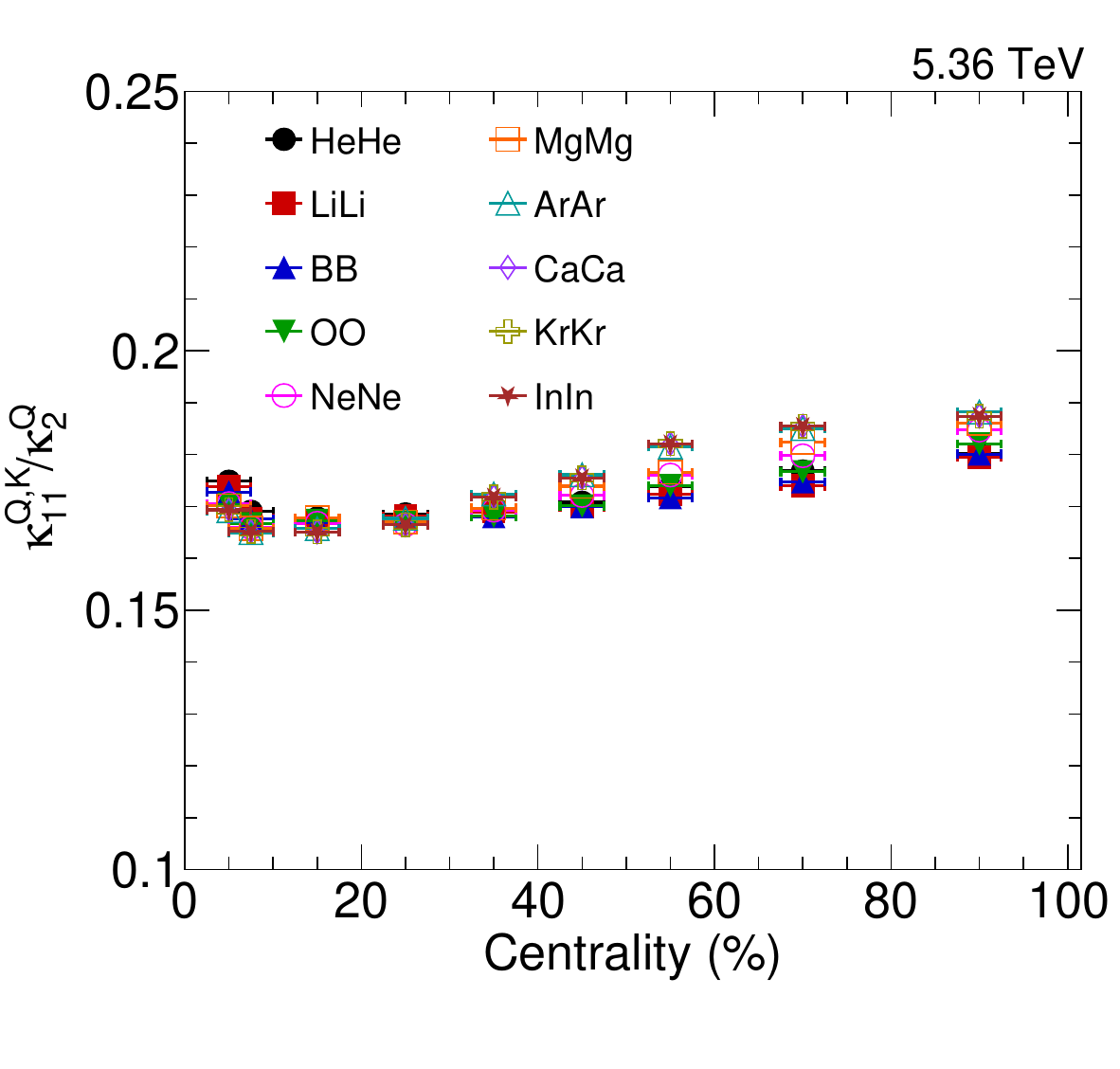}
\includegraphics[width=0.2\linewidth]{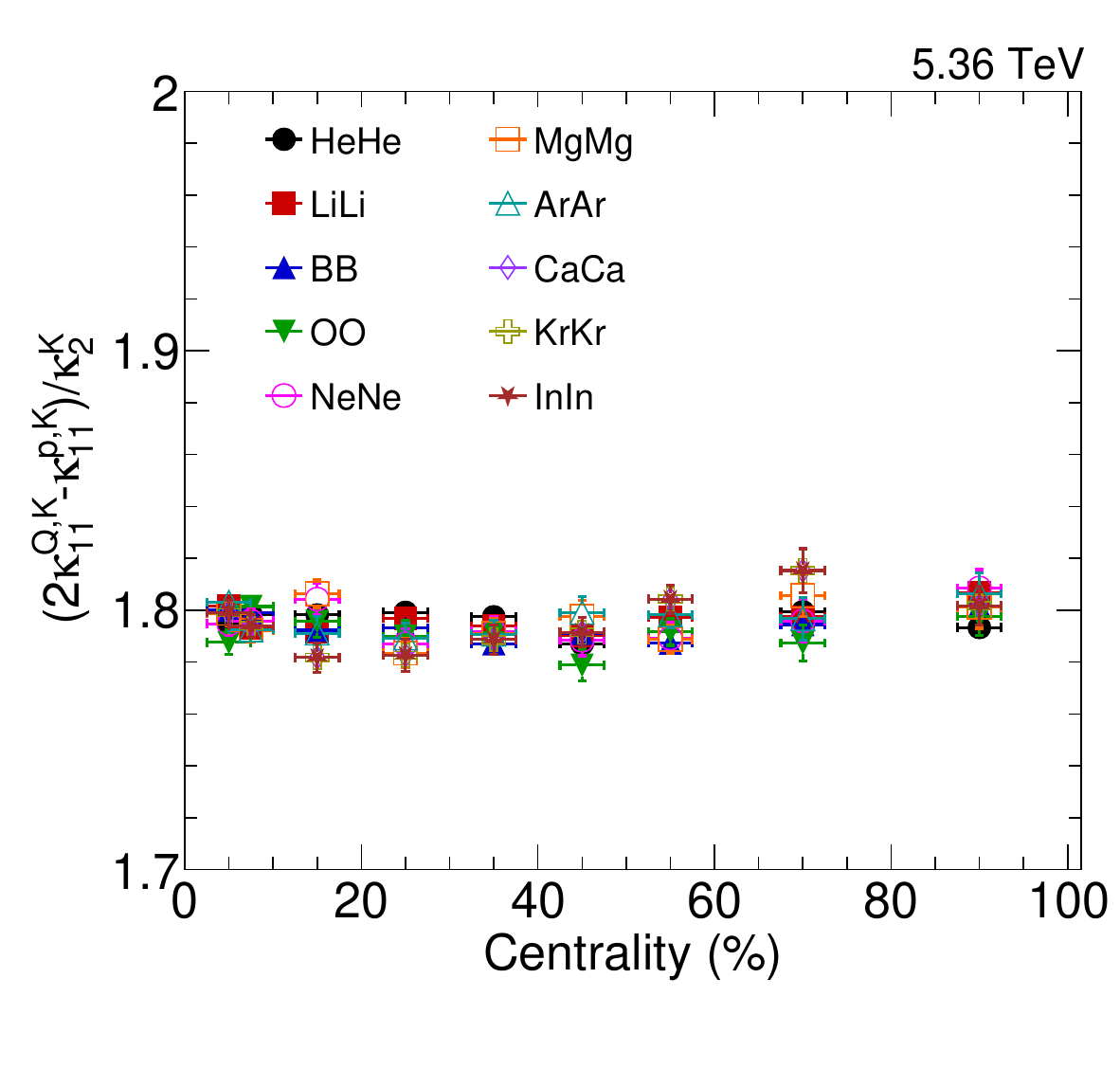}
\includegraphics[width=0.2\linewidth]{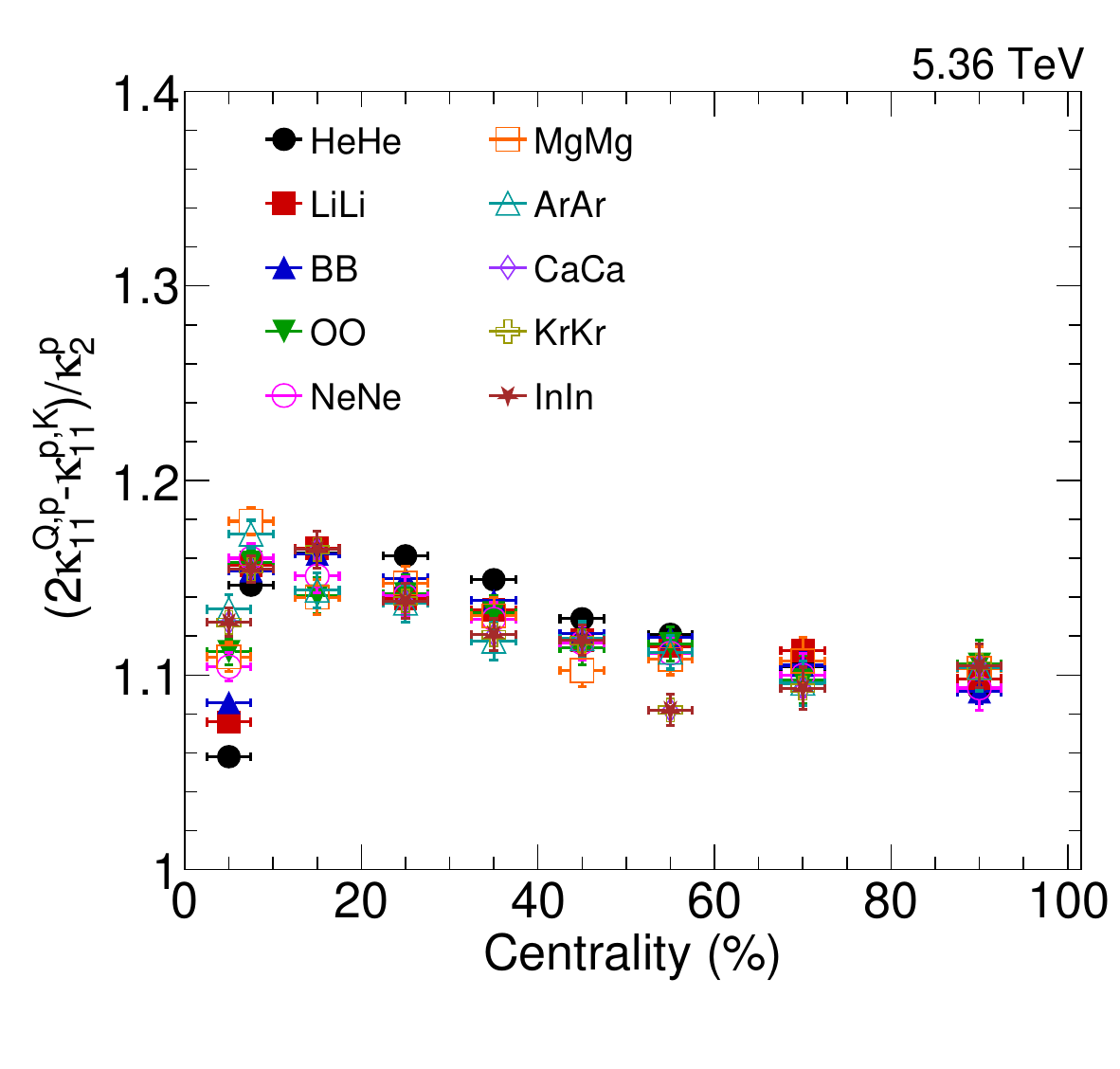}
\includegraphics[width=0.2\linewidth]{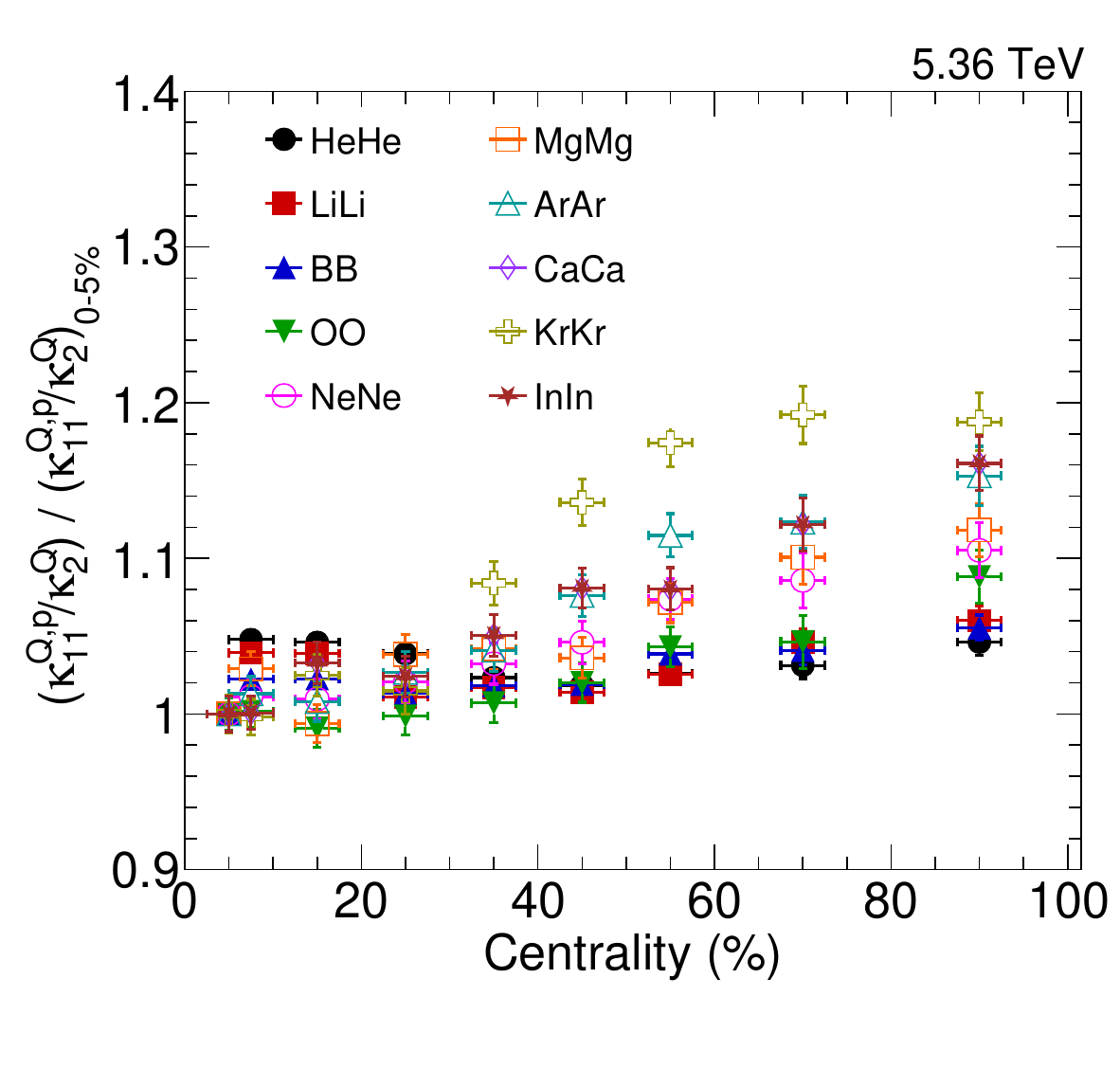}
\caption{Centrality dependence of net particle fluctuation observables from
AMPT at $\sqrt{s_{NN}}=5.36$~TeV for HeHe to XeXe.
Top: $C_2^{p}$, $C_2^{K}$, $C_2^{\pi}$ and $C_2^{Q}$.
Middle: $C_{Q,p}$, $C_{Q,K}$, $C_{p,K}$ and
$R_{Q,p}=\kappa_{11}^{Q,p}/C_2^{Q}$.
Bottom: $R_{Q,K}$, $\mathcal{O}_{K}$, $\mathcal{O}_{p}$ and
$R_{Q,p}$ scaled to the $0$--$5\%$ class.
Error bars are statistical (bootstrap).}
\label{fig:netcharge_all_systems}
\end{figure}

These three correlation observables are shown together in Fig.~\ref{fig:netcharge_all_systems}.

Additional normalized correlations with respect to the net charge variance
are calculated as
\begin{align}
    R_{Q,p}
    &=
    \frac{\kappa_{11}^{Q,p}}{C_2^{Q}},
    \label{eq:fluct_RQp}
    \\
    R_{Q,K}
    &=
    \frac{\kappa_{11}^{Q,K}}{C_2^{Q}}.
    \label{eq:fluct_RQK}
\end{align}
The two quantities are plotted as a function of centrality and provide a
normalization of the charge proton and charge kaon correlations by the
corresponding net charge fluctuation.
Such ratios are closely related to the correlation observables used in recent
ALICE measurements of net charge, net proton, and net kaon multiplicity
distributions \cite{Acharya:2025netcorrelations}.

Two further combinations of the mixed cumulants are constructed:
\begin{equation}
    {\cal O}_{K}
    =
    \frac{
    2\kappa_{11}^{Q,K}
    -
    \kappa_{11}^{p,K}}
    {C_2^{K}}.
    \label{eq:fluct_observable_K}
\end{equation}

and
\begin{equation}
    {\cal O}_{p}
    =
    \frac{
    2\kappa_{11}^{Q,p}
    -
    \kappa_{11}^{p,K}}
    {C_2^{p}}.
    \label{eq:fluct_observable_p}
\end{equation}

These combinations are evaluated for every centrality interval and constitute
the two observables shown in the corresponding figure of the analysis.
For comparison among centrality intervals, the charge proton correlation
ratio is additionally normalized to its value in the most central
$0$--$5\%$ interval,
\begin{equation}
    R_{Q,p}^{\mathrm{scaled}}
    =
    \frac{
    \kappa_{11}^{Q,p}/C_2^{Q}}
    {\left(\kappa_{11}^{Q,p}/C_2^{Q}\right)_{0-5\%}}.
    \label{eq:fluct_scaled_Qp}
\end{equation}

By construction, this quantity is unity in the $0$--$5\%$ reference interval.
The statistical uncertainty is propagated from the numerator and the
$0$--$5\%$ reference value.

The statistical uncertainties of the reported observables are obtained using bootstrap resampling of the event sample. For each centrality interval, the events are resampled with replacement and the complete set of observables is recalculated. The spread of the bootstrap distributions is then used as the statistical uncertainty. The same procedure is applied to the diagonal second cumulants and to the mixed cumulant observables $C_2^p$, $C_2^K$, $C_2^\pi$, $C_2^Q$, $C_{Q,p}$, $C_{Q,K}$, $C_{p,K}$, $R_{Q,p}$, $R_{Q,K}$, ${\cal O}_K$, ${\cal O}_p$, and the scaled charge proton ratio

The simultaneous treatment of net pions, net kaons, net protons, and net charge permits the system size and centrality dependence of the individual fluctuations to be examined together with correlations between different particle sectors. The latter are particularly relevant because correlations between conserved charge proxies can contain information beyond the diagonal second cumulants. Recent ALICE measurements have similarly investigated diagonal and off diagonal cumulants of net charge, net pion, net kaon, and net proton distributions and their centrality dependence \cite{Acharya:2025netcorrelations}. The present AMPT calculation provides a model baseline at $\sqrt{s_{NN}}=5.36$~TeV against which these fluctuation and correlation patterns can be studied across the HeHe, LiLi, BeBe, CC, OO, NeNe, MgMg, ArAr, CaCa, KrKr, InIn and XeXe  collision systems.

The centrality dependence of the second order cumulants and mixed correlation
observables is summarized in Fig.~\ref{fig:netcharge_all_systems} for all
collision systems from HeHe to XeXe.

The diagonal variances $C_2^{p}$, $C_2^{K}$, $C_2^{\pi}$ and $C_2^{Q}$
increase monotonically with nuclear mass number at a given centrality.
Net proton fluctuations are the smallest ($C_2^{p}\sim 1$--$9$), followed by
net kaons ($C_2^{K}\sim 2$--$20$). Net pion and net charge variances are
substantially larger and track each other closely, as expected when charged
pions dominate $\Delta Q$ in the selected acceptance. This hierarchy is the
baseline volume and multiplicity scaling implemented in AMPT: a larger
overlap produces a larger number of independently emitted sources and
therefore a larger variance. Within each system the same $C_2$ observables
vary with centrality in accordance with the changing number of
participants.

The normalized charge proton and charge kaon correlators are much flatter.
$C_{Q,p}=\kappa_{11}^{Q,p}/C_2^{p}$ lies in a narrow band
$\approx 0.45$--$0.52$ and decreases mildly from central to peripheral
events. $C_{Q,K}=\kappa_{11}^{Q,K}/C_2^{K}$ is larger,
$\approx 0.86$--$0.87$, and is essentially independent of system size,
consistent with the fact that every charged kaon contributes directly to
$\Delta Q$. The proton kaon correlator $C_{p,K}$ is negative in every
system and centrality class ($\approx -0.055$ to $-0.078$). The
anti-correlation becomes stronger toward more peripheral events and in the
heavier systems, indicating a conservation- and production-driven
correlation between the baryon and strangeness sectors rather than a
critical enhancement.

The ratios to the net charge variance confirm the same pattern.
$R_{Q,p}=\kappa_{11}^{Q,p}/C_2^{Q}$ is only
$\approx 0.040$--$0.042$, so net protons account for a few percent of the
charge variance. $R_{Q,K}$ is larger, $\approx 0.17$--$0.18$. Both ratios
show only a weak centrality and system size dependence.

The combined observables are even more stable:
$\mathcal{O}_{K}=(2\kappa_{11}^{Q,K}-\kappa_{11}^{p,K})/C_2^{K}$
is consistent with a constant $\approx 1.79$ for all systems and
centralities. $\mathcal{O}_{p}$ varies more,
$\approx 1.06$--$1.17$, and is smallest in the lightest systems at the
most central points. The charge proton ratio scaled to the $0$--$5\%$
class,
$R_{Q,p}^{\mathrm{scaled}}$, remains within a few percent of unity
across the measured centrality range, with no significant ordered
system size trend beyond the statistical uncertainties.

Taken together, AMPT at $\sqrt{s_{NN}}=5.36$~TeV produces a smooth
evolution from HeHe to XeXe in which the diagonal variances follow the
system volume, while the normalized mixed correlators stay close to
system independent constants. Because the generator contains no explicit
critical point dynamics, these trends provide a transport baseline for the
corresponding ALICE correlation measurements
\cite{Acharya:2025netcorrelations}.

\section{Mean Transverse Momentum and Multiplicity Correlations}
\label{sec:soundspeed}
The correlation between the mean transverse momentum $\langle p_{\rm T}\rangle$ and the
charged particle multiplicity $N_{\rm ch}$ is sensitive to the equation of state (EoS)
of hot QCD matter~\cite{Campanini:2011bj, Gardim:2019xjs, Gardim:2019brr, Gavassino:2025bts}. 
In PbPb collisions at the LHC, the $\langle p_{\rm T}\rangle$--$N_{\rm ch}$ correlation exhibits a non monotonic shape,
with a local minimum followed by a steep rise toward ultra central collisions
(UCC). This rise originates from the saturation of the nuclear overlap volume
at vanishing impact parameter $b \to 0$: in that regime, event by event
fluctuations increase the entropy density at approximately fixed volume, raising
the temperature and consequently $\langle p_{\rm T}\rangle$. The slope of this rise was proposed to be proportional to the speed of sound squared $c_s^2 = d\ln\langle p_{\rm T}\rangle / d\ln N_{\rm ch}$ in an effective system with thermodynamic properties close to typical values in the QGP phase~\cite{Gardim:2019brr}.

Experimentally, non monotonic structures in the $\langle p_{\rm T}\rangle$--$N_{\rm ch}$
correlation have been observed by the ATLAS~\cite{ATLAS:2024yzu},
CMS~\cite{CMS:2024sgo}, and ALICE~\cite{ALICE:2025pT} Collaborations in
Pb+Pb and Xe+Xe collisions. In this work, we study this correlation in
twelve collision systems simulated with AMPT at $\sqrt{s_{\rm NN}} = 5.36$~TeV,
ranging from He+He to Xe+Xe.

\begin{figure}[htbp]
\centering
\includegraphics[width=0.24\linewidth]{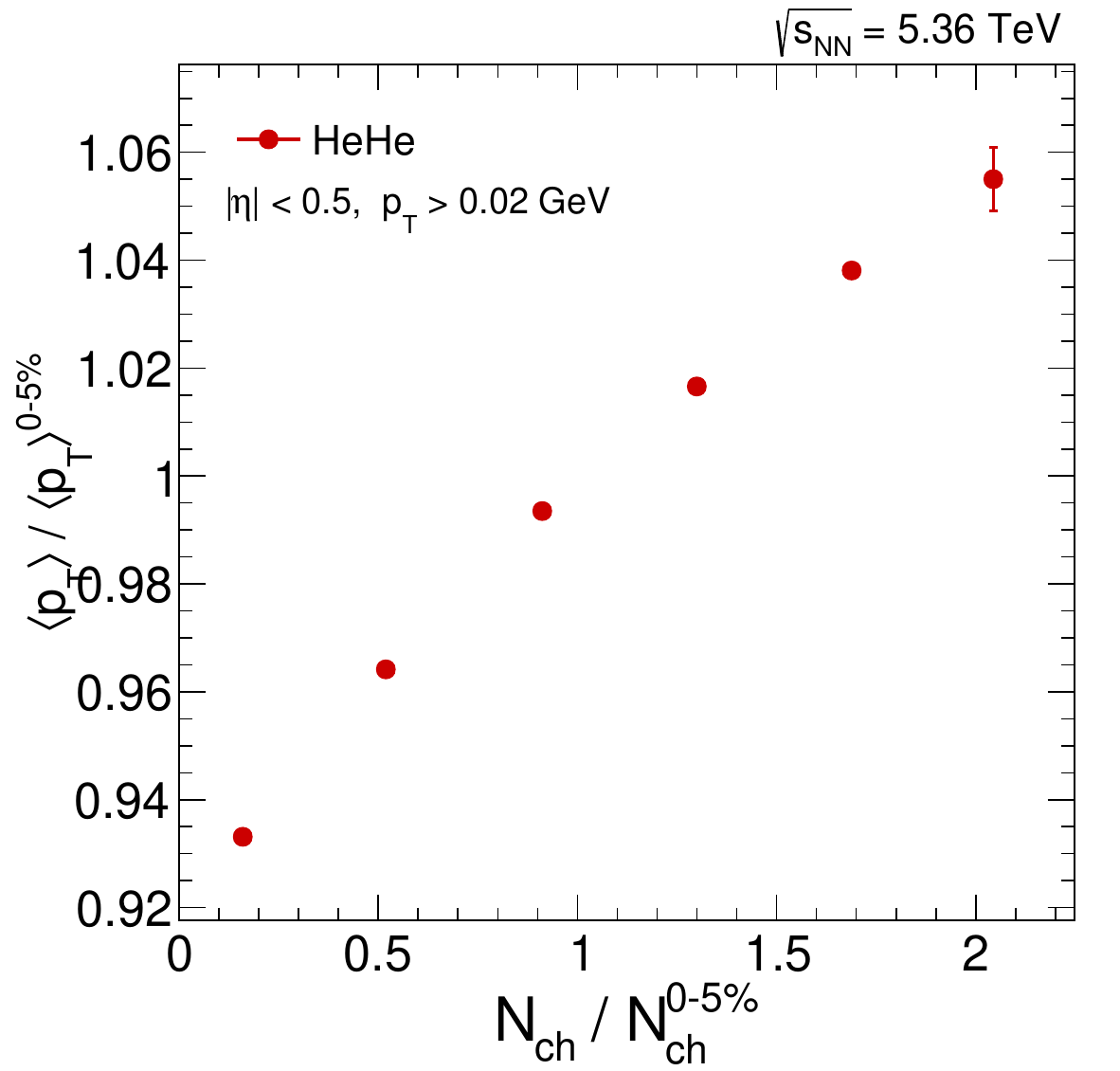}
\includegraphics[width=0.24\linewidth]{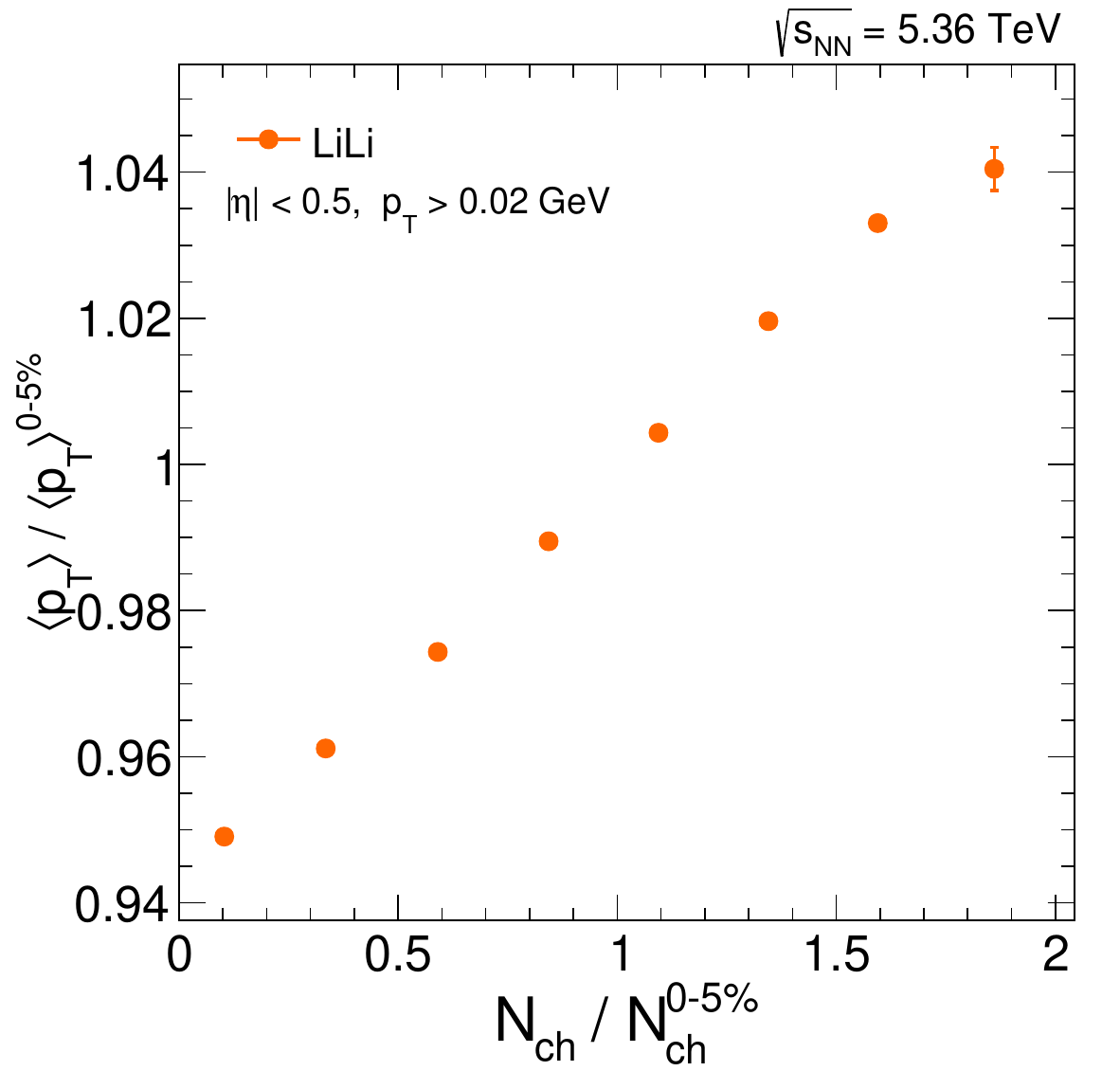}
\includegraphics[width=0.24\linewidth]{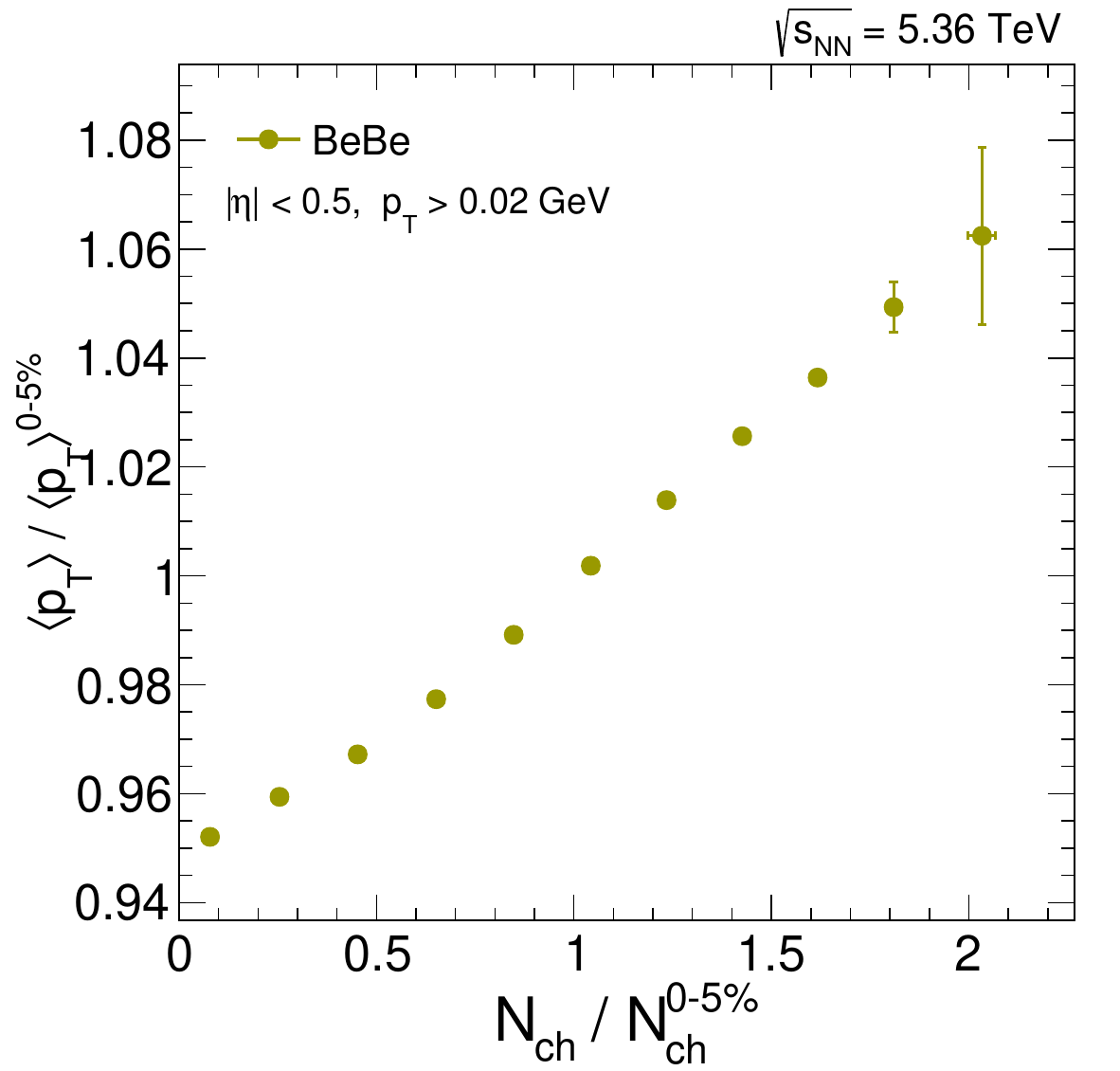}
\includegraphics[width=0.24\linewidth]{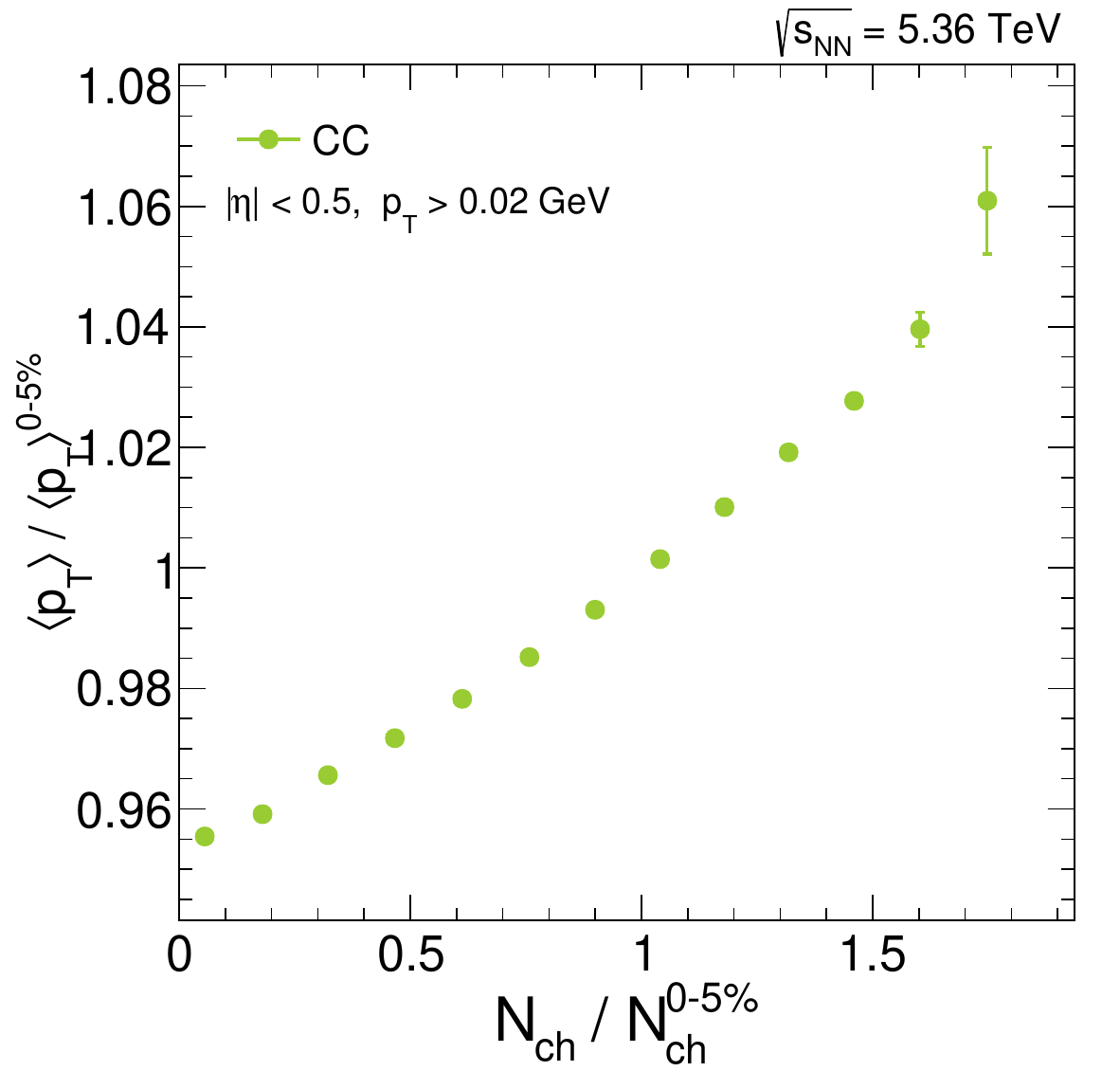}
\includegraphics[width=0.24\linewidth]{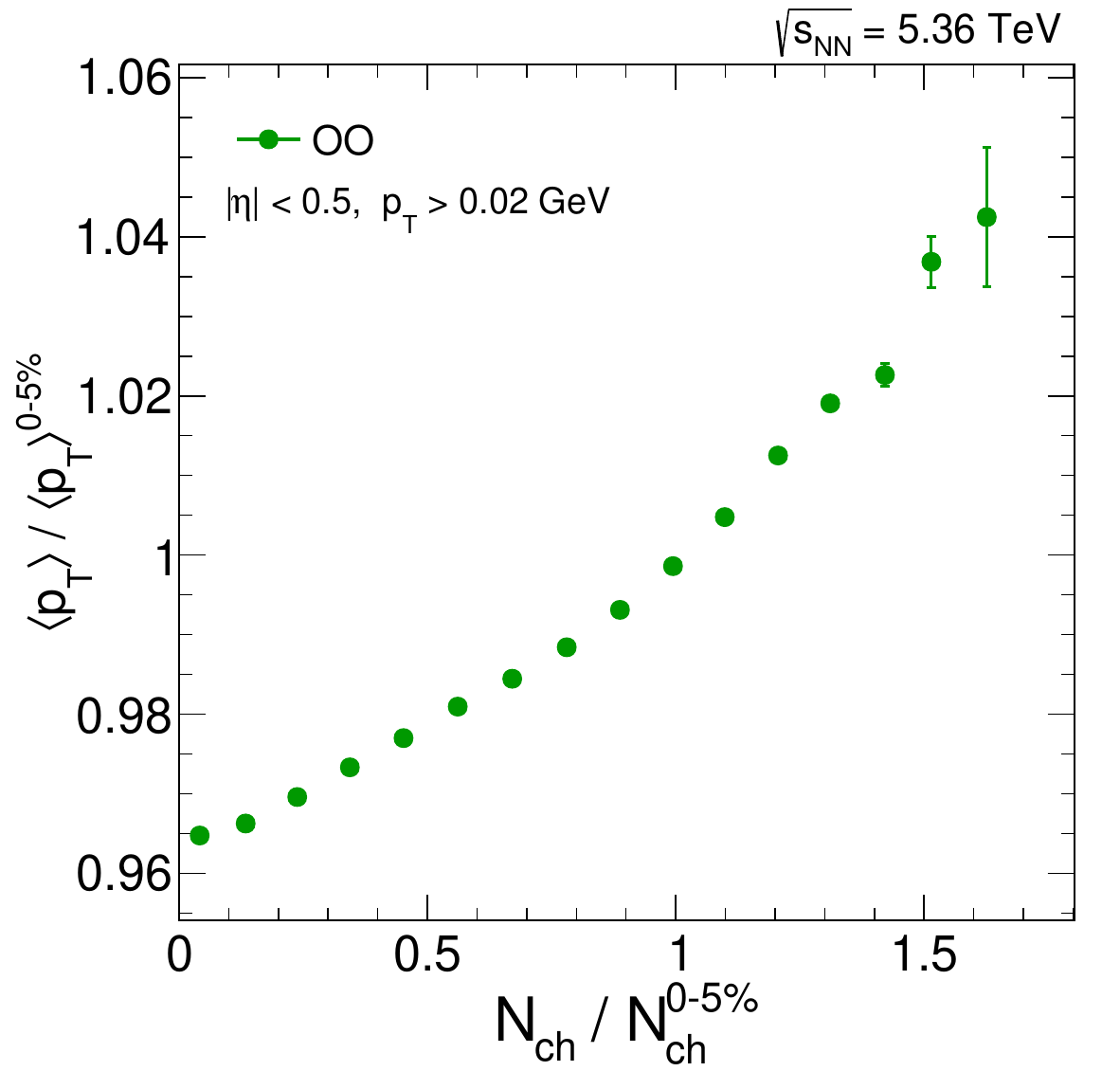}
\includegraphics[width=0.24\linewidth]{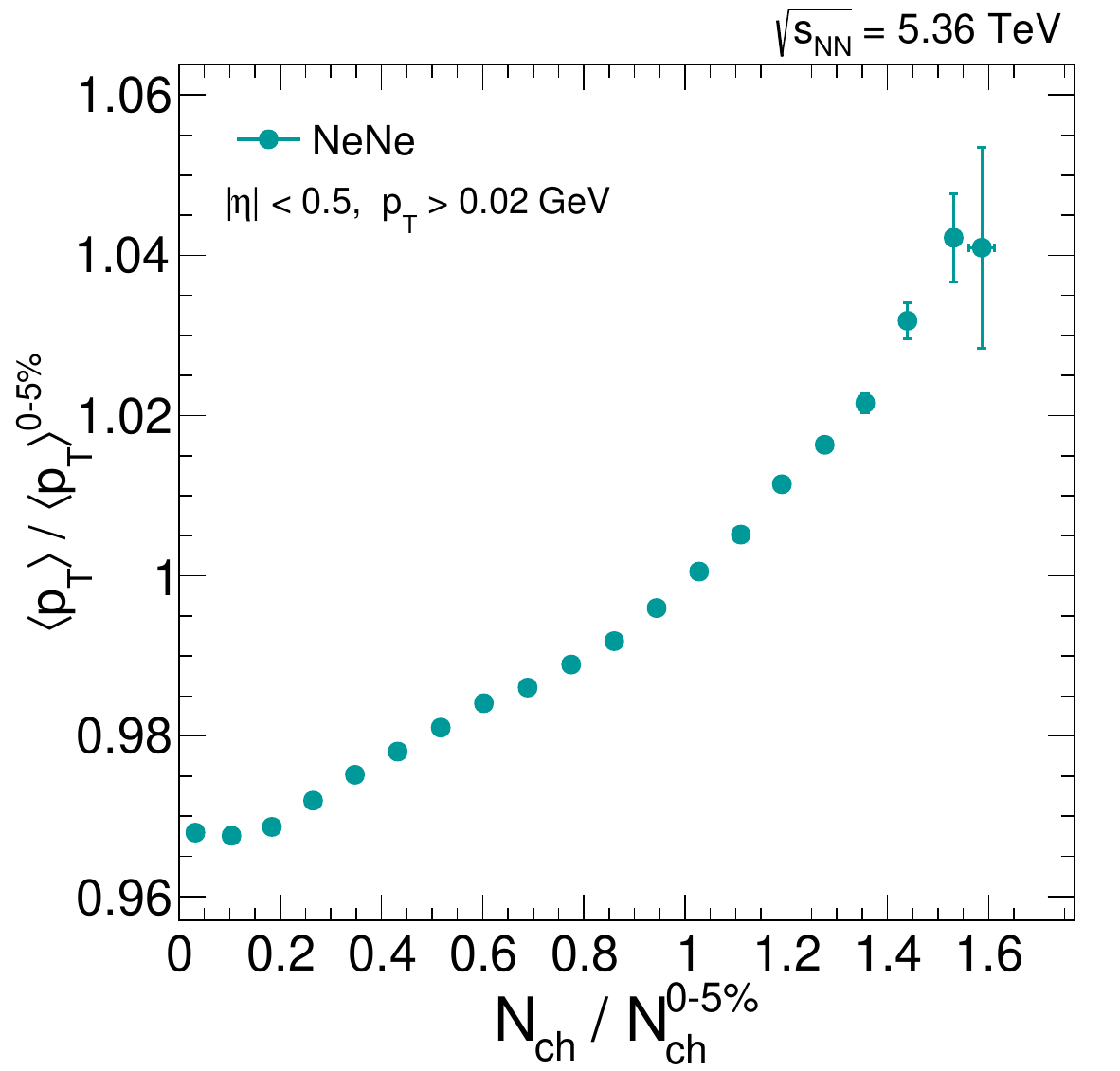}
\includegraphics[width=0.24\linewidth]{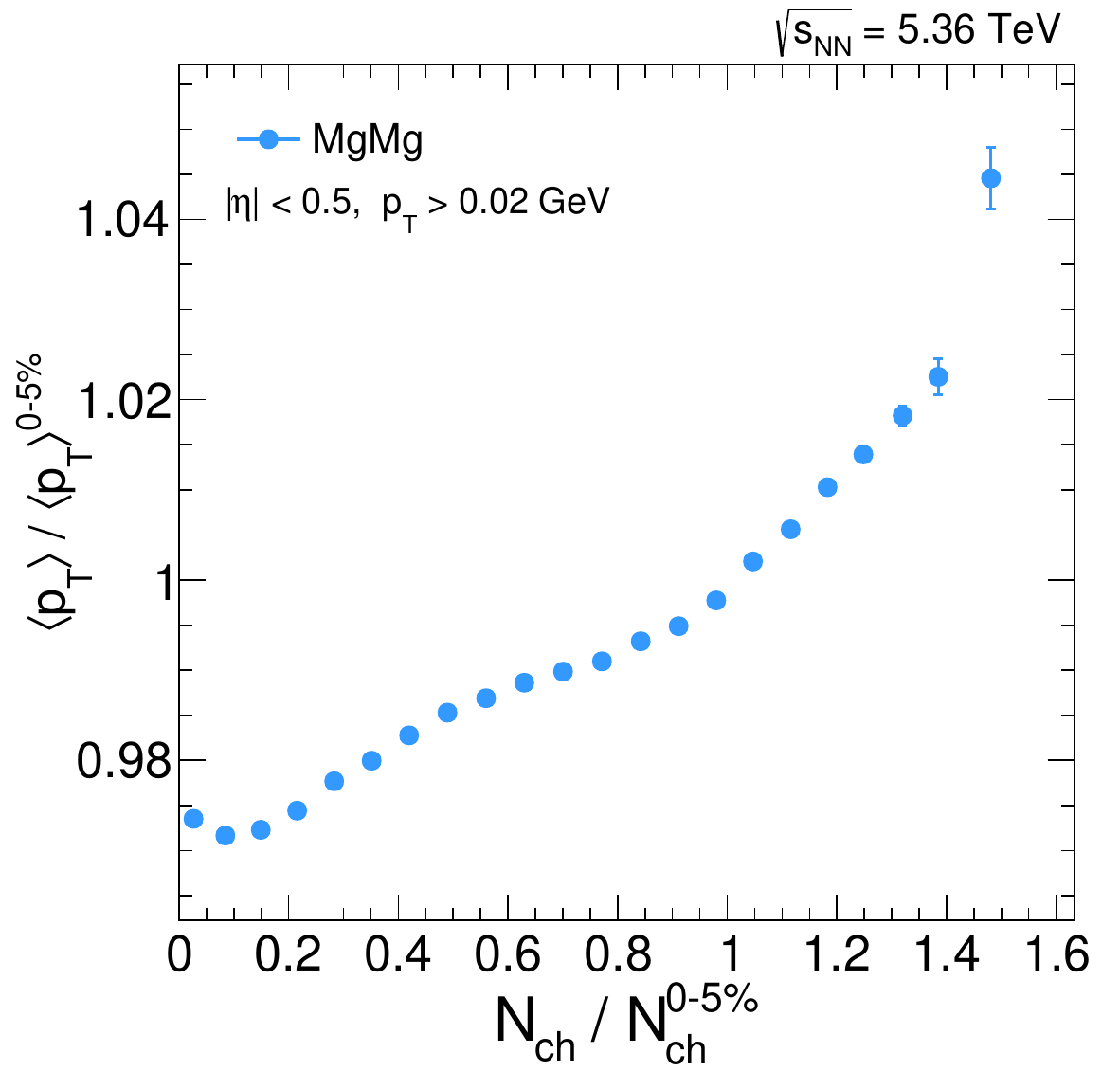}
\includegraphics[width=0.24\linewidth]{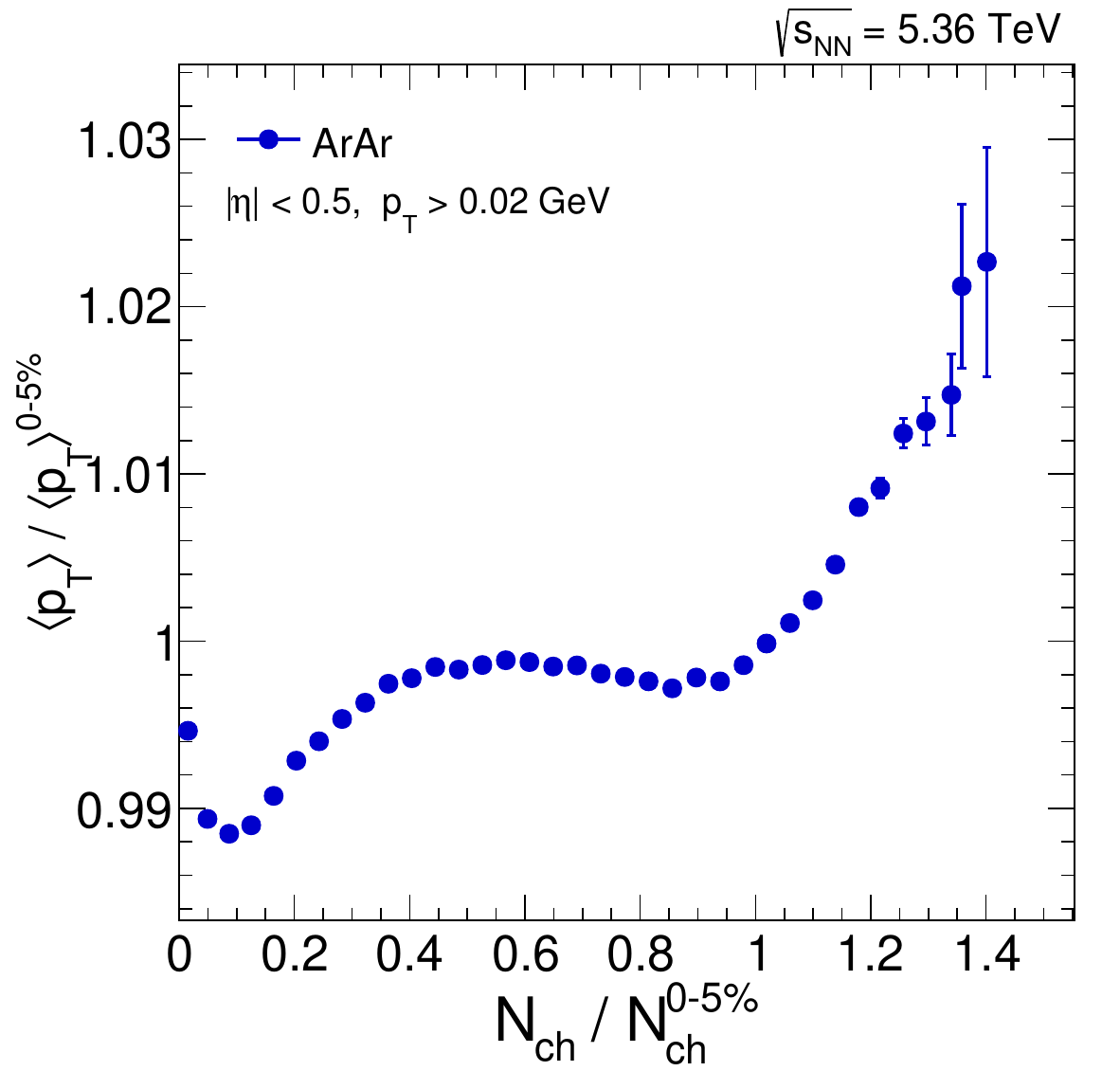}
\includegraphics[width=0.24\linewidth]{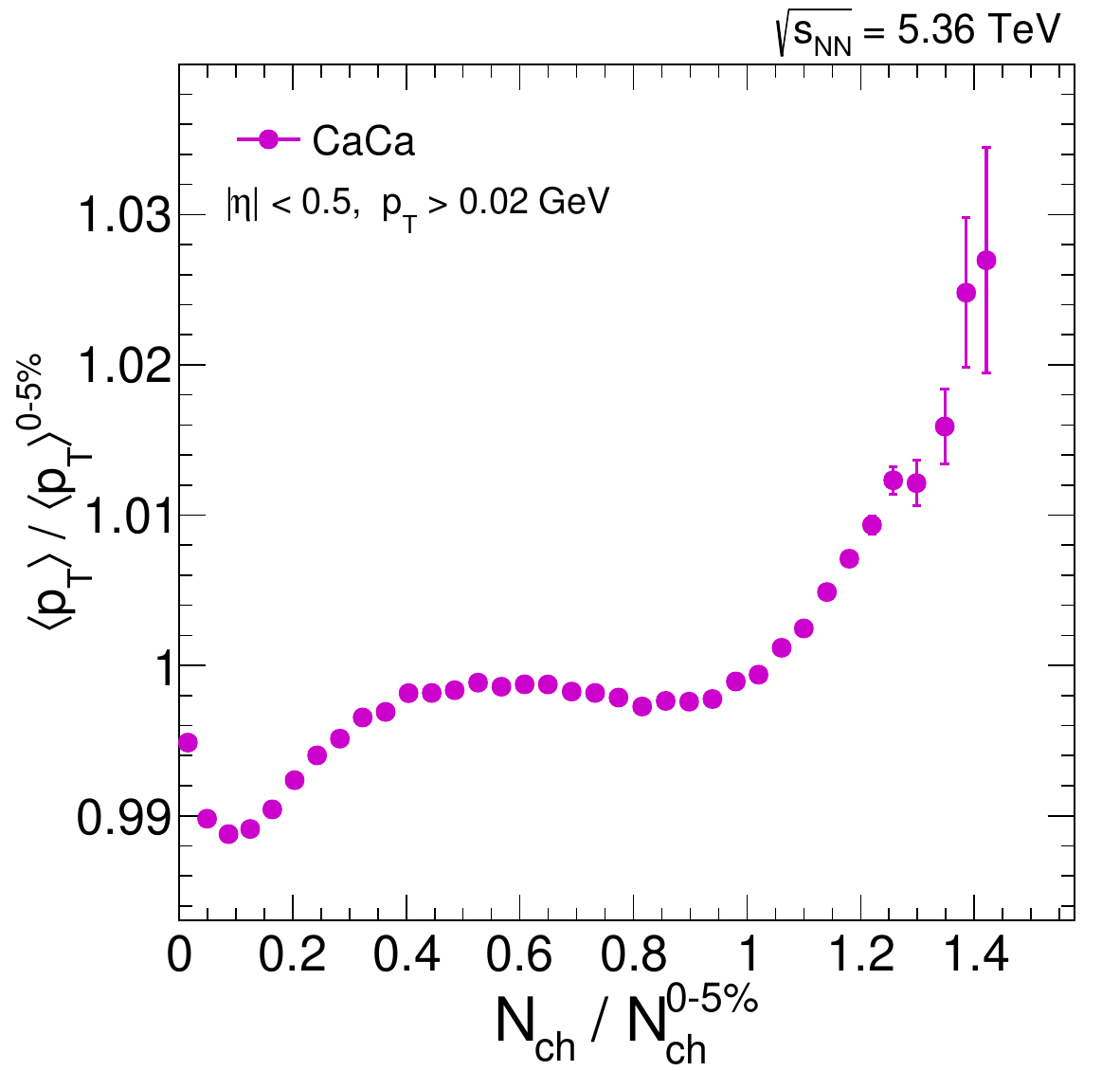}
\includegraphics[width=0.24\linewidth]{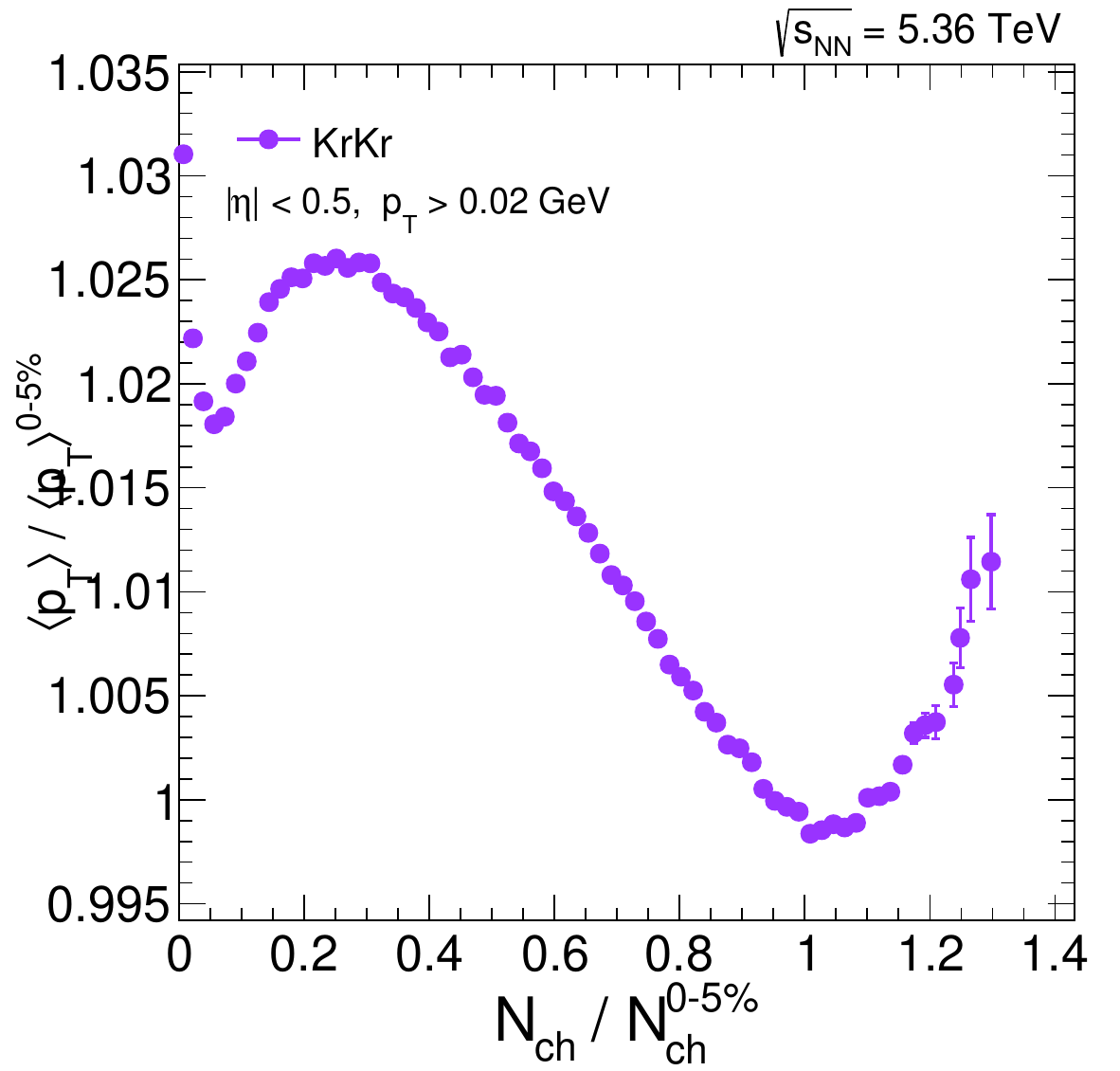}
\includegraphics[width=0.24\linewidth]{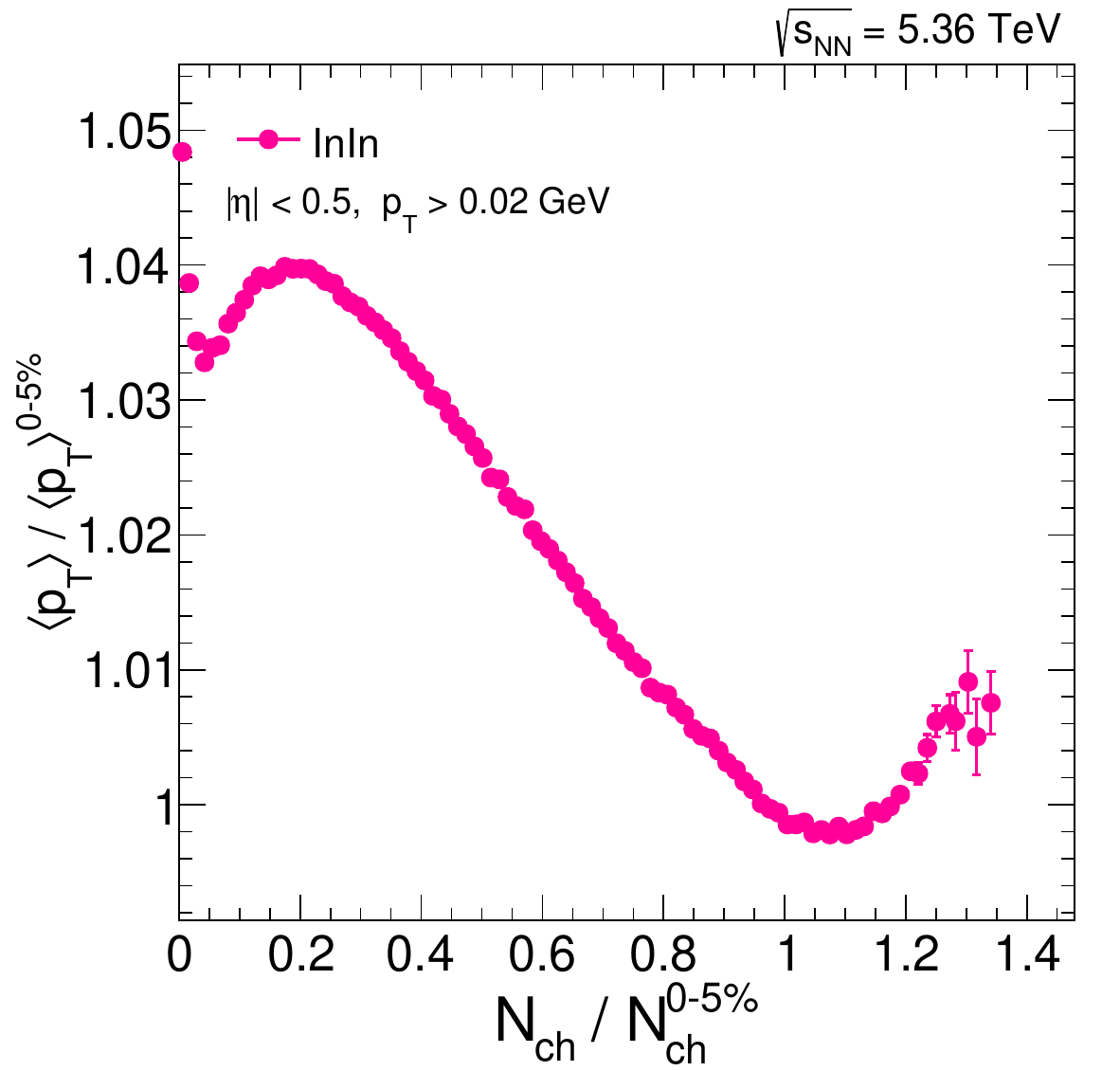}
\includegraphics[width=0.24\linewidth]{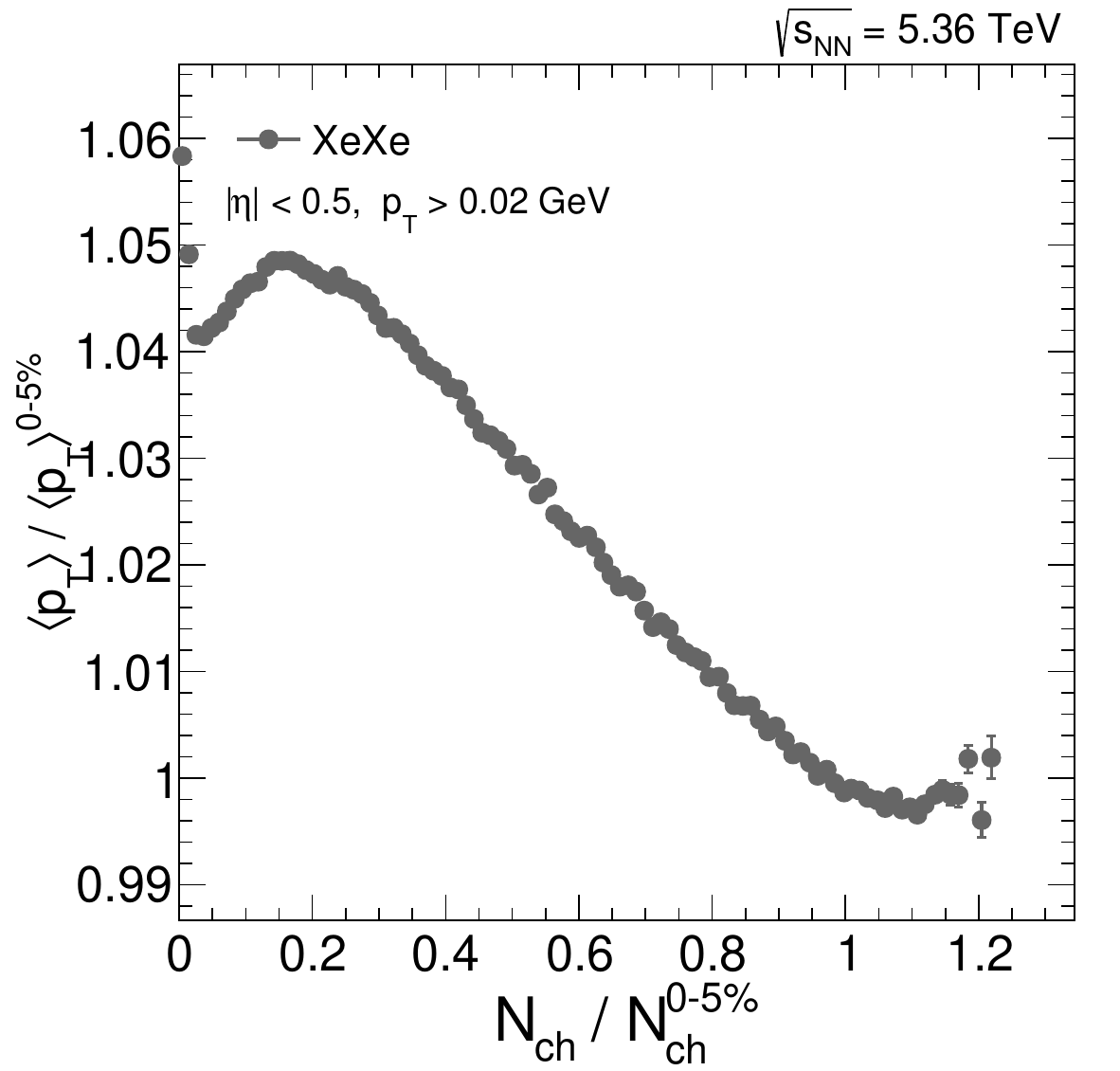}
\caption{Normalized mean transverse momentum
$\langle p_{\mathrm{T}}\rangle/\langle p_{\mathrm{T}}\rangle_{0\text{--}5\%}$ as a function of the normalized charged-particle multiplicity $N_{\mathrm{ch}}/N_{\mathrm{ch}}^{0\text{--}5\%}$ for twelve collision systems from HeHe to XeXe, simulated with AMPT at $\sqrt{s_{NN}}=5.36$~TeV. The last panel shows all systems overlaid. Particles are selected in $|\eta|<0.5$ with $p_{\mathrm{T}}>0.02$~GeV/$c$; multiplicity is estimated in $3<|\eta|<5$.}
\label{fig:ptmeanvsmultiplicity}
\end{figure}

Following the procedure adopted by CMS~\cite{CMS:2024sgo}, we compute $\langle p_T \rangle$ and $N_{\mathrm{ch}}$ at midrapidity ($|\eta| < 0.5$) in bins of the charged particle multiplicity used as the centrality estimator described in Sec.~\ref{sec:centrality}. The denominator ($\langle p_T \rangle^{0-5\%}$, $N_{\mathrm{ch}}^{0-5\%}$) corresponds to the fixed reference class (0--5\%). We compare $\langle p_T \rangle^{\mathrm{norm}} = \langle p_T \rangle/\langle p_T \rangle^{0-5\%}$ as a function of $N_{\mathrm{ch}}^{\mathrm{norm}} = N_{\mathrm{ch}}/N_{\mathrm{ch}}^{0-5\%}$ qualitatively across the twelve systems. Fig.~\ref{fig:ptmeanvsmultiplicity} shows $\langle p_{\mathrm{T}}\rangle/\langle p_{\mathrm{T}}\rangle^{0\text{--}5\%}$ as a function of $N_{\mathrm{ch}}/N_{\mathrm{ch}}^{0\text{--}5\%}$ for the twelve collision systems simulated with AMPT at $\sqrt{s_{NN}}=5.36$~TeV.

The lightest systems (HeHe, LiLi, BeBe, CC) exhibit a smooth, monotonic rise across the full multiplicity range, with no signs of intermediate flattening or a local minimum. As the system size increases, starting from OO and NeNe, a slight change in curvature begins to appear in the semi central region, becoming progressively more pronounced in MgMg. In ArAr and CaCa, a clear local minimum emerges before the steep ultra central rise, qualitatively consistent with the pattern reported by the ATLAS Collaboration~\cite{ATLAS:2024yzu} in PbPb and XeXe collisions over the same centrality range. The CMS Collaboration~\cite{CMS:2024sgo} reports a local minimum prior to the ultra central rise in PbPb, reproduced by the TRAJECTUM model~\cite{Nijs:2023vbd} but absent in the calculation of Gardim et al.~\cite{Gardim:2019brr}, which instead predicts only a plateau. In ArAr and CaCa we observe the same minimum, a behavior closer to that of CMS and TRAJECTUM than to the prediction of Gardim et al.

For the larger systems (KrKr, InIn and XeXe), the structure becomes even more pronounced: the distribution exhibits a local maximum at low multiplicity, followed by a long descent to a well defined minimum in the mid central region, and a subsequent rise in the ultra central regime. This non monotonic behavior, which intensifies with system size, suggests that the structure observed in heavy ion collisions does not appear abruptly, but rather emerges gradually as the colliding system grows.

\section{Sphericity }
\label{sec:sphericity}
\begin{figure}[htbp]
\centering
\includegraphics[width=0.24\linewidth]{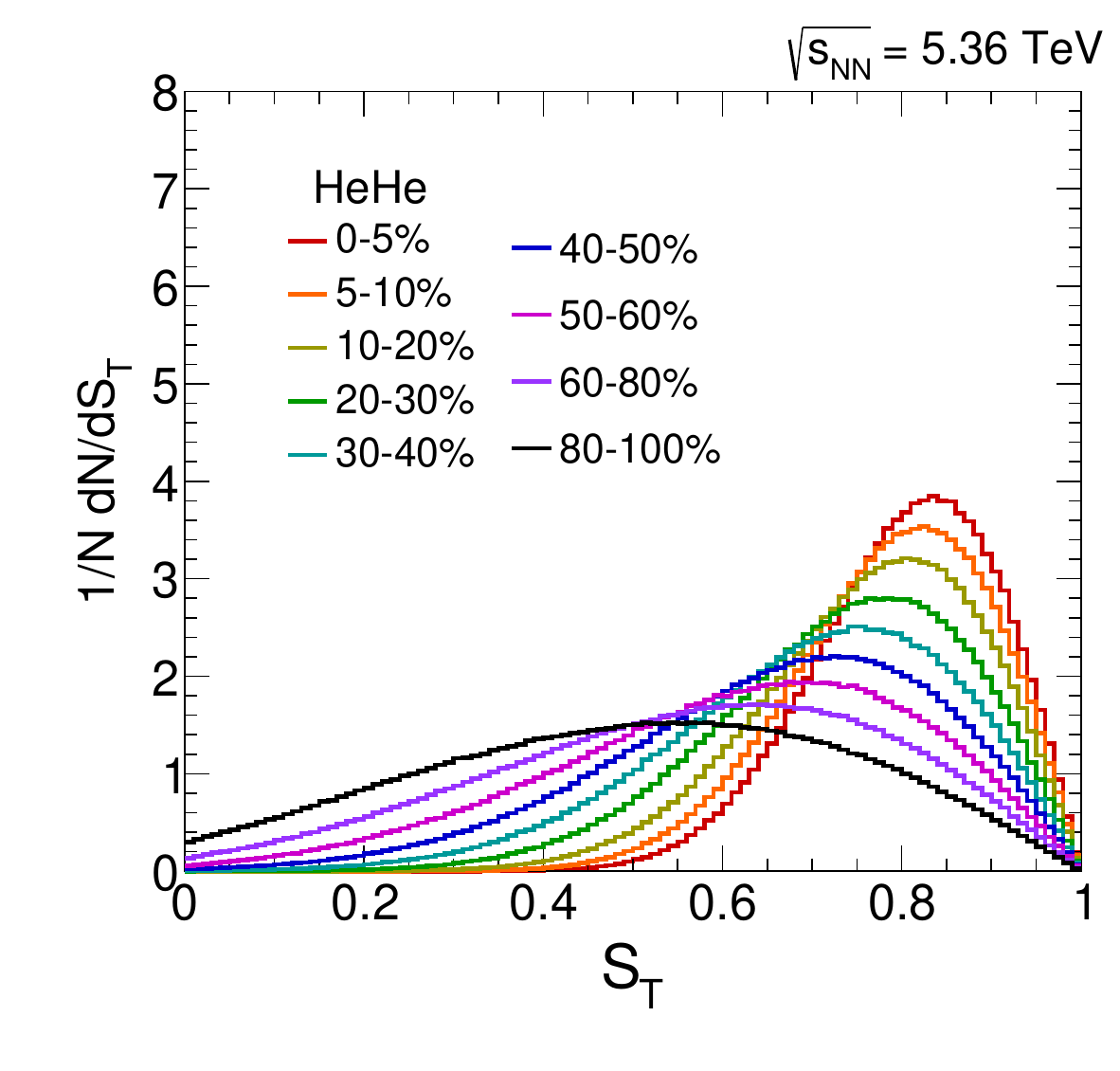}
\includegraphics[width=0.24\linewidth]{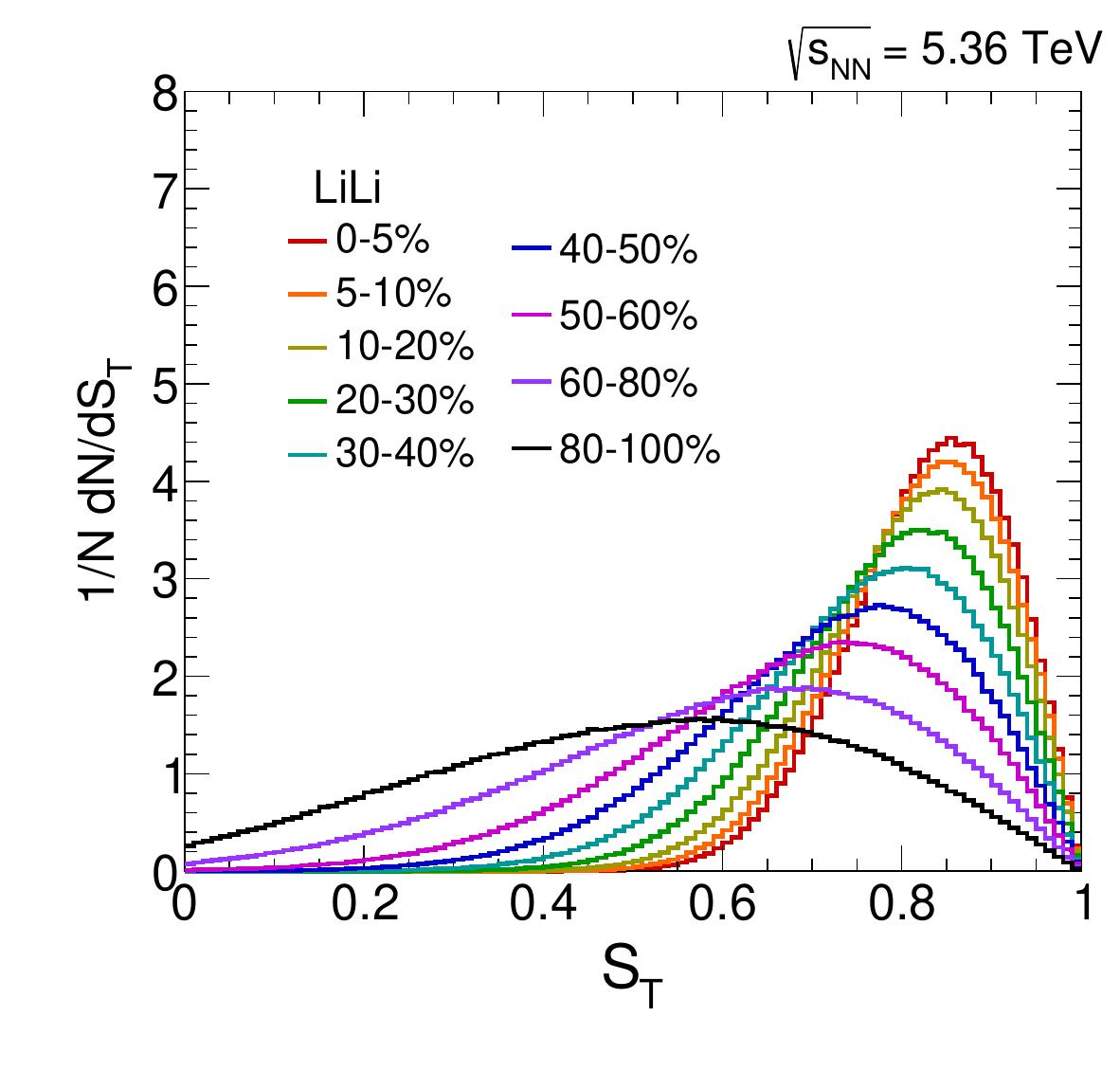}
\includegraphics[width=0.24\linewidth]{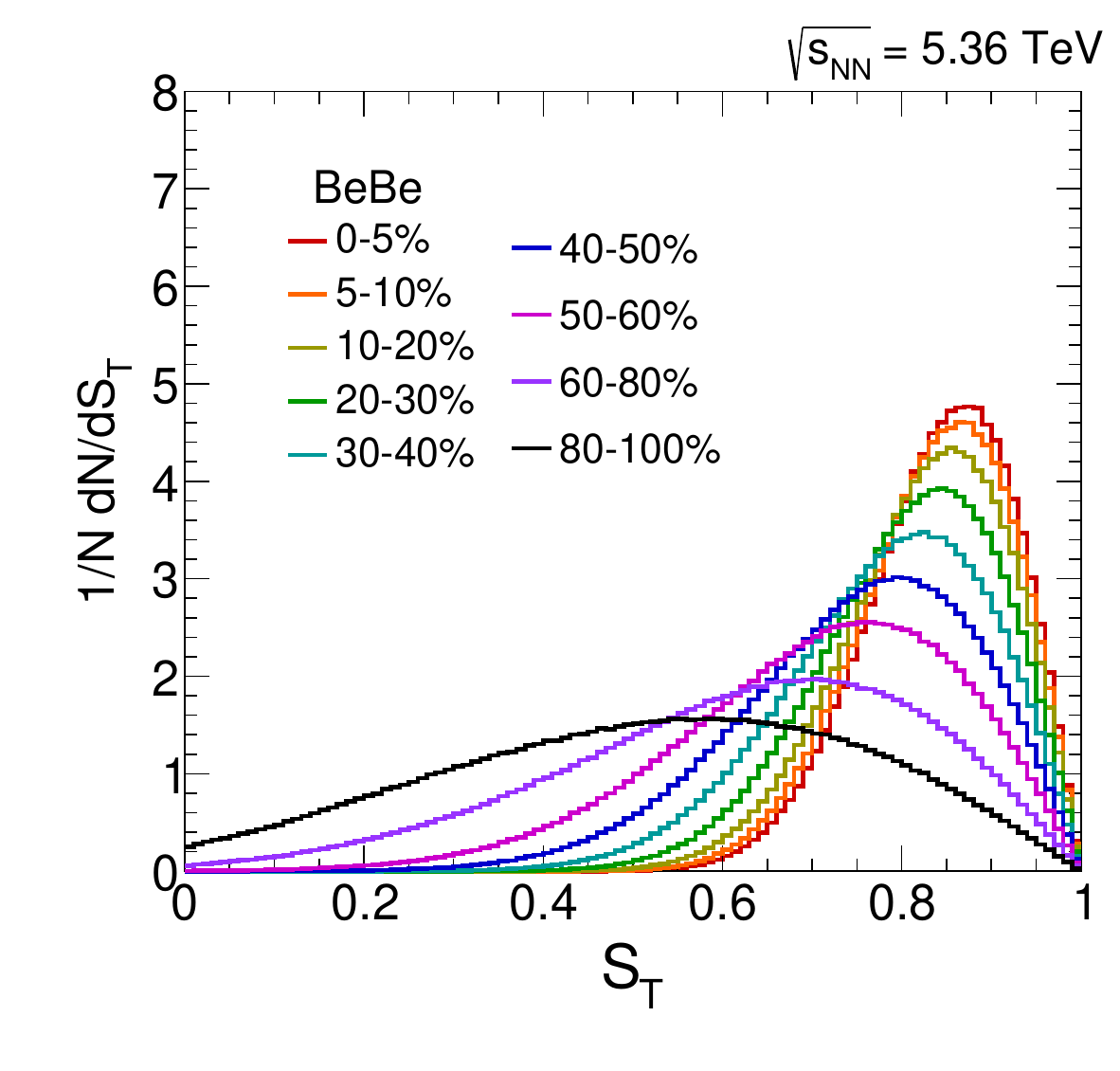}
\includegraphics[width=0.24\linewidth]{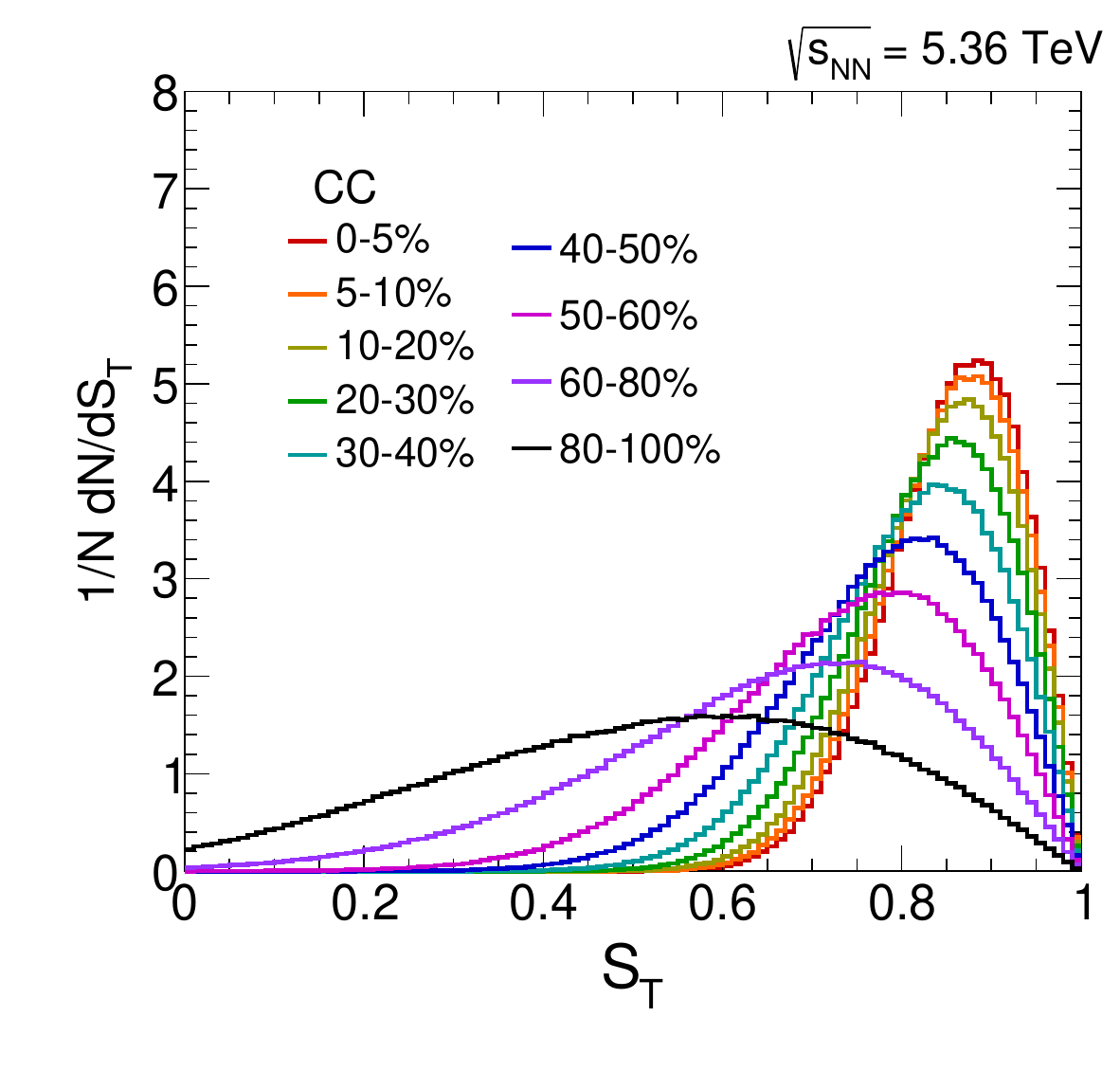}
\includegraphics[width=0.24\linewidth]{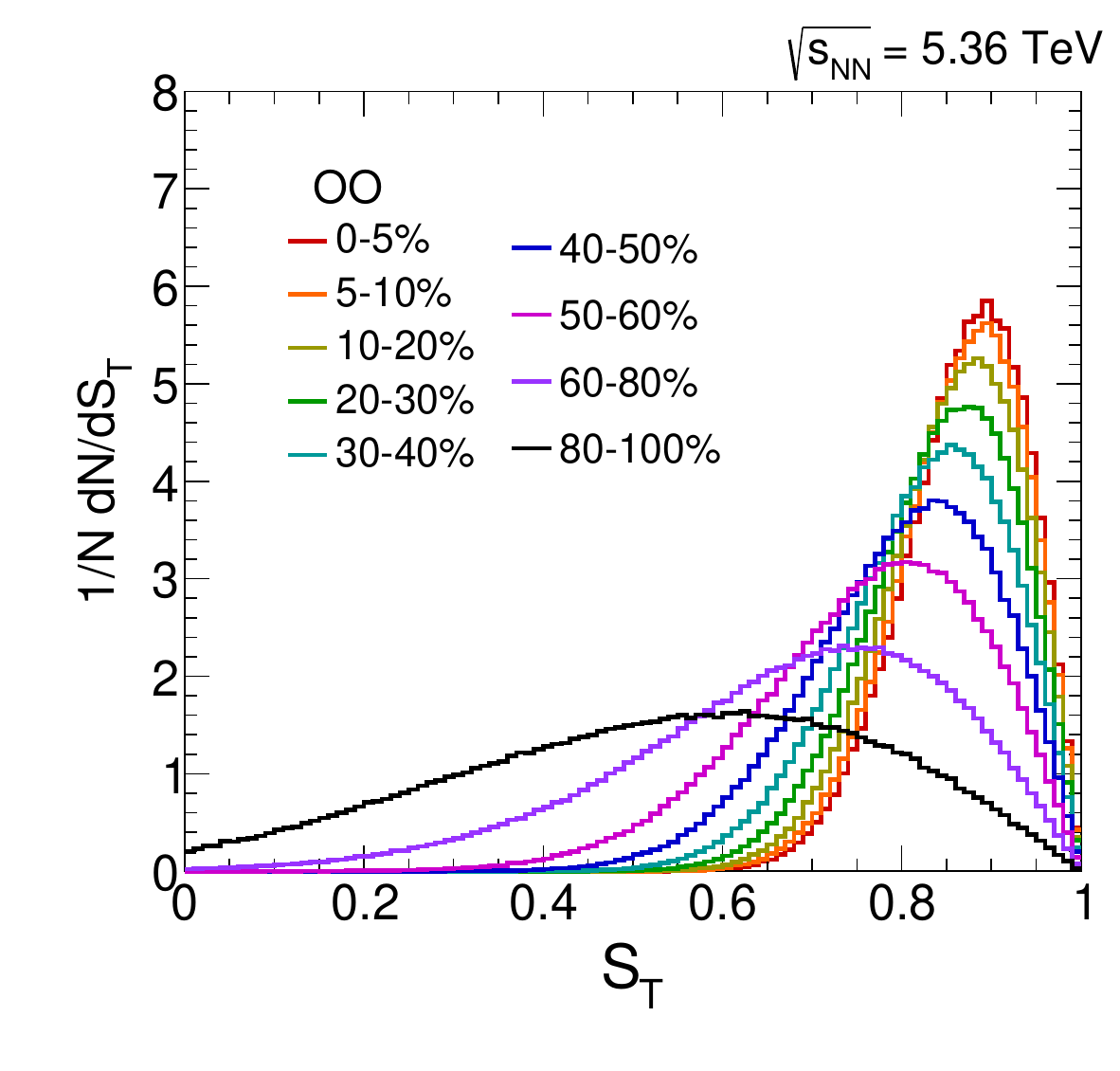}
\includegraphics[width=0.24\linewidth]{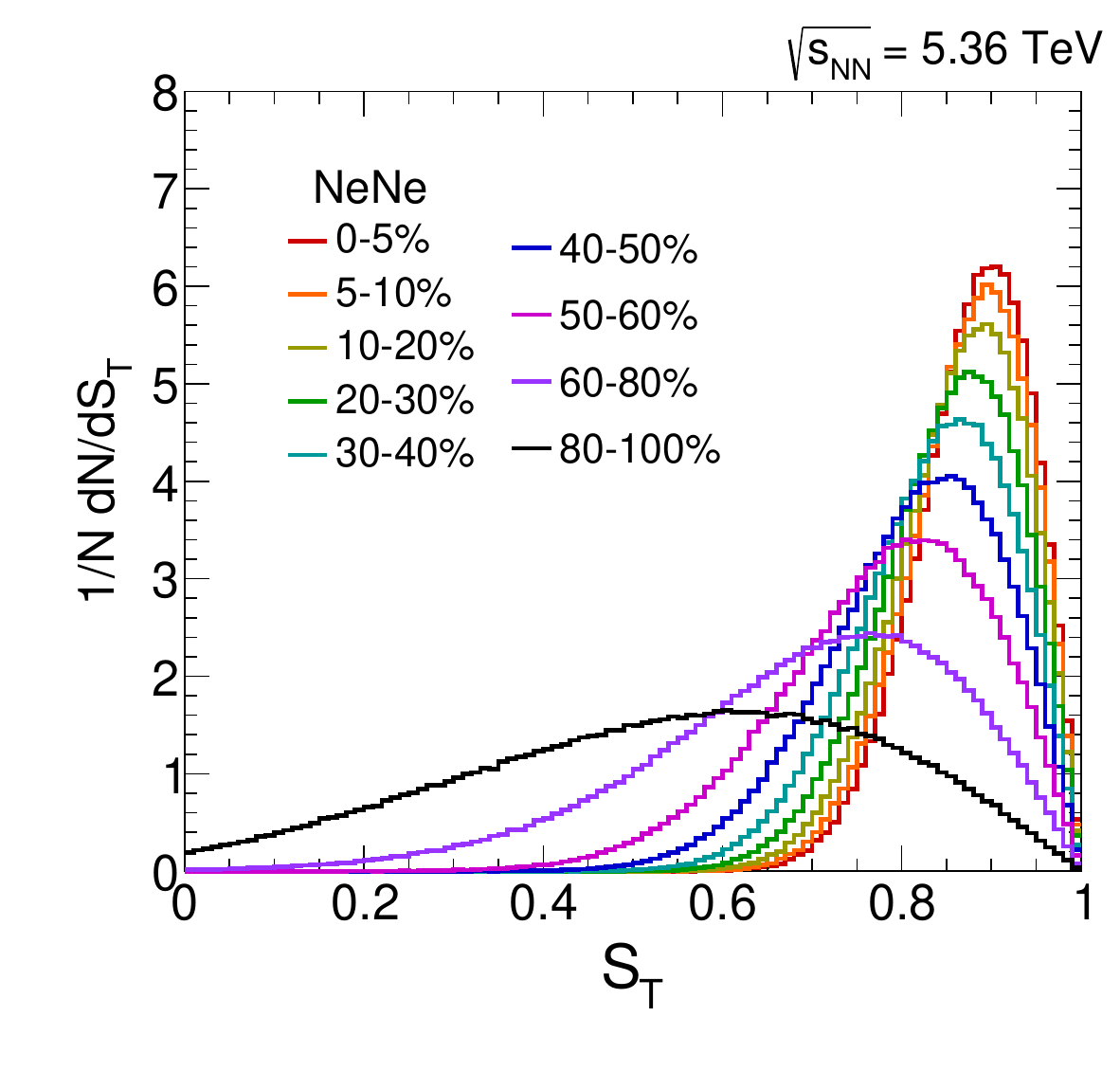}
\includegraphics[width=0.24\linewidth]{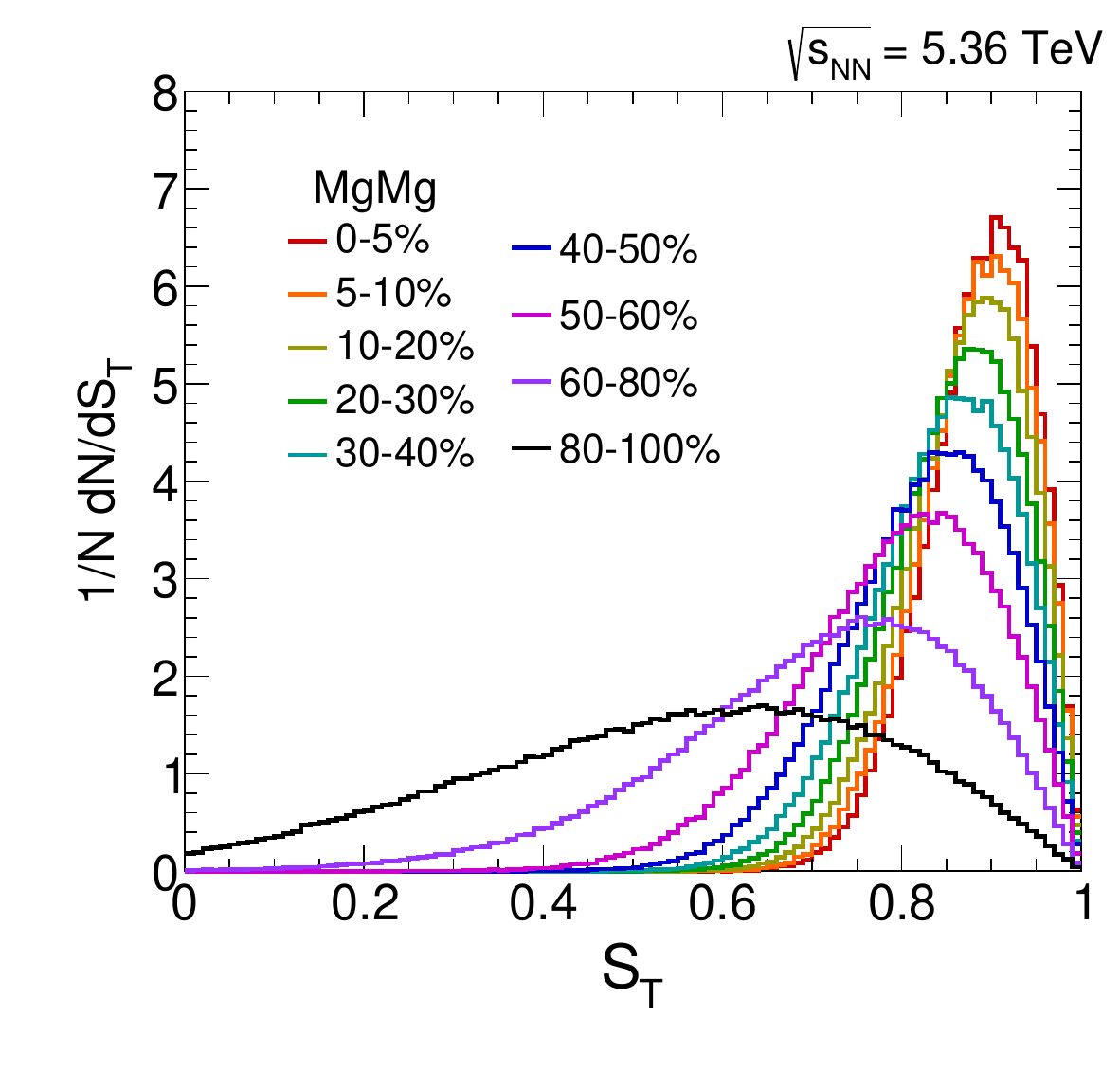}
\includegraphics[width=0.24\linewidth]{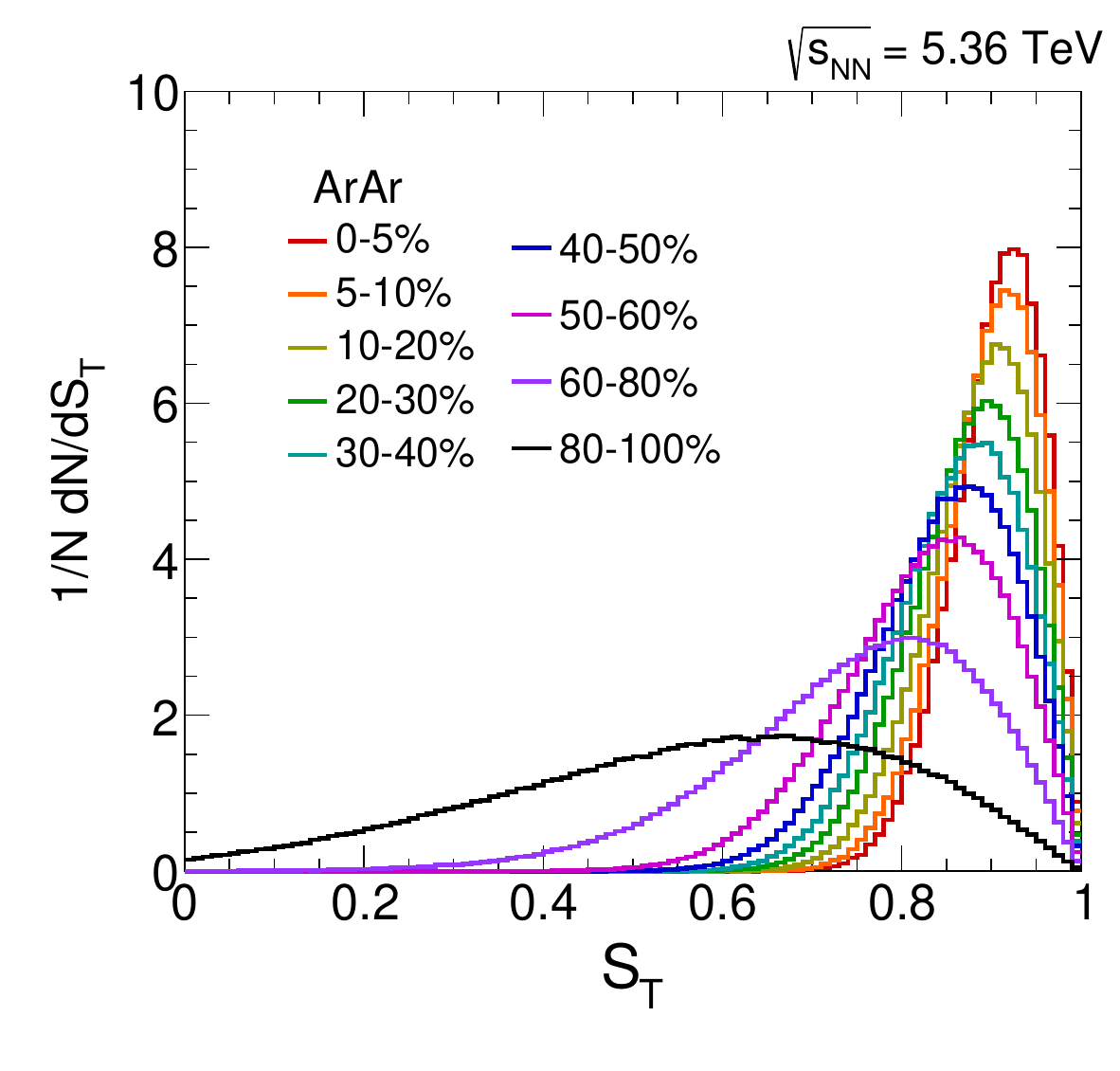}
\includegraphics[width=0.24\linewidth]{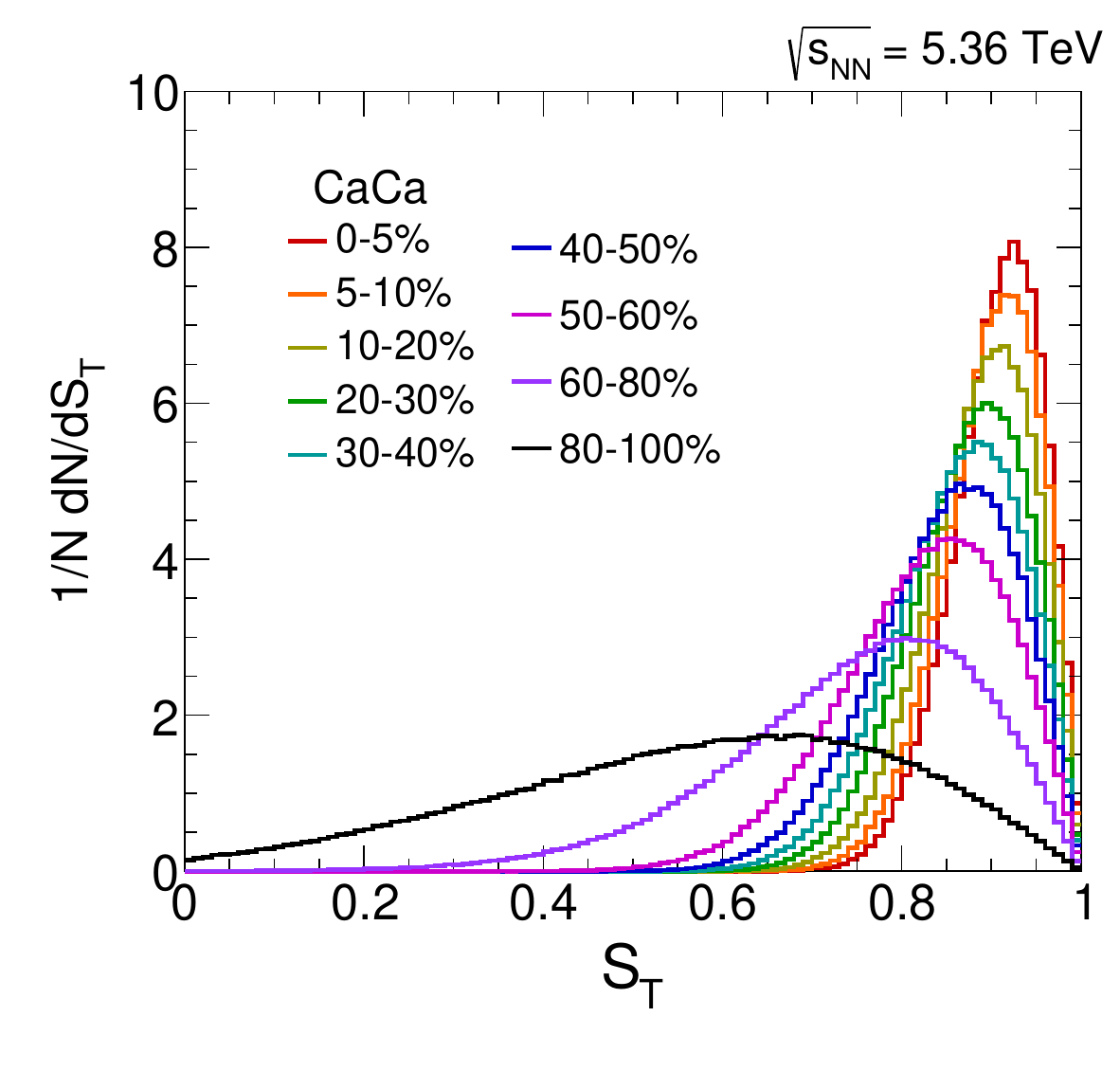}
\includegraphics[width=0.24\linewidth]{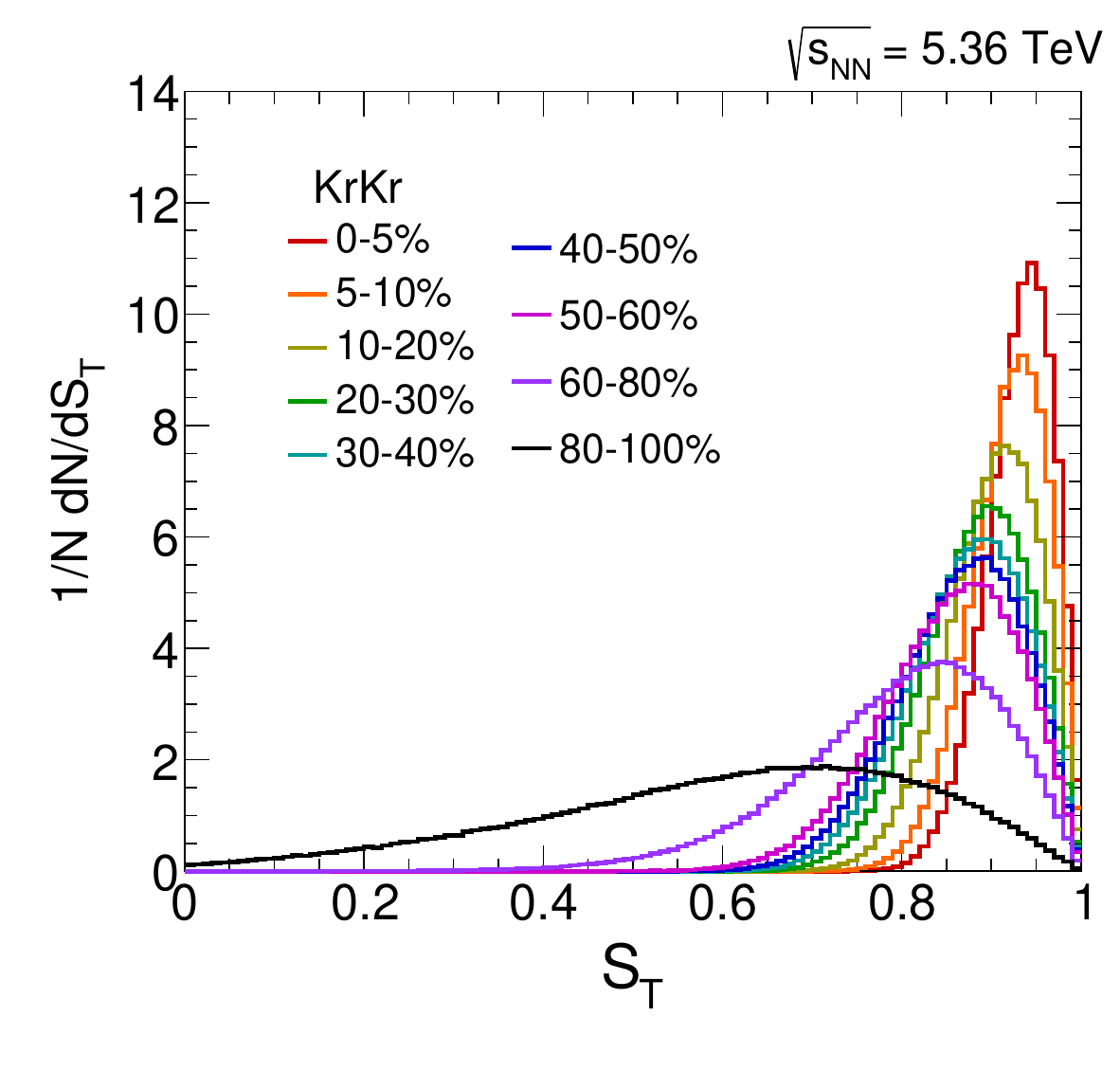}
\includegraphics[width=0.24\linewidth]{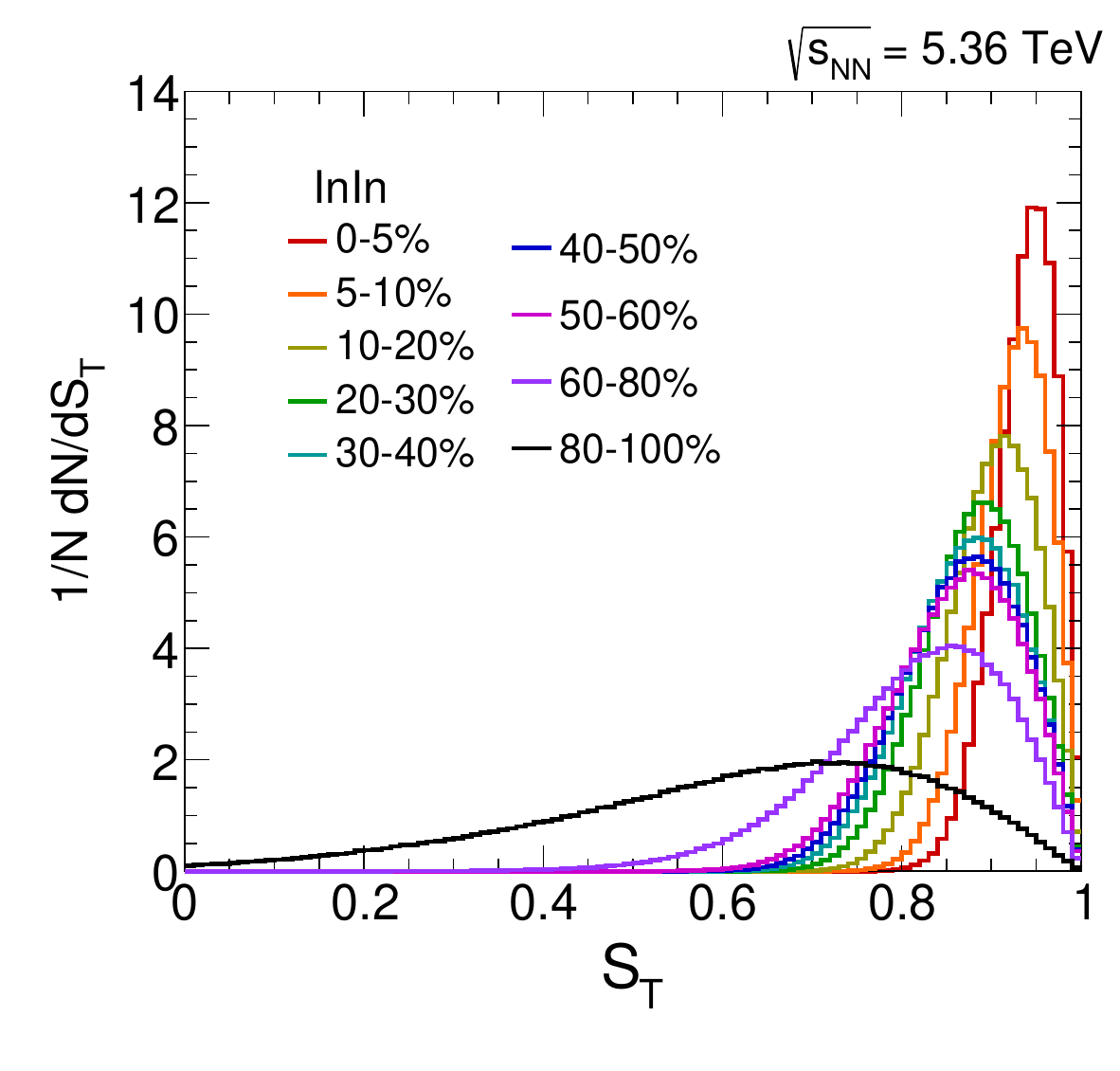}
\includegraphics[width=0.24\linewidth]{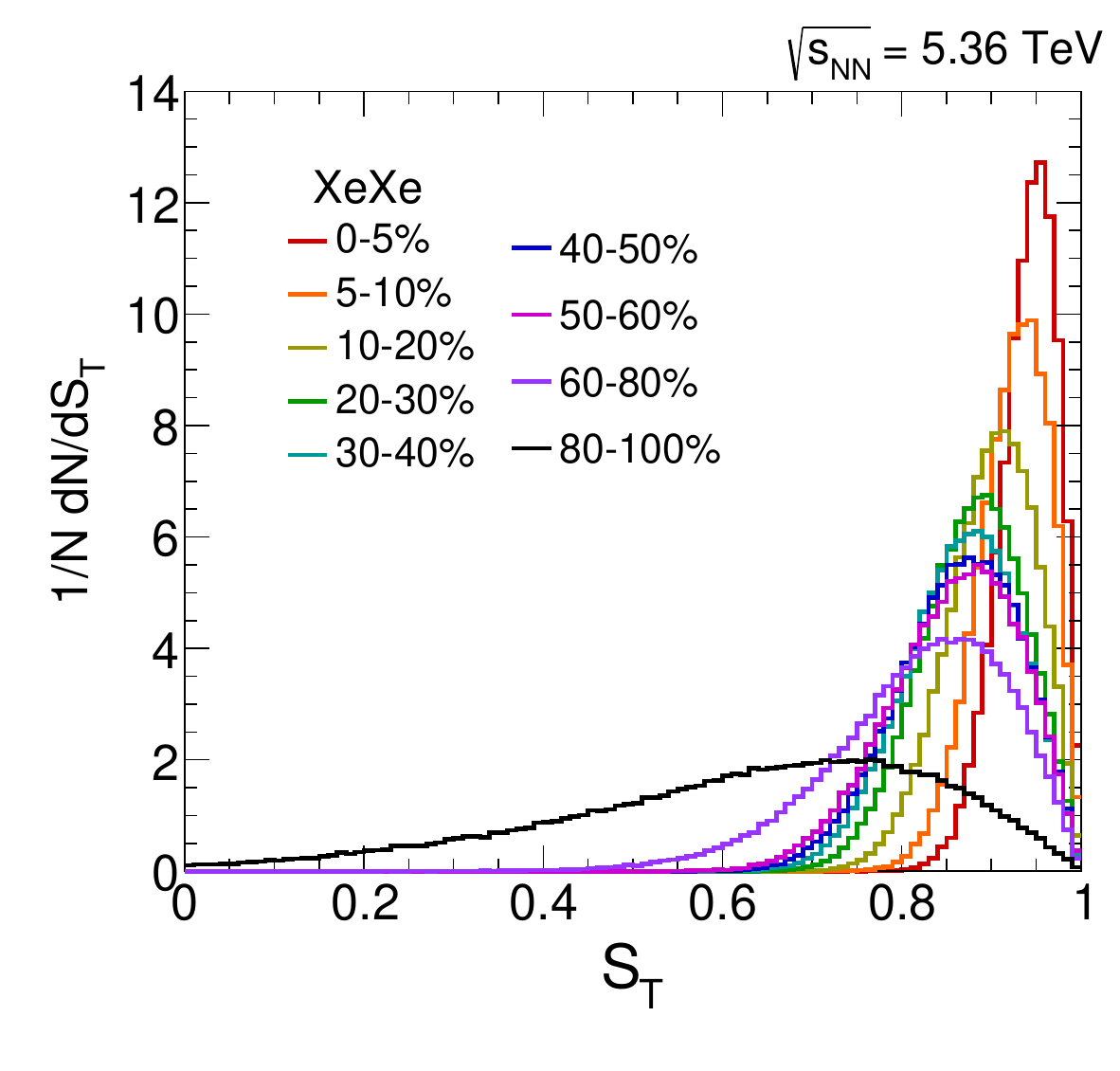}
\caption{Transverse sphericity ($S_{\mathrm{T}}$) distributions from AMPT at $\sqrt{s_{\mathrm{NN}}}=5.36$ TeV for different collision systems across centrality classes, ranging from pencil-like ($S_{\mathrm{T}}\sim 0$) to isotropic ($S_{\mathrm{T}}\sim 1$) configurations.}
\label{fig:sphericity_all_systems}
\end{figure}

The transverse sphericity $S_{\mathrm{T}}$ is an event shape observable that characterizes the degree of isotropy of particle momenta in the plane transverse to the beam direction. It is constructed from the transverse momentum tensor, whose eigenvalues $\lambda_1$ and $\lambda_2$ ($\lambda_1>\lambda_2$) describe the principal axes of the momentum distribution,
\begin{equation}
S_{\mathrm{T}} =
\frac{2\lambda_2}{\lambda_1+\lambda_2}.
\end{equation}
The observable varies between zero and unity. Values close to zero correspond to pencil like, jet dominated configurations, whereas values approaching unity indicate a more isotropic transverse momentum distribution. Transverse sphericity has been measured experimentally at the LHC, where the mean sphericity was found to increase with charged particle multiplicity, demonstrating its sensitivity to the evolution of event topology with particle production~\cite{ALICE:2012pba}. Event shape selections based on transverse sphericity have also been used by ALICE to distinguish spherical and jet like events and to investigate their impact on soft and femtoscopic observables~\cite{ALICE:2019abc,ALICE:2023femto}.
Figure~\ref{fig:sphericity_all_systems} shows the transverse sphericity distributions for the different collision systems at $\sqrt{s_{\rm NN}}=5.36$~TeV, together with the corresponding average $\langle S_{\mathrm{T}}\rangle$. A clear system size and centrality dependence is observed. The lighter systems exhibit lower average sphericity, indicating a larger contribution from anisotropic and jet like momentum configurations. With increasing nuclear mass, $\langle S_{\mathrm{T}}\rangle$ increases, indicating a progressively more isotropic final state momentum distribution. A similar increase is observed toward more central collisions, where the larger number of participating nucleons and higher particle multiplicity lead to a greater contribution from soft, multi particle production. The measured trend is therefore consistent with a continuous evolution of the event topology from the more jet dominated configurations characteristic of small systems toward increasingly isotropic configurations in larger and more central collisions.

The increase of $\langle S_{\mathrm{T}}\rangle$ with system size is particularly relevant for comparing light ion collisions with the small system baseline. ALICE measurements in pp collisions demonstrate that transverse sphericity increases with charged particle multiplicity~\cite{ALICE:2012pba}, while event shape dependent femtoscopic measurements show substantially different non femtoscopic backgrounds in spherical and jet like event classes~\cite{ALICE:2019abc}. The systematic increase observed in the present calculation therefore indicates that the transverse momentum configuration evolves with both collision geometry and event activity. However, since $S_{\mathrm{T}}$ characterizes the momentum topology rather than collective flow directly, the observed increase should not by itself be interpreted as a measurement of radial or hydrodynamic flow. Instead, it provides a complementary event shape measure that can be combined with multiplicity, transverse momentum spectra, flow harmonics, and correlation observables to characterize the changing dynamics across the collision systems.

The approximately similar behavior of the neighboring ArAr and CaCa systems is also consistent with their comparable mass number and overall collision geometry. Taken together, the system size and centrality dependence of $\langle S_{\mathrm{T}}\rangle$ provides a compact characterization of the evolution of the final state momentum topology from the smallest light ion systems to the largest systems considered in this study.
\begin{figure}[htbp]
\centering
\includegraphics[width=0.4\linewidth]{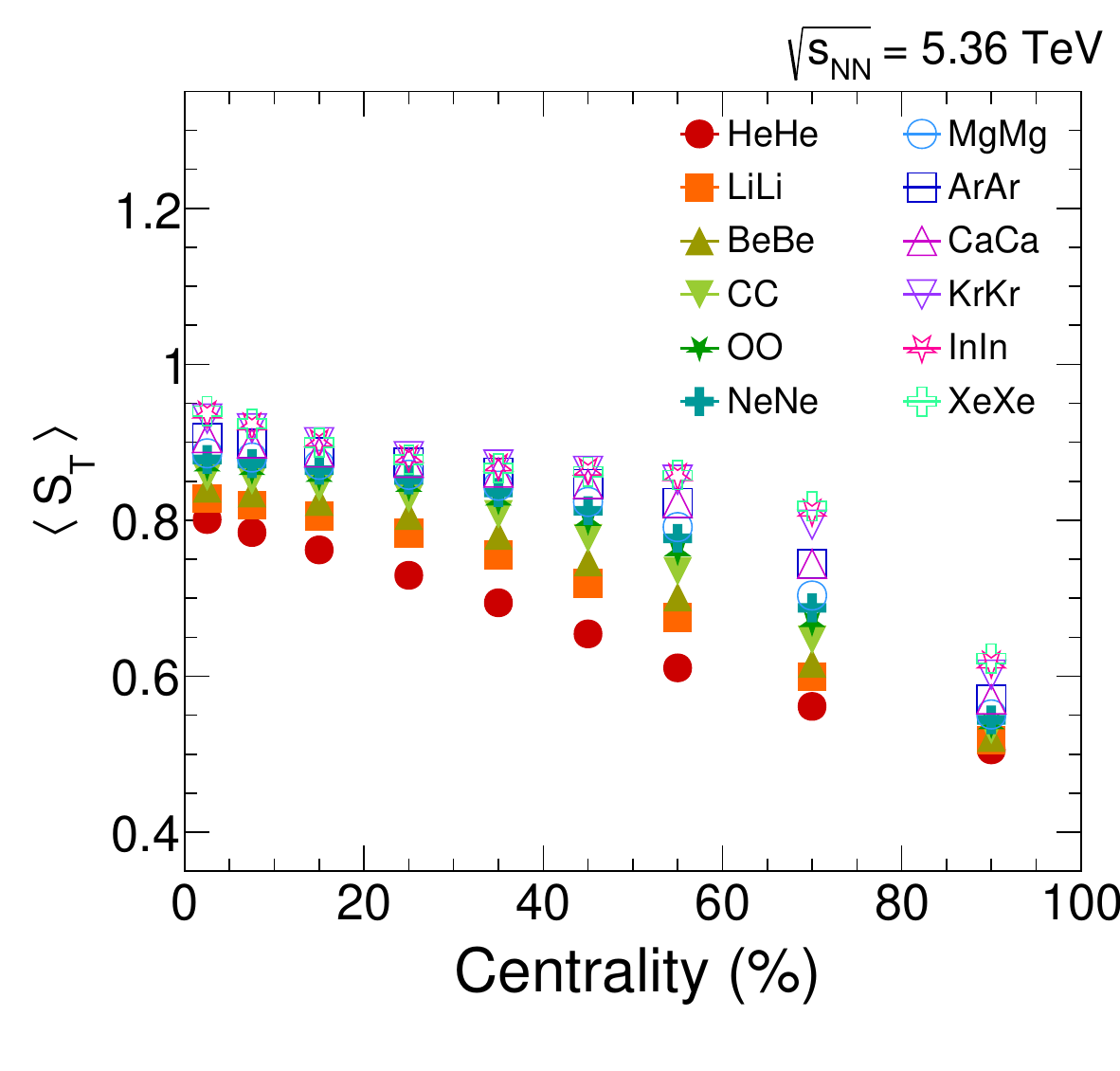}
\caption{Mean transverse sphericity $\langle S_T\rangle$ as a function of centrality for the collision systems studied. The increase of $\langle S_T\rangle$ toward central collisions and heavier systems indicates a continuous evolution from jet dominated to more isotropic event topologies.}
\label{fig:meansphericity_all_systems}
\end{figure}

\section{Summary}
\label{sec:summary}
This work presents a systematic Monte Carlo study of particle production, collective flow, and fluctuation observables in light ion collisions at $\sqrt{s_{NN}}=5.36$~TeV using the AMPT model in string melting mode. Twelve collision systems, from HeHe to XeXe, are simulated under identical conditions, providing a continuous scan of system size from the few nucleon regime to intermediate mass nuclei.

Charged particle multiplicity distributions evolve smoothly from $pp$-like shapes in the lightest systems (HeHe, LiLi, BeBe) to the broad, geometry dominated distributions characteristic of heavy ion collisions in KrKr, InIn, and XeXe. Single-, double-, and triple-component negative binomial distributions, and log-normal parameterizations, describe the lightest systems in low multiplicities but fail for the heavier ones, where geometrical fluctuations become dominant. A Monte Carlo Glauber+NBD calculation with a two-component ansatz reproduces the high multiplicity tails. The ratio $\langle N_{\mathrm{ch}}\rangle/\langle N_{\mathrm{part}}/2\rangle$ rises with $\langle N_{\mathrm{part}}\rangle$ and is well described by $A+B\langle N_{\mathrm{part}}\rangle^{\alpha}$, with $\alpha$ decreasing from approximately $2.9$ in HeHe to $0.3$ in XeXe. The ArAr and CaCa distributions coincide, as expected for isobars with $A=40$.

Pseudorapidity densities $dN_{\mathrm{ch}}/d\eta$ exhibit a broad midrapidity plateau and are well described by a four parameter empirical form across all systems and centralities. The midrapidity density per participant pair increases mildly with $N_{\mathrm{part}}$, indicating a departure from simple wounded nucleon scaling.

Particle to antiparticle ratios remain close to unity for all species and centralities, consistent with the small baryochemical potential at LHC energies. Strange and multi strange hadron to pion ratios show a stronger $p_{\mathrm{T}}$ and system size dependence, reflecting the changing balance between strangeness production, collective radial expansion, and hadronic interactions.

Transverse momentum spectra are described by an improved Tsallis parameterization. The effective temperature like parameter $T$ increases toward central collisions and heavier systems, while the non extensivity parameter $q$ decreases toward unity, indicating a reduction of the non exponential component of the spectra.

Elliptic flow $v_2{\{\mathrm{SP}\}}$ and the radial flow fluctuation observable $v_0(p_{\mathrm{T}})$ both increase with system size and centrality. The normalized mean transverse momentum $\langle p_{\mathrm{T}}\rangle/\langle p_{\mathrm{T}}\rangle^{0\text{--}5\%}$ as a function of normalized multiplicity develops a local minimum in the semi central region for systems larger than ArAr, qualitatively consistent with the pattern reported by CMS and ATLAS in PbPb and XeXe. Transverse sphericity increases with both system size and centrality, indicating a continuous evolution from jet dominated to more isotropic event topologies.

Net-proton, net-kaon, net-pion, and net-charge cumulants exhibit a smooth system size dependence. The diagonal variances scale with the system volume, while the normalized mixed correlators remain close to system independent constants. Since AMPT contains no explicit critical point dynamics, these results provide a transport model baseline for experimental searches.

Taken together, the observables reveal a continuous evolution from fluctuation dominated small systems to geometry driven collectivity characteristic of heavy ion collisions. The results supply quantitative baseline predictions for the ongoing and future LHC light ion program and constrain the system size dependence of particle production and collective dynamics in transport models.

\acknowledgments
The authors thank the National Research Foundation of Korea (NRF) for their generous financial support under Grant Nos. RS-2008-NR007227 and RS-2025-000561200, the São Paulo Research Foundation (FAPESP) under Grant No. 2018/25225-9, and the CNPq under Grant No. 309962/2023-4.  A. E. F. G. F acknowledges the Brazilian Federal Agency for Support and Evaluation of Graduate Education (CAPES) for the support through a M.Sc. fellowship (File No. 88887.372908/2026-00). T. F. D. C. also acknowledges CAPES for the support through a doctoral fellowship (File No. 88887.254234/2026-00). The authors also acknowledge the SUPERA High Performance Computing Center at the Center for High Energy Physics, Kyungpook National University, which provided the essential computing resources for all the simulations and data analysis conducted in this paper.


\bibliographystyle{JHEP}
\bibliography{references}


\end{document}